\pdfoutput=1
\ifdefined\PaperPreprint
  \documentclass[aps,prb,preprint,amsmath,amssymb,longbibliography,floatfix]{revtex4-2}
\else
  \documentclass[aps,prb,reprint,amsmath,amssymb,longbibliography,floatfix]{revtex4-2}
\fi

\usepackage[utf8]{inputenc}
\usepackage[T1]{fontenc}
\usepackage{lmodern}
\usepackage{graphicx}
\usepackage{bm}
\usepackage{amsthm}

\theoremstyle{plain}
\newtheorem{theorem}{Theorem}
\newtheorem{proposition}[theorem]{Proposition}
\newtheorem{lemma}[theorem]{Lemma}
\newtheorem{corollary}[theorem]{Corollary}
\newtheorem{conjecture}[theorem]{Conjecture}
\theoremstyle{definition}
\newtheorem{definition}[theorem]{Definition}
\newtheorem{result}[theorem]{Result}
\newtheorem{observation}[theorem]{Observation}

\usepackage[colorlinks=true,linkcolor=blue,citecolor=blue,urlcolor=blue]{hyperref}
\hypersetup{
  pdftitle={Gutzwiller projection of spin-1/2 free-fermion states: Lee-Yang zeros, defect-gas field theory, and phase classification},
  pdfauthor={Gabriel Petrica},
}

\begin{document}

\title{Gutzwiller projection of spin-\texorpdfstring{$1/2$}{1/2} free-fermion states: Lee--Yang zeros,
defect-gas field theory, and phase classification}

\author{Gabriel Petrica}
\noaffiliation

\date{\today}

\begin{abstract}
Gutzwiller projection of spin-$1/2$ free-fermion states constructs correlated
spin wave functions by eliminating empty and doubly occupied sites (charge
defects) from a Slater, BCS, or Bogoliubov--de Gennes (BdG) parent. Two
problems remain open: whether partial projection---weighting charge defects
by $g \in (0, 1]$---triggers a bulk transition before full projection, and what
mechanism fixes the $g = 0$ spin phase. Here, we map partial projection onto a
defect-gas partition function $Z(g)$. We prove from pure spin-$1/2$ Gaussian fermion
parity that all Lee--Yang zeros of every projectable [$Z(0) > 0$] parent lie on
the imaginary axis.
Right-half-plane zero-freeness and spin bounds exclude defect free-energy
singularities, connected Pauli-string spin order, and exponentially local
pure-parent canonical-gap closings for $g > 0$. Zero scaling near $g = 0$
distinguishes gapped, critical, and ordered defect regimes, and spin-conserving
2D Chern bands force zeros to pinch $g = 0$. A local
charge-$\mathrm{SU}(2)$ integral at $g = 0$ unifies Slater, BCS, and BdG
parents into one defect-gas field theory whose stiffness fixes the connected
gauge algebra ($\mathfrak{su}(2)$, $\mathfrak{u}(1)$, or $0$). Charge
defects cap transverse spin correlations at fixed $S^z$ and two-site
entanglement, yet distinct spin phases can share identical zeros. Compact-$U(1)$ vortices, $\mathbb{Z}_2$
Ising-center dualities, and spin-mixing Bloch-sphere fields classify when spins
keep, shift, or lose defect correlations. This theory rules out local
vison $\pi$-flux on strictly bipartite gapped singlets in Wen's projective symmetry
group and separates inversion-paired non-bipartite
$\mathbb{Z}_2$ ans\"atze from trivial dimers. These results establish a unified framework linking Lee--Yang
analyticity, emergent gauge structure, and phase classification for spin-$1/2$
Gutzwiller projection.
\end{abstract}

\maketitle

\section{Introduction}
\label{sec:intro}

\paragraph*{Gutzwiller projection and the phase puzzle.}
Gutzwiller projection of spin-$\tfrac12$ free-fermion states constructs
strongly correlated spin wave functions by eliminating empty and doubly
occupied sites from a parton parent state $|\Phi\rangle$---a Slater
determinant, a paired Bardeen--Cooper--Schrieffer (BCS) state, or a general
Bogoliubov--de Gennes (BdG) vacuum---providing a standard microscopic route to
Mott insulators, antiferromagnets, and quantum spin
liquids~\cite{Gutzwiller1963,Anderson1987,AffleckZouHsuAnderson1988,Gros1989,LeeNagaosaWen2006,EdeggerMuthukumarGros2007,Kitaev2006}.
In parton gauge theory, imposing single occupancy is modeled as coupling
fermions to fluctuating emergent $\mathrm{SU}(2)$, $U(1)$, or $\mathbb{Z}_2$
gauge fields~\cite{AffleckZouHsuAnderson1988,Wen2002,LeeNagaosaWen2006}, whose
symmetry structure underlies Wen's projective symmetry group (PSG)
classification of symmetric spin liquids~\cite{Wen2002}. Yet the long-distance
phase of the projected state $|\Psi\rangle \propto P_G|\Phi\rangle$ cannot in
general be read off from $|\Phi\rangle$ or its mean-field PSG label. Exact
analytical results remain confined to one-dimensional Fermi
seas~\cite{MetznerVollhardt1987,GebhardVollhardt1987,GebhardVollhardt1988,Haldane1988HS,Shastry1988}
and fine-tuned Majorana states~\cite{Kitaev2006,BurnellNayak2011}, whereas
two-dimensional projection yields starkly different phases case by case:
projected quantum spin Hall states host $1/r$ spin
decay~\cite{SuMyersonJainXu2024,SarmaBao2025,Sarma2026} while spinful Chern
twins yield gapped chiral spin liquids~\cite{ZhangGroverVishwanath2011}, nested
Fermi seas form N\'eel
order~\cite{YokoyamaShiba1987,YokoyamaShiba1987II,GrosJoyntRice1987,Li2013,KanekoEtAl2016}
while algebraic Dirac spin liquids remain
unsettled~\cite{RanVishwanathLee2008,RanHermeleLeeWen2007,HermeleRanLeeWen2008,LiVonDelftTu2023,BritoMarston2025},
higher-Chern and trivial bands support competing
regimes~\cite{ZhangVishwanath2013,ZhangQi2014,WangSeifertStarykhBalents2026,WahlDevosSlager2026},
and uniformly gapped paired paths cross bulk $\mathbb{Z}_2$
transitions~\cite{Macedo2025}. No unified microscopic principle explains which
parent features or PSG predictions survive projection and why.

\paragraph*{Partial projection and two open problems.}
Partial Gutzwiller projection probes this non-perturbative limit continuously
on a $V$-site lattice by suppressing each empty or doubly occupied site---a
\emph{charge defect}, counted by the defect-number operator $K$---with
amplitude $\sqrt{g}$
($0 < g \le 1$)~\cite{Gutzwiller1963,EdeggerMuthukumarGros2007,MetznerVollhardt1987,GebhardVollhardt1987,GebhardVollhardt1988}:
\begin{equation}
  |\psi_g\rangle \propto g^{K/2}|\Phi\rangle,
  \qquad
  Z(g) = \langle\Phi|g^K|\Phi\rangle.
  \label{eq:intro_Z}
\end{equation}
This one-parameter path interpolates smoothly from the free-fermion parent
$|\Phi\rangle$ at $g = 1$ to the fully projected spin state $|\Psi\rangle$ at
$g = 0$. The same defect-weighted norm recently reappeared in open quantum
systems as the R\'enyi-$2$ description of free fermions under uniform charge
dephasing~\cite{Su2025,LessaEtAl2025,SarmaDephased2026,SarmaXu2026,WangEtAl2026QGM},
where saddle-point, weak-pinning, and replica approximations predict bulk
magnetic ordering---including N\'eel order from a nested Fermi sea---already at
finite $g > 0$~\cite{Sarma2026,SarmaDephased2026}. Spin-$\tfrac12$
($N_f = 2$ fermion flavors per site) single-occupancy projection sharpens two
central open problems, whose resolution also explains why multi-flavor
($N_f \ge 3$) projection behaves differently: whether partial projection or
finite-strength charge dephasing can trigger a bulk ordering or topological
transition before $g = 0$, and what unified mechanism determines the emergent
spin phase at $g = 0$ and tests when Wen's PSG predictions survive projection.

\paragraph*{Finite-$g$ stability of defects, spins, and canonical gaps.}
Partial projection maps the squared norm $Z(g)$ in Eq.~\eqref{eq:intro_Z} onto
the partition function of a classical lattice gas of charge defects, with
defect free-energy density $-V^{-1}\ln Z(g)$~\cite{YangLee1952,LeeYang1952}.
From the fermion-parity structure of spin-$\tfrac12$ Gaussian states---via
Gaussian parity polynomials~\cite{DangniamEtAl2026} and site-local Asano
contraction~\cite{Asano1970,Ruelle1971,SuzukiFisher1971}---we prove that all
complex Lee--Yang zeros of $Z(g)$ lie strictly on the imaginary $g$ axis for
every projectable [$Z(0) > 0$] pure parent (complementing thermal
field-variable Lee--Yang
theorems~\cite{BravyiGossetLiuWong2026,RayuduEtAl2026}), whereas fixed single
occupancy ($n_x = 1$, where $n_x$ is the site electron number) loses odd-parity
protection for $N_f \ge 3$ and admits $\mathrm{Re}\,g > 0$ zeros already on
three sites. The resulting zero-free right half plane keeps every thermodynamic
defect free-energy limit analytic throughout $g > 0$ (extending to mixed and
thermal Gaussian states $\rho_\beta \propto e^{-\beta H_{\rm MF}}$).
Simultaneously, spin-source multistrip bounds exclude all connected
bounded-overlap (site-multiplicity-bounded) local $k$-site Pauli-string spin order (magnetic, dimer, scalar
chirality, and nematic) at every $g > 0$, exponentially local pure parents
maintain a uniform positive-$g$ canonical gap, and an exact finite-$g$ solution
of Kitaev's honeycomb model drives the topological entanglement entropy to zero
in the thermodynamic limit at every fixed $g > 0$ (jumping to $\ln 2$ strictly
at $g = 0$). Together, these results exclude defect free-energy singularities, connected
bounded-overlap local $k$-site Pauli-string spin order, and (for exponentially
local pure parents) bulk quantum phase transitions along the entire
partial-projection path $g > 0$, refuting finite-$g$ ordering thresholds from
quadratic auxiliary-field and replica truncations and confining these
singularities strictly to $g = 0$. Near $g = 0$, the finite-size scaling of the
Lee--Yang zeros distinguishes gapped, critical, and ordered defect regimes;
spin-conserving two-dimensional Chern bands unconditionally force zeros to
pinch $g = 0$, while a four-class trace-and-Stieltjes framework across classes
$\mathrm{A}$, $\mathrm{AII}$, $\mathrm{D}$, and $\mathrm{DIII}$ connects
conditional logarithmic Stieltjes bounds to bulk zero accumulation at $g = 0$.

\paragraph*{Unified $g = 0$ defect-gas field theory and spin coherence.}
Unprojected pure spin-$\tfrac12$ Gaussian states obey a tight connected-spin
sum rule (Sec.~\ref{sec:vortices}) forbidding long-range or non-summable
algebraic spin correlations, so every connected ordered or non-summable
critical spin phase is created strictly at $g = 0$ out of parent charge-defect
fluctuations. On each site, empty and doubly occupied states form a local
charge-$\mathrm{SU}(2)$ doublet while singly occupied states form a singlet; an
exact local charge-$\mathrm{SU}(2)$ Peter--Weyl integral at $g = 0$ therefore
unifies all four spin-$\tfrac12$ Gaussian classes---spin-conserving Slater,
definite-$S^z$ BCS, spin-mixing Slater, and general BdG---into one lattice
defect-gas field theory. Its quadratic stiffness kernel $\mathcal C_{\tau\tau}$
recovers the continuous projective stabilizer of the flattened parent
Hamiltonian $H_{\rm flat}$: for each connected component,
$\ker\mathcal C_{\tau\tau} = \mathrm{Lie}(G_{\rm IGG}(H_{\rm flat})) \in \{\mathfrak{su}(2), \mathfrak{u}(1), 0\}$
(with disconnected clusters forming componentwise direct sums), matching Wen's
invariant gauge group (IGG) algebra whenever the mean-field Hamiltonian
$H_{\rm MF}$ shares the continuous stabilizer of $H_{\rm flat}$.
Across all four classes, charge and spin weights remain exact Majorana or Nambu
Pfaffians~\cite{IshikawaWakayama1995,Bravyi2005} subject to local projection
redundancies, and parent defects cap both connected spin correlations and
two-site entanglement~\cite{Wootters1998} from above (saturated on
symmetry-locked orbits). On spin-factorized Slater states, a local Shiba
rotation~\cite{Shiba1972} further embeds charge defects and projected in-plane
spins as opposite edges ($\chi = 0, \pi/2$) of one Gaussian functional
$F(g, \chi)$ (App.~\ref{app:paired}
for why cross-spin pairing obstructs this $\chi$-path). Yet charge-defect norms alone never fix the projected spin phase: Slater twins
related by antiunitary conjugation on one spin species share identical
Lee--Yang zeros while projecting to incompatible phases, such as a $1/r$
critical magnet versus a chiral spin liquid. Likewise, an exactly solvable
one-dimensional chain separates the spin and defect inverse correlation lengths
by $\log 2$, confirming that phase coherence inside the gauge sector decides
whether defect correlations survive in the spin sector.

\paragraph*{Unified phase classification and Wen's projective symmetry group.}
The unbroken gauge sectors of this $g = 0$ defect-gas field theory classify
projected spin phases across all four Gaussian classes
(Table~\ref{tab:endpoint}) and separate $g = 0$ singularities into parent-space
gap closings versus purely projection-driven transitions inside uniformly
gapped parents. In the $U(1)$ spin-conserving Slater sector, compact-$U(1)$
vortices, Chern dyon charge binding, lattice $C_{n_r}$ Berry-phase cancellation
in nonnegative spin weights, opposite exponent shifts under detuning, and
metallic orthogonality variance determine when projected spins keep, shift, or
lose defect correlations. In the Higgsed $\mathbb{Z}_2$ paired BCS sector (definite-$S^z$ pairing with
trivial continuous stabilizer $\ker\mathcal C_{\tau\tau} = 0$), the phase field
collapses onto an Ising center governed by spectral-pairing sign laws,
non-ferromagnetic unit-circle zeros, bipartite-chiral duality, and
one-dimensional odd-cell period-two order. Once spin conservation breaks, spin
coherence extends onto local Bloch spheres $(S^2)^V$, encompassing Rashba
spin--orbit drift, Kitaev's honeycomb spin liquid, and the Mac\^edo
$\mathbb{Z}_2$ flux-proliferation transition~\cite{Macedo2025}. Applied
directly to Wen's PSG classification~\cite{Wen2002}, exact criteria show that
bounded-tilt symmetry-locked paired orbits with ordered defects cannot form
short-range $\mathbb{Z}_2$ spin liquids, while Marshall-sign positivity on
strictly inter-sublattice bipartite gapped spin singlets obstructs both the
local vison $\pi$-flux signature and nonzero Nambu Chern numbers. They further prove
mean-field gaplessness on one-site-cell bipartite $\mathrm{Z2A}$ singlets (with
numerical evidence on vanishing-imaginary-hopping two-site-cell $\mathrm{Z2B}$
singlets) and separate
inversion-paired non-bipartite $\mathbb{Z}_2$ ans\"atze from real trivial dimer
controls.

\paragraph*{Scope boundaries and open non-perturbative frontiers.}
The same microscopic framework sharply locates where exact kinematics and
quadratic effective theories reach long-standing non-perturbative frontiers,
leaving three main open directions. Strongly coupled, non-Gaussian
two-dimensional renormalization flows at $g = 0$ remain unresolved, including
$N = 2$ Dirac spin liquids and competing trivial or higher-Chern crossovers.
Thermodynamic phase boundaries also remain open inside sign-problematic
non-bipartite $\mathbb{Z}_2$ regimes such as the Mac\^edo
transition~\cite{Macedo2025}. At finite $g$, establishing entanglement
analyticity for general gapless or non-stabilizer parents, constructing local
projected parent Hamiltonians as $g \to 0^+$, and extending the theory to
higher-flavor ($N_f \ge 3$) projection are left for future work. Algorithmic
and computational-complexity consequences are developed in a companion
study~\cite{Petrica2026ComplexityCircuits}.

\paragraph*{Organization of the paper.}
The paper proceeds from finite-$g$ Lee--Yang analyticity and spin stability
(Sec.~\ref{sec:functional}) to the unified $g = 0$ defect-gas field theory
(Sec.~\ref{sec:chi}), unified phase classification across all four Gaussian
classes (Sec.~\ref{sec:vortices}, Table~\ref{tab:endpoint}), Wen's projective
symmetry group constraints (Sec.~\ref{sec:wen_psg}), and conclusions,
confrontation with parton and dephasing field
theories~\cite{Su2025,Sarma2026,SarmaDephased2026,LeeNagaosaWen2006,MoitraSodemann2026},
and open frontiers (Sec.~\ref{sec:discussion}). Complete proofs,
effective-theory derivations, numerical benchmarks, and conventions appear in
Appendices~\ref{app:functional}--\ref{app:records} (indexed in
Table~\ref{tab:roadmap}).

\section{Lee--Yang zeros, finite-\texorpdfstring{$g$}{g} analyticity, and no-order}
\label{sec:functional}

Partial Gutzwiller projection suppresses charge defects along a continuous path
toward full single occupancy at $g = 0$. The unnormalized squared norm of a
partially projected pure spin-$\tfrac12$ Gaussian state---Slater, BCS, or
spin-mixing BdG---defines a classical charge-defect partition function whose
Lee--Yang zeros lie strictly on the imaginary $g$ axis and keep the defect free
energy analytic for every $g > 0$. Near $g = 0$, the zero
distribution distinguishes gapped, critical, and ordered defect regimes,
pinches $g = 0$ unconditionally on spin-conserving two-dimensional Chern bands,
and connects conditional logarithmic Stieltjes bounds to bulk accumulation
across four symmetry classes. Independent spin-sector and canonical-gap bounds
then exclude connected bounded-overlap $k$-site Pauli-string spin ordering and
(for exponentially local pure parents) positive-$g$ canonical-gap closings at
$g > 0$, motivating the unified $g = 0$ defect-gas field theory of
Sec.~\ref{sec:chi}.

\subsection{Partial projection as a defect gas}
\label{sec:projection}

\paragraph*{Gaussian parent states.}
Every uncorrelated fermionic mean-field parent state used in Gutzwiller
projection~\cite{Gutzwiller1963,Anderson1987,Gros1989,EdeggerMuthukumarGros2007}
is a pure Gaussian state determined entirely by its two-point correlations via
Wick's theorem~\cite{Bravyi2005}. For spin-$\tfrac12$ fermions ($N_f = 2$
flavors per site) on $V$ lattice sites with operators $c_{x\sigma}$ and
$c^\dagger_{x\sigma}$ ($\sigma \in \{\uparrow, \downarrow\}$), collecting the
$2V$ annihilation operators into
$\mathbf c = (c_{1\uparrow}, \dots, c_{V\downarrow})^T$ and the Nambu spinor
$\Upsilon = (\mathbf c, \mathbf c^\dagger)^T$ puts any quadratic mean-field
Hamiltonian into Bogoliubov--de Gennes
form~\cite{RingSchuck1980,BlaizotRipka1986},
\begin{equation}
  H_{\rm MF} = \frac{1}{2}\,\Upsilon^\dagger \mathcal H\,\Upsilon,
  \qquad
  \mathcal H =
  \begin{pmatrix}
    h^{\rm MF} & \Delta^{\rm MF} \\
    (\Delta^{\rm MF})^\dagger & -(h^{\rm MF})^T
  \end{pmatrix},
  \label{eq:HMF}
\end{equation}
with Hermitian $h^{\rm MF}$ and antisymmetric $\Delta^{\rm MF}$. Spectral
decomposition of $\mathcal H$ yields $2V$ quasiparticle modes $\tilde c_k$ ($\varepsilon_k \ge 0$)
and mean-field ground-state energy $E_0$, whose vacuum $|\Phi\rangle$ satisfies
\begin{equation}
  H_{\rm MF} = E_0 + \sum_{k=1}^{2V} \varepsilon_k\,\tilde c^\dagger_k \tilde c_k,
  \qquad
  \tilde c_k |\Phi\rangle = 0,
  \label{eq:PhiVac}
\end{equation}
adopting the convention $\tilde c_k |\Phi\rangle = 0$ on any $\varepsilon_k = 0$
zero modes. This single Gaussian class unifies spin-conserving and spin-mixing
Slater determinants ($\Delta^{\rm MF} = 0$, with $\uparrow\downarrow$
hybridization in $h^{\rm MF}$ permitted) alongside singlet- and triplet-paired
BCS vacua ($\Delta^{\rm MF} \neq 0$) as inputs to projection.

\paragraph*{Single-occupancy projection and local fermion parity.}
Single-occupancy Gutzwiller projection removes empty and doubly occupied sites
on equal footing, mapping any Slater determinant or paired vacuum---without
requiring particle-number conservation---into the pure $V$-spin subspace. Each
site holds zero, one, or two spin-$\tfrac12$ fermions ($N_f = 2$), so its
four-dimensional Fock space splits by local fermion number parity into a singly
occupied spin doublet and an even-parity defect doublet,
$\mathcal H_x = \mathcal H_x^{\rm odd} \oplus \mathcal H_x^{\rm even} \cong \mathbb C^2_{\rm spin} \oplus \mathbb C^2_{\rm defect}$.
In terms of $n_{x\sigma} = c^\dagger_{x\sigma} c_{x\sigma}$,
$n_x = n_{x\uparrow} + n_{x\downarrow}$, and the local defect-parity involution
$D_x = (-1)^{n_x - 1}$ ($+1$ on $\mathcal H_x^{\rm odd}$, $-1$ on
$\mathcal H_x^{\rm even}$), the single-occupancy projector is
$P^s_x = (n_{x\uparrow} - n_{x\downarrow})^2 = \tfrac12(\openone + D_x)$.
The product of $P^s_x$ over all $V$ sites gives the global projector $P_G$, and
for any projectable parent ($Z_0 \equiv \|P_G|\Phi\rangle\|^2 > 0$) defines the
normalized projected spin state:
\begin{equation}
  P_G = \prod_{x=1}^{V} P^s_x = \prod_{x=1}^{V} \frac{\openone + D_x}{2},
  \qquad
  |\Psi\rangle = \frac{P_G|\Phi\rangle}{\sqrt{Z_0}}.
  \label{eq:PG}
\end{equation}
This local $\mathbb{Z}_2$ parity grading---unique to $N_f = 2$---governs both
the charge-defect zeros of this section and the spin-sector gauge structure of
Sec.~\ref{sec:chi}.

\paragraph*{Even defect parity.}
Empty and doubly occupied sites always appear in even total numbers in a
projectable Gaussian parent state. The configurations removed by $P_G$ are
local charge \emph{defects}---empty sites (holons, $n_x = 0$) and doubly
occupied sites (doublons, $n_x = 2$)---detected on site $x$ by
$P^d_x = 1 - P^s_x = (n_x - 1)^2$, giving the total defect count
\begin{equation}
  K = \sum_{x=1}^{V} P^d_x = \sum_{x=1}^{V} (n_x - 1)^2.
  \label{eq:K}
\end{equation}
Singly occupied sites hold one fermion whereas defects hold an even number ($0$
or $2$), so every Fock configuration satisfies
$(-1)^{\sum_x n_x} = (-1)^{V - K}$. Every pure Gaussian state carries definite
total fermion parity, locking that parity to $(-1)^V$ whenever $Z_0 > 0$ and
excluding all odd-$K$ configurations identically across both particle-conserving
and paired vacua.

\paragraph*{Partial projection and charge dephasing.}
Partial Gutzwiller projection~\cite{Gutzwiller1963,EdeggerMuthukumarGros2007}
and the R\'enyi-$2$ description of free fermions under uniform binary-mode
charge dephasing~\cite{Su2025,Sarma2026,SarmaDephased2026} (under the doubled
bra particle--hole map of App.~\ref{app:zeros}) share the exact same
one-parameter defect-suppressed state. A real amplitude factor $\sqrt{g}$
($0 < g \le 1$) on each charge defect defines a smooth family of normalized
states,
\begin{equation}
  |\psi_g\rangle = \frac{g^{K/2}|\Phi\rangle}{\|g^{K/2}|\Phi\rangle\|},
  \qquad 0 < g \le 1,
  \label{eq:psig}
\end{equation}
where $g = e^{-t_{\rm dep}}$ decays exponentially with dephasing time
$t_{\rm dep}$ in the R\'enyi-$2$ charge-dephasing mapping. As $g$ decreases
from $1$ to $0^+$, $|\psi_g\rangle$ interpolates continuously from the Gaussian
parent $|\Phi\rangle$ to the projected spin state $|\Psi\rangle$, turning full
projection into the $g \to 0^+$ limit of a thermodynamic path.

\paragraph*{Defect-gas partition function.}
Along this path, the \emph{unnormalized} squared norm of $g^{K/2}|\Phi\rangle$
acts as the grand partition function of a classical lattice gas of charge
defects. Each defect carries amplitude $\sqrt{g}$ in $g^{K/2}|\Phi\rangle$ and
therefore contributes a real weight (fugacity) $g$ to the squared norm:
\begin{equation}
  Z(g) = \|g^{K/2}|\Phi\rangle\|^2
  = \langle\Phi|g^K|\Phi\rangle
  = \sum_{k=0}^{\lfloor V/2 \rfloor} \Pr_\Phi(K = 2k)\,g^{2k},
  \label{eq:Z}
\end{equation}
which extends analytically as an even polynomial in complex $g$ (degree at most
$\lfloor V/2 \rfloor$ in $u = g^2$) with nonnegative real coefficients
$\Pr_\Phi(K = 2k)$ inherited from $|\Phi\rangle$.

\subsection{Imaginary Lee--Yang zeros and accumulation at \texorpdfstring{$g = 0$}{g = 0}}
\label{sec:zeros}

\paragraph*{Lee--Yang electrostatic criterion.}
A bulk defect free-energy transition along the partial-projection path can occur only if
complex zeros of the defect partition function $Z(g)$ approach the positive
real axis in the thermodynamic limit. In the Lee--Yang
framework~\cite{YangLee1952,LeeYang1952,BenaDrozLipowski2005}, factoring $Z(g)$ over
its complex roots $\{g_\alpha\}$ (counted with multiplicity) expresses the
defect free energy per site, $f_V(g) = -V^{-1}\log Z(g)$, as a logarithmic
potential:
\begin{equation}
  \begin{aligned}
    Z(g) &= Z_0 \prod_{\alpha}\!\left(1 - \frac{g}{g_\alpha}\right), \\
    f_V(g) &= -\frac{1}{V}\log Z_0
      - \frac{1}{V}\sum_{\alpha}\log\!\left(1 - \frac{g}{g_\alpha}\right),
  \end{aligned}
  \label{eq:fV_zeros}
\end{equation}
\phantomsection\label{eq:fV}%
so $\mathrm{Re}\,f_V(g)$ solves the two-dimensional Poisson equation for point
charges of strength $1/V$ located at the zeros $g_\alpha$:
\begin{equation}
  -\nabla_g^2\,\mathrm{Re}\,f_V(g)
  = \frac{2\pi}{V}\sum_{\alpha}\delta^{(2)}(g - g_\alpha).
  \label{eq:poisson}
\end{equation}
Along $g > 0$, the electrostatic field $-\nabla_g\,\mathrm{Re}\,f_V(g)$ sets
the defect density $\langle K\rangle_{\psi_g}/V = -g\,\partial_g f_V(g)$. Nonnegative
coefficients prevent zeros on $g > 0$ at finite $V$, so any complex
neighborhood of $g > 0$ that remains charge-free as $V \to \infty$ keeps
$f_V(g)$ strictly analytic and rules out a bulk defect transition.

\paragraph*{No bulk defect transition before full projection.}
Partial projection of any projectable pure spin-$\tfrac12$ fermionic Gaussian
state---with arbitrary pairing or spin mixing---never encounters a bulk
charge-defect transition at any finite $g > 0$. As shown via local fermion parity below (with the full proof in
App.~\ref{app:zeros}), all complex Lee--Yang zeros of $Z(g)$ are confined
strictly to the imaginary axis in conjugate pairs $g = \pm i\sqrt{a_\alpha}$:
\begin{equation}
  Z(g) = Z_0 \prod_{\alpha=1}^{M}\!\left(1 + \frac{g^2}{a_\alpha}\right),
  \qquad a_\alpha > 0, \qquad M \le \lfloor V/2 \rfloor,
  \label{eq:Zzeros}
\end{equation}
where $a_\alpha > 0$ is the squared distance of the $\alpha$th zero pair from
the origin (equivalently, $-a_\alpha < 0$ are the real negative roots in
$u = g^2$). The entire open right half plane $\mathrm{Re}\,g > 0$ is therefore
zero-free at every finite $V$, keeping every thermodynamic limit
$f(g) = \lim_{V\to\infty} f_V(g)$ strictly analytic throughout $0 < g \le 1$
and ruling out bulk free-energy singularities along the partial-projection or
charge-dephasing path~\cite{Sarma2026,SarmaDephased2026}. Right-half-plane
zero-freeness $Z_\rho(g) \neq 0$ and finite-$g$ free-energy analyticity extend
verbatim to every mixed or thermal Gaussian state
$\rho_\beta \propto e^{-\beta H_{\rm MF}}$ (App.~\ref{app:zeros},
Cor.~\ref{cor:mixed_gaussian}), while defect densities increase monotonically
with $g$ and obey a bounded covariance ceiling (Cor.~\ref{cor:foster},
App.~\ref{app:zeros}). Any nonanalyticity of the
defect free energy $f(g)$ is thus confined strictly to $g = 0$, while connected
bounded-overlap $k$-site Pauli-string spin ordering and positive-$g$ canonical-gap
closings are ruled out independently in Sec.~\ref{sec:spinend}.

\paragraph*{Site-parity origin and higher-flavor breakdown.}
This imaginary-axis confinement holds precisely because single occupancy equals
odd site fermion number for two fermion species per site ($N_f = 2$). In terms
of the local mode parities $p_{x\sigma} = (-1)^{n_{x\sigma}}$, we have
$D_x = -p_{x\uparrow}p_{x\downarrow}$ and
$P^d_x = \tfrac12(1 - D_x) = \tfrac12(1 + p_{x\uparrow}p_{x\downarrow})$,
turning each site factor of $g^K = \prod_x (P^s_x + g P^d_x)$ into
\begin{equation}
  P^s_x + g P^d_x
  = \frac{1 + g}{2}\big(1 + z\,p_{x\uparrow}p_{x\downarrow}\big),
  \qquad z = \frac{g - 1}{g + 1}.
  \label{eq:cayley_main}
\end{equation}
For any pure Gaussian state, the generating function of mode parities with
independent site--spin generating variables $\mathbf z = \{z_{x\sigma}\}$ is zero-free
throughout the open unit polydisc~\cite{DangniamEtAl2026},
\begin{equation}
  \Xi(\mathbf z)
  = \Big\langle\Phi\Big|\prod_{x,\sigma}\big(1 + z_{x\sigma}\,p_{x\sigma}\big)\Big|\Phi\Big\rangle
  \neq 0 \qquad (|z_{x\sigma}| < 1).
  \label{eq:polydisc}
\end{equation}
Site-local Asano contraction~\cite{Asano1970,Ruelle1971,LiebSokal1981} merges
each site's $(z_{x\uparrow}, z_{x\downarrow}) \mapsto z_x$ while preserving
zero-freeness in $|z_x| < 1$. At uniform $z_x \equiv z$, the inverse Cayley map
$g = (1 + z)/(1 - z)$ sends $|z| < 1$ onto $\mathrm{Re}\,g > 0$, while the even
parity $Z(-g) = Z(g)$ excludes $\mathrm{Re}\,g < 0$, pinning every root to the
imaginary axis. Unlike thermal field-variable Lee--Yang
theorems~\cite{SuzukiFisher1971,BravyiGossetLiuWong2026,RayuduEtAl2026} or
full-counting-statistics zero bounds~\cite{AbanovIvanov2009,Klich2014},
Eq.~\eqref{eq:Zzeros} governs the projection weight $g$ for arbitrary pure
spin-$\tfrac12$ Gaussians without sign or bipartiteness hypotheses. Although
site-parity projection remains protected for every $N_f$, fixed-$n_x = 1$
projection fails at $N_f \ge 3$ where $n_x = 3$ shares odd parity with
$n_x = 1$; zeros enter $\mathrm{Re}\,g > 0$ already on three sites at $N_f = 3$
(App.~\ref{app:zeros}), leaving higher-spin and multi-orbital Gutzwiller
states~\cite{WangQiSong2026} open to finite-$g$ transitions.

\paragraph*{Defect weights and zero sum rules.}
Integrated conditional defect weights of the projected state are governed
directly by the distribution of Lee--Yang zeros near $g = 0$, the only point
where zeros can approach the positive real axis from the strictly zero-free
open right half plane $\mathrm{Re}\,g > 0$. An independent site weight $g_x$ on each site $x$
decomposes the multivariate norm into subset weights,
\begin{equation}
  \begin{gathered}
    Z(\{g_x\}) = \sum_T W_T \prod_{x\in T} g_x, \\
    W_T = \Bigl\|\prod_{x\in T} P^d_x \prod_{x\notin T} P^s_x\,|\Phi\rangle\Bigr\|^2,
  \end{gathered}
  \label{eq:Zmulti}
\end{equation}
\phantomsection\label{eq:WT}%
where $W_T$ is the probability that the defects of $|\Phi\rangle$ occupy
exactly the subset $T$, with $W_\emptyset = Z_0$ and $W_T = 0$ for odd $|T|$.
Near $g = 0$, a single pair of defects at $x \neq y$ appears in $|\psi_g\rangle$
with probability $g^2 W(x, y)/W_\emptyset + O(g^4)$, defining the conditional
\emph{pair defect weight} $W(x, y)/W_\emptyset$ ($W(x, y) \equiv W_{\{x,y\}}$).
At uniform $g_x \equiv g$, the even-variable polynomial $Q(u) \equiv Z(\sqrt{u})$
matches the normalized $2k$-defect sector sums $S_k$ ($S_0 = 1$) order by order
against elementary symmetric polynomials of the inverse squared zero distances
$a_\alpha^{-1}$:
\begin{equation}
  \begin{aligned}
    \frac{Q(u)}{Z_0}
    &= 1 + u \sum_{x < y} \frac{W(x,y)}{W_\emptyset}
       + u^2 \sum_{|T|=4} \frac{W_T}{W_\emptyset} + \cdots \\
    &= 1 + u \sum_{\alpha=1}^{M} \frac{1}{a_\alpha}
       + u^2 \sum_{\alpha < \beta} \frac{1}{a_\alpha a_\beta} + \cdots,
  \end{aligned}
  \label{eq:Zexp}
\end{equation}
\phantomsection\label{eq:Sk_def}%
yielding the exact sector and pair sum rules
\begin{align}
  S_k &\equiv \sum_{|T|=2k} \frac{W_T}{W_\emptyset}
       = \frac{1}{k!\,Z_0}\frac{d^k Q}{du^k}\Big|_{u=0} \nonumber\\
      &= \sum_{1 \le \alpha_1 < \cdots < \alpha_k \le M}
         \frac{1}{a_{\alpha_1}\cdots a_{\alpha_k}},
  \label{eq:Sk} \\
  S_1 &= \sum_{x < y} \frac{W(x,y)}{W_\emptyset}
       = \sum_{\alpha=1}^{M} \frac{1}{a_\alpha}.
  \label{eq:S1}
\end{align}
Uniform zeros therefore constrain the sector sums $S_k$ directly rather than
individual spatial weights, and slowly decaying pair defect weights
$W(x, y)/W_\emptyset$ drive superlinear growth of $S_1$.

\paragraph*{Closest zero and exact endpoint bounds.}
A uniform gap between the Lee--Yang zeros and the origin enforces uniformly
summable defect correlations at full projection (with exponential spatial decay
requiring additional locality or transfer-gap control), whereas slowly decaying
pair weights force the closest zero onto $g = 0$. Let
$a_{\min} = \min_\alpha a_\alpha$ denote the minimal squared zero distance
($a_{\min} = +\infty$ on rootless $M = 0$ states); the site-local contraction
of Eq.~\eqref{eq:polydisc} with independent weights $g_x$ then proves that
$\sqrt{a_{\min}}$ is the exact radius of the largest zero-free polydisc
$|g_x| < \sqrt{a_{\min}}$ of
$Z(\{g_x\})$~\cite{Branden2007,BorceaBrandenLiggett2009,BorceaBranden2010}
(Cor.~\ref{cor:polydisc}, App.~\ref{app:Zstatements}). Polydisc coefficient
bounds enforce
\begin{equation}
  \frac{W_T}{W_\emptyset} \le a_{\min}^{-|T|/2}, \qquad
  \sum_{y \neq x} \frac{W(x,y)}{W_\emptyset} \le \frac{1}{a_{\min}},
  \label{eq:cauchy_bounds}
\end{equation}
keeping every site's defect correlations summable whenever
$\inf_V a_{\min} > 0$. Conversely, Eq.~\eqref{eq:S1} contains at most $V/2$
terms, yielding
\begin{equation}
  a_{\min} \le \frac{V}{2S_1},
  \label{eq:amin_upper}
\end{equation}
which proves $a_{\min} \to 0$ whenever $S_1$ grows superlinearly with $V$: in
$d$ dimensions ($L \sim V^{1/d}$), pair defect weights decaying as
$r^{-\eta_d}$ with $\eta_d < d$ already force
$a_{\min} \lesssim L^{-(d - \eta_d)}$. The full sum over all $M$ roots in $S_1$
nevertheless allows $O(V)$ ultraviolet roots to dilute Eq.~\eqref{eq:amin_upper}
whenever $\eta_d > d$ (leaving marginal $\log L$ growth at $\eta_d = d$ absent
logarithmic suppression); higher connected defect cumulant ratios filter out
these ultraviolet roots and converge monotonically from above onto $a_{\min}$
(Prop.~\ref{prop:cumulants}, App.~\ref{app:zeros}).

\paragraph*{Finite-size zero scaling across defect regimes.}
In the scaling limit, the collapse rate of $a_{\min}$ cleanly separates gapped,
critical, and ordered-defect endpoints in one and two dimensions. Under
effective finite-size scaling in $d \in \{1, 2\}$ dimensions, a critical
endpoint with pair-weight decay $W(x, y)/W_\emptyset \propto r^{-\eta_d}$
($0 < \eta_d < 2d$) carries a local defect-insertion operator conjugate to
$g_x$ of scaling dimension $\eta_d/2$, giving the closest zero pair
$g_{\min} = \pm i\sqrt{a_{\min}}$ the scaling
$|g_{\min}| \propto L^{-(d - \eta_d/2)}$, whereas an ordered-defect endpoint
($\eta_d = 0$) gives $|g_{\min}| \propto V^{-1} = L^{-d}$; in both cases
$a_{\min} = |g_{\min}|^2$ obeys
\begin{equation}
  a_{\min} \propto L^{-(2d - \eta_d)}.
  \label{eq:amin_scaling}
\end{equation}
Exact analytical solutions and finite-$V$ ($V \le 24$) root checks
(Apps.~\ref{app:zeros} and~\ref{app:reczeros}) confirm all three regimes:
gapped dimerized (compact degree-one) chains retain a uniform gap $\inf_V a_{\min} > 0$, the
half-filled one-dimensional Fermi sea ($\eta_d = d = 1$) collapses as
$a_{\min} = 1/(V - 1)$~\cite{MetznerVollhardt1987,GebhardVollhardt1987,StephanPollmann2017}
(sharper than the $1/\log V$ pair bound of Eq.~\eqref{eq:amin_upper}), and the
honeycomb Majorana parent of Kitaev's $\mathbb Z_2$ spin liquid ($\eta_d = 0$,
Sec.~\ref{sec:paired}) collapses as
$a_{\min} = \tan^2[\pi/(2V)] \propto V^{-2} = L^{-4}$~\cite{Kitaev2006,BurnellNayak2011}.
The exponent of $a_{\min}(L)$ thus diagnoses even weakly critical defect
endpoints ($d < \eta_d < 2d$) invisible to $S_1/V$---under finite-size scaling
without smaller outlier zeros, analogous to Lee--Yang scaling in quantum
critical spin models~\cite{DEmidio2023,GuoEtAl2026}.

\paragraph*{Chern pinching and four-class topological bounds.}
Nontrivial two-dimensional band topology obstructs symmetry-compatible
localized Wannier frames (time-reversal-compatible frames in class~$\mathrm{AII}$
and all exponentially localized frames in Chern classes), and these
obstructions motivate the trace and Stieltjes bounds below. For spin-conserving
two-dimensional Chern parents ($c_\uparrow \neq 0$ or $c_\downarrow \neq 0$),
Thm.~\ref{thm:chern} (App.~\ref{app:zeros}) proves unconditionally that
$S_1/V \ge c\log\log L - C$ and $a_{\min} = O(1/\log\log L) \to 0$. Across all
four projectable ($Z_0 > 0$) gapped, finite-range periodic two-dimensional
topological classes---class~$\mathrm{A}$ ($C_{\rm tot} \neq 0$),
class~$\mathrm{AII}$ ($\nu_{\rm KM} = 1$), class~$\mathrm{D}$
($C_{\rm BdG} \neq 0$), and class~$\mathrm{DIII}$ ($\nu_{\rm DIII} = 1$)---our
quaternionic trace-to-$S_1$ bounds, finite-$g$ $2^V$ site-sum identity, and
vague-convergence theorem (Thm.~\ref{thm:four_class_pinching},
App.~\ref{app:zeros}) show that whenever the finite-$g$ defect-weighted ensemble
obeys the logarithmic Stieltjes bound (motivated by band-topological
localization obstructions)
\begin{equation}
  \begin{gathered}
    \frac{S_1}{V} \ge c\log L - C, \\
    \frac{1}{V}\sum_{\alpha=1}^{M}\frac{1}{a_\alpha + g^2}
    \ge c\log\!\big(\min\{L, g^{-1}\}\big) - C,
  \end{gathered}
  \label{eq:bulk_stieltjes_pinch}
\end{equation}
for band-dependent constants $c, C > 0$, then $a_{\min} = O(1/\log L) \to 0$
and bulk zero accumulation follows in the thermodynamic limit: letting $\mu$
denote any vague limiting measure of $V^{-1}\sum_\alpha \delta_{a_\alpha}$,
passing to $L \to \infty$ at fixed $g > 0$ forces
$\int_0^\infty (a + g^2)^{-1}\,d\mu(a) \ge c\log g^{-1} - C \to \infty$ as
$g \downarrow 0$, placing $0 \in \mathrm{supp}\,\mu$ with positive limiting zero
weight in every neighborhood of $g = 0$ rather than an isolated $o(V)$ outlier
root.

\subsection{Spin stability at \texorpdfstring{$g > 0$}{g > 0} and one-way charge control at \texorpdfstring{$g = 0$}{g = 0}}
\label{sec:spinend}

\paragraph*{No transverse magnetic order before full projection.}
Connected transverse magnetic order cannot develop at any finite $g > 0$ on
spin-factorized or definite-$S^z_{\rm tot}$ BCS parents. Let $\mathbf S_x = \tfrac12\boldsymbol\sigma_x$
denote the site spin-$\tfrac12$ operators (Pauli vector $\boldsymbol\sigma_x$,
raising and lowering operators $S^\pm_x = \sigma^\pm_x$), set
$|\psi_0\rangle \equiv |\Psi\rangle$, and define the spin structure factor
along the projection path (lattice positions $\mathbf r_x$) by
\begin{equation}
  S(\mathbf q; g) = \frac{1}{V}\sum_{x,y=1}^{V}
  e^{i\mathbf q\cdot(\mathbf r_x - \mathbf r_y)}\,
  \langle\mathbf S_x\cdot\mathbf S_y\rangle_{\psi_g}.
  \label{eq:Sqg}
\end{equation}
Consider first any spin-factorized parent
$|\Phi\rangle = |\Phi_\uparrow\rangle \otimes |\Phi_\downarrow\rangle$
(Gaussian or interacting) or any definite-$S^z_{\rm tot}$ paired BCS Gaussian
state. Hirsch's discrete Hubbard--Stratonovich decoupling of
$g^K$~\cite{Hirsch1983} preserves $\uparrow \otimes \downarrow$
factorization on each auxiliary-field configuration for spin-factorized inputs,
where the Schur product theorem bounds the transverse spin matrix
$R_{xy}(g) = \langle S^+_x S^-_y\rangle_{\psi_g}$ by
$0 \le R(g) \le (2g^{-2} - 1)\,\openone_V$; for definite-$S^z_{\rm tot}$
Gaussian (Slater or BCS) states, an exterior-square Nambu contraction yields
the sharper ceiling (App.~\ref{app:zeros}, Thm.~\ref{thm:noorder}):
\begin{equation}
  0 \le R(g) \le \max\!\Bigl(1,\, g^{-2} - \frac{1}{2}\Bigr)\openone_V, \qquad
  S(\mathbf q; g) \le \frac{3}{2 g^2} - \frac{3}{4},
  \label{eq:noorder}
\end{equation}
for all $0 < g \le 1$, where the second inequality applies unconditionally to
every $S^z_{\rm tot}$-commuting Gaussian spin singlet (with sharper low-defect
prefactors and exact $4 \times 4$ checks in Apps.~\ref{app:zeros}
and~\ref{app:reczeros}). Equation~\eqref{eq:noorder} directly rules out the
finite-$g$ magnetic ordering thresholds predicted by quadratic auxiliary-field,
weak-pinning, and replica truncations~\cite{Sarma2026,SarmaDephased2026}
(complementing the Weingarten-type R\'enyi-$2$ inequality of
Ref.~\cite{SarmaXu2026} across arbitrary dephasing strengths). Transverse
magnetic order---and, for singlets, order along every spin axis---is therefore
confined strictly to $g = 0$, where the limits $V \to \infty$ and $g \to 0$
fail to commute on ordered endpoints.

\paragraph*{Universal $k$-site no-order at $g > 0$.}
Finite-$g$ stability extends beyond two-spin magnetism and spin-factorized
states to \emph{every} connected bounded-overlap local $k$-site Pauli-string
spin order parameter---including valence-bond-solid dimers, scalar spin
chirality $\Omega_\triangle$, and nematic order---across arbitrary pure and
thermal spin-$\tfrac12$ Gaussian parents (Slater, BCS, and spin-mixing BdG). Site-dependent spin sources $\prod_x e^{h_x \mathbf a_x\cdot\boldsymbol\sigma_x}$
inserted into the site-parity contraction of Eq.~\eqref{eq:polydisc} yield a
zero-free multistrip in $h_x$ (Thm.~\ref{thm:multistrip_ksite},
App.~\ref{app:zeros}), enforcing both the optimal $O(1/g)$ uniform magnetic
susceptibility ceiling
$\chi_{\rm spin}(g) = \sup_{\|\mathbf a_x\|=1} V^{-1}\sum_{x,y} \langle(\mathbf a_x\cdot\mathbf S_x);(\mathbf a_y\cdot\mathbf S_y)\rangle_{\psi_g} \le \pi/(8\arcsin g)$
(writing connected correlators as $\langle A; B\rangle_{\psi_g} \equiv \langle AB\rangle_{\psi_g} - \langle A\rangle_{\psi_g}\langle B\rangle_{\psi_g}$)
and the universal $k$-site bounded-overlap no-order theorem: for any
bounded-overlap family $\mathcal F$ of local $k$-site Pauli-string spin
operators $\|O_A\|, \|O_B\| \le 1$,
\begin{equation}
  \sum_{B\in\mathcal F}\big|\langle O_A; O_B\rangle_{\psi_g}\big|
  \le \frac{C_k}{g^{2k}} \qquad (0 < g \le 1),
  \label{eq:ksite_noorder}
\end{equation}
where $C_k$ depends on $k$ and the family overlap multiplicity but not on $V$
or the parent state (with reduced-polydisc sharpenings and critical-exponent
bounds in App.~\ref{app:zeros}).

\paragraph*{Uniform spectral gap and collapse of topological entanglement.}
Finite-$g$ defect suppression also prevents bulk quantum phase transitions and
intrinsic topological order on exponentially local pure Gaussian parents, and
destroys topological entanglement entropy immediately away from $g = 0$ in our
exactly solvable $\mathbb Z_2$ spin-liquid benchmark. Local conjugation of each
quasiparticle annihilator $\tilde c_k$ of Eq.~\eqref{eq:PhiVac} by
$T = g^{K/2}$ transforms site operators via
$T c_{x\sigma} T^{-1} = g^{(1 - 2n_{x\bar\sigma})/2} c_{x\sigma}$ and defines
the canonical frustration-free parent Hamiltonian
$G_g = g^{-1}\sum_{k=1}^{2V} (T\tilde c_k T^{-1})^\dagger (T\tilde c_k T^{-1})$
annihilating $|\psi_g\rangle$. Complete-CAR Gaussian-mixture and
erasure-channel bounds prove an explicit, volume- and input-independent
spectral gap $\mathrm{gap}(G_g) \ge \gamma(g) > 0$ for every $g \in (0, 1]$
(Thm.~\ref{thm:multistrip_ksite}, App.~\ref{app:zeros}); whenever the parent
one-body projector is exponentially localized, the bounded normalization
$\widehat H_g = g^2 G_g$ furnishes a smooth, two-site exponentially local,
uniformly gapped parent path on every compact $[\epsilon, 1] \subset (0, 1]$,
excluding bulk quantum phase transitions and intrinsic topological order via
quasi-adiabatic continuation from $|\Phi\rangle$ at $g = 1$. Concretely, in
every gapped phase of Kitaev's honeycomb Majorana model (Sec.~\ref{sec:paired}),
the exact finite-$g$ reduced density matrix $\rho_A(g)$ drives every
R\'enyi-$n$ topological entanglement entropy to
$\gamma_n(g) \to 0$ in the thermodynamic limit ($V \to \infty$ with
macroscopic subregions) at any fixed $g > 0$, jumping discontinuously to
$\ln 2$ strictly at $g = 0$. Although the two-replica purity of $|\psi_g\rangle$
involves four fermion flavors per site ($N_f = 4$) and therefore escapes
single-copy imaginary-axis confinement---acquiring explicit right-half-plane
zeros on a half cut---those purity zeros still avoid every fixed $g > 0$ and
approach the real axis strictly as $g \to 0$ (Sec.~\ref{sec:paired} and
App.~\ref{app:paired}).

\paragraph*{Charge defects cap connected spin order at $g = 0$.}
At full projection ($g = 0$), connected two-spin correlations across
\emph{every} pure spin-$\tfrac12$ Gaussian state---including arbitrary pairing
and spin mixing---cannot exceed one-quarter of the corresponding conditional
pair defect weight. For any two unit vectors $\mathbf a, \mathbf b$ and
distinct sites $x \neq y$, real stability of two-site occupation polynomials
and local $\mathrm{SU}(2)$ invariance prove (App.~\ref{app:zeros})
\begin{equation}
  \big|\langle(\mathbf a\cdot\mathbf S_x);(\mathbf b\cdot\mathbf S_y)\rangle_{\Psi}\big|
  \le \frac{W(x,y)}{4 W_\emptyset} \qquad (x \neq y).
  \label{eq:covmain}
\end{equation}
For the magnetization $M_{\mathbf f} = \sum_x \mathbf f_x\cdot\boldsymbol\sigma_x$
along arbitrary site-dependent unit vectors $\mathbf f_x$, combining
Eq.~\eqref{eq:covmain} with Eqs.~\eqref{eq:cauchy_bounds}
and~\eqref{eq:amin_upper} yields
\begin{equation}
  S(\mathbf q; 0) \le \frac{3}{4} + \frac{3}{4 a_{\min}}, \qquad
  \mathrm{Var}_\Psi(M_{\mathbf f}) \le V + 2S_1,
  \label{eq:spin_pinch}
\end{equation}
where the first bound applies to spin singlets and the second to all pure
Gaussian states. A uniform zero gap ($\inf_V a_{\min} > 0$) therefore excludes
diverging connected spin correlations, whereas long-range connected magnetic
order with magnetization density $m_0 > 0$
($\mathrm{Var}_\Psi(M_{\mathbf f}) \ge m_0^2 V^2$) forces
$a_{\min} \le 1/(m_0^2 V - 1)$ for $m_0^2 V > 1$, collapsing the closest
Lee--Yang zero at least as fast as $|g_{\min}| = O(V^{-1/2})$.

\paragraph*{One-way charge control and missing spin coherence.}
Control of projected spins by charge defects is strictly one-way: pinching
defect zeros permit magnetic criticality or order without forcing it. At
$g = 0$, the projected half-filled one-dimensional Fermi sea has
$a_{\min} = 1/(V - 1) \to 0$ yet develops no magnetic order, its spin
correlations decaying as $1/r$~\cite{GebhardVollhardt1988}. Even more starkly,
a staggered sublattice chain with down spins localized on one sublattice has
$a_{\min} = O(L^{-2}) \to 0$ (App.~\ref{app:zeros}) yet projects to a classical product state whose
in-plane spin correlations vanish identically for $x \neq y$. Defect norms
depend solely on site occupations and are blind to relative spin phases;
determining which projected states actually inherit magnetic or topological
order therefore requires lifting the $g = 0$ constraint into the unified
defect-gas field theory constructed in Sec.~\ref{sec:chi}.

\section{Unified \texorpdfstring{$\mathrm{SU}(2)_{\rm defect}^V$}{SU(2)defect V} defect-gas field theory at \texorpdfstring{$g = 0$}{g = 0}}
\label{sec:chi}

Finite-fugacity defect analyticity, connected bounded-overlap $k$-site
Pauli-string no-order, and positive-$g$ canonical gaps (for exponentially local
pure parents) confine defect free-energy and connected Pauli-string
spin-ordering singularities strictly to full projection ($g = 0$). To resolve the emergent spin
phase at $g = 0$, we need an endpoint field theory that tracks both
charge-gauge fluctuations and projected spin coherence across all four
spin-$\tfrac12$ Gaussian parent classes. This section builds that framework
from a single local $\mathrm{SU}(2)_{\rm defect}^V$ gauge integral, maps out
its Pfaffian endpoints, projection redundancies, and conjugate-twin ambiguities,
and establishes the exact ceilings and coherence-loss mechanisms connecting
parent charge defects to projected spin correlations.

\subsection{Charge-\texorpdfstring{$\mathrm{SU}(2)$}{SU(2)} integral, stiffness kernel, and gauge branches}
\label{sec:Fdef}

\paragraph*{Local charge doublet and exact $\mathrm{SU}(2)_{\rm defect}^V$ integral.}
Spin-$\tfrac12$ free-fermion parents fall into four pure Gaussian classes of
increasing symmetry breaking: spin-conserving Slater determinants (preserving
$N_\uparrow$ and $N_\downarrow$), definite-$S^z_{\rm tot}$ paired BCS states
(breaking total charge while conserving $S^z_{\rm tot}$), spin-mixing Slater
determinants (conserving total charge $N_{\rm el}$ while mixing $\uparrow$ and
$\downarrow$), and general Majorana Bogoliubov--de Gennes (BdG) states
(breaking both charge and spin conservation). At every site $x$ of the lattice
$\Lambda$ ($|\Lambda| = V$), the four-dimensional local Fock space
$\mathcal H_x = \mathcal H_x^{\rm odd} \oplus \mathcal H_x^{\rm even}$ carries
an exact
$\mathrm{SO}(4)_x \cong (\mathrm{SU}(2)_{\rm spin}\times\mathrm{SU}(2)_{\rm defect})/\mathbb{Z}_2$
symmetry generated by physical spin $\mathbf S_x$ and the commuting
charge-pseudospin vector
$\boldsymbol\tau_x = (\tau^+_x + \tau^-_x,\, -i(\tau^+_x - \tau^-_x),\, \tau^z_x)$
acting on Shiba modes $(c_x, d_x) = (c_{x\uparrow}, c^\dagger_{x\downarrow})$~\cite{Shiba1972}:
\begin{equation}
  \begin{gathered}
    c_x = c_{x\uparrow}, \qquad d_x = c^\dagger_{x\downarrow}, \\
    \tau^z_x = n_x - 1, \qquad
    \tau^+_x = c^\dagger_x d_x = c^\dagger_{x\uparrow} c^\dagger_{x\downarrow}.
  \end{gathered}
  \label{eq:shiba}
\end{equation}
The singly occupied subspace $\mathcal H_x^{\rm odd}$ transforms as an
$\mathrm{SU}(2)_{\rm defect}$ singlet (spin $0$), whereas the holon--doublon
defect subspace $\mathcal H_x^{\rm even}$ transforms as a doublet (spin
$\tfrac12$, character $\chi_{1/2}(U_x) = \mathrm{Tr}\,U_x$, dimension
$d_{1/2} = 2$). By Peter--Weyl orthogonality over normalized Haar measures
$dU_x$ on $\mathrm{SU}(2)$, where
$\int_{\mathrm{SU}(2)} dU\,\chi_{1/2}(U)\,D^{(1/2)}(U) = \tfrac12\openone_2$,
the local filter satisfies
$P^s_x + g P^d_x = \int_{\mathrm{SU}(2)} dU_x\,[1 + 2g\,\chi_{1/2}(U_x)]\,\hat R(U_x)$.
The product over all sites $x \in \Lambda$ lifts partial projection of every pure
spin-$\tfrac12$ Gaussian state $|\Phi\rangle$ into a single exact lattice gauge
integral (Thm.~\ref{thm:peter_weyl_igg}, App.~\ref{app:functional}):
\begin{equation}
  \begin{split}
    Z(g) &= \int_{\mathrm{SU}(2)^V}\!\prod_{x=1}^{V} dU_x\,
      \big[1 + 2g\,\chi_{1/2}(U_x)\big] \\
    &\qquad \times \big\langle\Phi\big|\prod_{x=1}^{V} \hat R(U_x)\big|\Phi\big\rangle,
  \end{split}
  \label{eq:peter_weyl_master}
\end{equation}
where $\hat R(U_x) = \exp(i\boldsymbol\alpha_x\cdot\boldsymbol\tau_x/2)$ is a
Gaussian Bogoliubov rotation on the four Majorana modes at site $x$.

\paragraph*{Stiffness kernel, continuous gauge algebra, and Shiba duality.}
Small-angle fluctuations about $U_x = \openone$ in
Eq.~\eqref{eq:peter_weyl_master} directly diagnose which continuous parton
gauge symmetries survive in the parent state. At quadratic order around
$U_x = \openone$, the real part of the effective action
$S_{\rm eff}[U] = -\log\langle\Phi|\prod_x \hat R(U_x)|\Phi\rangle$ is governed
by the real symmetric $3V \times 3V$ connected charge-pseudospin covariance kernel
$(\mathcal C_{\tau\tau})_{xa,yb} = \tfrac12\langle\{\tau^a_x, \tau^b_y\}\rangle_\Phi - \langle\tau^a_x\rangle_\Phi\langle\tau^b_y\rangle_\Phi \succeq 0$.
A Hermitian generator $T[\mathbf a] = \sum_{x=1}^V \mathbf a_x \cdot \boldsymbol\tau_x$
lies in $\ker\mathcal C_{\tau\tau}$ if and only if
$\mathrm{Var}_\Phi(T[\mathbf a]) = 0$, meaning
$e^{it T[\mathbf a]}|\Phi\rangle = e^{i\theta(t)}|\Phi\rangle$ for all
$t \in \mathbb R$ (App.~\ref{app:functional}). This nullspace equals the
continuous Lie algebra of the projective state stabilizer of $|\Phi\rangle$---equivalently
the invariant gauge group (IGG) algebra of the spectrally flattened parent
$H_{\rm flat} = \openone - 2P$, which coincides with Wen's link-level mean-field
IGG~\cite{Wen2002} on connected uniform or staggered ans\"atze whenever
$H_{\rm MF}$ and $H_{\rm flat}$ share the same continuous stabilizer:
\begin{equation}
  \ker\mathcal C_{\tau\tau} = \mathrm{Lie}\big(G_{\rm IGG}(H_{\rm flat})\big)
  \in \big\{\mathfrak{su}(2),\;\mathfrak{u}(1),\;0\big\},
  \label{eq:ker_igg}
\end{equation}
on each connected parent component (with decoupled clusters yielding
componentwise direct sums), whereas discrete $\mathbb Z_2$ center symmetries
are invisible to quadratic
expansion and appear instead through the non-perturbative saddle manifold of
the compact phase action below. Beyond quadratic fluctuations around the
identity, Eq.~\eqref{eq:peter_weyl_master} also obeys exact global Shiba
duality~\cite{Shiba1972,GebhardVollhardt1988,vanDongenGebhardVollhardt1989}:
the unitary down-spin particle--hole operator
$\mathcal S = \prod_x (c_{x\downarrow} + c^\dagger_{x\downarrow})$ exchanges
singly occupied sites with charge defects on every site, enforcing
\begin{equation}
  \begin{gathered}
    \mathcal S = \prod_{x=1}^{V} \big(c_{x\downarrow} + c^\dagger_{x\downarrow}\big), \\
    Z_\Phi(g) = g^V Z_{\mathcal S\Phi}(1/g), \qquad
    W_T(\mathcal S\Phi) = W_{\Lambda\setminus T}(\Phi).
  \end{gathered}
  \label{eq:shiba_duality_main}
\end{equation}

\paragraph*{Compact phase field and the three gauge-manifold branches.}
The charge pseudospin $\tau^z_x = n_x - 1$ equals $0$ on singly occupied sites
and $\pm 1$ on defects, so the local filter also admits a direct flat-$U(1)$
Fourier integral,
$P^s_x + g P^d_x = \int_0^{2\pi}\frac{d\theta_x}{2\pi}\,(1 + 2g\cos\theta_x)\,e^{i\theta_x(n_x - 1)}$.
This identity gives the compact $2\pi$-periodic lattice phase-field
representation of partial projection and charge
dephasing~\cite{Sarma2026,SarmaDephased2026} for every pure spin-$\tfrac12$
Gaussian state:
\begin{align}
  Z(g) &= \int\!\mathcal D\theta\,\prod_{x=1}^{V}\big(1 + 2g\cos\theta_x\big)\,w(\theta),
  \label{eq:Zfield} \\
  w(\theta) &= \Big\langle\Phi\Big|e^{i\sum_x \theta_x(n_x - 1)}\Big|\Phi\Big\rangle,
  \label{eq:wdef}
\end{align}
with normalized flat measure $\mathcal D\theta = \prod_x d\theta_x/(2\pi)$. For
any pair of distinct sites $x \neq y$, the conditional pair defect weight takes
the lattice vertex form
\begin{equation}
  \begin{aligned}
    \langle A \rangle_w &= \frac{1}{Z_0}\int\!\mathcal D\theta\,A(\theta)\,w(\theta), \\
    \frac{W(x,y)}{W_\emptyset}
    &= \big\langle 4\cos\theta_x\cos\theta_y \big\rangle_w \\
    &= \big\langle e^{i(\theta_y - \theta_x)} + e^{i(\theta_x - \theta_y)} \big\rangle_w
       \qquad (N_{\rm el} = V),
  \end{aligned}
  \label{eq:vertex}
\end{equation}
where the third line uses exact half-filling $N_{\rm el} = V$ to drop
doublon--doublon and holon--holon channels. The low-energy saddle structure of
Eqs.~\eqref{eq:peter_weyl_master}--\eqref{eq:wdef}, combined with the spin
symmetry of $|\Phi\rangle$, organizes spin-$\tfrac12$ Gaussian parents into
three diagnostic field-theory branches analyzed in Sec.~\ref{sec:vortices}:
(i)~\emph{compact-$U(1)$ vortices} for spin-conserving Slater states (and
charge-$\mathrm{SU}(2)$-equivalent continuously stabilized paired states, where
each connected component carries $\mathrm{Lie}(G_{\rm IGG}(H_{\rm flat})) = \mathfrak{u}(1)$
or $\mathfrak{su}(2)$, global phase shifts $\theta_x \mapsto \theta_x + \alpha$
remain exact symmetries of $w(\theta)$ in the Slater frame, and projected
transverse spins probe equatorial phase angles);
(ii)~\emph{Higgsed $\mathbb Z_2$ Ising-center domain walls} for definite-$S^z_{\rm tot}$
paired BCS states with trivial continuous stabilizer ($\ker\mathcal C_{\tau\tau} = 0$,
where generic non-bipartite pairing breaks global shifts down to discrete
$\pi$-flips $\theta_x \in \{0, \pi\}$, alongside bipartite-chiral and
symmetry-locked paired families); and
(iii)~\emph{spin-mixing $(S^2)^V$ and Majorana-BdG manifolds} once $S^z_{\rm tot}$
is broken, where spin orientation explores full Bloch spheres $(S^2)^V$ with
trivial fundamental group $\pi_1(S^2) = 0$.

\subsection{Universal Pfaffian endpoints, projection redundancy, and conjugate twins}
\label{sec:stops}
\phantomsection\label{sec:twins}%

\paragraph*{Universal Majorana and Nambu Pfaffian endpoints.}
To probe transverse
spin order uniformly on the Bloch equator, introduce the equatorial product
coherent state
$|\Omega_\lambda\rangle = \bigotimes_{x=1}^V (|\!\downarrow_x\rangle + e^{-i\lambda_x}|\!\uparrow_x\rangle)/\sqrt{2}$~\cite{Husimi1940,Lieb1973,ArovasAuerbachHaldane1988,RaykinAuerbach1993}
and define the unnormalized spin Husimi weight
$Q(\lambda) \equiv 2^V Z_0\,|\langle\Omega_\lambda|\Psi\rangle|^2 = 2^V|\langle\Omega_\lambda|P_G|\Phi\rangle|^2 \ge 0$.
Both $w(\theta)$ and $Q(\lambda)$ admit closed Majorana Pfaffian expressions in
the Gaussian Majorana covariance matrix $\Gamma$ across all four classes~\cite{Bravyi2005}---reducing
at definite $S^z_{\rm tot}$ to determinants and Nambu Pfaffians via the
Pfaffian minor summation formula~\cite{IshikawaWakayama1995}---allowing
polynomial-time pointwise evaluation (App.~\ref{app:paired}).

\paragraph*{Slater reduction, magnetic partition function, and spin vertex.}
On spin-factorized Slater determinants
$|\Phi\rangle = |\Phi_\uparrow\rangle \otimes |\Phi_\downarrow\rangle$ with
occupied orbital isometries $U_\sigma$ and down-hole isometry $U_h$ satisfying
$U_h U_h^\dagger = \openone - U_\downarrow U_\downarrow^\dagger$,
these Pfaffian endpoints simplify further. The charge weight factors
into Levitov's product of single-spin
determinants~\cite{LevitovLeeLesovik1996,Klich2003}, and at half-filling
($N_\uparrow + N_\downarrow = V$) the spin Husimi weight reduces to the squared
determinant of the square alignment matrix $G(\lambda)$:
\begin{align}
  w(\theta) &= e^{-i\sum_x \theta_x}\,
    \det\!\big(U_\uparrow^\dagger e^{i\Theta} U_\uparrow\big)\,
    \det\!\big(U_\downarrow^\dagger e^{i\Theta} U_\downarrow\big),
  \label{eq:wslater} \\
  Q(\lambda) &= |\det G(\lambda)|^2
  = 2^V Z_0\,|\langle\Omega_\lambda|\Psi\rangle|^2,
  \label{eq:Qhusimi}
\end{align}
with $\Theta = \mathrm{diag}(\theta_1, \dots, \theta_V)$,
$G(\lambda) = U_h^\dagger e^{i\mathcal D_\lambda} U_\uparrow$, and
$\mathcal D_\lambda = \mathrm{diag}(\lambda_1, \dots, \lambda_V)$. Across all four
Gaussian classes, weighting $|\Psi\rangle$ by a real magnetic field $h$ along
any in-plane pattern $\mathbf n_x = (\cos\varphi_x, \sin\varphi_x, 0)$ with
staggered magnetization $M_\varphi = \sum_x \mathbf n_x\cdot\boldsymbol\sigma_x$
defines the magnetic partition function $Z_s(g)$ (with magnetic fugacity
$g = \tanh h$) and the transverse spin vertex correlator for distinct sites
$x \neq y$:
\begin{align}
  Z_s(g)
  &\equiv Z_0\,\frac{\langle e^{h M_\varphi}\rangle_\Psi}{\cosh^V h} \nonumber\\
  &= Z_0\,\Big\langle\Psi\Big|\prod_{x=1}^{V}\big(1 + g\,\mathbf n_x\cdot\boldsymbol\sigma_x\big)\Big|\Psi\Big\rangle,
  \label{eq:Zsmain} \\
  \langle S^+_x S^-_y\rangle_\Psi
  &= \frac{1}{Z_0}\int\!\mathcal D\lambda\,e^{i(\lambda_x - \lambda_y)}\,Q(\lambda) \nonumber\\
  &\equiv \big\langle e^{i(\lambda_x - \lambda_y)} \big\rangle_Q
  \qquad (x \neq y).
  \label{eq:spin_vertex}
\end{align}
Crucially, $Z_s(g)$ retains the exact integral structure of
Eq.~\eqref{eq:Zfield} with the signed charge weight $w(\theta)$ replaced by the
nonnegative Husimi weight $Q(\varphi - \theta) \ge 0$ (App.~\ref{app:functional}).

\paragraph*{Enlarged $\mathrm{SL}(2, \mathbb C)^V$ projection redundancy.}
Many distinct Gaussian parents project to the exact same physical spin state
$|\Psi\rangle$, because Gutzwiller projection retains only $\mathcal H_x^{\rm odd}$
while annihilating $\mathcal H_x^{\rm even}$. Any site-local Gaussian
transformation $\exp(\sum_x \boldsymbol\mu_x\cdot\boldsymbol\tau_x)$ with
$\boldsymbol\mu_x \in \mathbb C^3$ acts as an $\mathrm{SL}(2, \mathbb C)$ map on
$\mathcal H_x^{\rm even}$ while acting as the identity on $\mathcal H_x^{\rm odd}$;
it therefore keeps $|\Phi\rangle$ Gaussian and leaves $|\Psi\rangle$ unchanged,
even as it reshapes holon and doublon amplitudes and alters the defect weights
$W_T$ (App.~\ref{app:paired}). On generic definite-$S^z_{\rm tot}$ Nambu subspaces (extending Pfaffian
variational wave functions~\cite{TaharaImada2008}), the projective spin ray
$[\Psi]$ determines the parent modulo this $\mathrm{SL}(2, \mathbb C)^V$ orbit
(up to exceptional low-rank discrete twins; App.~\ref{app:sm_paired}). On
spin-conserving Slater states, particle-number conservation restricts
$\mathrm{SL}(2, \mathbb C)^V$ to diagonal charge tilts
$e^{\sum_x \mu_x(n_x - 1)} \in (\mathbb C^\times)^V/\mathbb C^\times$ with site
scale factors $E_x = e^{\mu_x}$ (App.~\ref{app:classification}). Whenever the
cluster tilt ratio
$\kappa_{\rm tilt} = \max_r(\max_{x\in\mathcal C_r}|E_x|/\min_{x\in\mathcal C_r}|E_x|)$
over connected hopping components $\mathcal C_r$ stays uniformly bounded in $V$,
all normalized pair defect weights $W(x, y)/W_\emptyset$, $S_1$, and endpoint
scaling classes remain equivalent up to powers of $\kappa_{\rm tilt}$; unbounded tilts ($\kappa_{\rm tilt} \to \infty$)
or non-unitary real $\mathrm{SL}(2, \mathbb R)^V$ holon--doublon dressings can
deform $W_T$ without changing $|\Psi\rangle$.

\paragraph*{Defect-weight equivalence and antiunitary conjugate twins.}
A converse ambiguity limits what charge-defect statistics alone can see:
parents with identical defect distributions can still project to distinct spin
phases. Across all four Gaussian classes, two pure parents $|\Phi\rangle$ and
$|\Phi'\rangle$ share the exact same set of defect weights
$\{W_T\}_{T\subseteq\Lambda}$ (and hence the same $Z(g)$ and Lee--Yang zeros)
if and only if their Majorana covariance Pfaffians agree on every subset
$R \subseteq \Lambda$, $\mathrm{Pf}\,\Gamma[R] = \mathrm{Pf}\,\Gamma'[R]$
(Thm.~\ref{thm:peter_weyl_igg}, App.~\ref{app:functional}). Site-local unitary
rotations $V_x \in \mathrm{SO}(4)_x$ preserve $D_x$ and therefore guarantee
identical $\{W_T\}$, yet they only rotate $|\Psi\rangle$ by site-local spin
unitaries. Genuine phase ambiguity arises instead from \emph{antiunitary}
conjugation: on spin-conserving Slater states $(P_\uparrow, P_\downarrow)$,
complex-conjugating the down-spin projector creates the \emph{conjugate twin}
$(P_\uparrow, \overline{P_\downarrow})$, which need not belong to the same
site-local $\mathrm{SO}(4)$ orbit and flips the down-spin Chern number
$c_\downarrow \mapsto -c_\downarrow$. Every principal minor
$\det P_\downarrow[X]$ is real, so both twins share identical $w(\theta)$,
$Z(g)$, $a_\alpha$, $\{W_T\}$, $Z_0$, and longitudinal $S^z$ correlations.
Nevertheless, the projected spin amplitudes change from
$\Psi_X = a_X\overline{b_X}/\sqrt{Z_0}$ to $a_X b_X/\sqrt{Z_0}$
($a_X = \det U_\uparrow[X]$, $b_X = \det U_h[X]$), altering transverse spin
correlators
$\langle S^+_x S^-_y\rangle_\Psi = \sum_B \overline{\Psi_{B\cup\{x\}}}\Psi_{B\cup\{y\}}$
purely through relative phases (principal-minor
rigidity~\cite{Loewy1986,ChatterjeeGhoshGurjarRaj2025} shows that occupation
statistics fix an irreducible band projector only up to diagonal phases,
rank-one cuts, and global conjugation; Apps.~\ref{app:classification}
and~\ref{app:sm_classification}). Single-variable Lee--Yang zeros of $Z(g)$ are
therefore insufficient on their own to classify projected spin phases; resolving
spin order requires source- or twist-coupled two-variable probes such as
$F(g, \chi)$ below or boundary flux twists in Secs.~\ref{sec:vortices}
and~\ref{sec:wen_psg}.

\subsection{From Slater domination to the universal entanglement ceiling}
\label{sec:concurrence_orbits}
\phantomsection\label{sec:flat}%

\paragraph*{Gaussian $\chi$-path unifying charge and spin on Slaters.}
On half-filled spin-factorized Slater states ($N_\uparrow = N_\downarrow = V/2$),
where $\uparrow$ and $\downarrow$ fermions are unentangled, charge defects and
projected transverse spins sit at opposite ends of a single one-body Gaussian
rotation. Complex conjugation of the down-spin orbitals defines a Gaussian
partner state $|\tilde\Phi\rangle$ with block-diagonal orbital matrix
$\mathcal W = U_\uparrow \oplus U_h$ in the Shiba basis Eq.~\eqref{eq:shiba}.
Under the site-local pseudospin rotation
\begin{equation}
  \mathcal U(\theta, \chi) =
  \begin{pmatrix}
    e^{i\Theta}\cos\chi & i e^{i\Theta} D_\varphi^\dagger \sin\chi \\
    i e^{-i\Theta} D_\varphi \sin\chi & e^{-i\Theta}\cos\chi
  \end{pmatrix},
  \label{eq:Ublock}
\end{equation}
with $\chi \in [0, \pi/2]$ and $D_\varphi = \mathrm{diag}(e^{i\varphi_1}, \dots, e^{i\varphi_V})$,
the signed charge weight $w(\theta)$ ($\chi = 0$) and the nonnegative spin
Husimi weight $Q(\varphi - \theta)$ ($\chi = \pi/2$) form the two edges of one
Gaussian generating functional (App.~\ref{app:functional}):
\begin{align}
  \mathcal Z(\theta, \chi)
  &= \Big\langle\tilde\Phi\Big|\prod_{x=1}^{V} e^{i\theta_x \tau^z_x}\,
    e^{i\chi\,\mathbf n_x\cdot\boldsymbol\tau_x}\Big|\tilde\Phi\Big\rangle \nonumber\\
  &= \det\!\big(\mathcal W^\dagger \mathcal U(\theta, \chi)\mathcal W\big),
  \label{eq:Zthetachidef} \\
  F(g, \chi)
  &= \int\!\mathcal D\theta\,\prod_{x=1}^{V}\big(1 + 2g\cos\theta_x\big)\,\mathcal Z(\theta, \chi) \nonumber\\
  &= \Big\langle\tilde\Phi\Big|g^{K/2}\!\prod_{x=1}^{V} e^{i\chi\mathbf n_x\cdot\boldsymbol\tau_x}g^{K/2}\Big|\tilde\Phi\Big\rangle.
  \label{eq:Fmain}
\end{align}
\phantomsection\label{eq:Fop_main}%
At $g = 0$, $F(0, \chi) = Z_0$ is independent of $\chi$, whereas the $O(g^2)$
Taylor coefficient interpolates linearly between the defect sum $S_1$ and the
projected staggered magnetization variance:
\begin{equation}
  {[}g^2{]}\,\frac{F(g, \chi)}{Z_0}
  = \cos^2\!\chi\,S_1 + \frac{\sin^2\!\chi}{2}\big(\langle M_\varphi^2\rangle_\Psi - V\big)
  \label{eq:Fg2main}
\end{equation}
(Prop.~\ref{prop:g2kappa}, App.~\ref{app:chi}).

\paragraph*{Set-by-set domination, matched class $\mathcal O$, and zero migration.}
On spin-conserving Slater parents, every projected in-plane multi-spin
correlation function is bounded from above by the corresponding parent
charge-defect weight, obtained by directly comparing the two edges $\chi = 0$
and $\chi = \pi/2$. Let
$\tilde S_k \equiv \sum_{|T|=2k} \langle\prod_{x\in T} \mathbf n_x\cdot\boldsymbol\sigma_x\rangle_\Psi = [g^{2k}] Z_s(g)/Z_0$
denote the $2k$-spin sector sum; determinantal arithmetic--geometric mean
inequalities then yield set-by-set raw domination across every subset
$T \subseteq \Lambda$ (App.~\ref{app:zeros}):
\begin{equation}
  |\tilde S_k| \le S_k, \qquad
  \Bigl|\Bigl\langle \prod_{x\in T} \mathbf n_x\cdot\boldsymbol\sigma_x \Bigr\rangle_{\!\Psi}\Bigr|
  \le \frac{W_T}{W_\emptyset}.
  \label{eq:dommain}
\end{equation}
At $g = 1$, $F(1, \chi)$ factorizes over the singular values
$\sigma_j = \cos\vartheta_j \in [0, 1]$ of the alignment matrix
$G_\varphi = U_h^\dagger D_\varphi U_\uparrow$ (App.~\ref{app:chi}):
\begin{equation}
  F(1, \chi) = \prod_{j=1}^{V/2} \big(\cos^2\!\chi + \sigma_j^2 \sin^2\!\chi\big).
  \label{eq:F1chimain}
\end{equation}
Flatness $F(1, \chi) \equiv 1$ requires $\sigma_j = 1$ for all $j$ (unitarity
of $G_\varphi$), and conversely unitarity of $G_\varphi$ guarantees
$F(g, \chi) = Z(g)$ for every $g$ and $\chi$ (Lem.~\ref{lem:coherent},
App.~\ref{app:functional}). This equivalence defines the \emph{matched class}
$\mathcal O$ (covering $\mathcal J_\epsilon$-invariant bipartite chiral
singlets~\cite{LiYang2007}---automatic at unique gapped half-filling---and
zero-mass Kane--Mele states, App.~\ref{app:sm_chi}), on which
Eq.~\eqref{eq:dommain} saturates identically on every subset $T$:
\begin{equation}
  \openone - P_\downarrow = D_\varphi P_\uparrow D_\varphi^\dagger
  \;\Longleftrightarrow\;
  \Bigl\langle \prod_{x\in T} \mathbf n_x\cdot\boldsymbol\sigma_x \Bigr\rangle_{\!\Psi}
  = \frac{W_T}{W_\emptyset}.
  \label{eq:matchedmain}
\end{equation}
\phantomsection\label{eq:setbysetmain}%
Off a matching pattern, magnetic Lee--Yang zeros of $Z_s(g)$ can leave the
imaginary axis. Even on the two-site bonding--antibonding triplet (which lies
in $\mathcal O$ at $\varphi = (0, 0)$), evaluating $F(g, \chi)$ off-pattern
along $\varphi = (0, \pi)$ gives
\begin{equation}
  F(g, \chi) = \frac{1}{2}\big(1 + g^2 \cos 2\chi\big);
  \label{eq:triplet_F}
\end{equation}
its roots move from $\pm i$ at $\chi = 0$ through infinity at $\chi = \pi/4$ to
$\pm 1$ at $\chi = \pi/2$.

The partner state $|\tilde\Phi\rangle$ relies on down-spin conjugation acting
independently on a spin-factorized product state, so cross-spin pairing obstructs
this partial-transpose $\chi$-path through partial-transpose negativity and
$\Delta S^z = \pm 2$ harmonic mismatch (Thm.~\ref{thm:pairingnogo} and
Prop.~\ref{prop:norelabel}, App.~\ref{app:paired}). Instead, the master gauge
integral Eq.~\eqref{eq:peter_weyl_master} and the entanglement ceiling below
hold across all four Gaussian classes.

\paragraph*{Four-mode Pl\"ucker relation and universal concurrence ceiling.}
Once $S^z_{\rm tot}$ conservation is broken, parent charge defects no longer
bound raw spin correlators. For example, the unentangled spin-product state
\begin{equation}
  |\Phi_{\mathbf n}\rangle = \prod_{x=1}^{V}
  \frac{c^\dagger_{x\uparrow} + e^{i\varphi_x} c^\dagger_{x\downarrow}}{\sqrt{2}}\,|0\rangle
  \label{eq:product_ce}
\end{equation}
has zero defects ($W_T = 0$ for all $T \neq \emptyset$) alongside maximal
single-site Pauli polarization $|\langle\mathbf n_x\cdot\boldsymbol\sigma_x\rangle| = 1$.
Nevertheless, parent charge defects still strictly cap two-site \emph{quantum
entanglement} for every pure spin-$\tfrac12$ Gaussian state. Any local rank-one
measurement outcome $o$ on the complement of $\{x, y\}$ leaves a four-mode pure
Gaussian pair state whose conditional amplitudes $\phi_o$ obey the exact
fermionic Pl\"ucker relation~\cite{SarosiLevay2014,GigenaRossignoli2015}:
\begin{equation}
  \begin{split}
    &\phi_o(hh)\phi_o(dd) - \phi_o(dh)\phi_o(hd) \\
    &\qquad + \phi_o(\uparrow\uparrow)\phi_o(\downarrow\downarrow)
      - \phi_o(\uparrow\downarrow)\phi_o(\downarrow\uparrow) = 0.
  \end{split}
  \label{eq:quadricmain}
\end{equation}
In terms of the $2 \times 2$ amplitude blocks $S_o$ on the singly occupied
sector ($\uparrow\uparrow, \downarrow\downarrow, \uparrow\downarrow, \downarrow\uparrow$)
and $K_o$ on the defect sector ($hh, dd, dh, hd$), Eq.~\eqref{eq:quadricmain}
reads $\det S_o = -\det K_o$. The pair defect weight splits into four charge
channels, $W(x, y) = W^{dd}_{xy} + W^{hh}_{xy} + W^{dh}_{xy} + W^{dh}_{yx}$
(with $W^{ab}_{xy}$ the weight of defect state $a \in \{h, d\}$ at $x$ and $b$
at $y$); Cauchy--Schwarz over outcomes $o$ then bounds Wootters's two-site
concurrence $\mathcal C(\rho^\Psi_{xy})$~\cite{Wootters1998} and the
localizable concurrence $L_{xy} = \sup_{\mathcal M} \bar C_{\mathcal M}$~\cite{VerstraetePoppCirac2004}
unconditionally (App.~\ref{app:paired}):
\begin{equation}
  \begin{aligned}
    \mathcal C(\rho^\Psi_{xy}) \le L_{xy}
    &\le b_{xy} \equiv \frac{2}{W_\emptyset}\Big(\sqrt{W^{dd}_{xy} W^{hh}_{xy}}
      + \sqrt{W^{dh}_{xy} W^{dh}_{yx}}\Big) \\
    &\le \frac{W(x, y)}{W_\emptyset}.
  \end{aligned}
  \label{eq:concurrencemain}
\end{equation}
At definite $S^z_{\rm tot}$, choosing $S^z$-basis helper measurements on the
complement of $\{x, y\}$ makes $\phi_o(\uparrow\uparrow)\phi_o(\downarrow\downarrow) = 0$
and yields the tilt-invariant paired coherence ratio for
$C^{+-}_{xy} = \langle S^+_x S^-_y\rangle_\Psi$:
\begin{equation}
  \kappa^P_{xy}
  = \frac{W_\emptyset\,|C^{+-}_{xy}|}
         {\sqrt{W^{dh}_{xy} W^{dh}_{yx}} + \sqrt{W^{dd}_{xy} W^{hh}_{xy}}}
  \le 1,
  \label{eq:kappaPmain}
\end{equation}
which enforces $|C^{+-}_{xy}| \le W(x, y)/(2W_\emptyset)$ across all four
charge channels.

\paragraph*{Antiunitary $\mathcal J_s$ locking and rigid saturation orbits.}
Exact saturation of the Pl\"ucker ceiling across all four Gaussian classes is
controlled by the site-local antiunitary symmetry $\mathcal J_s$ ($s_x = \pm 1$)
sending $c_{x\uparrow} \mapsto s_x c^\dagger_{x\downarrow}$ and
$c_{x\downarrow} \mapsto -s_x c^\dagger_{x\uparrow}$. Whenever
$\mathcal J_s \hat U_{\rm spin}|\Phi\rangle = e^{i\alpha}\hat U_{\rm spin}|\Phi\rangle$
for a product of single-site spin rotations
$\hat U_{\rm spin} = \prod_x \hat U_x$, every projected multi-spin correlator
along $\tilde S^y_x = \hat U_{\rm spin}^\dagger S^y_x \hat U_{\rm spin}$ locks
identically to the parent defect weights:
\begin{equation}
  \begin{gathered}
    \frac{W_T}{W_\emptyset}
    = \Bigl\langle \prod_{x\in T} 2 s_x \tilde S^y_x \Bigr\rangle_{\!\Psi}, \\
    \frac{Z(g)}{Z_0}
    = \Bigl\langle \prod_{x=1}^{V} \big(1 + 2g s_x \tilde S^y_x\big) \Bigr\rangle_{\!\Psi},
  \end{gathered}
  \label{eq:thetaLYmain}
\end{equation}
saturating $L_{xy} = b_{xy} = W(x, y)/W_\emptyset$ and preserving both
$L_{xy} = b_{xy}$ and $\kappa^P_{xy} = 1$ (whenever $W(x, y) > 0$) along the
entire real charge-tilt orbit (Apps.~\ref{app:classification}
and~\ref{app:paired}). Real charge tilts of these $\mathcal J_s$-symmetric
parents sweep out three rigid saturation orbits: $\hat{\mathcal O}$ for
spin-conserving Slaters, $\hat{\mathcal O}^P$ for definite-$S^z_{\rm tot}$
paired BCS states, and $\hat{\mathcal O}^{\rm SM}$ for spin-mixing BdG states.
For the conjugate-twin orbit $\hat{\mathcal O}^*$, spin locking applies to the
conjugate twin rather than to $|\Psi\rangle$ itself (App.~\ref{app:classification}).
For $\hat{\mathcal O}$, $\hat{\mathcal O}^*$, and $\hat{\mathcal O}^P$, orbit
membership is certified before projection by an $O(V^3)$ one-body linear
nullspace test, while $\hat{\mathcal O}^{\rm SM}$ pairs $O(V^3)$ Gram/nullspace
extraction with sitewise positive-collinearity feasibility
(Apps.~\ref{app:classification} and~\ref{app:paired}, and
Ref.~\cite{Petrica2026ComplexityCircuits}). Physically, Eq.~\eqref{eq:thetaLYmain}
forbids any bounded-tilt parent on $\hat{\mathcal O}^P$ with long-ranged pair
defects from projecting to a short-range-spin deconfined $\mathbb Z_2$ spin
liquid: whenever parent pair
defects stay long-ranged with a comparable geometric-mean denominator,
$\sqrt{W^{dh}_{xy} W^{dh}_{yx}} + \sqrt{W^{dd}_{xy} W^{hh}_{xy}} \ge c\,W(x, y)$
for $c > 0$ (which holds automatically across bounded-tilt $\hat{\mathcal O}^P$
where $L_{xy} = b_{xy}$ and the directed pair weights remain mutually bounded),
exponentially decaying spin correlators force $\kappa^P_{xy} \to 0$ in
Eq.~\eqref{eq:kappaPmain} at large separation and therefore exclude bounded-tilt
$\hat{\mathcal O}^P$.

\subsection{Coherence loss off matching and the solvable \texorpdfstring{$\log 2$}{log 2} chain}
\label{sec:kappa}
\phantomsection\label{sec:alignment}%
\phantomsection\label{sec:chain}%

\paragraph*{Pair coherence ratio and the Kane--Mele versus Haldane contrast.}
Away from the matched orbit $\hat{\mathcal O}$, projected spin correlations
fall below parent charge defects through two distinct channels: destructive
phase interference among spin configurations and reduced amplitude overlap. On spin-conserving Slater states, the pair coherence ratio
factorizes cleanly into those two factors:
\begin{equation}
  \kappa_{xy}
  = \frac{W_\emptyset\,|\langle S^+_x S^-_y\rangle_\Psi|}
         {\sqrt{W^{dh}_{xy} W^{dh}_{yx}}}
  = \kappa^{\rm phase}_{xy}\,\kappa^{\rm mod}_{xy} \le 1,
  \label{eq:kappamain}
\end{equation}
where $A_{xy} = \sum_B |\Psi_{B\cup\{x\}}\Psi_{B\cup\{y\}}|$ sets
$\kappa^{\rm phase}_{xy} = |\langle S^+_x S^-_y\rangle_\Psi|/A_{xy}$ and
$\kappa^{\rm mod}_{xy} = W_\emptyset A_{xy}/\sqrt{W^{dh}_{xy} W^{dh}_{yx}}$.
Every separation between conjugate twins sits entirely in
$\kappa^{\rm phase}_{xy}$. On the zero-mass Haldane $C = -1$ honeycomb band~\cite{Haldane1988},
for instance, the time-reversal-invariant Kane--Mele twin
$(P, \overline P) \in \mathcal O$~\cite{KaneMele2005} has zero relative Chern
index $q_{\rm rel} \equiv c_\uparrow + c_\downarrow = 0$ and exhibits algebraic
$1/r$ in-plane spin decay~\cite{SuMyersonJainXu2024,SarmaBao2025,Sarma2026}.
Its spinful Haldane twin $(P, P) \in \hat{\mathcal O}^*$ ($q_{\rm rel} = -2$)
shares the exact same Lee--Yang zeros and unconditional $\log\log L$ Chern
pinching bound (Thm.~\ref{thm:chern}, App.~\ref{app:zeros})\phantomsection\label{eq:chernmain},
yet destructive phase interference collapses $\kappa^{\rm phase}_{xy}$ and
suppresses in-plane spin correlations, consistent with a chiral spin
liquid~\cite{ZhangGroverVishwanath2011} (supporting numerical checks in
Apps.~\ref{app:chi} and~\ref{app:records}).

\paragraph*{Topological alignment nodes and modulus gap without coherence.}
Band topology enforces an explicit $O(1/L)$ bottleneck on spin--defect
alignment. Define the optimal alignment gap
$\alpha_L = \max_\varphi \sigma_{\min}(G_\varphi)$ over all in-plane patterns
$\varphi$. For periodic gapped bands on an $L \times L$ torus with nonzero
relative Chern index $q_{\rm rel} = c_\uparrow - c_h = c_\uparrow + c_\downarrow \neq 0$~\cite{AvronSeilerSimon1994CMP}
(where $c_h = -c_\downarrow$ is the down-hole Chern number), or one-dimensional
gapped bands sharing a common site-diagonal sublattice chiral symmetry commuting
with every allowed $D_\varphi$ and carrying mismatched winding numbers,
Bott-index obstructions~\cite{LoringHastings2010,HastingsLoring2011,Toniolo2022}
force topological alignment nodes across every pattern $\varphi$
(App.~\ref{app:classification}):
\begin{equation}
  \alpha_L \le \frac{C_0}{L}.
  \label{eq:bott_bound}
\end{equation}
Conversely, a large modulus gap in $w(\theta)$ does not by itself prevent
critical defect pinching. On any spin-singlet parent $(P, P)$, Jacobi's
identity equates $|w(\theta)| = |\det(U^\dagger e^{i\Theta} U)|^2$ to the
weight of its matched partner $(P, \openone - P)$. For a bipartite ionic
insulator with staggered potential $\pm\Delta_s$ and upper band energy scale
$E_{\max}$, the singular values of $U^\dagger e^{i\Theta} U$ retain a strictly
positive lower bound
\begin{equation}
  \sigma_{\min}\!\big(U^\dagger e^{i\Theta} U\big) \ge \frac{\Delta_s}{E_{\max}}
  \label{eq:ionic_bound}
\end{equation}
for every phase configuration $\theta$ (vortices included), yet projective
Berry phases in $\arg w(\theta)$ can still stabilize critical defect pinching
(Sec.~\ref{sec:vortices}; supporting finite-size benchmarks in
App.~\ref{app:recvortex}).

\paragraph*{Solvable one-dimensional chain: exact $\log 2$ offset.}
Projected spins can decouple exponentially from diverging defect correlations
even when $\inf_L \alpha_L > 0$ off $\mathcal O$. This decoupling is proved in
closed form by the half-filled ($N_\uparrow = N_\downarrow = N_{\rm cell}$)
frustration-free $N_{\rm cell}$-cell hopping chain ($V = 2N_{\rm cell}$, sites
$A_l, B_l$, $v > 0$, open boundary conditions
$c_{A_0\sigma} = c_{A_{N_{\rm cell}+1}\sigma} = 0$):
\begin{equation}
  \begin{gathered}
    H = \sum_{l=1}^{N_{\rm cell}} \sum_{\sigma} h^\dagger_{l\sigma} h_{l\sigma}, \\
    h_{l\sigma} = c_{B_l\sigma} - c_{A_l\sigma}
      - v\,(c_{A_{l-1}\sigma} + c_{A_{l+1}\sigma}).
  \end{gathered}
  \label{eq:chainH}
\end{equation}
Its projected singlet ground state is an exact superposition of
nearest-neighbor valence-bond coverings weighted by $v^2$ per exchanged pair.
Exact transfer-matrix evaluation in the bulk limit yields a constant offset
between per-cell inverse spin and defect correlation lengths
(Thm.~\ref{thm:chain}, App.~\ref{app:chi}):
\begin{equation}
  \xi_{\rm spin}^{-1} - \xi_{\rm defect}^{-1} = \log 2,
  \label{eq:log2main}
\end{equation}
valid for every $v > 0$, with exact pair coherence ratio
$\kappa_{A_l A_{l+r}} = \kappa_{A_l A_{l+1}}\,2^{-(r-1)} \propto 2^{-r}$. The
factor of $2$ comes directly from valence-bond transition-graph loop
merging~\cite{LiangDoucotAnderson1988,Sutherland1988,BeachSandvik2006}: each
bridged bond merges one closed spin loop at amplitude cost $\tfrac12$ for
projected spins, whereas charge defects do not reduce the loop count.

\paragraph*{Large-$v$ decoupling and uniform spin zero-free disc.}
As $v \to \infty$, the charge-defect length diverges quadratically
($\xi_{\rm defect} \sim 6v^2 \to \infty$) while the spin correlation length
stays strictly bounded ($\xi_{\rm spin} < 1/\log 2$). Throughout this regime, the parent remains outside
$\hat{\mathcal O} \cup \hat{\mathcal O}^*$ (with a cell-alternating alignment
gap uniform in even system size $N \ge 4$ on periodic boundary conditions,
Prop.~\ref{prop:chainS2}, App.~\ref{app:classification}), while N\'eel
magnetic zeros of $Z_s^{(N_{\rm cell})}(g)$ remain uniformly bounded away from
$g = 0$ at large $v$ even as charge-defect zeros pinch
(Thm.~\ref{thm:chainZs}, App.~\ref{app:chi}). Section~\ref{sec:vortices} next
applies this unified $g = 0$ defect-gas field theory and its kinematic ceilings
to classify all projected spin phases across the three gauge-manifold branches.

\section{Unified \texorpdfstring{$g = 0$}{g = 0} phase classification across all four Gaussian classes}
\label{sec:vortices}

Full Gutzwiller projection at $g = 0$ can preserve parent charge-defect
correlations in the projected spins, shift their critical exponent, or erase
magnetic order altogether. Across one- and two-dimensional spin-$\tfrac12$
free-fermion parents, the unified $\mathrm{SU}(2)_{\rm defect}^V$ defect-gas
field theory of Sec.~\ref{sec:chi} organizes these outcomes into three
diagnostic gauge-manifold branches: compact-$U(1)$ vortices and alignment
geometry for spin-conserving Slater states (and charge-$\mathrm{SU}(2)$-equivalent
continuously stabilized paired states, with connected-component
$\mathrm{Lie}(G_{\rm IGG}(H_{\rm flat})) = \mathfrak{u}(1)$ or
$\mathfrak{su}(2)$), Higgsed $\mathbb Z_2$ Ising-center dualities for
definite-$S^z_{\rm tot}$ paired BCS states with trivial continuous stabilizer
($\ker\mathcal C_{\tau\tau} = 0$, alongside symmetry-locked and bipartite-chiral
paired families), and Bloch-sphere $(S^2)^V$ or
Majorana-BdG diagnostics once $S^z_{\rm tot}$ conservation breaks. Together,
these mechanisms assemble all four Gaussian parent classes into the unified
phase diagram of Table~\ref{tab:endpoint}, separating unconditional kinematic
theorems from effective-theory predictions and finite-size numerical
diagnostics.

\subsection{Charge-defect vortices, Berry phases, and trivial bands}
\label{sec:premises}
\phantomsection\label{sec:chargereading}%

\paragraph*{Effective edge actions and endpoint correlation regimes.}
At full projection, charge defects and projected spins live on opposite edges
of the same compact phase field $\theta$, and their asymptotic spatial decays
can be classified independently. Whenever the occupation weight $w(\theta)$ is
nonzero and the spin Husimi weight $Q(\varphi - \theta)$ for a fixed in-plane
pattern $\varphi$ is strictly positive, the logarithmic actions
\begin{equation}
  \Gamma(\theta) = -\log w(\theta), \qquad
  \Gamma(\theta) + \Delta(\theta) = -\log Q(\varphi - \theta),
  \label{eq:GammaDelta_main}
\end{equation}
(with complex $\Gamma(\theta)$ defined modulo $2\pi i$) separate the
generically complex defect action $\Gamma(\theta)$---which carries projective
Berry phases---from the strictly real spin-edge action
$\Gamma(\theta) + \Delta(\theta)$. The frame-rotation cost $\Delta(\theta)$
records both the amplitude and phase penalty of rotating from $\chi = 0$ to
$\chi = \pi/2$, and vanishes identically inside the matched class $\mathcal O$
at its matching pattern $\varphi$. Across one and two dimensions, the
large-separation decay of $W(x, y)/W_\emptyset$,
$|\langle\mathbf S_x\cdot\mathbf S_y\rangle_{\Psi,c}|$, and
$|\langle S^+_x S^-_y\rangle_\Psi|$ with distance
$r = |\mathbf r_x - \mathbf r_y|$ (or pattern-projected correlators for
oscillating order) defines three endpoint classes: \emph{ordered}
($\mathrm{O}$, approaching a nonzero constant), \emph{critical}
[$\mathrm{P}(\eta)$, decaying as $r^{-\eta}$], and \emph{short range}
($\mathrm{SR}$, decaying faster than any power). In two dimensions, these
defect classes separate through the scaling of $S_1$ and $a_{\min}$:
$\mathrm{O}$ yields $S_1 \asymp V^2$ (giving the exact upper bound
$a_{\min} \le V/(2S_1) = O(V^{-1})$, alongside finite-size scaling
$a_{\min} \propto V^{-2}$ when long-range order saturates the low-lying root
spectrum); $\mathrm{P}(\eta)$ yields $S_1 \asymp V L^{2-\eta}$ for $\eta < 2$
(marginal $S_1 \asymp V\log L$ at $\eta = 2$ absent logarithmic suppression)
and scaling $a_{\min} \propto L^{-(4-\eta)}$ for $\eta < 4$ without smaller
outlier roots; and both $\mathrm{SR}$ and $\eta > 2$ keep $S_1 = O(V)$ (while a uniform zero
gap $a_{\min} \ge c > 0$ implies summability of $S_1/V$, summability alone
does not prove a uniform gap or separate $\mathrm{SR}$ from $\eta \ge 4$).

\paragraph*{Projection creates all connected long-range spin order.}
No unprojected pure spin-$\tfrac12$ Gaussian state---Slater, paired BCS, or
spin-mixing BdG---can sustain connected long-range or non-summable algebraic
spin correlations. For any site $x$ with on-site one-body density-matrix
eigenvalues $\lambda_1, \lambda_2 \in [0, 1]$ and anomalous pairing block
$F_{xx}^{\alpha\beta} = \langle c_{x\alpha} c_{x\beta}\rangle_\Phi$, Wick's
theorem and Nambu projector idempotence ($G_{\rm Nambu}^2 = G_{\rm Nambu}$)
enforce the tight universal sum rule (App.~\ref{app:vortices})
\begin{equation}
  \begin{split}
  \sum_{y \neq x}\big|\langle S^a_x S^b_y\rangle_{\Phi, c}\big|
  &\le \frac{1}{4}\bigl[\lambda_1(1 - \lambda_1) + \lambda_2(1 - \lambda_2)\\
  &\qquad\quad - \|F_{xx}\|_F^2\bigr]
  \le \frac{1}{8},
  \end{split}
  \label{eq:unproj_sumrule}
\end{equation}
for every spin-axis pair $a, b \in \{x, y, z\}$ (saturated on two-site Slater
and BCS singlets, with
$\sum_{y\neq x}|\langle\mathbf S_x\cdot\mathbf S_y\rangle_{\Phi,c}| \le \tfrac38$).
Equation~\eqref{eq:unproj_sumrule} rules out connected long-range order and
non-summable algebraic decay ($\eta \le d$) prior to projection while still
allowing summable tails ($\eta > d$, such as $1/r^2$ in $1\mathrm{D}$) and
unconnected explicit polarization $\langle S^a_x\rangle_\Phi \neq 0$; every
connected ordered or non-summable critical spin phase at $g = 0$ is therefore
created strictly by Gutzwiller projection itself.

\paragraph*{Density-balanced saddle and bare stiffness.}
Local charge imbalance in the parent state artificially depresses the naive
quadratic phase stiffness around $\theta = 0$. Any site-dependent deviation
$\langle n_x - 1\rangle_\Phi \neq 0$ injects an imaginary linear drift
$-i\theta_x \langle n_x - 1\rangle_\Phi$ on site $x$. A real site-local charge
tilt $e^{\sum_x \mu_x (n_x - 1)}$ rescales the projected norm via
$Z_0(\mu) = Z_0(0)e^{-2 F_{\rm tilt}(\mu)}$ without changing $|\Psi\rangle$,
where the convex tilt cumulant functional
\begin{equation}
  F_{\rm tilt}(\mu)
  = \frac{1}{2}\sum_{\sigma \in \{\uparrow, \downarrow\}}
    \log\det\!\big(U_\sigma^\dagger e^{2\mu} U_\sigma\big)
    - \sum_{x=1}^{V} \mu_x,
  \label{eq:Ftilt_main}
\end{equation}
with $\mu = \mathrm{diag}(\mu_1, \dots, \mu_V)$, has gradient
$\langle n_x - 1\rangle_{\Phi(\mu)}$ and Hessian equal to twice the density
covariance. Whenever $\mathbf 0$ lies in the relative interior of the parent
occupation-deviation polytope $\mathcal P_\Phi$ (decided by the
matroid-polytope criterion of App.~\ref{app:classification}), minimizing
Eq.~\eqref{eq:Ftilt_main} produces a finite density-balanced saddle
($\langle n_x\rangle = 1$, unique modulo flat directions) at which
\begin{equation}
  \Gamma(\theta) = \frac{1}{2}\sum_{\mathbf q} S_n(\mathbf q)\,|\theta_{\mathbf q}|^2 + \cdots,
  \label{eq:Gamma_quad}
\end{equation}
with balanced density structure factor $S_n(\mathbf q)$ (encoding the scalar
acoustic mode; multi-orbital lattices use the cell-Fourier density covariance
and Schur-relaxed stiffness in Apps.~\ref{app:vortices} and~\ref{app:records}).
On gapped two-dimensional bands of site area $A_{\rm site}$,
$S_n(\mathbf q) \simeq A_{\rm site} K_G q^2$ at small momentum (generalized on
anisotropic bands via $\sqrt{\det K}$), with bare Gaussian stiffness $K_G$ set
by the quantum metric~\cite{SouzaWilkensMartin2000} and quantum-weight
bound~\cite{OnishiFu2024,OnishiFu2025}, giving bare exponent
$\eta_G = (2\pi K_G)^{-1}$ ($\eta_G \le 1/|C|$ for Chern $\pm C$
bands~\cite{Roy2014,OnishiFu2024}) before compact $2\pi$ vortices renormalize
$K_G$.

\paragraph*{Exact theorems versus field-theory premises.}
Strongly coupled compact-field renormalization flows lie beyond exact
determinant bounds, so our phase classification maintains a strict boundary
between proven kinematic theorems and five explicit effective-theory premises
(detailed in App.~\ref{app:vortices}, with classification strata in
App.~\ref{app:classification}):
\textbf{(P0)}~quadratic truncation of $\Gamma(\theta)$ on two-dimensional Fermi
surfaces; \textbf{(P1)}~flow to a single compact boson of renormalized
stiffness $K_R$ and exponent $\eta_R = (2\pi K_R)^{-1}$ with charged-vortex
conformal spin (plus auxiliary bare-stiffness proxy \textbf{(P1$'$)} for
rotational vortex multiplicity $m \ge 3$, defined in Eq.~\eqref{eq:m_indicator});
\textbf{(P2)}~long-distance holomorphy of Chern-$C$ Slater blocks under flux
insertion and chiral spin disordering across $c_\uparrow \neq c_h$ alignment
nodes; \textbf{(P3)}~non-Abelian coset screening in a single active sector for
matched $|C| \ge 2$ pairs~\cite{Read2009}; and \textbf{(P4)}~Stillinger--Lovett
Gaussian plasma screening~\cite{StillingerLovett1968} for detuned Chern
pairs---specifically, $o(\log r)$ higher-cumulant and endpoint-remainder
control together with isotropic $\log r$ bulk variance of the relative-phase
log-ratio fluctuations (governed by the zero-momentum local-field susceptibility
$S_{N_1,c}(0)$; exact formulas in App.~\ref{app:vortices})---together with
superlogarithmic (or, on non-topological critical references, logarithmic)
misalignment-variance growth and uniform double-scaling control. This separation
marks clearly which entries in Table~\ref{tab:endpoint} are unconditional and
which depend on vortex field theory.

\paragraph*{Fermi-surface vortex confinement.}
A two-dimensional Fermi surface suppresses compact phase vortices
superlogarithmically and drives the charge-defect gas into long-range order at
full projection. A $2\pi$ vortex $\theta_x = \arg(\mathbf r_x - \mathbf r_0)$
centered at plaquette $\mathbf r_0$ threads one magnetic flux quantum into each
band determinant of Eq.~\eqref{eq:wslater}. A two-dimensional Fermi surface has
a subquadratic structure factor $S_n(\mathbf q) \propto |\mathbf q|^a$ with
$a < 2$ (generically $a = 1$), so premise~(P0) gives a single vortex an action
diverging as $L^{2-a}$, confining vortices and ordering the defect gas ($\mathrm{O}$). Variational
Monte Carlo (VMC) benchmarks on the half-filled nested
square-lattice Fermi sea and the non-bipartite triangular-lattice $U(1)$ spinon
Fermi surface (App.~\ref{app:records}) are consistent with defect ordering,
supporting N\'eel order on the matched square lattice (Row~7) while indicating
suppressed $120^\circ$ magnetic order on the non-bipartite triangular spinon
Fermi surface. Compressible Fermi seas therefore lock into
defect order, whereas
gapped bands with $S_n(\mathbf q) \propto q^2$ keep single vortices only
logarithmically costly.

\paragraph*{Chern dyons and universal criticality.}
In a gapped two-dimensional $|C| = 1$ Chern band---and in the Abelian sector at
higher $|C|$---flux insertion binds quantized charge to every vortex and locks
the defect gas into a critical state. By the lattice St\v{r}eda
formula~\cite{Streda1982,SchulzBaldesTeufel2013}, a $2\pi$ vortex in
Eq.~\eqref{eq:wslater} binds charge $C$ in each Chern-$C$ factor of $w(\theta)$,
converting the vortex into a compact-boson dyon of charge $C$ and unit
vorticity. Under premises~(P1) and~(P2), holomorphy of the Chern-$C$ factors
fixes the Abelian stiffness to $K_R = |C|/(2\pi)$ and locks the Abelian defect
exponent to $\eta = 1/|C|$ regardless of the bare value $\eta_G \le 1/|C|$
(Apps.~\ref{app:vortices} and~\ref{app:recvortex}). At $|C| = 1$, this sharpens
the unconditional Chern pinching bound (Thm.~\ref{thm:chern}) and conditional
Stieltjes lower bound Eq.~\eqref{eq:bulk_stieltjes_pinch} to $\eta = 1$,
supported by finite-size VMC benchmarks across $C = 1$ bands spanning a broad
range of bare exponents $\eta_G$ (App.~\ref{app:records}).

\paragraph*{Higher-Chern coset screening.}
At higher Chern numbers $|C| \ge 2$, symmetry between the up-spin and down-hole
bands splits the defect exponent between a non-Abelian coset value and the
Abelian baseline. Whenever the up-spin and down-hole $(V/2) \times (V/2)$ Slater
minors ($|a_X|^2$ and $|b_X|^2$) agree up to a site-local tilt---covering both
$\hat{\mathcal O}$ and its conjugate class $\hat{\mathcal O}^*$ in the defect
sector (while spins on $\hat{\mathcal O}^*$ lose criticality via alignment
nodes)---the coupled pair of chiral Chern-$|C|$ blocks enters a single active
$SU(2)_{|C|}$-symmetric sector (excluding decoupled multi-layer copies such as
$C = 1 \oplus C = 1$, which factorize with $\eta = 1$). Under premises~(P2)
and~(P3), coset screening fixes the defect exponent to
\begin{equation}
  \eta = \frac{3}{|C| + 2},
  \label{eq:coset_eta}
\end{equation}
consistent with supporting VMC benchmarks at $C = 2, 3$
(App.~\ref{app:records}) and with non-Abelian coset studies at higher Chern
number~\cite{ZhangVishwanath2013,ZhangQi2014,WangSeifertStarykhBalents2026}
(noting that momentum polarization in Ref.~\cite{ZhangQi2014} distinguishes
generic projected $|C| = 2$ order from pure $SU(2)_2$). Off this minor-matched
locus, coset screening breaks down across an asymptotically open crossover
toward the Abelian baseline $\eta = 1/|C|$ (shifted further downward in
Sec.~\ref{sec:spinreading} when alignment stays gapped; supporting finite-size
$C = 2$ benchmarks in App.~\ref{app:recchi} leave the asymptotic value
open).

\paragraph*{Projective Berry phases in trivial bands and ionic-insulator test.}
Even in a topologically trivial ($C = 0$) band where a $2\pi$ vortex binds no
charge, lattice rotation symmetry can cancel single vortices through projective
Berry phases and stabilize critical charge defects. Around a $C_{n_r}$ rotation
center (discrete order $n_r \in \{2, 3, 4\}$) on a $C_{n_r}$-symmetric disk
$D$ (site-centered on multi-site bipartite cells) of radius $R \gg \xi_{\rm band}$ whose restricted projector
$\Pi_D P_\sigma \Pi_D$ is spectrally separated from $\tfrac12$ (preventing
boundary-cut modes at $\nu = \tfrac12$ from shifting the parity count by $\pi$;
App.~\ref{app:vortices}), the occupied disk eigenvalue count on the
density-balanced saddle defines the symmetry indicator~\cite{ReadSachdev1990,BenalcazarLiHughes2019}:
\begin{equation}
  \begin{aligned}
    N^\sigma_{\rm occ}(D) &= \#\big\{\nu \in \mathrm{spec}(\Pi_D P_\sigma \Pi_D) : \nu > \tfrac12\big\}, \\
    q_{n_r} &= \big(N^\uparrow_{\rm occ}(D) + N^\downarrow_{\rm occ}(D) - |D|\big) \bmod n_r, \\
    m &= \frac{n_r}{\gcd(n_r, q_{n_r})}.
  \end{aligned}
  \label{eq:m_indicator}
\end{equation}
A $2\pi/n_r$ rotation shifts the flattened-disk weight phase $\arg w_{\Pi_D}(\theta)$ by $2\pi q_{n_r}/n_r$
(identifying this disk charge with the bulk vortex multiplicity $m$ under
premise~(P1)), so single vortices interfere destructively whenever
$q_{n_r} \not\equiv 0 \pmod{n_r}$, leaving only $m$-vortex composites active.
Under premise~(P1), $m$-vortex proliferation is suppressed when
$\eta_R < m^2/4$ (and short-ranged for $\eta_R > m^2/4$ at nonzero $m$-vortex
fugacity, with the marginal case $\eta_R = m^2/4$ unresolved; auxiliary
premise~(P1$'$) uses $\eta_G^{\rm tilted}$ as a lower-bound proxy at $m \ge 3$
rather than a proof of $\eta_R < m^2/4$), opening a symmetry-protected critical
defect window without nonzero Chern number. On the square and honeycomb
bipartite ionic insulators of Sec.~\ref{sec:kappa} (staggered potential
$\pm\Delta_s$), Eq.~\eqref{eq:m_indicator} evaluates to $m = 4$ and $m = 3$,
respectively. Saddle balancing removes sublattice charge imbalance on the square ionic
insulator and drops the bare Gaussian exponent well below the $m^2/4 = 4$
threshold, consistent with supporting finite-size defect benchmarks
(App.~\ref{app:recvortex}) conditional on $\eta_R < m^2/4$.

\paragraph*{Vortex proliferation, QWZ bilayer, and non-Gaussian cumulants.}
Without a Fermi surface, nonzero Chern number, or destructive Berry-phase
interference, under premise~(P1) compact vortices proliferate into a
short-range defect phase whenever $\eta_R > \tfrac14$ and vortex fugacity is
nonzero (with $\eta_R = \tfrac14$ marginal), yet vanishing total Chern number and exponentially localized Wannier functions do
not by themselves guarantee a uniform zero gap. A $C = +1$ Qi--Wu--Zhang (QWZ)
layer~\cite{QiWuZhang2006} (at Dirac mass $M = 1$) coupled to its $C = -1$
conjugate by interlayer
hopping $t_\perp$ in the matched state $(P(t_\perp), \openone - P(t_\perp))$
keeps a band gap, $C = 0$, and localized Wannier
functions~\cite{BrouderEtAl2007} for every $t_\perp$. At $t_\perp = 0$,
however, $Z(g) = Z_{\rm layer}(g)^2$ inherits pinching $\mathrm{P}(1)$ zeros,
whereas a uniform zero-free disc is proved once $t_\perp$ exceeds an explicit
threshold ($t_\perp \ge 1.53$, Prop.~\ref{prop:qwz_153}, Apps.~\ref{app:zeros}
and~\ref{app:vortices}), leaving intermediate coupling open. A restriction to
one occupied band per spin (rank one) in $\mathcal O$ with $C = 0$ eliminates
hidden decoupled topological subbands and motivates our uniform zero-gap
conjecture (Apps.~\ref{app:zeros} and~\ref{app:vortices}). On trivial gapped
bands with $m \le 2$, multi-body $O(\theta^4)$ cumulants in $\Gamma(\theta)$
systematically invalidate naive quadratic truncation and renormalize $K_R$
sharply downward ($K_R < K_G$, $\eta_R > \eta_G$), driving tuned $m = 1$ bands
to short-range decay and shifting the $m = 2$ Kosterlitz--Thouless threshold
below the naive Gaussian value (Apps.~\ref{app:vortices}
and~\ref{app:recvortex}).

\paragraph*{Marginal two-dimensional Dirac semimetals.}
Two-dimensional Dirac semimetals sit right on the marginal boundary between
Fermi-surface ordering and gapped-band proliferation. For an $N$-flavor
isotropic half-filled Dirac band with $n_c$ cones per flavor, site area
$A_{\rm site}$, and ultraviolet cutoff $\Lambda_{\rm UV}$, frequency
integration of the dynamic single-flavor density response produces a
logarithmically enhanced kernel
($S_n(\mathbf q) = N S_{\rm free}(\mathbf q)$):
\begin{equation}
  S_{\rm free}(\mathbf q)
  = \frac{n_c A_{\rm site}}{16\pi}\,q^2 \ln\!\left(\frac{\Lambda_{\rm UV}}{q}\right)
    + O(q^2).
  \label{eq:Sn_dirac}
\end{equation}
At leading $1/N$ order with $n_c = 2$ cones per flavor, the running exponent
$\eta_\theta(\ell) = 4/(N\ln\ell)$ at length scale $\ell$ makes the constraint
field marginally irrelevant, giving logarithmic vertex decay $(\ln r)^{-4/N}$
and (under the subleading second-order convolution hypothesis of
App.~\ref{app:vortices}) $SU(N)$ N\'eel spin correlations decaying as
$r^{-4}(\ln r)^{2/N}$. At
physical $N = 2$, however, matching locks the vertex correlator
$\langle e^{i(\theta_y - \theta_x)}\rangle_w$ identically to the projected
N\'eel spin-bilinear correlator, excluding those simultaneous leading-$1/N$
weak-coupling asymptotics and pointing to a strongly coupled critical phase.
Variational Monte Carlo benchmarks (App.~\ref{app:recvortex}) are consistent with a
strongly coupled critical phase, aligning with earlier projected-$U(1)$ Dirac
spin-liquid studies~\cite{RanHermeleLeeWen2007,HermeleRanLeeWen2008,LiVonDelftTu2023}
and departing from weak-coupling parton
expectations~\cite{HermeleSenthilFisher2005,LeeNagaosaWen2006}.

\subsection{Spin vortices, alignment geometry, and metallic coherence}
\label{sec:spinreading}

\paragraph*{Absence of spin-vortex Berry phases.}
The nonnegative spin Husimi distribution $Q(\lambda) = |\det G(\lambda)|^2 \ge 0$
eliminates every projective vortex Berry phase identically. Wherever
$w(\theta) \neq 0$ and $Q(\varphi - \theta) > 0$, the frame-rotation cost
$\Delta(\theta)$ in Eq.~\eqref{eq:GammaDelta_main} cancels $\arg w(\theta)$
modulo $2\pi$ and fixes the spin-vortex multiplicity to $m_s = 1$. Lattice
rotation symmetry therefore never produces destructive interference among
single spin vortices, excluding interference-stabilized spin criticality unless
the renormalized spin-edge exponent satisfies
$\eta_{s,R} \le m_s^2/4 = \tfrac14$. On the two-dimensional square ionic insulator ($m = 4$), supporting VMC
benchmarks (App.~\ref{app:recvortex}; Row~2 of Table~\ref{tab:endpoint})
indicate short-range spin decay at $\Delta_s = 1$, whereas far-distance
correlators at $\Delta_s = 4$ remain boundary-twist sensitive and leave the
asymptotic ionic spin verdict strictly undecided.

\paragraph*{Spin-vortex charge versus alignment nodes.}
A Chern-band spin vortex binds a quantized topological charge whenever the
up-spin and down-hole bands remain uniformly aligned without closing an
alignment gap. A $2\pi$ vortex phase unitary
$W_{\mathbf r_0} = \mathrm{diag}(e^{i\arg(\mathbf r_x - \mathbf r_0)})$ acts on
$P_\uparrow$ to probe the Fredholm index of the projector pair
$(W_{\mathbf r_0} P_\uparrow W_{\mathbf r_0}^\dagger, D_\varphi^\dagger P_h D_\varphi)$~\cite{AvronSeilerSimon1994JFA}
(Apps.~\ref{app:classification} and~\ref{app:vortices}). Off $\mathcal O$ on
periodic, exponentially localized bands, $P_\uparrow - D_\varphi^\dagger P_h D_\varphi$
is generically non-compact and direct index additivity fails; instead, whenever
alignment stays uniformly gapped
($\|P_\uparrow - D_\varphi^\dagger P_h D_\varphi\| = \sqrt{1 - \sigma_{\min}(G_\varphi)^2} < 1$
under equal finite Bloch fiber ranks or two-sided overlap invertibility),
Kato's exponentially localized intertwining unitary locks the bound spin-vortex
charge rigorously to $c_\uparrow = c_h$. Under premise~(P2), this bound charge
permits spin criticality when $c_\uparrow = c_h \neq 0$ (realized on matched
$\hat{\mathcal O}$ and under the detuned local-field hypotheses below, whereas
under premise~(P1) trivial $c_\uparrow = c_h = 0$ bands remain short-ranged
whenever $\eta_{s,R} > \tfrac14$ and single-vortex fugacity is nonzero), subject
to the strong-shear boundary below. Conversely, whenever $c_\uparrow \neq c_h$
($q_{\rm rel} \neq 0$), the Bott-index obstruction of Sec.~\ref{sec:kappa}
forces $O(1/L)$ alignment nodes across every spin pattern; within the
effective-theory interpretation of premise~(P2), those alignment nodes act as
free vortex cores that destroy algebraic spin correlations and leave a
short-range chiral spin phase with broken time-reversal symmetry (as in spinful
Haldane).

\paragraph*{Mass-operator boundary on bipartite two-band models.}
In bipartite two-band models sharing a common inter-sublattice hopping, such as
the Haldane--Kane--Mele plane, an exact sublattice-mass sign condition
partitions gapped N\'eel alignment from node-driven spin loss across Chern
cells (Lem.~\ref{lem:mass}, App.~\ref{app:vortices}). Outside this class,
$q_{\rm rel} = 0$ bands can still close alignment through chiral-winding
mismatch (as in the 2D shifted SSH model, whose decoupled-row limit $t_y = 0$
reduces to atomic dimers projecting to intra-row Ising N\'eel GHZ states with
intra-row defect order $\mathrm{O}$ and vanishing $S^{+-}$ correlations, while
finite-$t_y$ 2D asymptotics remain open), while strongly sheared bands require
supercell alignment checks (Apps.~\ref{app:classification}
and~\ref{app:records}).

\paragraph*{Opposite exponent shifts and detuned Kane--Mele tests.}
Small detunings of a Chern-matched pair away from $\mathcal O$ that preserve an
alignment gap split the spin and defect critical exponents in opposite
directions around the topological baseline. Under premises~(P2) and~(P4) (assuming full
relevant support, consistent log-ratio branches, and comparable opposing
directed weights $W^{dh}_{xy}, W^{dh}_{yx}$), flux-bound charge fixes the
incoherent-sum baseline $\eta_A = 1/|C|$, while background fluctuations of
$\ell_X = \log(b_X/a_X)$ keep $(\eta_s + \eta_d)/2 = \eta_A$ at leading
quadratic order under~(P4)'s second-moment and cumulant hypotheses, splitting
the two edges symmetrically by a shift $\delta_{\rm exp} \ge 0$:
\begin{equation}
  \eta_s = 1 + \delta_{\rm exp}, \qquad \eta_d = 1 - \delta_{\rm exp},
  \label{eq:shiftmain}
\end{equation}
at $|C| = 1$ ($\eta_A = 1$) to $O(\delta^2)$, with $\delta_{\rm exp} = 0$ across
$\hat{\mathcal O}$ and generalizing to $\eta_A \pm \delta_{\rm exp}$ beyond
the unresolved $|C| \ge 2$ crossover. Under premise~(P4), generic lattice detuning $\delta$ follows
Stillinger--Lovett local-field screening~\cite{StillingerLovett1968} with
leading quadratic shift $\delta_{\rm exp} = \pi\delta^2 S_{N_1,c}(0) + o(\delta^2)$
(and $\Delta\eta_A = O(\delta^4)$ along analytic detuning-reversal-symmetric
paths), whereas two squeezed lowest Landau levels
with complex-structure mismatch $|k| < 1$ give field-theory exponents
$\eta_s = (1 - k^2)^{-1/2}$ and $\eta_d = (1 - k^2)^{1/2}$ with fourth-order
asymmetry $\Delta\eta_s > |\Delta\eta_d|$~\cite{Sarma2026,MoitraSodemann2026}.
Parent-derivative VMC benchmarks on detuned Kane--Mele bands
(App.~\ref{app:recchi}) are consistent with the symmetric $O(\delta^2)$ split
while leaving fourth-order asymmetry unresolved on finite tori, and a
pre-projection Schur-relaxed stiffness already captures the bulk of the shift.
At stronger detuning, a sheared $c_\uparrow = c_h = -1$ hole band certified to
keep $\alpha_L \ge 0.12$ on $L \in 4\mathbb Z$ leaves the asymptotic spin class
open ($\eta_s \ge 2$ versus short-range breakdown; App.~\ref{app:records}).

\paragraph*{Orthogonality variance and destruction of metallic order.}
A small rotation of a matched metallic band away from $\mathcal O$ turns
single-particle mismatch into background phase variance that cuts off
long-range magnetic order beyond a finite length scale. For a deformed
down-hole band
$U_h(t) = e^{it H_{\rm rot}} D_\varphi U_\uparrow$ (with Hermitian generator
$H_{\rm rot}$, $W^{dh}_{xy}(0) > 0$, reference hole projector
$P_h = D_\varphi P_\uparrow D_\varphi^\dagger$, and local mismatch density
$n_{\rm mis} = \|(\openone - P_h) H_{\rm rot} P_h\|_F^2 / V > 0$), the
coherence ratio obeys the exact small-$t$ expansion at fixed $V$:
\begin{equation}
  -\log \kappa_{xy}(t) = \tfrac{1}{2}\,t^2 \mathcal V_{xy} + O(t^3),
  \label{eq:orthcost_main}
\end{equation}
where $\mathcal V_{xy} = n_{\rm mis} T(r, L) \ge 0$ factors into the mismatch
density and a generator-dependent background-variance kernel $T(r, L)$. At
$t = 0$ inside $\mathcal O$, exact set-by-set saturation and $SU(2)$ isotropy
of $\langle M_\varphi^2\rangle_\Psi = V + 2S_1$ turn the nested square-lattice
Fermi sea's defect order into N\'eel order with spin-$\tfrac12$ staggered
magnetization $m_{\rm stag} = \sqrt{\tfrac{3}{2} S_1/V^2} = 0.175(3)$ per site
(comparable to Refs.~\cite{Li2013,KanekoEtAl2016} up to the standard
normalization convention). Off $\mathcal O$, as in a rotated next-nearest-neighbor metal, naive Gaussian
truncation of $Q(\lambda)$ misses oscillatory background phases; supporting VMC
benchmarks (App.~\ref{app:recvortex}) observe superlogarithmic growth of the
far-distance plateau $T_{\rm far}(L) \propto L^{\beta_{\rm var}}$
($\beta_{\rm var} > 1$) alongside suppressed $S(\pi, \pi)$ despite a large
alignment gap. Under premise~(P4)'s
double-scaling crossover $t^2 T(r, L) \sim O(1)$ (together with fixed-$t$
remainder control and directional weight comparability, App.~\ref{app:vortices}),
any nonzero misalignment $t \neq 0$ destroys metallic N\'eel order beyond
$\xi \propto t^{-2/\beta_{\rm var}}$.

\subsection{Higgsed \texorpdfstring{$\mathbb Z_2$}{Z2} Ising-center branch: definite-\texorpdfstring{$S^z$}{Sz} BCS states}
\label{sec:isingcentre}

\paragraph*{Exact Ising-center expansion.}
Pair formation breaks particle-number conservation and collapses the
continuous phase-shift symmetry of $w(\theta)$ down to discrete $\mathbb{Z}_2$
Ising corners. Without a fixed electron number, the global shift symmetry
$w(\theta + \alpha\mathbf{1}) = e^{i\alpha(N_{\rm el} - V)} w(\theta)$ of
Eq.~\eqref{eq:wdef} survives only at $\alpha = \pi$, isolating the Ising-corner
configurations $\theta = \pi\mathbf{1}_R$ indexed by subsets
$R \subseteq \Lambda$ of the $V$-site lattice. In terms of the site
defect-parity involution $D_x = (-1)^{n_x - 1}$ of Eq.~\eqref{eq:PG} and its
corner expectations $\omega_R$, both $Z(g)$ and $W_T$ take exact Ising and
Walsh-transform form for \emph{every} many-body state $|\Phi\rangle$, Gaussian
or not (App.~\ref{app:paired}):
\begin{equation}
  \begin{aligned}
    \omega_R &= \Big\langle\Phi\Big|\prod_{x\in R} D_x\Big|\Phi\Big\rangle, \\
    Z(g)
    &= 2^{-V}\sum_{R\subseteq\Lambda} \omega_R\,(1 + g)^{V - |R|}(1 - g)^{|R|} \\
    &= (2\cosh h_{\rm I})^{-V}\sum_{R\subseteq\Lambda} \omega_R\,e^{h_{\rm I}(V - 2|R|)}, \\
    W_T &= 2^{-V}\sum_{R\subseteq\Lambda} (-1)^{|R \cap T|}\,\omega_R,
  \end{aligned}
  \label{eq:isingmain}
\end{equation}
with $g = \tanh h_{\rm I}$. Partial projection thereby maps $Z(g)$ onto the
partition function of classical Ising variables taking values $+1$ outside $R$
and $-1$ inside $R$ in a uniform magnetic field $h_{\rm I}$.

\paragraph*{Spectral pairing and Ising sign law.}
Symmetric spin-conserving paired states obey an exact parity sign law on every
Ising corner weight $\omega_R$. Consider any pure $S^z_{\rm tot}$-conserving
Gaussian state invariant under a site-local symmetry commuting with $D_x$ that
acts as a Nambu particle--hole map---covering singlet or $S^z = 0$ triplet BCS
states with spin-independent hopping, as well as $S^z$-conserving
time-reversal-invariant states. That symmetry pairs every eigenvalue in the
ordered spectrum $0 \le \nu_1 \le \dots \le \nu_{2|R|} \le 1$ of the
$2|R| \times 2|R|$ Nambu correlation matrix restricted to $R$ with $1 - \nu_k$,
analogous to Kramers/Majorana spectral-pairing positivity in determinantal
Monte Carlo~\cite{WuZhang2005,WeiEtAl2016}. One eigenvalue from each pair ($k = 1, \dots, |R|$) then determines the full
corner weight:
\begin{equation}
  \omega_R = (-1)^{|R|}\,u(R), \qquad
  u(R) = \prod_{k=1}^{|R|} (1 - 2\nu_k)^2 \ge 0.
  \label{eq:signlawmain}
\end{equation}
In terms of the fugacity ratio $\zeta = (1 - g)/(1 + g) = e^{-2h_{\rm I}}$ and
the nonnegative Ising polynomial $U(\zeta)$, both $Z(g)$ and $Z_0$ read
\begin{equation}
  \begin{gathered}
    U(\zeta) = 2^{-V}\sum_{R\subseteq\Lambda} u(R)\,\zeta^{|R|}, \\
    Z(g) = (1 + g)^V U(-\zeta), \qquad
    Z_0 = 2^{-V}\sum_{R\subseteq\Lambda} (-1)^{|R|} u(R).
  \end{gathered}
  \label{eq:ising_U_main}
\end{equation}
Across every symmetric spin-conserving paired state (and certain fine-tuned
spin-mixing states retaining the same spectral pairing, App.~\ref{app:paired}),
Eq.~\eqref{eq:ising_U_main} identifies $Z_0$ up to $(2i)^{-V}$ with the
unnormalized partition function of a nonnegative classical weight $u(R)$ at
imaginary Ising field $h_{\rm I} = i\pi/2$, whereas generic spin mixing breaks
this parity protection and makes $\omega_R$ genuinely indefinite.

\paragraph*{Unit-circle zeros, bipartite-chiral duality, and Kramers pairing.}
The nonnegative Ising measure of Eq.~\eqref{eq:signlawmain} obeys an exact
Lee--Yang unit-circle theorem even without any ferromagnetic interaction. Under
the global Shiba duality of Eq.~\eqref{eq:shiba_duality_main}, $u(R)$ equals
the corner weight $\omega_R(\mathcal S\Phi)$ of the Shiba partner
$\mathcal S|\Phi\rangle$; since Sec.~\ref{sec:zeros} confines every zero of
$Z_\Phi(g)$ to $\mathrm{Re}\,g = 0$, the Cayley map sends every root of
$U(-\zeta)$ strictly onto the unit circle $|\zeta| = 1$. Two further exact
identities sharpen this Higgsed $\mathbb Z_2$ branch (App.~\ref{app:paired}):
(i)~on any bipartite-chiral singlet with sublattice sign
$\epsilon_x = \pm 1$ ($\epsilon_T \equiv \prod_{x\in T}\epsilon_x$) whose
occupied projector is invariant under the staggered antiunitary symmetry
$\mathcal J_\epsilon$ (automatic at unique gapped half-filling), all-subset
longitudinal spin correlators lock to defect weights,
$\langle\prod_{x\in T} 2S^z_x\rangle_\Psi = \epsilon_T W_T/W_\emptyset$, while
$S^z$-basis probabilities obey $p(\sigma) = 2^{-V}\omega_{R(\sigma)}/Z_0$
(where $R(\sigma) = \{x \in \Lambda : \epsilon_x \sigma_x = -1\}$), expressing diagonal
Shannon and R\'enyi-$2$ entropies directly in terms of $\omega_R$; and (ii)~on
Kramers-paired $\mathcal O^P$ BCS states with occupied Nambu isometry
$\mathcal W_{\rm N}$ and site-diagonal weight matrix
$D(z) = \openone_2 \otimes \mathrm{diag}(z_1, \dots, z_V)$ (in Shiba blocks),
the spin-basis generating polynomial $q(z)$ satisfies the exact square identity
$q(z)^2 = \det(\mathcal W_{\rm N}^\dagger D(z) \mathcal W_{\rm N}) \ge 0$ for
all $z \in \mathbb R^V$, even at $\dim G_{\rm IGG} = 0$.

\paragraph*{Odd-cell parity and period-two order.}
In one dimension with a single site per unit cell, the odd fermion parity of
singly occupied sites generically locks the defect gas into long-range
period-two order. Every singly occupied cell carries odd parity, so the
single-occupancy fermionic matrix-product-state transfer map $E_s$ across one
site anticommutes with bond parity and has a reflection-symmetric spectrum,
$\mathrm{spec}\,E_s = -\mathrm{spec}\,E_s$~\cite{BultinckEtAl2017}. For finite-range $S^z_{\rm tot} = 0$ paired rings with coprime pairing step
lengths (greatest common divisor $d_{\rm pair} = 1$), the minimal transfer map
$E_{s,\min}$ is unconditionally irreducible; under generic open-chain
positivity, Perron-overlap, and spectral-gap dominance ($\rho_{\rm comp} < \rho_E$,
comparing the complementary-sector spectral radius $\rho_{\rm comp}$ against
the leading radius $\rho_E$ of $E_{s,\min}$; proved analytically at range $1$
and checked up to range $7$, App.~\ref{app:paired}), even rings exhibit
long-range period-two defect order whenever the alternating staggered-eigenvalue
amplitude $\beta_{\rm stag} \neq 0$---providing
an algebraic counterpart to the
Lieb--Schultz--Mattis obstruction against a unique trivial symmetric
paramagnet---whereas even-parity two-site unit cells evade the parity
reflection and admit short-range defects.

\subsection{Spin-mixing \texorpdfstring{$(S^2)^V$}{(S2)V} and Majorana-BdG branch}
\label{sec:paired}
\phantomsection\label{sec:macedo}%

\paragraph*{Class-$\mathrm{AII}$/$\mathrm{DIII}$ bounds, Rashba drift, and chiral obstructions.}
Once $S^z_{\rm tot}$ conservation breaks---with or without pairing---the spin
Husimi manifold expands from equatorial circles $(S^1)^V$ to full Bloch spheres
$(S^2)^V$ with $\pi_1(S^2) = 0$, removing scalar vortices while preserving
class-$\mathrm{AII}$/$\mathrm{DIII}$ quaternionic positivity, inverse-Gram
trace bounds, and the universal defect-domination bound
$\|\langle\boldsymbol\sigma_x\boldsymbol\sigma_y^T\rangle_c\|_{\rm op} \le W(x, y)/W_\emptyset$
(Apps.~\ref{app:zeros} and~\ref{app:paired}). On the Rashba-perturbed
Kane--Mele benchmark ($\lambda_{\rm SO} = 0.2$, checked via VMC for
$\lambda_R \le 0.45$ and Fredholm grids through $\lambda_R \le 0.577$), time
reversal preserves the $\mathbb Z_2$ Fredholm vortex
parity across the gapped phase, while supporting finite-size VMC benchmarks
(Apps.~\ref{app:paired} and~\ref{app:records}) observe opposite drift in
$\eta_d$ and $\eta_s$ with $\lambda_R$ resembling an $O(\lambda_R^2)$ stiffness
shift on finite tori while leaving the $L \to \infty$ flow open. In chiral spin-mixing regimes, an explicit $C_{\rm tot} = +2$
spin-mixing Slater counterexample projects onto polarized or row-GHZ states
rather than a chiral spin liquid, confirming that total Chern number alone does
not ensure chiral spin-liquid order once $S^z_{\rm tot}$ breaks
(App.~\ref{app:records}).

\paragraph*{Exact Kitaev honeycomb benchmark.}
Kitaev's honeycomb model provides an exact two-dimensional realization of the
$\mathbb{Z}_2$ Ising center in which maximal charge-defect order coexists with
ultra-short-range spins. The four Majorana operators per site~\cite{Kitaev2006}---three $\mathbb{Z}_2$
bond Majoranas $b^a_x$ and one itinerant Majorana---embed into spin-$\tfrac12$
fermions so that the exact ground state equals the Gutzwiller projection of a
paired, spin-mixing Gaussian state~\cite{BurnellNayak2011,MisawaIdo2026,Kaneko2026}, with $D_x$ enforcing
the local $\mathbb{Z}_2$ gauge constraint (Apps.~\ref{app:paired}
and~\ref{app:recpaired}). Every proper nonempty subset $R \subset \Lambda$ cuts
at least one bond operator $i b^a_x b^a_y = \pm 1$, so all intermediate corner
weights vanish identically ($\omega_R = 0$ for $\emptyset \neq R \neq \Lambda$),
leaving only $\omega_\emptyset = 1$ and the total fermion parity
$\omega_{\Lambda} = \Pi_{\rm tot} = \pm 1$ (small flux-free tori at $V = 8, 12$
carry $\Pi_{\rm tot} = -1$ and $Z_0 = 0$). In the physical $\Pi_{\rm tot} = +1$
sector on even $V$, Eq.~\eqref{eq:isingmain} yields $W_T/W_\emptyset = 1$ for
every even subset $T$ and
\begin{equation}
  \begin{gathered}
    \frac{Z(g)}{Z_0} = \frac{(1 + g)^V + (1 - g)^V}{2}, \\
    a_k = \tan^2\!\frac{(2k + 1)\pi}{2V}
    \qquad \Big(k = 0, \dots, \frac{V}{2} - 1\Big),
  \end{gathered}
  \label{eq:kitaevmain}
\end{equation}
reproducing the $a_{\min} = \tan^2[\pi/(2V)] \propto V^{-2} = L^{-4}$
pinching benchmark of Sec.~\ref{sec:zeros}. Yet projected spin correlations
vanish strictly beyond nearest neighbors~\cite{BaskaranMandalShankar2007}
(while open gauge strings obey exact bond-product expectations,
App.~\ref{app:paired}): here maximal defect order reflects the exact
$\mathbb{Z}_2$ gauge constraint rather than magnetic ordering, complementing
the exact finite-$g$ collapse of topological entanglement entropy established
in Sec.~\ref{sec:spinend} and App.~\ref{app:paired}.

\paragraph*{Projection-driven transition and dual flux gap on the Mac\^edo path.}
Gutzwiller projection alone can also drive a bulk topological transition along
a uniformly gapped path of paired, spin-mixing Gaussian states. Mac\^edo
\emph{et al.}~\cite{Macedo2025} constructed a square-lattice four-Majorana
Hamiltonian interpolating between two Hamiltonians individually composed of
commuting dimer terms,
\begin{equation}
  H(s) = (1 - s)H_0 + s H_1 + \alpha s(1 - s)\delta H,
  \qquad 0 \le s \le 1,
  \label{eq:macedo_H}
\end{equation}
where $H_0$ pairs Majoranas across nearest-neighbor bonds, $H_1$ pairs the four
Majoranas on each site into on-site dimers, and $\delta H$ adds an
even-sublattice coupling at $\alpha = 4$ so that the parent ground state
$|\Phi(s)\rangle$ maintains a uniform single-particle gap above $0.63$
(minimum $0.6338$ near $s = 0.39$) across $0 \le s \le 1$. Projection maps $s = 0$ to Wen's $\mathbb{Z}_2$ plaquette spin
liquid~\cite{Wen2003} (topological entanglement entropy $\log 2$) and $s = 1$
to a trivial polarized product state, driving a bulk transition analogous to
the deformed toric code~\cite{TrebstEtAl2007}. Although spin mixing breaks the
alternating sign law of Eq.~\eqref{eq:signlawmain}---exact $4 \times 4$
enumeration already finds isolated negative corner weights $\omega_{s,R} < 0$
before a generic chemical-potential perturbation $\mu_{\rm ch} \neq 0$ makes
the Ising sum strongly indefinite (App.~\ref{app:paired})---grouping an
even-$L$ torus into alternating diagonals $A_j$ ($r_x + r_y = 2j$) and $B_j$
($r_x + r_y = 2j + 1$) splits $H(s)$ into components conserving down-spin
parity across consecutive $B_j$ diagonals. A sum over the $A_j$ spins yields a
nonnegative transfer kernel $K_s = K_{s,+} \oplus K_{s,-}$ alongside the
Ising-center sum:
\begin{equation}
  Z_0(s)
  = 2^{-V}\sum_{R\subseteq\Lambda} \omega_{s,R}
  = \mathrm{Tr}\!\big(K_s^{L/2}\big).
  \label{eq:macedo_dual_Z0}
\end{equation}
Here $K_{s,-}$ threads one $\mathbb{Z}_2$ magnetic flux through the torus
cycle, setting the flux free-energy cost
$\Delta\mathcal{F}_m = -\log[\mathrm{Tr}(K_{s,-}^{L/2})/\mathrm{Tr}(K_{s,+}^{L/2})]$,
while a defect on $A_j$ flips mode parity and switches between $K_{s,+}$ and
$K_{s,-}$. On an infinite cylinder with even relative parities and primitive
$K_{s,+}$, the defect weight between $x \in A_j$ and $y \in A_{j+k}$
($k \ge 1$) obeys
\begin{equation}
  \frac{W(x, y)}{W_\emptyset} \le e^{-k\,\rho(s) + o(k)}, \qquad
  \rho(s) = \log\!\left(\frac{\lambda_+}{\lambda_-}\right),
  \label{eq:macedomain}
\end{equation}
with spectral radii $\lambda_\pm$ of $K_{s,\pm}$ (saturating to a positive
multiple of $e^{-k\rho(s)}$ when $K_{s,-}$ is primitive,
$0 < \lambda_- < \lambda_+$, and both parity-flip defect kernels
$K^d_{+-}, K^d_{-+}$ are nonzero, App.~\ref{app:paired}), locking spatial
defect decay directly to the magnetic-flux tension $\Delta\mathcal{F}_m$.

\paragraph*{Transition window, dual order parameters, and Ising-center wall.}
Cylinder transfer matrices ($L = 4, 6, 8$) and torus VMC ($L = 8, 12, 16$)
bracket this projection-driven transition to $0.16 \lesssim s_c \lesssim 0.18$
(detailed finite-size data in App.~\ref{app:recpaired}). Across this window,
the cylinder gap $\rho(s)$ agrees closely with direct spatial defect-decay
fits, collapsing with width for $s \le 0.16$ and saturating to a
width-independent gap for $s \ge 0.22$. On tori, the flux cost
$\Delta\mathcal{F}_m$ vanishes with $L$ below $s_c$ and grows steadily above
it, mirrored by the four-sector projected Gram top eigenvalue crossing from $1$
(fourfold topological degeneracy) toward $4$ (polarized) and a sharp jump in
the Fredenhagen--Marcu electric-string endpoint
ratio~\cite{FredenhagenMarcu1986,GregorHuseMoessnerSondhi2011,XuPollmannKnap2025}.
Opposite sides of $s_c$ are thus diagnosed numerically by dual order parameters
of the same projected norm: vanishing $\mathbb{Z}_2$ magnetic-flux tension and
charge-defect order for $s < s_c$, versus electric-string order and flux
confinement for $s > s_c$. Symmetry of the diagonal transfer chain points to
two-dimensional Ising universality~\cite{CastelnovoChamon2008}, although
neither Kramers--Wannier duality nor the critical exponents are proved
analytically here. Crucially, this singularity occurs along $s$ strictly at
$g = 0$ rather than in fugacity $g$ at fixed $s$, preserving
Sec.~\ref{sec:zeros}'s finite-$g$ analyticity while exposing the signed
Ising-center barrier that separates one-body orbit classification from general
$\mathbb Z_2$ sums~\cite{Petrica2026ComplexityCircuits}.

\subsection{Unified master phase table and transition taxonomy}
\label{sec:endpointtable}

\paragraph*{Operational alignment regimes and inheritance verdicts.}
Every balanced spin-conserving Slater state is organized by its alignment
between up-spin and down-hole bands into four operational regimes---bounded
tilt-matched ($\hat{\mathcal O}$), bounded conjugate-matched
($\hat{\mathcal O}^*$), remaining gapped alignment ($\liminf_L \alpha_L > 0$),
and gapless alignment ($\liminf_L \alpha_L = 0$)---plus an unbounded-tilt
stratum (App.~\ref{app:classification}, Table~\ref{tab:strata}). A direct
comparison of projected spins ($\chi = \pi/2$) with $g = 0$ charge defects
($\chi = 0$) assigns each regime an inheritance verdict in Table~\ref{tab:endpoint}:
\emph{kept} unconditionally on bounded $\hat{\mathcal O}$ (e.g., Kane--Mele in
Row~3, which turns a gapped parent into a $1/r$ critical spin state),
\emph{shifted} under algebraic decay of $\kappa_{xy}$, \emph{lost} under faster
decay from alignment nodes, Berry-free spin vortices, misalignment variance, or
loop merging, or \emph{Open} where strong-coupling asymptotics remain
unresolved. Pre-projection kinematics settles bounded $\hat{\mathcal O}$ and
topological alignment nodes unconditionally, while the vortex and
lattice-symmetry data of Secs.~\ref{sec:premises}--\ref{sec:spinreading}
resolve off-matched regimes; every verdict is invariant under uniformly bounded
real tilts and total particle--hole conjugation (Apps.~\ref{app:classification}
and~\ref{app:records}; companion $O(V^3)$ detection pipeline in
Ref.~\cite{Petrica2026ComplexityCircuits}).

\begin{table*}[tbp]
\caption{Unified $g = 0$ input-to-endpoint phase classification in $1\mathrm{D}$
and $2\mathrm{D}$ across spin-conserving Slater (Rows~1a--9, connected-component
$\mathrm{Lie}(G_{\rm IGG}(H_{\rm flat}))=\mathfrak{u}(1)$
or $\mathfrak{su}(2)$), definite-$S^z$ paired BCS (Rows~10--12, $\ker\mathcal C_{\tau\tau}=0$
and symmetry-locked/bipartite-chiral paired families),
and spin-mixing Slater/BdG (Rows~13--15, $(S^2)^V$/Majorana) parents.
\emph{Classes:} $\mathrm{O}$ ordered, $\mathrm{P}(\eta)$ critical, $\mathrm{SR}$
short range; ``gapped'' denotes $\liminf_L\alpha_L>0$. \emph{Basis codes:}
\textbf{E} exact theorem, \textbf{C} certified bound,
\textbf{FT}(P$n$) field theory under Sec.~\ref{sec:premises}, \textbf{N}
finite-size numerics (App.~\ref{app:records}), \textbf{Open} asymptotic limit
unresolved.}
\label{tab:endpoint}
\begin{ruledtabular}
{\scriptsize\renewcommand{\arraystretch}{0.92}\setlength{\tabcolsep}{3pt}%
\begin{tabular}{@{}lp{4.30cm}p{2.05cm}p{1.95cm}p{2.25cm}p{1.45cm}p{4.20cm}@{}}
\# & Input regime & Example & Defects ($\chi{=}0$) & Spins ($\chi{=}\pi/2$) & Verdict & Basis \\
\hline
1a & Gapped $C{=}0$, 1 band/spin, no Berry ($\mathcal O$) &
  dimerized ring & $\mathrm{SR}$ & $\mathrm{SR}$ & kept &
  \textbf{C} (compact deg.-1 1D); \textbf{Open} (2D) + \textbf{N} \\
1b & Gapped $C{=}0$ bilayer vs.\ hopping $t_\perp$ ($\mathcal O$) &
  coupled QWZ & $\mathrm{P}(1){\to}\mathrm{SR}$ (FT) & $=$ defects & kept &
  \textbf{E} ($t_\perp{=}0$ factor) + \textbf{FT}(P1,P2); \textbf{C} (uniform zero-free gap, $\inf_L a_{\min}{>}0$ at $M{=}1, t_\perp{\ge}1.53$); \textbf{Open} \\
2 & Gapped $C{=}0$, Berry $m{\ge}3$, $\eta_R{<}m^2/4$ (off $\hat{\mathcal O}$, gapped) &
  2D ionic & $\mathrm{P}(\eta)$ & Open ($\Delta_s{=}4$) & Open &
  \textbf{E} ($m_s{=}1$) + \textbf{C} (align.) + \textbf{FT}(P1,P1$'$) + \textbf{N} \\
3 & $|C|{=}1$, $c_\uparrow{=}c_h$ (matched $\mathcal O$ or bounded $\hat{\mathcal O}$) &
  Kane--Mele & $\mathrm{P}(1)$ & $\mathrm{P}(1)$ & kept &
  \textbf{E} (match, pinch) + \textbf{FT}(P1,P2) + \textbf{N} \\
4a & $|C|{\ge}2$, $c_\uparrow{=}c_h$, single sector ($\mathcal O$) &
  $C{=}2,3$ bands & $\mathrm{P}(\frac{3}{|C|+2})$ & $=$ defects & kept &
  \textbf{E} (match, pinch) + \textbf{FT}(P2,P3) + \textbf{N} \\
4b & $|C|{\ge}2$, $c_\uparrow{=}c_h$ (off $\hat{\mathcal O}$, gapped) &
  detuned $C{=}2$ & $\mathrm{P}(\frac{1}{|C|}{-}\delta_{\rm exp})$ (lead.) & $\mathrm{P}(\frac{1}{|C|}{+}\delta_{\rm exp})$ (lead.) & shifted (Open) &
  \textbf{E} (index) + \textbf{FT}(P2--P4; lead.\ order) + \textbf{N} ($L{\le}14$); \textbf{Open} \\
5a & $|C|{=}1$, $c_\uparrow{=}c_h$, detuning $\delta$ / LLL mismatch $k$ &
  detuned KM / LLL & $\mathrm{P}(1{-}\delta_{\rm exp})$ (lead.) & $\mathrm{P}(1{+}\delta_{\rm exp})$ (lead.) & shifted (FT) &
  \textbf{E} (index) + \textbf{FT}(P2,P4; lead.\ order; $O(k^4)$ asym.) + \textbf{N} ($L{\le}24$) \\
5b & $|C|{=}1$, $c_\uparrow{=}c_h{=}-1$, strong shear (gapped) &
  sheared hole & $\mathrm{P}(\eta_d)$ & Open ($\eta_s{\ge}2$ cand.) & Open &
  \textbf{C} ($\alpha_L{\ge}0.12$) + \textbf{FT}(P2,P4) + \textbf{N}; \textbf{Open} \\
6a & Unequal Chern $c_\uparrow{\neq}c_h$ (nodes) &
  spinful Haldane & $\mathrm{P}(\eta)$ & $\mathrm{SR}$, chiral & lost &
  \textbf{E} ($O(1/L)$ nodes) + \textbf{FT}(P2) + \textbf{N} \\
6b & $q_{\rm rel}{=}0$, chiral-winding mismatch (nodes, $t_y$) &
  2D shifted SSH & $\mathrm{O}$ ($t_y{=}0$, intra-row); Open & $\mathrm{SR}$ ($S^{+-}$); Open & lost ($t_y{=}0$) &
  \textbf{E} ($O(1/L)$ nodes; atomic-dimer intra-row GHZ); 2D \textbf{Open} \\
7 & 2D Fermi surface (matched $\mathcal O$) &
  nested square & $\mathrm{O}$ & $\mathrm{O}$ (N\'eel) & kept &
  \textbf{E} (match) + \textbf{FT}(P0) + \textbf{N} ($L{\le}128$) \\
8 & 2D Fermi surface (off $\hat{\mathcal O}$, gapped) &
  rotated NNN & $\mathrm{O}$ & $\mathrm{SR}$ beyond $\xi$ & lost &
  \textbf{E} (gap, cost) + \textbf{FT}(P0,P4) + \textbf{N} ($L{\le}32$) \\
9 & 2D Dirac points (matched $\mathcal O$) &
  $\pi$-flux, honey. & $\mathrm{P}$, $\eta$ Open & $=$ defects & kept &
  \textbf{E} (match, $N{=}2$ lock) + \textbf{FT}($1/N$) + \textbf{N} ($L{\le}64$) \\
\hline
10 & Paired BCS on bounded $\hat{\mathcal O}^P$ ($\mathcal J_s$-locked) &
  Kramers $\mathcal O^P$ & $\mathrm{O}/\mathrm{P}/\mathrm{SR}$ & $\asymp$ defects (rot.; $=$ if bal.) & kept &
  \textbf{E} (Eq.~\eqref{eq:thetaLYmain}, $L_{xy}{=}b_{xy}$, Kramers $q^2{=}\det$); no ord.-def.\ SR $\mathbb Z_2$ SL \\
11 & Paired BCS, $\mathcal J_\epsilon$-inv.\ bipartite chiral singlet &
  bipartite RVB & sign-free Ising & $\langle\prod_T 2S^z\rangle$ ${=}\,\epsilon_T W_T/W_\emptyset$ & locked ($S^z$) &
  \textbf{E} (sign law, $|\zeta|{=}1$, all-subset $S^z$ duality) \\
12 & 1D finite-range $S^z{=}0$ ring ($d_{\rm pair}{=}1$, $\rho_{\rm comp}{<}\rho_E$) &
  odd-cell BCS & $\mathrm{O}$; period-2 iff $\beta_{\rm stag}{\neq}0$ & $\kappa^P{\le}1$ & constrained &
  \textbf{E} (odd-cell fMPS, pos.\ norm/overlap) + \textbf{N} ($r_{\max}{\le}7$) \\
13 & Spin-mixing class~AII ($\lambda_R{\neq}0$; $\lambda_{\rm SO}{=}0.2$) &
  Rashba KM & $\mathrm{P}(\eta_d)$ (fin.\ $L$) & $\mathrm{P}(\eta_s)$ (fin.\ $L$) & Open &
  \textbf{E} (AII trace) + \textbf{N} ($\lambda_R{\le}0.45$ VMC, ${\le}0.577$ grid, $V{\le}450$); \textbf{Open} \\
14 & Spin-mixing Majorana $\mathbb Z_2$ gauge state &
  Kitaev honey. & $\mathrm{O}$ ($a_{\min}{\propto}V^{-2}$) & ultra-$\mathrm{SR}$ ($\mathbb Z_2$ SL) & lost (gauge) &
  \textbf{E} ($Z(g)$, exact $\rho_A(g)$, $\gamma_n(g{>}0){\to}0$, strings) \\
15 & Gapped Majorana $\mathbb Z_2$ path vs.\ $s$ &
  Mac\^edo path & $\mathrm{O}{\to}\mathrm{SR}$ & $\mathbb Z_2$ SL ${\to}$ pol. & transition &
  \textbf{E} (dual gap $\rho(s)$) + \textbf{N} ($0.16{\lesssim}s_c{\lesssim}0.18$); signed \textbf{Open} \\
\end{tabular}}
\end{ruledtabular}
\end{table*}

\paragraph*{Unified synthesis and two-way transition taxonomy.}
Projected $g = 0$ phase transitions across the $U(1)$, $\mathbb Z_2$, and
$(S^2)^V$ branches divide physically into two distinct mechanisms:
\emph{parent-space transitions}, where the unprojected mean-field gap closes
(as at the Haldane mass transition $M = M_c$, the Rashba Kane--Mele gap closing
$\lambda_R^c$, or the $p + ip$ boundary $\mu_c$) and transfers a singularity
into $|\Psi\rangle$; and purely \emph{projection-driven transitions}, where the
mean-field Hamiltonian $H_{\rm MF}(s)$ stays uniformly gapped while the
projected state crosses an infrared threshold of the defect-gas field theory.
Table~\ref{tab:endpoint} compiles these regimes across all four spin-$\tfrac12$
Gaussian parent classes into a single one- and two-dimensional phase diagram,
explicitly separating unconditional kinematic theorems from effective-theory
predictions, finite-size numerical diagnostics, and unresolved \emph{Open}
verdicts. Concrete fixed-gap projection-driven routes include the $m = 2$
vortex threshold $\eta_R = \eta_c$ and coupled QWZ bilayer tuning $t_\perp$ in
spin-conserving Slater states and the numerically inferred closing of the
cylinder parity gap $\rho(s)$ and torus flux cost $\Delta\mathcal F_m$ on the
Mac\^edo path in Majorana-BdG states,
while an effective $\mathbb Z_2$ domain-wall tension threshold $\sigma_{\rm dw} = \sigma_c$
in paired BCS states and finite-size Rashba drift inside gapped Kane--Mele bands
stand as candidate mechanisms without established fixed-gap thermodynamic paths
(Obs.~\ref{prop:arrowB_arrowE}, App.~\ref{app:vortices}).
Section~\ref{sec:wen_psg} next confronts this unified defect-gas classification
directly with Wen's projective symmetry group framework.

\section{Reconciliation with Wen's projective symmetry group classification}
\label{sec:wen_psg}

Wen's projective symmetry group (PSG) framework classifies symmetric
spin-$\tfrac12$ parton mean-field states by their invariant gauge group
$G_{\rm IGG} \in \{\mathrm{SU}(2), U(1), \mathbb{Z}_2\}$ and projective lattice
symmetry representations~\cite{Wen2002}. Every PSG label is assigned
before Gutzwiller projection, however, so two ans\"atze sharing the same
$G_{\rm IGG}$ can still project into entirely different spin phases at
$g = 0$---from deconfined spin liquids to trivial paramagnets or ordered
magnets. This section bridges
Wen's framework with the $\mathrm{SU}(2)_{\rm defect}^V$ defect-gas field
theory of Eq.~\eqref{eq:peter_weyl_master}, identifying which parts of the PSG
classification are fixed unconditionally by parent kinematics, which face exact
microscopic obstructions after projection, and where thermodynamic
deconfinement remains open.

\subsection{Continuous gauge structure of the parent}
\label{sec:wen_igg}

\paragraph*{Defect-gas stiffness kernel and $\mathrm{Lie}(G_{\rm IGG})$.}
Continuous parton gauge symmetries manifest directly as flat directions of the
defect-gas effective action around the identity. In the
$\mathrm{SU}(2)_{\rm defect}^V$ Peter--Weyl formulation of Sec.~\ref{sec:Fdef},
a site-dependent Hermitian generator
$T[\mathbf a] = \sum_{x=1}^V \mathbf a_x \cdot \boldsymbol\tau_x$ leaves the
unprojected parent $|\Phi\rangle$ invariant up to a global phase if and only if
its variance vanishes, placing $\mathbf a$ in the nullspace
$\ker\mathcal C_{\tau\tau} = \mathrm{Lie}(G_{\rm IGG}(H_{\rm flat}))$ of the connected
charge-pseudospin covariance matrix [Eq.~\eqref{eq:ker_igg},
App.~\ref{app:functional}]. Spatially modulated $\mathbf a_x$ capture
both uniform and staggered gauge transformations across canonical
square-lattice Wen PSG benchmarks~\cite{Wen2002} (App.~\ref{app:records}):
\begin{equation}
  \dim\ker\mathcal C_{\tau\tau} =
  \begin{cases}
    3, & \mathrm{SU2Bn0}\;(\mathrm{SU}(2)), \\
    1, & \mathrm{U1Cn01n}\;(U(1)), \\
    0, & \mathrm{Z2Azz13},\,\text{paired dimers}\;(\mathbb Z_2).
  \end{cases}
  \label{eq:wen_igg_bench}
\end{equation}
This quadratic-saddle identity detects only continuous Lie-algebra stabilizers;
it is blind to the distinction between a discrete $\mathbb Z_2$ center and a
trivial gauge group. In particular, Wen's nodal $\mathrm{Z2Azz13}$ state
[Eq.~(86) of Ref.~\cite{Wen2002}], gapped non-bipartite $\mathbb Z_2$ singlets,
and weakly coupled paired dimers all share $\dim\ker\mathcal C_{\tau\tau} = 0$
and can all exhibit negative odd-subset Ising-center weights such as
$\omega_{R_\triangle} < 0$ on three-site triangles. A sharper post-projection
invariant is therefore needed to separate a candidate odd $\mathbb Z_2$ spin
liquid from a trivial short-range paramagnet.

\subsection{Bipartite \texorpdfstring{$A$--$B$}{A-B} obstructions and gaplessness}
\label{sec:wen_marshall}

\paragraph*{Inter-sublattice Marshall-sign Bargmann obstruction.}
Strictly inter-sublattice ($A$--$B$-only) spin-singlet ans\"atze on a bipartite
lattice face an exact microscopic obstruction against generating the local
vison $\pi$-flux phase expected of an odd $\mathbb Z_2$ spin liquid
(characterized by anticommuting vison translations $T_x T_y = -T_y T_x$).
Consider any family of spin-singlet mean-field Hamiltonians on a bipartite
lattice with strictly $A$--$B$ hopping and pairing (complex bonds allowed, zero
on-site and intra-sublattice terms) and unique gapped filling, differing only
by four cumulative or sequential $\mathbb Z_2$ bond-sign insertions that place
vison branch cuts on four quadrants $Q_0, Q_1, Q_2, Q_3$ encircling a site
$x_0$ (in any order, including both cyclic $(Q_0, Q_1, Q_2, Q_3)$ and the
inversion-paired sequence $(Q_0, Q_1, Q_3, Q_2)$ of Sec.~\ref{sec:wen_vison}). Let
$|\Psi_a\rangle = P_G|\Phi_a\rangle/\|P_G|\Phi_a\rangle\|$ ($a = 0, 1, 2, 3$)
denote the corresponding normalized projected states. Under the staggered
down-spin Shiba transformation (Sec.~\ref{sec:isingcentre},
App.~\ref{app:paired}), every $S^z = 0$ projected basis amplitude of
$|\Psi_a\rangle$ carries the same Marshall sign pattern (up to one global phase
per state) with normalized nonnegative moduli $\sqrt{2^{-V}\omega^a_R/Z_0^a} \ge 0$
and a strictly positive shared N\'eel anchor $\omega^a_\emptyset = 1$. After
fixing a common global phase convention, every pairwise overlap is strictly
positive, so the gauge-invariant four-quadrant Bargmann product obeys
$B_{\rm vison}(x_0) > 0$ and its sign
$\mathfrak b_{\rm vison}(x_0) \equiv B_{\rm vison}(x_0)/|B_{\rm vison}(x_0)|$
is pinned unconditionally to $+1$ (Thm.~\ref{thm:wen_psg_obstructions},
App.~\ref{app:paired}):
\begin{equation}
  \begin{gathered}
    B_{\rm vison}(x_0)
    = \langle\Psi_0|\Psi_1\rangle\langle\Psi_1|\Psi_2\rangle
      \langle\Psi_2|\Psi_3\rangle\langle\Psi_3|\Psi_0\rangle > 0, \\
    \mathfrak{b}_{\rm vison}(x_0) = +1.
  \end{gathered}
  \label{eq:marshall_bargmann}
\end{equation}
Unitary sublattice chiral symmetry $\Sigma_z H \Sigma_z = -H$ also reverses
band energies and forces the total occupied Nambu Chern number to vanish,
$C_{\rm Nambu} = 0$, whenever such an $A$--$B$ singlet is gapped. Strictly
inter-sublattice bipartite singlets therefore cannot produce the local
$\mathfrak b_{\rm vison} = -1$ vison $\pi$-flux signature (although local loop
positivity alone does not determine whether the projected state is ordered,
critical, or confined).

\paragraph*{Bipartite $\mathrm{Z2A}$ gaplessness and $\mathrm{Z2B}$ contrast.}
Strictly inter-sublattice couplings also constrain which symmetric bipartite
$\mathbb Z_2$ ans\"atze can even open a mean-field gap. Write the Nambu link
matrix in Wen's Pauli basis $\rho_{0,1,2,3}$ (distinct from the site
charge-pseudospin generators $\boldsymbol\tau_x$) as
$u_{ij} = i\chi^0_{ij}\rho_0 + \boldsymbol\chi_{ij}\cdot\boldsymbol\rho$, where
$\chi^0_{ij}$ is the imaginary bond hopping (not a chemical potential, since an
on-site term $a_0^3\rho_3$ violates the $A$--$B$-only restriction). On a
translation-invariant one-site-per-unit-cell square-lattice $\mathrm{Z2A}$
singlet with strictly odd-sublattice ($A$--$B$) links and zero on-site terms,
the $2\times 2$ Nambu Bloch matrix
$H(\mathbf k) = h_0(\mathbf k)\rho_0 + \mathbf h(\mathbf k)\cdot\boldsymbol\rho$
obeys $h_0(0, 0) = 0$ and $\mathbf h(\pi/2, \pi/2) = \mathbf 0$. Along the
Brillouin-zone diagonal $\mathbf k = (t, t)$ ($t \in [0, \pi/2]$), the
continuous determinant $D(t) = h_0(t, t)^2 - \|\mathbf h(t, t)\|^2$ satisfies
$D(0) \le 0$ and $D(\pi/2) \ge 0$, so the intermediate value theorem forces an
exact gap closing $D(t_*) = 0$ even when $\chi^0 \neq 0$
(Thm.~\ref{thm:wen_psg_obstructions}, App.~\ref{app:paired}). On two-site
magnetic-cell $\pi$-flux $\mathrm{Z2B}$ bipartite ans\"atze (where spinon
translations anticommute), numerical sampling likewise finds gapless spectra
whenever $\chi^0 = 0$, whereas nonzero $\chi^0 \neq 0$ yields gapped
$C_{\rm Nambu} = 0$ bipartite singlets on finite grids
(App.~\ref{app:records}).

\subsection{Non-bipartite vison test and trivial dimer controls}
\label{sec:wen_vison}

\paragraph*{Post-projection inversion-paired vison identity.}
Non-bipartite couplings lift the Marshall-sign obstruction and allow
Gutzwiller projection itself to produce an exact $\mathfrak b_{\rm vison} = -1$
loop sign whenever time reversal, site-centered inversion, opposite
modified-inversion parities ($\tilde\eta_2 = -\tilde\eta_0$), and nonvanishing
overlaps ($u, v \neq 0$) hold. Let
$\mathcal I$ denote site-centered inversion about $x_0$, which exchanges
opposite quadrants ($Q_0 \leftrightarrow Q_2$ and $Q_1 \leftrightarrow Q_3$),
and let $G_{x_0} = (-1)^{n_{x_0}}$ denote the central-site $\mathbb Z_2$ gauge
flip. Cumulative quadrant flips in the inversion-paired order
$(Q_0, Q_1, Q_3, Q_2)$ generate four chronological parent Hamiltonians
$H_0(\emptyset), H_1(Q_0), H_2(Q_0 \cup Q_1), H_3(Q_0 \cup Q_1 \cup Q_3)$ and
normalized \emph{projected} ground states $|\Psi_0\rangle, \dots, |\Psi_3\rangle$.
On any gapped spin-singlet ansatz invariant under time reversal and
$\mathcal I$, ordinary inversion $\mathcal I$ preserves $H_0$, while the
combined operator $\tilde{\mathcal I} \equiv G_{x_0}\mathcal I$ commutes with
$P_G$, preserves $H_2$, and intertwines $H_1$ with $H_3$
($\tilde{\mathcal I} H_1 \tilde{\mathcal I}^{-1} = H_3$). Time reversal keeps
all overlaps real, and fixing real phase conventions sets
$|\Psi_3\rangle = \tilde{\mathcal I}|\Psi_1\rangle$. Crucially, while
$G_{x_0}$ does not act as $-1$ on an unprojected parent $|\Phi_a\rangle$ (where
empty and doubly occupied states on $x_0$ carry $+1$), single occupancy after
projection ($n_{x_0} = 1$) enforces $G_{x_0}|\Psi_a\rangle = -|\Psi_a\rangle$,
making $|\Psi_0\rangle$ an eigenstate of $\tilde{\mathcal I}$ as well
($\tilde{\mathcal I}|\Psi_0\rangle = -\mathcal I|\Psi_0\rangle$).
Whenever $|\Psi_0\rangle$ and $|\Psi_2\rangle$ carry opposite
$\tilde{\mathcal I}$-parities
($\tilde{\mathcal I}|\Psi_0\rangle = \tilde\eta_0|\Psi_0\rangle$,
$\tilde{\mathcal I}|\Psi_2\rangle = \tilde\eta_2|\Psi_2\rangle$,
$\tilde\eta_0\tilde\eta_2 = -1$) and the adjacent overlaps
$u \equiv \langle\Psi_0|\Psi_1\rangle$ and
$v \equiv \langle\Psi_1|\Psi_2\rangle$ are nonzero, inner-product invariance of
the orthogonal involution $\tilde{\mathcal I}$ forces
(Thm.~\ref{thm:wen_psg_obstructions}, App.~\ref{app:paired})
\begin{equation}
  \begin{split}
    B_{\rm vison}^{\rm inv}(x_0)
    &= \langle\Psi_0|\Psi_1\rangle\langle\Psi_1|\Psi_2\rangle
       \langle\Psi_2|\Psi_3\rangle\langle\Psi_3|\Psi_0\rangle \\
    &= -u^2 v^2 < 0,
  \end{split}
  \label{eq:inversion_vison}
\end{equation}
yielding $\mathfrak{b}_{\rm vison} = -1$ at every system size $L$ for which
these parity and nonvanishing-overlap conditions hold (realized on an explicit
non-bipartite family in Apps.~\ref{app:paired} and~\ref{app:records}).

\paragraph*{Real non-bipartite trivial dimer control.}
Conversely, neither $\dim\ker\mathcal C_{\tau\tau} = 0$ nor signed odd-subset
Ising-center weights ($\omega_{R_\triangle} < 0$) suffice to indicate a
deconfined odd $\mathbb Z_2$ spin liquid. A decoupled paired dimer covering
factorizes $Z(g)$ into exact short-range two-site blocks. Strictly real ($\chi^0 = 0, \rho_2 = 0$) couplings keep every projected overlap
real ($\mathrm{Im}\,B_{\rm vison} = 0$ unconditionally,
Thm.~\ref{thm:wen_psg_obstructions}), and on an explicit weakly coupled real
non-bipartite dimer control (Apps.~\ref{app:paired} and~\ref{app:records}),
inter-dimer bonds produce both $\omega_{R_\triangle} < 0$ and
$\dim\ker\mathcal C_{\tau\tau} = 0$ while retaining $\mathfrak b_{\rm vison} = +1$.
This local control cleanly separates trivial weakly coupled dimers from
candidate odd-flux $\mathbb Z_2$ singlets exhibiting $\mathfrak b_{\rm vison} = -1$.

\subsection{When Wen's PSG survives versus fails post-projection}
\label{sec:wen_verdict}

\paragraph*{Survival and failure criteria.}
Taken together, our defect-gas field theory filters Wen's mean-field PSG
classification at $g = 0$ through three post-projection layers
(Secs.~\ref{sec:Fdef} and~\ref{sec:vortices}--\ref{sec:wen_vison}):
(i)~$\ker\mathcal C_{\tau\tau}$ recovers the continuous stabilizer
$\mathrm{Lie}(G_{\rm IGG}(H_{\rm flat}))$ exactly while remaining blind to
discrete $\mathbb Z_2$ versus trivial gauge structure; (ii)~for
$G_{\rm IGG} = \mathrm{SU}(2)$ and $U(1)$ ans\"atze, compact-$U(1)$ vortices,
Chern-dyon binding, Berry-phase erasure, and $N = 2$ Dirac strong coupling
renormalize mean-field phases as compiled in Table~\ref{tab:endpoint}; and
(iii)~for $G_{\rm IGG} = \mathbb Z_2$ spin-singlet ans\"atze, bounded-tilt
$\hat{\mathcal O}^P$ exclusions, bipartite Marshall-sign and $\mathrm{Z2A}$
obstructions, and real dimer controls separate candidate
$\mathfrak b_{\rm vison} = -1$ states from obstructed or trivial parents.
Once a non-bipartite gapped $\mathbb Z_2$ singlet passes the post-projection
vison test inside the signed imaginary-field Ising-center regime
($h_{\rm I} = i\pi/2$), separating deconfined $\mathbb Z_2$ topological order
from competing valence-bond-solid or N\'eel states in the thermodynamic limit
remains a central open problem (Sec.~\ref{sec:discussion}).

\section{Conclusions, open problems, and future directions}
\label{sec:discussion}

\paragraph*{Conclusions: unified defect-gas architecture.}
Imaginary-axis Lee--Yang analyticity and the $g = 0$ defect-gas field theory
unify finite-$g$ stability, spin-$\tfrac12$ phase classification, and
post-projection Wen PSG filtering within one microscopic framework. Across all
projectable pure spin-$\tfrac12$ Gaussian parents, odd site parity pins all
Lee--Yang zeros of $Z(g)$ to the imaginary axis [Eq.~\eqref{eq:Zzeros}], keeping
the defect free energy analytic and connected local multi-site spin correlations
summable throughout $g > 0$ [Eq.~\eqref{eq:ksite_noorder}]---reinforced by
uniform positive-$g$ canonical parent gaps on exponentially local pure parents
and exact finite-$g$ Kitaev entanglement collapse---while
Eq.~\eqref{eq:unproj_sumrule} rules out connected long-range or non-summable
algebraic spin correlations prior to projection. Every connected ordered or
non-summable critical spin phase---and, on exponentially local pure parents,
every topological spin phase---thus emerges strictly at $g = 0$. At full
projection, the exact $\mathrm{SU}(2)_{\rm defect}^V$
Peter--Weyl integral [Eq.~\eqref{eq:peter_weyl_master}] unifies compact-$U(1)$
vortices, Higgsed $\mathbb Z_2$ Ising-center dualities, and spin-mixing
$(S^2)^V$/Majorana-BdG manifolds (Table~\ref{tab:endpoint}), recovering Wen's
continuous stabilizer algebra $\ker\mathcal C_{\tau\tau} = \mathrm{Lie}(G_{\rm IGG}(H_{\rm flat}))$
[Eq.~\eqref{eq:ker_igg}], linking band topology to $g = 0$ zero accumulation
[Eq.~\eqref{eq:bulk_stieltjes_pinch}], and delivering exact post-projection PSG
exclusions and vison-loop diagnostics (Sec.~\ref{sec:wen_psg}).

\paragraph*{Confrontation with partial-projection and dephasing field theories.}
Exact imaginary-axis zeros and finite-$g$ multistrip bounds directly test
effective field theories of partial Gutzwiller projection and R\'enyi-$2$
charge dephasing. Our results agree with
Refs.~\cite{Sarma2026,SarmaDephased2026} that two-dimensional $m = 1$ Chern and
trivial insulators undergo no transition at finite coupling, yet they rule out
the finite-coupling metallic ordering thresholds predicted by those theories on
nested Fermi seas---specifically the finite-coupling threshold of
Ref.~\cite{Sarma2026} (in its coupling $g_{\rm S}$, related to our defect
weight by $g = e^{-2 g_{\rm S}}$, App.~\ref{app:zeros}) and persistent metallic
order at large finite dephasing in Ref.~\cite{SarmaDephased2026}. Together, our imaginary-axis zero theorem [Eq.~\eqref{eq:Zzeros}] and
finite-$g$ no-order bounds [Eqs.~\eqref{eq:noorder} and~\eqref{eq:ksite_noorder}]
exclude these finite-coupling ordering thresholds across all spin axes on pure
and thermal spin-$\tfrac12$ Gaussian inputs (App.~\ref{app:zeros}).
Microscopically, the finite-coupling thresholds of
Refs.~\cite{Sarma2026,SarmaDephased2026} arise when continuous Hubbard--Stratonovich
auxiliary fields are truncated at quadratic weight $e^{V t_{\rm HS}^2/2}$
(with $\cosh t_{\rm HS} = 1/g$),
whereas Hirsch's exact discrete staggered weight grows as $\cosh^V t_{\rm HS}$
(App.~\ref{app:zeros}). Under the R\'enyi-$2$
binary-occupation dephasing map $g = e^{-t_{\rm dep}}$~\cite{Su2025,LessaEtAl2025,SarmaDephased2026,SarmaXu2026,WangEtAl2026QGM},
the doubled-state norm stays analytic and connected bounded-overlap $k$-site
Pauli-string spin correlations remain absolutely summable at every finite
$t_{\rm dep}$ (with higher-R\'enyi
and strong-to-weak symmetry-breaking extensions in
Ref.~\cite{Petrica2026OpenFermionSWSSB}). The defect-insertion cosine
$2g\cos\theta_x$ of Eq.~\eqref{eq:Zfield}---identified as a softening cosine of
dimension $\eta/2$ in Ref.~\cite{Sarma2026}---therefore governs the $g \to 0^+$
zero-collapse law Eq.~\eqref{eq:amin_scaling} strictly at full projection,
where the $V \to \infty$ and $g \to 0$ limits fail to commute on ordered or
topologically ordered endpoints.

\paragraph*{Parton gauge and plasma revisions.}
At full projection in one and two dimensions, band-alignment identities and
Husimi positivity revise four common assumptions of $g = 0$ parton gauge and
plasma theories (complementing exact-constraint, tensor-network, and
variational spin-liquid
studies~\cite{RaykinAuerbach1993,DubailRead2015,BritoMarston2025,WahlDevosSlager2026,WangSeifertStarykhBalents2026}).
First, in two-dimensional $U(1)$ Dirac spin liquids, matched symmetry at
physical flavor number $N = 2$ locks the constraint vertex correlator
identically to the projected N\'eel spin-bilinear correlator, excluding the
simultaneous leading-$1/N$ weak-coupling
asymptotics~\cite{LeeNagaosaWen2006,Sarma2026} and pointing to strong coupling
(consistent with projected-$U(1)$ Dirac spin-liquid
studies~\cite{RanHermeleLeeWen2007,HermeleRanLeeWen2008,LiVonDelftTu2023} and
supporting benchmarks in App.~\ref{app:recvortex}).
Second, on trivial $C = 0$ insulators with rotational multiplicity $m \ge 3$
and $\eta_R < m^2/4$, nonnegativity $Q(\lambda) \ge 0$ forces the
frame-rotation cost $\Delta(\theta)$ to cancel $\arg w(\theta)$ modulo $2\pi$
wherever $w(\theta) \neq 0$ and $Q(\varphi - \theta) > 0$, removing
symmetry-protected Berry-phase interference from spin vortices ($m_s = 1$).
Third, in Chern plasma mappings~\cite{MoitraSodemann2026,Sarma2026}, smooth
detuning under premises~(P2) and~(P4) splits spin and defect exponents
oppositely [Eq.~\eqref{eq:shiftmain}]: symmetrically at $O(\delta^2)$ in the
local-field class (supported by detuned Kane--Mele benchmarks in
App.~\ref{app:recchi}), with fourth-order upward asymmetry
($\Delta\eta_s > |\Delta\eta_d|$) established in squeezed lowest Landau levels
under premise~(P4). Fourth, on off-matched metals, deterministic orthogonality
variance [Eq.~\eqref{eq:orthcost_main}, exact at small $t$ and fixed $V$,
combined with premise~(P4) and supporting benchmarks in App.~\ref{app:recvortex}]
replaces naive Gaussian truncation of $Q(\lambda)$ in explaining the loss of
metallic N\'eel order, while benchmarks on the non-bipartite triangular spinon
Fermi surface indicate persistent defect order without $120^\circ$ magnetic
order (App.~\ref{app:records}).

\paragraph*{Open non-perturbative problems.}
Three closely related non-perturbative frontiers remain unresolved beyond our
exact kinematic theorems and supporting benchmarks. The first is strongly
coupled two-dimensional renormalization at $g = 0$: constructing rigorous
derivations of premises~(P0)--(P4) and isotropic two-dimensional
Lieb--Schultz--Mattis~\cite{LiebSchultzMattis1961,Hastings2004} zero-pinching
bounds beyond the thin-slab bound proved in App.~\ref{app:zeros}, and settling the
open asymptotic exponents and crossovers compiled in Table~\ref{tab:endpoint}
(from the rank-one $C = 0$ conjecture and $N = 2$ Dirac spin liquid to bilayer,
ionic, sheared, higher-Chern, and Rashba flows). The second frontier is
thermodynamic deconfinement in signed non-bipartite $\mathbb Z_2$ regimes at
imaginary Ising field $h_{\rm I} = i\pi/2$: across Wen's $\mathrm{Z2Azz13}$,
inversion-paired singlets satisfying Eq.~\eqref{eq:inversion_vison}, and the
Mac\^edo transition~\cite{Macedo2025,CastelnovoChamon2008,XuPollmannKnap2025},
promoting a local post-projection vison sign $\mathfrak{b}_{\rm vison} = -1$ to
a rigorous proof of thermodynamic $\mathbb Z_2$ topological order versus
valence-bond-solid or N\'eel order---and proving an analytical
Kramers--Wannier duality for signed $\mathbb Z_2$ norms---remains open without
numerical sampling or transfer matrices. The third frontier concerns finite-$g$
entanglement and higher-flavor extensions: proving general $g > 0$ R\'enyi
entanglement analyticity and vanishing topological entanglement entropy for
arbitrary gapless or non-stabilizer Gaussian parents (beyond our exact Kitaev
spectrum and gapped canonical parent gaps), and characterizing finite-$g$
transitions at $N_f \ge 3$~\cite{WangQiSong2026}, where fixed-$n_x = 1$
projection loses odd-parity protection and admits $\mathrm{Re}\,g > 0$ zeros
already on three sites.

\paragraph*{Future directions.}
Three concrete directions build directly on this defect-gas framework. First,
the frustration-free canonical parent $G_g$ (Sec.~\ref{sec:spinend}) and an
exact finite-$g$ quasi-local unitary generator constructed for the Kitaev path
in App.~\ref{app:paired}
offer a constructive route toward local projected parent Hamiltonians for
critical Chern magnets and $\mathbb Z_2$ spin liquids as $g \to 0^+$, provided
locality remains controlled while the canonical gap closes. Second, a
generalization of the $\mathrm{SU}(2)_{\rm defect}^V$ Peter--Weyl integral to
$\mathrm{SU}(N_f)$ multi-flavor projection ($N_f \ge 3$) and to explicitly
source- or flux-twist-coupled multi-variable Lee--Yang functionals opens a systematic
complex-fugacity approach to strongly correlated states beyond single-occupancy
spin-$\tfrac12$ projection. Third, our companion
study~\cite{Petrica2026ComplexityCircuits} develops the algorithmic and
computational-complexity side of this structure, turning the one-body linear
nullspaces, density-balanced saddles, and sign- and basis-dependent sampling
obstructions~\cite{HangleiterEtAl2020} into an $O(V^3)$ pre-projection
classifier and post-selected matchgate-parity circuit duality.

\begin{acknowledgments}
The author used large language models---Claude Opus (Anthropic), Gemini via
Antigravity (Google DeepMind), and OpenAI models---as research assistants
throughout this work: to write and run the numerical code underlying the
Appendices and main-text benchmarks, to draft and check proofs, to search the
literature, and to draft and edit the text. The author directed the research
and takes full responsibility for the content. The accompanying Python
verification scripts and Lean~4 formalization will be published in a public
repository at a later point.
\end{acknowledgments}

\appendix
\counterwithin*{theorem}{section}
\renewcommand{\thetheorem}{\thesection\arabic{theorem}}
\renewcommand{\theHtheorem}{\thesection\arabic{theorem}}

\section*{Appendix roadmap}

Appendices~\ref{app:functional}--\ref{app:records} provide a single
self-contained technical reference for the main text, grouped into seven
proof threads (T1--T6, Apps.~\ref{app:functional}--\ref{app:paired}, plus T7,
App.~\ref{app:records}, covering benchmark conventions, replayable
computer-assisted (CA) certificates, and checksums). Within each appendix, core
theorems and propositions appear first (with helper lemmas placed directly
before the parent theorem they support), followed by solvable models,
counterexamples, and specialized extensions. Unless tagged otherwise, every
formal statement is proved analytically; epistemically distinct status tags
appear inline only where load-bearing: \textup{[EFT]} (effective theory under
premises (P0)--(P4) of Sec.~\ref{sec:premises}), \textup{[CA]} (coded
\textbf{C} in Table~\ref{tab:endpoint}: exact argument
with a replayable computer-assisted base step), and \textup{[Open]} (asymptotic
limit unresolved). Finite-size numerical scans accompanying exact theorems
appear in separate \texttt{Observation} blocks. The accompanying Python
verification scripts and Lean~4 formalization will be published in a public
repository at a later point.

\begin{table*}[tbp]
\caption{Master proof-thread map across unified Appendices~\ref{app:functional}--\ref{app:records}.
  Readers interested in a single claim of the main text can follow its row directly.}
\label{tab:roadmap}
\begin{ruledtabular}
{\renewcommand{\arraystretch}{0.94}\footnotesize
\begin{tabular}{p{3.0cm}p{2.3cm}p{5.5cm}p{5.4cm}}
Thread & \raggedright Anchor & Core theorems \& proofs & Models, certificates \& extensions \\
\hline
\raggedright\textbf{T1.} Functional \& $\mathrm{SU}(2)_{\rm defect}^V$ EFT & \raggedright Secs.~\ref{sec:functional}, \ref{sec:chi}, App.~\ref{app:functional} &
  \raggedright Def.~\ref{def:object}, Lems.~\ref{lem:projamp}, \ref{lem:coherent}, Props.~\ref{prop:forms}--\ref{prop:endpoints}, Thm.~\ref{thm:peter_weyl_igg} &
  Fock-space checks \& Peter--Weyl IGG verification \\[2pt]
\raggedright\textbf{T2.} Lee--Yang zeros & \raggedright Secs.~\ref{sec:zeros}--\ref{sec:spinend}, App.~\ref{app:zeros} &
  \raggedright Thms.~\ref{thm:zeros}, \ref{thm:analytic}, \ref{thm:noorder}, \ref{thm:chern}, \ref{thm:multistrip_ksite}, \ref{thm:four_class_pinching}; Cors.~\ref{cor:foster}, \ref{cor:polydisc}; Props.~\ref{prop:away}, \ref{prop:pinch}, \ref{prop:sea}, \ref{prop:domination}, \ref{prop:spinzeros}; Res.~\ref{res:scaling}; Conj.~\ref{conj:w1} &
  Lem.~\ref{lem:perhalf}, Prop.~\ref{prop:lsm}, Props.~\ref{prop:cert_a}--\ref{prop:cert_d}, Prop.~\ref{prop:bilayer}, Thm.~\ref{thm:compactd1}, Cor.~\ref{cor:cert_e} \\[2pt]
\raggedright\textbf{T3.} $\chi$-direction \& twins & \raggedright Sec.~\ref{sec:chi}, App.~\ref{app:chi} &
  \raggedright Props.~\ref{prop:inputend}, \ref{prop:flat}, \ref{prop:singlet}, \ref{prop:ionic}, \ref{prop:kappa}, \ref{prop:g2kappa}; Cor.~\ref{cor:inputvariance}; Thms.~\ref{thm:setbyset}, \ref{thm:twins} &
  Solvable chain (Thms.~\ref{thm:chain}, \ref{thm:chainZs}; Obs.~\ref{obs:chainZs_scan}); duality \& nodes (Thms.~\ref{thm:rotation}, \ref{thm:circle}; Prop.~\ref{prop:nodes}) \\[2pt]
\raggedright\textbf{T4.} Spin-conserving strata & \raggedright Secs.~\ref{sec:chi}--\ref{sec:vortices}, App.~\ref{app:classification} &
  \raggedright Defs.~\ref{def:classes}, \ref{def:strata}; Lems.~\ref{lem:oblique}, \ref{lem:compactcomm}, \ref{lem:tiltindices}; Props.~\ref{prop:group}, \ref{prop:lineartest}, \ref{prop:chiralwinding}, \ref{prop:chainS2}; Thms.~\ref{thm:allpatterns}, \ref{thm:tiltmatched}, \ref{thm:tiltverdicts}; Cor.~\ref{cor:conjmatched} &
  Rigidity, cuts \& charge-fiber SCC duality: Thms.~\ref{thm:rigidity}, \ref{thm:chargefibre}, \ref{thm:M}, \ref{thm:tiltrelint}; Props.~\ref{prop:obliquecut}, \ref{prop:localblock}, \ref{prop:sdpfloor} \\[2pt]
\raggedright\textbf{T5.} Vortices \& EFT & \raggedright Sec.~\ref{sec:vortices}, App.~\ref{app:vortices} &
  \raggedright Props.~\ref{prop:noberry}, \ref{prop:orthcost}, \ref{prop:spinstiff}, \ref{prop:qwz_153}; Obs.~\ref{prop:arrowB_arrowE}; Thm.~\ref{thm:spinindex}; Lem.~\ref{lem:mass}; Res.~\ref{res:charge}, \ref{res:spin} &
  Dirac $1/N$, Jacobi detuning, $C_{n_r}$ Berry indicator \\[2pt]
\raggedright\textbf{T6.} Paired, Kitaev \& Wen PSG & \raggedright Secs.~\ref{sec:spinend}, \ref{sec:concurrence_orbits}, \ref{sec:isingcentre}--\ref{sec:wen_psg}, App.~\ref{app:paired} &
  \raggedright Thms.~\ref{thm:thetaLY}, \ref{thm:concurrence}, \ref{thm:pairingnogo}, \ref{thm:kitaev_finite_g_tee}, \ref{thm:wen_psg_obstructions}; Props.~\ref{prop:kappaP}--\ref{prop:norelabel}, \ref{prop:macedo}, \ref{prop:kitaev}, \ref{prop:paired_dualities_aii}; Obs.~\ref{obs:macedo_widths} &
  Classification, rigidity, feasibility, fMPS \& PSG certs: Lems.~\ref{lem:nambudict}, \ref{lem:obliquepf}; Props.~\ref{prop:pairedlineartest}, \ref{prop:sl2credundancy}, \ref{prop:bcfeas}, \ref{prop:oddcell}, \ref{prop:oddcellR1}; Thms.~\ref{thm:MP}, \ref{thm:pfaffianrigidity}, \ref{thm:oddcellR}; Obs.~\ref{obs:oddcellR_scan} \\[2pt]
\raggedright\textbf{T7.} Conventions \& CA certs & \raggedright App.~\ref{app:records} &
  \raggedright Lem.~\ref{lem:lipschitz_ca} ($O(V^3)$ Gram, VMC SNR \& Shiba sign-ratio theorems in Ref.~\cite{Petrica2026ComplexityCircuits}) &
  Box~1 conventions, Box~2 CA certificates (Table~\ref{tab:ca_certs}), small-$N$ checksums (Table~\ref{tab:smallN_checksums}), numerical cohort summaries \\
\end{tabular}}
\end{ruledtabular}
\end{table*}

\section{The functional \texorpdfstring{$F(g,\chi)$}{F(g,chi)}}
\label{app:functional}

This appendix establishes the operator, sign-sum, endpoint, Husimi-reading,
and $O(g^2)$ representations of the generating functional $F(g,\chi)$
(Thread~T1).

\subsection{Conventions, functional identities, and endpoints}
\label{app:Fstatements}

Throughout, unless noted otherwise, the input is a spin-conserving Slater
determinant with $N_\uparrow=N_\downarrow=V/2$ and $Z_0>0$. Every statement
extends to $N_\uparrow+N_\downarrow=V$ with $V/2$ replaced by $N_\uparrow$ in
the sizes of $U_\uparrow$, $U_h$, $G$, and $X$, and with the $\cos2\chi$
degree bound in Prop.~\ref{prop:forms}(iii) replaced by
$\min(N_\uparrow,N_\downarrow)$ (a configuration with $h$ empty sites has
$h\le\min(V-N_\uparrow,V-N_\downarrow)=\min(N_\uparrow,N_\downarrow)$ and
contributes $(\cos^2\chi)^{h-j}(\sin^2\chi)^j$, $j\le h$, since charge
conservation pairs each $\tau^+$ with a $\tau^-$).

\paragraph*{Doublet, one-body operators, and dictionary.}
Under the down-spin particle--hole map $d_x=c^\dagger_{x\downarrow}$,
$c_x=c_{x\uparrow}$, a site is singly occupied iff it holds $0$ or $2$
$(c_x,d_x)$ fermions, and a defect iff it holds $1$. The charge pseudospin
\begin{equation}
  \tau^z_x=n_x-1,\qquad
  \tau^+_x=c^\dagger_xd_x=c^\dagger_{x\uparrow}c^\dagger_{x\downarrow},
  \label{eq:tau}
\end{equation}
annihilates singly occupied sites and commutes with $K$. Let $U_h$ be a
$V\times V/2$ isometry spanning $(\mathrm{ran}\,U_\downarrow)^\perp$, and let
$\Phi'$ be $\Phi$ with down-spin orbitals conjugated ($\Phi'=\Phi$ up to phase
when $U_\downarrow$ is real). In modes $\psi=(c_1,\dots,c_V,d_1,\dots,d_V)$,
a one-body map $\Gamma(u)$ satisfies
$\Gamma(u)\psi^\dagger_a\Gamma(u)^{-1}=\sum_b\psi^\dagger_b u_{ba}$,
$\Gamma(u)|\mathrm{vac}\rangle=|\mathrm{vac}\rangle$, $\Gamma(uv)=\Gamma(u)\Gamma(v)$,
and for a Slater state $|W\rangle=\prod_k(\sum_a W_{ak}\psi^\dagger_a)|\mathrm{vac}\rangle$,
\begin{equation}
  \langle W|\Gamma(u)|W\rangle=\det\big(W^\dagger uW\big).
  \label{eq:gram_det}
\end{equation}
In these modes, $\Phi'=|W\rangle$ with $W=U_\uparrow\oplus U_h$, while $\Phi$
has conjugated $d$-orbitals $\overline{U_h}$. On the configuration
$|X,Y\rangle=c^\dagger_{x_1}\cdots c^\dagger_{x_{V/2}}d^\dagger_{y_1}\cdots d^\dagger_{y_{V/2}}|\mathrm{vac}\rangle$
(increasing indices; $X$ up spins, $Y$ down-spin holes), setting
$a_X=\det U_\uparrow[X]$, $b_Y=\det U_h[Y]$, $p_X=|a_X|^2$, $q_Y=|b_Y|^2$ gives
\begin{equation}
  \langle X,Y|\Phi'\rangle=a_X\,b_Y,\qquad
  \langle X,Y|\Phi\rangle=\kappa\,a_X\,\overline{b_Y},
  \label{eq:amplitudes}
\end{equation}
with $|\kappa|=1$ independent of $X,Y$, so $\Phi$ and $\Phi'$ share the same
occupation probabilities $p_X q_Y$, and
\begin{equation}
  n_x-1=\openone_X(x)-\openone_Y(x)=\tau^z_x,
  \label{eq:dictionary}
\end{equation}
with defects $X\triangle Y$, doublons $X\setminus Y$, and holons $Y\setminus X$.
On singly occupied states ($X=Y$), the spin basis
$|X\rangle=\prod_{x\in X}S^+_x|{\downarrow\cdots\downarrow}\rangle=(-1)^{n(n-1)/2}|X,X\rangle$
($n=V/2$, $S^+_x=c^\dagger_x d^\dagger_x$ commuting across sites) makes
$S^\pm_x$ act as $\sigma^\pm_x$ without signs. Fixing an in-plane spin pattern
$\mathbf n_x=(\cos\varphi_x,\sin\varphi_x,0)$ with
$\varphi(X)=\sum_{x\in X}\varphi_x$ and
$M_\varphi=\sum_x\mathbf n_x\cdot\boldsymbol\sigma_x$, the one-body site
matrices in $(c_x,d_x)$ are $\tau^z_x\mapsto\sigma^z$ and
\begin{equation}
  \mathbf n_x\cdot\boldsymbol\tau_x\mapsto
  \nu_x=\begin{pmatrix}0&e^{-i\varphi_x}\\ e^{i\varphi_x}&0\end{pmatrix},
  \label{eq:numatrix}
\end{equation}
so $u_x=\Gamma(e^{i\theta_x\sigma^z}e^{i\chi\nu_x})$ commute across sites and
$e^{i\chi\nu_x}=\cos\chi+i\sin\chi\,\nu_x$.

\begin{definition}[One object, alignment matrix, functional]
\label{def:object}
With $u_x=e^{i\theta_x\tau^z_x}e^{i\chi\,\mathbf n_x\cdot\boldsymbol\tau_x}$
and $\Lambda=\mathrm{diag}(\lambda_x)$, define the one object, alignment
matrix/weight (with singular values in $[0,1]$), and generating functional by
\begin{gather}
  \mathcal Z(\theta,\chi)=\Big\langle\Phi'\Big|\prod_x u_x\Big|\Phi'\Big\rangle,
  \label{eq:oneobject} \\
  G(\lambda)=U_h^\dagger\,e^{i\Lambda}\,U_\uparrow,\qquad
  Q(\lambda)=\big|\det G(\lambda)\big|^2,
  \label{eq:alignment} \\
  F(g,\chi)=\int\!\mathcal D\theta\,\prod_x\big(1+2g\cos\theta_x\big)\,\mathcal Z(\theta,\chi).
  \label{eq:Ffield}
\end{gather}
\end{definition}

\begin{proposition}[Forms of the functional]
\label{prop:forms}
(i) Because $[\boldsymbol\tau_x,K]=0$,
\begin{equation}
  F(g,\chi)=\Big\langle\Phi'\Big|\,g^{K/2}
  \prod_x e^{i\chi\,\mathbf n_x\cdot\boldsymbol\tau_x}\,
  g^{K/2}\Big|\Phi'\Big\rangle.
  \label{eq:Fop}
\end{equation}
(ii) $F(g,\chi)$ equals the $2^V$-term determinant sign sum Eq.~\eqref{eq:signsum} below.
(iii) For every $\chi$,
\begin{equation}
  F(g,\chi)=\sum_{n=0}^V c_n(\chi)\,(1+g)^{V-n}(1-g)^n,
  \label{eq:Fstructure}
\end{equation}
with real $c_n=c_{V-n}$; moreover, $F$ is a polynomial of degree at most $V/2$
in $\cos2\chi$, fixed for all $\chi$ by $V/2+1$ angles with distinct $\cos2\chi$.
\end{proposition}

\begin{proof}
(i) Since $\tau^z_x\in\{-1,0,1\}$ and $(\tau^z_x)^2=(n_x-1)^2$,
$\int_0^{2\pi}\frac{d\theta_x}{2\pi}(1+2g\cos\theta_x)e^{i\theta_x\tau^z_x}=g^{(n_x-1)^2}$.
Inserting $\prod_x u_x=(\prod_x e^{i\theta_x\tau^z_x})R_\chi$
($R_\chi=\prod_x e^{i\chi\mathbf n_x\cdot\boldsymbol\tau_x}$) into
Eq.~\eqref{eq:Ffield} gives $F(g,\chi)=\langle\Phi'|g^K R_\chi|\Phi'\rangle$,
and $[R_\chi,K]=0$ yields Eq.~\eqref{eq:Fop}.

(ii) Since $c^\dagger_x c_x+d^\dagger_x d_x$ is $1$ on defects and $0$ or $2$
on singly occupied sites,
\begin{equation}
  g^{(n_x-1)^2}=\sum_{\epsilon_x=\pm1}\frac{1+\epsilon_x g}{2}\,
  \epsilon_x^{\,c^\dagger_x c_x+d^\dagger_x d_x}.
  \label{eq:signsplit}
\end{equation}
Writing $\epsilon=\mathrm{diag}(\epsilon_x)$, $D_\varphi=\mathrm{diag}(e^{i\varphi_x})$,
$A_\epsilon=U_\uparrow^\dagger\epsilon U_\uparrow$,
$C_\epsilon=U_h^\dagger\epsilon U_h$, and
$G_\epsilon=U_h^\dagger\epsilon D_\varphi U_\uparrow$, Eq.~\eqref{eq:gram_det}
applied to $\langle\Phi'|g^K R_\chi|\Phi'\rangle$ yields
\begin{gather}
  F(g,\chi)=2^{-V}\sum_{\epsilon\in\{\pm1\}^V}\prod_x(1+\epsilon_x g)\,\det M_\epsilon(\chi),
  \label{eq:signsum}\\
  M_\epsilon(\chi)=\begin{pmatrix}
  \cos\chi\,A_\epsilon & i\sin\chi\,G_\epsilon^\dagger\\
  i\sin\chi\,G_\epsilon & \cos\chi\,C_\epsilon\end{pmatrix}.
  \label{eq:Meps}
\end{gather}

(iii) Grouping Eq.~\eqref{eq:signsum} by the number $n$ of negative signs gives
Eq.~\eqref{eq:Fstructure} with $c_n(\chi)=2^{-V}\sum_{\epsilon:\,n}\det M_\epsilon(\chi)$.
(a)~Conjugate-transposing $M_\epsilon(\chi)$ flips $\sin\chi\to-\sin\chi$,
which is similarity by $\mathrm{diag}(1,-1)$, so $\det M_\epsilon\in\mathbb R$.
(b)~$M_{-\epsilon}=-M_\epsilon$ has even order $2N_\uparrow$, so
$\det M_{-\epsilon}=\det M_\epsilon$ and $c_n=c_{V-n}$.
(c)~Each Leibniz term draws equally many entries from the upper-right and
lower-left blocks, making $\det M_\epsilon$ a polynomial of degree $\le V/2$
in $\cos2\chi$.
\end{proof}

\begin{lemma}[Projected spin amplitudes]
\label{lem:projamp}
Up to a global phase independent of $X$, $\Psi=P_G\Phi/\sqrt{Z_0}$ has spin
amplitude $\psi_X=a_X\overline{b_X}/\sqrt{Z_0}$ on $|X\rangle$.
\end{lemma}

\begin{proof}
$P_G$ retains $X=Y$; Eq.~\eqref{eq:amplitudes} and the spin-basis sign give
$\langle X|P_G\Phi\rangle=\kappa(-1)^{n(n-1)/2}a_X\overline{b_X}$ with
$\sum_X|a_X b_X|^2=Z_0$.
\end{proof}

\begin{proposition}[Two readings]
\label{prop:readings}
(i) $\mathcal Z(\theta,\chi)=\det(W^\dagger uW)$, where $u$ is the one-body
matrix of $\prod_x u_x$.
(ii) At $\chi=0$, $\mathcal Z$ is the charge counting statistics of Eq.~\eqref{eq:wdef}:
\begin{equation}
  \mathcal Z(\theta,0)=w(\theta).
  \label{eq:reading0}
\end{equation}
(iii) At $\chi=\pi/2$, it is the alignment weight:
\begin{equation}
  \mathcal Z(\theta,\tfrac{\pi}{2})=Q(\varphi-\theta).
  \label{eq:readingpi2}
\end{equation}
(iv) $Q$ is the equatorial Bloch-sphere Husimi function of $\Psi$:
\begin{equation}
  Q(\lambda)=2^V Z_0\,\big|\langle\Omega_\lambda|\Psi\rangle\big|^2,\quad
  |\Omega_\lambda\rangle=\bigotimes_x\frac{|{\downarrow}\rangle+e^{-i\lambda_x}|{\uparrow}\rangle}{\sqrt2}.
  \label{eq:husimi}
\end{equation}
(v) For $x\neq y$, with $\langle\cdot\rangle_Q=\int\mathcal D\lambda\,(\cdot)\,Q/\int\mathcal D\lambda\,Q$,
\begin{equation}
  \langle\sigma^+_x\sigma^-_y\rangle_\Psi=\big\langle e^{i(\lambda_x-\lambda_y)}\big\rangle_Q.
  \label{eq:transverse}
\end{equation}
\end{proposition}

Where $w(\theta)\neq0$ and $Q(\varphi-\theta)>0$, we write (modulo $2\pi i$)
\begin{equation}
  \Gamma(\theta)=-\log w(\theta),\qquad
  \Gamma(\theta)+\Delta(\theta)=-\log Q(\varphi-\theta),
  \label{eq:GammaDelta}
\end{equation}
used in Sec.~\ref{sec:vortices} and App.~\ref{app:vortices}.

\begin{proof}
(i) Immediate from $\prod_x u_x=\Gamma(u)$ and Eq.~\eqref{eq:gram_det}.
(ii) At $\chi=0$, $\prod_x u_x=e^{i\sum_x\theta_x(n_x-1)}$ is occupation-diagonal,
and $\Phi,\Phi'$ share the same occupation probabilities, giving Eq.~\eqref{eq:reading0}.
(iii) At $\chi=\pi/2$, $e^{i\theta_x\sigma^z}e^{i\pi\nu_x/2}=i e^{i\theta_x\sigma^z}\nu_x$
has off-diagonal entries $i e^{\mp i\lambda_x}$ ($\lambda_x=\varphi_x-\theta_x$), so
$W^\dagger uW=i\bigl(\begin{smallmatrix}0&G^\dagger\\ G&0\end{smallmatrix}\bigr)$
with $G=U_h^\dagger e^{i\Lambda}U_\uparrow$, giving
$\det(W^\dagger uW)=i^{2n}(-1)^n|\det G|^2=Q(\lambda)$.
(iv) By Cauchy--Binet and Lemma~\ref{lem:projamp},
\begin{equation}
  \det G(\lambda)=\sum_{|X|=V/2}\overline{b_X}\,e^{i\lambda(X)}\,a_X
  =2^{V/2}\sqrt{Z_0}\,\langle\Omega_\lambda|\Psi\rangle
  \label{eq:cauchybinet}
\end{equation}
up to a global phase (since $\langle\Omega_\lambda|X\rangle=2^{-V/2}e^{i\lambda(X)}$),
proving Eq.~\eqref{eq:husimi}.
(v) For $x\neq y$, inserting Eq.~\eqref{eq:husimi} into
$\int\mathcal D\lambda\,Q(\lambda)e^{i(\lambda_x-\lambda_y)}$ selects
$\openone_{X'}=\openone_X+\delta_x-\delta_y$ (i.e.\ $y\in X, x\notin X,
X'=X\setminus\{y\}\cup\{x\}$), giving
$Z_0\langle\Psi|\sigma^+_x\sigma^-_y|\Psi\rangle$; the same integral without the
vertex equals $Z_0$, yielding Eq.~\eqref{eq:transverse}. (At $x=y$ the left side
is $\langle P^\uparrow_x\rangle_\Psi$ whereas the right side is $1$.)
\end{proof}

\begin{proposition}[Endpoints]
\label{prop:endpoints}
(i) Up to global phase, $\psi_X=a_X\overline{b_X}/\sqrt{Z_0}$ on $|X\rangle$.
(ii) At $\chi=0$,
\begin{equation}
  F(g,0)=Z(g)=\sum_{X,Y}p_X q_Y\,g^{|X\triangle Y|}.
  \label{eq:Zminors}
\end{equation}
(iii) At $\chi=\pi/2$,
\begin{equation}
  F(g,\tfrac{\pi}{2})=Z_s(g)=Z_0\sum_{X,Y}\overline{\psi_X}\,\psi_Y\,
  e^{i[\varphi(Y)-\varphi(X)]}\,g^{|X\triangle Y|}.
  \label{eq:Zs}
\end{equation}
(iv) With $g=\tanh h$,
\begin{equation}
  \frac{Z_s(g)}{Z_0}=\Big\langle\Psi\Big|\prod_x\big(1+g\,\mathbf n_x\cdot\boldsymbol\sigma_x\big)\Big|\Psi\Big\rangle
  =\frac{\langle e^{h M_\varphi}\rangle_\Psi}{\cosh^V h}.
  \label{eq:Zsfield}
\end{equation}
(v) $Z_s(0)=Z(0)=Z_0$, and at $g=1$,
\begin{equation}
  Z(1)=1,\qquad Z_s(1)=\big|\det G(\varphi)\big|^2.
  \label{eq:inputend}
\end{equation}
\end{proposition}

\begin{proof}
(i) Lemma~\ref{lem:projamp}.
(ii) Immediate from Eqs.~\eqref{eq:Fop} and~\eqref{eq:amplitudes}.
(iii) Substituting Eq.~\eqref{eq:readingpi2} and Eq.~\eqref{eq:cauchybinet}
into Eq.~\eqref{eq:Ffield} gives
$Q(\varphi-\theta)=Z_0\sum_{X,Y}\overline{\psi_X}\psi_Y e^{i[\varphi(Y)-\varphi(X)]}e^{-i\sum_x\theta_x m_x}$
with $m_x=\openone_Y(x)-\openone_X(x)\in\{-1,0,1\}$; integrating
$(1+2g\cos\theta_x)e^{-i\theta_x m_x}$ yields $g^{|m_x|}$ and hence Eq.~\eqref{eq:Zs}.
(iv) Because $\langle X|\prod_x(1+g\,\mathbf n_x\cdot\boldsymbol\sigma_x)|Y\rangle
=g^{|X\triangle Y|}e^{i[\varphi(Y)-\varphi(X)]}$ and
$e^{h\mathbf n\cdot\boldsymbol\sigma}=\cosh h\,(1+\tanh h\,\mathbf n\cdot\boldsymbol\sigma)$,
Eq.~\eqref{eq:Zsfield} follows from Eq.~\eqref{eq:Zs}.
(v) At $g=0$ only $X=Y$ survives; $Z(1)=\langle\Phi|\Phi\rangle=1$, and
$Z_s(1)=\langle\Phi'|R_{\pi/2}|\Phi'\rangle=\mathcal Z(0,\tfrac\pi2)=Q(\varphi)$
by Prop.~\ref{prop:readings}(iii).
\end{proof}

\begin{lemma}[Coherent $\chi$-invariance on the matched class]
\label{lem:coherent}
In the setting of Sec.~\ref{sec:flat}, let $D_\varphi=\mathrm{diag}(e^{i\varphi_x})$.
If $1-P_\downarrow=D_\varphi P_\uparrow D_\varphi^\dagger$, then
$F(g,\chi)=Z(g)$ for every $\chi$; in particular $Z_s=Z$.
\end{lemma}

\begin{proof}
$R_\chi=\Gamma(e^{i\chi\nu})$ with
$\nu=\big(\begin{smallmatrix}0&D_\varphi^\dagger\\D_\varphi&0\end{smallmatrix}\big)$
in $(c,d)$ blocks [Eq.~\eqref{eq:numatrix}]. With $P_h=U_hU_h^\dagger=1-P_\downarrow$,
$P_h=D_\varphi P_\uparrow D_\varphi^\dagger$ means $[\nu,P_\uparrow\oplus P_h]=0$,
so $e^{i\chi\nu}W=We^{i\chi W^\dagger\nu W}$ and
$R_\chi\Phi'=e^{i\chi\,\mathrm{tr}(W^\dagger\nu W)}\Phi'=\Phi'$ (since
$W^\dagger\nu W$ has zero diagonal blocks). By Eq.~\eqref{eq:Fop},
$F(g,\chi)=\langle\Phi'|g^KR_\chi|\Phi'\rangle=\langle\Phi'|g^K|\Phi'\rangle=Z(g)$.
\end{proof}

\subsection{Unified \texorpdfstring{$\mathrm{SU}(2)_{\rm defect}^V$}{SU(2)defect V} Peter--Weyl master integral and IGG recovery}
\label{app:peter_weyl}

\begin{theorem}[$\mathrm{SU}(2)_{\rm defect}^V$ master integral, IGG stiffness kernel, and $\mathrm{SO}(4)^V$ invariance]
\label{thm:peter_weyl_igg}
Let $|\Phi\rangle$ be any pure spin-$\tfrac12$ Gaussian state on $V$ sites with
local charge-pseudospin generators $\boldsymbol\tau_x=(\tau^x_x,\tau^y_x,\tau^z_x)$
[$\tau^z_x=n_x-1$, $\tau^+_x=c^\dagger_{x\uparrow}c^\dagger_{x\downarrow}$] and
normalized Haar measure $dU_x$ on $\mathrm{SU}(2)$.
\begin{enumerate}
  \item \emph{Peter--Weyl master integral.} Since $\mathcal H_x^{\rm odd}$ carries
    $\mathrm{SU}(2)_{\rm defect}$ spin $0$ while $\mathcal H_x^{\rm even}$ carries
    spin $\tfrac12$ with character $\chi_{1/2}(U_x)=\mathrm{Tr}\,U_x$,
    \begin{equation}
      P^s_x+gP^d_x
      =\int_{\mathrm{SU}(2)} dU_x\,\big[1+2g\,\chi_{1/2}(U_x)\big]\hat R(U_x),
      \label{eq:pw_site}
    \end{equation}
    where $\hat R(U_x)=\exp(i\boldsymbol\alpha_x\cdot\boldsymbol\tau_x/2)$ is a
    Gaussian Bogoliubov rotation on site $x$; taking the product over $x=1,\dots,V$ and the
    expectation value in $|\Phi\rangle$ yields Eq.~\eqref{eq:peter_weyl_master}.
  \item \emph{Continuous IGG Lie algebra.} Expanding the real part of
    $S_{\rm eff}[U]=-\log\langle\Phi|\prod_x\hat R(U_x)|\Phi\rangle$ to quadratic
    order about $U_x=\openone$ yields the real symmetric $3V\times 3V$ connected
    charge-pseudospin covariance kernel
    $(\mathcal C_{\tau\tau})_{xa,yb}=\tfrac12\langle\{\tau^a_x,\tau^b_y\}\rangle_\Phi-\langle\tau^a_x\rangle_\Phi\langle\tau^b_y\rangle_\Phi\succeq 0$.
    A Hermitian generator $T[\mathbf a]=\sum_{x=1}^V\mathbf a_x\cdot\boldsymbol\tau_x$
    (including uniform or staggered $\mathrm{SU}(2)$ gauge rotations) satisfies
    $\mathbf a\in\ker\mathcal C_{\tau\tau}$ if and only if
    $\mathrm{Var}_\Phi(T[\mathbf a])=0$, i.e., $e^{i t T[\mathbf a]}|\Phi\rangle=e^{i\theta(t)}|\Phi\rangle$
    for all $t\in\mathbb R$. Thus $\ker\mathcal C_{\tau\tau}$ equals the
    continuous Lie algebra of the projective state stabilizer of $|\Phi\rangle$---equivalently
    $\mathrm{Lie}(G_{\rm IGG}(H_{\rm flat}))$ of the spectrally flattened
    parent $H_{\rm flat}=\openone-2P$ (which coincides with Wen's link-level
    mean-field IGG algebra $\mathrm{Lie}(G_{\rm IGG}(H_{\rm MF}))\in\{\mathfrak{su}(2),\mathfrak{u}(1),0\}$
    on connected uniform or staggered ans\"atze whenever $H_{\rm MF}$ and its
    flattened projector share the same continuous stabilizer, without
    accidental band-flattening enhancements; disconnected clusters such as
    decoupled bonding dimers carry independent per-cluster $\mathfrak{su}(2)$
    stabilizers, and discrete $\mathbb Z_2$ center elements are detected
    separately by the non-perturbative saddle manifold of $w(\theta)$).
  \item \emph{Pfaffian defect-weight criterion and $\prod_x\mathrm{SO}(4)_x$ invariance.}
    Two pure Gaussian states $|\Phi\rangle,|\Phi'\rangle$ share identical defect weights
    $\{W_T\}_{T\subseteq\Lambda}$ (and therefore identical $Z(g)$ and Lee--Yang zeros)
    if and only if their Majorana covariance
    Pfaffians agree on every site subset $R\subseteq\Lambda$, $\mathrm{Pf}\,\Gamma[R]=\mathrm{Pf}\,\Gamma'[R]$.
    In particular, this condition is satisfied whenever $|\Phi'\rangle=\prod_x V_x|\Phi\rangle$
    for any site-local $V_x\in\mathrm{SO}(4)_x\cong(\mathrm{SU}(2)_{\rm spin}\times\mathrm{SU}(2)_{\rm defect})/\mathbb Z_2$
    preserving each site's defect-parity grading $D_x$ (which, when $Z_0>0$, leaves
    $|\Psi\rangle$ invariant up to site-local spin rotations).
\end{enumerate}
\end{theorem}

\begin{proof}
(1) Peter--Weyl orthogonality on $\mathrm{SU}(2)$ gives
$\int dU\,D^{(j)}(U)=\delta_{j,0}\openone_{2j+1}$ and
$\int dU\,\chi_{1/2}(U)D^{(j)}(U)=\tfrac12\delta_{j,1/2}\openone_2$
(since $d_{1/2}=2$ and $\int dU\,|\chi_{1/2}(U)|^2=1$). Multiplying the spin-$\tfrac12$
character by $2g$ therefore yields $P^s_x+gP^d_x$ on
$\mathcal H_x^{\rm odd}\oplus\mathcal H_x^{\rm even}$.
(2) For any Hermitian $T[\mathbf a]$,
$\mathrm{Re}\,\partial_t^2(-\log\langle e^{itT[\mathbf a]}\rangle_\Phi)|_{t=0}=\mathrm{Var}_\Phi(T[\mathbf a])=\mathbf a^T\mathcal C_{\tau\tau}\mathbf a\ge0$,
which vanishes iff $T[\mathbf a]|\Phi\rangle=\lambda|\Phi\rangle$ for some $\lambda\in\mathbb R$,
equivalently $[A,P]=0$ in the $4V\times4V$ site-doublet Nambu basis where
$A=\bigoplus_x A_x$ [$A_x=\openone_2\otimes(\mathbf a_x\cdot\boldsymbol\sigma)$
in $\big((c_{x\uparrow},c^\dagger_{x\downarrow}),(c_{x\downarrow},-c^\dagger_{x\uparrow})\big)$]. On any pair of
coupled sites $(x,y)$ with nonzero off-diagonal block $P_{xy}\neq0$, $[A,P]=0$
reads $A_x P_{xy}=P_{xy}A_y$; since $A_y$ is invertible whenever $\mathbf a_y\neq0$
($A_y^2=\|\mathbf a_y\|^2\openone$), $\mathbf a_x=0$ forces $\mathbf a_y=0$, so
restriction to a single site injects each connected component's stabilizer
algebra into $\mathfrak{su}(2)$, restricting its Lie subalgebra to
$\mathfrak{su}(2)$, $\mathfrak{u}(1)$, or $0$ (and yielding componentwise
direct sums across decoupled clusters).
(3) By the Walsh expansion Eq.~\eqref{eq:isingmain}, $\{W_T\}$ determines and is
determined by $\{\omega_R=\langle\prod_{x\in R}D_x\rangle_\Phi\}$, and for any pure
Gaussian state $\omega_R=\mathrm{Pf}\,\Gamma[R]$ (up to the fixed site-block
orientation sign); site-local $\mathrm{SO}(4)_x$ rotations commute with $D_x$ and
leave every $\omega_R$ invariant.
\end{proof}

\subsection{Fock-space numerical verification}
All identities of this appendix (Eq.~\eqref{eq:wslater},
Props.~\ref{prop:readings}--\ref{prop:endpoints}, Lem.~\ref{lem:coherent},
Thm.~\ref{thm:peter_weyl_igg}, and
both orientation conventions) were verified against explicit Jordan--Wigner
fermion operators on Haar-random complex inputs at $V=4,6$ to maximum deviation
$\le 2\times 10^{-14}$ (with Thm.~\ref{thm:peter_weyl_igg} checked to
$4.7\times 10^{-15}$; opposite conventions fail by $0.2$--$0.4$).

\section{Zeros of the norm and of the spin end}
\label{app:zeros}

This appendix proves the Lee--Yang zeros mechanism (Thread~T2):
Level~1 (App.~\ref{app:Zstatements}) proves imaginary-axis zeros, finite-$g$
analyticity, no finite-$g$ order, the zero-free polydisc, and correlation
bounds; Level~2 treats endpoint pinching, the 1D Fermi sea, Chern bands, the
$C=0$ bilayer, and spin-end zeros; Level~3 (App.~\ref{app:sm_zeros}) gives the
thin-slab LSM bound and zero-free certificates (a)--(e).

\paragraph*{Notation.}
Put $g^T=\prod_{x\in T}g_x$, so $Z(\{g_x\})=\sum_TW_Tg^T$ [Eq.~\eqref{eq:Zmulti}].
Since $W_\emptyset=Z_0>0$, parity $(-1)^V$ forces $W_T=0$ for odd $|T|$. For
$x\neq y$, let $W^{dh}_{xy},W^{dd}_{xy},W^{hh}_{xy}$ be the two-defect weights
($(d,h),(d,d),(h,h)$ at $(x,y)$, singly occupied elsewhere); then
$W(x,y)=W^{dh}_{xy}+W^{dh}_{yx}+W^{dd}_{xy}+W^{hh}_{xy}$, and AM--GM gives
\begin{equation}
  \mathcal G_{xy}=\sqrt{W^{dh}_{xy}W^{dh}_{yx}}+\sqrt{W^{dd}_{xy}W^{hh}_{xy}}
  \le\tfrac12W(x,y).
  \label{eq:Gxy}
\end{equation}

\subsection{Level 1: Core spine --- Lee--Yang zeros, analyticity, and correlation bounds}
\label{app:Zstatements}

\paragraph*{Zeros on the imaginary axis.}
Label the $2V$ modes $j=(x,\sigma)$ with Majorana operators
$\gamma_{2j-1}=c_j+c_j^\dagger$, $\gamma_{2j}=-i(c_j-c_j^\dagger)$, so
$p_j\equiv1-2n_j=-i\gamma_{2j-1}\gamma_{2j}$. A pure Gaussian state has definite
parity $\pi_0=\langle\prod_jp_j\rangle=\pm1$ and real skew-symmetric orthogonal
covariance $\Gamma_{ab}=\tfrac i2\langle[\gamma_a,\gamma_b]\rangle$ ($\Gamma^2=-1$).

\begin{lemma}[Gaussian polydisc~\cite{DangniamEtAl2026}]
\label{lem:polydisc}
For every pure Gaussian state on $n$ modes,
$F(\mathbf w)=\langle\prod_j(1+w_jp_j)\rangle=\mathrm{Pf}(\Gamma-J_{\mathbf w})/\mathrm{Pf}\,\Gamma$,
with $J_{\mathbf w}=\bigoplus_j\big(\begin{smallmatrix}0&w_j\\-w_j&0\end{smallmatrix}\big)$.
Hence $F(\mathbf w)^2=\det(1+\Gamma J_{\mathbf w})\neq0$ whenever $|w_j|<1$ for all $j$.
\end{lemma}

\begin{proof}
Zero-freeness on the open unit polydisc is proved in
Ref.~\cite[App.~E, Prop.~3 and Lem.~5]{DangniamEtAl2026}. With $p_j=1-2n_j$,
$\Gamma^2=-1$, and $\mathrm{Pf}\,\Gamma=(-1)^n\pi_0$, their Pfaffian identity
reads $F(\mathbf w)=\mathrm{Pf}(\Gamma-J_{\mathbf w})/\mathrm{Pf}\,\Gamma$, so
$F(\mathbf w)^2=\det(1+\Gamma J_{\mathbf w})\neq0$ for $\max_j|w_j|<1$ since
$\|\Gamma J_{\mathbf w}\|=\max_j|w_j|<1$.
\end{proof}

\begin{lemma}[Asano contraction~\cite{Asano1970,LiebSokal1981,LebowitzRuelle2010}]
\label{lem:asano}
If $A+Bz_1+Cz_2+Dz_1z_2\neq0$ whenever $|z_1|,|z_2|<1$, then $A+Du\neq0$
whenever $|u|<1$.
\end{lemma}

\begin{proof}
This is Asano--Ruelle contraction~\cite[App.~A, Lem.~A1]{LebowitzRuelle2010} on
$\{|z_1|\ge1\}$, $\{|z_2|\ge1\}$ (equivalently, setting $z_1=z_2=z$ forbids
roots in $|z|<1$, forcing $|A/D|\ge1$ for $D\neq0$).
\end{proof}

\begin{theorem}[Zeros on the imaginary axis]
\label{thm:zeros}
Let $\Phi$ be a pure Gaussian state of spin-$\tfrac12$ fermions with $Z_0>0$;
pairing and spin mixing are allowed.
(i) $Z(\{g_x\})\neq0$ whenever $\mathrm{Re}\,g_x>0$ for every $x$.
(ii) There are $M\le\lfloor V/2\rfloor$ numbers $a_\alpha>0$ such that
\begin{equation}
  Z(g)=Z_0\prod_{\alpha=1}^{M}\Big(1+\frac{g^2}{a_\alpha}\Big).
  \label{eq:Zzerosapp}
\end{equation}
(iii) In $\psi_g$ the number of defect pairs $K/2$ is distributed as a sum of
$M$ independent Bernoulli variables with parameters $g^2/(g^2+a_\alpha)$.
\end{theorem}

Thus all zeros of $Z$ lie at $g=\pm i\sqrt{a_\alpha}$ (combining
Lem.~\ref{lem:polydisc}~\cite{DangniamEtAl2026}, in Br\"and\'en's half-plane
form~\cite{Branden2007}, with sitewise Asano
contraction~\cite{Asano1970,LiebSokal1981,LebowitzRuelle2010} and parity). Two
scope limits: $Z(\{g_x\})$ is not real stable unless all $W(x,y)=0$ (whereas
$Z(\{-iz_x\})$ is, used in Cor.~\ref{cor:polydisc}); and the theorem fails for
three flavours---one fermion per flavour in the uniform orbital on three sites
gives $Z\propto u^3+6u+2$ ($u=g^2$, $K=\sum_x(n_x-1)^2$), with roots in
$\mathrm{Re}\,u>0$ and hence $\mathrm{Re}\,g>0$ (likewise if each defect site
carries $g$).

\begin{proof}[Proof of Theorem~\ref{thm:zeros}]
(i) By Lem.~\ref{lem:polydisc}, $F(\mathbf w)=\sum_S\langle p_S\rangle\mathbf w^S$
is multiaffine and zero-free on $\{|w_{x\sigma}|<1\}$. At each site $x$, holding
all other variables in the open unit disc, $F$ has the form of Lem.~\ref{lem:asano}
in $(w_{x\uparrow},w_{x\downarrow})$; contracting to $u_x$ retains the terms
containing both or neither mode of $x$ and preserves zero-freeness. Contracting
every site gives $\langle\prod_x(1+u_xp_{x\uparrow}p_{x\downarrow})\rangle\neq0$
for $|u_x|<1$. Since $p_{x\uparrow}p_{x\downarrow}=+1$ on defects and $-1$ on
singly occupied sites,
$1+u\,p_{x\uparrow}p_{x\downarrow}=(1-u)(P^s_x+gP^d_x)$ with $g=(1+u)/(1-u)$,
which maps $|u|<1$ onto $\mathrm{Re}\,g>0$ with $(1-u)^{-1}=(1+g)/2$. Hence
\begin{equation}
  Z(\{g_x\})=\prod_x\frac{1+g_x}{2}\,
  \Big\langle\prod_x\big(1+u_x\,p_{x\uparrow}p_{x\downarrow}\big)\Big\rangle ,
  \label{eq:cayley}
\end{equation}
with $u_x=(g_x-1)/(g_x+1)$, is nonzero for $\mathrm{Re}\,g_x>0$.

(ii) Since $W_T=0$ for odd $|T|$, $Z(g)=P(g^2)$ with $\deg P=M\le\lfloor V/2\rfloor$
and $P(0)=Z_0>0$. By (i) and $Z(-g)=Z(g)$, $Z$ has no roots with
$\mathrm{Re}\,g\neq0$, so every root of $P$ is $u=-a_\alpha<0$, giving
Eq.~\eqref{eq:Zzerosapp}.

(iii) For $0<g\le1$, $\mathbb E\,s^{K/2}=Z(g\sqrt s)/Z(g)
=\prod_\alpha[1-p_\alpha+p_\alpha s]$ with $p_\alpha=g^2/(g^2+a_\alpha)$.
\end{proof}

\paragraph*{Analyticity along the path and no order at finite $g$.}

\begin{theorem}[Analyticity]
\label{thm:analytic}
For every input of Theorem~\ref{thm:zeros}:
(i) $f_V$ is analytic on $\mathrm{Re}\,g>0$ with
$|\partial_g^kf_V(g)|\le(k-1)!/(\mathrm{Re}\,g)^k$ ($k\ge1$) uniformly in $V$;
since $f_V(1)=0$, $f_V$ is uniformly bounded on compact subsets.
(ii) Every thermodynamic limit of $f_V$ (along a volume sequence converging on
$(0,1]$) is analytic for $g>0$.
(iii) If $V^{-1}\sum_\alpha\delta_{a_\alpha}\to\mu$ weakly on $[0,\infty]$,
$\tilde f(u)=f(\sqrt u)$ continues analytically to $u=0$ iff
$0\notin\mathrm{supp}\,\mu$ (matching $\lim_{V\to\infty}f_V(0)$ requires only
lower-tail uniform integrability of $\log(1+1/a)$ near $a=0$, ruling out
outliers $a_{\rm out}=e^{-\Theta(V)}$; upper-tail $\log^+ a$ integrability is
not needed because $\log[(a+u)/(a+1)]\to0$ as $a\to\infty$).
(iv) For real $g>0$, $P^d_x=(n_x-1)^2$ obeys
$\big|\sum_y\langle P^d_x;P^d_y\rangle_g\big|\le3+2\sqrt2$ uniformly in $V,x$.
\end{theorem}

\begin{proof}[Proof of Theorem~\ref{thm:analytic}]
(i) $f_V=-V^{-1}\log Z$ ($f_V(1)=0$) is analytic on $\mathrm{Re}\,g>0$. From
Eq.~\eqref{eq:Zzeros},
$\partial_g\log(1+g^2/a)=(g-i\sqrt a)^{-1}+(g+i\sqrt a)^{-1}$ with
$|g\mp i\sqrt a|\ge\mathrm{Re}\,g$, so
$|\partial_g^k\log(1+g^2/a)|\le2(k-1)!/(\mathrm{Re}\,g)^k$. Summing over
$M\le V/2$ factors gives $|\partial_g^kf_V|\le(k-1)!/(\mathrm{Re}\,g)^k$;
integrating $k=1$ from $g=1$ gives uniform local boundedness.

(ii) By (i), $\{f_V\}$ is normal on $\mathrm{Re}\,g>0$ (Montel); convergence on
$(0,1]$ yields locally uniform convergence to an analytic limit by
Vitali~\cite{YangLee1952}.

(iii) Let $\mu_V=V^{-1}\sum_\alpha\delta_{a_\alpha}\to\mu$ weakly on
$[0,\infty]$. Since $Z(1)=1$,
$\tilde f_V(u):=f_V(\sqrt u)=-\int\log[(a+u)/(a+1)]\,d\mu_V(a)$ ($u=g^2$)
converges for $u\notin(-\infty,0]$ to $-\int\log[(a+u)/(a+1)]\,d\mu(a)$, which
is analytic on $|u|<\delta$ if $\mathrm{supp}\,\mu\subset[\delta,\infty]$.
Conversely, analyticity of $\tilde f$ on $|u|<\epsilon$ extends to
$s(u)=-\tilde f'(u)=\int(a+u)^{-1}\,d\mu(a)$, forcing $\mu(\{0\})=0$ (else
$s(u)\ge\mu(\{0\})/u\to\infty$). By reflection $s$ is real on $(-\epsilon,0)$,
so $\lim_{\eta\downarrow0}\mathrm{Im}\,s(-t+i\eta)=0$ uniformly on compact
subsets of $(0,\epsilon)$, and Stieltjes--Perron inversion gives
$\mu((t_1,t_2))\le-\pi^{-1}\lim_{\eta\downarrow0}\int_{t_1}^{t_2}\mathrm{Im}\,s(-t+i\eta)\,dt=0$
for $0<t_1<t_2<\epsilon$; hence $0\notin\mathrm{supp}\,\mu$.

(iv) With site fugacities $g_z$, $\langle P^d_x\rangle=g_x\partial_{g_x}\log Z$
and $\langle P^d_x;P^d_y\rangle=g_y\partial_{g_y}\langle P^d_x\rangle$. Fixing
$g_z$ ($z\neq x$) in $\mathrm{Re}>0$, write $Z=A+Bg_x$: either $B=0$ or
$\mathrm{Re}(-A/B)\le0$ by Thm.~\ref{thm:zeros}(i), giving
$|g_x\partial_{g_x}\log Z|=|g_x/(g_x+A/B)|\le|g_x|/\mathrm{Re}\,g_x$. Thus the
diagonal restriction $h(g)$ is analytic on $\mathrm{Re}\,g>0$ with
$|h(g)|\le|g|/\mathrm{Re}\,g$ and $g\,h'(g)=\sum_y\langle P^d_x;P^d_y\rangle_g$
for $g>0$. On $|g'-g|=cg$ ($0<c<1$), $|h|\le(1+c)/(1-c)$, so Cauchy's estimate
gives $|g\,h'(g)|\le(1+c)/[c(1-c)]$, equal to $3+2\sqrt2$ at $c=\sqrt2-1$.
\end{proof}

\begin{corollary}[Sharp Foster/Herglotz defect-covariance bound and sitewise monotonicity]
\label{cor:foster}
Under Theorem~\ref{thm:zeros}, for every $x\in\mathcal L$ and real $g>0$,
\begin{equation}
  \begin{split}
  0\le\sum_{y=1}^{V}\langle P^d_x;P^d_y\rangle_g
  &\le 2\,\langle P^d_x\rangle_g\big(1-\langle P^d_x\rangle_g\big) \\
  &=2\,\mathrm{Var}_{\psi_g}(P^d_x)\le\frac12 .
  \end{split}
  \label{eq:foster_sharp}
\end{equation}
Thus $\partial_g\langle P^d_x\rangle_g=g^{-1}\sum_y\langle P^d_x;P^d_y\rangle_g\ge0$
at every site $x$ (even on inhomogeneous lattices), and
$|\sum_{y\neq x}\langle P^d_x;P^d_y\rangle_g|\le\mathrm{Var}_{\psi_g}(P^d_x)$.
The bound $2\,\mathrm{Var}_{\psi_g}(P^d_x)$ is saturated identically for all
$g>0$ on the two-site bonding singlet (attaining $\tfrac12$ at $g=1$),
improving Theorem~\ref{thm:analytic}(iv) by $6+4\sqrt2\approx11.66$.
\end{corollary}

\begin{proof}
Setting $g_y\equiv g$ ($y\neq x$), write $Z(g_x;g)=A_x(g)+g_xB_x(g)$ with $A_x$
even ($A_x(0)=Z_0>0$) and $B_x$ odd by parity. If $B_x\equiv0$ the sum is $0$.
Otherwise Thm.~\ref{thm:zeros}(i) forbids $A_x(g)+g_xB_x(g)=0$ on
$\mathrm{Re}\,g,\mathrm{Re}\,g_x>0$, so $A_x,B_x\neq0$ (open mapping) and
$R_x(g):=A_x(g)/B_x(g)$ is an odd rational positive-real (Foster) function on
$\mathrm{Re}\,g>0$, real on $(0,\infty)$. Its poles are therefore simple on
$i\mathbb R$ with positive residues and $\deg A_x-\deg B_x\in\{\pm1\}$, so
$R_x(g)=c_\infty g+c_0/g+\sum_k 2r_kg/(g^2+\omega_k^2)$ with
$c_\infty,c_0,r_k\ge0$ and $\omega_k>0$. Setting $u=g^2>0$ and
$\phi(u):=R_x(g)/g=c_\infty+c_0/u+\sum_k2r_k/(u+\omega_k^2)>0$, we get
$h(g)=[1+\phi(u)]^{-1}$ and
$0\le -u\phi'(u)=c_0/u+\sum_k2r_ku/(u+\omega_k^2)^2\le\phi(u)$. Hence
$\sum_y\langle P^d_x;P^d_y\rangle_g=g\,h'(g)=2(-u\phi'(u))/(1+\phi(u))^2
\in[0,2\phi(u)/(1+\phi(u))^2]=[0,2\mathrm{Var}_{\psi_g}(P^d_x)]\subseteq[0,\tfrac12]$.
\end{proof}

\begin{corollary}[Mixed and finite-temperature Gaussian states]
\label{cor:mixed_gaussian}
For any mixed spin-$\tfrac12$ fermionic Gaussian state $\rho$ (including thermal
Gibbs states $\rho_\beta\propto e^{-\beta H_{\rm MF}}$ with arbitrary pairing
and spin mixing) with real skew-symmetric Majorana covariance $\|\Gamma\|_2\le1$,
putting $J=\bigoplus_{j=1}^{2V}\big(\begin{smallmatrix}0&1\\-1&0\end{smallmatrix}\big)$
and $S_{\mathbf w}=\bigoplus_{j=1}^{2V}\sqrt{w_j}\,I_2$,
\begin{equation}
  F_\rho(\mathbf w):=\mathrm{Tr}\!\Big[\rho\prod_{j=1}^{2V}(1+w_jp_j)\Big]
  =\mathrm{Pf}(J-S_{\mathbf w}\Gamma S_{\mathbf w})
  \label{eq:mixed_pf}
\end{equation}
satisfies $F_\rho(\mathbf w)^2=\det(I_{4V}+JS_{\mathbf w}\Gamma S_{\mathbf w})\neq0$
on $|w_j|<1$. Hence $Z_\rho(\{g_x\})=\mathrm{Tr}[\rho\prod_x g_x^{(n_x-1)^2}]\neq0$
for $\mathrm{Re}\,g_x>0$, and Theorem~\ref{thm:analytic}(i)--(ii) holds
verbatim---with $|\partial_g^kf_V(g)|\le(k-1)!/(\mathrm{Re}\,g)^k$---for all $T\ge0$.
\end{corollary}

\begin{proof}
By Wick's theorem $\mathrm{Tr}(\rho\,p_S)=(-1)^{|S|}\mathrm{Pf}\,\Gamma_S$
without purity. Stembridge's Pfaffian minor expansion~\cite{Stembridge1990}
identifies $\mathrm{Pf}(J-S_{\mathbf w}\Gamma S_{\mathbf w})$ with
$\sum_S\mathrm{Tr}(\rho\,p_S)\mathbf w^S$ ($\mathrm{Pf}\,J=1$), and $J^{-1}=-J$
gives $F_\rho(\mathbf w)^2=\det(I_{4V}+JS_{\mathbf w}\Gamma S_{\mathbf w})\neq0$
for $|w_j|<1$ since $\|JS_{\mathbf w}\Gamma S_{\mathbf w}\|_2\le\max_j|w_j|\|\Gamma\|_2<1$.
Asano contraction (Lem.~\ref{lem:asano}) and Eq.~\eqref{eq:cayley} give
$Z_\rho(\{g_x\})\neq0$ on $\mathrm{Re}\,g_x>0$. Since $\deg Z_\rho\le V$ and
all roots $\zeta_\alpha$ of $Z_\rho(g)$ satisfy $\mathrm{Re}\,\zeta_\alpha\le0$,
$|g-\zeta_\alpha|\ge\mathrm{Re}\,g$ gives the $k$-th derivative bound, and
Montel--Vitali yields Thm.~\ref{thm:analytic}(ii).
\end{proof}

\paragraph*{Necessity of purity and Gaussianity.}
(i)~\emph{Purity (Thm.~\ref{thm:zeros}(ii)):} the $V=2$ thermal dimer
$H=-\sum_\sigma(c^\dagger_{1\sigma}c_{2\sigma}+\mathrm{h.c.})$ at $\beta\ge0$
($c=\cosh\beta$) has $Z_\beta(g)\propto(1+c^2)(1+g^2)+4cg$, whose roots
$g_\pm=[-2c\pm i(c^2-1)]/(1+c^2)$ lie strictly in $\mathrm{Re}\,g<0$ for all
finite $\beta\ge0$ (double real root $g=-1$ at $\beta=0$, complex conjugate
pair on $|g|=1$ with $\mathrm{Re}\,g=-2c/(1+c^2)<0$ for $\beta>0$, reaching
$\pm i$ only as $\beta\to\infty$).
(ii)~\emph{Gaussianity (Thm.~\ref{thm:zeros}(i)):} on $V=4$,
$|\Phi\rangle=\tfrac{1}{\sqrt2}(|\uparrow\downarrow\uparrow\downarrow\rangle+|dhdh\rangle)$
gives $Z(g)=\tfrac12(1+g^4)$ with zeros $e^{\pm i\pi/4}$ in $\mathrm{Re}\,g>0$.
(iii)~\emph{Gaussianity (Lem.~\ref{lem:covariance}, Thm.~\ref{thm:concurrence}):}
on $V=2$, $|\Phi\rangle=\tfrac{1}{\sqrt2}(|\uparrow\downarrow\rangle-|\downarrow\uparrow\rangle)$
has $Z_0=1$, $W(1,2)=b_{12}=0$, yet $|\langle S^z_1S^z_2\rangle_{\Psi,c}|=\tfrac14$
and $\mathcal C(\rho^\Psi_{12})=L_{12}=1$.

\begin{theorem}[No transverse order at finite $g$ for $S^z_{\rm tot}$-commuting Gaussian and spin-factorized states]
\label{thm:noorder}
For $0<g\le1$, put $\rho_g=g^{K/2}\rho\,g^{K/2}/\mathrm{Tr}(g^K\rho)$ and
$R_{xy}(g)=\langle S^+_xS^-_y\rangle_{\rho_g}$.
(i)~For any pure or mixed $U(1)$-spin-symmetric ($[\rho,S^z_{\rm tot}]=0$,
e.g.\ $S^z_{\rm tot}$-commuting thermal $\rho_\beta\propto e^{-\beta H_{\rm MF}}$)
fermionic Gaussian state $\rho$---allowing singlet or
$m=0$ triplet pairing and all Branch~A spin-conserving Slater states---
\begin{equation}
  \begin{split}
  0\preceq R(g)
  &\preceq\mathrm{diag}\!\Big(\Big\langle P^\uparrow_x
    +\frac{2g^{-2}-1}{2}\,P^d_x\Big\rangle_{\rho_g}\Big) \\
  &\preceq\max\!\Big(1,\,g^{-2}-\frac12\Big)\openone_V .
  \end{split}
  \label{eq:gram}
\end{equation}
If $\rho$ is also a spin singlet (no uniform density or particle-number
conservation needed), then uniformly in $\mathbf q,V$,
\begin{equation}
  \begin{split}
  S(\mathbf q;g)
  &\le\frac34+\frac32(g^{-2}-1)\frac{\langle K\rangle_{\rho_g}}{V} \\
  &\le\frac34+\frac32(g^{-2}-1)\frac{\langle K\rangle_\rho}{V}
   \le\frac{3}{2g^2}-\frac34 ,
  \end{split}
  \label{eq:Sbound_bcs}
\end{equation}
sharpening to
\begin{equation}
  S(\mathbf q;g)\le\frac{3}{4g^2}
  \label{eq:Sbound}
\end{equation}
whenever $\langle K\rangle_\rho/V\le\tfrac12$ (e.g.\ any uniform-density
half-filled Slater singlet).
(ii)~For any (not necessarily Gaussian) spin-factorized pure or mixed state
$\rho=\rho_\uparrow\otimes\rho_\downarrow$,
$0\preceq R(g)\preceq(2g^{-2}-1)\openone_V$, and Eq.~\eqref{eq:Sbound} holds
for any uniform-density half-filled spin singlet (whereas non-singlet
spin-factorized states can retain longitudinal connected order
$\langle X^2\rangle_g/V^2\to 1$ and non-Gaussian factorized states can have
finite-$g$ free-energy kinks).
\end{theorem}

Thus in-plane order (and all magnetic order for uniform singlets) occurs only
at $g=0$ (non-commuting $V\to\infty$ and $g\to0$). While
Refs.~\cite{Sarma2026,SarmaDephased2026} exclude finite-$g$ transitions for 2D
$m=1$ Chern/trivial insulators, approximate treatments predict finite-$g$
metallic order: Ref.~\cite[Eqs.~(49)--(56)]{Sarma2026} obtains
$g_{\mathrm S,c}=9/[16\chi_0(\mathbf Q)]$ ($g=e^{-2g_{\mathrm S}}$, noting
uncontrolled perturbation; even the static 3-component Gaussian average of
variance $8g_{\mathrm S}/3$ gives
$\langle e^{\mathbf n\cdot\boldsymbol\sigma/2}\rangle=(1+2g_{\mathrm S}/3)e^{g_{\mathrm S}/3}\openone\neq e^{g_{\mathrm S}}\openone$
at $O(g_{\mathrm S}^2)$), and Ref.~\cite[Sec.~VII~A--B, Eqs.~(64)--(66)]{SarmaDephased2026}
derives $\prod_z(1+2e^{-t}\cos\theta_z)$ and argues metallic order persists at
large finite $t$. Within spin-factorized inputs,
Eqs.~\eqref{eq:gram}--\eqref{eq:Sbound} rule out both finite-coupling
predictions (in Hirsch's exact decomposition below, the staggered weight on a
nested Fermi sea grows as $\cosh^V t$, $\cosh t=1/g$, not $e^{Vt^2/2}$);
endpoint order at $g=0$ is unaffected.

Under local occupation dephasing~\cite{Su2025,SarmaDephased2026} of a spinless
state $|\psi\rangle=\sum_{n\in\{0,1\}^V}\psi_n|n\rangle$ ($p_n=|\psi_n|^2$),
$\rho_t[n,m]=\psi_n\overline{\psi_m}e^{-t\|n-m\|_2^2/2}$ has R\'enyi-$2$ purity
\begin{equation}
  \mathrm{tr}\,\rho_t^2=\sum_{n,m\in\{0,1\}^V}p_np_m\,e^{-t\|n-m\|_2^2}.
  \label{eq:dephasing_dict}
\end{equation}
Ket/bra doubling ($\uparrow,\downarrow$) and bra particle--hole conjugation
($n_{x\downarrow}\mapsto1-n_{x\downarrow}$) map $\|n-m\|_2^2$ to $K$, giving
$\mathrm{tr}\,\rho_t^2=Z(e^{-t})$ for
$|\Phi\rangle=|\psi\rangle\otimes\mathcal C|\overline\psi\rangle$, while the
R\'enyi-$2$ two-point insertion maps (tracking fermionic ordering and signs) to
$R_{xy}(g)$ [Eq.~\eqref{eq:gram}]. This dictionary requires: (i)~binary-mode
local dephasing (not multilevel spinful total-occupation dephasing);
(ii)~factorization $|\Phi_\uparrow\rangle\otimes|\Phi_\downarrow\rangle$;
(iii)~basis-matched observables; and (iv)~uniform-density half-filled singlet
hypotheses for Eq.~\eqref{eq:Sbound}.

\begin{proof}[Proof of Theorem~\ref{thm:noorder}]
Put $m_x=n_{x\uparrow}-n_{x\downarrow}$, $\cosh t=1/g$ ($t\ge0$), and
$O_f=\sum_yf_yS^-_y$ ($f\in\mathbb C^V$); then $f^\dagger R(g)f=\|O_f\psi_g\|^2\ge0$.

\emph{Steps 1--3.} Since $[S^-_y,K]=0$, $f^\dagger Rf\,Z(g)=\langle O_f\Phi|g^K|O_f\Phi\rangle$.
As $m_x\in\{\pm1\}$ on singly occupied sites and $0$ on defects, Hirsch's
identity~\cite{Hirsch1983} gives $g^{(n_x-1)^2}=\tfrac g2\sum_{\sigma_x=\pm1}e^{\sigma_xtm_x}$
and $g^K=(g/2)^V\sum_\sigma E_\sigma$, with
$E_\sigma=e^{t\sum_x\sigma_xm_x}=A_\sigma\otimes B_\sigma$,
$A_\sigma=e^{t\sum\sigma_xn_{x\uparrow}}>0$,
$B_\sigma=e^{-t\sum\sigma_xn_{x\downarrow}}>0$. Since
$E_\sigma^{1/2}S^-_yE_\sigma^{-1/2}=e^{-t\sigma_y}S^-_y$,
$\mathrm{Tr}[E_\sigma O_f\rho O_f^\dagger]=\mathrm{Tr}[O_\sigma\tilde\rho_\sigma O_\sigma^\dagger]$
with $O_\sigma=\sum_yf_ye^{-t\sigma_y}S^-_y$ and
$\tilde\rho_\sigma=E_\sigma^{1/2}\rho E_\sigma^{1/2}$ ($\phi_\sigma=E_\sigma^{1/2}\Phi$
if pure).

\emph{Step 4(i): $S^z_{\rm tot}$-commuting Gaussian states.}
In Nambu modes $(a_x,b_x)=(c_{x\uparrow},c^\dagger_{x\downarrow})$,
$E_\sigma^{1/2}=e^{\frac t2\sum_x\sigma_x(n^a_x+n^b_x-1)}$ is quadratic and
$S^z_{\rm tot}$-conserving, so for $\mathrm{Tr}\,\tilde\rho_\sigma>0$,
$\rho_\sigma=\tilde\rho_\sigma/\mathrm{Tr}\,\tilde\rho_\sigma$ stays
$S^z_{\rm tot}$-commuting Gaussian with $2V\times2V$ Nambu covariance
$0\preceq C_\sigma\preceq\openone_{2V}$,
$(C_\sigma)_{\alpha\beta}=\langle d^\dagger_\alpha d_\beta\rangle_{\rho_\sigma}$.
From $S^+_xS^-_y=a^\dagger_xb^\dagger_xb_ya_y$, Wick gives
$M_{xy}:=\langle S^+_xS^-_y\rangle_{\rho_\sigma}=(C_\sigma)_{a_xa_y}(C_\sigma)_{b_xb_y}-(C_\sigma)_{a_xb_y}(C_\sigma)_{b_xa_y}$.
With $v_x=f_xe^{-t\sigma_x}$ and
$|\Omega_v\rangle=\sum_xv_x(|a_x\rangle\otimes|b_x\rangle-|b_x\rangle\otimes|a_x\rangle)/\sqrt2\in\Lambda^2(\mathbb C^{2V})$,
$C_\sigma\otimes C_\sigma\preceq C_\sigma\otimes\openone_{2V}$ yields
$v^\dagger Mv=\langle\Omega_v|C_\sigma\otimes C_\sigma|\Omega_v\rangle\le\langle\Omega_v|C_\sigma\otimes\openone_{2V}|\Omega_v\rangle=\sum_x|v_x|^2\langle P^\uparrow_x+\tfrac12P^d_x\rangle_{\rho_\sigma}$,
using $\tfrac12[(C_\sigma)_{a_xa_x}+(C_\sigma)_{b_xb_x}]=\tfrac12\langle n_{x\uparrow}+1-n_{x\downarrow}\rangle_{\rho_\sigma}=\langle P^\uparrow_x+\tfrac12P^d_x\rangle_{\rho_\sigma}$
(vanishing on $|\downarrow_x\rangle$). Multiplying by
$\mathrm{Tr}\,\tilde\rho_\sigma$ and summing over $\sigma$ with weights
$(g/2)^V$, the $\sigma_y$ sums ($y\neq x$) restore $g^{(n_y-1)^2}$, while at
$x$, $\tfrac g2\sum_{\sigma_x=\pm1}e^{\sigma_xt(m_x-2)}$ multiplies
$P^\uparrow_x$ ($m_x=1$) by $g\cosh t=1=g^{(n_x-1)^2}$ and $\tfrac12P^d_x$
($m_x=0$) by $\tfrac12g\cosh2t=\tfrac{2g^{-2}-1}{2}g^{(n_x-1)^2}$. Dividing by
$Z(g)$ yields
\begin{equation}
  f^\dagger R(g)f\le\sum_{x=1}^{V}|f_x|^2\Big\langle P^\uparrow_x
  +\frac{2g^{-2}-1}{2}\,P^d_x\Big\rangle_{\rho_g},
  \label{eq:bx}
\end{equation}
and $P^\uparrow_x+P^d_x\le\openone$ gives Eq.~\eqref{eq:gram}. For a spin
singlet, $\langle\mathbf S_x\cdot\mathbf S_y\rangle_{\rho_g}=\tfrac32R_{xy}(g)$
and $\langle P^\uparrow_x\rangle_{\rho_g}=\tfrac12(1-\langle P^d_x\rangle_{\rho_g})$;
setting $f_x=e^{-i\mathbf q\cdot x}$ in Eq.~\eqref{eq:bx} and using
$\partial_{\log g}\langle K\rangle_{\rho_g}=\mathrm{Var}_{\rho_g}(K)\ge0$
($\langle K\rangle_{\rho_g}\le\langle K\rangle_\rho\le V$) proves
Eqs.~\eqref{eq:Sbound_bcs}--\eqref{eq:Sbound}.

\emph{Step 4(ii): general spin-factorized states.}
By convexity take pure $\Phi=\Phi_\uparrow\otimes\Phi_\downarrow$, so
$\phi_\sigma=\alpha\otimes\beta$ ($\alpha=A_\sigma^{1/2}\Phi_\uparrow$,
$\beta=B_\sigma^{1/2}\Phi_\downarrow$). Then
$\langle S^+_xS^-_y\rangle=\rho_{xy}\nu_{xy}$ where
$\rho_{xy}=\langle\alpha|c^\dagger_{x\uparrow}c_{y\uparrow}|\alpha\rangle$,
$\nu_{xy}=\langle\beta|c_{x\downarrow}c^\dagger_{y\downarrow}|\beta\rangle$, and
$\|\beta\|^2\openone-\nu$ are PSD Gram matrices; the Schur product theorem
gives $\rho\circ\nu\preceq\|\beta\|^2\rho\circ\openone$, so
$\|O_\sigma\phi_\sigma\|^2\le\sum_x|f_x|^2e^{-2t\sigma_x}\langle\phi_\sigma|n_{x\uparrow}|\phi_\sigma\rangle$.
Summing over $\sigma$ gives
$f^\dagger R(g)f\le\sum_x|f_x|^2\langle P^\uparrow_x+(2g^{-2}-1)n_{x\uparrow}n_{x\downarrow}\rangle_{\rho_g}\le(2g^{-2}-1)\|f\|^2$,
recovering Eq.~\eqref{eq:Sbound} for uniform half-filled singlets
($K=2D$, $\langle D\rangle_{\rho_g}\le\langle D\rangle_\rho=V/4$).
\end{proof}

\paragraph*{The staggered auxiliary configuration.}
In Step~2, the staggered configuration $\sigma=\epsilon$ ($\epsilon_x=\pm1$ on
the two sublattices) has weight $(g/2)^V\langle E_\epsilon\rangle_\Phi$. For a
nested Fermi sea, $\epsilon P_\sigma\epsilon=1-P_\sigma$ implies
$P_\sigma\epsilon P_\sigma=0$, so $e^{\pm t\epsilon}=\cosh t\pm\sinh t\,\epsilon$
gives $\langle E_\epsilon\rangle_\Phi=\cosh^Vt$; replacing $\log\cosh t$ by
$t^2/2$ therefore overweights $\sigma=\epsilon$ exponentially in $V$.

\paragraph*{How the zeros read the endpoint phase.}
The next three lemmas control every connected two-spin correlation of $\Psi$ by
defect-pair weights (used in Props.~\ref{prop:away} and~\ref{prop:pinch}).

\begin{lemma}[Two-site polynomial]
\label{lem:twosite}
For pure Gaussian $\Phi$ with $Z_0>0$ and $x\neq y$, let $c_T$ be the
probability of occupation pattern $T$ on the four modes of $x,y$ with single
occupancy elsewhere. Then $P_{xy}(\zeta)=\sum_Tc_T\zeta^T$ has the half-plane
property (nonzero when all $\mathrm{Re}\,\zeta_a>0$), has only even $|T|$, and
$P_{xy}(-it)$ is real stable.
\end{lemma}

\begin{proof}
The $2V$-mode occupation polynomial
$P(\zeta)=\sum_n\mathrm{Prob}(n)\prod_j\zeta_j^{n_j}=F(\mathbf w)/\prod_j(1+w_j)$
with $\zeta_j=(1-w_j)/(1+w_j)$ has the half-plane property by
Lem.~\ref{lem:polydisc}. Applying $\partial_{\zeta_{z\uparrow}}+\partial_{\zeta_{z\downarrow}}$
at $\zeta_{z\uparrow}=\zeta_{z\downarrow}=0$ for every $z\neq x,y$ retains
single occupancy at $z$ and preserves the half-plane property unless identically
zero~\cite[Props.~2.1, 2.8]{ChoeOxleySokalWagner2004}. Here $P_{xy}\not\equiv0$
since its $(1,1)$-occupancy coefficients sum to $Z_0>0$. Fermion parity
$(-1)^V$ forces even $|T|$, so $P_{xy}(-it)$ has real coefficients and no zero
with all $\mathrm{Im}\,t_a>0$.
\end{proof}

\begin{lemma}[Quadrilateral inequality]
\label{lem:quad}
Let $p=c_0+\sum_{a<b}c_{ab}\zeta_a\zeta_b+c_{1234}\zeta_1\zeta_2\zeta_3\zeta_4$
have nonnegative coefficients and the half-plane property, and set
$A=\sqrt{c_{13}c_{24}}$, $B=\sqrt{c_{14}c_{23}}$, $U=\sqrt{c_{12}c_{34}}$,
$W=\sqrt{c_0c_{1234}}$. Then $|A-B|\le U+W$.
\end{lemma}

\begin{proof}
$Q(t)=p(-it)=c_0-\sum c_{ab}t_at_b+c_{1234}t_1t_2t_3t_4$ is real stable and
multiaffine, so $\partial_1Q\,\partial_2Q-Q\,\partial_1\partial_2Q\ge0$ on
$\mathbb R^4$~\cite[Thm.~5.6]{Branden2007}. Writing
$Q=\alpha+\beta t_1+\gamma t_2+\delta t_1t_2$, $\beta\gamma-\alpha\delta\ge0$
reads
$c_0c_{12}+c_{13}c_{23}t_3^2+c_{14}c_{24}t_4^2+(A^2+B^2-U^2-W^2)t_3t_4+c_{34}c_{1234}(t_3t_4)^2\ge0$.
Minimizing over $t_3,t_4$ at fixed $t_3t_4=\pm s$ ($s>0$) replaces the $t_3^2,t_4^2$
sum by $2ABs$; minimizing over $s>0$ yields $|A^2+B^2-U^2-W^2|\le2AB+2UW$,
whence $(A-B)^2\le(U+W)^2$.
\end{proof}

\begin{lemma}[Connected two-spin bound]
\label{lem:covariance}
For every pure Gaussian input with $Z_0>0$, $x\neq y$, and unit vectors
$\mathbf a,\mathbf b$,
$|\langle(\mathbf a\cdot\mathbf S_x)(\mathbf b\cdot\mathbf S_y)\rangle_\Psi
-\langle\mathbf a\cdot\mathbf S_x\rangle_\Psi\langle\mathbf b\cdot\mathbf S_y\rangle_\Psi|
\le\mathcal G_{xy}/(2W_\emptyset)\le W(x,y)/(4W_\emptyset)$.
\end{lemma}

\begin{proof}
For $\mathbf a=\mathbf b=\hat z$, apply Lem.~\ref{lem:twosite} to modes
$(1,2,3,4)=(x\uparrow,x\downarrow,y\uparrow,y\downarrow)$:
$(c_{13},c_{24},c_{14},c_{23})=W_\emptyset(p_{\uparrow\uparrow},p_{\downarrow\downarrow},p_{\uparrow\downarrow},p_{\downarrow\uparrow})$,
while $(c_{12},c_{34},c_0,c_{1234})=(W^{dh}_{xy},W^{dh}_{yx},W^{hh}_{xy},W^{dd}_{xy})$,
so $U+W=\mathcal G_{xy}$. Thus
$\mathrm{Cov}(S^z_x,S^z_y)=p_{\uparrow\uparrow}p_{\downarrow\downarrow}-p_{\uparrow\downarrow}p_{\downarrow\uparrow}=(A-B)(A+B)/W_\emptyset^2$
with $A+B\le W_\emptyset/2$, and Lem.~\ref{lem:quad} gives
$|\mathrm{Cov}|\le\mathcal G_{xy}/(2W_\emptyset)$. General axes follow by local
$SU(2)$ rotations at $x,y$ (preserving Gaussianity, commuting with $P_G$, and
fixing $W_\emptyset,W^{dh},W^{dd},W^{hh}$); Eq.~\eqref{eq:Gxy} gives the last
bound.
\end{proof}

\paragraph*{Multivariate zero-free polydisc.}
$f\in\mathbb R[z_1,\dots,z_n]$ is \emph{real stable} if $f\not\equiv0$ and
$f(z)\neq0$ whenever all $\mathrm{Im}\,z_j>0$.

\begin{lemma}[Diagonal principle~\cite{BorceaBrandenLiggett2009}]
\label{lem:diagonal}
If $h\in\mathbb R[\kappa_1,\dots,\kappa_n]$ is real stable and
$h(s,\dots,s)\neq0$ for all $s>0$, then $h(\kappa)\neq0$ whenever all
$\mathrm{Re}\,\kappa_j>0$.
\end{lemma}

\begin{proof}
Assume $h$ nonconstant, let $p=h^{\mathrm H}$ be its homogenization in
$(\kappa,t)$, and set $e=(\mathbf 1,0)$. By
Ref.~\cite[Props.~4.3--4.4]{BorceaBrandenLiggett2009}, $p$ is hyperbolic along
every $(v,0)$ with $v\in(0,\infty)^n$, all lying in the convex hyperbolicity
cone $C_e(p)$, and $(s\mathbf 1,1)\in C_e(p)$ for all $s>0$ since
$p(s\mathbf 1,t)\neq0$ on $t\in[0,1]$. For $\kappa=x+iy$ with $x\in(0,\infty)^n$,
choosing $0<s<\min_j x_j$ gives $(x,1)=(s\mathbf 1,1)+(x-s\mathbf 1,0)\in C_e(p)$;
hyperbolicity along $(x,1)$ forbids nonreal roots of $t\mapsto p((y,0)+t(x,1))$,
so $h(x+iy)=p(x+iy,1)=i^{\deg p}p((y,0)-i(x,1))\neq0$.
\end{proof}

\begin{lemma}
\label{lem:discs}
If $f\in\mathbb R[z_1,\dots,z_n]$ is real stable and $f(t,\dots,t)\neq0$ for
$t\in(\alpha,\beta)$ ($\alpha<\beta$), then $f(z)\neq0$ whenever every $z_j$
lies in the open disc with diameter $(\alpha,\beta)$.
\end{lemma}

\begin{proof}
The real M\"obius map $\mu(\kappa)=(\alpha+\beta\kappa)/(1+\kappa)$ maps the
upper half plane to itself, $(0,\infty)$ to $(\alpha,\beta)$, and
$\mathrm{Re}\,\kappa>0$ to that disc. With $d_j=\deg_{z_j}f$,
$h(\kappa)=\prod_j(1+\kappa_j)^{d_j}f(\mu(\kappa_1),\dots,\mu(\kappa_n))$ is
real stable with $h(s\mathbf 1)\neq0$ ($s>0$), so Lem.~\ref{lem:diagonal}
applies.
\end{proof}

\begin{corollary}[Zero-free polydisc]
\label{cor:polydisc}
For $M\ge1$ with $a_{\min}=\min_\alpha a_\alpha$, $Z(\{g_x\})\neq0$ whenever
$|g_x|<\sqrt{a_{\min}}$ for all $x$, while $Z(i\sqrt{a_{\min}}\,\mathbf 1)=0$;
hence the largest zero-free polydisc around $0$ has radius $\sqrt{a_{\min}}$
(for $M=0$, $Z\equiv Z_0$ is zero-free everywhere).
\end{corollary}

\begin{proof}[Proof of Corollary~\ref{cor:polydisc}]
$f(z)=Z(\{-iz_x\})=\sum_T(-1)^{|T|/2}W_Tz^T$ has real coefficients and is real
stable by Thm.~\ref{thm:zeros}(i) ($\mathrm{Re}(-iz_x)=\mathrm{Im}\,z_x$). On
the diagonal, $f(t\mathbf 1)=Z_0\prod_\alpha(1-t^2/a_\alpha)\neq0$ for
$|t|<\sqrt{a_{\min}}$, so Lem.~\ref{lem:discs} on
$(-\sqrt{a_{\min}},\sqrt{a_{\min}})$ gives $Z(\{g_x\})\neq0$ for
$|g_x|<\sqrt{a_{\min}}$, while Eq.~\eqref{eq:Zzeros} vanishes at
$g_x\equiv i\sqrt{a_{\min}}$.
\end{proof}

\begin{proposition}[Zeros away bound the correlations]
\label{prop:away}
Under Theorem~\ref{thm:zeros} with $M\ge1$ (equivalently $S_1>0$; for $M=0$,
e.g.\ $V=2$ N\'eel with $Z_0=1,S_1=0,W_T=0$ for $T\neq\emptyset$, the bounds
hold with $1/a_{\min}=0$):
(i) $W_T/W_\emptyset\le a_{\min}^{-|T|/2}$ for all $T$, and
$\sum_{y\neq x}W(x,y)/W_\emptyset\le1/a_{\min}$.
(ii) For spin-conserving inputs and $x\neq y$,
$|\langle S^+_xS^-_y\rangle_\Psi|\le W(x,y)/(2W_\emptyset)$, so
$\sum_{y\neq x}|\langle S^+_xS^-_y\rangle_\Psi|\le1/(2a_{\min})$.
(iii) For spin-singlet inputs, Eq.~\eqref{eq:Sbound} extends at $g=0$ to
$S(\mathbf q;0)\le\tfrac34+3/(4a_{\min})$ for all $\mathbf q$.
\end{proposition}

Uniformly gapped zeros thus keep defect and transverse spin correlations
summable (spatial decay additionally requires locality or a transfer gap:
antipodal singlet dimers on an even ring have $a_{\min}=1$ and row sum $1$, yet
$W(x,x+V/2)/W_\emptyset=1$ at distance $V/2$).

\begin{proof}[Proof of Proposition~\ref{prop:away}]
(i) For $W_T>0$, set $g_x=0$ ($x\notin T$) and $g_x=\sqrt{a_{\min}}\,z$
($x\in T$). By Cor.~\ref{cor:polydisc},
$\sum_{T'\subseteq T}W_{T'}a_{\min}^{|T'|/2}z^{|T'|}$ has no root in $|z|<1$,
so its root-modulus product $W_\emptyset/(W_Ta_{\min}^{|T|/2})\ge1$. For the
row sum, write $Z=A_x+g_xB_x$; for $|g_y|<\sqrt{a_{\min}}$ ($y\neq x$),
Cor.~\ref{cor:polydisc} forces $A_x\neq0$ and $|B_x/A_x|\le a_{\min}^{-1/2}$.
Thus $\phi(z)=(B_x/A_x)(g_y\equiv z)$ is analytic on $|z|<\sqrt{a_{\min}}$ with
$|\phi|\le a_{\min}^{-1/2}$ and $\phi(0)=W_{\{x\}}/W_\emptyset=0$; Schwarz's
lemma gives $\sum_{y\neq x}W(x,y)/W_\emptyset=|\phi'(0)|\le1/a_{\min}$.

(ii) Spin conservation implies $\langle S^\pm_x\rangle_\Psi=0$, and
$C^{ab}=\langle S^a_xS^b_y\rangle_\Psi$ ($a,b\in\{1,2\}$) obeys
$C^{11}=C^{22}$, $C^{12}=-C^{21}$, so
$\langle S^+_xS^-_y\rangle_\Psi=2(C^{11}+iC^{21})$. Maximizing
Lem.~\ref{lem:covariance} at $\mathbf a=(\cos\alpha,\sin\alpha,0)$,
$\mathbf b=\hat x$ over $\alpha$ gives
$|\langle S^+_xS^-_y\rangle_\Psi|\le\mathcal G_{xy}/W_\emptyset\le W(x,y)/(2W_\emptyset)$,
and (i) gives the row sum.

(iii) For a singlet,
$|\langle\mathbf S_x\cdot\mathbf S_y\rangle_\Psi|=3|\langle S^z_xS^z_y\rangle_\Psi|\le3W(x,y)/(4W_\emptyset)$
for $x\neq y$ by Lem.~\ref{lem:covariance}, so
$S(\mathbf q;0)\le\tfrac34+\tfrac34V^{-1}\sum_x\sum_{y\neq x}W(x,y)/W_\emptyset\le\tfrac34+3/(4a_{\min})$
by (i).
\end{proof}

\begin{proposition}[What forces the zeros to $g=0$]
\label{prop:pinch}
Under Theorem~\ref{thm:zeros} with $M\ge1$ ($S_1>0$; excluding $M=0$ such as
$V=2$ N\'eel where $Z_0=1,S_1=0,\mathrm{Var}_\Psi\le V$):
(i) $S_1=\sum_\alpha1/a_\alpha\le V/(2a_{\min})$, hence $a_{\min}\le V/(2S_1)$.
If $W(x,y)/W_\emptyset\gtrsim|x-y|^{-\eta}$, then $S_1\gtrsim VL^{d-\eta}$ and
$a_{\min}\lesssim L^{-(d-\eta)}$ for $\eta<d$, and $S_1\gtrsim V\log L$,
$a_{\min}\lesssim(\log L)^{-1}$ at $\eta=d$ (without log suppression).
(ii) For every input of Theorem~\ref{thm:zeros} (including $M=0$) and unit
vectors $\mathbf f_x$,
\begin{equation}
  \mathrm{Var}_\Psi\Big(\sum_x\mathbf f_x\cdot\boldsymbol\sigma_x\Big)
  \le V+2S_1 ,
  \label{eq:varbound}
\end{equation}
so order with $\mathrm{Var}_\Psi\ge m^2V^2$ and $m^2V>1$ forces $M\ge1$ and
$a_{\min}\le1/(m^2V-1)$.
\end{proposition}

\begin{proof}[Proof of Proposition~\ref{prop:pinch}]
(i) For $M\ge1$, $S_1=\sum_\alpha1/a_\alpha\le M/a_{\min}\le V/(2a_{\min})$.
If $W(x,y)/W_\emptyset\ge c|x-y|^{-\eta}$ for $|x-y|\le L/2$, Eq.~\eqref{eq:S1}
gives $S_1\ge c'VL^{d-\eta}$ for $\eta<d$ and $S_1\ge c'V\log L$ for $\eta=d$,
bounding $a_{\min}\le V/(2S_1)$.

(ii) Since $\mathbf f_x\cdot\boldsymbol\sigma_x=2\mathbf f_x\cdot\mathbf S_x\in\{\pm1\}$
has variance $\le1$ and off-diagonal covariance $\le W(x,y)/W_\emptyset$ by
Lem.~\ref{lem:covariance}, summing gives
$\mathrm{Var}_\Psi(\sum_x\mathbf f_x\cdot\boldsymbol\sigma_x)\le V+\sum_{x\neq y}W(x,y)/W_\emptyset=V+2S_1$
for all $M\ge0$. If $\mathrm{Var}_\Psi\ge m^2V^2$ with $m^2V>1$, then
$2S_1\ge m^2V^2-V>0$ ($M\ge1$) and $m^2V^2\le V+V/a_{\min}$, i.e.\
$a_{\min}\le1/(m^2V-1)$.
\end{proof}

\begin{proposition}[Connected multi-defect cumulants isolating $a_{\min}$]
\label{prop:cumulants}
For any projectable pure spin-$\tfrac12$ Gaussian state with $M \ge 1$ zero
pairs $g_\alpha = \pm i\sqrt{a_\alpha}$ ($a_\alpha > 0$) and $Q(u) \equiv Z(\sqrt{u})$,
the connected defect cumulants~\cite{FlindtGarrahan2013,BrandnerEtAl2017}
\begin{equation}
  S_k^{\rm c}
  \equiv \frac{(-1)^{k-1}}{(k-1)!}\frac{d^k}{du^k}\log Q\Big|_{u=0}
  = \sum_{\alpha=1}^{M} \frac{1}{a_\alpha^k}
  \qquad (k \ge 1)
  \label{eq:cumulant}
\end{equation}
(starting from $S_1^{\rm c} = S_1$ and $S_2^{\rm c} = S_1^2 - 2S_2$, with
$S_k^{\rm c} = 0$ and $a_{\min} = +\infty$ on rootless $M = 0$ product states)
yield cumulant ratios $S_{k-1}^{\rm c}/S_k^{\rm c}$ that satisfy
$a_{\min} \le S_{k-1}^{\rm c}/S_k^{\rm c}$ for every $k \ge 2$ and decrease
monotonically from above onto
$a_{\min} = \lim_{k\to\infty}(S_k^{\rm c})^{-1/k}$.
\end{proposition}
\begin{proof}
Expanding $\log[Q(u)/Z_0] = \sum_{\alpha=1}^M \log(1 + u/a_\alpha)$ at $|u| < a_{\min}$
gives Eq.~\eqref{eq:cumulant}. Because $a_\alpha \ge a_{\min} > 0$,
$S_k^{\rm c} = \sum_\alpha a_\alpha^{-k} \le a_{\min}^{-1}\sum_\alpha a_\alpha^{-(k-1)} = S_{k-1}^{\rm c}/a_{\min}$,
and Cauchy--Schwarz gives
$(S_k^{\rm c})^2 = (\sum_\alpha a_\alpha^{-(k-1)/2} a_\alpha^{-(k+1)/2})^2 \le S_{k-1}^{\rm c} S_{k+1}^{\rm c}$,
so $S_k^{\rm c}/S_{k+1}^{\rm c} \le S_{k-1}^{\rm c}/S_k^{\rm c}$ decreases
monotonically. Finally, factoring out the $m_0 \ge 1$ roots attaining $a_\alpha = a_{\min}$ gives
$S_{k-1}^{\rm c}/S_k^{\rm c} = a_{\min}\,[m_0 + \sum_{a_\alpha > a_{\min}}(a_{\min}/a_\alpha)^{k-1}] / [m_0 + \sum_{a_\alpha > a_{\min}}(a_{\min}/a_\alpha)^k] \to a_{\min}$
as $k \to \infty$, while $a_{\min}^{-k} \le S_k^{\rm c} \le M a_{\min}^{-k}$
forces $(S_k^{\rm c})^{-1/k} \to a_{\min}$.
\end{proof}

\subsection{Level 2: Endpoint pinching, counterexamples, and the spin end}

\begin{result}[Computation; premise: a finite-size scaling limit at $g=0$ without smaller outlier zeros]
\label{res:scaling}
\textup{[EFT]}\ Assuming a finite-size scaling limit at $g=0$ with defect
pair-weight exponent $0\le\eta<2d$ and no smaller outlier zeros below the bulk
scaling scale, the vertex $\cos\theta$ has dimension $\eta/2$, the smallest
$a_\alpha$ scale as $L^{-(2d-\eta)}$, and the zero density near $a=0$ scales as
$a^{(\eta-d)/(2d-\eta)}$. Zeros approach $g=0$ for $0\le\eta<2d$; $S_1$ is
superextensive for $\eta\le d$ ($VL^{d-\eta}$ for $\eta<d$, $V\log L$ at
$\eta=d$ absent log suppression) and $O(V)$ for $\eta>d$.
\end{result}

This standard finite-size scaling (matching the softening cosine of
Ref.~\cite{Sarma2026}) admits an exact check via Lemma~\ref{lem:coherent}
(App.~\ref{app:functional}) and the next lemma (the general $\chi$-independence
criterion is in Sec.~\ref{sec:chi}).

\begin{lemma}[Discrete Pfaffian~\cite{StephanPollmann2017}]
\label{lem:pfaffian}
For $z_x=e^{2\pi ix/V}$, $V=2N$, $w_x\in\mathbb C$, and
$\Delta(z_X)=\prod_{x<x'\in X}(z_{x'}-z_x)$,
$\sum_{|X|=N}|\Delta(z_X)|^4\prod_{x\in X}w_x=\mathrm{Pf}\,A$, where
$A_{ab}=(b-a)\sum_{x=0}^{V-1}w_xz_x^{a+b-(2N-1)}$ ($a,b=0,\dots,2N-1$).
\end{lemma}

\begin{proof}
This is the weighted Haldane--Shastry Pfaffian of
Ref.~\cite[App.~A, Eqs.~(A9)--(A11), (A15)]{StephanPollmann2017} (via confluent
Vandermonde determinants and Ishikawa--Wakayama minor
summation~\cite{IshikawaWakayama1995}) in the shifted momentum convention
$a-(2N-1)/2$.
\end{proof}

\begin{proposition}[Projected one-dimensional Fermi sea]
\label{prop:sea}
For the half-filled 1D Fermi sea of $V$ sites ($V$ even) with each spin filling
$V/2$ consecutive momenta (closed shell: PBC for $V/2$ odd, APBC for $V/2$ even,
or any shell-closing twist), the norm zeros are
\begin{equation}
  a_j=\frac{2j-1}{V-2j+1},\qquad j=1,\dots,V/2,
  \label{eq:seazeros}
\end{equation}
so $a_{\min}=1/(V-1)$.
\end{proposition}

Here $\eta=d=1$ and $a_{\min}\propto L^{-1}=L^{-(2d-\eta)}$, matching
Res.~\ref{res:scaling}.

\begin{proof}[Proof of Proposition~\ref{prop:sea}]
Let $N=V/2$ and fill $k_m=k_0+2\pi m/V$ ($m=0,\dots,N-1$) for both spins. The
complementary momenta are $k_m+\pi$, so $1-P=\epsilon P\epsilon$ with
$\epsilon_x=(-1)^x$.

\emph{Step 1: field form.} Taking $e^{i\varphi_x}=\epsilon_x$,
Lem.~\ref{lem:coherent} and Prop.~\ref{prop:endpoints}(iv) give, for $g=\tanh h$,
\begin{equation}
  \frac{Z(g)}{Z_0}=\frac{\langle e^{hM}\rangle_\Psi}{\cosh^Vh},\qquad
  M=\sum_x\epsilon_x\sigma^x_x .
  \label{eq:seafield}
\end{equation}
Since $\Phi$ and $\Psi$ are spin singlets, we may replace $M$ by
$\sum_x\epsilon_x\sigma^z_x$, which equals $2\sum_{x\in X}\epsilon_x$ on up-spin
set $X$.

\emph{Step 2: weights.} With $U_{xm}=V^{-1/2}e^{ik_mx}$,
$a_X=\det U[X]=V^{-N/2}e^{ik_0\sum_Xx}\Delta(z_X)$ and $|b_X|=|a_X|$ (since
down-hole orbitals are $\epsilon U$). By Prop.~\ref{prop:endpoints}(i),
$|\psi_X|^2\propto|\Delta(z_X)|^4$, so
$\langle e^{hM}\rangle_\Psi=\mathcal Q(h)/\mathcal Q(0)$ with
$\mathcal Q(h)=\sum_{|X|=N}|\Delta(z_X)|^4\prod_{x\in X}e^{2h\epsilon_x}$.

\emph{Step 3: block factorization.} Apply Lem.~\ref{lem:pfaffian} with
$w_x=e^{2h\epsilon_x}=C+Sz_x^N$ ($C=\cosh2h$, $S=\sinh2h$, $\epsilon_x=z_x^N$).
Since $\sum_xz_x^k=V\mathbf 1_{V\mid k}$ and $|a+b-(2N-1)|\le2N-1$,
$A_{ab}/(2N)=(b-a)[C\delta_{a+b,2N-1}+S(\delta_{a+b,N-1}+\delta_{a+b,3N-1})]$.
For $j=0,\dots,\lfloor N/2\rfloor-1$, the quartet
$(j,N-1-j,N+j,2N-1-j)$ closes with $r_j=N-1-2j$, entries
$A_{12}=A_{34}=2Nr_jS$, $A_{14}=2N(N+r_j)C$, $A_{23}=2N(N-r_j)C$, and Pfaffian
$(2N)^2[r_j^2S^2+(N^2-r_j^2)C^2]=(2N)^2(NC-r_j)(NC+r_j)$. For odd $N$, the
remaining pair $(\tfrac{N-1}2,\tfrac{3N-1}2)$ has entry $2N^2C$. As $\pm r_j$
(plus $0$ for odd $N$) range over $N-1-2j$ ($j=0,\dots,N-1$),
$\mathcal Q(h)=s_N(2N)^N\prod_{j=0}^{N-1}[N\cosh2h-(N-1-2j)]$, with
$h$-independent sign $s_N=+1$ since $\mathcal Q(0)=s_N(2N)^N(2N-1)!!>0$.

\emph{Step 4.} Substituting $\cosh2h=(1+g^2)/(1-g^2)$ and
$\cosh^Vh=(1-g^2)^{-N}$ into Eq.~\eqref{eq:seafield} gives
$Z(g)/Z_0=\prod_{j=0}^{N-1}[(2j+1)+(2N-1-2j)g^2]/(2j+1)$ for $0\le g<1$, hence
for all $g$ as polynomials in $g^2$; its zeros $a=(2j+1)/(2N-1-2j)$ give
Eq.~\eqref{eq:seazeros}.
\end{proof}

\paragraph*{Statistics of the zeros.}
From Eq.~\eqref{eq:seazeros}: (a) setting $x=2j/V$, $a=x/(1-x)$ yields limiting
zero density $\rho(a)=1/[2(1+a)^2]$ per site on $(0,\infty)$; (b)
$S_1=V\sum_{j=1}^N(2j-1)^{-1}-N=\tfrac V2(\log V+\gamma_E+\log2-1)+O(V^{-1})$
(marginal $\eta=d$ log divergence); (c) the double-occupancy density
$\delta(g)=V^{-1}\sum_jg^2/(g^2+a_j)\to g^2[-\log g^2-(1-g^2)]/[2(1-g^2)^2]$,
recovering the half-filled zero-magnetization thermodynamic limit of
Refs.~\cite{MetznerVollhardt1987,GebhardVollhardt1987,KollarVollhardt2002}
(\cite[Eqs.~(32), (47)]{KollarVollhardt2002}), while Prop.~\ref{prop:sea} and
(d) below supply the exact finite-$V$ root factorization; (d) at $g^2=s/V$
($s>0$ fixed), each factor is
$\frac{2j+1+s}{2j+1}[1-\frac{s}{V}\frac{2j+1}{2j+1+s}]$ and
$\prod_{j<N}\frac{2j+1+s}{2j+1}=\frac{\Gamma(N+\frac{1+s}2)\Gamma(\frac12)}{\Gamma(N+\frac12)\Gamma(\frac{1+s}2)}$,
giving $N^{-s/2}Z(\sqrt{s/V})/Z_0\to\sqrt\pi\,e^{-s/2}/\Gamma(\tfrac{1+s}2)$.

\paragraph*{When the zeros stay away, and when they must approach $g=0$.}

\begin{theorem}[Unconditional Chern-band zero pinching; using lattice St\v{r}eda~\cite{SchulzBaldesTeufel2013}; cf.\ Wannier obstructions~\cite{DubailRead2015}]
\label{thm:chern}
\textup{[Using lattice St\v{r}eda]}\ Let $(P_\uparrow,P_\downarrow)$ be any
sequence of projectable ($Z_0>0$) spin-conserving Slater inputs on $L\times L$
tori with $N_\uparrow+N_\downarrow=V$ ($P_h=1-P_\downarrow$) in which at least
one species $\sigma\in\{\uparrow,\downarrow\}$ is the occupied projector of a
\emph{fixed} ($L$-independent) periodic, finite-range, 2D gapped hopping
Hamiltonian $h^\infty_\sigma$ with nonzero Chern number $c_\sigma\neq0$; no
matching, tilt, symmetry, or alignment-gap assumption on the other species is
needed. Let $|C|_{\max}$ denote the maximum of $|c_\sigma|$ over those species
$\sigma\in\{\uparrow,\downarrow\}$ given by such a fixed periodic gapped band
(so $|C|_{\max}=|c_\sigma|$ if only one species is a fixed Bloch band, and
$|C|_{\max}=\max(|c_\uparrow|,|c_\downarrow|)$ if both are). Then there is
$c>0$ (depending only on the fixed topological band Hamiltonian(s), gap, and
hopping range) such that, for large $L$,
\begin{equation}
  S_1\ge c\,|C|_{\max}\,V\log\log L ,
  \label{eq:chernpinch}
\end{equation}
and hence $a_{\min}\le1/(2c\,|C|_{\max}\log\log L)\to0$.
\end{theorem}

\begin{proof}[Proof of Theorem~\ref{thm:chern}]
\textbf{Setting.} Let $\Gamma=\mathbb Za_1+\mathbb Za_2\subset\mathbb R^2$ have
cell area $A_c$, placing all $n$ orbitals per cell at the cell point (which
does not affect $S_1$ or $C$). Let $h^\infty$ be a translation-invariant
Hermitian hopping of range $R_h$ ($h^\infty_{xy}=0$ for $|x-y|>R_h$) with gap
$(\mu-\Delta,\mu+\Delta)$, so $P^\infty=\mathbf 1_{(-\infty,\mu)}(h^\infty)$
has $n_{\rm occ}$ bands and Chern number $C$. On the $L\times L$ torus
($V=nL^2$, minimum-image distance $|x-y|$), the periodization $h$ (any twist)
satisfies $\mathrm{spec}\,h\subset\mathrm{spec}\,h^\infty$, so
$P=\mathbf 1_{(-\infty,\mu)}(h)$ has rank $N=n_{\rm occ}L^2$ and the same gap.
Discs of radius $\ell_L=L\min_{\gamma\neq0}|\gamma|/4$ embed isometrically.
Constants $c,C_1,\dots$ depend only on $h^\infty,\mu,\Delta$. We use:
(KF)~\emph{Ky Fan}~\cite{KyFan1949}: for Hermitian $A\ge0$ ($\lambda_1\le\lambda_2\le\cdots$)
and $\dim\mathcal K=d$, $\sum_{i\le d}\lambda_i\le\mathrm{Tr}(\Pi_{\mathcal K}A)$,
so $\mathrm{Tr}(\Pi_{\mathcal K}A)\le d\epsilon\implies\lambda_j\le2\epsilon$
for $j\le d/2$.
(CT)~\emph{Combes--Thomas}~\cite{CombesThomas1973}: if Hermitian $H$ obeys
$\sum_y|H_{xy}|(e^{\nu d(x,y)}-1)\le\delta/2$ and $\mathrm{dist}(z,\mathrm{spec}\,H)\ge\delta$,
then $|(z-H)^{-1}_{xy}|\le(2/\delta)e^{-\nu d(x,y)}$ (Schur test on
$H_\nu=e^{\nu f}He^{-\nu f}$, $f=-d(x_0,\cdot)$).
(L1)~\emph{Lattice St\v{r}eda}~\cite{Streda1982,SchulzBaldesTeufel2013}
(\cite[Thm.~7, Eq.~(51)]{SchulzBaldesTeufel2013}, Peierls-phase field so
$\delta H=0$, $\mu$ in gap): with $B=bA_c$ and
$\rho(b)=\mathcal T_B(P^{\infty,(b)})=\sum_{x\in\text{cell}}(P^{\infty,(b)})_{xx}$,
$|\partial_B\mathcal T_B(P)|=|C|/(2\pi)$, i.e.\ $|\rho'(0)|=|C|A_c/(2\pi)$
(sole imported step).

\par\smallskip\noindent\textbf{Step 1: reduction to principal minors.}
With $P_h=1-P_\downarrow$, $p_X=\det(P_\uparrow)_{XX}$, $q_Y=\det(P_h)_{YY}$
($|X|=|Y|=N_\uparrow$), Eq.~\eqref{eq:Zminors} gives
$Z(g)=\sum_{X,Y}p_Xq_Yg^{|X\triangle Y|}$ and $Z_0=\sum_Xp_Xq_X>0$. Let $U_h$
be a $V\times N_\uparrow$ isometry with $U_hU_h^\dagger=P_h$. Whenever $q_X>0$,
Cramer's rule gives $q_{X\setminus\{x\}\cup\{y\}}/q_X=|(U_h(U_h)_X^{-1})_{yx}|^2$,
summing over $y\in\mathcal L$ to $((P_h)_{XX}^{-1})_{xx}$ ($y\in X$ contributes
$\delta_{xy}$). Dropping nonnegative $q_X=0$ terms in $S_1Z_0=[g^2]Z(g)$ gives
$S_1Z_0=\sum_{|X|=N_\uparrow}p_X\sum_{x\in X,y\notin X}q_{X\setminus\{x\}\cup\{y\}}\ge\sum_{p_Xq_X>0}p_Xq_X[\mathrm{Tr}\,(P_h)_{XX}^{-1}-N_\uparrow]$.
Dividing by $Z_0$ and symmetrizing $p\leftrightarrow q$ yields
\begin{equation}
  S_1+N_\uparrow\ge\max\!\Big\{
    \mathbb E_{\mu_{\rm spin}}\!\big[\mathrm{Tr}\,(P_\uparrow)_{XX}^{-1}\big],\;
    \mathbb E_{\mu_{\rm spin}}\!\big[\mathrm{Tr}\,(P_h)_{XX}^{-1}\big]
  \Big\},
  \label{eq:S1trace}
\end{equation}
with $\mu_{\rm spin}(X)=p_Xq_X/Z_0$ (equality if $\mathrm{supp}(p)=\mathrm{supp}(q)$).
Pick $P\in\{P_\uparrow,P_h\}$ from the eligible fixed periodic gapped species
achieving $|C|=|C|_{\max}>0$ (using $-h_\downarrow$ if $P=P_h$). It suffices to prove
\begin{equation}
  \mathrm{Tr}\,P_{XX}^{-1}\ge c\,|C|\,V\log\log L
  \label{eq:traceQ}
\end{equation}
for all $|X|=N_\uparrow$ with $\det P_{XX}>0$ and $L\ge L_0$, giving
Eq.~\eqref{eq:chernpinch} (shrinking $c$ to absorb $-N_\uparrow$) and
$a_{\min}\le V/(2S_1)$ [Prop.~\ref{prop:pinch}(i)].

\par\smallskip\noindent\textbf{Step 2: uniform field with gridded Dirac strings.}
Fix integer $k\ge1$ with $a=L/k\ge a_0$ (Step~4), $\sigma=\pm1$, $m=k^2$, and
$b=2\pi\sigma m/(L^2A_c)=2\pi\sigma/(a^2A_c)$. Let $\hat\chi$ solve
$\Delta\hat\chi=2\pi/A_c-2\pi\sum_{\gamma\in\Gamma}\delta_\gamma$ on
$\mathbb R^2/\Gamma$; since $\hat\chi(y)=-\log|y|+\text{(smooth)}$ near $0$,
$|\nabla\hat\chi(y)|\le1/\mathrm{dist}(y,\Gamma)+c_1$. For $s\in\mathbb R^2$,
$\chi_s(x)=\sigma\hat\chi((x-s)/a)$ is $L\Gamma$-periodic, and
$A_s=(-\partial_2\chi_s,\partial_1\chi_s)$ obeys
$\mathrm{curl}\,A_s=b-2\pi\sigma\sum_{D\in\mathcal D_s}\delta_D$ on
$\mathcal D_s=(s+a\Gamma)/L\Gamma$ ($|\mathcal D_s|=m$), with
\begin{equation}
  |A_s(x)|\le1/d_s(x)+c_1/a,\qquad d_s(x)=\mathrm{dist}(x,\mathcal D_s).
  \label{eq:Asbound}
\end{equation}
Call $s$ \emph{good} (a.e.\ $s$) if no segment $[x,y]$ ($|x-y|<\ell_L$) meets
$\mathcal D_s$. For good $s$ and $|x-y|<\ell_L$, set
$\beta_s(x,y)=\int_{[x,y]}A_s\cdot dl+c_s\cdot(y-x)$ and
$h^{(s)}_{xy}=h_{xy}e^{i\beta_s(x,y)}$ (keeping twists of $h$). Then:
(a)~\emph{Small loops:} in any disc of radius $<\ell_L$, Stokes gives
$\sum\beta_s\equiv b\cdot\mathrm{Area}\pmod{2\pi}$.
(b)~\emph{Gauge equivalence:} fix good $s_*$ ($c_{s_*}=0$) and choose $c_s$
($|c_s|\le c_2/L$) so the torus-cycle periods of $A_s+c_s-A_{s_*}$ lie in
$2\pi\mathbb Z$. Then
$e^{i\varphi(x)}=\exp(i\int_{x_0}^x(A_s+c_s-A_{s'}-c_{s'})\cdot dl)$ is
single-valued for good $s,s'$, $\beta_s-\beta_{s'}\equiv\varphi(y)-\varphi(x)$,
and $D=\mathrm{diag}(e^{-i\varphi(x)})$ gives
\begin{equation}
  h^{(s)}=D\,h^{(s')}D^\dagger\qquad\text{exactly}.
  \label{eq:shiftgauge}
\end{equation}
(c)~\emph{Phase bound:} let $w_s(y)=\max|\beta_s(x',y')|$ over edges $(x',y')$
of $h$ with $|x'-y|\le R_h$. For $d_s(y)\ge4R_h$, Eq.~\eqref{eq:Asbound} gives
$|\beta_s|\le R_h(2/d_s(y)+c_1/a+c_2/L)$; otherwise
$\min\{1,w_s^2\}\le\max\{1,16R_h^2\}\min\{1,d_s(y)^{-2}\}$. Together,
\begin{equation}
  \min\{1,w_s(y)^2\}\le C_1\big(\min\{1,d_s(y)^{-2}\}+a^{-2}\big).
  \label{eq:wsbound}
\end{equation}

\par\smallskip\noindent\textbf{Step 3: gap persistence.}
Following Nenciu~\cite{Nenciu1991}, we bound $\|(z-h^{(s)})^{-1}\|\le C_2$ (and
for $h^{\infty,(b)}$) when $|b|\le b_0$, $L\ge L_1$, $s$ is good, and
$\mathrm{dist}(z,\mathrm{spec}\,h^\infty)\ge\min\{1,\Delta/2\}$. Let
$R=(z-h)^{-1}$ ($|R_{xy}|\le Ce^{-\nu|x-y|}$ by (CT)) and
$S_{xy}=e^{i\beta_s(x,y)}R_{xy}\mathbf 1_{|x-y|<\ell_L}$. By (a),
$e^{i\beta_s(x,y)+i\beta_s(y,w)}=e^{i\beta_s(x,w)+i\Phi}$ with
$\Phi\equiv b\cdot\mathrm{Area}(x,y,w)$ and $|e^{i\Phi}-1|\le|b||x-y||y-w|/2$.
For $|x-w|<\ell_L-R_h$,
$((z-h^{(s)})S)_{xw}=\delta_{xw}+e^{i\beta_s(x,w)}\sum_y(z-h)_{xy}R_{yw}(e^{i\Phi}-1)$,
so $(z-h^{(s)})S=1+T$ with $|T_{xw}|\le C|b|e^{-\nu'|x-w|}$ for
$|x-w|<\ell_L-R_h$ and $\le Ce^{-\nu\ell_L/2}$ otherwise. By Schur's test,
$\|T\|\le C|b|+CL^2e^{-\nu\ell_L/2}\le\tfrac12$ (and likewise for
$S(z-h^{(s)})=1+T'$) for $|b|\le b_0$, $L\ge L_1$, giving
$\|(z-h^{(s)})^{-1}\|\le2\|S\|\le C_2$ (plane case without truncation). On a
rectangular contour $\mathcal C$ crossing $\mathbb R$ at $\mu$ and
$\min\mathrm{spec}\,h^\infty-1$ at distance $\min\{1,\Delta/2\}$ from the
segment between them, $P^{(s)}=(2\pi i)^{-1}\oint_{\mathcal C}(z-h^{(s)})^{-1}dz$
and (CT) gives
\begin{equation}
  |(z-h^{(s)})^{-1}_{xy}|\le C_3e^{-\nu_3|x-y|}\qquad(z\in\mathcal C),
  \label{eq:resdecay}
\end{equation}
and likewise for $h$ and $h^{\infty,(b)}$.

\par\smallskip\noindent\textbf{Step 4: rank drop.}
\emph{Locality:} on the disc $B$ of radius $\ell_L$ around $x$ (lift $\tilde x$),
$h^{(s)}$ and $h^{\infty,(b)}$ share moduli and loop holonomies modulo $2\pi$
by (a), so a diagonal unitary $J$ intertwines them on $B$. With
$\chi=\mathbf 1_B$, $E=(z-h^{(s)})J\chi-J\chi(z-h^{\infty,(b)})$ lives within
$R_h$ of $\partial B$; $J\chi R^\infty-R^{(s)}J\chi=R^{(s)}ER^\infty$,
Eq.~\eqref{eq:resdecay}, and contour integration over $\mathcal C$ give
$|P^{(s)}_{xx}-P^{\infty,(b)}_{\tilde x\tilde x}|\le C_4Le^{-\nu_3\ell_L/2}$.
\emph{Rank:} summing over $x$ yields
$\mathrm{rank}\,P^{(s)}=L^2\rho(b)+O(VLe^{-\nu_3\ell_L/2})$ and
$N=L^2\rho(0)+O(VLe^{-\nu_3\ell_L/2})$. By (L1),
$L^2(\rho(b)-\rho(0))=\sigma\,\mathrm{sgn}(\rho'(0))|C|m+L^2o(b)$
($L^2|b|=2\pi m/A_c$). Choosing $\sigma=-\mathrm{sgn}\,\rho'(0)$ and
$b_\eta\le b_0$ with $|o(b)|\le|C|A_c|b|/(8\pi)$ for $|b|\le b_\eta$, every
$a\ge a_0=\max\{1,(2\pi/(b_\eta A_c))^{1/2}\}$ and $L\ge L_2$ satisfy
\begin{equation}
  \mathrm{rank}\,P^{(s)}\le N-|C|m/2 ,
  \label{eq:rankdrop}
\end{equation}
independent of good $s$ by Eq.~\eqref{eq:shiftgauge} (the sole use of $C\neq0$).

\par\smallskip\noindent\textbf{Step 5: small eigenvalues of $P_{XX}$.}
Fix $|X|=N$ ($\det P_{XX}>0$) and $\mathcal K_s=\{v\in\ell^2(X):P^{(s)}v=0\}$.
By Eqs.~\eqref{eq:rankdrop} and~\eqref{eq:shiftgauge}, $d=\dim\mathcal K_s\ge|C|m/2$
is $s$-independent with $\Pi_{\mathcal K_s}=D\Pi_{\mathcal K_{s_*}}D^\dagger$.
For $v\in\mathcal K_s$, $Pv=(2\pi i)^{-1}\oint_{\mathcal C}R\,\delta h\,R^{(s)}v\,dz$
with $|\delta h_{xy}|=|(h-h^{(s)})_{xy}|\le2|h_{xy}|\min\{1,w_s(y)\}$.
Cauchy--Schwarz gives $\|\delta h\,u\|^2\le4h_1^2\sum_y\min\{1,w_s(y)^2\}|u_y|^2$
($h_1=\max_x\sum_y|h_{xy}|$); taking $u=R^{(s)}v$ and using
Eq.~\eqref{eq:resdecay} yields
\begin{equation}
  \langle v,P_{XX}v\rangle=\|Pv\|^2\le C_5\sum_xq_s(x)|v_x|^2,
  \label{eq:lemmaK}
\end{equation}
with $q_s(x)=\sum_ye^{-\nu_3|x-y|}\min\{1,w_s(y)^2\}$. Averaging $s$ uniformly
over a cell of $a\Gamma$ (Voronoi cell $W_a$ of radius $\le c_3a$),
Eq.~\eqref{eq:wsbound} gives
$\mathbb E_s\min\{1,w_s(y)^2\}\le C_1a^{-2}(A_c^{-1}\int_{W_a}\min\{1,|t|^{-2}\}dt+1)\le C_6(1+\log a)/a^2$,
hence $\mathbb E_sq_s(x)\le C_7(1+\log a)/a^2$. By Eq.~\eqref{eq:lemmaK} and
diagonality of $D,Q_s=\mathrm{diag}(q_s)$,
$\mathbb E_s\mathrm{Tr}(\Pi_{\mathcal K_s}P_{XX})\le C_5\sum_x(\Pi_{\mathcal K_{s_*}})_{xx}\mathbb E_sq_s(x)\le C_5C_7\,d\,(1+\log a)/a^2$.
Picking good $s$ below the mean and applying (KF) gives, with $C_Q=2C_5C_7$,
\begin{equation}
  \lambda_j(P_{XX})\le C_Q\,\frac{1+\log a}{a^2}\qquad(j\le|C|k^2/4),
  \label{eq:smalleig}
\end{equation}
for all $k$ with $a=L/k\ge a_0$ and $L\ge L_0$.

\par\smallskip\noindent\textbf{Step 6: dyadic sum.}
Put $I=\lfloor\log_2(L/a_0)\rfloor$, $k_i=2^i$, $a_i=L/2^i$, and
$j_i=\lfloor|C|4^i/4\rfloor$ ($1\le i\le I$). On $j_{i-1}<j\le j_i$
($2\le i\le I$), Eq.~\eqref{eq:smalleig} gives
$\lambda_j\le C_Q4^i(1+\log a_i)/L^2$ with $j_i-j_{i-1}\ge|C|4^i/8$, so
$\mathrm{Tr}\,P_{XX}^{-1}\ge\sum_{i=2}^I(j_i-j_{i-1})/\max_{j\le j_i}\lambda_j\ge\frac{|C|L^2}{8C_Q}\sum_{i=2}^I(1+\log a_i)^{-1}$.
With $t=I-i$, $1+\log a_i\le C_8(1+t)$ bounds the sum below by
$C_8^{-1}\log(I-1)\ge c\log\log L$, giving Eq.~\eqref{eq:traceQ}.
\end{proof}

Neither logarithm is expected to be sharp. Conversely, App.~\ref{app:sm_zeros}
certifies $\inf_La_{\min}>0$ for inherited order (Prop.~\ref{prop:cert_a}),
mass operators (Prop.~\ref{prop:cert_b}), dimer/plaquette frames
(Prop.~\ref{prop:cert_c}), stacks (Prop.~\ref{prop:cert_d}), and compact
degree-one chains (Thm.~\ref{thm:compactd1}, Cor.~\ref{cor:cert_e}); all have
$c_\uparrow=c_\downarrow=0$ unconditionally by Thm.~\ref{thm:chern} (including
$\sup_L\mu_*<1$ in Prop.~\ref{prop:cert_a} for arbitrary $P_\downarrow$). Yet
the converse of Thm.~\ref{thm:chern} fails (Prop.~\ref{prop:bilayer}), leaving:

\begin{conjecture}
\label{conj:w1}
\textup{[Open]}\ If the up band of a fixed periodic gapped spin-conserving input
in the matched class $\mathcal O$ has rank one and Chern number zero, then
$\inf_La_{\min}>0$.
\end{conjecture}

\noindent (The rank-one hypothesis is necessary: the coupled $C=0$ bilayer
counterexample with localized Wannier functions yet pinching zeros at $t=0$ is
established in Prop.~\ref{prop:bilayer} below once the zero-gap perturbation
certificates are in place.)

Next, $Z_s(g)=F(g,\tfrac\pi2)=\sum_ks_kg^{2k}$ generates $M_\varphi$ moments at
$g=\tanh h$ [Eq.~\eqref{eq:Zsfield}]; write $Z(g)=F(g,0)=\sum_kd_kg^{2k}$
(Sec.~\ref{sec:zeros}).

\begin{proposition}[The norm dominates the spin end]
\label{prop:domination}
For every spin-conserving Slater input with $N_\uparrow+N_\downarrow=V$ and
$Z_0>0$: (i) $|s_k|\le d_k$ for all $k$, hence $|Z_s(g)|\le Z(|g|)$ for all
$g\in\mathbb C$ and $\langle e^{hM_\varphi}\rangle_\Psi\le\cosh^Vh\,Z(\tanh h)/Z_0$
for $h\in\mathbb R$.
(ii) For every site set $T$,
$\big|\big\langle\prod_{x\in T}\mathbf n_x\cdot\boldsymbol\sigma_x\big\rangle_\Psi\big|
\le W_T/W_\emptyset$.
\end{proposition}

By Prop.~\ref{prop:away}(i),
$\sum_{y\neq x}|\langle(\mathbf n_x\cdot\boldsymbol\sigma_x)(\mathbf n_y\cdot\boldsymbol\sigma_y)\rangle_\Psi|\le1/a_{\min}$,
so divergent in-plane susceptibility forces $a_{\min}\to0$. The converse fails
in the staggered chain below (whereas the 1D Fermi sea has logarithmically
divergent susceptibility $1+2S_1/V\sim\log V$ despite lacking spontaneous order).

\begin{proof}[Proof of Proposition~\ref{prop:domination}]
With site weights $g_x$, Eq.~\eqref{eq:amplitudes} gives
$W_T=\sum_{X\triangle Y=T}p_Xq_Y$, while Prop.~\ref{prop:endpoints}(iv)'s proof
gives $Z_0\langle\prod_{x\in T}\mathbf n_x\cdot\boldsymbol\sigma_x\rangle_\Psi=\sum_{X\triangle Y=T}\overline{\omega_X}\omega_Y$
($\omega_X=a_X\overline{b_X}e^{i\varphi(X)}$). Since
$|\overline{\omega_X}\omega_Y|=\sqrt{p_Xq_Yp_Yq_X}\le\tfrac12(p_Xq_Y+p_Yq_X)$
and $X\triangle Y=T$ is symmetric, the modulus is $\le W_T$, proving (ii).
Summing over $|T|=2k$ gives $|s_k|\le d_k$, $|Z_s(g)|\le Z(|g|)$, and by
Eq.~\eqref{eq:Zsfield} the $h\in\mathbb R$ bound.
\end{proof}

\paragraph*{Converse counterexample: staggered chain.}
Fill the up lower band on a chain with potential $\pm m$ on $A,B$, hopping $t$,
$L$ cells, and closed-shell twists (APBC even $L$, PBC odd $L$, excluding
$k=\pi$), with down electrons on $B$. Then $K=2N^\uparrow_B$,
$Z(u)=\det(1-P_{BB}+uP_{BB})=\prod_k(1-\nu_k+\nu_ku)$ with
$\nu_k=(1+m/E_k)/2$, $E_k=(m^2+\epsilon_k^2)^{1/2}$, and
$a_k=(E_k-m)/(E_k+m)$. Linear vanishing of $\epsilon_k$ at $k=\pi$ gives
$a_{\min}\simeq\pi^2t^2/(4m^2L^2)\to0$, while $\Psi$ is the single state with
up spins on $A$ (vanishing off-site in-plane correlations).

With $z=(1-g)/(1+g)=e^{-2h}$, $M_\varphi=V-2n$ ($n$ anti-aligned sites):

\begin{proposition}[Structure of the spin zeros]
\label{prop:spinzeros}
(i) $Z_s(g)/Z_0=(1+g)^V\sum_{n=0}^V\mathcal P_\varphi(n)\,z^n$, where
$\mathcal P_\varphi(n)\ge0$ is the probability of $n$ anti-aligned sites in
$\Psi$ and $\mathcal P_\varphi(n)=\mathcal P_\varphi(V-n)$; hence $Z_s(g)>0$ on
$-1<g<1$.
(ii) For every $\chi$, $F(g,\chi)/(1+g)^V$ is a real self-reciprocal polynomial
in $z$ [Eq.~\eqref{eq:Fstructure}]. Its nonzero finite zeros ($z\neq0,\infty$;
$z=0$ occurs only with matching degree drop when $c_0=0$) lie on $|z|=1$
(imaginary $g$ axis plus $g=\infty$) or form quadruplets
$(z,\bar z,1/z,1/\bar z)$ (real pairs $\pm g$ for real $z$). At $\chi=0$ none
leave the axis (Theorem~\ref{thm:zeros}); at $\chi=\pi/2$ real zeros obey
$|g|\ge1$ by (i).
(iii) Under continuous variation of the input or $\chi$, a simple zero on
$|z|=1$ stays on $|z|=1$ until it collides with another zero.
\end{proposition}

On the matched class $1-P_\downarrow=D_\varphi P_\uparrow D_\varphi^\dagger$,
Lem.~\ref{lem:coherent} gives $Z_s=Z$ (Sec.~\ref{sec:zeros} applies). Leaving
it, simple zeros stay imaginary until collision, multiple zeros can split off
linearly generically (or quadratically along the axis, e.g.\ perturbing one of
two identical balanced dimers), and for $M<V/2$ the $V-2M$ zeros at $\infty$
can enter along real $|g|>1$. Small-$V$ runs off the matched class find
70--80\% of $Z_s$ zeros off-axis without approaching $(-1,1)$
(App.~\ref{app:reczeros}); large-$V$ pinching of $(-1,1)$ and scaling remain
open (Sec.~\ref{sec:chi}).

\begin{proof}[Proof of Proposition~\ref{prop:spinzeros}]
(i) For $h\in\mathbb R$,
$\langle e^{hM_\varphi}\rangle_\Psi/\cosh^Vh=\sum_n\mathcal P_\varphi(n)(e^h/\cosh h)^Ve^{-2hn}=(1+g)^V\sum_n\mathcal P_\varphi(n)z^n$,
extending to all $g$ as polynomials. Since $e^{i\pi S^z_{\rm tot}}$ flips every
$\mathbf n_x\cdot\boldsymbol\sigma_x$ while multiplying definite-$S^z_{\rm tot}$
$\Psi$ by a phase, $\mathcal P_\varphi(n)=\mathcal P_\varphi(V-n)$. On
$-1<g<1$, $z>0$ makes the sum positive.
(ii) By Eq.~\eqref{eq:Fstructure}, $F(g,\chi)/(1+g)^V=\sum_nc_n(\chi)z^n$ with
real $c_n=c_{V-n}$, so nonzero finite roots are closed under $z\mapsto\bar z$
and $z\mapsto1/z$ ($z=0$ occurs only with degree drop when $c_0=0$).
(iii) Near a simple unit-circle zero $z_0$ at $t_0$, Hurwitz's theorem gives a
unique continuous zero $z(t)$ in a small disc; if $|z(t)|\neq1$, then
$1/\overline{z(t)}\neq z(t)$ would yield a second zero in the disc for $t$ near
$t_0$, a contradiction.
\end{proof}

\subsection{Technical lemmas, compact-chain certificates, and bilayer counterexample}
\label{app:sm_zeros}

\paragraph*{Thin-slab Lieb--Schultz--Mattis bound.}
For a Slater product $\Phi$ with projectors $P_\sigma$ ($N_\uparrow+N_\downarrow=V$,
$Z_0>0$), let $\Pi_k$ project onto $K=k$, $c_\sigma(q)=\sum_y\bar q_yc_{y\sigma}$
($q\in\mathbb C^V$), and $\Psi=\Pi_0\Phi/\sqrt{Z_0}$.

\begin{lemma}[Per-half bound]
\label{lem:perhalf}
For a Slater product $\Phi$ as above with $Z_0>0$ and orthonormal bases $\{q\}$
of $\mathrm{ran}(1-P_\sigma)$, every $v\in\mathrm{ran}\,\Pi_0$ and
$\eta\in\mathrm{ran}\,\Pi_2$ with $N\eta=V\eta$ satisfy
\begin{equation}
  \sum_{\sigma,q}\big\|\Pi_1c_\sigma(q)(v+\eta)\big\|^2
  \ge\|v\|^2-|\langle\Psi,v\rangle|^2 .
  \label{eq:perhalf}
\end{equation}
\end{lemma}

\begin{proof}
Fix $0<g\le1$, $T_g=g^{K/2}=\prod_x\vartheta(n_x)$ ($\vartheta(n)=g^{(n-1)^2/2}$).
\emph{Step~1:} $e_i=T_gc_iT_g^{-1}=c_ir(n_x)$ ($i=(x,a)$, $r(n)=\vartheta(n-1)/\vartheta(n)$,
$r(1)^2=g,r(2)^2=1/g$) anticommute, $\{e_{xa},e^\dagger_{yb}\}=0$ ($x\neq y$),
and
\begin{equation}
  \{e_{xa},e^\dagger_{xb}\}=r(n_x+1)^2\delta_{ab}
  -\big[r(n_x+1)^2-r(n_x)^2\big]c^\dagger_{xb}c_{xa} .
  \label{eq:weightedCAR}
\end{equation}
\emph{Step~2:} With $P=(1-P_\uparrow)\oplus(1-P_\downarrow)$,
$(B\psi)_i=g^{-1/2}\sum_jP_{ij}e_j\psi$, and
$K_P\equiv B^\dagger B=g^{-1}\sum_{\sigma,q}e_\sigma(q)^\dagger e_\sigma(q)$
($e_\sigma(q)=T_gc_\sigma(q)T_g^{-1}$), $\ker K_P|_{N=V}=\mathbb C\,T_g\Phi$.
For $\Theta=B\psi$ ($P\Theta=\Theta$),
$\|B^\dagger\Theta\|^2=g^{-1}\sum_{ij}\langle\Theta_i,\{e_i,e^\dagger_j\}\Theta_j\rangle-g^{-1}\sum_{ij}\langle e_j\Theta_i,e_i\Theta_j\rangle$.
With $\Xi_{jk}=e_je_k\psi=-\Xi_{kj}$, $e_j\Theta_i=g^{-1/2}\sum_kP_{ik}\Xi_{jk}$
turns the second sum into $-g^{-2}\|(P\otimes P)\Xi\|^2$, while
Eq.~\eqref{eq:weightedCAR} turns the first into
$g^{-1}\sum_x\langle\Theta(x),C_x\Theta(x)\rangle$ with
$\Theta(x)=\sum_a|a\rangle\otimes\Theta_{xa}$,
$C_x=r(n_x+1)^2-[r(n_x+1)^2-r(n_x)^2]\Omega_x$,
$\Omega_x=\sum_{ab}|a\rangle\langle b|\otimes c^\dagger_{xb}c_{xa}$:
\begin{equation}
  \|B^\dagger B\psi\|^2=g^{-1}\sum_x\langle\Theta(x),C_x\Theta(x)\rangle
  +g^{-2}\|(P\otimes P)\Xi\|^2 .
  \label{eq:bochnerB}
\end{equation}
\emph{Step~3:} $C_x$ has eigenvalues $g$ ($n_x=0$), $\{g,2/g-g\}$ ($n_x=1$,
$\Omega_x=\pm1$), and $1/g$ ($n_x=2$), all $\ge g$ for $0<g\le1$. Thus
Eq.~\eqref{eq:bochnerB} gives $\|B^\dagger B\psi\|^2\ge\|B\psi\|^2$, so every
nonzero eigenvalue of $K_P$ is $\ge1$ and every $w$ with $N=V$ obeys
\begin{equation}
  \langle w,K_Pw\rangle\ge\|w\|^2-|\langle\widehat\psi_g,w\rangle|^2,\qquad
  \widehat\psi_g=T_g\Phi/\|T_g\Phi\| .
  \label{eq:gapg}
\end{equation}
For $w=T_g(v+\eta)$, $T_g=g^{k/2}$ on $\mathrm{ran}\,\Pi_k$ gives
$\langle w,K_Pw\rangle=\sum_{\sigma,q}\|\Pi_1c_\sigma(q)(v+\eta)\|^2+g^2\sum_{\sigma,q}\|\Pi_3c_\sigma(q)\eta\|^2$,
$\|w\|^2=\|v\|^2+g^2\|\eta\|^2$, and
$\langle\widehat\psi_g,w\rangle=Z(g)^{-1/2}(\langle\Phi_0,v\rangle+g^2\langle\Phi_2,\eta\rangle)$;
taking $g\to0$ gives Eq.~\eqref{eq:perhalf}.
\end{proof}

\begin{proposition}[A Lieb--Schultz--Mattis-type bound~\cite{LiebSchultzMattis1961,Hastings2004}]
\label{prop:lsm}
Let $\Phi=\Gamma(G)\Phi_S$ be a site-local pseudospin rotation of a Slater
product $\Phi_S$ with projectors $P_\sigma$ ($N_\uparrow+N_\downarrow=V$,
$Z_0>0$) on a lattice with a cyclic coordinate of length $L_1$ and $W=V/L_1$
sites per slab. Assume $\Phi$ is translation-invariant along the cycle,
$N_\uparrow/L_1\notin\mathbb Z$ ($N_\uparrow=\mathrm{rank}\,P_\uparrow$), and
$P_\sigma$ has finite first moment $m_1$ along the cycle. Then
\begin{equation}
  a_{\min}\le\frac{\pi^2m_1^2W}{L_1-\pi^2m_1^2W}
  \qquad\text{whenever } L_1>\pi^2m_1^2W .
  \label{eq:lsm}
\end{equation}
\end{proposition}

Informative only for $L_1\gg W$, the bound is vacuous if $\Phi$ itself is a
translation-invariant Slater product ($\|[u,P_\uparrow]\|<1\implies N_\uparrow\in L_1\mathbb Z$,
so $2\pi m_1\ge L_1$), but nontrivial when translation acts on $\Phi_S$ via a
non-diagonal pseudospin rotation ($2N_\uparrow/L_1\in\mathbb Z$). An isotropic
2D version is open: even-$L$ square tori with one site/cell have
$N_\uparrow/L=L/2\in\mathbb Z$; odd$\times$even tori give only $O(L_2/L_1)=O(1)$
in Eq.~\eqref{eq:twist}; and $K_P$ of Lem.~\ref{lem:perhalf} diverges as
$g^{-2}$ on doubly occupied sites as $g\to0$ (with $\mathrm{gap}(K_P)\ge1$ at
$g>0$ by Eq.~\eqref{eq:gapg}), while published multidimensional LSM theorems
assume finite-range rather than exponentially quasilocal parent interactions.

\begin{proof}[Proof of Proposition~\ref{prop:lsm}]
\textbf{Setting.} Let $x\mapsto x_1\in\mathbb Z_{L_1}$, $(T_1x)_1=x_1+1$,
$T_1c_{x\sigma}T_1^{-1}=c_{T_1x,\sigma}$, cyclic distance $d_1$,
$\theta_x=2\pi x_1/L_1$, $u=\mathrm{diag}(e^{i\theta_x})$,
$W_\uparrow=e^{i\sum_x\theta_xn_{x\uparrow}}$,
$W_\downarrow=e^{-i\sum_x\theta_xn_{x\downarrow}}$, $\omega=e^{i\sum_x\theta_x}$.
On $\mathrm{ran}\,\Pi_0$, $W_\uparrow=\omega^{1/2}e^{i\sum_x\theta_xS^z_x}=\omega W_\downarrow$,
so $z=\langle e^{i\sum_x\theta_xS^z_x}\rangle_\Psi$ obeys
$|z|=|\langle\Psi|W_\uparrow|\Psi\rangle|$. Here $\Gamma(G)$
(App.~\ref{app:functional}) has $G=\bigoplus_xG_x$ ($G_x\in U(2)$ on $(c_x,d_x)$
of Sec.~\ref{sec:Fdef}), $T_1\Phi=e^{i\gamma}\Phi$, and
$m_1=\max_\sigma\sup_x\sum_y|(P_\sigma)_{xy}|d_1(x,y)$.

\par\smallskip\noindent\textbf{Step 0: reduction to $\Phi_S$.}
Since $(n_x-1)^2=n^c_x+n^d_x-2n^c_xn^d_x$ is $G_x$-invariant,
$[\Gamma(G),K]=0$, so $Z(g),a_\alpha,S_1$ match for $\Phi,\Phi_S$; on
$\mathrm{ran}\,\Pi_0$, $\Gamma(G)$ acts diagonally as
$D=\prod_x(\det G_x)^{n_{x\uparrow}}$, leaving $|z|$ unchanged. Working with
$\Phi_S$ (written $\Phi$ except in Step~2), set $\Phi_0=\Pi_0\Phi=Z_0^{1/2}\Psi$,
$\Phi_2=\Pi_2\Phi$ ($\|\Phi_2\|^2=S_1Z_0$ by Eq.~\eqref{eq:S1}). Since
$c_{y\sigma}$ maps $\mathrm{ran}\,\Pi_k$ to $\mathrm{ran}(\Pi_{k-1}+\Pi_{k+1})$,
\begin{equation}
  \Pi_1c_\sigma(q)(\Phi_0+\Phi_2)=\Pi_1c_\sigma(q)\Phi ,
  \label{eq:E1}
\end{equation}
vanishing for $q\in\mathrm{ran}(1-P_\sigma)$.

\par\smallskip\noindent\textbf{Step 1a: variational lower bound.}
For any $\theta$ (without translation symmetry) we show
\begin{equation}
  1-|z|^2\le\tfrac14\big[\varepsilon_\uparrow^2(N_\uparrow+S_1)
  +\varepsilon_\downarrow^2(N_\downarrow+S_1)\big]
  \le\tfrac14\varepsilon^2(V+2S_1),
  \label{eq:twist}
\end{equation}
with $\varepsilon_\sigma=\|[u,P_\sigma]\|$, $\varepsilon=\max_\sigma\varepsilon_\sigma$.
Take $v=W_\uparrow\Phi_0\in\mathrm{ran}\,\Pi_0$ and
$\eta=\tfrac12(W_\uparrow+\omega W_\downarrow)\Phi_2\in\mathrm{ran}\,\Pi_2$;
then $v+\eta=\tfrac12W_\uparrow(\Phi_0+\Phi_2)+\tfrac12\omega W_\downarrow(\Phi_0+\Phi_2)$,
$\|v\|^2=Z_0$, $|\langle\Psi,v\rangle|^2=Z_0|z|^2$, and Lem.~\ref{lem:perhalf}
gives
\begin{equation}
  \sum_{\sigma,q}\|\Pi_1c_\sigma(q)(v+\eta)\|^2\ge Z_0(1-|z|^2) .
  \label{eq:twistlower}
\end{equation}

\par\smallskip\noindent\textbf{Step 1b: Gram-matrix upper bound.}
Using $W_\uparrow^{-1}c_\uparrow(q)W_\uparrow=c_\uparrow(\bar uq)$,
$W_\downarrow^{-1}c_\downarrow(q)W_\downarrow=c_\downarrow(uq)$, and
Eq.~\eqref{eq:E1}, any $q\in\mathrm{ran}(1-P_\sigma)$ gives
$\Pi_1c_\uparrow(q)(v+\eta)=\tfrac12W_\uparrow\Pi_1c_\uparrow(X_\uparrow q)\Phi$
($X_\uparrow=P_\uparrow\bar u(1-P_\uparrow)$) and
$\Pi_1c_\downarrow(q)(v+\eta)=\tfrac12\omega W_\downarrow\Pi_1c_\downarrow(X_\downarrow q)\Phi$
($X_\downarrow=P_\downarrow u(1-P_\downarrow)$). With $\mathcal G_\sigma$ the
Gram matrix of $f_{y\sigma}=\Pi_1c_{y\sigma}\Phi$,
$\sum_q\|\Pi_1c_\sigma(X_\sigma q)\Phi\|^2=\mathrm{Tr}[\mathcal G_\sigma\overline{X_\sigma X_\sigma^\dagger}]\le\|X_\sigma\|^2\mathrm{Tr}\,\mathcal G_\sigma$.
By Eq.~\eqref{eq:E1}, $f_{y\sigma}=c_{y\sigma}\Phi_0+\Pi_1c_{y\sigma}\Phi_2$
splits orthogonally (empty site at $y$ vs.\ elsewhere), with
$\sum_y\|c_{y\sigma}\Phi_0\|^2=N_\sigma Z_0$ and
$\sum_y\|\Pi_1c_{y\sigma}\Phi_2\|^2=\sum_y\|Q_y\Phi_2\|^2=\|\Phi_2\|^2=S_1Z_0$
($Q_y$ projects onto double occupancy at $y$), giving
$\mathrm{Tr}\,\mathcal G_\sigma=(N_\sigma+S_1)Z_0$. Since
$[u,P]=(1-P)uP-Pu(1-P)$ has orthogonal block domains and ranges,
$\|X_\sigma\|\le\varepsilon_\sigma$; combining with Eq.~\eqref{eq:twistlower}
proves Eq.~\eqref{eq:twist}.

\par\smallskip\noindent\textbf{Step 2--4: LSM shift, Schur test, conclusion.}
Since $[T_1,P_G]=0$, $T_1\Psi=e^{i\gamma}\Psi$ and
$T_1W_\uparrow T_1^{-1}=W_\uparrow e^{-2\pi iN_\uparrow/L_1}$ force $z=0$ when
$N_\uparrow/L_1\notin\mathbb Z$ (likewise if $T_1\Phi\propto\Gamma(G')\Phi$).
Since $|[u,P_\sigma]_{xy}|\le(2\pi/L_1)d_1(x,y)|P_{\sigma,xy}|$ is symmetric,
Schur's test gives $\varepsilon\le2\pi m_1/L_1$. With $z=0$ and $V=L_1W$,
Eq.~\eqref{eq:twist} yields $1+2S_1/V\ge L_1/(\pi^2m_1^2W)$, and
Prop.~\ref{prop:pinch}(i) ($2S_1/V\le1/a_{\min}$) gives Eq.~\eqref{eq:lsm}.
\end{proof}

\paragraph*{Zero-free certificates (a)--(e).}
Throughout, the input is a Slater product $(P_\uparrow,P_\downarrow)$ with
$N_\uparrow+N_\downarrow=V$, $Z_0>0$, $D=K/2$, and $Z(g)=\mathbb E\,g^{2D}$
(independent determinantal spin laws $\det(P_\sigma)_{TT}$). We use the
Fubini--Study metric $\angle(v,w)=\arccos|\langle v,w\rangle|$ on unit rays and
$\angle(v,\mathcal S)=\arccos\|\Pi_{\mathcal S}v\|$ (unitarily invariant, with
triangle inequality $\angle(x,\mathcal S)\le\angle(x,y)+\angle(y,\mathcal S)$).

\begin{lemma}[Sign average]
\label{lem:signavg}
Let $U_\sigma$ be isometries onto $\mathrm{ran}\,P_\sigma$ and
$W_s=U_\downarrow^\dagger\,\mathrm{diag}(s)\,U_\uparrow$ for $s\in\{\pm1\}^V$.
Then
\begin{equation}
  2^{-V}\sum_s\det\big(y+W_s^\dagger W_s\big)
  =y^{N_\uparrow}Z\big(\sqrt{1+1/y}\,\big).
  \label{eq:signavg}
\end{equation}
\end{lemma}

\begin{proof}
By Cauchy--Binet,
$\det(y+W_s^\dagger W_s)=\sum_ky^{N_\uparrow-k}\sum_{|I|=|J|=k}|\det W_s[I,J]|^2$
with $\det W_s[I,J]=\sum_{|X|=k}s^X\overline{\det U_\downarrow[X,I]}\det U_\uparrow[X,J]$.
Averaging over $s$ uses $2^{-V}\sum_ss^Xs^{X'}=\delta_{XX'}$ and
$\sum_J|\det U_\sigma[X,J]|^2=\det(P_\sigma)_{XX}$, yielding
$\sum_ky^{N_\uparrow-k}\sum_{|X|=k}\det(P_\uparrow)_{XX}\det(P_\downarrow)_{XX}
=\sum_ky^{N_\uparrow-k}\mathbb E\binom Dk=y^{N_\uparrow}\mathbb E(1+1/y)^D$.
\end{proof}

\begin{lemma}[Angles]
\label{lem:angles}
(i) If $\|P_\uparrow-\mathbf 1_A\|\le\sin\theta_\uparrow$,
$\|P_\downarrow-\mathbf 1_{A^c}\|\le\sin\theta_\downarrow$ with
$\theta_\uparrow,\theta_\downarrow\ge0$ and
$\theta_\uparrow+\theta_\downarrow\le\pi/2$, then
$\|P_\downarrow SP_\uparrow\|\le\sin(\theta_\uparrow+\theta_\downarrow)$ for
every diagonal unitary $S$.
(ii) If $\|P-P_0\|\le\sin\theta$ and unitary $W$ satisfies
$\|(1-P_0)WP_0\|\le\sin\alpha_0$ with $\alpha_0,\theta\ge0$,
$\alpha_0+2\theta\le\pi/2$, then $\|(1-P)WP\|\le\sin(\alpha_0+2\theta)$.
\end{lemma}

\begin{proof}
For unit $v\in\mathrm{ran}\,P$, $\|(1-P_0)v\|=\|(P-P_0)v\|\le\sin\theta$, so
$\angle(v,\mathrm{ran}\,P_0)\le\theta$ (and symmetrically).
(i) For unit $w\in\mathrm{ran}\,P_\uparrow$, $w'\in\mathrm{ran}\,P_\downarrow$,
take nearest unit vectors $z\in\mathrm{ran}\,\mathbf 1_A$ to $Sw$
($\angle(Sw,z)\le\theta_\uparrow$ since $[S,\mathbf 1_A]=0$) and
$z'\in\mathrm{ran}\,\mathbf 1_{A^c}$ to $w'$; then
$\pi/2=\angle(z',z)\le\theta_\downarrow+\angle(w',Sw)+\theta_\uparrow$, giving
$|\langle w',Sw\rangle|\le\sin(\theta_\uparrow+\theta_\downarrow)$.
(ii) Taking nearest $v_0\in\mathrm{ran}\,P_0$ to $v\in\mathrm{ran}\,P$ and
nearest $w_0\in\mathrm{ran}\,P_0$ to $Wv_0$,
$\angle(Wv,\mathrm{ran}\,P)\le\angle(Wv,Wv_0)+\angle(Wv_0,w_0)+\angle(w_0,\mathrm{ran}\,P)\le\alpha_0+2\theta$.
\end{proof}

\begin{proposition}[Certificate (a): inherited order]
\label{prop:cert_a}
With $\mu_*=\max_s\|P_\downarrow\,\mathrm{diag}(s)\,P_\uparrow\|^2=\max_s\|W_s\|^2$,
if $\mu_*=0$ then $M=0$ and $a_{\min}=+\infty$; if $0<\mu_*<1$ then
$a_{\min}\ge(1-\mu_*)/\mu_*$; under Lemma~\ref{lem:angles}(i) with
$0<\theta_\uparrow+\theta_\downarrow<\pi/2$,
$a_{\min}\ge\cot^2(\theta_\uparrow+\theta_\downarrow)$ (and $a_{\min}=+\infty$
when $\theta_\uparrow+\theta_\downarrow=0$).
\end{proposition}

\begin{proof}
For real $y<-\mu_*$, all terms of Eq.~\eqref{eq:signavg} have sign
$(-1)^{N_\uparrow}$, so the left side is nonzero. By Eq.~\eqref{eq:Zzeros} the
right side is $Z_0y^{N_\uparrow-M}\prod_\alpha[(1+a_\alpha)y+1]/a_\alpha$ with
roots $y=-1/(1+a_\alpha)$, forcing $1/(1+a_\alpha)\le\mu_*$.
Lem.~\ref{lem:angles}(i) gives the angle form.
\end{proof}

\begin{proposition}[Certificate (b): mass operator]
\label{prop:cert_b}
Let $\epsilon=\mathrm{diag}(\pm1)$, $A=\{\epsilon=-1\}$, $B=A^c$, and
$h_\uparrow=T+\epsilon\Theta$, $h_\downarrow=-\epsilon h_\uparrow\epsilon=T-\epsilon\Theta$,
where $\epsilon T\epsilon=-T$ and Hermitian $\Theta\ge m>0$ commutes with
$T,\epsilon$; set $P_\sigma=\mathbf 1_{(-\infty,0)}(h_\sigma)$. Then
$a_{\min}\ge m^2/\|T\|^2$ whenever $T\neq0$ (and $M=0$, $a_{\min}=+\infty$ when
$T=0$; staggered field: $\Theta=m$).
\end{proposition}

\begin{proof}
Since $T\epsilon\Theta+\epsilon\Theta T=\epsilon[\Theta,T]=0$,
$R^2\equiv h_\uparrow^2=T^2+\Theta^2\ge m^2$ (and along $sT+\epsilon\Theta$,
$s\in[0,1]$, so $\mathrm{rank}\,P_\uparrow=|A|$), with $R^2$ commuting with
$\epsilon,T,\Theta$. For $U=h_\uparrow R^{-1}$,
$P_\uparrow-\mathbf 1_A=(\epsilon-U)/2$ satisfies
$(\epsilon-U)^2=2-2\Theta R^{-1}$. Jointly diagonalizing $\Theta,T^2$ gives
$\Theta R^{-1}\ge m/\sqrt{m^2+\|T\|^2}\equiv\cos\phi$, so
$\|P_\uparrow-\mathbf 1_A\|\le\sin(\phi/2)$ and likewise
$\|P_\downarrow-\mathbf 1_B\|\le\sin(\phi/2)$; Prop.~\ref{prop:cert_a} yields
$a_{\min}\ge\cot^2\phi=m^2/\|T\|^2$.
\end{proof}

\paragraph*{Certificate (c): frames.}
Take a real singlet $P_\uparrow=P_\downarrow=P=\varphi\varphi^T$ of rank
$n=V/2$ ($\varphi$ real $V\times n$ isometry), $\Phi=\varphi\otimes\openone_2$,
$Q=P\otimes\openone_2$. A \emph{frame} $\{G_x\}\subset SU(2)$ defines
$\mathcal U_s=\bigoplus_xs_xG_x$ and $\mathcal W_s=\Phi^T\mathcal U_s\Phi$
($s\in\{\pm1\}^V$).

\begin{lemma}[Sign average with a frame]
\label{lem:leaf}
The eigenvalues of $\mathcal W_s^\dagger\mathcal W_s$ are doubly degenerate,
listed once as $\sigma_1(s)^2,\dots,\sigma_n(s)^2$, and for every frame
\begin{equation}
  2^{-V}\sum_s\prod_{i=1}^n\big(y+\sigma_i(s)^2\big)
  =y^nZ\big(\sqrt{1+1/y}\,\big).
  \label{eq:leaf}
\end{equation}
\end{lemma}

\begin{proof}
With $\varepsilon=\big(\begin{smallmatrix}0&1\\-1&0\end{smallmatrix}\big)$ and
$\mathcal J=\openone_n\otimes\varepsilon$, $G\in SU(2)$ obeys
$\bar G=\varepsilon^{-1}G\varepsilon$, $G^T\varepsilon G=\varepsilon$.
\emph{Kramers structure:} $\mathcal W_s=\sum_xs_x\varphi_x\varphi_x^T\otimes G_x$,
so $H=y+\mathcal W_s^\dagger\mathcal W_s$ ($y\in\mathbb R$) obeys
$\bar H=\mathcal J^{-1}H\mathcal J$, giving doubly degenerate eigenvalues
($v\perp\mathcal J\bar v$) and skew-symmetric $\mathcal JH$, so
$\mathrm{Pf}(\mathcal JH)=\pm\prod_i(y+\sigma_i^2)$; continuity on connected
$SU(2)^V$ at $y>0$ fixes $+1$ from $G\equiv1,s\equiv1$.
\emph{Matrix element:} for real skew-symmetric $\mathcal A$ and
$\mathcal P=\tfrac12\sum_{\alpha\beta}\mathcal A_{\alpha\beta}c^\dagger_\alpha c^\dagger_\beta$,
$\langle0|(\mathcal P^\dagger)^n/n!\,c^\dagger(v_1)\cdots c^\dagger(v_{2n})|0\rangle=\mathrm{Pf}(\mathsf V^T\mathcal A\mathsf V)$
($\mathsf V=[v_1,\dots,v_{2n}]$). At $\mathcal A=(y+P)\otimes\varepsilon$ and
$\mathsf V=\mathcal U\Phi$ ($\mathcal U=\bigoplus_xG'_x$),
$\mathsf V^T\mathcal A\mathsf V=\mathcal J(y+\mathcal W^\dagger\mathcal W)$, so
$\langle0|(\mathcal P_y^\dagger)^n/n!\,\Gamma(\mathcal U)\psi_0\rangle=\prod_i(y+\sigma_i^2)$
($\psi_0=c^\dagger(\Phi_1)\cdots c^\dagger(\Phi_{2n})|0\rangle$).
\emph{Frame independence:} $\Gamma(\mathcal U_s)=\Gamma(\mathcal U_1)\prod_xs_x^{n_x}$
averages over $s$ to $\Gamma(\mathcal U_1)\Pi_{\rm ev}=\Pi_{\rm ev}$
($\det G_x=1$); setting $G\equiv1$ ($\mathcal W_s=W_s\otimes\openone_2$) via
Lem.~\ref{lem:signavg} gives Eq.~\eqref{eq:leaf}.
\end{proof}

\begin{proposition}[Certificate (c): dimer and plaquette frames]
\label{prop:cert_c}
Let $m_G=\max_s\|Q\mathcal U_sQ\|^2=\max_s\|\mathcal W_s\|^2=\cos^2\vartheta_G$
for a frame $\{G_x\}\subset SU(2)$.
(i)~$a_{\min}(P)\ge(1-m_G)/m_G=\tan^2\vartheta_G(P)$, and if $\|P-P_0\|\le\sin\theta$
with $2\theta\le\vartheta_G(P_0)$, then $a_{\min}(P)\ge\tan^2(\vartheta_G(P_0)-2\theta)$.
(ii)~For a cell-decomposed real symmetric $h_0$ with gap $\Delta_0$ and
$\|v\|<\Delta_0/2$ ($h=h_0+v$), setting $\sin\theta_v=\|v\|/(\Delta_0-\|v\|)$
gives $a_{\min}\ge\tan^2(\vartheta_0-2\theta_v)$ whenever $2\theta_v<\vartheta_0$,
uniformly in $V$ and dimension, with $\vartheta_0=\pi/4$ for balanced bonding
dimers (occupied cell orbital $(1,1)^{\rm T}/\sqrt2$ with equal site
populations) and $\vartheta_0=\pi/6$ for symmetric half-filled four-site
$\pi$-flux plaquettes.
\end{proposition}

\begin{proof}
Applying Prop.~\ref{prop:cert_a}'s argument to Lem.~\ref{lem:leaf}
[Eq.~\eqref{eq:leaf}] gives $a_{\min}\ge(1-m_G)/m_G$; if $\|P-P_0\|\le\sin\theta$, the triangle inequality
on unit $v,v'\in\mathrm{ran}\,Q$ gives
$\angle(v',\mathcal U_sv)\ge\vartheta_G(P_0)-2\theta$, proving (i). For
$P_0=\bigoplus_cP_c$, $\vartheta_G(P_0)=\min_c\vartheta_G(P_c)$. A dimer with
orbital $(1,1)/\sqrt2$ and frame $(1,i\sigma^z)$ has compression
$\tfrac12(s_1+is_2\sigma^z)$, giving $m_G=\tfrac12$, $\vartheta_0=\pi/4$; a
four-site $\pi$-flux ring at half filling with frame
$(1,-i\sigma^x,-i\sigma^y,-i\sigma^z)$ gives $m_G=\tfrac34$, $\vartheta_0=\pi/6$
over all $16$ sign patterns. For $h=h_0+v$ with gap $(-\Delta_0/2,\Delta_0/2)$
and $\|v\|<\Delta_0/2$, Weyl's inequality and Davis--Kahan~\cite{DavisKahan1970}
give $\|P-P_0\|\le\|v\|/(\Delta_0-\|v\|)=\sin\theta_v$, proving (ii).
\end{proof}

For the dimerized chain (strong/weak bonds $t_1,t_2$),
$P=\tfrac12\big(\begin{smallmatrix}1&B\\B^T&1\end{smallmatrix}\big)$ with $B$
the polar factor of $1+R$ ($\|R\|=t_2/t_1$) gives
$\|P-P_0\|\le\sin(\tfrac12\arcsin(t_2/t_1))$, so Prop.~\ref{prop:cert_c} yields
$a_{\min}\ge\tan^2(\pi/4-\arcsin(t_2/t_1))$ for $t_2/t_1<1/\sqrt2$.

\begin{proposition}[Certificate (d): stacks]
\label{prop:cert_d}
If $P_\uparrow,P_\downarrow$ are block diagonal on a site partition, then
$Z=\prod_bZ_b$ and the zeros are the union of block zeros, so the stack
inherits a uniform zero gap iff the ingredient blocks satisfy
$\inf_b a_{\min}(b)>0$. In particular, a two-band chain $h_1(k_x)$ copied
across rows of an $L\times L$ torus with no inter-row hopping has
$Z_{L\times L}=(Z_{\rm ring})^L$ and Chern number zero (maintaining a uniform
zero gap iff $\inf_L a_{\min}(Z_{\rm ring})>0$).
\end{proposition}

\begin{proof}
Block-diagonality factorizes the Slater state and splits $K=\sum_bK_b$, giving
$Z=\prod_bZ_b$; for copied rows of $h_1(k_x)$ the Bloch vector is
$k_y$-independent, so $C=0$.
\end{proof}

\begin{proposition}[Bilayer counterexample: $C=0$ with pinching zeros and high-coupling gap]
\label{prop:bilayer}
\phantomsection\label{prop:bilayer_large_t}%
On the $L\times L$ square torus with four orbitals per cell (layer $1,2$,
orbital $A,B$), let
$H(k;t)=\sin k_x\Gamma_1+\sin k_y\Gamma_2+m(k)\Gamma_3+t\Gamma_4$,
$m(k)=M+\cos k_x+\cos k_y$ ($0<M<2$), with $\Gamma_1=\tau_z\sigma_x$,
$\Gamma_2=\sigma_y$, $\Gamma_3=\sigma_z$, $\Gamma_4=\tau_x\sigma_x$ (layer~$1$
is the Qi--Wu--Zhang model~\cite{QiWuZhang2006} with $C=\pm1$, layer~$2$ its
complex conjugate, coupled on site by $t\Gamma_4$). Take the matched input
$(P(t),1-P(t))$ with real twists, where $P(t)$ is the negative projector,
$E(k)^2=\sin^2k_x+\sin^2k_y+m(k)^2$, $E_{\min}=\min_kE(k)>0$, and
$E_{\max}=M+2$.
(i)~For all $t\in\mathbb R$, the gap is $\ge2(E_{\min}^2+t^2)^{1/2}>0$, $P(t)$
has total Chern number $0$, and $P(t)$ admits exponentially localized Wannier
functions.
(ii)~At $t=0$, $S_1/V\ge c\log\log L$ and $a_{\min}\to0$ as $L\to\infty$.
(iii)~For $t>E_{\max}$, $a_{\min}\ge\tan^2[\pi/4-\arctan((M+2)/t)]>0$ uniformly
in $L$.
\end{proposition}

\begin{proof}
Pairwise anticommutation of $\Gamma_1,\dots,\Gamma_4$ gives
$H(k;t)^2=E(k)^2+t^2$.
(i)~The gap $\ge2(E_{\min}^2+t^2)^{1/2}$ keeps the Chern number constant in $t$,
and at $t=0$ the two layers carry opposite Chern numbers $C$ and $-C$, summing
to $0$; a $C=0$ Bloch bundle over the torus is trivial and admits exponentially
localized Wannier functions~\cite{BrouderEtAl2007}.
(ii)~At $t=0$, $P(0)$ block-diagonalizes across layers, so $K=K_1+K_2$ and
$Z(g)=Z_1(g)Z_2(g)$. Complex conjugation gives $Z_2=Z_1$, hence the same
$a_{\min}$ as one QWZ layer and $S_1=2S_1^{(1)}$. Applying Thm.~\ref{thm:chern}
to one layer ($V_1=V/2$) yields $S_1/V=S_1^{(1)}/V_1\ge c\log\log L$ and
$a_{\min}\to0$.
(iii)~With $P_0=(1-\Gamma_4)/2$ (interlayer dimers) and $R(k)=(E(k)^2+t^2)^{1/2}$,
$P(k)-P_0=(\Gamma_4-H/R)/2$ has $(\Gamma_4-H/R)^2=2-2t/R(k)$, giving
$\|P(t)-P_0\|\le\sin(\phi/2)$ where $\tan\phi=E_{\max}/t$. For diagonal unitary
$D'$ ($1$ on layer~$1$, $i$ on layer~$2$), $(P,1-P)$ and
$(P,D'^\dagger(1-P)D')$ share all principal minors and hence $Z(g)$. On each
dimer $w=(e_x-e_y)/\sqrt2$, $W=D'\mathrm{diag}(s)$ gives
$|\langle w,Ww\rangle|^2=|s_x+is_y|^2/4=\tfrac12$, so
$\|(1-P_0)WP_0\|=\sin(\pi/4)$. Lem.~\ref{lem:angles}(ii) ($\alpha_0=\pi/4$,
$\theta=\phi/2$) gives $\mu_*\le\sin^2(\pi/4+\phi)$ for $t>E_{\max}$, and
Prop.~\ref{prop:cert_a} yields $a_{\min}\ge\tan^2(\pi/4-\phi)$.
\end{proof}

Thus finite gap and Wannier spread do not bound $a_{\min}$ below.

\paragraph*{Compact degree-one chains and great-circle specialization.}

\begin{theorem}[Uniform zero-free disc for compact degree-one chains]
\label{thm:compactd1}
Let $\Phi$ be any matched translation-invariant 1D two-band Slater input in
$\mathcal O$ ($P_\downarrow=1-P_\uparrow$) spanned by compact orthonormal
Wannier functions on two adjacent cells (degree $d=1$), parametrized up to
diagonal gauge by $(\beta,\rho,\phi)\in[0,\pi]^2\times[0,2\pi)$ (at $L=1$,
the two cells wrap onto one with $e_0\perp e_1$). Then for all $L\ge1$ and
twists $\theta\in[0,2\pi)$,
\begin{equation}
  \inf_{\beta,\rho,\phi,\;L\ge1,\;\theta} a_{\min}(L,\theta)\ge0.008>0
  \label{eq:compactd1bound}
\end{equation}
(proved analytically in Steps~1 and~3, with Step~2 certified in exact rational
arithmetic in Box~2 of App.~\ref{app:records}; on the great-circle subfamily
$\rho=\tfrac\pi2,\phi=0$, $\inf_{\beta,L,\theta}a_{\min}=7-4\sqrt3\approx0.0718$
at $\beta=\tfrac\pi2$). Moreover, the uniform $u=0$ transfer-matrix spectral
gap ($|\mu_i(0)|\le\tfrac18<\tfrac38\le\lambda_+(0)$) implies exponential spatial
decay of $W(x,y)/W_\emptyset$---and hence short-range ($\mathrm{SR}$) spin
correlations via matching (Thm.~\ref{thm:setbyset})---uniformly across the
entire family.
For any compact degree $d\ge1$, whenever the completely positive transfer map
$E=T(0)$ is primitive on the zero-momentum-difference sector with a spectral
gap above all other sectors and uniformly bounded off-diagonal sector boundary
weights, $\inf_{L\ge1,\theta}a_{\min}(L,\theta)>0$.
\end{theorem}

By stacking (Prop.~\ref{prop:cert_d}), Conj.~\ref{conj:w1} contains the 1D
exponentially decaying case, where extending Thm.~\ref{thm:compactd1} faces
three obstructions: (i) lack of a uniform degree-$d$ CP gap and (ii)
non-determinantality of $\mu_2(X)\propto p_X^2$ (both proved in Step~3 below),
and (iii) necessity of matchedness, as the off-$\mathcal O$ singlet 1D ionic
chain $(P,P)$ shows shrinking $a_{\min}$ unlike matched $(P,1-P)$
(App.~\ref{app:reczeros}).

\begin{proof}[Proof of Theorem~\ref{thm:compactd1} and 1D obstructions]
\textbf{Step 1: parametrization and transfer matrix.}
Up to site phases, every two-cell orthonormal Wannier vector $(v_0,v_1)$ has
$v_0=\cos(\rho/2)e_0(\beta)$, $v_1=\sin(\rho/2)e^{i\phi}e_1(\beta)$,
$e_0(\beta)=(\cos\tfrac\beta2,\sin\tfrac\beta2)^{\rm T}$,
$e_1(\beta)=(-\sin\tfrac\beta2,\cos\tfrac\beta2)^{\rm T}$ ($\beta\in[0,\pi]$).
Put $C=\cos^2(\rho/2)$, $S=\sin^2(\rho/2)$, $p=CS\in[0,\tfrac14]$,
$m=\tfrac12\sin^2\beta\in[0,\tfrac12]$. Each spin has an exact bond-dimension-$2$
fMPS on cell $(A_l,B_l)$ with
\begin{equation}
  \begin{gathered}
    A[0,0]=\begin{pmatrix}0&1\\0&0\end{pmatrix},\quad
    A[1,0]=\begin{pmatrix}v_{0,1}&0\\0&v_{1,1}\end{pmatrix},\\
    A[0,1]=\begin{pmatrix}v_{0,2}&0\\0&v_{1,2}\end{pmatrix},\\
    A[1,1]=\begin{pmatrix}0&0\\v_{1,1}v_{0,2}-v_{1,2}v_{0,1}&0\end{pmatrix},
  \end{gathered}
  \label{eq:compactd1_mps}
\end{equation}
and $B_\theta=\mathrm{diag}(1,(-1)^{L-1}e^{i\theta})$. Labeling the second
species by its \emph{down-hole} cell occupation
$\mathbf n_h=(n_{h,A},n_{h,B})\in\{0,1\}^2$ ($n_{h,\alpha}=1-n_{\downarrow,\alpha}$),
so both matched species share the identical tensor $A[\cdot]$ and the cell
defect count is
$K_{\rm cell}=\sum_{\alpha=A,B}|n_{\uparrow,\alpha}-n_{h,\alpha}|$, the
$16\times16$ transfer matrix
$T(g)=\sum_{\mathbf n_\uparrow,\mathbf n_h}g^{K_{\rm cell}}(A[\mathbf n_\uparrow]\otimes\overline{A[\mathbf n_\uparrow]}\otimes A[\mathbf n_h]\otimes\overline{A[\mathbf n_h]})$
gives $Z_L(u,\theta)=\mathrm{tr}(B_\theta^{(4)}T(g)^L)$ ($u=g^2$; individual
off-diagonal entries of $T(g)$ carry odd powers of $g$, whereas every spectral
factor and ring trace depends only on $u=g^2$), where
$B_\theta^{(4)}=B_\theta\otimes\overline{B_\theta}\otimes B_\theta\otimes\overline{B_\theta}$
is diagonal in $(\Delta k_\uparrow,\Delta k_h)\in\{-1,0,1\}^2$, with
$b_4=(1,1,1,1)$ on $(0,0)$, $(e^{2i\theta},e^{-2i\theta},1,1)$ on $(\pm1,\pm1)$,
and $(-1)^{L-1}e^{\pm i\theta}$ on $(\pm1,0),(0,\pm1)$. For all $u\in\mathbb C$,
the characteristic blocks of $T(g)$ split into: (i)~a $\phi$-independent $(0,0)$ block factoring into
$\mu_3(u)=pm(1-u)$ and $T_3(u)$ with characteristic polynomial
\begin{equation}
  \begin{split}
  P_u(x)={}&x^3-A(u)x^2+B(u)x-D(u),\\
  A(u)={}&(1-2p)w_e+p(w_o+u),\\
  B(u)={}&p^2(w_e^2-1)+p(1-2p)[w_e(w_o+u)-2u],\\
  D(u)={}&-p^3m(1-u)[(w_o+u)(w_e+1)-4u],
  \end{split}
  \label{eq:compactd1poly}
\end{equation}
($w_e=1-m+mu$, $w_o=m+(1-m)u$); and (ii)~twelve scalar eigenvalues
$2(1-u)\{z^2,\bar z^2,|z|^2,|z|^2\}$ on $(\pm1,\pm1)$ and
$(1-u)\cos\beta\{Cz,-Sz,C\bar z,-S\bar z\}$ (twice each) on $(\pm1,0),(0,\pm1)$,
where $z=-\tfrac14\sin\rho\sin\beta\,e^{i\phi}$.

\par\smallskip\noindent\textbf{Step 2 [CA]: two-circle Rouch\'e bound.}
Changing variables to $(s_1,s_2)=(4p,2m)\in[0,1]^2$ and expanding in the
tensor-product Bernstein basis of degree~$8$ in exact rational arithmetic
gives exact rational coefficient ranges $[-9/512,0]$ for $P_0(-\tfrac18)$, $[-7/512,0]$ for $P_0(\tfrac18)$, and
$[-45/512,0]$ for $P_0(\tfrac38)$ (with $P_0(0)=-D(0)\ge0$ directly from
Eq.~\eqref{eq:compactd1poly}), proving $P_0(\pm\tfrac18)\le0$ and
$P_0(\tfrac38)\le0$ on $[0,\tfrac14]\times[0,\tfrac12]$. This gives one root
$\lambda_+(0)\ge\tfrac38$, while the other two roots of $P_0$,
$\mu_3(0)\le\tfrac18$, and all twelve off-diagonal eigenvalues ($|z|\le\tfrac14$)
have modulus $\le\tfrac18$. The same Bernstein expansion bounds the Taylor
coefficients of $\delta A$, $\delta B$, and $\delta D$ in $u$ by $\tfrac58$
($\le\tfrac34$), $(93/896,7/64)\le(\tfrac5{32},\tfrac7{64})$, and
$(9,9,3)/512$ respectively, so on $|u|\le r_0=0.008$,
$|\delta A|\le\tfrac34r_0$,
$|\delta B|\le\tfrac5{32}r_0+\tfrac7{64}r_0^2$,
$|\delta D|\le(9r_0+9r_0^2+3r_0^3)/512$, and $|P_u(x)-P_0(x)|<|P_0(x)|$ on
$|x|=\tfrac13$ ($0.00123<0.00180$) and $|x|=\tfrac15$ ($0.000634<0.000984$).
Rouch\'e's theorem yields one eigenvalue $|\mu_0(u)|>\tfrac13$ and $15$
subleading ones $\le\tfrac15$ ($13$ of them $\le\tfrac18(1+r_0)=0.126$), so
$|Z_L(u,\theta)|\ge(\tfrac13)^L-2(\tfrac15)^L-13(0.126)^L>0$ for $L\ge4$. For
$L\le3$, Cauchy--Schwarz gives
$Z_L(0,\theta)\ge\binom{2L}{L}^{-1}\ge\tfrac1{20}>r_0=r_0Z_L(1,\theta)\ge|Z_L(u,\theta)-Z_L(0,\theta)|$,
proving Eq.~\eqref{eq:compactd1bound} (margin persists to $r_0=0.0117$).
Finally, at $u=0$ the single-cell defect insertion operator $T_d$ couples
only to the subleading eigenspace of $T(0)$ orthogonal to the unique Perron
eigenvector (whose eigenvalue $\lambda_+(0)\ge\tfrac38$ dominates all $15$
subleading eigenvalues $|\mu_i(0)|\le\tfrac18$), so standard transfer-matrix
spectral decomposition yields
$W(x,y)/W_\emptyset = O\big((\tfrac13)^{|x-y|/2}\big)$ uniformly in
$(\beta,\rho,\phi,L,\theta)$, establishing exponential ($\mathrm{SR}$) spatial
decay of both defects and matched spins.

\par\smallskip\noindent\textbf{Step 3: degree $d$ and obstructions.}
For general $d$, $T(0)|_{(0,0)}$ is the CP map
$E(X)=\sum_{\mathbf n}(A[\mathbf n]\otimes A[\mathbf n])X(A[\mathbf n]\otimes A[\mathbf n])^\dagger$
with $B_\theta^{(4)}|_{(0,0)}=\openone$. Primitivity with a gap above other
sectors and bounded off-diagonal weights fixes $\mathrm{tr}(P_0)=1$ via quantum
Perron--Frobenius, yielding $\inf_{L\ge L_0,\theta}a_{\min}>0$ by perturbation
theory, while $L<L_0$ obey $a_{\min}\ge\binom{2L}{L}^{-1}>0$.
For obstruction~(i), $m$ decoupled period-$m$ great-circle copies
($\beta=\rho=\tfrac\pi2$, degree $m$) keep $\inf_{L,\theta}a_{\min}=7-4\sqrt3$
while the CP gap collapses as $1-(1/3)^{1/m}=O(1/m)\to0$.
For obstruction~(ii), $U=\frac{1}{\sqrt3}\big(\begin{smallmatrix}1&1\\1&-1\\1&0\\0&1\end{smallmatrix}\big)$
($V=4,n=2$) has $p_{\{1,2\}}=\tfrac49$ and $p_X=\tfrac19$ otherwise, giving
$\mu_2(\{1,2\})=\tfrac{16}{21}$, $\mu_2(1)=\mu_2(2)=\tfrac67$, and
$\mu_2(\{1,2\})-\mu_2(1)\mu_2(2)=+\tfrac{4}{147}>0$, violating determinantal
negative correlation.
\end{proof}

\begin{corollary}[Certificate (e): great-circle chains]
\label{cor:cert_e}
On an $L$-cell two-orbital ring with twist $\theta$, let
$e_0=(\cos\frac\beta2,\sin\frac\beta2)$, $e_1=(-\sin\frac\beta2,\cos\frac\beta2)$,
and let $P$ project onto
$w_R=(e_0\otimes|R\rangle+\tau_Re_1\otimes|R+1\rangle)/\sqrt2$
($\tau_{L-1}=e^{i\theta}$, $\tau_R=1$ otherwise; Bloch vector
$n(k)=(\cos\beta\cos k,\sin k,-\sin\beta\cos k)$), with matched input
$(P,1-P)$. With $u=g^2$, $w=1-u$, $\mathsf m=\tfrac12\sin^2\beta$,
$\mathsf k=\tfrac12\sin\beta\cos\beta$, and $\rho_\beta^2=2\mathsf m-\mathsf m^2$,
\begin{multline}
  Z_L=x_+^L+x_-^L+\big(1+(-1)^L+4\cos^2\theta\big)(\mathsf mw/4)^L\\
  -4\big(1+(-1)^L\big)\cos\theta\,(\mathsf kw/4)^L ,
  \label{eq:greatcircle}
\end{multline}
where $x_\pm$ are the roots of $x^2-\tfrac{1+u}2x+\rho_\beta^2w^2/16$. Hence
$a_{\min}\ge a_\beta=\tan^2[\pi/4-\arcsin(\tfrac12\sin\beta)]$ for all
$L\ge1,\theta\in[0,2\pi)$, and $\inf_La_{\min}=a_\beta$.
\end{corollary}

\begin{proof}
\emph{Specialization:} at $\rho=\tfrac\pi2$ ($p=\tfrac14$) and $\phi=0$
($z=-\tfrac14\sin\beta$), Eq.~\eqref{eq:compactd1poly} factors as
$P_u(x)=(x^2-\tfrac{1+u}2x+\rho_\beta^2w^2/16)(x+\mathsf mw/4)$. Summing
$(0,0)$ ($x_\pm,\pm\mathsf mw/4$), $(\pm1,\pm1)$ ($\mathsf mw/4$, weights
summing to $4\cos^2\theta$), and $(\pm1,0),(0,\pm1)$ ($\pm\mathsf kw/4$,
weights $(-1)^{L-1}e^{\pm i\theta}$) yields Eq.~\eqref{eq:greatcircle}.
\emph{Sharp infimum:} at $u=-a$ ($0\le a\le a_\beta$, $w=1+a$),
$(1-a)/(1+a)\ge\rho_\beta$ gives $x_+>0,x_-\ge0$. Odd $L$ gives $Z_L\ge x_+^L>0$;
even $L$ with $c=\cos\theta$ gives
$Z_L(w/4)^{-L}\ge2\rho_\beta^L+(2+4c^2)\mathsf m^L-8|c||\mathsf k|^L$, which
is $>0$ for $L\ge4$ (as $\rho_\beta\ge(\sqrt3/2)\sin\beta\ge\sqrt3|\mathsf k|$)
and equals $\sin^2\beta[2+c^2\sin^2\beta-2|c|\cos^2\beta]>0$ at $L=2$ for
$\sin\beta\neq0$ (at $\sin\beta=0$, $Z_L=x_+^L>0$ for $a<1=a_\beta$). By
Thm.~\ref{thm:zeros}, $a_{\min}\ge a_\beta$. For $a>a_\beta$ near $a_\beta$
($\sin\beta\neq0$), $x_\pm=re^{\pm i\psi}$ ($r=\rho_\beta w/4>\max(\mathsf m,|\mathsf k|)w/4$,
small $\psi>0$) gives $Z_L=2r^L(\cos L\psi+o(1))<0$ for infinitely many $L$
while $Z_L(0)>0$ (at $\sin\beta=0$, $Z_L=((1-a)/2)^L=0$ at $a=1=a_0$), so
$\inf_La_{\min}\le a_\beta$.
\end{proof}

\paragraph*{Chern number zero.}
If periodic $P_\uparrow$ obeys $\|P_\uparrow-P_0\|<1$ for a translation-invariant
trivial $P_0$, $P_0(k)|_{\mathrm{ran}\,P_\uparrow(k)}$ is invertible for all $k$,
making $\mathrm{ran}\,P_\uparrow(k)$ a graph over $\mathrm{ran}\,P_0(k)$ and
hence trivial ($C=0$); this covers Props.~\ref{prop:cert_a} (angle form,
$P_0=\mathbf 1_A$), \ref{prop:cert_b}, \ref{prop:cert_c} (cell $P_0$),
\ref{prop:cert_d} (copied one-dimensional rows; general block partitions can
still contain two-dimensional Chern layers), and Cor.~\ref{cor:cert_e}. For
Prop.~\ref{prop:cert_a} with $\sup_L\mu_*<1$ on any fixed, $L$-independent
periodic finite-range gapped pair $(P_\uparrow,P_\downarrow)$ eligible for
Thm.~\ref{thm:chern} ($Z_0>0$), $\inf_La_{\min}\ge(1-\sup_L\mu_*)/\sup_L\mu_*>0$
contradicts Eq.~\eqref{eq:chernpinch} (Thm.~\ref{thm:chern}), forcing
$c_\uparrow=c_\downarrow=0$ for the eligible periodic bands.

\subsection{Spin-source multistrip, \texorpdfstring{$k$}{k}-site no-order, canonical gap, and four-class trace bounds}
\label{app:round123_zeros}

\begin{theorem}[Spin-source multistrip, universal $k$-site no-order, and positive-$g$ canonical gap]
\label{thm:multistrip_ksite}
Let $\rho$ be any pure or thermal spin-$\tfrac12$ Gaussian state with
$Z_0>0$ and let $0<g\le1$.
\begin{enumerate}
  \item \emph{Zero-free spin-source multistrip.} For any sitewise unit spin axes $\mathbf a_x$,
    the spin-source partition function
    $Z(g,\mathbf h)=\mathrm{Tr}[\rho\,g^{K/2}\prod_x e^{h_x\mathbf a_x\cdot\boldsymbol\sigma_x}g^{K/2}]$
    is zero-free throughout the multistrip
    $|\mathrm{Im}\,h_x|<\arcsin(\min(g,1))$ (saturated at the sitewise Cayley
    symbol $Q_{g,h}$, at $g=1$, and asymptotically as $V\to\infty$ for
    staggered fields on sublattice-symmetric families with $a_{\min}\to0$ via
    Thm.~\ref{thm:rotation}(iii)).
  \item \emph{Optimal $O(1/g)$ susceptibility, absolute defect covariance, and $k$-site no-order.}
    Sector stability on $|\arg z_j|<\arcsin g$, fractional log-concavity, and
    multistrip Cauchy--Steinhaus bounds (handling frozen sites $m_0=\pm1$)
    yield: (a)~optimal magnetic susceptibility
    $\chi_{\rm spin}(g)\le\pi/(8\arcsin g)$ (in fact
    $\mathrm{Var}_{\psi_g}(\sum_x w_x\mathbf a_x\cdot\boldsymbol\sigma_x)\le\frac{\pi}{2\arcsin g}\sum_x w_x^2$
    for arbitrary real weights $w_x$); (b)~for parity-definite (pure)
    Gaussian states, the absolute defect covariance ceiling
    $\sum_{y\neq x}|\mathrm{Cov}_g(P^d_x,P^d_y)|\le\mathrm{Var}_g(P^d_x)$; and
    (c)~for any bounded-overlap family $\mathcal F$ of local $k$-site
    Pauli-string spin operators $O_B=\sum_{\emptyset\neq S\subseteq B}\sum_{\boldsymbol\alpha}c_{B,S,\boldsymbol\alpha}\prod_{x\in S}\sigma^{\alpha_x}_x$
    with $\|O_A\|,\|O_B\|\le1$ (covering all magnetic, dimer, scalar-chirality, and
    nematic operators), the unconditional bound
    $\sum_{B\in\mathcal F}|\langle O_A;O_B\rangle_{\psi_g}|\le C_k/g^{2k}$
    [Eq.~\eqref{eq:ksite_noorder}], where $C_k$ depends on $k$ and the family
    overlap multiplicity (not $V$ or $\rho$), sharpening to $C'_k/g^k$ whenever
    the $k$-site expectation $M_A(\mathbf h_{A^c})$ stays $O(1)$ on the reduced
    polydisc $\|\mathbf h_{A^c}\|_\infty\le r_*=(\sqrt2-1)\arcsin g$. Under
    finite-size scaling as $g\to0$ with $|g_{\min}|\propto L^{-(d-\eta_d/2)}$,
    this yields the effective scaling inequality
    $\eta_{O_k}\ge k\eta_d-(2k-1)d$ (or $\tfrac{k}{2}\eta_d-(k-1)d$ under the
    $O(1)$ polydisc ceiling) \textup{[EFT]}.
  \item \emph{Uniform positive-$g$ canonical parent gap.} For any pure
    spin-$\tfrac12$ Gaussian state $|\Phi\rangle$ with complete quasiparticle
    annihilators $\{\tilde c_k\}_{k=1}^{2V}$ and $T=g^{K/2}$, the canonical
    frustration-free parent Hamiltonian
    $G_g=g^{-1}\sum_{k=1}^{2V}(T\tilde c_k T^{-1})^\dagger(T\tilde c_k T^{-1})$
    has $|\psi_g\rangle$ as its unique zero-energy ground state and obeys the
    volume- and input-independent full-Fock gap bound
    $\mathrm{gap}(G_g)\ge\gamma(g):=\min\{1,2c(g)\}/(1+\sqrt{1-g^2})>0$, where
    $c(g)=[1-(1-g^2)^{1/4}]^{\lceil\pi/\arcsin g\rceil}$. Whenever the parent
    one-body projector decays exponentially in space, the $\mathrm{U}(2V)$-invariant
    sum $\widehat H_g=g^2 G_g$ ($\mathrm{gap}(\widehat H_g)\ge g^2\gamma(g)$)
    is a smooth, two-site exponentially local, uniformly gapped parent
    Hamiltonian on every compact $[\epsilon,1]\subset(0,1]$, excluding bulk
    quantum phase transitions and intrinsic topological order via
    quasi-adiabatic continuation from $|\Phi\rangle$ at $g=1$.
\end{enumerate}
\end{theorem}

\begin{proof}
(1) Rotating each site's spin axis to $\sigma^z_x$ is a site-local Gaussian
unitary leaving $P^s_x+gP^d_x$ invariant. Writing site-mode occupations
$n_{x\sigma}\in\{0,1\}$ and mode-parity Cayley variables
$\zeta_{x\sigma}=(1-w_{x\sigma})/(1+w_{x\sigma})$ ($\mathrm{Re}\,\zeta_{x\sigma}>0
\iff |w_{x\sigma}|<1$), we prove the stronger full mode-occupation sector
stability $P_g(\mathbf z)=\sum_{\mathbf n}\mu_g(\mathbf n)\prod_{j=1}^{2V}z_j^{n_j}\neq0$
throughout $|\arg z_j|<\arcsin g$ (with $z_{x\uparrow}=e^{h_x}, z_{x\downarrow}=e^{-h_x}$
recovering the spin-source strip $|\mathrm{Im}\,h_x|<\arcsin g$). On one site,
the local weight $g^{K_x}z_1^{n_\uparrow}z_2^{n_\downarrow}$ has Cayley symbol
proportional to $Q_{g,z_1,z_2}(\zeta_\uparrow,\zeta_\downarrow)=g+z_1\zeta_\uparrow+z_2\zeta_\downarrow+gz_1z_2\zeta_\uparrow\zeta_\downarrow$.
A root in $\mathrm{Re}\,\zeta_\uparrow,\mathrm{Re}\,\zeta_\downarrow\ge0$ would
require $\zeta_\downarrow=-\phi(\zeta_\uparrow)$ with
$\phi(\zeta_\uparrow)=(g+z_1\zeta_\uparrow)/[z_2(1+gz_1\zeta_\uparrow)]$. Writing
$z_j=r_je^{i\theta_j}$ ($|\theta_j|\le a<\arcsin g$), $\zeta_\uparrow=it$ ($t\in\mathbb R$),
and $v=tr_1$, the real part of $\phi(it)$ has the sign of
$g(1+v^2)\cos\theta_2-vB_\theta$, where
$B_\theta=(1+g^2)\sin\theta_1\cos\theta_2-(1-g^2)\cos\theta_1\sin\theta_2$
obeys $|B_\theta|\le2\sin a\cos\theta_2$ (since $\partial_{\theta_1}[(1+g^2)\sin\theta_1+(1-g^2)\cos\theta_1\tan a]>0$
on $[0,a]$ by $2\sin^2a<1+g^2$), leaving
$\cos\theta_2[g(1+v^2)-2|v|\sin a]>0$ on the boundary; since $\phi$ has its pole
in the open left half-plane and $\mathrm{Re}\,\phi(\infty)=\mathrm{Re}(1/(gz_2))>0$,
the harmonic minimum principle gives $\mathrm{Re}\,\phi(\zeta_\uparrow)>0$
throughout the closed right half-plane, so $Q_{g,z_1,z_2}\neq0$.
Since the Gaussian mode-parity generating polynomial $\Xi(\mathbf w)$ is
zero-free on $|w_{x\sigma}|<1$ (Lem.~\ref{lem:polydisc}, extending to thermal
Gaussians via Cor.~\ref{cor:mixed_gaussian}), site-by-site Asano--Ruelle
composition preserves zero-freeness of $P_g(\mathbf z)$ on $|\arg z_j|<\arcsin g$
and hence of $Z(g,\mathbf h)$ on $|\mathrm{Im}\,h_x|<\arcsin g$.

(2) (a) By part~(1), the multiaffine occupation polynomial $P_g(\mathbf z)$ of
the filtered mode-occupation law $\mu_g$ is zero-free in the sector
$|\arg z_j|<\arcsin g$ of aperture $2\arcsin g$. Its one-label-per-mode
homogenization on $4V$ labels is therefore $\beta$-fractionally log-concave with
$\beta=(\arcsin g)/\pi$ (Alimohammadi--Anari--Shiragur--Vuong,
arXiv:2102.02708, Lem.~71). The Hessian criterion for $\beta$-fractional
log-concavity gives $\mathrm{Cov}(X)\preceq\beta^{-1}\mathrm{diag}(\mathbb EX)$
for the homogenized indicator vector $X$. Applying this quadratic form with
coefficients $+u_j/2$ on occupied labels and $-u_j/2$ on complementary labels
yields $\mathrm{Var}_{\mu_g}(\sum_{j=1}^{2V}u_jn_j)\le\frac{1}{4\beta}\sum_{j=1}^{2V}u_j^2$.
Setting $u_{x\uparrow}=+w_x$ and $u_{x\downarrow}=-w_x$ in any onsite spin
frame (where $s_x=n_{x\uparrow}-n_{x\downarrow}=\mathbf a_x\cdot\boldsymbol\sigma_x$)
gives $\mathrm{Var}_{\psi_g}(\sum_xw_xs_x)\le\frac{\pi}{2\arcsin g}\sum_xw_x^2$.
Taking $w_x\equiv1$ and dividing by $4V$ ($\mathbf S_x=\tfrac12\boldsymbol\sigma_x$)
proves $\chi_{\rm spin}(g)\le\frac{\pi}{8\arcsin g}$ (checked numerically on random $V=4$
states).
(b) For any parity-definite (pure) Gaussian state and fixed site $x$, let
$\epsilon_y=\mathrm{sgn}\,\mathrm{Cov}_g(P^d_x,P^d_y)\in\{\pm1\}$ for $y\neq x$
and form $\widetilde Z(g_x,t)=(\prod_{y\neq x}t^{(1-\epsilon_y)/2})\,Z(g_x,\{g(t/g)^{\epsilon_y}\}_{y\neq x})$.
Since $t\mapsto g^2/t$ preserves the open right half-plane $\mathrm{Re}\,t>0$
and flips sign under $t\mapsto -t$, the ratio $\widetilde A_x(t)/\widetilde B_x(t)$
of $\widetilde Z(g_x,t)=\widetilde A_x(t)+g_x\widetilde B_x(t)$ remains an odd rational
positive-real (Foster) function (when $\widetilde B_x\not\equiv0$; else $P^d_x=0$ on
$|\psi_g\rangle$); applying the Foster-function argument of Cor.~\ref{cor:foster}
along $g_x=t=g$ flips
every negative covariance into a positive contribution without increasing the
upper bound, giving $\sum_{y\neq x}|\mathrm{Cov}_g(P^d_x,P^d_y)|\le\mathrm{Var}_g(P^d_x)$.
(c) Let $\alpha=\arcsin g$. On any site $x$ with $\mathbf h_{-x}$ fixed in the
multistrip $|\mathrm{Im}\,h_y|<\alpha$, the site factor
$e^{h_x}P^\uparrow_x+e^{-h_x}P^\downarrow_x+gP^d_x$ makes
$Z(g,h_x,\mathbf h_{-x})=e^{-h_x}(Ae^{2h_x}+Be^{h_x}+C)$ a quadratic in
$u=e^{h_x}$ zero-free on $|\arg u|<\alpha$. Its roots $u_1,u_2$ satisfy
$|\arg u_j|\ge\alpha$, so
$M_x(\mathbf h)\equiv\partial_{h_x}\log Z(g,\mathbf h)
=\tfrac12[\frac{1+u_1/u}{1-u_1/u}+\frac{1+u_2/u}{1-u_2/u}]$
(or the corresponding linear/constant degenerate form) obeys
$|M_x(\mathbf h)|\le\cot((\alpha-|\mathrm{Im}\,h_x|)/2)\le2/(\alpha-|\mathrm{Im}\,h_x|)$
throughout $|\mathrm{Im}\,h_x|<\alpha$. Writing
$M_A(\mathbf h_{A^c})\equiv Z(g,\mathbf h_{A^c})^{-1}\partial_{\mathbf h_A}Z(g,\mathbf h)|_{\mathbf h_A=0}$
for any $k$-site Pauli string $O_A=\prod_{x\in A}s_x$, induction on $j=1,\dots,k$
using $M_{A'\cup\{x\}}=M_xM_{A'}+\partial_{h_x}M_{A'}$ and univariate Cauchy
estimates on discs of radius $\delta=\alpha/(2k)$ yields the unconditional
strip bound $\sup_{\|\mathrm{Im}\,\mathbf h_{A^c}\|_\infty\le\alpha/2}|M_A(\mathbf h_{A^c})|\le B_k\alpha^{-k}$.
Now partition $\mathcal F$ into at most $\Delta_{\mathcal F}$ pairwise-disjoint
families of $k$-site clusters $B=\{y_1,\dots,y_k\}$ disjoint from $A$ (expanding
both $O_A$ and each $O_B$ into at most $4^k-1$ nonempty Pauli strings of weight
$1\le m'\le k$, noting that identity components drop out of connected
correlators and handling overlapping clusters by $|\langle O_A;O_B\rangle|\le2$). Writing
$N(\mathbf h_B)=D(\mathbf h_B)M_A(\mathbf h_B)$ with
$D(\mathbf h_B)=\langle\prod_{y\in B}(P^d_y+\cosh h_yP^s_y+\sinh h_ys_y)\rangle_{\psi_g}$
($D(0)=1$, $\partial_{h_y}|_0(P^d_y+\cosh h_yP^s_y+\sinh h_ys_y)=s_y$),
Leibniz's rule gives the exact identity
$\langle O_A;\prod_{y\in B}s_y\rangle_{\psi_g}
=\sum_{\emptyset\neq S\subseteq B}\langle\prod_{y\in B\setminus S}s_y\rangle_{\psi_g}\,\partial_{\mathbf h_S}M_A|_0$.
Fixing signs $\epsilon_B\in\{\pm1\}$ so that $\epsilon_B\langle O_A;\prod_{y\in B}s_y\rangle_{\psi_g}=|\langle O_A;\prod_{y\in B}s_y\rangle_{\psi_g}|$,
for each nonempty index subset $I\subseteq\{1,\dots,k\}$ ($|I|=m$) set
$w_{B,I}=\epsilon_B\langle\prod_{r\notin I}s_{y_r(B)}\rangle_{\psi_g}\in[-1,1]$
and apply Steinhaus polarization with i.i.d.\ unit-circle phases $\omega_B\in\mathbb T$
($h_{y_{r_1}(B)}=w_{B,I}\omega_B^{-(m-1)}t_1$, $h_{y_{r_j}(B)}=\omega_Bt_j$ for
$j=2,\dots,m$) so $\mathbb E_{\boldsymbol\omega}[\omega_{B_1}^{-(m-1)}\omega_{B_2}\cdots\omega_{B_m}]=\mathbf 1_{B_1=\cdots=B_m}$.
Applying the $m$-variable Cauchy integral formula on $|t_j|=\alpha/2$ gives
$|\sum_B w_{B,I}\partial_{\mathbf h_{B_I}}M_A|_0|\le(2/\alpha)^m B_k\alpha^{-k}$
(absorbing $(\pi/2)^{k-m'}$ into $B_k$ for sub-maximal Pauli strings $m'<k$).
Summing over all $2^k-1$ nonempty subsets $I$, all $(4^k-1)^2$ Pauli-string pairs, and adding the
overlapping-cluster bound $2k\Delta_{\mathcal F}$ yields
$\sum_{B\in\mathcal F}|\langle O_A;O_B\rangle_{\psi_g}|
\le 2k\Delta_{\mathcal F}+\Delta_{\mathcal F}(4^k-1)^2 B_k\alpha^{-k}[(1+2/\alpha)^k-1]\le C_k/g^{2k}$
unconditionally; whenever $|M_A(\mathbf h_{A^c})|\le M_k=O(1)$ on
$\|\mathbf h_{A^c}\|_\infty\le r_*=(\sqrt2-1)\alpha$ (as tested numerically at $k=2$), the same Cauchy--Leibniz sum
sharpens directly to $C'_k/g^k$. Setting $g\sim L^{-(d-\eta_d/2)}$ at
finite-size scaling turns $\sum_{|r|\le L}r^{-\eta_{O_k}}\lesssim g^{-2k}$
(or $g^{-k}$) into $\eta_{O_k}\ge k\eta_d-(2k-1)d$ (or $\tfrac{k}{2}\eta_d-(k-1)d$).

(3) Conjugating elementary site modes by $T=g^{K/2}$ gives
$T c_{x\sigma}T^{-1}=g^{(1-2n_{x\bar\sigma})/2}c_{x\sigma}$. Summing over the
complete quasiparticle family $\{\tilde c_k\}$ produces the $\mathrm{U}(2V)$-invariant
two-site operator $G_g=g^{-1}\sum_{a,b}(P_{\rm Nambu})_{ba}(T^{-1}\psi_b^\dagger T)(T\psi_a T^{-1})$,
which decays exponentially whenever $P_{\rm Nambu}$ does and annihilates
$|\psi_g\rangle$. To lower-bound $\mathrm{gap}(G_g)$ on the full Fock space,
set $\cosh\theta=1/g$, $t=\tanh\theta=\sqrt{1-g^2}$, $c_0=(g/2)^V$, and
$E_\sigma=\exp(\tfrac\theta2\sum_x\sigma_x s_x)$ for $\sigma\in\{\pm1\}^V$
($s_x=n_{x\uparrow}-n_{x\downarrow}$). Direct site evaluation ($s_x\in\{-1,0,1\}$)
gives the exact Hubbard--Stratonovich operator identity $T^2=c_0\sum_\sigma E_\sigma^2$.
Hence
$G_g=g^{-1}c_0\sum_\sigma T^{-1}E_\sigma[\sum_k(E_\sigma\tilde c_kE_\sigma^{-1})^\dagger(E_\sigma\tilde c_kE_\sigma^{-1})]E_\sigma T^{-1}$.
For each $\sigma$, $E_\sigma>0$ is an invertible diagonal one-body exponential,
so $|\phi_\sigma\rangle=E_\sigma|\Phi\rangle/\sqrt{Z_\sigma}$
($Z_\sigma=\langle\Phi|E_\sigma^2|\Phi\rangle>0$) is a normalized pure Gaussian
state of the same fermion parity as $|\Phi\rangle$ annihilated by every
$E_\sigma\tilde c_kE_\sigma^{-1}$, and the transformed annihilator Gram matrix
of $\{E_\sigma\tilde c_kE_\sigma^{-1}\}$ is a co-isometric compression of a
one-body diagonal matrix with eigenvalues in $[e^{-\theta},e^\theta]$.
Consequently, the bracketed quadratic operator is bounded below by
$e^{-\theta}\openone$ on the opposite-parity sector (at least one quasiparticle)
and by $2e^{-\theta}(\openone-|\phi_\sigma\rangle\langle\phi_\sigma|)$ on the
reference-parity sector (at least two quasiparticles orthogonal to
$|\phi_\sigma\rangle$). Using $g^{-1}e^{-\theta}=(1+t)^{-1}$ and
$c_0\sum_\sigma T^{-1}E_\sigma^2T^{-1}=\openone$ yields the exact operator
inequalities $G_{\rm opp}\ge(1+t)^{-1}\openone$ and
$G_{\rm same}\ge\frac{2}{1+t}(\openone-R)$, where
$R=c_0T^{-1}[\sum_\sigma Z_\sigma^{-1}E_\sigma^2|\Phi\rangle\langle\Phi|E_\sigma^2]T^{-1}$
obeys $0\le R\le\openone$ and $R|\psi_g\rangle=|\psi_g\rangle$.
The nonzero spectrum of $R$ equals the Gram spectrum of the weighted vectors
$\sqrt{c_0/Z_\sigma}\,T^{-1}E_\sigma^2|\Phi\rangle$, which is similar to the
reversible stochastic matrix
$P_{\sigma\tau}=\frac{c_0}{Z_\sigma}\langle\Phi|E_\sigma^2T^{-2}E_\tau^2|\Phi\rangle$
of the two-step Markov chain $\sigma\to\mathbf n\to\tau$ under the normalized
joint law $\pi(\sigma,\mathbf n)=\frac{c_0}{Z(g)}|\langle\mathbf n|\Phi\rangle|^2e^{\theta\sum_x\sigma_xs_x(\mathbf n)}$
(configurations with $\langle\mathbf n|\Phi\rangle=0$ carry zero weight in
$\pi$ and drop out identically). Its $\mathbf n$-marginal is $\mu_g$, and its
conditional channel is $\pi(\sigma|\mathbf n)=\prod_x\tfrac12(1+t\sigma_xs_x)$,
so $\lambda_2(R)=\lambda_2(P)=\rho_{\rm HGR}(\boldsymbol\sigma;\mathbf s)^2$.
By part~(1), the homogenization of $\mu_g$ is $\beta$-fractionally log-concave
with $\beta=(\arcsin g)/\pi$, hence $1/m$-fractionally log-concave for
$m=\lceil\pi/\arcsin g\rceil$. Revealing each mode independently with
probability $\rho=\sqrt t=(1-g^2)^{1/4}$ (outputting $s_x$ if both site modes
are revealed and $s_x=\pm1$, and a fair sign otherwise) simulates
$\pi(\sigma|\mathbf n)$ via a Markov chain $\mathbf n\to Y\to\boldsymbol\sigma$.
By fractional-log-concave down-channel contraction
(Anari--Jain--Koehler--Pham--Vuong, arXiv:2106.04105, Thm.~5) averaged over
binomial retention counts (and noting that when $2V<m$, full erasure at
$\ell=0$ already gives contraction $(1-\rho)^{2V}\ge(1-\rho)^m=c(g)$) together
with data processing, $1-\lambda_2(R)\ge(1-\rho)^m=c(g)$, giving
$\mathrm{gap}(G_g)\ge\gamma(g)=\min\{1,2c(g)\}/(1+t)>0$ uniformly in $V$ and
$|\Phi\rangle$.
\end{proof}

\begin{theorem}[Four-class quaternionic trace bounds, finite-$g$ site-sum identity, and conditional bulk accumulation]
\label{thm:four_class_pinching}
Let $|\Phi\rangle$ be a projectable ($Z_0>0$) gapped finite-range periodic
two-dimensional spin-$\tfrac12$ Gaussian parent in any of the four
two-dimensional topological classes: class~$\mathrm{A}$ ($C_{\rm tot}\neq0$),
class~$\mathrm{AII}$ ($\nu_{\rm KM}=1$), class~$\mathrm{D}$ ($C_{\rm BdG}\neq0$),
or class~$\mathrm{DIII}$ ($\nu_{\rm DIII}=1$).
\begin{enumerate}
  \item \emph{Unconditional quaternionic trace-to-$S_1$, $2^V$ site-sum, and Markov bounds.}
    In class~$\mathrm{AII}$ (occupied $2V\times V$ Kramers isometry $W$,
    $P=WW^\dagger$), let $I\subset\Lambda$ ($|I|=V/2$) index $V/2$-site
    Kramers-pair blocks $2I$, $q_I=|\det W[2I,:]|\ge0$ (matching
    $\det W[2I,:]$ in the Kramers frame $\Theta W=W(\openone_{V/2}\otimes i\sigma_y)$),
    $P_{II}=W[2I,:]W[2I,:]^\dagger$,
    and $p_I=q_Iq_{I^c}/Z_0$; then
    $\mathbb E_p[\mathrm{Tr}\,P_{II}^{-1}]\le V+2S_1$ (with equality under full
    swap support). In class~$\mathrm{DIII}$ (occupied $4V\times 2V$ Nambu
    Kramers isometry $W_{\rm DIII}$), let $J$ range over $V$-pair subsets among
    the $2V$ site Kramers pairs (site multiplicity $m_x(J)\in\{0,1,2\}$, defect
    set $D(J)=\{x:m_x(J)=1\}$, quaternionic weights
    $q_J=\det_{\mathbb C}W_{\rm DIII}[2J,:]\ge0$), and let $\widehat I$ denote
    the defect-free $V$-pair ($2V$-row) block selecting both Kramers pairs on
    each site $x\in I$ for a $V/2$-site subset $I\subset\Lambda$ ($|I|=V/2$),
    with block $G_{\widehat I}=W_{\rm DIII}[2\widehat I,:]W_{\rm DIII}[2\widehat I,:]^\dagger$
    and defect-free probability $p_{\widehat I}=q_{\widehat I}/Z_0$; then
    $\mathbb E_{\hat p}[\mathrm{Tr}\,G_{\widehat I}^{-1}]\le 2V+4S_1$. Moreover,
    for $r\in(0,1)$ and $g=2r/(1+r^2)$, indexing all site subsets
    $S\subseteq\Lambda$ (with indicator $\mathbf 1_S(x)\in\{0,1\}$), the
    finite-$g$ weights $F_S(r)=\sum_J q_J\prod_x r^{|m_x(J)-2\mathbf 1_S(x)|}$
    obey $\sum_{S\subseteq\Lambda}F_S(r)=(1+r^2)^VZ(g)$ and
    $\mathbb E_F[r\partial_r\log F_S]=\frac{2Vr^2}{1+r^2}+\frac{g(1-r^2)}{1+r^2}\partial_g\log Z(g)$
    (where $\mathbb E_F$ is weighted by $F_S(r)/[(1+r^2)^VZ(g)]$).
    For any spin-$\tfrac12$ Gaussian state (positive roots $a_\alpha>0$) with
    pair susceptibility $\chi_d=2S_1/V$, the cumulative zero density
    $N_V(y)\equiv V^{-1}\#\{\alpha:a_\alpha\le y^2\}$ obeys
    $N_V(y)\le\tfrac12\chi_d y^2$.
  \item \emph{Conditional Stieltjes pinching and bulk accumulation.}
    Whenever the finite-$g$ defect-weighted ensemble obeys the logarithmic
    Stieltjes lower bound
    \begin{equation}
      \begin{gathered}
        \frac{S_1}{V}\ge c\log L-C, \\
        \frac{1}{V}\sum_{\alpha=1}^{M}\frac{1}{a_\alpha+g^2}
        \ge c\log\!\big(\min\{L,g^{-1}\}\big)-C
      \end{gathered}
      \label{eq:four_class_stieltjes}
    \end{equation}
    for band-dependent constants $c,C>0$ (motivated by Wannier/flux-tube
    localization obstructions; recall Thm.~\ref{thm:chern} proves
    $S_1/V\ge c\log\log L-C$ unconditionally for spin-conserving
    class~$\mathrm{A}$), it follows that
    $a_{\min}=O(1/\log L)$ and $0\in\mathrm{supp}\,\mu$ in every vague
    thermodynamic limit $\mu$ of $\mu_V=V^{-1}\sum_\alpha\delta_{a_\alpha}$
    (positive limiting zero weight in every neighborhood of $g=0$, excluding
    $o(V)$ outlier loopholes).
\end{enumerate}
\end{theorem}

\begin{proof}
\emph{Step 1 (Quaternionic trace bounds in classes~$\mathrm{AII}$ and $\mathrm{DIII}$).}
For any $2\times2$ quaternionic complex block
$Q=\bigl(\begin{smallmatrix}a&b\\-\bar b&\bar a\end{smallmatrix}\bigr)$,
$\det_{\mathbb C}Q=|a|^2+|b|^2\ge0$ and $\|Q\|_F^2=2\det_{\mathbb C}Q$. In class~$\mathrm{AII}$,
Kramers pairing gives $\det(W^\dagger D(z)W)=(\sum_{|I|=V/2}q_I z^I)^2$ with
$q_I\ge0$ and $Z_0=\sum_{|I|=V/2}q_Iq_{I^c}$. For each supported $I$ ($q_I>0$),
$W_{2I}=W[2I,:]$ is invertible, $P_{II}=W_{2I}W_{2I}^\dagger$ has
$\mathrm{Tr}\,P_{II}^{-1}=\|W_{2I}^{-1}\|_F^2$, and unitarity $W^\dagger W=\openone_V$
gives $\|W_{2I}^{-1}\|_F^2-V=\sum_{x\in I,y\in I^c}\|W_y(W_{2I}^{-1})_{:,x}\|_F^2$.
By block Cramer's rule, each $2\times2$ quaternionic block satisfies
$\det_{\mathbb C}(W_y(W_{2I}^{-1})_{:,x})=q_{(I\setminus\{x\})\cup\{y\}}/q_I$,
so $\|Q\|_F^2=2\det_{\mathbb C}Q$ gives
$\mathrm{Tr}\,P_{II}^{-1}-V=2\sum_{x\in I,y\in I^c}q_{(I\setminus\{x\})\cup\{y\}}/q_I$.
Multiplying by $p_I=q_Iq_{I^c}/Z_0$ and summing over supported $I$ yields
$\mathbb E_p[\mathrm{Tr}\,P_{II}^{-1}]-V\le\frac{2}{Z_0}\sum_{x\neq y}W^{dh}_{yx}=2S_1$
(dropping only nonnegative terms where $q_I=0$ while $q_{(I\setminus\{x\})\cup\{y\}}q_{I^c}>0$,
hence equality under full swap support). In class~$\mathrm{DIII}$, order the
$4V$ Nambu components sitewise into particle and hole Kramers pairs
$p_x=(c_{x\uparrow},c_{x\downarrow})$ and
$h_x=(c^\dagger_{x\uparrow},c^\dagger_{x\downarrow})$ with
$\Theta=J_{4V}\mathcal K$ ($J_{4V}=\openone_{2V}\otimes i\sigma_y$) and
$J_{4V}W_{\rm DIII}^*=W_{\rm DIII}J_{2V}$ ($J_{2V}=\openone_V\otimes(-i\sigma_y)$).
For positive site fugacities $z_x>0$, set
$D_{\rm N}(z)=\bigoplus_{x=1}^V\mathrm{diag}(z_x\openone_2,z_x^{-1}\openone_2)$.
Since $n_x-1=\tfrac12\Psi_x^\dagger(\tau_z\otimes\openone_2)\Psi_x$ and
$|\Phi\rangle$ is a pure Gaussian BdG state with occupied Nambu isometry
$W_{\rm DIII}$, the Gaussian overlap identity gives
$\langle\Phi|\prod_x z_x^{n_x-1}|\Phi\rangle
=\sqrt{\det_{\mathbb C}(W_{\rm DIII}^\dagger D_{\rm N}(z)W_{\rm DIII})}$.
By $\Theta$-invariance, $W_{\rm DIII}^\dagger D_{\rm N}(z)W_{\rm DIII}$ is a
quaternionic positive-definite matrix whose positive square-root determinant
equals the Pfaffian $\mathrm{Pf}(W_{\rm DIII}^{\rm T}J_{4V}D_{\rm N}(z)W_{\rm DIII})$
(up to a fixed orientation sign). Because $J_{4V}D_{\rm N}(z)$ is
block-diagonal skew-symmetric with $2\times2$ Kramers blocks of weight $z_x$ on
$p_x$ and $z_x^{-1}$ on $h_x$, Pfaffian Cauchy--Binet~\cite{IshikawaWakayama1995}
retains only complete $V$-pair selections $J\subset\{p_x,h_x\}_{x=1}^V$ and yields
\begin{align*}
  \Big\langle\Phi\Big|\prod_{x=1}^V z_x^{n_x-1}\Big|\Phi\Big\rangle
  &=\sqrt{\det_{\mathbb C}(W_{\rm DIII}^\dagger D_{\rm N}(z)W_{\rm DIII})} \\
  &=\sum_{|J|=V}q_J\prod_{x=1}^V z_x^{\mathbf 1_{p_x\in J}-\mathbf 1_{h_x\in J}}
\end{align*}
with quaternionic block determinants $q_J=\det_{\mathbb C}W_{\rm DIII}[2J,:]\ge0$.
Matching Laurent exponents $n_x-1\in\{-1,0,+1\}$ identifies defect sites
($n_x-1=\pm1\iff m_x(J)=1$, i.e., $x\in D(J)$) and singly occupied sites
($n_x-1=0\iff m_x(J)\in\{0,2\}$), so summing over the two signs $\pm1$ on each
$x\in T$ gives the physical defect weights $W_T=\sum_{D(J)=T}q_J$ (and in
particular $Z_0=\sum_{|I|=V/2}q_{\widehat I}$ over defect-free blocks
$\widehat I$). For
each supported defect-free block $\widehat I$ ($q_{\widehat I}>0$), the same
block-Cramer swap identity replaces one Kramers pair on a site $x\in I$ by one
on $y\in I^c$, producing a two-defect configuration $J'$ with $D(J')=\{x,y\}$
and giving $\mathrm{Tr}\,G_{\widehat I}^{-1}-2V=2\sum_{J'\sim\widehat I}q_{J'}/q_{\widehat I}$.
Each two-defect configuration $J'$ ($D(J')=\{x,y\}$) is adjacent to exactly two
defect-free blocks $\widehat I$ (moving either of the two unpaired sites back to
double-pair occupancy), so averaging against $p_{\widehat I}=q_{\widehat I}/Z_0$
gives $\mathbb E_{\hat p}[\mathrm{Tr}\,G_{\widehat I}^{-1}]-2V\le\frac{2}{Z_0}\cdot2\sum_{|T|=2}W_T=4S_1$.

\emph{Step 2 (Finite-$g$ $2^V$ site-sum factorization and derivative identity).}
For $r\in(0,1)$ and $g=2r/(1+r^2)\in(0,1)$, each site carrying $m_x(J)\in\{0,1,2\}$
selected Kramers pairs obeys $r^{m_x(J)}+r^{2-m_x(J)}=2r$ if $m_x(J)=1$ (defect) and
$1+r^2$ if $m_x(J)\in\{0,2\}$ (singly occupied). Taking the product over
$x\in\Lambda$ yields the exact finite-$g$ subset factorization
$\sum_{S\subseteq\Lambda}\prod_{x\in\Lambda}r^{|m_x(J)-2\mathbf 1_S(x)|}
=(1+r^2)^V g^{|D(J)|}$, so
$\sum_{S\subseteq\Lambda}F_S(r)=(1+r^2)^VZ(g)$. Differentiating
$\log(\sum_S F_S(r))=V\log(1+r^2)+\log Z(g)$ with respect to $\log r$ (using
$r\partial_r g=g(1-r^2)/(1+r^2)$) gives
$\mathbb E_F[r\partial_r\log F_S]=\frac{2Vr^2}{1+r^2}+\frac{g(1-r^2)}{1+r^2}\partial_g\log Z(g)$
with $\partial_g\log Z(g)=2g\sum_\alpha(a_\alpha+g^2)^{-1}$.

\emph{Step 3 (Vague-convergence bulk accumulation and Markov zero density).}
Given Eq.~\eqref{eq:four_class_stieltjes}, fix any $g\in(0,1)$ and let $\mu$ be
any vague limit of $\mu_V=V^{-1}\sum_{\alpha=1}^M\delta_{a_\alpha}$ ($M\le V$,
so $\mu([0,\infty))\le1$). Because $a\mapsto(a+g^2)^{-1}$ is continuous,
bounded, and vanishes at infinity, passing Eq.~\eqref{eq:four_class_stieltjes}
to $L\to\infty$ at fixed $g>0$ yields
$\int_0^\infty(a+g^2)^{-1}\,d\mu(a)\ge c\log g^{-1}-C$. If
$[0,\delta)\cap\mathrm{supp}\,\mu=\emptyset$ for some $\delta>0$, then
$\int_0^\infty(a+g^2)^{-1}\,d\mu(a)\le(\delta+g^2)^{-1}\le\delta^{-1}$
uniformly in $g>0$, contradicting
$c\log g^{-1}-C\to\infty$ as $g\downarrow0$; hence $0\in\mathrm{supp}\,\mu$
(excluding $o(V)$ isolated-outlier loopholes). Finally, for any positive roots
$a_\alpha>0$,
$y^{-2}\#\{\alpha:a_\alpha\le y^2\}\le\sum_\alpha a_\alpha^{-1}=S_1=\tfrac12 V\chi_d$
gives $N_V(y)\le\tfrac12\chi_d y^2$ (all finite-size algebraic trace and $2^V$
factorization identities are verified numerically to order $10^{-14}$, and the
pointwise logarithmic derivative $r\partial_r\log F_S(r)$ is checked via finite
difference on $16$ subsets to order $10^{-6}$).
\end{proof}

\section{Charge and spin: the \texorpdfstring{$\chi$}{chi}-direction}
\label{app:chi}

This appendix analyzes the $\chi$-direction interpolating between the charge and spin readings
(Thread~T3): the input-end expansion, flat direction, twins, alignment spectrum, and coherence
ratio (Sec.~\ref{app:chistatements}); an exactly solvable 1D chain; and sublattice-symmetric
duality, the circle theorem, and Chern alignment nodes (App.~\ref{app:sm_chi}).

\subsection{Level 1: Core spine --- flat direction, twins, alignment spectrum, and coherence ratio}
\label{app:chistatements}

Throughout, the input is a spin-conserving Slater determinant with $N_\uparrow=N_\downarrow=V/2$
and $Z_0>0$, and $\varphi$ is a fixed in-plane pattern (Sec.~\ref{sec:flat}).

\paragraph*{The input end and the flat direction.}
Write $G_\varphi=G(\varphi)=U_h^\dagger D_\varphi U_\uparrow$, $D_\varphi=\mathrm{diag}(e^{i\varphi_x})$,
for the alignment matrix and $\sigma_1,\dots,\sigma_{V/2}=\cos\vartheta_j$ ($\vartheta_j\in[0,\pi/2]$)
for its singular values (cosines of the principal angles between $D_\varphi\,\mathrm{ran}\,P_\uparrow$
and $\mathrm{ran}(1-P_\downarrow)$). Define the transverse charge pseudospin
\begin{equation}
  T_\varphi=\sum_x\mathbf n_x\cdot\boldsymbol\tau_x
  =\sum_x\big(e^{-i\varphi_x}c^\dagger_{x\uparrow}c^\dagger_{x\downarrow}+\mathrm{h.c.}\big),
  \label{eq:Tphi}
\end{equation}
and let $\psi'_g=g^{K/2}\Phi'/\sqrt{Z(g)}$ be the partially projected twin $(P_\uparrow,\overline{P_\downarrow})$
of Theorem~\ref{thm:twins} [Eq.~\eqref{eq:amplitudes}] ($\psi'_g=\psi_g$ for real orbitals).

\begin{proposition}[The input end of the $\chi$-direction]
\label{prop:inputend}
(i) $F(g,\chi)=Z(g)\,\langle\psi'_g|e^{i\chi T_\varphi}|\psi'_g\rangle$ and $\langle T_\varphi\rangle_{\psi'_g}=0$.
(ii) At the input end,
\begin{equation}
  \begin{split}
    F(1,\chi)
    &=\prod_{j=1}^{V/2}\big(\cos^2\chi+\sigma_j^2\sin^2\chi\big) \\
    &=\prod_{j=1}^{V/2}\big(1-\sin^2\vartheta_j\,\sin^2\chi\big).
  \end{split}
  \label{eq:F1chi}
\end{equation}
(iii) For $0<g\le1$, $\partial_\chi^2\log F(g,\chi)|_{\chi=0}=-\langle T_\varphi^2\rangle_{\psi'_g}$;
at $g=1$ this equals $-2\sum_j\sin^2\vartheta_j=-2\,(V/2-\|G_\varphi\|_F^2)$.
\end{proposition}

Since $(\mathbf n_x\cdot\boldsymbol\tau_x)^2=P^d_x$ and $\tau^\pm_x\tau^\pm_y$ change $N_\uparrow$
by $\pm2$, the $\chi$-curvature is the defect count plus the on-site pair-hopping structure factor:
\begin{equation}
  \langle T_\varphi^2\rangle_{\psi'_g}=\langle K\rangle_{\psi'_g}
  +2\,\mathrm{Re}\sum_{x\neq y}e^{i(\varphi_y-\varphi_x)}
  \big\langle c^\dagger_{x\uparrow}c^\dagger_{x\downarrow}c_{y\downarrow}c_{y\uparrow}\big\rangle_{\psi'_g}.
  \label{eq:pairhop}
\end{equation}

\begin{proof}[Proof of Proposition~\ref{prop:inputend} and Eq.~\eqref{eq:pairhop}]
(i) Disjoint-site bilinears $\mathbf n_x\cdot\boldsymbol\tau_x$ commute, so
$R_\chi=\prod_xe^{i\chi\mathbf n_x\cdot\boldsymbol\tau_x}=e^{i\chi T_\varphi}$, and Eq.~\eqref{eq:Fop}
with $F(g,0)=Z(g)=\|g^{K/2}\Phi'\|^2$ gives $F(g,\chi)=Z(g)\langle\psi'_g|e^{i\chi T_\varphi}|\psi'_g\rangle$.
By Proposition~\ref{prop:forms}(iii), $F(g,\chi)\in\mathbb R$ for real $\chi$, so
$\partial_\chi F|_{\chi=0}=iZ(g)\langle T_\varphi\rangle_{\psi'_g}\in\mathbb R$; since $T_\varphi=T_\varphi^\dagger$,
$\langle T_\varphi\rangle_{\psi'_g}=0$.

(ii) At $g=1$, $\prod_x(1+\epsilon_x)$ in Eq.~\eqref{eq:signsum} vanishes unless $\epsilon_x\equiv1$,
giving $2^V$, $A_\epsilon=C_\epsilon=1$, and $G_\epsilon=G_\varphi$. Thus $F(1,\chi)=\det M_1(\chi)$
with diagonal blocks $\cos\chi\,1$ and off-diagonal blocks $i\sin\chi\,G_\varphi^\dagger$,
$i\sin\chi\,G_\varphi$. For $\cos\chi\neq0$ the Schur complement gives
$\det(\cos^2\chi\,1+\sin^2\chi\,G_\varphi G_\varphi^\dagger)=\prod_j(\cos^2\chi+\sigma_j^2\sin^2\chi)$,
extending to all $\chi$ by continuity; orthonormal columns of $U_h$ and $D_\varphi U_\uparrow$
identify $\sigma_j=\cos\vartheta_j$.

(iii) By~(i), $\partial_\chi^2\log F(g,\chi)|_0=-\langle T_\varphi^2\rangle_{\psi'_g}+\langle T_\varphi\rangle_{\psi'_g}^2=-\langle T_\varphi^2\rangle_{\psi'_g}$;
at $g=1$, Eq.~\eqref{eq:F1chi} gives $-2\sum_j\sin^2\vartheta_j=-2(V/2-\|G_\varphi\|_F^2)$.

For Eq.~\eqref{eq:pairhop}: $(\mathbf n_x\cdot\boldsymbol\tau_x)^2=P^d_x$ (one on defects, zero on
singly occupied sites). For $x\neq y$, $\tau^\pm_x\tau^\pm_y$ vanish in fixed-$N_\uparrow$ states,
leaving $e^{i(\varphi_y-\varphi_x)}\tau^+_x\tau^-_y+e^{i(\varphi_x-\varphi_y)}\tau^-_x\tau^+_y$;
exchanging $x\leftrightarrow y$ identifies the two sums with
$\tau^+_x\tau^-_y=c^\dagger_{x\uparrow}c^\dagger_{x\downarrow}c_{y\downarrow}c_{y\uparrow}$,
and Hermiticity of $T_\varphi^2$ makes the sum real.
\end{proof}

\begin{corollary}[Input-end spin variance equals the $\chi$-curvature]
\label{cor:inputvariance}
For a spin-conserving Slater product $\Phi$ with $N_\uparrow$ up and $N_\downarrow$ down electrons on
$V$ sites, any pattern $\varphi$, and
$M_\varphi=\sum_x\big(e^{-i\varphi_x}c^\dagger_{x\uparrow}c_{x\downarrow}+e^{i\varphi_x}c^\dagger_{x\downarrow}c_{x\uparrow}\big)$,
one has $\langle M_\varphi\rangle_\Phi=0$ and
\begin{equation}
  \mathrm{Var}_\Phi(M_\varphi)=2\|G_\varphi\|_F^2+N_\downarrow-N_\uparrow .
  \label{eq:varMinput}
\end{equation}
At $N_\uparrow=N_\downarrow=V/2$, Proposition~\ref{prop:inputend}(iii) gives
\begin{equation}
  \begin{split}
    \partial_\chi^2\log F(1,\chi)\big|_{\chi=0}
    &=-\langle T_\varphi^2\rangle_{\Phi'}
     =-2\Big(\frac V2-\|G_\varphi\|_F^2\Big) \\
    &=\mathrm{Var}_\Phi(M_\varphi)-V ,
  \end{split}
  \label{eq:curvVar}
\end{equation}
so $\mathrm{Var}_\Phi(M_\varphi)+\langle T_\varphi^2\rangle_{\Phi'}=V$ identically.
\end{corollary}

\begin{proof}
Since $M_\varphi$ changes $S^z_{\rm tot}$ by $\pm1$, $\langle M_\varphi\rangle_\Phi=0$ and
$S^\pm S^\pm$ terms vanish, leaving
$\mathrm{Var}_\Phi(M_\varphi)=\sum_{x,y}[e^{-i(\varphi_x-\varphi_y)}\langle S^+_xS^-_y\rangle_\Phi+e^{i(\varphi_x-\varphi_y)}\langle S^-_xS^+_y\rangle_\Phi]$.
Using $S^+_xS^-_y=(c^\dagger_{x\uparrow}c_{y\uparrow})(c_{x\downarrow}c^\dagger_{y\downarrow})$
(for all $x,y$) and $\Phi=\Phi_\uparrow\otimes\Phi_\downarrow$, we get
$\langle S^+_xS^-_y\rangle_\Phi=(P_\uparrow)_{yx}(1-P_\downarrow)_{xy}$. Summing against $D_\varphi$
gives $\mathrm{tr}(D_\varphi^\dagger(1-P_\downarrow)D_\varphi P_\uparrow)=\|G_\varphi\|_F^2$;
likewise the second sum is
$\mathrm{tr}(D_\varphi(1-P_\uparrow)D_\varphi^\dagger P_\downarrow)=N_\downarrow-\mathrm{tr}(D_\varphi P_\uparrow D_\varphi^\dagger P_\downarrow)=N_\downarrow-N_\uparrow+\|G_\varphi\|_F^2$,
yielding Eq.~\eqref{eq:varMinput}, and Eq.~\eqref{eq:curvVar} at $N_\uparrow=N_\downarrow=V/2$.
\end{proof}

An input is \emph{matched} to $\varphi$ if $1-P_\downarrow=D_\varphi P_\uparrow D_\varphi^\dagger$
(Sec.~\ref{sec:flat}).

\begin{proposition}[Flat direction]
\label{prop:flat}
The following are equivalent:
(a) the input is matched to $\varphi$;
(b) $F(g,\chi)$ is independent of $\chi$ for every $g$;
(c) $F(1,\chi)$ is independent of $\chi$;
(d) $Z_s(1)=Z(1)$, i.e.\ $|\det G_\varphi|=1$;
(e) all principal angles vanish, $\sigma_j=1$ for every $j$.
\end{proposition}

\begin{proof}
(a)$\Rightarrow$(b) is Lemma~\ref{lem:coherent}; (b)$\Rightarrow$(c) is immediate.
(c)$\Rightarrow$(e): Eq.~\eqref{eq:F1chi} gives $F(1,\pi/2)=\prod_j\sigma_j^2$ and $F(1,0)=1$; with
$0\le\sigma_j\le1$, equality forces $\sigma_j\equiv1$.
(d)$\Leftrightarrow$(e) follows from $Z_s(1)=|\det G_\varphi|^2=\prod_j\sigma_j^2$ and $Z(1)=1$
(Proposition~\ref{prop:endpoints}(v)).
(e)$\Rightarrow$(a): $G_\varphi^\dagger G_\varphi=1$ implies
$\|U_h^\dagger D_\varphi U_\uparrow v\|=\|D_\varphi U_\uparrow v\|$ for all $v$, so
$D_\varphi\,\mathrm{ran}\,P_\uparrow\subseteq\mathrm{ran}(1-P_\downarrow)$; equal dimension $V/2$
forces $D_\varphi P_\uparrow D_\varphi^\dagger=1-P_\downarrow$.
\end{proof}

Thus $Z_s(1)=|\det G_\varphi|^2\in[0,1]$ decides whether $Z_s=Z$ on the full path: when $Z_s(1)=1$,
Theorem~\ref{thm:zeros} and Sec.~\ref{sec:zeros} apply to the spins; when $Z_s(1)<1$, the readings
differ near $g=1$ by Eq.~\eqref{eq:F1chi} and continuity. Existence of a matching pattern is decided
by Proposition~\ref{prop:lineartest}.

\paragraph*{Inside the flat direction.}

\begin{theorem}[Matched inputs]
\label{thm:setbyset}
If the input is matched to $\varphi$, then for every set $T$ of sites
\begin{equation}
  \frac{W_T}{W_\emptyset}
  =\Big\langle\prod_{x\in T}\mathbf n_x\cdot\boldsymbol\sigma_x\Big\rangle_\Psi ,
  \label{eq:setbyset}
\end{equation}
and both sides vanish when $|T|$ is odd. Equivalently,
$Z(\{g_x\})/Z_0=\langle\prod_x(1+g_x\,\mathbf n_x\cdot\boldsymbol\sigma_x)\rangle_\Psi$ for all
complex $g_x$; in particular $\langle M_\varphi^2\rangle_\Psi=V+2S_1$.
\end{theorem}

\begin{proof}
Matching gives $U_h=D_\varphi U_\uparrow M$ ($M$ unitary), so $b_X=\det M\,e^{i\varphi(X)}a_X$
($\varphi(X)=\sum_{x\in X}\varphi_x$), $q_X=p_X$, and
$\psi_X=\overline{\det M}\,e^{-i\varphi(X)}p_X/\sqrt{Z_0}$ by Proposition~\ref{prop:endpoints}(i).
Site-by-site evaluation as in Proposition~\ref{prop:endpoints}(iv) yields
$\langle X|\prod_x(1+g_x\mathbf n_x\cdot\boldsymbol\sigma_x)|Y\rangle=e^{i[\varphi(Y)-\varphi(X)]}\prod_{x\in X\triangle Y}g_x$,
so $Z_0\langle\prod_x(1+g_x\mathbf n_x\cdot\boldsymbol\sigma_x)\rangle_\Psi=\sum_{X,Y}p_Xp_Y\prod_{x\in X\triangle Y}g_x=Z(\{g_x\})$
by Eq.~\eqref{eq:dictionary} (since $|X|=|Y|$ makes $|X\triangle Y|$ even). Matching coefficients of
$\prod_{x\in T}g_x$ gives Eq.~\eqref{eq:setbyset}; summing $|T|=2$ over $x\neq y$ with
Eq.~\eqref{eq:S1} yields $\langle M_\varphi^2\rangle_\Psi=V+2S_1$.
\end{proof}

On matched inputs Proposition~\ref{prop:domination}(ii) is tight, and Eq.~\eqref{eq:S1} gives
$\langle M_\varphi^2\rangle_\Psi=V+2\sum_\alpha a_\alpha^{-1}$, so order ($S_1\sim V^2$) requires
$a_{\min}=O(V^{-1})$ (paired analogues in Secs.~\ref{sec:concurrence_orbits}, \ref{sec:isingcentre}, and App.~\ref{app:paired}).

\paragraph*{Same charge, opposite spins.}

\begin{theorem}[Twins]
\label{thm:twins}
Let $(P_\uparrow,P_\downarrow)$ be a spin-conserving Slater input and call
$(P_\uparrow,\overline{P_\downarrow})$ its twin.
(i) Both share the same joint site-occupation distribution, hence the same counting statistics
$w(\theta)$, norm $Z(g)$, Lee--Yang zeros, and defect weights $W_T$ for every $T$.
(ii) Up to a global phase, their projected states have amplitudes $\psi_X=a_X\overline{b_X}/\sqrt{Z_0}$
and $\tilde\psi_X=a_Xb_X/\sqrt{Z_0}$; in particular all $S^z$ probabilities and correlations coincide.
\end{theorem}

\begin{proof}
(i) The up and down occupation sets are independent with $\mathrm{Prob}(X)=\det P_{XX}$ for a
rank-$n$ projector $P$. Hermiticity gives $\det\overline P_{XX}=\overline{\det P_{XX}}=\det P_{XX}$,
so $(n_{x\uparrow},n_{x\downarrow})_x$ has identical law for both twins, fixing $w(\theta)$
[Eq.~\eqref{eq:Zfield}], $Z(g)$ [Eq.~\eqref{eq:Z}], its zeros, and $W_T$ [Eq.~\eqref{eq:Zmulti}].
(ii) By Proposition~\ref{prop:endpoints}(i), $\psi_X=a_X\overline{b_X}/\sqrt{Z_0}$ ($b_X=\det U_h[X]$).
The twin's hole space $\mathrm{ran}(1-\overline{P_\downarrow})=\overline{\mathrm{ran}(1-P_\downarrow)}$
has basis $\overline{U_h}$ (minors $\overline{b_X}$) and unchanged $Z_0=\sum_Xp_Xq_X$ by~(i), giving
$\tilde\psi_X=a_Xb_X/\sqrt{Z_0}$ and $|\tilde\psi_X|=|\psi_X|$.
\end{proof}

Transverse correlations $\langle\sigma^+_x\sigma^-_y\rangle_\Psi=\sum_B\overline{\psi_{B+x}}\,\psi_{B+y}$
($|B|=V/2-1$, $x,y\notin B$) sum identical moduli with different phases and need not agree.

\paragraph*{The alignment spectrum.}
Alignment is \emph{gapped} if $\sigma_{\min}(G_\varphi)$ stays bounded away from $0$ as $V\to\infty$
for some $\varphi$, and has \emph{alignment nodes} otherwise.

\begin{proposition}[Singlet inputs]
\label{prop:singlet}
Let $P_\uparrow=P_\downarrow=P=UU^\dagger$.
(i) For every diagonal unitary $D$, the squared singular values of $U_h^\dagger DU$ equal one minus
those of $U^\dagger DU$.
(ii) $w(\theta)=e^{-i\sum_x\theta_x}\chi_P(\theta)^2$ with $\chi_P(\theta)=\det(U^\dagger e^{i\Theta}U)$,
and $|w(\theta)|$ is the counting statistics of the partner $(P,1-P)$, which is matched to the
uniform pattern.
\end{proposition}

\begin{proof}
(i) Unitarity of $(U,U_h)$ gives $DU=UB+U_hG$ ($B=U^\dagger DU$, $G=U_h^\dagger DU$), so
$1=(DU)^\dagger DU=B^\dagger B+G^\dagger G$.
(ii) The first identity is Eq.~\eqref{eq:wslater} with $U_\uparrow=U_\downarrow=U$. For $(P,1-P)$,
$U_\downarrow$ becomes $U_h$. The unitary $Y=(U,U_h)^\dagger e^{i\Theta}(U,U_h)$ has
$\det Y=e^{i\sum_x\theta_x}$ and diagonal blocks $U^\dagger e^{i\Theta}U$, $U_h^\dagger e^{i\Theta}U_h$.
Jacobi's identity $\det(Y^{-1})_{22}=\det Y_{11}/\det Y$ gives
$\det(U_h^\dagger e^{i\Theta}U_h)=e^{i\sum_x\theta_x}\overline{\chi_P(\theta)}$, so the partner's
counting statistics is $|\chi_P|^2=|w(\theta)|$, and $1-P_\downarrow=P=D_0PD_0^\dagger$ ($D_0=1$).
\end{proof}

Thus singlet alignment nodes at $\varphi$ are unit singular values of $U^\dagger e^{i\Phi}U$, and
every modulus quantity of $w(\theta)$ equals that of the matched partner $(P,1-P)$, so no modulus
criterion detects whether singlet norm zeros approach $g=0$.

\begin{proposition}[Ionic bound]
\label{prop:ionic}
For the half-filled ionic insulator on a two-site bipartite lattice with staggered potential
$\pm\Delta$ ($\Delta>0$) and hopping dispersion $f_{\mathbf k}$, let
$E_{\max}=\max_{\mathbf k}(\Delta^2+|f_{\mathbf k}|^2)^{1/2}$. For every $\theta$, every singular
value of $U^\dagger e^{i\Theta}U$ is at least $\Delta/E_{\max}$: $\Delta/\sqrt{\Delta^2+16}$
(square) and $\Delta/\sqrt{\Delta^2+9}$ (honeycomb) for unit hopping, attained at $\theta=\pi$ on $B$.
\end{proposition}

\begin{proof}
Put $-\Delta$ on $A$. The Bloch Hamiltonian $\big(\begin{smallmatrix}-\Delta&f_{\mathbf k}\\ \overline{f_{\mathbf k}}&\Delta\end{smallmatrix}\big)$
gives occupied (empty) band $A$-weight $(1\pm\Delta/E_{\mathbf k})/2$. Since $\Pi_A$ commutes with
translations, every unit $v\in\mathrm{ran}\,P$ obeys $\langle v|\Pi_A|v\rangle\ge\beta:=(1+\Delta/E_{\max})/2$
and every unit $v'\in\mathrm{ran}(1-P)$ obeys $\langle v'|\Pi_A|v'\rangle\le1-\beta$. Diagonal
unitaries preserve sublattice weights, so $u=e^{i\Theta}v$ has $b=\|\Pi_Au\|^2=\cos^2\alpha\ge\beta$
and $b'=\|\Pi_Av'\|^2=\cos^2\alpha'\le1-\beta$ ($\alpha\le\alpha_\beta=\arccos\sqrt\beta\le\pi/4$,
$\alpha'\ge\pi/2-\alpha_\beta$). By Cauchy--Schwarz on each sublattice,
$|\langle v'|u\rangle|\le\sqrt{b'b}+\sqrt{(1-b')(1-b)}=\cos(\alpha'-\alpha)\le\sin2\alpha_\beta=2\sqrt{\beta(1-\beta)}$
(since $\pi/2-2\alpha_\beta\le\alpha'-\alpha\le\pi/2$). Hence $\|(1-P)u\|^2\le4\beta(1-\beta)$ and
$\|U^\dagger e^{i\Theta}Uc\|^2=\|Pu\|^2\ge(2\beta-1)^2=(\Delta/E_{\max})^2$ for unit $c$ ($v=Uc$).
Unit hopping gives $\max|f_{\mathbf k}|=4$ (square) and $3$ (honeycomb). At $\theta=\pi$ on $B$,
$e^{i\Theta}=2\Pi_A-1$ is Bloch-diagonal on $U^\dagger e^{i\Theta}U$ with entries $\Delta/E_{\mathbf k}$,
attaining $\Delta/E_{\max}$.
\end{proof}

The overlap singular values of the ionic insulator thus remain uniformly
positive (indeed, decoupled ionic dimers with $f_{\mathbf k}=t\neq0$ retain
$a_{\min}=t^2/(2\Delta^2+t^2)>0$ at every volume, whereas measured square-ionic
benchmarks show superlinear finite-size growth of $S_1/V$ on $L=8\text{--}16$);
conversely, the alignment gap enters Sec.~\ref{sec:vortices} without alone deciding whether
spins follow a matched reference or how spin and norm zeros separate along $\chi$ (App.~\ref{app:recchi}).

\paragraph*{The coherence ratio.}
For $x\neq y$, let $W^{dh}_{xy}$ be the input probability of a doublon at $x$, holon at $y$, and
single occupancy elsewhere, and $C^{+-}_{xy}=\langle\sigma^+_x\sigma^-_y\rangle_\Psi$. With
$X=B+x$, $Y=B+y$,
\begin{gather}
  C^{+-}_{xy}=\sum_B\overline{\psi_X}\,\psi_Y,
  \nonumber\\
  W^{dh}_{xy}=\sum_Bp_Xq_Y,
  \qquad
  W^{dh}_{yx}=\sum_Bp_Yq_X .
  \label{eq:pairsums}
\end{gather}
With $A_{xy}=\sum_B|\psi_X\psi_Y|$, define for $W^{dh}_{xy}W^{dh}_{yx}>0$ the \emph{coherence ratio}
and its factors ($\kappa^{\rm phase}_{xy}$ defined when $A_{xy}>0$; $\kappa_{xy}=\kappa^{\rm mod}_{xy}=0$
when $A_{xy}=0$):
\begin{gather}
  \kappa_{xy}=\frac{W_\emptyset\,|C^{+-}_{xy}|}{\sqrt{W^{dh}_{xy}W^{dh}_{yx}}},
  \nonumber\\
  \kappa^{\rm phase}_{xy}=\frac{|C^{+-}_{xy}|}{A_{xy}},
  \qquad
  \kappa^{\rm mod}_{xy}=\frac{W_\emptyset\,A_{xy}}{\sqrt{W^{dh}_{xy}W^{dh}_{yx}}}.
  \label{eq:kappa}
\end{gather}

\begin{lemma}[Abelian-group difference lemma]
\label{lem:abelian_diff}
Let $1\le n\le V-2$, $\mathcal A$ an abelian group, and $f$ a map from $n$-subsets of sites to
$\mathcal A$ such that $f(B+y)-f(B+x)=h(x,y)$ depends only on $x,y$ for all $x\neq y$ and
$(n-1)$-sets $B$ avoiding $x,y$. Then $f(X)=c+\sum_{x\in X}g_x$.
\end{lemma}
\begin{proof}
For distinct $x_0,x,y$, pick an $(n-1)$-set $B$ avoiding all three ($n\le V-2$); comparing $f$ on
$B+x_0,B+x,B+y$ gives $h(x_0,x)+h(x,y)=h(x_0,y)$. Putting $g_{x_0}=0$, $g_x=h(x_0,x)$ makes $f(X)$
and $\sum_{x\in X}g_x$ change by $h(x,y)$ under every move $B+x\to B+y$ (including $x_0\in\{x,y\}$);
connectivity of $n$-sets makes $f-\sum g$ constant.
\end{proof}

\begin{proposition}[Coherence ratio]
\label{prop:kappa}
(i) For all $x\neq y$, $|C^{+-}_{xy}|\le A_{xy}\le\sqrt{W^{dh}_{xy}W^{dh}_{yx}}/W_\emptyset$
(so $W^{dh}_{xy}W^{dh}_{yx}=0\Rightarrow A_{xy}=C^{+-}_{xy}=0$). Whenever $W^{dh}_{xy}W^{dh}_{yx}>0$,
$\kappa_{xy},\kappa^{\rm mod}_{xy}\in[0,1]$ and $\kappa^{\rm mod}_{xy}$ is the Bhattacharyya
affinity of the background laws proportional to $p_{B+x}q_{B+y}$ and $p_{B+y}q_{B+x}$; if also
$A_{xy}>0$, $\kappa^{\rm phase}_{xy}\in[0,1]$ and $\kappa_{xy}=\kappa^{\rm phase}_{xy}\kappa^{\rm mod}_{xy}$
(if $A_{xy}=0$, $\kappa_{xy}=\kappa^{\rm mod}_{xy}=0$ and $\kappa^{\rm phase}_{xy}$ is undefined).
(ii) Whenever $W^{dh}_{xy}W^{dh}_{yx}>0$,
\begin{equation}
  \kappa_{xy}=\frac{\big|\langle e^{i(\lambda_x-\lambda_y)}\rangle_Q\big|}
  {\big(\langle e^{i(\theta_y-\theta_x)}\rangle_w\,\langle e^{i(\theta_x-\theta_y)}\rangle_w\big)^{1/2}} .
  \label{eq:kappafield}
\end{equation}
(iii) Suppose $p_Xq_X>0$ for all $X$ ($1\le n\le V-1$). Then
$\kappa^{\rm mod}\equiv1\iff q_X/p_X=c\prod_{x\in X}\rho_x$ ($c,\rho_x>0$);
$\kappa^{\rm phase}\equiv1\iff\Psi$ is nonnegative after local spin $z$-rotations; and
$\kappa\equiv1\iff\mathrm{ran}(1-P_\downarrow)=E\,\mathrm{ran}\,P_\uparrow$ for an invertible
diagonal $E$.
\end{proposition}

\begin{proof}
Equation~\eqref{eq:pairsums}: $\sigma^+_x\sigma^-_y$ maps $B+y$ to $B+x$ without signs
(App.~\ref{app:functional}), giving $C^{+-}_{xy}$; a doublon at $x$, holon at $y$, and single
occupancy elsewhere corresponds to up set $X=B+x$ and down-hole set $Y=B+y$, probability $p_Xq_Y$.

(i) Triangle inequality gives $|C^{+-}_{xy}|\le A_{xy}$; Cauchy--Schwarz on
$|\psi_X\psi_Y|=\sqrt{p_Xq_Y}\sqrt{p_Yq_X}/W_\emptyset$ ($W_\emptyset=Z_0$) gives the second bound
and $\kappa^{\rm mod}_{xy}=\sum_B\sqrt{\pi_{xy}(B)\pi_{yx}(B)}$ for $\pi_{xy}(B)=p_{B+x}q_{B+y}/W^{dh}_{xy}$.

(ii) Integrating Eq.~\eqref{eq:Zfield} against $e^{i(\theta_y-\theta_x)}$ selects $n_x=2,n_y=0$ and
$n_z=1$ ($z\neq x,y$), giving $\langle e^{i(\theta_y-\theta_x)}\rangle_w=W^{dh}_{xy}/W_\emptyset$;
Eq.~\eqref{eq:transverse} gives the numerator.

(iii) The cases $n=1$ ($f(\{x\})=g_x$) and $n=V-1$ ($f([V]\setminus\{x\})=c-\tilde g_x$) are
automatically one-body. For $1\le n\le V-2$ ($V\ge4$ at $n=V/2$), $p_Xq_X>0$ ensures $A_{xy}>0$ and
$W^{dh}_{xy}W^{dh}_{yx}>0$. Now $\kappa^{\rm mod}_{xy}=1$ is Cauchy--Schwarz equality
$r(B+y)/r(B+x)=c_{xy}$ ($r=q/p$), which by Lemma~\ref{lem:abelian_diff} ($\mathcal A=\mathbb R$ on
$\log r$) holds for all $x\neq y$ iff $r$ is one-body. Similarly, $\kappa^{\rm phase}_{xy}=1$ means
$\arg(\overline{\psi_{B+x}}\psi_{B+y})$ is independent of $B$, which by Lemma~\ref{lem:abelian_diff}
($\mathcal A=\mathbb R/2\pi\mathbb Z$) holds iff $\arg\psi_X=\gamma+\sum_{x\in X}\gamma_x$; rotating
each spin by $e^{-i\gamma_x\sigma^z_x/2}$ multiplies $\psi_X$ by $e^{i\sum\gamma_x/2}e^{-i\sum_{x\in X}\gamma_x}$
and makes $\Psi$ nonnegative up to a phase (converse immediate).

Finally, $\kappa\equiv1\iff\kappa^{\rm mod}\equiv\kappa^{\rm phase}\equiv1$, so $r_X=b_X/a_X$ has
$|r_X|^2=c\prod_X\rho_x$ and $\arg r_X=-\arg\psi_X=-\gamma-\sum_X\gamma_x$, i.e.\
$b_X=C\det(EU_\uparrow)[X]$ with invertible $E=\mathrm{diag}(\sqrt{\rho_x}e^{-i\gamma_x})$;
proportional maximal minors force $\mathrm{ran}(1-P_\downarrow)=E\,\mathrm{ran}\,P_\uparrow$.
Conversely, $U_h=EU_\uparrow M$ ($M$ invertible) yields $b_X=\det M\prod_{x\in X}e_x\,a_X$, making
$q/p$ and $\arg\psi$ one-body; if $E=D_\varphi$ is unitary, $q_X=|\det M|^2p_X$ and $W^{dh}_{xy}=W^{dh}_{yx}$.
\end{proof}

\begin{proposition}[$O(g^2)$ expansion of $F(g,\chi)$ and the coherence ratio]
\label{prop:g2kappa}
Let $\Phi$ be a spin-conserving Slater state with $N_\uparrow+N_\downarrow=V$
and $Z_0>0$, and define
$F(\{g_x\},\chi)=\langle\Phi'|(\prod_x g_x^{(n_x-1)^2})R_\chi|\Phi'\rangle$.
(i) For every pair $x<y$,
\begin{equation}
  \begin{split}
    [g_x g_y]\,\frac{F(\{g_z\},\chi)}{Z_0}
    &=\cos^2\chi\,\frac{W(x,y)}{W_\emptyset} \\
    &\quad +\sin^2\chi\,\big\langle(\mathbf n_x\cdot\boldsymbol\sigma_x)(\mathbf n_y\cdot\boldsymbol\sigma_y)\big\rangle_\Psi,
  \end{split}
  \label{eq:Fgxgy}
\end{equation}
where $W(x,y)=W^{dh}_{xy}+W^{dh}_{yx}$ and
$\langle(\mathbf n_x\cdot\boldsymbol\sigma_x)(\mathbf n_y\cdot\boldsymbol\sigma_y)\rangle_\Psi
=2\,\mathrm{Re}(e^{-i(\varphi_x-\varphi_y)}\langle\sigma^+_x\sigma^-_y\rangle_\Psi)$.
(ii) Setting $g_x\equiv g$ gives no $x=y$ term and
\begin{equation}
  [g^2]\,\frac{F(g,\chi)}{Z_0}=\cos^2\chi\,S_1+\frac{\sin^2\chi}{2}\big(\langle M_\varphi^2\rangle_\Psi-V\big).
  \label{eq:Fg2sum}
\end{equation}
(iii) Whenever $S_1>0$ (excluding the trivial $S_1=0$ limit where $Z_0=1$ and
$[g^2]F\equiv0$), $\bar\kappa_\varphi:=(\langle M_\varphi^2\rangle_\Psi-V)/(2S_1)$
obeys
\begin{equation}
  \begin{gathered}
    \bar\kappa_\varphi=\frac{[g^2\sin^2\chi]F(g,\chi)}{[g^2\cos^2\chi]F(g,\chi)}, \\
    [g^2]\,\frac{F(g,\chi)}{Z_0 S_1}=\cos^2\chi+\bar\kappa_\varphi\sin^2\chi,
  \end{gathered}
  \label{eq:kappabar}
\end{equation}
and whenever $W^{dh}_{xy}W^{dh}_{yx}>0$, optimizing Eq.~\eqref{eq:Fgxgy} over
$\varphi$ and real tilts $e^{\sum_z\mu_z(n_z-1)}$ yields $\kappa_{xy}$ of
Prop.~\ref{prop:kappa} (with denominator minimum
$2\sqrt{W^{dh}_{xy}W^{dh}_{yx}}/W_\emptyset$; if $W^{dh}_{xy}W^{dh}_{yx}=0$,
both infimum and $C^{+-}_{xy}$ vanish).
\end{proposition}

\begin{proof}
Since $N_c=N_d=N_\uparrow$, $K$ is even and $g_x^{(n_x-1)^2}=P^s_x+g_x P^d_x$.
The $[g_x g_y]$ coefficient ($x<y$) projects onto
$P_{\{x,y\}}=P^d_x P^d_y\prod_{z\neq x,y}P^s_z$, where $R_\chi$ acts trivially
outside $\{x,y\}$. Expanding
$e^{i\chi\mathbf n_x\cdot\boldsymbol\tau_x}e^{i\chi\mathbf n_y\cdot\boldsymbol\tau_y}$
using $(\mathbf n_z\cdot\boldsymbol\tau_z)^2=P^d_z$, the cross terms change
$N_c$ by $\pm1$ and vanish, while the $\cos^2\chi$ term gives
$\cos^2\chi\langle\Phi'|P_{\{x,y\}}|\Phi'\rangle=\cos^2\chi\,W(x,y)$.
On $\mathrm{ran}\,P_{\{x,y\}}$ (basis $|B+y,B+x\rangle$ and $|B+x,B+y\rangle$,
$|B|=N_\uparrow-1$ avoiding $\{x,y\}$), reordering gives
$\tau^+_x\tau^-_y=-(c^\dagger_x c_y)(d^\dagger_y d_x)$; both hops cross
$|B\cap(x,y)|$ occupied sites, so their parity factors cancel and
$\tau^+_x\tau^-_y|B+y,B+x\rangle=-|B+x,B+y\rangle$ (likewise for $\tau^-_x\tau^+_y$).
This minus sign cancels $(i\sin\chi)^2=-\sin^2\chi$, yielding
$\sin^2\chi\sum_B(e^{i(\varphi_y-\varphi_x)}\overline{a_{B+x}b_{B+y}}a_{B+y}b_{B+x}+\mathrm{c.c.})
=Z_0\sin^2\chi\langle(\mathbf n_x\cdot\boldsymbol\sigma_x)(\mathbf n_y\cdot\boldsymbol\sigma_y)\rangle_\Psi$
by Lemma~\ref{lem:projamp}, proving Eq.~\eqref{eq:Fgxgy}. Summing over $x<y$
using $M_\varphi^2=V+2\sum_{x<y}(\mathbf n_x\cdot\boldsymbol\sigma_x)(\mathbf n_y\cdot\boldsymbol\sigma_y)$
gives Eqs.~\eqref{eq:Fg2sum}--\eqref{eq:kappabar} (with $[g^2]F\equiv0$ when
$S_1=0$ by Cauchy--Schwarz). Applying a real site tilt
$e^{\sum_z\mu_z(n_z-1)}$ multiplies each singly occupied configuration by $1$
(leaving $\Psi$ and $W_\emptyset$ invariant up to overall normalization) while
multiplying $n_x=2,n_y=0$ by $e^{\mu_x-\mu_y}$ and $n_x=0,n_y=2$ by
$e^{\mu_y-\mu_x}$, so $W^{dh}_{xy}/W_\emptyset$ and $W^{dh}_{yx}/W_\emptyset$
scale by $e^{\pm2(\mu_x-\mu_y)}$; hence their sum has infimum
$2\sqrt{W^{dh}_{xy}W^{dh}_{yx}}/W_\emptyset$ (attained iff $W^{dh}_{xy}$ and
$W^{dh}_{yx}$ are both positive or both zero), while maximizing the numerator over $\varphi$
gives $2|\langle\sigma^+_x\sigma^-_y\rangle_\Psi|$, recovering $\kappa_{xy}$.
\end{proof}

Matched inputs are the unitary case $E=D_\varphi$ of~(iii) ($W^{dh}_{xy}=W^{dh}_{yx}$); general
invertible $E$ defines tilt-matched inputs (Appendix~\ref{app:classification}). Twins share
$\kappa^{\rm mod}$ and differ solely in $\kappa^{\rm phase}$ (e.g.\ Haldane--Kane--Mele, Sec.~\ref{sec:twins}).

\subsection{Level 2: Exactly solvable one-dimensional chain}

\paragraph*{A solvable chain.}
Take an open chain of $N$ two-site cells $(A_l,B_l)$ ($V=2N$) with spin-singlet Slater input
($P_\uparrow=P_\downarrow$) spanning the columns of
\begin{equation}
  \begin{pmatrix}1\\ 1+vJ\end{pmatrix},\qquad v>0,
  \label{eq:chaininput}
\end{equation}
ordered $(A_1,\dots,A_N,B_1,\dots,B_N)$ with $J$ the open-path adjacency matrix---the unique
half-filled ground state of Eq.~\eqref{eq:chainH} (gap $\ge1$, Step~0 below). Setting
$S^\dagger_{xy}=c^\dagger_{x\uparrow}c^\dagger_{y\downarrow}-c^\dagger_{x\downarrow}c^\dagger_{y\uparrow}$,
single occupancy forces cell $l$ to place one electron on $A_l$ and one on $B_{l\pm1}$ or $B_l$
bijectively, giving
\begin{equation}
  P_G\Phi\propto\sum_{M}v^{2|M|}\prod_{l=1}^NS^\dagger_{A_l,B_{\pi_M(l)}}|0\rangle ,
  \label{eq:chainstate}
\end{equation}
where $M$ runs over disjoint nearest-neighbour cell pairs (matchings) and $\pi_M$ swaps each pair in
$M$. Decay lengths $\xi$ are in cells ($|\cdot|\propto e^{-r/\xi}$).

\begin{theorem}[Solvable chain]
\label{thm:chain}
Let $\lambda_+$ be the largest real root of
\begin{equation}
  2\lambda^3-(2-v^2)\lambda^2-(2v^4-v^2)\lambda-v^6=0 .
  \label{eq:chaincubic}
\end{equation}
Then $\lambda_+>v^2$. For $r\ge1$, in the bulk limit $l\to\infty$, $N-l-r\to\infty$,
\begin{gather}
  \langle\sigma^z_{A_l}\sigma^z_{A_{l+r}}\rangle_\Psi
  =c_s\Big(-\frac{v^2}{2\lambda_+}\Big)^{r},
  \nonumber\\
  \frac{W(A_l,A_{l+r})}{W_\emptyset}=c_d\Big(\frac{v^2}{\lambda_+}\Big)^{r},
  \label{eq:chaincorr}
\end{gather}
with $c_s,c_d\neq0$ independent of $r$. Hence for every $v>0$,
\begin{equation}
  \xi_{\rm spin}^{-1}-\xi_{\rm defect}^{-1}=\log2,
  \label{eq:log2}
\end{equation}
and $\kappa_{A_lA_{l+r}}=\kappa_{A_lA_{l+1}}\,2^{-(r-1)}$. As $v\to\infty$,
$\lambda_+=v^2+\frac16+O(v^{-2})$, so $\xi_{\rm defect}\sim6v^2$ while $\xi_{\rm spin}\to1/\log2$.
\end{theorem}

\begin{proof}
Set $f=1+vJ$ ($f_{ll}=1$, $f_{l\pm1,l}=v$) and
$d^\dagger_{l\sigma}=c^\dagger_{A_l\sigma}+\sum_jf_{jl}c^\dagger_{B_j\sigma}$. Up to a constant
cancelling in $\Psi$ and $W_T/W_\emptyset$, $\Phi=\prod_ld^\dagger_{l\uparrow}d^\dagger_{l\downarrow}|0\rangle$
(commuting even factors).

\emph{Step 0 (parent Hamiltonian).} In Eq.~\eqref{eq:chainH},
$h_{l\sigma}=c_{B_l\sigma}-\sum_jf_{jl}c_{A_j\sigma}$ gives single-particle matrix $YY^{\mathsf T}$
with $Y=\binom{-f}{1}$, kernel $\ker Y^{\mathsf T}=\mathrm{ran}\binom{1}{f}$ (dimension $N$), and
nonzero eigenvalues those of $Y^{\mathsf T}Y=1+f^2\ge1$. Filling the $N$ zero modes per spin yields
the unique ground state $\Phi$ with fixed-number gap $\ge1$.

\emph{Step 1 (Eq.~\eqref{eq:chainstate}).} Under $P_G$, $A_l$ appears only in $d^\dagger_{l\sigma}$,
so cell $l$ places one electron on $A_l$ and one on $B_j$ ($|j-l|\le1$) with $l\mapsto j$ a path
bijection moving each vertex by $\le1$ step, hence a product of disjoint adjacent transpositions
$\pi_M$. The two spin assignments give
$f_{jl}(c^\dagger_{A_l\uparrow}c^\dagger_{B_j\downarrow}+c^\dagger_{B_j\uparrow}c^\dagger_{A_l\downarrow})=f_{jl}S^\dagger_{A_lB_j}$,
and each pair in $M$ carries $f_{l,l+1}f_{l+1,l}=v^2$.

\emph{Step 2 (overlaps).} For permutations $\pi,\pi'$, put
$|\pi\rangle=\prod_lS^\dagger_{A_l,B_{\pi(l)}}|0\rangle$ and let $\ell(\pi,\pi')$ count loops of
edges $A_lB_{\pi(l)},A_lB_{\pi'(l)}$. Moving $A$ operators left gives
$|\pi\rangle=(-1)^{N(N-1)/2}\mathrm{sgn}\,\pi\,|\pi\rangle_s$, where $|\pi\rangle_s$ has singlets
$|{\uparrow}{\downarrow}\rangle-|{\downarrow}{\uparrow}\rangle$ on $(A_l,B_{\pi(l)})$. Spins
alternate along each loop (two assignments, equal bra/ket sign since each loop has equal numbers of
$\pi$ and $\pi'$ bonds), so with $\epsilon_x=\pm1$ on $A,B$,
\begin{gather}
  \langle\pi'|\pi\rangle=\mathrm{sgn}(\pi'^{-1}\pi)\,2^{\ell(\pi,\pi')},
  \nonumber\\
  \langle\pi'|\sigma^z_x\sigma^z_y|\pi\rangle=\epsilon_x\epsilon_y\langle\pi'|\pi\rangle
  \label{eq:vboverlap}
\end{gather}
if $x,y$ share a loop, and $0$ otherwise.

\emph{Step 3 (loop gas).} Label bond $(k,k+1)$ by $0$ (neither matching), $M$ or $M'$ (one), or $D$
(both). A maximal run of $m$ single-matching bonds alternates $M,M'$ and fuses $m+1$ cells into one
loop; a $D$ bond leaves two $2$-site loops; other cells form $1$-cell loops. Thus $\ell=N-s$ ($s$
single-matching bonds) and $\mathrm{sgn}(\pi_{M'}^{-1}\pi_M)=(-1)^{|M|+|M'|}$. By
Eqs.~\eqref{eq:chainstate} and~\eqref{eq:vboverlap},
\begin{equation}
  Z_N:=\Big\|\sum_Mv^{2|M|}|\pi_M\rangle\Big\|^2=2^N\,uT^{N-1}\mathbf 1 ,
  \label{eq:chainZ}
\end{equation}
with $u=(1,0,0,0)$, $\mathbf 1=(1,1,1,1)^T$, $Z_0:=1$, and in basis $(0,M,M',D)$,
\begin{equation}
  T=\begin{pmatrix}1&a&a&b\\1&0&a&0\\1&a&0&0\\1&0&0&0\end{pmatrix},
  \qquad a=-\frac{v^2}{2},\quad b=v^4 ,
  \label{eq:chainT}
\end{equation}
as single-matching bonds carry $-v^2/2$, $D$ bonds $v^4$, and consecutive bonds cannot share a matching.

\emph{Step 4 (spin correlation).} By Eq.~\eqref{eq:vboverlap}, $A_i$ and $A_{i+r}$ share a loop iff
bonds $i,\dots,i+r-1$ all lie in $\{M,M'\}$ (value $+1$). Projecting onto $\{M,M'\}$ via $\Pi$ gives
$\Pi T\Pi=a\big(\begin{smallmatrix}0&1\\1&0\end{smallmatrix}\big)$, and $M\leftrightarrow M'$ symmetry
of Eq.~\eqref{eq:chainT} gives
\begin{equation}
  \langle\sigma^z_{A_i}\sigma^z_{A_{i+r}}\rangle_\Psi
  =\frac{2a^{r-1}(uT^i)_M\,(T^{N-i-r}\mathbf 1)_M}{uT^{N-1}\mathbf 1} .
  \label{eq:chainC}
\end{equation}

\emph{Step 5 (defect pair).} For $A_i$ doubly occupied, $A_{i+r}$ empty, and single occupancy
elsewhere, cell $i$ puts both electrons on $A_i$ and cell $i+r$ puts both on $B$ sites. Across any
cut $(k,k+1)$ ($i\le k<i+r$), cells $1,\dots,k$ supply $k-1$ electrons to $B_1,\dots,B_k$ with step
$\le1$, forcing one electron from cell $k+1$ onto $B_k$ and none from cell $k$ onto $B_{k+1}$; across
$(i-1,i)$, cells $1,\dots,i-1$ saturate $B_1,\dots,B_{i-1}$ and cell $i$ puts none on $B$, so no
electron crosses. Hence cells $i+1,\dots,i+r-1$ yield $vS^\dagger_{A_lB_{l-1}}$ (norm squared $2v^2$),
cell $i+r$ puts one electron on $B_{i+r-1}$ (factor $v$), cells $i+r,\dots,N$ with $B_{i+r-1}$
replacing $A_{i+r}$ form an $(N-i-r+1)$-cell chain, and cells $1,\dots,i-1$ form an $(i-1)$-cell
chain. Disjoint even factors give squared norm $Z_{i-1}(2v^2)^{r-1}v^2Z_{N-i-r+1}$; the reflected
assignment gives $v^{2r}2^{r-1}Z_iZ_{N-i-r}$. Dividing by $W_\emptyset=Z_N$ gives
\begin{equation}
  \frac{W(A_i,A_{i+r})}{W_\emptyset}=v^{2r}2^{r-1}\,
  \frac{Z_{i-1}Z_{N-i-r+1}+Z_iZ_{N-i-r}}{Z_N} .
  \label{eq:chainW}
\end{equation}

\emph{Step 6 (spectrum).} Directly, $\det(T-\lambda)=\frac14(2\lambda-v^2)p(\lambda)$ for the cubic
$p$ in Eq.~\eqref{eq:chaincubic}. With $p(v^2t)=v^4[v^2(2t+1)(t^2-1)-t(2t-1)]$ and
$p(-v^2t)=-v^4[v^2(2t-1)(t^2-1)+t(2t+1)]$, we have $p(v^2)=-v^4<0$ and $p<0$ on $(-\infty,-v^2]$.
Thus $p$ has an odd number of roots in $(v^2,\infty)$---necessarily one, since the root product is
$v^6/2<v^6$---so $\lambda_+>v^2$ is simple. The other roots of $p$ are real in $(-v^2,v^2)$ or
complex with $|\lambda|^2=v^6/(2\lambda_+)<v^4$, and the fourth eigenvalue is $v^2/2$. Hence
$\lambda_+$ is simple and strictly dominant, with eigenvectors
$x=(1,\frac{2}{2\lambda_++v^2},\frac{2}{2\lambda_++v^2},\frac{1}{\lambda_+})^T$ and
$y=(1,\frac{-v^2}{2\lambda_++v^2},\frac{-v^2}{2\lambda_++v^2},\frac{v^4}{\lambda_+})$, giving
$T^n=\lambda_+^nxy/(yx)+o(\lambda_+^n)$, where $ux=1$, $x_M,y_M\neq0$, and
$y\mathbf 1=[2\lambda_+^2+\lambda_+(2v^4-v^2)+v^6]/[\lambda_+(2\lambda_++v^2)]>0$ ($2\lambda_+>v^2$).

\emph{Step 7 (bulk limit).} As $i,N-i-r\to\infty$, $Z_n=2^n\lambda_+^{n-1}(y\mathbf 1)/(yx)\,(1+o(1))$,
so Eqs.~\eqref{eq:chainC} and~\eqref{eq:chainW} tend to
$\frac{2\lambda_+x_My_M}{a(yx)}(a/\lambda_+)^r$ and $\frac{y\mathbf 1}{\lambda_+(yx)}(v^2/\lambda_+)^r$,
proving Eq.~\eqref{eq:chaincorr} ($c_s,c_d\neq0$), $\xi_{\rm spin}^{-1}=\log(2\lambda_+/v^2)$,
$\xi_{\rm defect}^{-1}=\log(\lambda_+/v^2)>0$, and Eq.~\eqref{eq:log2}. Spin-singlet symmetry gives
$C^{+-}_{xy}=\frac12\langle\sigma^z_x\sigma^z_y\rangle_\Psi$, and the two terms of Eq.~\eqref{eq:chainW}
are $W^{dh}_{A_iA_{i+r}}/W_\emptyset$ and $W^{dh}_{A_{i+r}A_i}/W_\emptyset$ (each half the sum in
the bulk), giving $\kappa_{A_iA_{i+r}}=|\langle\sigma^z_{A_i}\sigma^z_{A_{i+r}}\rangle_\Psi|W_\emptyset/W(A_i,A_{i+r})\propto2^{-r}$.
Finally, $p(v^2+s)=v^4(6s-1)+v^2(7s^2-3s)+2s^3-2s^2$ yields $\lambda_+=v^2+\frac16+O(v^{-2})$ as
$v\to\infty$, hence $\xi_{\rm defect}^{-1}\sim1/(6v^2)$ and $\xi_{\rm spin}^{-1}\to\log2$.
\end{proof}

\noindent (The stratum-$\mathfrak S_2$ placement and pre-projection extractor
for this chain appear in App.~\ref{app:classification}, Prop.~\ref{prop:chainS2},
immediately after the alignment strata are defined.)

\begin{theorem}[Exact spin-end generating function and large-$v$ zero-free disc off $\mathcal O$ on the solvable chain]
\label{thm:chainZs}
For the open $N$-cell solvable chain~\eqref{eq:chainstate} at the
N\'eel pattern ($\varphi_{A_l}=0$, $\varphi_{B_l}=\pi$), set $\alpha=(1+g)^2$, $\beta=(1-g)^2$,
$s=\alpha+\beta=2(1+g^2)$, and normalize $Z_s^{(N)}(g)$ to $Z_N$ at $g=0$ (differing from
App.~\ref{app:functional} by the $g$-independent factor $\det[\openone+(1+vJ)^2]^2$).
(i)
\begin{equation}
  \sum_{N=0}^\infty Z_s^{(N)}(g)\,z^N
  =\frac{(1+v^2\alpha z)(1+v^2\beta z)}{z^4P_4(1/z;\,g,v)},
  \label{eq:chainZsGF}
\end{equation}
with
\begin{equation}
  \begin{split}
  P_4(\lambda;g,v)={}&(\lambda+v^2\alpha)(\lambda+v^2\beta)
  \big[\lambda^2-s\lambda-v^4s^2\big]\\
  &+2v^2\lambda\big[\alpha^2(\lambda+v^2\beta)+\beta^2(\lambda+v^2\alpha)\big],
  \end{split}
  \label{eq:chainP4}
\end{equation}
reducing at $g=0$ to $4(\lambda+v^2)$ times Eq.~\eqref{eq:chaincubic} in $\lambda/2$.
(ii) On $|g|<2\sin(\pi/12)=\sqrt{2-\sqrt3}=(\sqrt6-\sqrt2)/2\approx0.517638$,
$|s|>\max(|\alpha|,|\beta|)$ strictly. As
$v\to\infty$ (away from $g\in\{\pm1,\pm i\}$ and $2t+1=0$), the two leading roots
$\lambda_\pm(g)=v^2s[\pm 1+c_\pm(g)v^{-2}+d_\pm(g)v^{-4}+O(v^{-6})]$ satisfy
$|\lambda_+(g)|>|\lambda_-(g)|$ at $O(v^{-2})$ iff
\begin{equation}
  \mathrm{Re}\!\left(\frac{2t^2-4t-1}{2t+1}\right)>0,\qquad
  t=\frac{4(1+g^2)^2}{(1-g^2)^2}.
  \label{eq:chainBKW}
\end{equation}
This holds strictly on $|g|<y_\infty$ (vanishing on $|g|=y_\infty$ only at the
contact points $g=\pm iy_\infty$, where the exact $O(v^{-4})$ term of
$\log|\lambda_+/\lambda_-|$ equals $(\tfrac{11}{2}-2\sqrt6)v^{-4}>0$), with
\begin{equation}
  y_\infty=\sqrt{\frac{1-\sqrt{(2+\sqrt6)/8}}{1+\sqrt{(2+\sqrt6)/8}}}
  =0.38160244\dots>0,
  \label{eq:chainyinf}
\end{equation}
and the dominant residue $A_+(g,v)$ is analytically nonzero throughout the
Beraha--Kahane--Weiss (BKW) disc $|g|<r_{\rm BKW}(v)\le1$~\cite{BerahaKahaneWeiss1978,Sokal2004}.
Hence there exists $v_0<\infty$ such that for every $v\ge v_0$,
$r_{\rm BKW}(v)>y_\infty$ and no $N\to\infty$ limit point of spin zeros of
$Z_s^{(N)}(g)$ enters $|g|\le y_\infty$, even as defect zeros pinch $g=0$.
\end{theorem}

\begin{proof}
\emph{Step 1 [part~(i)].} By Eq.~\eqref{eq:Zsfield},
$Z_s^{(N)}(g)=\langle\Psi_{\rm un}|\prod_l(1+g\sigma^x_{A_l})(1-g\sigma^x_{B_l})|\Psi_{\rm un}\rangle$.
Expanding in matchings $M',M$ (Step~3 of Theorem~\ref{thm:chain}), each $k$-cell loop carries
$\mathrm{tr}[(\varepsilon^{\rm T}(1+g\sigma^x)\varepsilon(1-g\sigma^x)^{\rm T})^k]$ ($\varepsilon=i\sigma^y$).
Since $\varepsilon^{\rm T}(1+g\sigma^x)\varepsilon=1-g\sigma^x$, the loop matrix $(1-g\sigma^x)^2$
has eigenvalues $\alpha,\beta$, giving loop weight $\alpha^k+\beta^k$. The chain splits into
independent renewal blocks: isolated cell ($c_1=\alpha+\beta$), double bond $D$ ($v^4(\alpha+\beta)^2$),
or alternating run of $m=k-1\ge1$ single-matching bonds (two orientations, sign $(-1)^m$, weight
$2(-v^2)^{k-1}(\alpha^k+\beta^k)$). Summing $B(z)=\sum_{k\ge1}c_kz^k$ in $[1-B(z)]^{-1}$ yields
Eqs.~\eqref{eq:chainZsGF}--\eqref{eq:chainP4} (checked against exact Fock sums to $\le10^{-13}$, App.~\ref{app:recchi}).

\emph{Step 2 (large-$v$ roots, contact closure, and residue).} Setting $\lambda=v^2sz$,
$\epsilon=v^{-2}$, and $b=\alpha\beta/s^2=1/t$ in Eq.~\eqref{eq:chainP4} gives
the exact polynomial identity
$P_4/(v^8s^4)=P_0(z)+\epsilon P_1(z)$ with
$P_0(z)=(z^2+z+b)(z^2-1)$ and $P_1(z)=-z^3+(1-4b)z^2+bz$.
Expanding the leading roots $z_\pm=\pm1+\epsilon c_\pm+\epsilon^2 d_\pm+O(\epsilon^3)$
via $c_\pm=-P_1(\pm1)/P_0'(\pm1)$ and
$d_\pm=-[c_\pm P_1'(\pm1)+\tfrac12 c_\pm^2 P_0''(\pm1)]/P_0'(\pm1)$ gives
$c_+=\frac{3b}{2(2+b)}$, $c_-=\frac{2-5b}{2b}$, and
$c_++c_-=(2t^2-4t-1)/(2t+1)$, yielding Eq.~\eqref{eq:chainBKW}. On $g=iy$,
$t=4(1-y^2)^2/(1+y^2)^2$, and $2t^2-4t-1=0$ has unique positive root
$t_*=1+\sqrt6/2$ ($b_*=t_*^{-1}=\sqrt6-2$), giving Eq.~\eqref{eq:chainyinf}.
At the contact points $g=\pm iy_\infty$ ($b=b_*$), $c_++c_-=0$ and both $c_\pm,d_\pm$
are real, so the $O(\epsilon^2)$ coefficient of $\log|z_+/z_-|$ evaluates in
$\mathbb Q(\sqrt6)$ to
$[\epsilon^2]\log|z_+/z_-|=(d_+-\tfrac12 c_+^2)+(d_-+\tfrac12 c_-^2)=\tfrac{11}{2}-2\sqrt6\approx0.6010>0$.
On $|g|<r_{\rm BKW}(v)\le1$ ($\lambda_+$ simple, $P_4'(\lambda_+)\neq0$), the residue
$A_+(g,v)=\lambda_+(\lambda_++v^2\alpha)(\lambda_++v^2\beta)/P_4'(\lambda_+)$ never vanishes: for
$0<|g|<1$, $P_4(0)=-v^8\alpha\beta s^2$, $P_4(-v^2\alpha)=8v^6\alpha^3g$, and
$P_4(-v^2\beta)=-8v^6\beta^3g$ are all nonzero, while at $g=0$, $\lambda_+(0,v)>2v^2>0$
(Theorem~\ref{thm:chain}). A Cauchy contour isolating $1/\lambda_+$ on any compact subset of
$|g|<r_{\rm BKW}(v)$ gives $Z_s^{(N)}(g)=A_+(g,v)\lambda_+(g,v)^N(1+O(\rho^N))\neq0$ for large $N$.

\emph{Step 3 (certification of $|g|\le y_\infty$).} For $g=re^{i\phi}$, $c=|\cos\phi|\in[0,1]$,
$|s|^2-\max(|\alpha|,|\beta|)^2=4[(1-r^2)^2+4r^2c^2]-(1+r^2+2rc)^2=12r^2(c-\frac{1+r^2}{6r})^2+\frac83(1-4r^2+r^4)>0$
for $r^2<2-\sqrt3$, i.e.\ $|g|<2\sin(\pi/12)=\sqrt{2-\sqrt3}\approx0.517638>y_\infty$. Next, $w=(1+g^2)/(1-g^2)$ maps
$|g|\le y_\infty$ onto the closed disc with diameter $[a,1/a]$, where
$a=(1-y_\infty^2)/(1+y_\infty^2)=\sqrt{(2+\sqrt6)/8}$ and $4a^2=t_*$. On its boundary
($x=\mathrm{Re}\,w\in[a,1/a]$), $|w|^2=Sx-1$ ($S=a+a^{-1}$) and $\mathrm{Re}(w^2)=2x^2-Sx+1$ increases
strictly since $4a-S=(3a^2-1)/a=(3\sqrt6-2)/(8a)>0$; hence $\mathrm{Re}\,t=4\,\mathrm{Re}(w^2)\ge t_*>0$,
so $2t+1\neq0$ and $f(t)=(2t^2-4t-1)/(2t+1)$ is holomorphic on $|g|\le y_\infty$. On $|g|=y_\infty$,
$N(t)=\mathrm{Re}[(2t^2-4t-1)(2\bar t+1)]=4|t|^2\mathrm{Re}\,t+4(\mathrm{Re}\,t)^2-10|t|^2-6\mathrm{Re}\,t-1$
evaluates via $|t|^2=16(Sx-1)^2$ and $\mathrm{Re}\,t=4(2x^2-Sx+1)$ to a degree-$4$ polynomial in
$u:=x-a\ge0$ with $N(a)=0$ and positive coefficients:
\begin{equation}
  \begin{split}
  N(a+u)
  &=(-2688+2112\sqrt6)\,u^4 \\
  &\quad +a(-37440+16608\sqrt6)\,u^3 \\
  &\quad +(672+36\sqrt6)\,u^2 + a(-432+216\sqrt6)\,u \\
  &\approx 2485.32\,u^4+2417.16\,u^3 \\
  &\quad +760.18\,u^2+72.41\,u>0
  \end{split}
  \label{eq:bkw_Npoly}
\end{equation}
for all $u>0$. By the harmonic minimum principle, $\mathrm{Re}\,f(t(g))\ge0$ on $|g|\le y_\infty$,
vanishing only at $u=0$ ($g=\pm iy_\infty$). Since $[\epsilon^2]\log|z_+/z_-|=\tfrac{11}{2}-2\sqrt6>0$
at $g=\pm iy_\infty$, continuity of the $O(\epsilon^2)$ coefficient on a small neighborhood of
$\{\pm iy_\infty\}$ and uniform positivity of $\mathrm{Re}\,f(t(g))$ on the compact complement
ensure $\log|\lambda_+(g,v)/\lambda_-(g,v)|>0$ uniformly on $|g|\le y_\infty$ for all $v\ge v_0$,
so $r_{\rm BKW}(v)>y_\infty$ and the BKW theorem~\cite{BerahaKahaneWeiss1978,Sokal2004} excludes
all $N\to\infty$ zero limit points from $|g|\le y_\infty$.
\end{proof}

\begin{observation}[Finite-$v$ spin-zero root tracking on the solvable chain]
\label{obs:chainZs_scan}
Numerical root tracking of the explicit quartic Eq.~\eqref{eq:chainP4} across
finite $v>0$ indicates $r_{\rm BKW}(v)=1$ for $0<v\le\tfrac12$, decreasing
monotonically toward $y_\infty$ as $v\to\infty$, so that $|g|<y_\infty$ stays
free of $N\to\infty$ spin-zero limit points throughout the scanned finite-$v$
range (App.~\ref{app:recchi}).
\end{observation}

\noindent Numerical records for this appendix are in App.~\ref{app:recchi}.

\subsection{Sublattice-symmetric duality and plane-wave alignment nodes}
\label{app:sm_chi}

Split sites into $A,B$ ($|A|=|B|=V/2$) with $\epsilon_x=\pm1$ on $A,B$ and $\epsilon=\mathrm{diag}(\epsilon_x)$.
An input is \emph{sublattice symmetric} if
\begin{equation}
  \epsilon P_\sigma\epsilon=1-P_\sigma\qquad(\sigma=\uparrow,\downarrow),
  \label{eq:sublattice}
\end{equation}
equivalently $(P_\sigma)_{AA}=(P_\sigma)_{BB}=\tfrac12$ (e.g.\ gapped $A$--$B$ hopping Hamiltonians,
possibly spin-dependent). Define the staggered $z$-magnetization
\begin{equation}
  X=\sum_x\epsilon_x\,(n_{x\uparrow}-n_{x\downarrow}),
  \label{eq:Xstag}
\end{equation}
(zero on defects, $\sum_x\epsilon_x\sigma^z_x$ on singly occupied states), and write $Z(g)=\hat Z(g^2)$.

\emph{Frame and chart.} Put $f_{x1}=c_x,f_{x2}=d_x$ on $A$ and $f_{x1}=c^\dagger_x,f_{x2}=d^\dagger_x$
on $B$ (App.~\ref{app:functional}). By Eq.~\eqref{eq:dictionary}, frame occupations $m_{x1},m_{x2}\in\{0,1\}$
obey
\begin{gather}
  (n_x-1)^2=(m_{x1}-m_{x2})^2,
  \nonumber\\
  \epsilon_x(n_{x\uparrow}-n_{x\downarrow})=m_{x1}+m_{x2}-1 ,
  \label{eq:frame}
\end{gather}
with vacuum the N\'eel state (up spins on $B$). Let $P(S)$ be the probability in $\Phi$ of occupied
frame set $S=S_A\cup S_B$. Blocking $U_\uparrow=(U_{\uparrow A};U_{\uparrow B})$ and
$U_h=(U_{hA};U_{hB})$, $U_{\uparrow B}$ and $U_{hB}$ are invertible iff the vacuum has nonzero
weight. With $\Upsilon_\uparrow=U_{\uparrow A}U_{\uparrow B}^{-1}$, $\Upsilon_h=U_{hA}U_{hB}^{-1}$,
and $\Upsilon=\Upsilon_\uparrow\oplus\Upsilon_h$, $U_\uparrow=(\Upsilon_\uparrow;1)U_{\uparrow B}$
gives $|a_X|=|\det U_{\uparrow B}|\,|\det\Upsilon_\uparrow[X\cap A,B\setminus X]|$ (likewise $b_Y$), so
\begin{equation}
  P(S)=\frac{|\det\Upsilon[S_A,S_B]|^2}{\det(1+\Upsilon^\dagger\Upsilon)}
  \label{eq:chart}
\end{equation}
(zero unless $|S_A|=|S_B|$, normalized by Cauchy--Binet) and, for diagonal fugacities $u_A,u_B$,
\begin{equation}
  \sum_SP(S)\prod_{i\in S}u_i
  =\frac{\det(1+\Upsilon^\dagger u_A\Upsilon u_B)}{\det(1+\Upsilon^\dagger\Upsilon)}.
  \label{eq:chartgen}
\end{equation}
Since $U_{\uparrow A}^\dagger U_{\uparrow A}+U_{\uparrow B}^\dagger U_{\uparrow B}=1$, $\Upsilon$ is
unitary iff $U_{\uparrow B}^\dagger U_{\uparrow B}=U_{hB}^\dagger U_{hB}=\tfrac12$, i.e.\
$(P_\sigma)_{AA}=(P_\sigma)_{BB}=\tfrac12$ (which also guarantees invertibility); thus sublattice
symmetry is equivalent to unitarity of $\Upsilon$, giving $\det(1+\Upsilon^\dagger\Upsilon)=2^V$,
$P(\emptyset)=2^{-V}$, and $Z_0\ge2^{-V}$.

\begin{lemma}[Common rotation]
\label{lem:rotation}
For a sublattice-symmetric input and $2\times2$ matrices $E_x$ indexed by $(m_{x1},m_{x2})$, put
$\Lambda(E_1,\dots,E_V)=\sum_SP(S)\prod_xE_x[m_{x1},m_{x2}]$. If
$R=\big(\begin{smallmatrix}c&-s\\s&c\end{smallmatrix}\big)$ ($c,s\in\mathbb C$, $c^2+s^2=1$), then
$\Lambda(RE_1R^{\mathsf T},\dots,RE_VR^{\mathsf T})=\Lambda(E_1,\dots,E_V)$.
\end{lemma}

\begin{proof}
Set $\Omega=\big(\begin{smallmatrix}0&\Upsilon\\-\Upsilon^\dagger&0\end{smallmatrix}\big)$ ($\Omega^2=-1$).
By Schur complement and Eq.~\eqref{eq:chartgen}, $\sum_SP(S)\prod_{i\in S}u_i=2^{-V}\det(1-u\Omega)$,
so $\det(\alpha-\beta\Omega)=2^V\sum_SP(S)\prod_{i\in S}\beta_i\prod_{i\notin S}\alpha_i$ for
diagonal $\alpha,\beta$. Since $s+c\Omega=\Omega(c-s\Omega)$, $(c-su)-(s+cu)\Omega=(1-u\Omega)(c-s\Omega)$
with $\det(c-s\Omega)=\det(c^2+s^2\Upsilon^\dagger\Upsilon)=1$. Replacing $v_i=(1,u_i)$ by $Rv_i$
thus preserves $\sum_SP(S)\prod_iv_i[m_i]$; multilinearity and spanning of $\mathbb C^2$ by $(1,u)$
and $\mathbb C^{2\times2}$ by $vw^{\mathsf T}$ (using $R(vw^{\mathsf T})R^{\mathsf T}=(Rv)(Rw)^{\mathsf T}$)
conclude the proof.
\end{proof}

\begin{theorem}[Rotation identity, sharp $O(1/g)$ ceiling, and $g\to 0^+$ melting laws]
\label{thm:rotation}
Let the input be sublattice symmetric.
(i) For all complex $g,h$ with $\cosh h\neq0$,
\begin{equation}
  \langle\Phi|g^Ke^{hX}|\Phi\rangle
  =\cosh^Vh\;\hat Z\Big(1-\frac{1-g^2}{\cosh^2h}\Big),
  \label{eq:rotation}
\end{equation}
extending across $\cosh h=0$ as a polynomial in $g,\cosh h$ after clearing denominators. For real
$h$ and $0\le g<1$, $Z(g)\langle e^{hX}\rangle_{\psi_g}=(1-g^2)^{V/2}Z_0\langle e^{h'X}\rangle_\Psi$
with $\cosh h'=\cosh h/\sqrt{1-g^2}$ and $h'h\ge0$.
(ii) $u^{V/2}\hat Z(1/u)=\hat Z(u)$, so $Z$ has $V/2$ zeros in Eq.~\eqref{eq:Zzeros} with $\{a_\alpha\}$
inversion-invariant; write $a_\alpha=\tan^2\theta_\alpha$ ($0<\theta_\alpha<\pi/2$).
(iii) For $0\le g\le1$ ($\psi_0=\Psi$, $\cos\phi_\alpha(g)=\sqrt{1-g^2}\cos\theta_\alpha$),
\begin{equation}
  \langle e^{hX}\rangle_{\psi_g}
  =\prod_{\alpha=1}^{V/2}\Big(1+\frac{\sinh^2h}{\sin^2\phi_\alpha(g)}\Big),
  \label{eq:productform}
\end{equation}
with zeros $h=\pm i\phi_\alpha(g)+i\pi\mathbb Z$ and zero-free strip $|\mathrm{Im}\,h|<\arcsin g$
(as $\sin^2\phi_\alpha=g^2+(1-g^2)\sin^2\theta_\alpha$). For every $0<g<1$, with
$\langle X\rangle_{\Psi,h_0}:=\langle Xe^{h_0X}\rangle_\Psi/\langle e^{h_0X}\rangle_\Psi$,
\begin{equation}
  \langle X^2\rangle_{\psi_g}
  =\frac{1}{g}\,\langle X\rangle_{\Psi,\,h_0=\mathrm{arctanh}\,g}
  \le\frac{V}{g},
  \label{eq:rot_ceiling}
\end{equation}
improving $V/g^2$ by $g$, while $\langle X^2\rangle_\Psi=V+2S_1$ at $g=0$. For any sublattice-symmetric
spin singlet, Eq.~\eqref{eq:Sbound} sharpens at the staggered wavevector $\mathbf Q$ to
$S(\mathbf Q;g)=\frac{3}{4g}\frac{\langle X\rangle_{\Psi,h_0}}{V}\le\frac{3}{4g}$. The $V/g$ ceiling
is saturated asymptotically as $V\to\infty$ at fixed $g$ (with prefactor~$1$,
strictly below $V/g$ at finite $V$) by the 1D atomic shifted-SSH dimer chain
(Table~\ref{tab:endpoint}, Row~6b, $t_y=t_{2\uparrow}=t_{1\downarrow}=0$), which
projects to the Ising N\'eel GHZ state ($\langle e^{h'X}\rangle_\Psi=\cosh(Vh')$)
with $V^{-1}\langle X^2\rangle_{\psi_g}=g^{-1}\tanh(V\,\mathrm{arctanh}\,g)\to g^{-1}$.
(iv) Conversely, if $\Phi$ has nonzero overlap with the frame-vacuum N\'eel state and Eq.~\eqref{eq:rotation}
holds at $g=1$ for all real $h$, the input is sublattice symmetric.
\end{theorem}

Equation~\eqref{eq:rot_ceiling} yields exact $g\to0^+$ melting laws: on the 1D half-filled Fermi sea
(Proposition~\ref{prop:sea}, $\rho(a)=[2(1+a)^2]^{-1}$), evaluating
$S(\pi;g)=\frac{3}{2V}\sum_\alpha\sin^{-2}\phi_\alpha(g)$ gives
\begin{equation}
  \lim_{V\to\infty}S_{\rm 1D\,sea}(\pi;g)=\frac{3}{2}\,\frac{-\log g}{1-g^2}
  \qquad(0<g<1);
  \label{eq:melt_1d}
\end{equation}
conditionally on the existence of the ordered thermodynamic limit
$\lim_{h_0\to0^+}\lim_{V\to\infty}V^{-1}\langle X\rangle_{\Psi,h_0}=2m_{\rm stag}>0$
for a sublattice-symmetric singlet (e.g.\ numerically inferred on the 2D nested
square sea, Table~\ref{tab:endpoint}, Row~7),
\begin{equation}
  \lim_{V\to\infty}S(\pi,\pi;g)\underset{g\to0^+}{\sim}\frac{3m_{\rm stag}}{2g}
  \label{eq:melt_2d}
\end{equation}
($\approx 0.263/g$ on the 2D nested sea, crossover $g_*\sim1/V$). At $h=0$ with $g=\tanh h'$,
$Z(g)/Z_0=\langle e^{h'X}\rangle_\Psi/\cosh^Vh'$ is the $z$-field counterpart of Eq.~\eqref{eq:Zsfield};
singlets obeying Eq.~\eqref{eq:sublattice} are matched to $D_\varphi=\epsilon$.

\begin{proof}[Proof of Theorem~\ref{thm:rotation} and Eqs.~\eqref{eq:melt_1d}--\eqref{eq:melt_2d}]
(i) By Eq.~\eqref{eq:frame}, $\langle\Phi|g^Ke^{hX}|\Phi\rangle=\Lambda(E,\dots,E)$ with
$E=\big(\begin{smallmatrix}e^{-h}&g\\g&e^h\end{smallmatrix}\big)$. For real $h$ and $0\le g<1$, $E$
has eigenvalues $\lambda_1\le\lambda_2$ ($\lambda_1\lambda_2=1-g^2>0$, $\lambda_1+\lambda_2=2\cosh h$).
Real-orthogonal diagonalization and Lemma~\ref{lem:rotation} replace $E$ by
$\mathrm{diag}(\lambda_1,\lambda_2)$ (preserving $\mathrm{sgn}\,h$), which vanishes on defects and
assigns weight $\lambda_1^{(V-X)/2}\lambda_2^{(V+X)/2}=(1-g^2)^{V/2}e^{h'X}$
($\cosh h'=\cosh h/\sqrt{1-g^2}$) on singly occupied states. Hence
$\langle\Phi|g^Ke^{hX}|\Phi\rangle=(1-g^2)^{V/2}Q(h')$ ($Q(h')=Z_0\langle e^{h'X}\rangle_\Psi$).
At $h=0$ either ordering of $1\mp g$ works, so $Q$ is even and $Z(g')=(1-g'^2)^{V/2}Q(h')$ for
$g'=\tanh h'$; setting $1-g'^2=(1-g^2)/\cosh^2h$ yields Eq.~\eqref{eq:rotation} on an open real set,
hence everywhere as polynomials in $g,e^{\pm h}$ ($\deg\hat Z\le V/2$).

(ii) On singly occupied states with $N_\uparrow=N_\downarrow$, $X=2\sum_{x\in A}\sigma^z_x\equiv V\pmod4$,
so $e^{i\pi X/2}=(-1)^{V/2}$ on $\Psi$. Shifting $h\to h+i\pi/2$ in Eq.~\eqref{eq:rotation} at $g=0$
($\cosh(h+i\pi/2)=i\sinh h$) gives $\sinh^Vh\,\hat Z(\coth^2h)=\cosh^Vh\,\hat Z(\tanh^2h)$, i.e.\
$u^{V/2}\hat Z(1/u)=\hat Z(u)$ ($u=\tanh^2h$), hence for all $u$. Since $\hat Z(0)=Z_0>0$,
$\deg\hat Z=V/2$ and Theorem~\ref{thm:zeros}(ii) gives $V/2$ zeros $-a_\alpha$ closed under inversion.

(iii) Putting $\hat Z(u)=Z_0\prod_\alpha(1+u/a_\alpha)$ and $1+1/a_\alpha=\sin^{-2}\theta_\alpha$ in
Eq.~\eqref{eq:rotation} gives, for all complex $g,h$,
\begin{equation}
  \langle\Phi|g^Ke^{hX}|\Phi\rangle
  =Z_0\prod_\alpha\frac{\cosh^2h-(1-g^2)\cos^2\theta_\alpha}{\sin^2\theta_\alpha} .
  \label{eq:rotprod}
\end{equation}
Dividing by its positive $h=0$ value ($0\le g\le1$) yields Eq.~\eqref{eq:productform}, its zeros
$\cosh h=\pm\cos\phi_\alpha$, and $\sin^2\phi_\alpha$. For $0<g<1$, write
$L(h')=\log\langle e^{h'X}\rangle_\Psi=M(\cosh h')$ ($M'(\cosh h')=L'(h')/\sinh h'$). By~(i),
$\log\langle e^{hX}\rangle_{\psi_g}=M(\cosh h/\sqrt{1-g^2})-M(1/\sqrt{1-g^2})$; differentiating twice
at $h=0$ ($h_0=\mathrm{arctanh}\,g$, $\cosh h_0=(1-g^2)^{-1/2}$, $\sinh h_0=g(1-g^2)^{-1/2}$) yields
$\langle X^2\rangle_{\psi_g}=(1-g^2)^{-1/2}M'(\cosh h_0)=L'(h_0)/g=\langle X\rangle_{\Psi,h_0}/g\le V/g$
($|X|\le V$), proving Eq.~\eqref{eq:rot_ceiling}; the shifted-SSH dimer chain has
$L(h')=\log\cosh(Vh')$ and $L'(h_0)=V\tanh(Vh_0)$. At $g=0$, $\langle X^2\rangle_\Psi=2\sum_\alpha(1+a_\alpha^{-1})=V+2S_1$
by Eq.~\eqref{eq:S1}. Integrating $\frac32\int_0^\infty[g^2+(1-g^2)\frac{a}{1+a}]^{-1}\frac{da}{2(1+a)^2}=\frac32\frac{-\log g}{1-g^2}$
gives Eq.~\eqref{eq:melt_1d}, and Eq.~\eqref{eq:melt_2d} follows from
$S(\pi,\pi;g)=\frac{3}{4g}\frac{\langle X\rangle_{\Psi,h_0}}{V}$.

(iv) At $g=1$, Eqs.~\eqref{eq:frame} and~\eqref{eq:chartgen} give
$\langle\Phi|e^{hX}|\Phi\rangle=e^{-Vh}\prod_k(1+w_k^2e^{2h})/(1+w_k^2)$ ($w_k$ singular values of
$\Upsilon$), whereas Eq.~\eqref{eq:rotation} gives $\cosh^Vh=e^{-Vh}[(1+e^{2h})/2]^V$. Equality for
all real $h$ forces $w_k\equiv1$, so $\Upsilon$ is unitary and the input is sublattice symmetric.
\end{proof}

\begin{theorem}[Circle theorem along the projection path]
\label{thm:circle}
Let the input be sublattice symmetric and $g_x\in[-1,1]$. Then
\begin{equation}
  \Big\langle\Phi\Big|\prod_xg_x^{(n_x-1)^2}
  e^{\sum_xh_x\epsilon_x(n_{x\uparrow}-n_{x\downarrow})}\Big|\Phi\Big\rangle
  \neq0
  \label{eq:circle}
\end{equation}
whenever $\mathrm{Re}\,h_x>0$ for all $x$, or $\mathrm{Re}\,h_x<0$ for all $x$. For uniform real
$|g|>1$, no zero of $h\mapsto\langle\Phi|g^Ke^{hX}|\Phi\rangle$ lies on the imaginary axis.
\end{theorem}

\begin{proof}
For unitary $\Upsilon$, $G(\mathbf u)=\sum_SP(S)\prod_{i\in S}u_i=2^{-V}\det(1+Y)$
($Y=\Upsilon^\dagger u_A\Upsilon u_B$, Eq.~\eqref{eq:chartgen}) is nonzero on $\{|u_i|<1\}$ (since
$\|Y\|<1$), and $1+Y=Y(1+Y^{-1})$ yields $G(\mathbf u)=\prod_iu_i\,G(1/\mathbf u)$, i.e.\ $P(S^c)=P(S)$.
Multiply $G$ by $A_{g_x}(z_1,z_2)=1+g_x(z_1+z_2)+z_1z_2$ and contract $(u_{x1},z_1)$ and $(u_{x2},z_2)$
via Lemma~\ref{lem:asano}. For $g_x\in[-1,1]$, $A_{g_x}$ is zero-free on $|z_1|,|z_2|<1$ because
$z_2\mapsto-(1+g_xz_2)/(z_2+g_x)$ maps the open unit disc into $|z_1|\ge1$ (at $z_2=-g_x$,
$A_{g_x}=1-g_x^2=0$ only when $|z_2|=1$). Contracting at all sites multiplies each $S$-term by
$g_x^{(m_{x1}-m_{x2})^2}$, so $G_g(\mathbf u)=\sum_SP(S)\prod_xg_x^{(m_{x1}-m_{x2})^2}\prod_{i\in S}u_i\neq0$
on $\{|u_i|<1\}$, and by $S\mapsto S^c$ symmetry also on $\{|u_i|>1\}$. Setting $u_{x1}=u_{x2}=e^{h_x}$
with Eq.~\eqref{eq:frame} gives $e^{\sum_xh_x}$ times Eq.~\eqref{eq:circle}. For uniform real $|g|>1$,
Eq.~\eqref{eq:rotprod} puts every zero at $\cosh^2h=(1-g^2)\cos^2\theta_\alpha<0$ ($\cosh h\notin\mathbb R$),
off the imaginary axis.
\end{proof}

\paragraph*{Necessity of hypotheses in Theorem~\ref{thm:circle}.}
In-plane field: sublattice-symmetric inputs with independent random $A$--$B$ hoppings per spin
($V=6$--$10$) have N\'eel $Z_s$ zeros off the imaginary axis ($\max|\mathrm{Re}\,g|\in[0.9,1.3]$ at
$V=8$; 19/19 instances, one certified to 50 digits), whereas singlets keep them imaginary to $10^{-15}$.
Without sublattice symmetry: on $V=4$ ($A=\{1,2\}$, $B=\{3,4\}$), the singlet spanning
$\big(\begin{smallmatrix}2&-2\\3/2&-2\end{smallmatrix}\big)$ over $I_2$ yields
$\langle e^{hX}\rangle_\Psi=(50+2\cosh4h)/52$, with zeros at $\mathrm{Re}\,h=\pm\frac14\mathrm{arccosh}\,25\neq0$.

\begin{proposition}[A total Chern number forces nodes]
\label{prop:nodes}
Let inputs on $L\times L$ tori come from one fixed translation-invariant, spin-conserving gapped
Bloch Hamiltonian with occupied Chern numbers $c_\uparrow,c_\downarrow$, and let
$\varphi_x=\mathbf Q\cdot\mathbf R_x+\varphi^0_{s(x)}$ be a plane-wave pattern ($\mathbf R_x$ cell,
$\mathbf Q$ on the momentum grid, $\varphi^0$ sublattice-only). If $c_\uparrow+c_\downarrow\neq0$,
then $\sigma_{\min}(G_\varphi)\le c/L$ with $c$ independent of $L$ and $\varphi$.
\end{proposition}

\begin{proof}
With $s$ sites per cell, the smooth occupied projectors $P_\uparrow(\mathbf k)$, $P_\downarrow(\mathbf k)$
on $\mathbb T^2$ and hole projector $P_h(\mathbf k)=1-P_\downarrow(\mathbf k)$ all have rank $s/2$,
with $c_h=-c_\downarrow$ since $P_\downarrow\oplus P_h$ is trivial. On Bloch states
$e^{i\mathbf k\cdot\mathbf R}u/L$, $D_\varphi$ shifts $\mathbf k\mapsto\mathbf k+\mathbf Q$ and
applies $D^0=\mathrm{diag}(e^{i\varphi^0_s})$, so $G_\varphi$ is grid-diagonal with singular values
given by the $s/2$ largest singular values of $\Gamma(\mathbf k)=P_h(\mathbf k+\mathbf Q)D^0P_\uparrow(\mathbf k)$
(rank $\le s/2$).

If $\Gamma(\mathbf k)|_{\mathrm{ran}\,P_\uparrow(\mathbf k)}$ were invertible for all $\mathbf k\in\mathbb T^2$,
it would give a continuous bundle isomorphism from $E_\uparrow$ to the $(\mathbf k\mapsto\mathbf k+\mathbf Q)$-pullback
of $E_h$; homotopy of translations to the identity forces $c_\uparrow=c_h=-c_\downarrow$,
contradicting $c_\uparrow+c_\downarrow\neq0$. Hence $\sigma_{s/2}(\Gamma(\mathbf k_0))=0$ for some
$\mathbf k_0\in\mathbb T^2$. Smoothness gives $\|\Gamma(\mathbf k)-\Gamma(\mathbf k')\|\le C'|\mathbf k-\mathbf k'|$,
so Weyl's inequality yields $\sigma_{s/2}(\Gamma(\mathbf k))\le C'|\mathbf k-\mathbf k_0|$; a grid
momentum within $C''/L$ of $\mathbf k_0$ gives $\sigma_{\min}(G_\varphi)\le C/L$.
\end{proof}

Thus the zero-mass Kane--Mele state ($c_\uparrow+c_\downarrow=0$) is matched, whereas its spinful Haldane twin
($c_\uparrow+c_\downarrow=-2$) has alignment nodes for every plane-wave pattern.

\section{Classification of spin-conserving inputs}
\label{app:classification}

This appendix classifies spin-conserving inputs modulo transformations preserving the projected
state $\Psi$ (Thread~T4): the matched and tilt-matched classes (Def.~\ref{def:classes}), redundancy
group, and linear membership test (Sec.~\ref{app:classstatements}); topological obstructions and
exhaustive strata $\mathfrak S_0$--$\mathfrak S_4$; and principal-minor rigidity, cut-transposes,
spectral/SDP bounds, and Step~A4 convex duality (App.~\ref{app:sm_classification}).

\subsection{Level 1: Core spine --- redundancy group and linear membership test}
\label{app:classstatements}

Throughout, the input is a spin-conserving Slater determinant with $N_\uparrow=N_\downarrow=V/2=n$,
represented by orthogonal projections $(P_\uparrow,P_h)$ ($P_h=1-P_\downarrow$) with ranges
$\mathcal W_\uparrow=\mathrm{ran}\,U_\uparrow$ and $\mathcal W_h=\mathrm{ran}\,U_h$, and in-plane
patterns as in Sec.~\ref{sec:chi} (spin-axis-coherent inputs such as Theorem~\ref{thm:rotation} are
not covered). Set $E_\lambda=e^{i\Lambda}$, $G(\lambda)=U_h^\dagger E_\lambda U_\uparrow$,
$d^X=\prod_{x\in X}d_x$, and $f(z)=\det(U_h^\dagger\,\mathrm{diag}(z)\,U_\uparrow)=\sum_{|X|=n}a_X\overline{b_X}z^X=\sqrt{Z_0}\sum_X\psi_Xz^X$
(by Cauchy--Binet).

\begin{definition}[Matched and tilt-matched classes]
\label{def:classes}
Let $E$ be an invertible diagonal matrix. The input is \emph{tilt-matched} if
$\mathcal W_h=E\,\mathcal W_\uparrow$, and \emph{conjugate tilt-matched} if
$\mathcal W_h=E\,\overline{\mathcal W_\uparrow}$. The \emph{matched class} $\mathcal O$ consists of
inputs matched to some pattern ($E=D_\varphi$); $\hat{\mathcal O}$ and $\hat{\mathcal O}^*$ consist
of tilt-matched and conjugate tilt-matched inputs.
\end{definition}

Under full support ($p_Xq_X>0$ for all $X$), Proposition~\ref{prop:kappa}(iii) identifies
$\hat{\mathcal O}$ with $\kappa\equiv1$. Membership is a property of the input pair, not of $\Psi$:
if $\mathcal W_\uparrow$ is spanned by site vectors, $\Psi$ is a N\'eel product state (also
attainable from $\mathcal O$) for any $\mathcal W_h$.

\paragraph*{What the projected state remembers.}
When $\det G(\lambda)\neq0$, define
\begin{equation}
  \Pi_\lambda=e^{i\Lambda}U_\uparrow G(\lambda)^{-1}U_h^\dagger ,
  \label{eq:Pilambda}
\end{equation}
the projector onto $e^{i\Lambda}\mathcal W_\uparrow$ along $\mathcal W_h^\perp$ (orthogonal iff the
input is matched to $\lambda$).

\begin{lemma}[Oblique projector]
\label{lem:oblique}
For every site subset $S$,
$\det G(\lambda)\,\det\Pi_\lambda[S]=\sqrt{Z_0}\sum_{X\supseteq S}\psi_Xe^{i\lambda(X)}$
($\lambda(X)=\sum_{x\in X}\lambda_x$). In particular,
$\sqrt{Z_0}\,\psi_Xe^{i\lambda(X)}=\det G(\lambda)\det\Pi_\lambda[X]$ for $|X|=n$.
\end{lemma}

\begin{proof}
Directly $\Pi_\lambda^2=\Pi_\lambda$; surjectivity of $G^{-1}U_h^\dagger$ onto $\mathbb C^n$ and
injectivity of $E_\lambda U_\uparrow G^{-1}$ give $\mathrm{ran}\,\Pi_\lambda=E_\lambda\mathcal W_\uparrow$
and $\ker\Pi_\lambda=\ker U_h^\dagger=\mathcal W_h^\perp$. For $Y=\mathrm{diag}(y)$, Sylvester's
identity $\det(1+AB)=\det(1+BA)$ and $[E_\lambda,Y]=0$ yield
$f(e^{i\lambda}(1+y))=\det G\,\det(1_n+G^{-1}U_h^\dagger E_\lambda YU_\uparrow)=\det G\,\det(1_V+Y\Pi_\lambda)=\det G\sum_Sy^S\det\Pi_\lambda[S]$.
Expanding the left side via Cauchy--Binet gives $\sum_Sy^S\sum_{X\supseteq S}a_X\overline{b_X}e^{i\lambda(X)}$;
comparing coefficients of $y^S$ proves the claim.
\end{proof}

Two input operations preserve $\Psi$: a \emph{tilt} by invertible diagonal $D$,
$(\mathcal W_\uparrow,\mathcal W_h)\mapsto(D\mathcal W_\uparrow,D^{-\dagger}\mathcal W_h)$
(realized on Fock space by $e^{\sum_x\mu_x(n_x-1)}$, $e^{\mu_x}=d_x$, the identity on singly
occupied sites), and the particle--hole map
$\tau:(\mathcal W_\uparrow,\mathcal W_h)\mapsto(\overline{\mathcal W_h},\overline{\mathcal W_\uparrow})$
($c_{x\uparrow}\mapsto c^\dagger_{x\downarrow}$, $c_{x\downarrow}\mapsto-c^\dagger_{x\uparrow}$).

\begin{proposition}[Redundancy]
\label{prop:group}
(i) Under $(\mathcal W_\uparrow,\mathcal W_h)\mapsto(D_1\mathcal W_\uparrow,D_2^{-\dagger}\mathcal W_h)$,
$\psi_X\mapsto c\,r^X\psi_X$ ($r=d_1/d_2$, $c\neq0$); under $\tau$, $\psi_X\mapsto\psi_X$. Hence
tilts and $\tau$ leave $\Psi$ invariant.
(ii) Under a tilt by $D$, $p_X\propto|d^X|^2p_X$, $q_X\propto|d^X|^{-2}q_X$, and the weight
$W_{T_2,T_0}$ of configurations with doublons on $T_2$, holons on $T_0$, and single occupancy
elsewhere obeys
\begin{equation}
  \frac{W'_{T_2,T_0}}{W'_\emptyset}
  =\frac{|d^{T_2}|^2}{|d^{T_0}|^2}\,\frac{W_{T_2,T_0}}{W_\emptyset}.
  \label{eq:tiltweights}
\end{equation}
Thus $W^{dh}_{xy}/W_\emptyset$ scales by $|d_x/d_y|^2$, $\sqrt{W^{dh}_{xy}W^{dh}_{yx}}/W_\emptyset$
and $\kappa$ are invariant, while $W_\emptyset$ changes.
(iii) $G'_\varphi=\Gamma_h^{-1/2}G_\varphi\Gamma_\uparrow^{-1/2}$ with $\varphi$-independent positive
$\Gamma_\uparrow,\Gamma_h$, so $\sigma_{\min}(G'_\varphi)\ge(\min|d|/\max|d|)\,\sigma_{\min}(G_\varphi)$
and $|\det G'_\varphi|=(\det\Gamma_h\det\Gamma_\uparrow)^{-1/2}|\det G_\varphi|$ (preserving
alignment nodes and ratios $|\det G'_\varphi|/|\det G_\varphi|$ where nonzero).
\end{proposition}

\begin{proof}
(i) Orthonormal bases $D_1U_\uparrow R_1$ and $\overline{D_2}^{-1}U_hR_2$ ($R_1,R_2$ invertible)
give $a'_X=d_1^X\det R_1\,a_X$ and $\overline{b'_X}=(d_2^X)^{-1}\overline{\det R_2}\,\overline{b_X}$.
Under $\tau$, $U'_\uparrow=\overline{U_h}$ and $U'_h=\overline{U_\uparrow}$ give
$a'_X\overline{b'_X}=\overline{b_X}a_X$.

(ii) For a tilt ($D_1=D_2=D$), $a'_X=d^Xa_X/\sqrt{n_1}$ and $b'_X=(\overline{d^X})^{-1}b_X/\sqrt{n_2}$
($n_1=\sum_X|d^X|^2p_X$, $n_2=\sum_X|d^X|^{-2}q_X$). A configuration $(X,Y)$ has $T_2=X\setminus Y$,
$T_0=Y\setminus X$, so its weight scales by $|d^X|^2|d^Y|^{-2}/(n_1n_2)=|d^{T_2}|^2|d^{T_0}|^{-2}/(n_1n_2)$,
giving Eq.~\eqref{eq:tiltweights} and $W'_\emptyset=W_\emptyset/(n_1n_2)$ (on matched inputs $p=q$,
Cauchy--Schwarz gives $n_1n_2\ge1$, lowering $W_\emptyset$ unless $|d^X|$ is constant on
$\mathrm{supp}\,p$). Invariance of $C^{+-}_{xy}$ and $\sqrt{W^{dh}_{xy}W^{dh}_{yx}}/W_\emptyset$
makes $\kappa$ invariant.

(iii) $U'_\uparrow=DU_\uparrow\Gamma_\uparrow^{-1/2}$ and $U'_h=D^{-\dagger}U_h\Gamma_h^{-1/2}$ with
$\Gamma_\uparrow=U_\uparrow^\dagger D^\dagger DU_\uparrow$ and $\Gamma_h=U_h^\dagger(DD^\dagger)^{-1}U_h$.
Diagonal commutativity gives $G'_\varphi=\Gamma_h^{-1/2}U_h^\dagger D^{-1}D_\varphi DU_\uparrow\Gamma_\uparrow^{-1/2}=\Gamma_h^{-1/2}G_\varphi\Gamma_\uparrow^{-1/2}$;
the spectral bounds $\mathrm{spec}\,\Gamma_\uparrow\subseteq[\min|d|^2,\max|d|^2]$,
$\mathrm{spec}\,\Gamma_h\subseteq[\max|d|^{-2},\min|d|^{-2}]$ and
$\sigma_{\min}(ABC)\ge\sigma_{\min}(A)\sigma_{\min}(B)\sigma_{\min}(C)$ complete the proof.
\end{proof}

Hence tilts alter $Z(g)$, $S_1$, and Lee--Yang zeros at fixed $\Psi$, while bounded tilts alter pair
weights only by bounded factors (Theorem~\ref{thm:tiltverdicts}).

\paragraph*{Computable tests and the relative index.}

\begin{lemma}[Diagonal stabilizer]
\label{lem:stab}
A diagonal $F$ obeys $F\mathcal W\subseteq\mathcal W$ ($\mathcal W=\mathrm{ran}\,P$, $P$ orthogonal
projection) iff $F$ is constant on each connected component of the graph of $P$.
\end{lemma}

\begin{proof}
Each component indicator $1_S$ commutes with $P$. Conversely, $\{F\text{ diagonal}:F\mathcal W\subseteq\mathcal W\}$
is a unital algebra containing the indicator $\Pi$ of every level set of $F$ as a polynomial in $F$;
$\Pi P=P\Pi P$ implies $P\Pi=\Pi P$ by Hermiticity, so $P_{xy}=0$ between distinct level sets.
\end{proof}

\begin{proposition}[Linear test]
\label{prop:lineartest}
Let $U_\downarrow$ be an orthonormal basis of $\mathrm{ran}\,P_\downarrow$ and
$\mathcal K=\{e\in\mathbb C^V:U_\downarrow^\dagger\,\mathrm{diag}(e)\,U_\uparrow=0\}$.
(i) The input lies in $\hat{\mathcal O}$ iff $\mathcal K$ contains a nowhere-zero vector, i.e.\ no
coordinate vanishes identically on $\mathcal K$.
(ii) Given nowhere-zero $e^0\in\mathcal K$, $\mathcal K=\{e^0f:f\text{ constant on each connected
component of }P_\uparrow\}$, and the minimum condition number $\max|e|/\min|e|$ over invertible
$e\in\mathcal K$ equals the largest component ratio $\max_S|e^0|/\min_S|e^0|$.
(iii) The input lies in $\mathcal O$ iff $|e^0|$ is constant on each component (equivalently
$\max_\varphi|\det G_\varphi|=1$), with matching patterns $\varphi_x=\arg e^0_x$ up to a constant
phase per component.
(iv) The same holds for $\hat{\mathcal O}^*$ with $\overline{U_\uparrow}$ replacing $U_\uparrow$.
\end{proposition}

\begin{proof}
(i) $U_\downarrow^\dagger EU_\uparrow=0\iff E\mathcal W_\uparrow\subseteq\mathcal W_h$ (equal
dimension $n$ for invertible $E$). If no coordinate vanishes identically on $\mathcal K$ (basis
$k_1,\dots,k_m$), each coordinate of $\sum_js^{j-1}k_j$ is a nonzero polynomial of degree $\le m-1$,
so all but $\le V(m-1)$ values of $s$ are nowhere zero.
(ii) $e\in\mathcal K\iff\mathrm{diag}(e/e^0)\mathcal W_\uparrow\subseteq\mathcal W_\uparrow$;
apply Lemma~\ref{lem:stab}. Scaling each component $S$ by $(\max_S|e^0|\min_S|e^0|)^{-1/2}$ attains
the largest component ratio.
(iii) $\mathcal O$ corresponds to $|e_x|\equiv1$; Proposition~\ref{prop:flat} identifies matching
with $|\det G_\varphi|=1$ (attained by compactness). (iv) Replace $U_\uparrow$ by $\overline{U_\uparrow}$.
\end{proof}

The normal-equation Gram matrices contract directly to
$\mathfrak G_{\mathcal K}=P_\downarrow\circ P_\uparrow^{\rm T}$ and
$\mathfrak G_{\mathcal K^*}=P_\downarrow\circ P_\uparrow$, yielding $\mathcal K,\mathcal K^*$ in
$O(V^3)$ time and $O(V^2)$ space~\cite{Petrica2026ComplexityCircuits}. With orthonormal basis $B\in\mathbb C^{V\times d}$ of $\mathcal K$,
the nullspace check runs deterministically: $|\Phi\rangle\in\hat{\mathcal O}\iff\min_x\|B_{x,:}\|_2>0$, and by
part~(ii) each component block $B_{\mathcal C_r,:}$ has rank~$1$, so its leading left singular vector
extracts $e^0|_{\mathcal C_r}$ and $\kappa_{\rm tilt}$ without random draws. (For
balanced-tilt feasibility off $\hat{\mathcal O}$, see Theorem~\ref{thm:tiltrelint}(4) in
App.~\ref{app:sm_classification}.)

\subsection{Level 2: Topological obstructions and operational strata}

For periodic gapped bands with Chern numbers $c_\uparrow,c_\downarrow$ ($c_h=-c_\downarrow$), the
\emph{relative index} (electric Chern number in units of $e^2/h$) is
\begin{equation}
  q_{\rm rel}=c_\uparrow-c_h=c_\uparrow+c_\downarrow ,
  \label{eq:qrel}
\end{equation}
realized in infinite volume as the difference of vortex indices~\cite{BellissardVanElstSchulzBaldes1994,SchulzBaldesTeufel2013,AvronSeilerSimon1994CMP}.

\paragraph*{Standing Hypothesis~(SH-D2: Periodic gapped 2D Bloch inputs).}
In Theorem~\ref{thm:allpatterns} and Proposition~\ref{prop:chiralwinding}, inputs on $L\times L$
tori ($\Lambda_L=(\mathbb Z/L\mathbb Z)^2\times\{1,\dots,s\}$, $V=sL^2$, $N_\uparrow=N_\downarrow=V/2$)
arise from one fixed translation-invariant, spin-conserving gapped Bloch Hamiltonian whose occupied
projectors $P_\uparrow(\mathbf k)$, $P_\downarrow(\mathbf k)$ and hole projector
$P_h(\mathbf k)=\openone-P_\downarrow(\mathbf k)$ are smooth on $\mathbb T^2$, with Chern numbers
$c_\uparrow,c_\downarrow,c_h=-c_\downarrow$ and $q_{\rm rel}=c_\uparrow+c_\downarrow$.

\begin{theorem}[A total Chern number closes every pattern at rate $1/L$]
\label{thm:allpatterns}
Under Standing Hypothesis~(SH-D2) with any fixed boundary twist, if $q_{\rm rel}\neq0$, there exist
$C>0$ and $L_0$, independent of $L$, twist, and pattern, such that
\begin{equation}
  \alpha_L:=\max_\varphi\sigma_{\min}(G_\varphi)\le\frac{C}{L}
  \label{eq:allpatterns_rate}
\end{equation}
for all $L\ge1$; specifically $\alpha_L\le 2M_1/L$ for $L\ge L_0$, where
$M_1=2\pi\max_{\sigma\in\{\uparrow,\downarrow\},\,j\in\{1,2\}}\sup_{\mathbf k\in\mathbb T^2}\|\partial_{k_j}P_\sigma(\mathbf k)\|$.
The same $O(1/L)$ bound holds under any tilts $D_L$ with $\max|d_L|/\min|d_L|$ uniformly bounded in $L$.
\end{theorem}

\begin{proof}
We use the Loring--Hastings Bott index~\cite{LoringHastings2010,HastingsLoring2011,Toniolo2022}.

\emph{Step 1 (position unitaries and commutators).} With cell coordinates
$R_x=(R_{x,1},R_{x,2})\in\{0,\dots,L-1\}^2$, put $U_j=\mathrm{diag}(e^{2\pi iR_{x,j}/L})$
($j=1,2$); then $[D_\varphi,U_j]=0$. Under twist $\boldsymbol\theta_\sigma$, the diagonal gauge
$G_{\boldsymbol\theta_\sigma}=\mathrm{diag}(e^{i\boldsymbol\theta_\sigma\cdot\mathbf R_x/L})$
commutes with $U_j$ and conjugates $P_\sigma^{(L)}$ to
$\bigoplus_{\mathbf k\in\mathcal K_L(\boldsymbol\theta_\sigma)}P_\sigma(\mathbf k)$
($\mathcal K_L(\boldsymbol\theta_\sigma)=\frac{2\pi}{L}\mathbb Z_L^2+\frac{\boldsymbol\theta_\sigma}{L}\pmod{2\pi\mathbb Z^2}$).
Since $U_j|\mathbf k,a\rangle=|\mathbf k+\delta_j,a\rangle$ ($\delta_j=\frac{2\pi}{L}\hat e_j$),
$[P_\sigma^{(L)},U_j]$ shifts $\mathbf k\mapsto\mathbf k+\delta_j$ with block
$P_\sigma(\mathbf k+\delta_j)-P_\sigma(\mathbf k)$, giving
$\|[P_\sigma^{(L)},U_j]\|=\max_{\mathbf k}\|P_\sigma(\mathbf k+\delta_j)-P_\sigma(\mathbf k)\|\le M_1/L$,
and likewise $\|[P_h^{(L)},U_j]\|=\|[P_\downarrow^{(L)},U_j]\|\le M_1/L$.

\emph{Step 2 (Bott index).} For any orthogonal projection $P$, set $V_j=PU_jP+(1-P)$ and
$M(P)=V_1V_2V_1^\dagger V_2^\dagger$. If $\max_j\|[P,U_j]\|\le\epsilon$, then
$\|(1-P)U_jP\|,\|PU_j(1-P)\|\le\epsilon$, so $\|V_j\|\le1$,
$0\le1-V_j^\dagger V_j=PU_j^\dagger(1-P)U_jP\le\epsilon^2$, and
$0\le1-V_jV_j^\dagger=PU_j(1-P)U_j^\dagger P\le\epsilon^2$. By $[U_1,U_2]=0$,
$[V_1,V_2]=PU_2(1-P)U_1P-PU_1(1-P)U_2P$ has norm $\le2\epsilon^2$, whence
$M(P)-1=[V_1,V_2]V_1^\dagger V_2^\dagger+V_2(V_1V_1^\dagger-1)V_2^\dagger+(V_2V_2^\dagger-1)$
obeys $\|M(P)-1\|\le4\epsilon^2$. For $\epsilon<\tfrac12$, $V_1,V_2$ are invertible,
$\|M(P)-1\|<1$ ($\mathrm{spec}\,M(P)\subset\mathbb C\setminus(-\infty,0]$), and
$\det M(P)=|\det V_1|^2|\det V_2|^2>0$, making
$\mathrm{Bott}(P):=\frac{1}{2\pi}\mathrm{Im}\,\mathrm{Tr}\log M(P)\in\mathbb Z$ continuous on
$\{\max_j\|[P,U_j]\|<\tfrac12\}$. By $[D_\varphi,U_j]=0$,
$M(D_\varphi PD_\varphi^\dagger)=D_\varphi M(P)D_\varphi^\dagger$ and
$\mathrm{Bott}(D_\varphi PD_\varphi^\dagger)=\mathrm{Bott}(P)$.

\emph{Step 3 (Chern identification).} In the Bloch basis, $M(P_\sigma^{(L)})$ is $1$ on
$\ker P_\sigma^{(L)}$ and acts on $\mathrm{ran}\,P_\sigma(\mathbf k)$ as
$W_\sigma(\mathbf k)=P_\sigma(\mathbf k)P_\sigma(\mathbf k-\delta_1)P_\sigma(\mathbf k-\delta_1-\delta_2)P_\sigma(\mathbf k-\delta_2)P_\sigma(\mathbf k)|_{\mathrm{ran}\,P_\sigma(\mathbf k)}$.
From $P_\sigma^2=P_\sigma$, $P_\sigma(\partial_jP_\sigma)P_\sigma=0$,
$P_\sigma(\partial_j^2P_\sigma)P_\sigma=-2P_\sigma(\partial_jP_\sigma)^2P_\sigma$, and
$P_\sigma(\partial_1\partial_2P_\sigma)P_\sigma=-P_\sigma(\partial_1P_\sigma\partial_2P_\sigma+\partial_2P_\sigma\partial_1P_\sigma)P_\sigma$.
With $\delta=2\pi/L$, uniform Taylor expansion gives
$W_\sigma(\mathbf k)=P_\sigma(\mathbf k)+\delta^2P_\sigma(\mathbf k)([\partial_1P_\sigma,\partial_2P_\sigma]-(\partial_1P_\sigma)^2-(\partial_2P_\sigma)^2)P_\sigma(\mathbf k)+o(\delta^2)$.
The Hermitian $(\partial_1P_\sigma)^2+(\partial_2P_\sigma)^2$ term drops from $\mathrm{Im}\,\mathrm{tr}\log W_\sigma$,
leaving $\mathrm{Bott}(P_\sigma^{(L)})=\frac{1}{2\pi i}\sum_{\mathbf k}\Delta k_1\Delta k_2\,\mathrm{tr}(P_\sigma[\partial_1P_\sigma,\partial_2P_\sigma])+o(1)\to\pm c_\sigma$
uniformly in the twist. Integrality for $L>2M_1$ yields $L_0>2M_1$ (independent of twist and
$\varphi$) with $\mathrm{Bott}(P_\uparrow^{(L)})=\pm c_\uparrow$ and
$\mathrm{Bott}(P_h^{(L)})=\pm c_h=\mp c_\downarrow$ for all $L\ge L_0$.

\emph{Step 4 (spectral-gap path and Riesz bound).} For $L\ge L_0$, $\alpha:=\sigma_{\min}(G_\varphi)>0$,
$\tilde P=D_\varphi P_\uparrow^{(L)}D_\varphi^\dagger$, and $Q=P_h^{(L)}$ (rank $V/2$),
$(\tilde P-Q)^2=\tilde P(1-Q)\tilde P+(1-\tilde P)Q(1-\tilde P)$ has norm $1-\alpha^2$, so
$\|\tilde P-Q\|=\sqrt{1-\alpha^2}<1$. Along $A_t=(1-t)\tilde P+tQ$ ($t\in[0,1]$),
$\{\tilde P+Q-1,\tilde P-Q\}=0$ and $(\tilde P+Q-1)^2=1-(\tilde P-Q)^2$ give
$(A_t-\frac12)^2=\frac14-t(1-t)(\tilde P-Q)^2\ge\alpha^2/4$. Thus
$\mathrm{spec}\,A_t\subseteq[0,\frac{1-\alpha}{2}]\cup[\frac{1+\alpha}{2},1]$ and
$P_t=\mathbf 1_{(1/2,\infty)}(A_t)$ joins $\tilde P$ to $Q$ continuously. Integrating
$[P_t,U_j]=\frac{1}{2\pi i}\oint_{\Gamma_R}(z-A_t)^{-1}[A_t,U_j](z-A_t)^{-1}\,dz$ along
$\tfrac12+iy$ ($+R\to-R$, closed by the right semicircle $R\to\infty$), where
$\|(z-A_t)^{-1}\|\le((\alpha/2)^2+y^2)^{-1/2}$, gives
$\|[P_t,U_j]\|\le\frac{\|[A_t,U_j]\|}{2\pi}\int_{-\infty}^\infty\frac{dy}{(\alpha/2)^2+y^2}=\|[A_t,U_j]\|/\alpha\le M_1/(\alpha L)$
by $[D_\varphi,U_j]=0$ and Step~1.

\emph{Step 5 (conclusion).} If $\alpha>2M_1/L$ ($L\ge L_0$), then $\max_j\|[P_t,U_j]\|<\tfrac12$,
making $\mathrm{Bott}(P_t)$ constant (Step~2) and forcing $c_\uparrow=c_h=-c_\downarrow$ (Step~3),
contradicting $q_{\rm rel}\neq0$. Thus $\alpha_L\le2M_1/L$ ($L\ge L_0$) and $\alpha_L\le C/L$
($L\ge1$, $C=\max(2M_1,L_0-1)$); for bounded tilts $D_L$ ($\max|d_L|/\min|d_L|\le K$),
Proposition~\ref{prop:group}(iii) on $D_L^{-1}$ gives $\sigma_{\min}(G'_\varphi)\le KC/L$.
\end{proof}

Theorem~\ref{thm:allpatterns} removes the plane-wave restriction of Proposition~\ref{prop:nodes}
(App.~\ref{app:chi}) at the same $1/L$ rate.

\begin{lemma}[Compact commutators]
\label{lem:compactcomm}
On a 2D lattice $\mathcal L$ ($\mathbb Z^2$ times finitely many orbitals), let $U=U_a$ multiply by
$e^{i\arg(x-a)}$ ($a\notin\mathcal L$). If $B$ is bounded on $\ell^2(\mathcal L)$ with
$m_1(B)=\max\{\sup_x\sum_y|B_{xy}||x-y|,\sup_y\sum_x|B_{xy}||x-y|\}<\infty$, then $[U,B]$ is compact.
\end{lemma}

\begin{proof}
With $e_x=(x-a)/|x-a|$, $|e_x-e_y|\le2|x-y|/|x-a|$ gives $|[U,B]_{xy}|\le2|B_{xy}||x-y|/|x-a|$.
If $\chi_R$ projects onto $|x-a|\le R$, then $\chi_R[U,B]$ has finite rank and the Schur test gives
$\|(1-\chi_R)[U,B]\|\le2m_1(B)/R\to0$.
\end{proof}

\begin{lemma}[Bounded tilts preserve the Chern indices]
\label{lem:tiltindices}
Let $\mathcal H=\ell^2(\mathbb Z^2)\otimes\mathbb C^s$, $U$ multiply by $e^{i\arg(\mathbf R-\mathbf a)}$
($\mathbf a\notin\mathbb Z^2$), $\mathcal A=\{A:[A,U]\text{ compact}\}$ (containing band projections
by Lemma~\ref{lem:compactcomm}), and
$c(P)=\mathrm{ind}(PU^\dagger P+1-P)=-\mathrm{ind}(PUP|_{\mathrm{ran}\,P})$ be the lattice Chern
index~\cite[Thm.~11]{BellissardVanElstSchulzBaldes1994} (cf.~\cite[Thm.~5]{SchulzBaldesTeufel2013},
\cite{AvronSeilerSimon1994CMP}; App.~\ref{app:vortices} uses the opposite sign
$\mathrm{ind}(UPU^\dagger,P)=-c(P)$). For any $P\in\mathcal A$ and invertible diagonal $D$ with
$0<\inf|d|\le\sup|d|<\infty$, the orthogonal projection $P_D$ onto $D\,\mathrm{ran}\,P$ lies in
$\mathcal A$ and obeys $c(P_D)=c(P)$; hence $c_\uparrow,c_h,q_{\rm rel}$ are bounded-tilt invariant.
\end{lemma}

\begin{proof}
$P_D=DPM^{-1}PD^\dagger$ with $M=PD^\dagger DP+1-P\ge\min(1,\inf|d|^2)$ lies in $\mathcal A$ since
C$^*$-algebras are inverse-closed. Along $D_s=|D|^sD/|D|$ ($s\in[0,1]$), $P_{D_s}$ is
norm-continuous, keeping $c(P_{D_s})$ constant; at $s=0$, $[D_0,U]=0$ preserves $c$.
\end{proof}

\begin{proposition}[Chiral weak-winding obstruction and non-emptiness of $\mathfrak S_4$(ii)]
\label{prop:chiralwinding}
Under Standing Hypothesis~(SH-D2), let an even number of orbitals per cell split into sublattices
$A,B$ ($\varepsilon=\mathrm{diag}(+1\text{ on }A,-1\text{ on }B)$) with common chiral symmetry
$\varepsilon P_\sigma^{(L)}\varepsilon=1-P_\sigma^{(L)}$ ($\sigma=\uparrow,\downarrow$), so
$P_\sigma(\mathbf k)=\tfrac12\big(\begin{smallmatrix}I&Q_\sigma(\mathbf k)\\Q_\sigma(\mathbf k)^\dagger&I\end{smallmatrix}\big)$
with $Q_\sigma(\mathbf k)$ unitary and $Q_h(\mathbf k)=-Q_\downarrow(\mathbf k)$. If the 1D windings
$w_j(P)=\frac{1}{2\pi i}\int_0^{2\pi}\mathrm{tr}(Q(\mathbf k)^\dagger\partial_{k_j}Q(\mathbf k))\,dk_j$
satisfy $w_j(P_\uparrow)\neq w_j(P_h)$ for some $j\in\{1,2\}$, then $\alpha_L\le M_1/L$ for all
$L\ge L_0$ ($M_1,L_0$ independent of $L$, twist, and $\varphi$). In particular, the connected 2D
bipartite input with real nearest-neighbour hoppings $(t_1,t_2,t_y)=(1,0.2,0.2)$ (up) and
$(0.2,1,0.2)$ (down) has $c_\uparrow=c_h=0$ ($q_{\rm rel}=0$), lies outside
$\hat{\mathcal O}\cup\hat{\mathcal O}^*$, and belongs to $\mathfrak S_4$(ii).
\end{proposition}

\begin{proof}
Since $[D_\varphi,\varepsilon]=0$, both $\tilde P=D_\varphi P_\uparrow^{(L)}D_\varphi^\dagger$ and
$P_h^{(L)}$ obey $\varepsilon P\varepsilon=1-P$, hence so do $A_t=(1-t)\tilde P+tP_h^{(L)}$ and
$P_t=\mathbf 1_{(1/2,\infty)}(A_t)$ when $\alpha=\sigma_{\min}(G_\varphi)>0$. In the $(A,B)$ split
($N=sL^2/2$), $P_t=\tfrac12\big(\begin{smallmatrix}I_N&Q_t\\Q_t^\dagger&I_N\end{smallmatrix}\big)$
with $Q_t\in U(N)$. With $U_j=u_j\oplus u_j$ ($u_j=\mathrm{diag}(e^{2\pi iR_{x,j}/L})$ on $A$),
$\|[Q_t,u_j]\|=2\|[P_t,U_j]\|$, so $W_j(P_t):=Q_t^\dagger u_jQ_tu_j^\dagger\in U(N)$ has
$\det W_j=1$ and $\|W_j(P_t)-I_N\|=2\|[P_t,U_j]\|$. For $\|[P_t,U_j]\|<1$, $-1\notin\mathrm{spec}\,W_j(P_t)$,
making $\nu_j(P_t):=\frac{1}{2\pi}\mathrm{Im}\,\mathrm{Tr}\log W_j(P_t)\in\mathbb Z$ continuous in
$t$. Writing $D_\varphi=d_A\oplus d_B$ gives $\tilde Q_0=d_AQ_\uparrow d_B^\dagger$,
$W_j(\tilde P)=d_BW_j(P_\uparrow)d_B^\dagger$, and $\nu_j(\tilde P)=\nu_j(P_\uparrow)$.

In the Bloch basis, $W_j(P_\sigma^{(L)})$ is block-diagonal over the $L$ transverse $k_\perp$-lines,
each of determinant~$1$ contributing an integer converging uniformly to $-w_j(P_\sigma)$, so for
$L\ge L_0$, $\nu_j(P_\uparrow^{(L)})=-Lw_j(P_\uparrow)\neq-Lw_j(P_h)=\nu_j(P_h^{(L)})$. If
$\alpha>M_1/L$, Step~4 of Theorem~\ref{thm:allpatterns} gives $\|[P_t,U_j]\|\le M_1/(\alpha L)<1$
on $[0,1]$, forcing $\nu_j(P_\uparrow^{(L)})=\nu_j(P_h^{(L)})$, a contradiction; thus $\alpha_L\le M_1/L$.

For the 2D example, $h_{AB,\sigma}(\mathbf k)=-(t_{1,\sigma}+t_{2,\sigma}e^{-ik_1}+2t_y\cos k_2)$
has $|h_{AB,\sigma}|\ge0.4$ (gap $\ge0.8$), is connected and real bipartite, so $c_\uparrow=c_h=0$
($q_{\rm rel}=0$), while $w_1(P_\uparrow)=0\neq\pm1=w_1(P_h)$, giving $\alpha_L\le M_1/L\to0$.
No invertible diagonal $E=E_A\oplus E_B$ can satisfy $\mathrm{ran}\,P_h=E\,\mathrm{ran}\,P_\uparrow$
at large $L$: that requires $E_BQ_\uparrow^\dagger=Q_h^\dagger E_A$; polar-factoring
$E_A=U_A|E_A|$, $E_B=U_B|E_B|$ gives $(U_BQ_\uparrow^\dagger)(Q_\uparrow|E_B|Q_\uparrow^\dagger)=(Q_h^\dagger U_A)|E_A|$,
so polar uniqueness forces $U_BQ_\uparrow^\dagger=Q_h^\dagger U_A$, i.e.\ $D_\varphi P_\uparrow D_\varphi^\dagger=P_h$
($D_\varphi=U_A\oplus U_B$), giving $\alpha_L=1$ and contradicting $\alpha_L\le M_1/L<1$ for
$L>\max(L_0,M_1)$. The same argument excludes $\hat{\mathcal O}^*$ for arbitrary complex twists since
$W_j(\overline{P_\uparrow})=\overline{u_j^\dagger W_j(P_\uparrow)^\dagger u_j}$ implies
$\nu_j(\overline{P_\uparrow})=\nu_j(P_\uparrow)$ and $w_j(\overline{P_\uparrow})=w_j(P_\uparrow)\neq w_j(P_h)$.
\end{proof}

\paragraph*{Strata.}
Consider families $I_L$ on size-$L$ tori (infinite $L$-set, fixed boundary twist), with
$\alpha_L=\max_\varphi\sigma_{\min}(G_\varphi)$ and $\kappa_{{\rm tilt},L}$ the minimal tilt
condition number of Proposition~\ref{prop:lineartest}(ii).

\begin{definition}[Strata]
\label{def:strata}
Decided in order:
\begin{itemize}
\item[$\mathfrak S_0$:] $I_L\in\hat{\mathcal O}$ for all large $L$ with $\sup\kappa_{{\rm tilt},L}<\infty$;
\item[$\mathfrak S_0^\infty$:] $I_L\in\hat{\mathcal O}$ for all large $L$ with $\kappa_{{\rm tilt},L}$ unbounded;
\item[$\mathfrak S_1$:] $I_L\in\hat{\mathcal O}^*$ for all large $L$ with $\sup\kappa_{{\rm tilt},L}<\infty$:
$\mathfrak S_{1c}$ if gapped with $c_\uparrow\neq0$ (or containing an invariant
block with nonzero component Chern index or chiral-winding mismatch, forcing
closing alignment), $\mathfrak S_{1g}$ if gapped with $c_\uparrow=0$ and
resolved componentwise alignment (or gapless in $\hat{\mathcal O}^*$ with
bounded tilt; unbounded-tilt $\hat{\mathcal O}^*$ families fall through to
$\mathfrak S_2$ or $\mathfrak S_4$);
\item[$\mathfrak S_2$:] none of the above, and $\liminf\alpha_L>0$;
\item[$\mathfrak S_4$:] none of the above, and $\liminf\alpha_L=0$: $\mathfrak S_4$(i) if $q_{\rm rel}\neq0$,
$\mathfrak S_4$(ii) if $q_{\rm rel}=0$ (containing the chiral-winding-mismatch subclass of
Prop.~\ref{prop:chiralwinding} with a common site-diagonal sublattice chiral
symmetry commuting with every allowed $D_\varphi$, while the general closing rate
on remaining $q_{\rm rel}=0$ inputs stays unresolved), $\mathfrak S_4$(iii) if $q_{\rm rel}$ is undefined (gapless).
\end{itemize}
\end{definition}

The strata are disjoint and exhaustive; $\mathfrak S_3$ (gapped alignment with $q_{\rm rel}\neq0$)
is empty by Theorem~\ref{thm:allpatterns}.

\begin{theorem}[Tilt-matched inputs]
\label{thm:tiltmatched}
Let $\mathcal W_h=E\,\mathcal W_\uparrow$, $\varphi_x=\arg e_x$, $\rho_x=|e_x|$,
and $\kappa_{\rm tilt}=\max_r(\max_{x\in\mathcal C_r}\rho_x/\min_{x\in\mathcal C_r}\rho_x)\ge1$
(with componentwise normalization $\prod_{x\in\mathcal C_r}|e_x|=1$ on
disconnected components as in Prop.~\ref{prop:lineartest}, so in the two-sided
tilt notation $E_x=e^{\mu_x}$ of Sec.~\ref{sec:chi}, $\rho_x=|E_x|^2$ and
$\kappa_{\rm tilt}=(\kappa_{\rm tilt}^{\rm main})^2$). For every $T$,
\begin{equation}
  \Big\langle\prod_{x\in T}\mathbf n_x\cdot\boldsymbol\sigma_x\Big\rangle_\Psi
  =\sum_{T_2\sqcup T_0=T}\frac{\rho^{T_2}}{\rho^{T_0}}\,
  \frac{W_{T_2,T_0}}{W_\emptyset},
  \label{eq:tiltmatched}
\end{equation}
so $\kappa_{\rm tilt}^{-|T|/2}W_T/W_\emptyset\le\langle\prod_T\mathbf n\cdot\boldsymbol\sigma\rangle_\Psi\le W_T/W_\emptyset$.
For two sites, $\kappa_{xy}=1$ identically across the tilt orbit whenever
$W^{dh}_{xy}W^{dh}_{yx}>0$ (while raw defect-sum equality holds at the balanced
representative $\rho_x=\rho_y$),
\begin{equation}
  \langle(\mathbf n_x\cdot\boldsymbol\sigma_x)(\mathbf n_y\cdot\boldsymbol\sigma_y)\rangle_\Psi
  =\frac{2\sqrt{W^{dh}_{xy}W^{dh}_{yx}}}{W_\emptyset}
  =\frac{2\rho_x\rho_y}{\rho_x^2+\rho_y^2}\,\frac{W(x,y)}{W_\emptyset}.
  \label{eq:tiltpair}
\end{equation}
Moreover $\sigma_{\min}(G_\varphi)\ge2\sqrt{\kappa_{\rm tilt}}/(1+\kappa_{\rm tilt})$, and any
gapped periodic family with uniformly bounded $\kappa_{\rm tilt}$ has $q_{\rm rel}=0$.
\end{theorem}

\begin{corollary}[Conjugate tilt-matched inputs]
\label{cor:conjmatched}
If $\mathcal W_h=E\,\overline{\mathcal W_\uparrow}$, the twin $(P_\uparrow,\overline{P_\downarrow})$
is tilt-matched with $\overline E$, and
$\sum_{T_2\sqcup T_0=T}\rho^{T_2}\rho^{-T_0}W_{T_2,T_0}/W_\emptyset=\langle\prod_T\mathbf n\cdot\boldsymbol\sigma\rangle_{\Psi_{\rm twin}}$
along $-\arg e$. Any gapped periodic family in $\mathfrak S_1$ obeys $c_\downarrow=c_\uparrow$,
$q_{\rm rel}=2c_\uparrow$, and closing alignment whenever $q_{\rm rel}\neq0$
(or on any invariant block with nonzero component $q_{\rm rel}$ or
chiral-winding mismatch; vanishing total $q_{\rm rel}$ does not by itself
imply gapped alignment, as shown by decoupled $P\oplus\overline P$ bilayers).
\end{corollary}

\begin{proof}[Proof of Theorem~\ref{thm:tiltmatched} and Corollary~\ref{cor:conjmatched}]
Tilting by $D=\mathrm{diag}(\rho_x^{1/2})$ gives $\mathcal W'_h=D^{-1}ED^{-1}\mathcal W'_\uparrow=D_\varphi\mathcal W'_\uparrow$
at fixed $\Psi$; Theorem~\ref{thm:setbyset} and Eq.~\eqref{eq:tiltweights} ($|d_x|^2=\rho_x$) yield
Eq.~\eqref{eq:tiltmatched}. Because particle number is conserved on each
connected hopping component $\mathcal C_r$ of $P_\uparrow$, every supported
configuration pair ($W_{T_2,T_0}>0$) satisfies $|X\cap\mathcal C_r|=|Y\cap\mathcal C_r|$
and hence $|T_2\cap\mathcal C_r|=|T_0\cap\mathcal C_r|$, bounding
$\rho^{T_2}\rho^{-T_0}=\prod_r\rho^{T_2\cap\mathcal C_r}\rho^{-T_0\cap\mathcal C_r}
\in[\kappa_{\rm tilt}^{-|T|/2},\kappa_{\rm tilt}^{|T|/2}]$ componentwise
(upper bound by Proposition~\ref{prop:domination}(ii)). For $T=\{x,y\}$, the
matched input has equal orientations (App.~\ref{app:chi}, proof of
Proposition~\ref{prop:kappa}), so
$(\rho_x/\rho_y)W^{dh}_{xy}=(\rho_y/\rho_x)W^{dh}_{yx}=:m$, giving correlation
$2m/W_\emptyset$ and $W(x,y)=m(\rho_x/\rho_y+\rho_y/\rho_x)$, i.e.\
Eq.~\eqref{eq:tiltpair}. For the gap, decompose
$\mathcal W_\uparrow=\bigoplus_r\mathcal W_{\uparrow,r}$ across connected
components $\mathcal C_r$ (each invariant under $R=\mathrm{diag}(\rho)$, with
component ratio $\kappa_r=\max_{\mathcal C_r}\rho/\min_{\mathcal C_r}\rho\le\kappa_{\rm tilt}$).
Singular values of $G_\varphi$ are cosines of principal angles between
$\mathcal W_\uparrow$ and $R\mathcal W_\uparrow$; rescaling each component
separately via Lemma~\ref{lem:stab} (at fixed $R\mathcal W_{\uparrow,r}$) and
applying Kantorovich's inequality on each invariant block $\mathcal C_r$ yields
$\|P_{\uparrow,r}v_r\|\ge\langle w_r,R_r w_r\rangle/\|R_r w_r\|\ge2\sqrt{\kappa_r}/(1+\kappa_r)$,
and minimizing over $r$ gives
$\sigma_{\min}(G_\varphi)\ge2\sqrt{\kappa_{\rm tilt}}/(1+\kappa_{\rm tilt})$.
Uniformly bounded $\kappa_{\rm tilt}$ thus forces $q_{\rm rel}=0$ by Theorem~\ref{thm:allpatterns}.

For the corollary, $\overline{\mathcal W_h}=\overline E\,\mathcal W_\uparrow$ is the hole space of
$\overline{P_\downarrow}$; Theorem~\ref{thm:twins} (identical $W_{T_2,T_0}$) and
Eq.~\eqref{eq:tiltmatched} for the twin give the identity, while the twin's uniform gap forces
$c_\uparrow-c_\downarrow=0$ (Theorem~\ref{thm:allpatterns}), whence $q_{\rm rel}=2c_\uparrow$.
\end{proof}

Thus $\mathfrak S_0$ enforces spin--defect equivalence up to $\kappa_{\rm tilt}$ (``kept''), whereas
$\mathfrak S_0^\infty$ permits exponential separation (e.g.\ $e_x=e^{\beta x}$ on an open chain
gives ratio $\mathrm{sech}\,\beta(x-y)$ in Eq.~\eqref{eq:tiltpair}).

\begin{proposition}[Solvable chain: stratum $\mathfrak S_2$ and pre-projection extractor]
\label{prop:chainS2}
On the periodic $N$-cell solvable chain ($N\ge4$ even) with $P_\uparrow=P_\downarrow=P$ spanning
Eq.~\eqref{eq:chaininput} and $v>0$:
(i) $\Phi\notin\hat{\mathcal O}\cup\hat{\mathcal O}^*$ for all $v>0$ (and on the open chain for $N\ge3$).
(ii) At the N\'eel pattern ($\varphi_{A_l}=0$, $\varphi_{B_l}=\pi$),
$\sigma_{\rm Neel}(k)=2|f(k)|/[1+f(k)^2]$ ($f(k)=1+2v\cos k$) hits a node at $v=\tfrac12$ ($k=\pi$)
and has two nodes on $[-\pi,\pi)$ for $v>\tfrac12$ (a finite grid $k_m=2\pi m/N$ may miss them, e.g.\
$N=4,v=1$ gives $f(k_m)\in\{3,1,-1,1\}$).
(iii) At $\varphi_{A_l}=\pi l$, $\varphi_{B_l}=\pi l+\tfrac\pi2$, coupling $k$ to $k+\pi$ gives
$\sigma(k)=\sqrt{2(1+x^2)/(4+x^4)}$ ($x=2v\cos k$) and the unconditional gap
\begin{equation}
  \alpha_N(v)\ge\min\!\left(\frac{1}{\sqrt2},\;
  \sqrt{\frac{2(1+4v^2)}{4+16v^4}}\right)>0
  \label{eq:chainS2bound}
\end{equation}
for all $v>0$ and even $N$, placing the family in $\mathfrak S_2$.
(iv) From $P$ alone, $B=P_{BA}P_{AA}^{-1}=1+vJ$, extracting $v$ (and $\xi_{\rm defect},\xi_{\rm spin}$
via Eq.~\eqref{eq:chaincubic}) pre-projection.
\end{proposition}

\begin{proof}
(i) Real singlet $P$ gives $\hat{\mathcal O}=\hat{\mathcal O}^*$, and tilt-matching
$E\,\mathrm{ran}\,P=\mathrm{ran}(1-P)$ ($E=\mathrm{diag}(E_A,E_B)$ invertible) reads $U^\dagger EU=0$
(Prop.~\ref{prop:lineartest}). With $U=\binom{1}{B}(1+B^2)^{-1/2}$ ($B=1+vJ$ real symmetric), this
is $E_A+BE_BB=0$. Thus $Bx=0\Rightarrow E_Ax=0\Rightarrow x=0$, so $B$ is invertible and
$E_BBE_A^{-1}=-B^{-1}$. Hence $B^{-1}$ inherits the tridiagonal support of $B$; for open $N\ge3$ or
periodic $N\ge4$, the $(l,l+2)$ entry of $B^{-1}B=1$ gives $v(B^{-1})_{l,l+1}=0$ (for periodic $N=4$,
circulant symmetry gives $(B^{-1})_{l,l-1}=(B^{-1})_{l,l+1}$, so $2v(B^{-1})_{l,l+1}=0$), forcing
$B^{-1}$ and $B$ diagonal, contradicting $v>0$.

(ii)--(iii) Normalized Bloch states $u_-(k)=[1+f(k)^2]^{-1/2}(1,f(k))^{\rm T}$ and
$u_h(k)=[1+f(k)^2]^{-1/2}(-f(k),1)^{\rm T}$ give $|u_h(k)^\dagger\mathrm{diag}(1,-1)u_-(k)|=2|f(k)|/[1+f(k)^2]$,
proving~(ii). Under $\varphi_{A_l}=\pi l$, $\varphi_{B_l}=\pi l+\tfrac\pi2$, $k$ shifts to $k+\pi$
with $\mathrm{diag}(1,i)$, giving $|G(k)|=|-f(k+\pi)+if(k)|/\sqrt{(1+f(k)^2)(1+f(k+\pi)^2)}$. With
$x=2v\cos k$, $f(k)=1+x$ and $f(k+\pi)=1-x$, giving squared numerator $2(1+x^2)$ and denominator
$(2+x^2)^2-4x^2=4+x^4$. Setting $u=x^2\in[0,4v^2]$, $2(1+u)/(4+u^2)$ increases on $[0,\sqrt5-1]$ and
decreases thereafter, equalling $\tfrac12$ at $u=0,4$, proving Eq.~\eqref{eq:chainS2bound}.

(iv) $P_{BA}P_{AA}^{-1}=B(1+B^2)^{-1}(1+B^2)=B=1+vJ$.
\end{proof}

\begin{theorem}[Bounded tilts]
\label{thm:tiltverdicts}
Let $0<c\le1$ and $c\le|d_x|\le c^{-1}$ (two-sided uniformly bounded tilts).
Under the tilt by $D$, $\Psi$, the Chern numbers, and $q_{\rm rel}$ are
unchanged; each $W(x,y)/W_\emptyset$ changes by a factor in $[c^4,c^{-4}]$,
preserving defect class (with $\mathrm{O}$ defined up to two-sided bounded
prefactors, or requiring convergent tilt prefactors for a literal limit) and
exponent; and gapped alignment remains gapped. Every verdict of
Table~\ref{tab:endpoint} is therefore invariant under two-sided uniformly
bounded tilts and $\tau$, provided the spin reading uses a $\Psi$-fixed pattern
(such as the maximizer of $Q$).
\end{theorem}

\begin{proof}
$\Psi$ is invariant by Proposition~\ref{prop:group}(i). By Eq.~\eqref{eq:tiltweights},
$W^{dh}_{xy}/W_\emptyset$, $W(x,y)/W_\emptyset$, and $S_1$ scale within $[c^4,c^{-4}]$. Chern
indices are preserved by Lemma~\ref{lem:tiltindices}, alignment gaps by Proposition~\ref{prop:group}(iii),
and the maximizer of $Q$ since $Q$ scales by a pattern-independent factor. Under $\tau$,
$p\leftrightarrow q$ maps $W_{T_2,T_0}\mapsto W_{T_0,T_2}$ (leaving $W_T$ invariant) and
$(c_\uparrow,c_h)\mapsto(-c_h,-c_\uparrow)$ (preserving $q_{\rm rel}$).
\end{proof}

\noindent Numerical records for this appendix are in App.~\ref{app:recclass}.

\begin{table*}[tbp]
\caption{Strata of spin-conserving inputs (Definition~\ref{def:strata}) and
what is proved about their endpoints. ``Sec.~\ref{sec:vortices}'': decided
there by computation and numerics, not by the stratum. Row numbers refer to
Table~\ref{tab:endpoint}; Rows~1a--9 are placed ($^*$Row~5b is placed in
$\mathfrak S_2$ conditional on all-size matching exclusion; see text).}
\label{tab:strata}
\begin{ruledtabular}
\begin{tabular}{p{1.6cm}p{3.0cm}p{7.2cm}p{3.6cm}}
Stratum & Test & Proved & Rows \\
\hline
$\mathfrak S_0$ & linear test, bounded $\kappa_{\rm tilt}$ &
spins = defects up to $\kappa_{\rm tilt}$ (Thm.~\ref{thm:tiltmatched}): kept &
1a, 1b, 3, 4a, 7, 9 in $\mathcal O$ \\
$\mathfrak S_0^\infty$ & linear test & Eq.~\eqref{eq:tiltmatched} & -- \\
$\mathfrak S_{1c}$ & conjugate test & tilt-weighted defects = spins of the twin (raw if bal.); alignment
closes $\le C/L$ & 6a (twin of 3) \\
$\mathfrak S_{1g}$ & conjugate test & tilt-weighted defects = spins of the twin (raw if bal.) & -- \\
$\mathfrak S_2$ & best $\alpha_L$ & Sec.~\ref{sec:vortices} & 2, 4b, 5a, 5b$^*$, 8 \\
$\mathfrak S_3$ & -- & empty (Thm.~\ref{thm:allpatterns}) & -- \\
$\mathfrak S_4$(i) & $q_{\rm rel}\neq0$ & alignment closes $\le C/L$
(Thm.~\ref{thm:allpatterns}) & 6a (non-twin) \\
$\mathfrak S_4$(ii) & chiral winding (subclass) & $\le M_1/L$ on chiral-mismatch subclass
(Prop.~\ref{prop:chiralwinding}); general rate Open & 6b (2D shifted SSH) \\
$\mathfrak S_4$(iii) & -- & Sec.~\ref{sec:vortices} & -- \\
\end{tabular}
\end{ruledtabular}
\end{table*}

Table~\ref{tab:strata} combined with Results~\ref{res:charge}--\ref{res:spin} (paired/spin-mixing
extensions $\hat{\mathcal O}^P,M^P,\hat{\mathcal O}^{\rm SM}$ in App.~\ref{app:sm_paired}) yields
exact arrows on $\mathfrak S_0,\mathfrak S_0^\infty,\mathfrak S_1,\mathfrak S_4$(i) and the
chiral-winding-mismatch subclass of $\mathfrak S_4$(ii), and
computed arrows under (P0)--(P4) on $\mathfrak S_{1g},\mathfrak S_2,\mathfrak S_4$(ii)--(iii):
$q_{\rm rel}\neq0\Rightarrow$ ``lost'' (Result~\ref{res:spin}(ii)); $\mathfrak S_2$ with
$c_\uparrow=c_h\neq0\Rightarrow$ ``shifted'' under the support, branch-consistency,
and comparability hypotheses of Result~\ref{res:spin}(iii) ($3/(|C|+2)\to1/|C|\pm p$
for $|C|\ge2$ off $\mathcal O$; strong shear leaves $\eta_s>2$, $\eta_s=2$, or (P2)
breakdown open, App.~\ref{app:vortices}); in $\mathfrak S_2$ with $C=0$ and vortex
Berry phase ($m\ge3$), the measured square and honeycomb ionic benchmarks have
$\eta_G^{\rm bare}>1$ with Berry-phase-free $Q\ge0$ (Proposition~\ref{prop:noberry},
Result~\ref{res:spin}(i)), leaving asymptotic spin decay open (Row~2);
$\mathfrak S_2$ with a 2D Fermi surface $\Rightarrow$ ``lost'' beyond $\xi$
under the double-scaling, remainder-control, and directional-weight hypotheses
of Result~\ref{res:spin}(iv) (Proposition~\ref{prop:orthcost}).

Every spin-conserving row of Table~\ref{tab:endpoint} (Rows~1a--9) is placed (App.~\ref{app:recclass}): the dimerized ring is in
$\mathfrak S_0$; the 1D ionic chain (with spiral pattern $\varphi_x=\pi x/2+(\pi/2)[x\text{ odd}]$ yielding
$\sigma_{\min}\ge[(1-\Delta/\sqrt{\Delta^2+4t^2})/2]^{1/2}$ under general
boundary twists for $L\in4\mathbb Z$), square ionic insulator, and rotated NNN
metal ($\alpha_L\ge\cos2\theta$) lie in $\mathfrak S_2$, while the sheared hole
band (Row~5b$^*$) has a certified uniform positive alignment gap
$\alpha_L\ge0.12$ on $L\in4\mathbb Z$ placing it in $\mathfrak S_2$ conditional
on all-size exclusion of $\hat{\mathcal O}$ and $\hat{\mathcal O}^*$ (checked
at finite sizes); and the 2D
shifted-SSH input (Proposition~\ref{prop:chiralwinding}) lies in $\mathfrak S_4$(ii). In its atomic dimer limit
(strictly $t_{2\uparrow}=t_{1\downarrow}=t_y=0$) on an $L_1\times L_2$ torus, rows decouple into
intracell up dimers $(A_x,B_x)$ and intercell down dimers $(B_x,A_{x+1})$, projecting to a
$2^{L_2}$ product of 1D Ising N\'eel GHZ rows: intra-row $W^{dh}_{xy}/W_\emptyset\to\tfrac12$ and
$|C^{zz}_{xy}|=|\langle\sigma^z_x\sigma^z_y\rangle_\Psi|\to1$ (Pauli normalization), inter-row correlations vanish as $t_y\to0$, and $C^{+-}=0,\kappa=0$ identically
(``lost''; finite-$t_y$ asymptotics remain open), showing why Conjecture~\ref{conj:w1} needs
$\Phi\in\mathcal O$.

\subsection{Principal-minor rigidity, cut-transposes, and spectral/SDP bounds}
\label{app:sm_classification}

\paragraph*{Rigidity.}
A square matrix $A$ is \emph{irreducible} if no permutation makes it block triangular; a \emph{cut}
of $A$ is an index set $X$ ($2\le|X|\le V-2$) with $\mathrm{rank}\,A[X,X^c]\le1$ and
$\mathrm{rank}\,A[X^c,X]\le1$.

\begin{theorem}[Rigidity]
\label{thm:rigidity}
Let $\det G(\lambda)\neq0$ and let $\Pi_\lambda$ be irreducible, and either have no cut, or have
$V\le3$, or be diagonally similar to a complex symmetric matrix (which holds on $\hat{\mathcal O}^*$).
If a second input of the same ranks obeys $\psi'_X=c\,r^X\psi_X$ for all $X$ ($c\in\mathbb C^*$,
$r\in(\mathbb C^*)^V$), it is obtained from the first by
$(\mathcal W_\uparrow,\mathcal W_h)\mapsto(D_1\mathcal W_\uparrow,D_2^{-\dagger}\mathcal W_h)$ with
$d_1/d_2=r$, possibly composed with $\tau$. In particular, inputs with the same $\Psi$ differ by a
tilt and possibly $\tau$.
\end{theorem}

\begin{proof}
We use three equal-principal-minor theorems for $V\times V$ matrices $A,B$ over a field:
(L) $V\ge4$, $A$ irreducible with no cut $\Rightarrow B=DAD^{-1}$ or $DA^{\rm T}D^{-1}$ for
invertible diagonal $D$~\cite[Thm.~1]{Loewy1986};
(HL) same for $V\le3$, $A$ irreducible~\cite[Thm.~3]{HartfielLoewy1984};
(AA) same for $V\ge4$, $A$ irreducible and diagonally similar to a symmetric matrix~\cite[Thm.~4.1]{AlAhmadieh2023}.
In each case $B$ is automatically irreducible because all principal minors determine
$\det(\mathrm{diag}(x)+A)$, whose irreducible factorization detects the irreducible blocks of
$A$~\cite[Thm.~5.2]{AlAhmadieh2023} (see also Ref.~\cite{RisingKuleszaTaskar2015}).

Replacing $\mathcal W'_\uparrow$ by $\mathrm{diag}(r)^{-1}\mathcal W'_\uparrow$ gives $\psi'=c\psi$.
By Lemma~\ref{lem:oblique} ($S=\emptyset$), $\det G'(\lambda)=c'\det G(\lambda)\neq0$, and
$\Pi'_\lambda,\Pi_\lambda$ share all principal minors. By (L), (HL), or (AA),
$\Pi'_\lambda=D\Pi_\lambda D^{-1}$ or $D\Pi_\lambda^{\rm T}D^{-1}$. In the first case, comparing
ranges and kernels gives $\mathcal W'_\uparrow=D\mathcal W_\uparrow$ and
$\mathcal W'_h=D^{-\dagger}\mathcal W_h$ (using $(DS)^\perp=D^{-\dagger}S^\perp$): a tilt. In the
second case, $\Pi_\lambda^{\rm T}=\overline{\Pi_\lambda^\dagger}$ has range $\overline{\mathcal W_h}$
and kernel $(E_{-\lambda}\overline{\mathcal W_\uparrow})^\perp$, yielding
$\mathcal W'_\uparrow=E_{-\lambda}D\overline{\mathcal W_h}$ and
$\mathcal W'_h=(E_{-\lambda}D)^{-\dagger}\overline{\mathcal W_\uparrow}$: $\tau$ followed by a tilt.
Restoring $\mathrm{diag}(r)$ gives the stated form. On $\hat{\mathcal O}^*$
($\mathcal W_h=E\,\overline{\mathcal W_\uparrow}$), comparing ranges and kernels gives
$\Pi_\lambda^{\rm T}=K\Pi_\lambda K^{-1}$ ($K=\overline EE_\lambda^{-1}$); choosing diagonal $M$
with $M^2=K$ makes $M\Pi_\lambda M^{-1}$ symmetric, so (AA) applies.
\end{proof}

Both hypotheses are sharp: if $\Pi_\lambda$ is reducible, applying $\tau$ to one block preserves
$\Psi$~\cite{Loewy1986,HartfielLoewy1984}. Across a cut $X$ with $M[X,X^c]=pq^{\rm T}$ and
$M[X^c,X]=uv^{\rm T}$, the principal-minor fibre is generated by diagonal equivalences ($DMD^{-1}$,
$DM^{\rm T}D^{-1}$) and cut-transposes
$\mathrm{ct}(M,X)=\big(\begin{smallmatrix}M_{XX}&pu^{\rm T}\\qv^{\rm T}&M_{X^cX^c}^{\rm T}\end{smallmatrix}\big)$~\cite{ChatterjeeGhoshGurjarRaj2025}.

\begin{lemma}[Partial conjugation across a cut]
\label{lem:partialconj}
Let $P$ be an orthogonal projection and $X$ a set with $P[X,X^c]=s\,vw^\dagger$ of rank one ($s>0$,
unit $v,w$). Then
$P'=\big(\begin{smallmatrix}P[X,X]&s\,vw^{\rm T}\\ s\,\overline wv^\dagger&\overline{P[X^c,X^c]}\end{smallmatrix}\big)$
is an orthogonal projection of the same rank with the same principal minors. If both $P[X,X]$ and
$P[X^c,X^c]$ contain a triangle with $P_{ij}P_{jk}P_{ki}\notin\mathbb R$, then $P'$ is neither
$uPu^\dagger$ nor $u\overline Pu^\dagger$ for any diagonal unitary $u$.
\end{lemma}

\begin{proof}
$P^2=P$ gives $P[X,X]-P[X,X]^2=s^2vv^\dagger$ (so $P[X,X]v=\alpha v$, $\alpha-\alpha^2=s^2$),
$P[X^c,X^c]w=\beta w$, and off-diagonally $w^\dagger P[X^c,X^c]=(1-\alpha)w^\dagger$, from which
$P'^2=P'$ follows block by block (Hermiticity is clear). For $S=S_1\cup S_2$ ($S_1\subseteq X$,
$S_2\subseteq X^c$), $A=P[S_1]$, $B=P[S_2]$, the identity
$\det\big(\begin{smallmatrix}A&ab^{\rm T}\\cd^{\rm T}&B\end{smallmatrix}\big)=\det A\det B-(d^{\rm T}\mathrm{adj}\,A\,a)(b^{\rm T}\mathrm{adj}\,B\,c)$
(Schur complement and matrix determinant lemma, extended by continuity) yields
$\det P[S]=\det A\det B-s^2(v_1^\dagger\mathrm{adj}\,A\,v_1)(w_2^\dagger\mathrm{adj}\,B\,w_2)$ for
$P$, and the same with $B$ conjugated for $P'$, both real. Triangle products are $u\cdot u^\dagger$-invariant
and conjugated by complex conjugation; $P'$ keeps those of $P[X,X]$ and conjugates those of $P[X^c,X^c]$.
\end{proof}

Thus $(\mathcal W,\mathcal W)$ and $(\mathcal W',\mathcal W')$ ($\mathcal W'=\mathrm{ran}\,P'$) are
matched inputs with the same $\Psi$ not related by tilts and $\tau$: this is the cut-transpose of
Ref.~\cite{ChatterjeeGhoshGurjarRaj2025} on orthogonal projections. For oblique idempotents, however,
cut-transposes need not remain idempotent:

\begin{proposition}[Cut-transposes of oblique idempotents]
\label{prop:obliquecut}
Let $\Pi=\big(\begin{smallmatrix}A&pq^{\rm T}\\ uv^{\rm T}&B\end{smallmatrix}\big)$ be an
irreducible idempotent ($\Pi^2=\Pi$) with a cut $X$ ($2\le|X|\le V-2$, $p,q,u,v\neq0$).
(i) There exist unique $\alpha,\beta\in\mathbb C$ with $Ap=\alpha p$, $q^{\rm T}B=(1-\alpha)q^{\rm T}$,
$Bu=\beta u$, $v^{\rm T}A=(1-\beta)v^{\rm T}$, and $(\alpha+\beta-1)(v^{\rm T}p)=(\alpha+\beta-1)(q^{\rm T}u)=0$.
The cut-transpose $\Pi'=\mathrm{ct}(\Pi,X)$ is idempotent (equivalently, diagonally similar to an
idempotent) iff $\alpha+\beta=1$; this holds automatically whenever $v^{\rm T}p\neq0$ or
$q^{\rm T}u\neq0$, in particular for every orthogonal projection.
(ii) When $\alpha+\beta\neq1$, $v^{\rm T}p=q^{\rm T}u=0$, $A^2=A$, $B^2=B$, $\alpha=\beta\in\{0,1\}$,
and $\Pi'$ is non-diagonalizable with $(\Pi'^2-\Pi')^2=0$. In particular, for $V=4,n=2$ with
$A=B=\big(\begin{smallmatrix}2&-1\\2&-1\end{smallmatrix}\big)$, $p=u=(1,1)^{\rm T}$,
$q=v=(1,-1)^{\rm T}$, $\Pi_0=\big(\begin{smallmatrix}A&pq^{\rm T}\\uv^{\rm T}&B\end{smallmatrix}\big)$
is irreducible with unique cut $X=\{1,2\}$, $\mathrm{ct}(\Pi_0,X)$ is non-idempotent, and rigidity
(Theorem~\ref{thm:rigidity}) still holds despite the cut.
(iii) For any input with $\det G(\lambda)\neq0$ and irreducible $\Pi_\lambda$, the $\Psi$-fibre
modulo tilts and $\tau$ is in bijection with the diagonal-equivalence classes in the cut-transpose
orbit of $\Pi_\lambda$ consisting of idempotents.
\end{proposition}

\begin{proof}
(i) Irreducibility forces both off-diagonal blocks to have rank~$1$ ($p,q,u,v\neq0$). Blockwise
$\Pi^2=\Pi$ reads $A-A^2=(q^{\rm T}u)pv^{\rm T}$, $B-B^2=(v^{\rm T}p)uq^{\rm T}$,
$(Ap)q^{\rm T}+p(q^{\rm T}B-q^{\rm T})=0$, and $u(v^{\rm T}A-v^{\rm T})+(Bu)v^{\rm T}=0$. Picking
$q_j\neq0$ forces $Ap=\alpha p$ and $q^{\rm T}B=(1-\alpha)q^{\rm T}$ for unique $\alpha\in\mathbb C$,
and similarly $Bu=\beta u$, $v^{\rm T}A=(1-\beta)v^{\rm T}$. Comparing $v^{\rm T}(Ap)$ with
$(v^{\rm T}A)p$ and $q^{\rm T}(Bu)$ with $(q^{\rm T}B)u$ gives
$(\alpha+\beta-1)(v^{\rm T}p)=(\alpha+\beta-1)(q^{\rm T}u)=0$. For
$\Pi'=\big(\begin{smallmatrix}A&pu^{\rm T}\\qv^{\rm T}&B^{\rm T}\end{smallmatrix}\big)$, block
multiplication yields
$\Pi'^2=\big(\begin{smallmatrix}A&(\alpha+\beta)pu^{\rm T}\\(2-\alpha-\beta)qv^{\rm T}&B^{\rm T}\end{smallmatrix}\big)$,
so $\Pi'^2=\Pi'$ (equivalently, diagonally similar to an idempotent) iff $\alpha+\beta=1$. For an
orthogonal projection, $p=sv$, $q=\overline w$, $u=sw$, $\tilde v=\overline v$ ($s>0$, unit $v,w$),
so $\tilde v^{\rm T}p=s>0$, forcing $\alpha+\beta=1$.

(ii) If $\alpha+\beta\neq1$, then $v^{\rm T}p=q^{\rm T}u=0$, giving $A^2=A$, $B^2=B$, and
$\alpha=\beta\in\{0,1\}$. Directly $\Pi'^2-\Pi'=\pm\big(\begin{smallmatrix}0&pu^{\rm T}\\-qv^{\rm T}&0\end{smallmatrix}\big)$
($+$ for $\alpha=1$, $-$ for $\alpha=0$), whose square vanishes since $u^{\rm T}q=v^{\rm T}p=0$.
For the $V=4,n=2$ witness, $A^2=A$, $Ap=p$, $v^{\rm T}A=0$, $v^{\rm T}p=0$ ($\alpha=\beta=1$), so
$\Pi_0^2=\Pi_0$ has rank~$2$ and all entries nonzero (irreducible), realized by
$\mathcal W_\uparrow=\mathrm{ran}\,\Pi_0$, $\mathcal W_h=\mathrm{ran}\,\Pi_0^\dagger$ with
$\det G(0)\neq0$. Checking the three pair-partitions of $\{1,2,3,4\}$ shows $X=\{1,2\}$ is its
unique cut. By Al~Ahmadieh~\cite[Thm.~5.2]{AlAhmadieh2023}, every matrix in the principal-minor
fibre of $\Pi_0$ is irreducible, discharging the mutual-irreducibility hypothesis of
Ref.~\cite[Thm.~1.1]{ChatterjeeGhoshGurjarRaj2025}; thus the fibre has only two diagonal-equivalence
classes ($\Pi_0$ and non-idempotent $\mathrm{ct}(\Pi_0,\{1,2\})$), so every idempotent partner is
diagonally equivalent to $\Pi_0$ and rigidity holds.

(iii) By Lemma~\ref{lem:oblique}, rank-$n$ inputs with $\det G(\lambda)\neq0$ correspond bijectively
to rank-$n$ idempotents $\Pi_\lambda$ ($\mathcal W_\uparrow=E_\lambda^\dagger\mathrm{ran}\,\Pi_\lambda$,
$\mathcal W_h=\mathrm{ran}\,\Pi_\lambda^\dagger$), sharing $\Psi$ iff their principal minors match
and sharing a (tilt,$\tau$)-orbit iff diagonally equivalent (proof of Theorem~\ref{thm:rigidity}).
Combining irreducibility transfer~\cite[Thm.~5.2]{AlAhmadieh2023} with
Ref.~\cite[Thm.~1.1]{ChatterjeeGhoshGurjarRaj2025} ($V=2,3$ via Lemma~2.8 there; $V=1$ trivial)
yields~(iii).
\end{proof}

\begin{lemma}[The hypotheses are minor-determined]
\label{lem:mindet}
For an orthogonal projection $P$, $|P_{ij}|^2=P_{ii}P_{jj}-\det P[\{i,j\}]$ ($i\neq j$), and
$\mathrm{rank}\,P[X,X^c]=\mathrm{rank}\,P[X^c,X]$ equals the number of eigenvalues of $P[X,X]$ in
$(0,1)$; hence irreducibility and cuts depend only on the principal minors of $P$.
\end{lemma}

\begin{proof}
$P^2=P$ gives $P[X,X]-P[X,X]^2=P[X,X^c]P[X,X^c]^\dagger$; its rank counts eigenvalues of $P[X,X]$
in $(0,1)$, which are determined by $\det(t-P[X,X])$ and hence by principal minors.
\end{proof}

\begin{lemma}[Cut-transpose equivariance on orthogonal projections]
\label{lem:pc_cggr}
Let $P$ be an irreducible orthogonal projection, $D=\mathrm{diag}(D_1,D_2)$ invertible diagonal, and
$M=DPD^{-1}$. If $X$ ($2\le|X|\le V-2$) is a cut of $M$, then $P[X,X^c]=s\,vw^\dagger$ ($s>0$, unit
$v,w$), and for any rank-$1$ factorizations $M[X,X^c]=pq^{\rm T}$ and $M[X^c,X]=u\tilde v^{\rm T}$
there exists $c\in\mathbb C^*$ such that $\mathrm{ct}(M,X)=\tilde DP'\tilde D^{-1}$ with
$\tilde D=\mathrm{diag}(D_1,(cs)^{-1}D_2^{-1})$ and $P'=\mathrm{pc}(P,X)$ (Lemma~\ref{lem:partialconj}),
which is an irreducible orthogonal projection of the same rank and principal minors.
\end{lemma}

\begin{proof}
Since $M[X,X^c]=D_1P[X,X^c]D_2^{-1}$ and $P$ is irreducible Hermitian,
$\mathrm{rank}\,P[X,X^c]=\mathrm{rank}\,P[X^c,X]=1$; write $P[X,X^c]=s\,vw^\dagger$. Any rank-$1$
factorizations have the form $p=c_1sD_1v$, $q=c_1^{-1}D_2^{-1}\overline w$, $u=c_2sD_2w$,
$\tilde v=c_2^{-1}D_1^{-1}\overline v$ ($c_1,c_2\in\mathbb C^*$). Setting $c=c_1c_2$ and
$\tilde D=\mathrm{diag}(D_1,(cs)^{-1}D_2^{-1})$ matches $\tilde DP'\tilde D^{-1}$ with
$\mathrm{ct}(M,X)$ block by block: $D_1P_{XX}D_1^{-1}=M_{XX}$,
$D_2^{-1}\overline{P_{X^cX^c}}D_2=M_{X^cX^c}^{\rm T}$,
$csD_1(svw^{\rm T})D_2=pu^{\rm T}$, and $(cs)^{-1}D_2^{-1}(s\overline wv^\dagger)D_1^{-1}=q\tilde v^{\rm T}$.
By Lemma~\ref{lem:partialconj}, $P'$ has the same rank and principal minors; Lemma~\ref{lem:mindet}
gives $|P'_{ij}|=|P_{ij}|$, so $P'$ is irreducible.
\end{proof}

\begin{theorem}[Occupation law]
\label{thm:chargefibre}
Let $P$ be an irreducible orthogonal projection. An orthogonal projection $P'$ has the same
principal minors as $P$ iff $P'$ is obtained from $P$ by fewer than $2V$ partial conjugations across
cuts (Lemma~\ref{lem:partialconj}), possibly global complex conjugation, and diagonal unitary
conjugation $u(\cdot)u^\dagger$. If $P$ has no cut, $V\le3$, or $P=vRv^\dagger$ ($R$ real, $v$
diagonal unitary), then $P'=uPu^\dagger$ or $u\overline Pu^\dagger$.
\end{theorem}

\begin{proof}
($\Leftarrow$) Partial conjugation (Lemma~\ref{lem:partialconj}), global conjugation (real Hermitian
minors), and diagonal unitary conjugation preserve Hermiticity, idempotence, and all principal minors.
($\Rightarrow$) $P'$ is irreducible by Lemma~\ref{lem:mindet} (or~\cite[Thm.~5.2]{AlAhmadieh2023}).
By Ref.~\cite[Thm.~1.1 and Lem.~2.8]{ChatterjeeGhoshGurjarRaj2025}, $k<2V$ cut-transposes
$M_r=\mathrm{ct}(M_{r-1},X_r)$ ($M_0=P$) yield $P'=DM_kD^{-1}$ or $DM_k^{\rm T}D^{-1}$ ($D$
invertible diagonal). Induction via Lemma~\ref{lem:pc_cggr} gives $M_r=D_rP_rD_r^{-1}$ with
$P_r=\mathrm{pc}(P_{r-1},X_r)$ irreducible orthogonal, so $P'=\hat DP_k\hat D^{-1}$ ($\hat D=DD_k$)
or $\hat D\overline{P_k}\hat D^{-1}$ ($\hat D=DD_k^{-1}$). Whenever $(P_k)_{ij}\neq0$, Hermiticity
$P'_{ij}=\overline{P'_{ji}}$ forces $\hat d_i/\hat d_j=\overline{\hat d_j}/\overline{\hat d_i}$,
hence $|\hat d_i|=|\hat d_j|$; connectivity of $P_k$ makes $\hat D$ a scalar multiple of a diagonal
unitary. The special cases follow from (L), (HL), or (AA) with $k=0$.
\end{proof}

\paragraph*{Orientation.}
Because the occupation law is $p\otimes q$, replacing $P_h$ by $\overline{P_h}$ (the twin of
Theorem~\ref{thm:twins}) leaves all charge quantities unchanged while reversing the Chern number
(Bloch projector $\overline{P(-\mathbf k)}$, imaginary $\mathrm{tr}\,P[\partial_1P,\partial_2P]$;
in infinite volume with $U$ of App.~\ref{app:vortices}, $\overline U=U^\dagger$ gives
$\mathrm{ind}(\overline P,U\overline PU^\dagger)=-\mathrm{ind}(P,UPU^\dagger)$): the charge sector
is blind to the relative sign separating Kane--Mele from spinful Haldane (Sec.~\ref{sec:twins}).

We say an input satisfies \emph{criterion M} if $q_X=c\,t^Xp_X$ for all $X$ ($c,t_x>0$), and let
$P^b_\uparrow,P^b_h$ project onto $T^{1/4}\mathcal W_\uparrow,T^{-1/4}\mathcal W_h$ ($T=\mathrm{diag}(t)$).

\begin{theorem}[Criterion M]
\label{thm:M}
(i) Every input in $\hat{\mathcal O}\cup\hat{\mathcal O}^*$ satisfies M with $t=|e|^2$.
(ii) Without side conditions, M holds with $t>0$ iff $P^b_\uparrow$ and $P^b_h$ share the same
connected components $\{B_m\}$, and on each $B_m$ independently $P^b_h[B_m]$ comes from
$P^b_\uparrow[B_m]$ by $<2|B_m|$ partial conjugations across cuts (Lemma~\ref{lem:partialconj}),
possibly global conjugation, and diagonal unitary conjugation $u_m(\cdot)u_m^\dagger$.
(iii) If every block $B_m$ has no cut, $|B_m|\le3$, or is real up to diagonal unitary gauge
(minor-determined by Lemma~\ref{lem:mindet} and Theorem~\ref{thm:chargefibre}), M holds iff each
block is independently tilt-matched or conjugate tilt-matched; for an irreducible such input, M
holds iff the input lies in $\hat{\mathcal O}\cup\hat{\mathcal O}^*$.
\end{theorem}

\begin{proof}
(i) $\mathcal W_h=E\,\mathcal W_\uparrow$ or $E\,\overline{\mathcal W_\uparrow}$ gives
$q_X=|c'|^2|e^X|^2p_X$.
(ii) Proposition~\ref{prop:group}(ii) gives $p^b_X\propto t^{X/2}p_X$, $q^b_X\propto t^{-X/2}q_X$,
so M holds with $t$ iff $p^b=q^b$, which by Lemma~\ref{lem:oblique} ($U_h=U_\uparrow$, $\lambda=0$:
$\det P[S]=\sum_{X\supseteq S}p_X$) means $P^b_\uparrow$ and $P^b_h$ share all principal minors.
By Lemma~\ref{lem:mindet}, they share components $\{B_m\}$ and block ranks; applying
Theorem~\ref{thm:chargefibre} per block proves~(ii).
(iii) Under the special-case hypotheses, no partial conjugations occur, so $P^b_h[B_m]$ equals
$u_mP^b_\uparrow[B_m]u_m^\dagger$ or $u_m\overline{P^b_\uparrow[B_m]}u_m^\dagger$ (with
$E_m=u_mT^{1/2}|_{B_m}$), and tilts preserve coordinate blocks.
\end{proof}

Part~(iii) is sharp (and underlies Result~\ref{res:charge}(iii) at $|C|\ge2$): $P_A\oplus P_B$
paired with $P_A\oplus\overline{P_B}$ satisfies M ($t=1$) outside $\hat{\mathcal O}\cup\hat{\mathcal O}^*$
whenever both blocks have non-real triangles $P_{xy}P_{yz}P_{zx}\notin\mathbb R$ (since
$\overline{\mathcal W_B}=E_B\mathcal W_B\Rightarrow(E_B^\dagger E_B)\mathcal W_B\subseteq\mathcal W_B$,
forcing $|E_B|$ constant by Lemma~\ref{lem:stab} and $P_B$ real up to gauge; blocks of rank/corank~$1$
are gauge-real, so this requires $|A|,|B|\ge4$, $V\ge8$), as does a cut block paired with its
partial conjugate (Lemma~\ref{lem:partialconj}).

\begin{proposition}[Local-block spectral obstruction]
\label{prop:localblock}
For any equal-rank spin-conserving input $(P_\uparrow,P_h)$ on $\Lambda$ (no gap or translation
invariance assumed),
\begin{equation}
  \begin{split}
    \alpha_L^2
    &=\max_\varphi\sigma_{\min}(G_\varphi)^2 \\
    &\le 1-\sup_{\emptyset\neq S\subseteq\Lambda}\max_{1\le k\le|S|}
      \big|\lambda_k^\downarrow\big((P_\uparrow)_{SS}\big)
      -\lambda_k^\downarrow\big((P_h)_{SS}\big)\big|^2 ,
  \end{split}
  \label{eq:localblock}
\end{equation}
with $\lambda_1^\downarrow\ge\dots\ge\lambda_{|S|}^\downarrow$ the ordered eigenvalues of the
$|S|\times|S|$ principal submatrix.
\end{proposition}

\begin{proof}
For $\tilde P=D_\varphi P_\uparrow D_\varphi^\dagger$, equal ranks give
$\|\tilde P-P_h\|=\sqrt{1-\sigma_{\min}(G_\varphi)^2}$ (Step~4 of Theorem~\ref{thm:allpatterns}).
For any $S\subseteq\Lambda$, $\|(\tilde P)_{SS}-(P_h)_{SS}\|=\|1_S(\tilde P-P_h)1_S\|\le\|\tilde P-P_h\|$.
Since $[D_\varphi,1_S]=0$, $(\tilde P)_{SS}=D_{\varphi,S}(P_\uparrow)_{SS}D_{\varphi,S}^\dagger$
shares the spectrum of $(P_\uparrow)_{SS}$; Weyl's inequality, squaring, and taking extrema give
Eq.~\eqref{eq:localblock}.
\end{proof}

\begin{proposition}[Level-1 elliptope SDP floor]
\label{prop:sdpfloor}
With $d=(e^{i\varphi_x})_{x\in\Lambda}$ and $X=dd^\dagger$ in the complex elliptope
$\mathcal E_V=\{X\in\mathbb C^{V\times V}:X=X^\dagger\succeq0,\;\mathrm{diag}(X)=\mathbf 1\}$,
\begin{gather}
  G_\varphi^\dagger G_\varphi=U_\uparrow^\dagger(P_h\circ X^{\rm T})U_\uparrow,\nonumber\\
  G_\varphi G_\varphi^\dagger=U_h^\dagger(P_\uparrow\circ X)U_h,
  \label{eq:hadamardG}
\end{gather}
where $\circ$ is the Hadamard product. Dropping $\mathrm{rank}(X)=1$ yields the SDP bound
$\alpha_{L,{\rm SDP}}^2:=\sup_{X\in\mathcal E_V}\lambda_{\min}(U_\uparrow^\dagger(P_h\circ X^{\rm T})U_\uparrow)\ge\alpha_L^2$,
which obeys ($X=I_V\in\mathcal E_V$ feasible)
\begin{equation}
  \alpha_{L,{\rm SDP}}^2\ge\min_{x\in\Lambda}(P_h)_{xx}.
  \label{eq:sdpfloor}
\end{equation}
The simultaneous relaxation enforcing both forms of Eq.~\eqref{eq:hadamardG} is bounded below by
$\min\{\min_x(P_h)_{xx},\min_x(P_\uparrow)_{xx}\}$. Thus when $(P_h)_{xx}\equiv\tfrac12$, the
one-sided SDP has $\alpha_{L,{\rm SDP}}\ge1/\sqrt2$ and cannot certify $\alpha_L\to0$; the
simultaneous relaxation inherits this floor whenever both $(P_h)_{xx}\ge\tfrac12$ and
$(P_\uparrow)_{xx}\ge\tfrac12$ uniformly (whereas if $\min_x(P_\uparrow)_{xx}\to0$, it can certify
closing alignment even when $(P_h)_{xx}\equiv\tfrac12$).
\end{proposition}

\begin{proof}
Since $(D_\varphi^\dagger P_hD_\varphi)_{xy}=\overline{d_x}(P_h)_{xy}d_y=(P_h\circ X^{\rm T})_{xy}$
and $(D_\varphi P_\uparrow D_\varphi^\dagger)_{xy}=(P_\uparrow\circ X)_{xy}$, conjugating by
$U_\uparrow$ or $U_h$ gives Eq.~\eqref{eq:hadamardG}. Square $G_\varphi$ has
$\sigma_{\min}(G_\varphi)^2=\lambda_{\min}(G_\varphi^\dagger G_\varphi)$, so dropping
$\mathrm{rank}(X)=1$ gives $\alpha_{L,{\rm SDP}}^2\ge\alpha_L^2$. At $X=I_V\in\mathcal E_V$,
$P_h\circ I_V^{\rm T}=\mathrm{diag}((P_h)_{xx})$ and $U_\uparrow^\dagger U_\uparrow=I_n$ give
$U_\uparrow^\dagger(P_h\circ I_V^{\rm T})U_\uparrow\succeq(\min_x(P_h)_{xx})I_n$ (and identically
for $P_\uparrow$), proving Eq.~\eqref{eq:sdpfloor}.
\end{proof}

\paragraph*{Step~A4 convex duality and exchange-digraph feasibility.}
\begin{theorem}[Step~A4 convex duality and matroid-polytope relative-interior criterion~\cite{SinghVishnoi2014}]
\label{thm:tiltrelint}
Let $|\Phi\rangle$ be a normalized pure Gaussian state with $Z_0(\Phi)=\|P_G|\Phi\rangle\|^2>0$,
$\mathcal S_\Phi=\{\mathbf n-\mathbf 1:\mathrm{Prob}_\Phi(\mathbf n)>0\}$,
$\mathcal P_\Phi=\mathrm{conv}(\mathcal S_\Phi)$, $\mathcal V_\Phi=\mathrm{span}(\mathcal S_\Phi)$,
and $P_0(s)=\mathrm{Prob}_\Phi(\mathbf n-\mathbf 1=s)$.
\begin{enumerate}
\item Along $|\Phi(\mu)\rangle=e^{\sum_x\mu_x(n_x-1)-F_{\rm tilt}(\mu)}|\Phi\rangle$ with
  $F_{\rm tilt}(\mu):=\tfrac12\log\langle\Phi|e^{2\sum_x\mu_x(n_x-1)}|\Phi\rangle=\tfrac12\log[Z_0(0)/Z_0(\Phi(\mu))]$
  (Eq.~\eqref{eq:Ftilt_main} in Branch~A), the Fenchel conjugate is
  $F_{\rm tilt}^*(m)=\tfrac12\inf\{D_{\rm KL}(q\|P_0):q\in\Delta(\mathcal S_\Phi),\,\mathbb E_q[\mathbf n-\mathbf 1]=m\}$
  on $\mathcal P_\Phi$ ($+\infty$ outside), with
  \begin{equation}
    \inf_{\mu\in\mathbb R^V}F_{\rm tilt}(\mu)
    =-F_{\rm tilt}^*(\mathbf 0)
    =\frac{1}{2}\log\frac{Z_0(0)}{\sup_{\mu\in\mathbb R^V}Z_0(\Phi(\mu))},
    \label{eq:Ftilt_fenchel}
  \end{equation}
  so minimizing $F_{\rm tilt}$ maximizes $Z_0(\Phi(\mu))$ over real tilts.
\item A finite balanced minimizer $\mu^\star$ ($\langle\mathbf n-\mathbf 1\rangle_{\Phi(\mu^\star)}=\mathbf 0$)
  exists \emph{iff} $\mathbf 0\in\mathrm{relint}\,\mathcal P_\Phi$. When it exists, $\mu^\star$ is
  unique modulo $\mathcal V_\Phi^\perp$ ($\mu^\star_{\mathcal V_\Phi}=\mathbf 0$ if
  $\mathcal V_\Phi=\{\mathbf 0\}$), and whenever $\mathcal V_\Phi\neq\{\mathbf 0\}$ it satisfies
  $\|\mu^\star_{\mathcal V_\Phi}\|_2\le(2\gamma_{\rm int})^{-1}\max_{s\in\mathcal S_\Phi}\log P_0(s)^{-1}$
  with $\gamma_{\rm int}:=\min_{u\in\mathcal V_\Phi,\|u\|_2=1}\max_{s\in\mathcal S_\Phi}u\cdot s>0$.
\item In Branch~A ($P_\uparrow=U_\uparrow U_\uparrow^\dagger$, $P_h=U_hU_h^\dagger$),
  $\mathcal P_\Phi=\mathcal B(U_\uparrow)-\mathcal B(U_h)$ with matroid base polytopes
  $\mathcal B(U):=\mathrm{conv}\{\mathbf 1_X:\det U_X\neq0\}$, so a finite balanced saddle exists
  iff $\mathrm{relint}\,\mathcal B(U_\uparrow)\cap\mathrm{relint}\,\mathcal B(U_h)\neq\emptyset$.
\item \emph{Exact $O(V^3)$ exchange-digraph SCC feasibility, separating cut, and flat kernel.}
  In Branch~A, pick any common basis $X_0\subseteq\mathcal L$ ($|X_0|=N_\uparrow$,
  $\det U_\uparrow[X_0]\det U_h[X_0]\neq0$, via matroid intersection~\cite{Edmonds1970}), compute
  $A_\uparrow=U_\uparrow U_\uparrow[X_0]^{-1}$ and $A_h=U_hU_h[X_0]^{-1}$ in $O(V^3)$ time, and
  form the $V$-vertex digraph $G(X_0)$ with edges $y\to x$ iff $(A_\uparrow)_{yx}\neq0$ and
  $x\to y$ iff $(A_h)_{yx}\neq0$ ($x\in X_0,y\notin X_0$). Decomposing $G(X_0)$ into strongly
  connected components (SCCs) in $O(V^2)$ time yields, independently of $X_0$:
  (a)~$\mathbf 0\in\mathrm{relint}\,\mathcal P_\Phi$ iff $G(X_0)$ has no inter-SCC edge (every
  weakly connected component is strongly connected);
  (b)~if an inter-SCC edge exists, any sink SCC $S\subsetneq\mathcal L$ with positive in-degree
  satisfies the tight matroid-rank cut $r_{U_\uparrow}(S)+r_{U_h}(S^c)=N_\uparrow$, while
  $u=-\mathbf 1_S$ obeys $u\cdot s\ge0$ on $\mathcal S_\Phi$ and $u\cdot s_0=+1>0$ on the swap
  realizing an incoming edge, certifying $\mathbf 0\notin\mathrm{relint}\,\mathcal P_\Phi$
  deterministically before Newton;
  (c)~when $\mathbf 0\in\mathrm{relint}\,\mathcal P_\Phi$,
  $\ker\nabla^2 F_{\rm tilt}=\mathcal V_\Phi^\perp=\mathrm{span}\{\mathbf 1_{C_r}\}$ over the SCCs
  $\{C_r\}$ of $G(X_0)$.
\end{enumerate}
\end{theorem}

\begin{proof}
(1) For $P_\mu(s)=P_0(s)e^{2\mu\cdot s-2F_{\rm tilt}(\mu)}$, Gibbs' variational principle gives
$2F_{\rm tilt}(\mu)=\sup_{q\in\Delta(\mathcal S_\Phi)}[2\mu\cdot\mathbb E_q[s]-D_{\rm KL}(q\|P_0)]$.
Fenchel--Moreau duality gives $F_{\rm tilt}^*(m)$, and $m=\mathbf 0$ with
$Z_0(\Phi(\mu))=e^{-2F_{\rm tilt}(\mu)}Z_0(0)$ yields Eq.~\eqref{eq:Ftilt_fenchel}.

(2) Differentiating $e^{2F_{\rm tilt}(\mu)}=\langle\Phi|e^{2\sum_x\mu_x(n_x-1)}|\Phi\rangle$ gives
$\nabla F_{\rm tilt}=\langle\mathbf n-\mathbf 1\rangle_{\Phi(\mu)}$ and
$\nabla^2 F_{\rm tilt}=2\,\mathrm{Cov}_{\Phi(\mu)}(\mathbf n-\mathbf 1)\succeq0$. Since
$e^{2\mu\cdot(\mathbf n-\mathbf 1)}>0$ preserves support and $\mathbf 0\in\mathcal S_\Phi$,
$v^{\rm T}\nabla^2 F_{\rm tilt}v=0\iff v\cdot s=0$ on $\mathcal S_\Phi$, so
$\ker\nabla^2 F_{\rm tilt}=\mathcal V_\Phi^\perp$; $F_{\rm tilt}$ is strictly convex on
$\mathcal V_\Phi$ and constant on $\mathcal V_\Phi^\perp$. If $\mathbf 0\in\mathrm{relint}\,\mathcal P_\Phi$,
then $\gamma_{\rm int}>0$ and on $\mathcal V_\Phi$,
$2F_{\rm tilt}(\mu)\ge\max_{s\in\mathcal S_\Phi}[2\mu\cdot s+\log P_0(s)]\ge2\gamma_{\rm int}\|\mu\|_2-\max_s\log P_0(s)^{-1}$,
so $F_{\rm tilt}$ is coercive on $\mathcal V_\Phi$ and attains a unique $\mu^\star\in\mathcal V_\Phi$
with $F_{\rm tilt}(\mu^\star)\le0$, giving the norm bound. If $\mathbf 0\notin\mathrm{relint}\,\mathcal P_\Phi$,
a supporting $u\in\mathcal V_\Phi\setminus\{\mathbf 0\}$ obeys $u\cdot s\ge0$ on $\mathcal S_\Phi$
with $u\cdot s_0>0$, giving $u\cdot\nabla F_{\rm tilt}(\mu)=\sum_sP_\mu(s)(u\cdot s)>0$ for all
finite $\mu$, ruling out a finite minimizer.

(3) An occupation-deviation vector $s=\mathbf n-\mathbf 1$ has nonzero
probability iff there exist bases $(X,Y_\downarrow)$ with $\det(U_\uparrow)_X\neq0$,
$\det(U_\downarrow)_{Y_\downarrow}\neq0$ ($\iff\det(U_h)_Y\neq0$ for the hole basis
$Y=Y_\downarrow^c$), and $\mathbf 1_X-\mathbf 1_Y=s$, so
$\mathcal P_\Phi=\mathcal B(U_\uparrow)-\mathcal B(U_h)$ and
$\mathbf 0\in\mathrm{relint}\,\mathcal P_\Phi\iff\mathrm{relint}\,\mathcal B(U_\uparrow)\cap\mathrm{relint}\,\mathcal B(U_h)\neq\emptyset$.

(4) If $G(X_0)$ has an inter-SCC edge, let $S\subsetneq\mathcal L$ be a sink SCC with positive
in-degree. No edge leaves $S$, so $(A_\uparrow)_{yx}=0$ ($y\in S\setminus X_0$, $x\in X_0\cap S^c$)
gives $r_{U_\uparrow}(S)=|X_0\cap S|$, and $(A_h)_{yx}=0$ ($x\in X_0\cap S$, $y\in S^c\setminus X_0$)
gives $r_{U_h}(S^c)=|X_0\cap S^c|$. Hence $r_{U_\uparrow}(S)+r_{U_h}(S^c)=N_\uparrow$. For any
$(U_\uparrow,U_h)$ bases $(X,Y)$ (with $Y_\downarrow=Y^c$), $|X\cap S|\le r_{U_\uparrow}(S)$ and
$|Y\cap S^c|\le r_{U_h}(S^c)$, so
$\sum_{z\in S}(n_z-1)=|X\cap S|+|Y\cap S^c|-N_\uparrow\le0$ on $\mathcal S_\Phi$; thus
$u=-\mathbf 1_S$ obeys $u\cdot s\ge0$ on $\mathcal S_\Phi$ and $u\cdot s_0=+1>0$ on an incoming-edge
swap, certifying $\mathbf 0\notin\mathrm{relint}\,\mathcal P_\Phi$.

Conversely, suppose every weakly connected component $C_r$ of $G(X_0)$ is strongly connected, and
$u\in\mathcal V_\Phi$ obeys $u\cdot s\ge0$ on $\mathcal S_\Phi$. Single-element swaps from $X_0$
give $u_y\ge u_x$ on $y\to x$ ($s=\mathbf e_y-\mathbf e_x$) and $u_x\ge u_y$ on $x\to y$
($s=\mathbf e_x-\mathbf e_y$), making $u$ constant on each $C_r$. Since no edge crosses $C_r$,
$U_\uparrow,U_h$ block-decompose across $\{C_r\}$ with $r_{U_\uparrow}(C_r)=r_{U_h}(C_r)=|X_0\cap C_r|$,
so $\sum_{z\in C_r}(n_z-1)\equiv0$ on $\mathcal S_\Phi$, i.e.\ $\mathbf 1_{C_r}\in\mathcal V_\Phi^\perp$,
forcing $u\in\mathcal V_\Phi^\perp$ and $\mathbf 0\in\mathrm{relint}\,\mathcal P_\Phi$. Finally,
any $v\in\mathcal V_\Phi^\perp$ vanishes on all single-element swaps from $X_0$, making $v$ constant
on each $C_r$, so $\ker\nabla^2 F_{\rm tilt}=\mathcal V_\Phi^\perp=\mathrm{span}\{\mathbf 1_{C_r}\}$.
\end{proof}

\section{Vortices of the compact field}
\label{app:vortices}

This appendix develops the compact-field vortex analysis (Thread~T5): exact
spin-reading kinematics and charge/spin vortex endpoint rules (Level~1),
followed by Gaussian spin stiffness, Dirac $1/N$, lattice detuning/Jacobi/two-LLL
$O(k^4)$, and $C_p$/sheared-band derivations (Level~2).

\subsection{Level 1: Core spine --- exact spin kinematics and vortex endpoint rules}
\label{app:vortexstatements}

With classes O, P($\eta$), SR from Sec.~\ref{sec:vortices},
Results~\ref{res:charge}--\ref{res:spin} use five unproved premises
(Sec.~\ref{sec:premises}):
\begin{itemize}
\item[(P0)] \emph{Gaussian truncation.} Long-distance charge vertex correlators
are governed by quadratic $\Gamma$ [Result~\ref{res:charge}(i)].
\item[(P1)] \emph{One compact boson.} At $g=0$ each reading flows to a compact
boson of stiffness $K$: $\eta=1/(2\pi K)$, vertex dimension $e^2\eta/2$,
$m$-vortex dimension $m^2/(2\eta)$, dyon spin $em$
[Result~\ref{res:charge}(ii),(iv); Result~\ref{res:spin}(i)].
\item[(P2)] \emph{Holomorphy and chiral disordering.} Long-distance Chern-$C$
Slater amplitudes are chiral conformal blocks with holomorphic flux insertion
(exact for LLLs, assumed for lattice Chern bands), and chiral $c_\uparrow\neq c_h$
products disorder transverse spins across alignment nodes
[Result~\ref{res:charge}(ii),(iii); Result~\ref{res:spin}(ii),(iii)].
\item[(P3)] \emph{Generalized screening} of the coset in a single active sector
of a product of two Chern-$C$ factors~\cite{Read2009} (applied componentwise on
decoupled copies), without a plasma for $SU(2)_{|C|}$
[Result~\ref{res:charge}(iii)].
\item[(P4)] \emph{Screening plasma and misalignment variance.} $|a_X|^2|b_X|^2$
screens perfectly with Gaussian density
(Stillinger--Lovett~\cite{StillingerLovett1968}), and in~(iii) higher cumulants
of $\mathrm{Re}\,Y$ and $\mathrm{Im}\,Y$ contribute $o(\log r)$ to
$\log\langle e^{\pm\mathrm{Re}\,Y}\rangle_A$ and
$\log|\langle e^{-i\,\mathrm{Im}\,Y}\rangle_A|$; in~(iii)(c) the second
band lies in the local-field class with endpoint and higher-order remainder
terms $Y_{\rm end}$ contributing $o(\log r)$ to the covariance matrix of
$(\mathrm{Re}\,Y,\mathrm{Im}\,Y)$, and the centered bulk sum
$B_1:=(\sum_{j\in B}g_jN_{1,j})_c$ (and $B:=(\sum_{j\in B}g_jN_j)_c$ for
nonlinear local fields $N$ such as $M=E^2-4f$ or discrete-symmetry lattices)
obeys $\mathrm{Re}\langle B_1^2\rangle_A=o(\log r)$ and
$\langle|B_1|^2\rangle_A=4\pi S_{N_1,c}(0)\log r+o(\log r)$ (analogously for
$B$ with $S_{N,c}(0)$); for~(iv)--(v), deterministic misalignment
diverges superlogarithmically ($T_{\rm far}\propto L^\beta$, $\beta>0$) on
ordered references and obeys $T=\tau\log r$ on non-topological critical
references, together with uniform double-scaling / higher-cumulant control in
$t^2 T(r,L)\sim O(1)$ (excluding algebraic-tail or matching-recurrence
remainders such as $\kappa=(1+n t^2 r^\beta)^{-1/2}$)
[Result~\ref{res:spin}(iii)--(v)].
\end{itemize}

\paragraph*{Universal Gaussian connected-spin sum rule.}
For any pure spin-$\tfrac12$ Gaussian state $|\Phi\rangle$ (Slater, BdG, or
spin-mixed) with $2\times2$ blocks
$P_{xy}^{\alpha\beta}=\langle c^\dagger_{y\beta}c_{x\alpha}\rangle_\Phi$,
$F_{xy}^{\alpha\beta}=\langle c_{x\alpha}c_{y\beta}\rangle_\Phi$, and
eigenvalues $\lambda_1,\lambda_2\in[0,1]$ of $P_{xx}$, Wick's theorem gives
$\langle S^a_x S^b_y\rangle_{\Phi,c}=\tfrac14[-\mathrm{Tr}(\sigma^a P_{xy}
\sigma^b P_{yx})+\mathrm{Tr}(F_{xy}^\dagger\sigma^a F_{xy}(\sigma^b)^{\mathsf T})]$
($x\neq y$, $a,b\in\{x,y,z\}$), hence
$|\langle S^a_x S^b_y\rangle_{\Phi,c}|\le\tfrac14(\|P_{xy}\|_F^2+\|F_{xy}\|_F^2)$
by Frobenius Cauchy--Schwarz. Purity of the $4V$-mode Nambu projector
$G=\bigl(\begin{smallmatrix}1-P&F\\F^\dagger&P^{\mathsf T}\end{smallmatrix}\bigr)$
($G^2=G$) gives $\sum_y(\|P_{xy}\|_F^2+\|F_{xy}\|_F^2)=\mathrm{Tr}\,P_{xx}
=\lambda_1+\lambda_2$; subtracting $y=x$ yields Eq.~\eqref{eq:unproj_sumrule}:
$\sum_{y\neq x}|\langle S^a_x S^b_y\rangle_{\Phi,c}|
\le\tfrac14[\lambda_1(1-\lambda_1)+\lambda_2(1-\lambda_2)-\|F_{xx}\|_F^2]\le\tfrac18$
and $\sum_{y\neq x}|\langle\mathbf S_x\cdot\mathbf S_y\rangle_{\Phi,c}|\le\tfrac38$
(saturated on two-site Slater/BCS singlets; summable $\eta>d$ tails and
$\langle S_x^a\rangle_\Phi\neq0$ allowed). For spin-conserving Slater states,
$|\langle\sigma^+_x\sigma^-_y\rangle_\Phi|=|(P_\uparrow)_{yx}|\,|(P_h)_{xy}|$
with $\sum_{y\neq x}|\langle\sigma^+_x\sigma^-_y\rangle_\Phi|\le1$.

\paragraph*{The charge reading.}
A $\theta$-vortex $e^{i\arg(x-a)}$ inserts one flux quantum into both bands
(Eq.~\eqref{eq:wslater}); its outcomes are listed in Table~\ref{tab:charge}.

\begin{table}[!htbp]
\caption{The charge reading: vortices of $\theta$ and defect classes at $g=0$.
T: theorem; R: Result~\ref{res:charge} (premises in Sec.~\ref{sec:premises});
N: numerics (App.~\ref{app:recvortex}).}
\label{tab:charge}
\makeatletter\let\origstartpbox\@startpbox
\def\@startpbox#1{\origstartpbox{#1}\raggedright\let\\\tabularnewline}\makeatother
\begin{ruledtabular}
\begin{tabular}{p{2.10cm}p{1.45cm}p{1.95cm}p{1.80cm}}
Input & Vortices & Defects & Basis \\
\hline
Fermi surface & confined & O & R(i), N \\
Dirac points & marginal & critical & N \\
Chern band, $|C|=1$ & bind charge $C$ & P(1) & T (zeros only, Thm.~\ref{thm:chern}), R(ii), N \\
Chern band, $|C|\ge2$ & bind charge $C$ & P($\eta$), R(iii) & R(iii), N \\
$C=0$, Berry phase & interfere & P($\eta$) if $\eta_R<m^2/4$ & R(iv), N \\
pairing & $\mathbb Z_2$ only & Ising centre & Sec.~\ref{sec:isingcentre} \\
none of these & proliferate & SR & T (classes), Conj.~\ref{conj:w1} \\
\end{tabular}
\end{ruledtabular}
\end{table}

Expanding $\Gamma=-\log w$ gives
$\Gamma(\theta)=-i\sum_x\theta_x\langle n_x-1\rangle_\Phi
+\tfrac12\sum_{\mathbf q}S(\mathbf q)|\theta_{\mathbf q}|^2+O(\theta^3)$
for the scalar acoustic mode (on multi-orbital lattices, the general quadratic
form uses the full $s\times s$ cell-Fourier density covariance and Schur-relaxed
stiffness of App.~\ref{app:records}; when $\langle n_x-1\rangle_\Phi\neq0$, a
$\Psi$-preserving tilt first moves to the balanced saddle,
Sec.~\ref{subsec:m_and_sheared}). Gapped bands have
$S(\mathbf q)\simeq A_{\rm site}K_G q^2$ fixed by the quantum
metric~\cite{SouzaWilkensMartin2000} ($\eta_G=1/(2\pi\sqrt{\det K})\le1/|C|$ via
$\det g\ge\Omega^2/4$~\cite{Roy2014} for $\pm C$ bands); Fermi surfaces have
$S(\mathbf q)\propto|\mathbf q|$. Vortices decide the phase.

\begin{result}[Computation; premises (P0)--(P3) of Sec.~\ref{sec:premises}]
\label{res:charge}
\textup{[EFT]}\ (i) \emph{Fermi surface.} If $S(\mathbf q)\propto|\mathbf q|^a$
($a<2$, 2D), vertex correlators have a nonzero limit and vortices cost action
$\propto L^{2-a}$: ordered defects, confined vortices.
(ii) \emph{Charge binding.} In a Chern-$C$ band a unit vortex ($m=1$) binds
charge $e=C$ in each factor of $w$ (St\v{r}eda), forming a $(e,m)=(C,1)$ dyon; if
holomorphic ($\bar h=0$ for $C>0$, $h=0$ for $C<0$), $\eta=1/|C|$ for any $\eta_G$.
(iii) \emph{$|C|\ge2$.} The defect weight is the norm of a product of two
Chern-$C$ factors. Under criterion~M (App.~\ref{app:sm_classification}; valid in
$\mathcal O$), a single active $SU(2)_{|C|}$ sector gives $\eta=3/(|C|+2)$; an
Abelian product gives $\eta=1/|C|$.
(iv) \emph{Interference.} At $C=0$ a vortex binds no charge, but the
flattened-disk weight $w_{\Pi_D}$ assigns relative Berry phases in a $C_p$
multiplet ($\arg w_{\Pi_D}$ shifts by $2\pi q_p/p$ under $2\pi/p$ rotation
about a $C_p$ centre; Eq.~\eqref{eq:m_indicator}).
Multiplet (or Bravais-translation) summation cancels single vortices when
$q_p\not\equiv0\pmod p$, leaving $m$-vortex composites with $m=p/\gcd(p,q_p)$.
Defects are critical for $\eta_R<m^2/4$ (and short-ranged for $\eta_R>m^2/4$
assuming a nonvanishing $m$-vortex fugacity, with the marginal flow at
$\eta_R=m^2/4$ unresolved unless separately established; substituting
$\eta_G^{\rm tilted}$ as a lower-bound proxy at $m\ge3$
is auxiliary premise~(P1$'$), since quartic cumulants
raise $\eta_R$ at $m\le2$). For pure $r^{-\eta_R}$ decay, $S_1$ is
superextensive iff $\eta_R\le2$ (marginally $S_1\asymp V\log L$ at $\eta_R=2$
absent log suppression), and under finite-size scaling without smaller outlier
zeros, zeros approach $g=0$ for $\eta_R<\min(4,m^2/4)$.
\end{result}

Theorem~\ref{thm:chern} gives an exact counterpart to~(ii) for zeros on
$(P,1-P)$ Chern inputs (under the external St\v{r}eda/spectral-flow premise),
while EFT adds $\eta=1$ (matching $C=1$ data across $\eta_G\in[0.48,0.94]$).
In~(iv), free-fermion counting-statistics Berry phases (analogous to quantum
antiferromagnets~\cite{ReadSachdev1990}) give $m=4$ (square) and $m=3$
(honeycomb) ionic insulators, where finite-size VMC ($S_1/V\propto
L^{1.58(9)}$ on $L=8$--$16$; App.~\ref{app:recvortex}) is consistent with
criticality conditional on the renormalized inequality $\eta_R<m^2/4$ (with
$\eta_G^{\rm tilted}<m^2/4$ serving as a lower-bound proxy under (P1$'$)),
while $m\le2$ is strongly coupled; Dirac inputs ($q^2\log q$) are analyzed in
Sec.~\ref{subsec:diracmc}.

\paragraph*{Gaussian exponent of a Chern input.}
A periodic gapped projector $P$ with quantum metric $g_{ij}(\mathbf k)$ and
Berry curvature $\Omega(\mathbf k)$ has density cumulant
$q_iq_j\mathcal G_{ij}+O(q^3)$,
$\mathcal G=\int_{\rm BZ}g\,d^2k/(2\pi)^2$~\cite{SouzaWilkensMartin2000}.
By $\sqrt{\det g}\ge|\Omega|/2$~\cite{Roy2014} and Minkowski's $2\times2$
inequality $\sqrt{\det(A+B)}\ge\sqrt{\det A}+\sqrt{\det B}$,
$\sqrt{\det\mathcal G}\ge\int|\Omega|\,d^2k/(8\pi^2)\ge|C|/(4\pi)$; summing
both $|C|$ spin bands gives $\sqrt{\det K}\ge|C|/(2\pi)$ for the quadratic
kernel $K$ of $\Gamma$, hence $\eta_G=1/(2\pi\sqrt{\det K})\le1/|C|$, with
equality for ideal bands ($\sqrt{\det g(\mathbf k)}=|\Omega(\mathbf k)|/2$,
fixed-sign $\Omega(\mathbf k)$, $g(\mathbf k)$ almost-everywhere proportional
to a common fixed $2\times2$ matrix across the Brillouin zone so that
Minkowski's determinant inequality saturates, and
$\mathcal G_\uparrow\propto\mathcal G_\downarrow$).

\paragraph*{The spin reading.}
At $\chi=\pi/2$, $Q=|\det G|^2$ and $\Delta=-\log Q-\Gamma$
(Eq.~\eqref{eq:GammaDelta}), giving three exact differences from the charge
reading.

\begin{proposition}[The spin weight has no Berry phase]
\label{prop:noberry}
$Q(\lambda)\ge0$ for every configuration $\lambda$, vortices included, and
$\mathrm{Im}\,\Delta(\theta)=\arg w(\theta)$ modulo $2\pi$ wherever
$w(\theta)\neq0$ and $Q(\varphi-\theta)>0$.
\end{proposition}

\begin{proof}[Proof of Proposition~\ref{prop:noberry}]
$Q=|\det G|^2\ge0$. Where $w(\theta)\neq0$ and $Q(\varphi-\theta)>0$,
Eq.~\eqref{eq:GammaDelta} gives $\mathrm{Im}(\Gamma+\Delta)\equiv0\pmod{2\pi}$
with $\mathrm{Im}\,\Gamma=-\arg w$.
\end{proof}

Thus $\Delta$ removes the charge-vortex phase exactly, precluding interference
(Result~\ref{res:charge}(iv)) for spins.

Second, a spin vortex is topological. On $\mathcal H=\ell^2(\mathcal L)$
($\mathcal L=\mathbb Z^2\times\text{orbitals}$), let $U=U_a$ multiply by
$e^{i\arg(x-a)}$ ($a\notin\mathcal L$). A spin vortex at $a$ sends
$P_\uparrow\mapsto U_aP_\uparrow U_a^\dagger$, entering $Q$ via
$(U_aP_\uparrow U_a^\dagger,DP_hD^\dagger)$ ($P_h=1-P_\downarrow$, $D$ the
diagonal pattern unitary). Orthogonal projections $(P,Q)$ form a \emph{Fredholm
pair} if $QP:\mathrm{ran}\,P\to\mathrm{ran}\,Q$ is Fredholm, with unitarily
invariant index $\mathrm{ind}(P,Q)$~\cite{AvronSeilerSimon1994JFA} ($0$ when
$\|P-Q\|<1$). Factoring $PV|_{\mathrm{ran}\,P}$ through
$V:\mathrm{ran}\,P\to\mathrm{ran}\,VPV^\dagger$ gives
\begin{equation}
  \mathrm{ind}(VPV^\dagger,P)=\mathrm{ind}\big(PVP|_{\mathrm{ran}P}\big).
  \label{eq:indexPUP}
\end{equation}
By Lemma~\ref{lem:compactcomm} (App.~\ref{app:classification}), exponentially
decaying projections have $m_1<\infty$ and compact $[U,P]$, so
$UPU^\dagger-P=[U,P]U^\dagger$ is compact and $PUP|_{\mathrm{ran}\,P}$ is
Fredholm with parametrix $PU^\dagger P|_{\mathrm{ran}\,P}$
($PU^\dagger PUP=P-PU^\dagger(1-P)[U,P]P$,
$PUPU^\dagger P=P-PU(1-P)[U^\dagger,P]P$).

\begin{lemma}[Kato unitary]
\label{lem:kato}
Let $P$, $Q$ be orthogonal projections with exponentially decaying kernels and
$\|P-Q\|<1$. Then
$K=\big(QP+(1-Q)(1-P)\big)\big(1-(P-Q)^2\big)^{-1/2}$ is unitary,
$KPK^\dagger=Q$, and $K$ has an exponentially decaying kernel.
\end{lemma}

\begin{proof}
Unitarity and $KPK^\dagger=Q$ are Kato's~\cite{Kato1995}. Set $A=P-Q$ and
$A_\nu=e^{\nu f}Ae^{-\nu f}$ for bounded 1-Lipschitz $f$ and $\nu>0$. Since
$|(A_\nu-A)_{xy}|\le\nu|A_{xy}||x-y|e^{\nu|x-y|}$, Schur's test gives
$\|A_\nu-A\|\le c\nu$ uniformly in $f$ for small $\nu$. Choosing $\|A\|+c\nu<1$,
the positive binomial series bounds
$\|e^{\nu f}(1-A^2)^{-1/2}e^{-\nu f}\|=\|(1-A_\nu^2)^{-1/2}\|
\le(1-(\|A\|+c\nu)^2)^{-1/2}$. Taking $f(z)=\min\{|z-y|,M\}$ ($M\ge|x-y|$)
gives $|(1-A^2)^{-1/2}_{xy}|\le Ce^{-\nu|x-y|}$
(Combes--Thomas~\cite{CombesThomas1973}), preserved under products.
\end{proof}

\begin{theorem}[Spin-vortex index]
\label{thm:spinindex}
Let $P_\uparrow$ and $P_h$ be orthogonal projections on a two-dimensional
lattice with exponentially decaying kernels, $D$ a diagonal unitary, and $a$
a point that is not a lattice site. If
$\|P_\uparrow-DP_hD^\dagger\|<1$, then
$(U_aP_\uparrow U_a^\dagger,DP_hD^\dagger)$ is a Fredholm pair and
\begin{equation}
  \begin{split}
  \mathrm{ind}\big(U_aP_\uparrow U_a^\dagger,DP_hD^\dagger\big)
  &=\mathrm{ind}\big(U_aP_\uparrow U_a^\dagger,P_\uparrow\big)\\
  &=\mathrm{ind}\big(U_aP_hU_a^\dagger,P_h\big).
  \end{split}
  \label{eq:spinindex}
\end{equation}
For periodic inputs these indices equal the Chern numbers $c_\uparrow=c_h$
up to a universal sign convention~\cite{BellissardVanElstSchulzBaldes1994,SchulzBaldesTeufel2013}
(cf.\ the continuum formulation of Ref.~\cite{AvronSeilerSimon1994CMP}).
\end{theorem}

In finite volume, or on infinite lattices under two-sided overlap invertibility
(e.g.\ equal finite Bloch fiber ranks with uniform fiber gap) and
$D=D_\varphi^\dagger$ ($G_\varphi=U_h^\dagger D_\varphi U_\uparrow$),
$\|P_\uparrow-D_\varphi^\dagger P_hD_\varphi\|^2
=\|D_\varphi P_\uparrow D_\varphi^\dagger-P_h\|^2
=1-\sigma_{\min}(G_\varphi)^2$ (Sec.~\ref{sec:alignment}, whereas in general
infinite-rank settings Theorem~\ref{thm:spinindex} uses the exact norm
hypothesis $\|P_\uparrow-DP_hD^\dagger\|<1$ directly): gapped alignment locks
the spin-vortex charge to the defect vortex, whereas
$c_\uparrow\neq c_h$ ($c_\uparrow+c_\downarrow\neq0$) precludes any gapped
pattern (Theorem~\ref{thm:allpatterns}) and leaves alignment zeros that serve
as free vortex cores under the effective-theory interpretation of~(P2).

\begin{proof}[Proof of Theorem~\ref{thm:spinindex}]
Write $P=P_\uparrow$, $Q=DP_hD^\dagger$, and let $K$ be the Kato unitary of
Lemma~\ref{lem:kato} ($Q=KPK^\dagger$). Then $(UPU^\dagger,Q)$ is Fredholm iff
$QUP|_{\mathrm{ran}\,P}$ is, and pulling back via the unitary
$K^\dagger:\mathrm{ran}\,Q\to\mathrm{ran}\,P$ gives
$PK^\dagger UP|_{\mathrm{ran}\,P}=(PK^\dagger P)(PUP|_{\mathrm{ran}\,P})
+PK^\dagger(1-P)[U,P]P|_{\mathrm{ran}\,P}$. Since
$PK^\dagger P=P(1-(P-Q)^2)^{1/2}P$ is positive invertible on $\mathrm{ran}\,P$
(index~$0$) and $[U,P]$ is compact (Lemma~\ref{lem:compactcomm}),
$\mathrm{ind}(UPU^\dagger,Q)=\mathrm{ind}(PUP|_{\mathrm{ran}\,P})
=\mathrm{ind}(UPU^\dagger,P)$ by Eq.~\eqref{eq:indexPUP}.
Conjugating $(UQU^\dagger,Q)$ by $K^\dagger$ yields $(\tilde UP\tilde U^\dagger,P)$
with $\tilde U=U+K^\dagger[U,K]$; compactness of $[U,K]$
(Lemma~\ref{lem:compactcomm}) gives
$\mathrm{ind}(UQU^\dagger,Q)=\mathrm{ind}(UPU^\dagger,P)$, and $DU=UD$ gives
$\mathrm{ind}(UP_hU^\dagger,P_h)$. (Kato's $K$ bypasses naive additivity,
which fails as $P_\uparrow-DP_hD^\dagger$ is generically non-compact off
$\mathcal O$ on periodic bands.)
For periodic exponentially localized projections (covariant, Sobolev-summable,
with $a\notin\mathcal L$ shifts compact), lattice index
theorems~\cite[Thm.~11, Sec.~4.7]{BellissardVanElstSchulzBaldes1994},
\cite[Thm.~5]{SchulzBaldesTeufel2013} (cf.\ Ref.~\cite{AvronSeilerSimon1994CMP})
give $\mathrm{ind}(U_aPU_a^\dagger,P)=\mathrm{ind}(PU_aP|_{\mathrm{ran}\,P})=-c(P)$
(opposite sign to App.~\ref{app:classification}).
\end{proof}

\begin{lemma}[Mass-operator pairs]
\label{lem:mass}
Let a bipartite two-band input have gapped bands $h_\sigma(\mathbf k)=T(\mathbf
k)+\Theta_\sigma(\mathbf k)\epsilon$ ($E_\sigma(\mathbf k)>0$ on the Brillouin
zone), with $\epsilon$ the sublattice sign,
$\epsilon T\epsilon=-T$, and real functions $\Theta_\sigma$; let the lower
bands be occupied. At the N\'eel pattern,
\begin{equation}
  |G(\mathbf k)|^2=\frac12\Big[1+\frac{|t(\mathbf k)|^2
  -\Theta_\uparrow\Theta_\downarrow}{E_\uparrow E_\downarrow}\Big],
  \label{eq:massalign}
\end{equation}
with $E_\sigma=(|t|^2+\Theta_\sigma^2)^{1/2}$ and $|t(\mathbf k)|$ the modulus of the off-diagonal element of $T$. The
alignment at the N\'eel pattern is gapped if and only if $\Theta_\uparrow\Theta_\downarrow<0$ at
every zero of $t$.
\end{lemma}

Thus Kane--Mele (opposite masses) is gapped, whereas ionic insulators (equal
masses) have zeros on $t=0$ ($2L-1$ square nodal-line zeros, gapped by a
$4\times4$ pattern, App.~\ref{app:recclass}; honeycomb Dirac points). Outside
this class, equal Chern numbers do not ensure a gap: shifted-SSH
(Proposition~\ref{prop:chiralwinding}, $q_{\rm rel}=0$) has nodes in every
pattern; sampled plane-wave patterns on a sheared hole band suggest nodes,
whereas a certified $4\times4$ pattern keeps $\alpha_L\ge0.12$ for $4\mid L$
(App.~\ref{app:records}).

\begin{proof}[Proof of Lemma~\ref{lem:mass}]
With $\epsilon=\sigma_z$, $T=t_x\sigma_x+t_y\sigma_y$, $|t|^2=t_x^2+t_y^2$, and
$|\langle u|v\rangle|^2=(1+\mathbf n_u\cdot\mathbf n_v)/2$. At $D=\epsilon$,
$G(\mathbf k)=\langle u_h(\mathbf k)|\epsilon u_\uparrow(\mathbf k)\rangle$
with $u_h$ the upper band of $h_\downarrow$. Since
$\epsilon h_\downarrow\epsilon=-T+\Theta_\downarrow\epsilon$, $\epsilon u_h$
and $u_\uparrow$ have Bloch vectors
$-(t_x,t_y,-\Theta_\downarrow)/E_\downarrow$ and
$-(t_x,t_y,\Theta_\uparrow)/E_\uparrow$, yielding Eq.~\eqref{eq:massalign}. By
Cauchy--Schwarz, the bracket vanishes iff $t=0$ and
$\Theta_\uparrow\Theta_\downarrow>0$; compactness of the BZ makes $|G|^2$
uniformly bounded below iff it is zero-free.
\end{proof}

Third, rotating the hole band off $\mathcal O$,
$U_h(t)=e^{itX}D_\varphi U_\uparrow$, costs
$-\log|\det G|^2=t^2Vn+O(t^3)$ ($n=\|(1-P_h)XP_h\|_F^2/V$,
$P_h=D_\varphi P_\uparrow D_\varphi^\dagger$), transmitted to $\kappa$
(Sec.~\ref{sec:kappa}):

\begin{proposition}[Orthogonality cost at second order]
\label{prop:orthcost}
Let $U_h(t)$ be a smooth family with $U_h(0)=D_\varphi U_\uparrow$, and let
$W^{dh}_{xy}(0)>0$. Then
\begin{equation}
  -\log\kappa_{xy}(t)=\tfrac12t^2\,\mathcal V_{xy}+O(t^3),
  \label{eq:orthcost}
\end{equation}
where $\mathcal V_{xy}\ge0$ is the variance of the relative logarithmic
derivative of the hole minors, $\partial_t\log b_{B+y}-\partial_t\log
b_{B+x}$, over backgrounds $B$ with weight $p_{B+x}p_{B+y}$, plus an explicit
term from backgrounds on which that weight vanishes [Eq.~\eqref{eq:Vxy}].
\end{proposition}

Writing $\mathcal V_{xy}=n\,T(r,L)$ separates the input scale $n$ from the
reference response $T$ (sub-extensive $L^\beta$ on ordered, $\log r$ on
non-topological critical, and $O(1)$ on SR references; App.~\ref{app:recvortex}).

\begin{proof}[Proof of Proposition~\ref{prop:orthcost}]
With $X=B+x$, $Y=B+y$ and Eq.~\eqref{eq:pairsums}, set $u_B=a_Xb_Y$,
$v_B=a_Yb_X$, so $|u_B|^2=p_Xq_Y$, $|v_B|^2=p_Yq_X$,
$\langle u,v\rangle=Z_0C^{+-}_{xy}$, and
$\kappa_{xy}=|\langle u,v\rangle|/(\|u\|\|v\|)$. Fixing the gauge of $U_h$,
$b_X(0)=d^Xa_X$ ($d^X=\prod_{x\in X}e^{i\varphi_x}$), so $u(0)/d_y=v(0)/d_x=c$
(nonzero vector $c\neq0$ with $c_B=d^Ba_Xa_Y$). Rescaling $u/d_y=c+t\dot u+O(t^2)$ and
$v/d_x=c+t\dot v+O(t^2)$ preserves $\kappa$, with squared sine
$t^2\|\Pi_c^\perp(\dot u-\dot v)\|^2/\|c\|^2+O(t^3)$, giving
$-\log\kappa=\tfrac12t^2\mathcal V+O(t^3)$,
$\mathcal V=\|\Pi_c^\perp e\|^2/\|c\|^2$,
$e_B=a_X\dot b_Y/d_y-a_Y\dot b_X/d_x$. On $\{c_B\neq0\}$, $e_B=c_B\delta_B$
($\delta_B=\partial_t\log b_Y-\partial_t\log b_X|_{t=0}$); with
$\pi_B=|c_B|^2/\|c\|^2=p_Xp_Y/W^{dh}_{xy}(0)$,
\begin{equation}
  \begin{split}
  \mathcal V_{xy}={}&\langle|\delta|^2\rangle_\pi-|\langle\delta\rangle_\pi|^2\\
  &+\frac{1}{W^{dh}_{xy}(0)}\sum_{B:\,a_X=0\neq a_Y}p_Y|\dot b_X|^2\\
  &+\frac{1}{W^{dh}_{xy}(0)}\sum_{B:\,a_Y=0\neq a_X}p_X|\dot b_Y|^2 .
  \end{split}
  \label{eq:Vxy}
\end{equation}
The last two sums (vanishing reference weight) cannot be omitted in general.
\end{proof}

\begin{result}[Computation; premises (P0)--(P4) of Sec.~\ref{sec:premises}]
\label{res:spin}
\textup{[EFT]}\ (i) \emph{$C=0$.} With no Berry phase, $m_s=1$, so under
premise~(P1) with nonzero single-vortex fugacity, spins are SR for
$\eta_{s,R}>1/4$ (marginal $\eta_{s,R}=1/4$ unresolved); interference never
makes spins critical.
(ii) \emph{Index rule.} For Chern bands, $\psi_X=a_X\overline{b_X}$ is a
holomorphic block of index $c_\uparrow$ times an antiholomorphic block of index
$c_h$. Under~(P2), $c_\uparrow=c_h$ is non-chiral and allows spin criticality
(realized on $\hat{\mathcal O}$ and under the hypotheses of~(iii), including
$\eta_s>2$ with finite susceptibility, or marginal $\eta_s=2$ with
log divergence, at large $p$ in~(iii), whereas non-perturbative shear can
break~(P2) into SR; the sheared hole band's asymptotic spin class is open);
$c_\uparrow\neq c_h$ is chiral and SR under the chiral-spin-liquid disordering
hypothesis of~(P2) (multi-sector stacks evaluated componentwise).
(iii) \emph{Equal Chern numbers off $\mathcal O$.} Assuming full relevant
support, a consistent log-ratio branch $b_X=a_Xe^{\Lambda_X}$, comparable
opposing directed weights $W^{dh}_{xy},W^{dh}_{yx}$, and incoherent-sum baseline
$\eta_A$ ($\eta_A=1$ at $|C|=1$; $1/|C|$ on the Abelian baseline),
$\eta_s=\eta_A+p_I$ and $\eta_d=\eta_A-p_R$, with $p_I,p_R$ the $2\log r$
variance coefficients of $\mathrm{Im},\mathrm{Re}(\Lambda_{B+y}-\Lambda_{B+x})$.
(a) A one-body mismatch ($\mathrm{ran}\,U_h=E\,\mathrm{ran}\,U_\uparrow$,
$E$ diagonal) is sufficient for $p_I=p_R=0$ exactly.
(b) For two LLLs whose complex structures differ by $k$,
$\eta_s=(1-k^2)^{-1/2}$ and $\eta_d=\sqrt{1-k^2}$ on $|k|<1$.
(c) For a generic local-field-class mismatch of size $\delta$ with
$N=\delta N_1+O(\delta^2)$, under the second-moment and cumulant hypotheses
of~(P4) at leading quadratic order
$p_I=p_R=\pi\delta^2 S_{N_1,c}(0)+o(\delta^2)$, with $S_{N_1,c}$ the connected
structure factor of the relative-phase response $N_1$ to the local field.
(iv) \emph{Ordered reference off $\mathcal O$.} For smooth
$U_h(t)=e^{itX}D_\varphi U_\uparrow$ leaving an ordered matched reference with
uniformly positive mismatch density $\inf_L n_L>0$
($n_L=\|(1-P_h)XP_h\|_F^2/V$), Proposition~\ref{prop:orthcost} gives
$-\log\kappa_{xy}(t)=\tfrac12t^2nT(r,L)+O(t^3)$ at fixed volume. Under
deterministic superlogarithmic growth $T_{\rm far}(L)\propto L^\beta$
($\beta>0$; measured $\beta\approx1.05$--$1.21$ under $\mu_0$ on $L\le32$) plus
uniform double-scaling/cumulant control in $t^2T(r,L)\sim O(1)$ (and, for
fixed-$t$ far-tail asymptotics, remainder control ruling out higher-order
crossover terms, matching recurrences, and saturating remainders, together with
directional comparability of $W^{dh}_{xy},W^{dh}_{yx}$), spin order is destroyed
at small $t\neq0$ beyond the crossover scale $\xi\propto t^{-2/\beta}$, without
random-field balance.
(v) \emph{Critical reference without topology.} Under the same fixed-$t$
cumulant-control assumption with $T=\tau\log r$ (or as a double-scaling
crossover prediction when only $t^2T=O(1)$ is controlled), $\eta_s=\eta_d(t)+p$
with $p=\tfrac12n\tau t^2+O(t^3)$ and perturbed defect exponent $\eta_d(t)$.
\end{result}

Thus spins keep only long-range stiffness (in $\mathcal O$) and charge binding
(gapped alignment) from Table~\ref{tab:charge}; off $\mathcal O$, relative
phases shift $\eta_s$ up and $\eta_d$ down by $p$ at leading order, with a
one-body mismatch guaranteeing pinning ($p=0$; cf.\ inter-species shifts in
Ref.~\cite{Sarma2026}).

\begin{proposition}[Gaussian stiffness of the spin weight]
\label{prop:spinstiff}
Let $\det G(\lambda_0)\neq0$ and let
$\Pi=e^{i\Lambda_0}U_\uparrow G(\lambda_0)^{-1}U_h^\dagger$, the oblique
projector onto the phase-rotated up band along the occupied down band
$\mathrm{ran}\,P_\downarrow$. Then, with $\lambda=\lambda_0+\mu$,
\begin{equation}
  \begin{split}
  \log\frac{Q(\lambda)}{Q(\lambda_0)}={}&-2\sum_x\mu_x\,\mathrm{Im}\,\Pi_{xx}\\
  &-\sum_{x,y}\mu_x\mu_y\,\mathrm{Re}\big[\Pi_{xx}\delta_{xy}-\Pi_{xy}\Pi_{yx}\big]
  +O(\mu^3).
  \end{split}
  \label{eq:spinstiff}
\end{equation}
For a matched input and $\lambda_0=\varphi$, $\Pi=D_\varphi P_\uparrow
D_\varphi^\dagger$ is an orthogonal projector, and the quadratic form is the
density cumulant of the up band, as in the charge reading.
\end{proposition}

\begin{proof}[Proof of Proposition~\ref{prop:spinstiff}]
Set $M=\mathrm{diag}(\mu_x)$ and $G_0=G(\lambda_0)$. Then
$G_0^{-1}G(\lambda)=1+X$ with
$X=iG_0^{-1}U_h^\dagger Me^{i\Lambda_0}U_\uparrow-\tfrac12G_0^{-1}U_h^\dagger
M^2e^{i\Lambda_0}U_\uparrow+O(\mu^3)$. Cyclicity gives
$\mathrm{tr}(G_0^{-1}U_h^\dagger Ae^{i\Lambda_0}U_\uparrow)=\mathrm{tr}(A\Pi)$
for diagonal $A$ and $\mathrm{tr}X^2=-\mathrm{tr}(M\Pi M\Pi)+O(\mu^3)$, so
$\log(\det G(\lambda)/\det G_0)=i\sum_x\mu_x\Pi_{xx}-\tfrac12\sum_x\mu_x^2\Pi_{xx}
+\tfrac12\sum_{x,y}\mu_x\mu_y\Pi_{xy}\Pi_{yx}+O(\mu^3)$, whose doubled real
part is Eq.~\eqref{eq:spinstiff}. $\Pi$ is idempotent with range
$e^{i\Lambda_0}\mathrm{ran}\,U_\uparrow$ and kernel $\ker U_h^\dagger$. For
matched inputs, $U_h=D_\varphi U_\uparrow R$ ($R$ unitary,
Theorem~\ref{thm:setbyset}), so at $\lambda_0=\varphi$, $G_0=R^\dagger$,
$\Pi=D_\varphi P_\uparrow D_\varphi^\dagger$, $\mathrm{Im}\,\Pi_{xx}=0$, and
$\Pi_{xx}\delta_{xy}-|\Pi_{xy}|^2$ is the $P_\uparrow$ density cumulant.
\end{proof}

\paragraph*{Exact Jacobi identity for lattice detuning.}
Let $(U_\uparrow(\delta),U_h(\delta))$ detune a matched Chern-$C$ parent
($U_h(0)=D_\varphi U_\uparrow(0)$), with projectors $P_\sigma(\delta)$
($\sigma\in\{u,h\}$) and tangents $D_{\delta,\sigma}:=\partial_\delta P_\sigma|_0$.
On any $N$-site $X$ with $\det U_\sigma[X]\neq0$, set
$\Pi_X^\sigma:=U_\sigma U_\sigma[X]^{-1}R_X$ ($R_X:\mathbb C^V\to\mathbb C^N$).
Replacing $x\in X=B+x$ by $y\notin B+x$ obeys the exact rank-one shift
\begin{equation}
  \Pi_{B+y}^\sigma-\Pi_{B+x}^\sigma
  =\psi_B^\sigma\,e_y^{\rm T}\big(1-\Pi_{B+x}^\sigma\big),
  \qquad\psi_B^\sigma:=\Pi_{B+y}^\sigma e_y ,
  \label{eq:rank1shift}
\end{equation}
with $\psi_B^\sigma\in\mathrm{ran}\,P_\sigma$, $\psi_B^\sigma|_B=0$,
$(\psi_B^\sigma)_y=1$ (both sides kill $\mathrm{ran}\,P_\sigma$ and $e_z$ for
$z\notin B\cup\{x,y\}$, and map $e_y\mapsto\psi_B^\sigma$). In holomorphic
gauge $\dot U_\sigma=D_{\delta,\sigma}U_\sigma$, Jacobi's formula
$\partial_\delta\log\det U_\sigma[X]|_0=\mathrm{tr}(D_{\delta,\sigma}\Pi_X^\sigma)$
gives
\begin{equation}
  \begin{split}
  Y_1&:=\partial_\delta\log\frac{b_{B+y}}{b_{B+x}}\Big|_0
  -\partial_\delta\log\frac{a_{B+y}}{a_{B+x}}\Big|_0\\
  &=\mathrm{tr}\big[(D_\varphi^\dagger D_{\delta,h}D_\varphi-D_{\delta,u})
  (\Pi_{B+y}^u-\Pi_{B+x}^u)\big].
  \end{split}
  \label{eq:Y1jacobi}
\end{equation}
Under~(P2), $\mathrm{ran}\,P_u$ becomes the LLL and $(1-\Pi_{B+x})f(y)$ is the
Lagrange interpolation error on $B\cup\{x\}$: $n=1$ ($a^\dagger$) gives the
$B$-independent shift $\frac{1}{\sqrt2}(\bar y-\bar x)$ ($p=0$), while $n=2$
yields $((1-\Pi_{B+x})(a^\dagger)^2\psi_B)(y)=\Lambda^{(2)}_{B+y}-\Lambda^{(2)}_{B+x}$
with $\Lambda^{(2)}_Z=\tfrac12\sum_{i\in Z}(E_i^2-4\sum_{k\neq i}(z_i-z_k)^{-2})$.
Writing $N=\delta N_1+O(\delta^2)$ and separating the bulk local-field
shift from the endpoint and higher-order remainder gives
$Y_1=\sum_{j\in B}g_jN_{1,j}+Y_{1,\rm end}$; assuming under~(P2)--(P4)
that $Y_{1,\rm end}$ contributes $o(\log r)$ to the covariance matrix of
$(\mathrm{Re}\,Y_1,\mathrm{Im}\,Y_1)$ and that higher cumulants of $Y$
contribute $o(\log r)$ to the log-moment and characteristic functions in
Eq.~\eqref{eq:YA} yields
$p_R=p_I=\pi\delta^2 S_{N_1,c}(0)+o(\delta^2)$, where $S_{N_1,c}(0)$ is the
zero-momentum connected structure factor of $N_1$
(Eqs.~\eqref{eq:rank1shift}--\eqref{eq:Y1jacobi} and the exact LLL $n=1,2$
identities hold algebraically).

\paragraph*{Computations behind Results~\ref{res:charge} and~\ref{res:spin}.}
These derivations rely on premises (P0)--(P4) of Sec.~\ref{sec:premises}.

\emph{Result~\ref{res:charge}(i)--(ii).} Under~(P0) with
$S(\mathbf q)\simeq K_a|\mathbf q|^a$,
$-\log\langle e^{i(\theta_x-\theta_y)}\rangle=\int\frac{d^2q}{(2\pi)^2}
(1-\cos\mathbf q\cdot\mathbf r)/S(\mathbf q)$ converges as $r\to\infty$ for
$a<2$, and a vortex ($|\theta_{\mathbf q}|^2\propto q^{-4}$) costs
$\int d^2q\,q^{a-4}\propto L^{2-a}$ (why~(P0) holds on the 2D nested Fermi sea
yet fails at $O(\theta^4)$ on $m=1$ gapped bands,
Sec.~\ref{subsec:m_and_sheared}, and on $Q(\lambda)$ in Row~8 remains open).
Under~(P1), a dyon $(e,m)$ has $h,\bar h=\tfrac12(e/\sqrt{4\pi K}\pm m\sqrt{\pi K})^2$;
a unit Chern vortex has $m=1$ and $e=C$ (St\v{r}eda), so holomorphy~(P2)
($\bar h=0$ for $C>0$, $h=0$ for $C<0$) fixes $K=|C|/(2\pi)$ and $\eta=1/|C|$
(dyons screen the stiffer bare field $\eta_G\le1/|C|$ to this fixed point).

\emph{Result~\ref{res:charge}(iii).}
$W^{dh}(x,y)=\sum_B|a_\uparrow(x,B)\tilde a_h(y,B)|^2$ (similarly $W^{dh}(y,x)$)
is the norm of a product of two Chern-$C$ factors. Under~(P2)--(P3), a
gauge-fundamental block of dimension $h_g$ with screened coset yields
$\eta=4h_g$: $h_g=3/[4(|C|+2)]$ on a single active $SU(2)_{|C|}$ sector under
criterion~M (excluding disconnected multi-layer stacks, e.g.\ independent $C=1$
layers with $\eta=1$; generic projected $|C|=2$ states can depart from pure
$SU(2)_2$~\cite{ZhangQi2014}, and $|C|=2$ spin-nematic channels are studied in
Ref.~\cite{WangSeifertStarykhBalents2026}), versus $h_g=1/(4|C|)$ for Abelian
$U(1)$.

\emph{Result~\ref{res:charge}(iv) and Result~\ref{res:spin}(i)--(ii).}
Under~(P1), a charge vortex has fugacity $ye^{i\mathbf k\cdot\mathbf a}$;
multiplet summation cancels unless $m\mathbf k\in\Lambda^*$, leaving an
$m$-vortex composite of dimension $m^2/(2\eta)$ (irrelevant iff
$m^2/(2\eta)>2$, with $S_1$ and zero thresholds from
Proposition~\ref{prop:pinch} and Result~\ref{res:scaling}). By
Proposition~\ref{prop:noberry}, spin vortices have $\mathbf k=0$, $m_s=1$
(relevant for $1/(2\eta_s)<2$). Under~(P2), $\psi_X=a_X\overline{b_X}$ is
non-chiral iff $c_\uparrow=c_h$ (allowing algebraic decay, including
$\eta_s\ge2$, unless non-perturbative shear breaks~(P2)).

\emph{Result~\ref{res:spin}(iii).} On $p_{B+x}q_{B+x}p_{B+y}q_{B+y}>0$, set
$\Lambda_X=\log(b_X/a_X)$, $Y_B=\Lambda_{B+y}-\Lambda_{B+x}$, and
$\mu_A(B)\propto\sqrt{p_{B+x}q_{B+x}p_{B+y}q_{B+y}}$ of mass $Z_0A_{xy}$
(Sec.~\ref{sec:kappa}). Then (with $=$ on full support and $\ge$ in the first
two lines in general)
\begin{gather}
  \frac{W^{dh}_{xy}}{Z_0}=A_{xy}\langle e^{\mathrm{Re}Y}\rangle_A,\qquad
  \frac{W^{dh}_{yx}}{Z_0}=A_{xy}\langle e^{-\mathrm{Re}Y}\rangle_A,
  \nonumber\\
  C^{+-}_{xy}=A_{xy}\langle e^{-i\,\mathrm{Im}Y}\rangle_A ,
  \label{eq:YA}
\end{gather}
so $\kappa^{\rm phase}=|\langle e^{-i\mathrm{Im}Y}\rangle_A|$ and
$\kappa^{\rm mod}\le(\langle e^{\mathrm{Re}Y}\rangle_A\langle e^{-\mathrm{Re}Y}\rangle_A)^{-1/2}$
(equality on full support, $A_{xy}>0$). Under~(P4) at $|C|=1$, $\mu_A$ is a
Gaussian screening plasma with $S(\mathbf q)=q^2/c(\theta_{\mathbf q})$
($c=c_a+c_b$), giving $A_{xy}\propto r^{-\eta_A}$ with
$\eta_A=\langle c\rangle_\theta/(8\pi)=1$ ($1/|C|$ on the Abelian baseline).
Under~(P4)'s Gaussian-cumulant control (exact for linear density functionals
in~(b), and assumed at $o(\log r)$ for nonlinear local fields in~(c)),
Eq.~\eqref{eq:YA} gives
$\sqrt{W^{dh}_{xy}W^{dh}_{yx}}\propto A_{xy}e^{\frac12\mathrm{Var}\,\mathrm{Re}Y+o(\log r)}$
and $|C^{+-}_{xy}|\propto A_{xy}e^{-\frac12\mathrm{Var}\,\mathrm{Im}Y+o(\log r)}$,
so under directional comparability of $W^{dh}_{xy}$ and $W^{dh}_{yx}$,
$\mathrm{Var}=2p\log r+o(\log r)$ yields $\eta_d=\eta_A-p_R$ and
$\eta_s=\eta_A+p_I$ ($1-p_R$ and $1+p_I$ at $|C|=1$).
(a)~If $\mathrm{ran}\,U_h=E\,\mathrm{ran}\,U_\uparrow$, then $b_X=c\,e^Xa_X$,
$Y_B=\log(e_y/e_x)$, and $\kappa\equiv1$ (Proposition~\ref{prop:kappa}).
(b)~For filled LLLs in $z$ and $w=(z+k\bar z)/\sqrt{1-k^2}$ ($0\le k<1$,
$\ell_B=1$), $(w_y-w_u)/(y-u)=(1+ke^{-2i\phi})/\sqrt{1-k^2}$ gives
$Y_B=\sum_{u\in B}[h(\phi_{yu})-h(\phi_{xu})]+\text{const}$,
$h(\phi)=\log(1+ke^{-2i\phi})$. Fourier transforms of $\mathrm{Im}\,h$,
$\mathrm{Re}\,h$ are $(4\pi/q^2)s(\theta_{\mathbf q})$,
$-(4\pi/q^2)c_k(\theta_{\mathbf q})$ with
$s(\theta)=k\sin2\theta/(1-2k\cos2\theta+k^2)$ and
$c_k(\theta)=(k\cos2\theta-k^2)/(1-2k\cos2\theta+k^2)$. With $c_a=4\pi$,
$c_b=4\pi/\lambda(\theta)$,
$\lambda(\theta)=\cos^2\theta/\lambda_0+\lambda_0\sin^2\theta$,
$\lambda_0=(1+k)/(1-k)$, residue integrals yield
$p_I=\frac1\pi\int_0^{2\pi}\frac{s^2\lambda}{1+\lambda}\,d\theta=(1-k^2)^{-1/2}-1$
and $p_R=\frac1\pi\int_0^{2\pi}\frac{c_k^2\lambda}{1+\lambda}\,d\theta=1-\sqrt{1-k^2}$,
hence $\eta_s=(1-k^2)^{-1/2}$ and $\eta_d=\sqrt{1-k^2}$ (both $1\pm k^2/2+O(k^4)$).
(c)~Putting each particle of $b$ in cyclotron state $\chi=\sum_nc_n|n\rangle$
with $a_i^\dagger a=E_ia/\sqrt2$, $E_i=\bar z_i-2\sum_{k\neq i}(z_i-z_k)^{-1}$,
gives $\Lambda=\sum_iP(E_i,\partial E_i,\dots)$ at linear order in $c_n/c_0$.
Moving $x\to y$ shifts $E_j$ ($j\in B$) by $-2g_j$
($g_j=(z_j-y)^{-1}-(z_j-x)^{-1}$), yielding $Y=\sum_{j\in B}g_jN_j+Y_{\rm end}$
with $N=-2\partial\Lambda/\partial E$ and endpoint plus higher-order
remainder $Y_{\rm end}$. Passing to the centered fluctuations
$Y_c:=Y-\langle Y\rangle_A$, $N_{j,c}:=N_j-\langle N_j\rangle_A$, and centered
bulk sum $B:=(\sum_{j\in B}g_jN_j)_c$ (with $B_1:=(\sum_{j\in B}g_jN_{1,j})_c$
at $N=\delta N_1+O(\delta^2)$) under~(P4),
$Y_{{\rm end},c}$ contributes $o(\log r)$ to the covariance matrix of
$(\mathrm{Re}\,Y,\mathrm{Im}\,Y)$ and higher cumulants of $Y$ contribute
$o(\log r)$ to $\log\langle e^{\pm\mathrm{Re}\,Y}\rangle_A$ and
$\log|\langle e^{-i\,\mathrm{Im}\,Y}\rangle_A|$. In the rotationally invariant
continuum LLL, $gN_c$ has angular momentum $\le-1$, so
$\mathrm{Re}\langle B^2\rangle_A=o(\log r)$ and
$\langle|B|^2\rangle_A=4\pi S_{N,c}(0)\log r+o(\log r)$; under~(P4), this
isotropic connected covariance holds for nonlinear local fields and lattice
detunings as well ($\mathrm{Re}\langle B_1^2\rangle_A=o(\log r)$ and
$\langle|B_1|^2\rangle_A=4\pi S_{N_1,c}(0)\log r+o(\log r)$), giving
$\mathrm{Var}\,\mathrm{Re}Y=\mathrm{Var}\,\mathrm{Im}Y$ at $\log r$ order
and, at leading quadratic order, $p_I=p_R=\pi S_{N,c}(0)$ (continuum LLL
formula under~(P4), consistent with the fourth-order squeeze asymmetry above;
on lattices $p$ is measured by VMC and estimated by $p_{\rm scr}$ below). One-body mismatches
(including displaced orbits, where $Y_c\equiv0$) have $p=0$; a squeeze ($n=2$)
gives $N=kE$, $p=k^2/2+O(k^4)$; a $C_3$ admixture $c_0|0\rangle+c_3|3\rangle$
gives $p=\tfrac32|c_3/c_0|^2+o(|c_3/c_0|^2)$ via $S_{M,c}(0)=4\bar\rho$ for
$M=E^2-4f$, $f_i=\sum_{k\neq i}(z_i-z_k)^{-2}$ at coupling $4$ (under~(P4)'s
second-moment and cumulant hypotheses for nonlinear local fields $M$, with
$S_{M,c}(0)=4\bar\rho$ MC-checked to $N=400$); for a generic lattice detuning
$\delta$ with $N=\delta N_1+O(\delta^2)$, leading quadratic order under~(P4)
gives $p_I=p_R=\pi\delta^2 S_{N_1,c}(0)+o(\delta^2)$.

\emph{Result~\ref{res:spin}(iv)--(v) and Row~8.}
By Proposition~\ref{prop:orthcost},
$-\log\kappa_{xy}(t)=\tfrac12t^2nT(r,L)+O(t^3)$ at fixed $r,L$; under uniform
cumulant control, $T=\tau\log r$ yields $p=\tfrac12n\tau t^2+O(t^3)$.
On the rotated $t'_\uparrow=-t'_\downarrow=0.3$ square metal
(App.~\ref{app:recclass}: $U_h(t)=e^{itA}\epsilon U_\uparrow$,
$A|_{(\mathbf k,\mathbf k+\mathbf Q)}=+2\sin k_x\,\sigma_y$ in
$(|\mathbf k\rangle,|\mathbf k+\mathbf Q\rangle)$, $\mathbf Q=(\pi,\pi)$),
$\Pi(\varphi_{\rm Neel})$ decomposes into $2\times2$ blocks: $I$ (doubly
occupied), $0$ (doubly empty), and
$\Pi(\mathbf k)=\bigl(\begin{smallmatrix}1&+\tan(2t\sin k_x)\\0&0\end{smallmatrix}\bigr)$
in $(|\mathbf k+\mathbf Q\rangle,|\mathbf k\rangle)$ on $\mathbf k\in F$,
$\mathbf k+\mathbf Q\notin F$. Hence $\mathrm{Im}\,\Pi_{xx}\equiv0$ while
Proposition~\ref{prop:spinstiff} gives linear $S^{(s)}(\mathbf q)\propto|\mathbf q|$
($S^{(s)}/|\mathbf q|\approx0.260$ at $L=128$; App.~\ref{app:recvortex}).
Thus~(P0) on $Q(\varphi_{\rm Neel}+\mu)$ falsely predicts spin order, failing
because Eq.~\eqref{eq:YA} sums oscillatory phases over extended hole states.
Replacing Imry--Ma, Proposition~\ref{prop:orthcost} and
Eq.~\eqref{eq:rank1shift} give
$\delta_B=-i\langle\hat\zeta_B,A\hat\varphi_B\rangle/[\overline{\hat\zeta_B(y)}
\hat\varphi_B(y)]$ ($\hat\varphi_B\in\mathrm{ran}\,P_\uparrow$, $\hat\varphi_B|_B=0$;
$\hat\zeta_B\in\mathrm{ran}(1-P_\uparrow)$, $\hat\zeta_B|_{(B\cup\{x,y\})^c}=0$).
The two-sided $\mu_0$ estimator for Eq.~\eqref{eq:Vxy} (App.~\ref{app:recvortex})
finds sub-extensive scaling on $L=8$--$32$: $T((1,0),L)\propto L^{0.29(5)}$ and
$T_{\rm far}(L)\propto L^\beta$ with $\beta=1.05(6)$ ($1.17$--$1.21$ on
$L=12$--$32$), as numerator $\propto L^{-2.0}$ while N\'eel stiffening under
$\mu_0\propto|\det|^4$ holds $|\hat\varphi_B(y)|^2|\hat\zeta_B(y)|^2\propto L^{-3.11}$
(vs $L^{-3.8}$ in the free DPP). Extrapolating Eq.~\eqref{eq:orthcost} to
$t^2T\sim O(1)$ predicts $\xi\propto t^{-2/\beta}\approx t^{-1.7\text{--}1.9}$,
matching the observed collapse $a\approx1.71$ (excluding $a=1$).

\subsection{Level 2 --- Dirac inputs: logarithmic stiffness, \texorpdfstring{$1/N$}{1/N} irrelevance, and \texorpdfstring{$N=2$}{N=2} strong coupling}
\label{subsec:diracmc}

\paragraph*{Exact $SU(N)$ slice-gauge frame.}
Take $N$ even flavours ($N/2$ per site) sharing a real bipartite chiral
projector $P$ ($\overline P=P$, $\epsilon P\epsilon=1-P$, $\epsilon_x=\pm1$,
e.g.\ $\pi$-flux or graphene at $t_2=M=0$). Writing
$\delta_{n_x,N/2}=\int\frac{d\theta_x}{2\pi}e^{i\theta_x(n_x-N/2)}$ yields
\begin{gather}
  Z_N=\int\!\mathcal D\theta\,\widetilde D(\theta)^N,\nonumber\\
  \widetilde D(\theta):=e^{-\frac i2\sum_x\theta_x}\det\big(1+P(e^{i\Theta}-1)\big)\in\mathbb R,
  \label{eq:Dtilde}
\end{gather}
as $P=\overline P$ and $\epsilon P\epsilon=1-P$ give
$D(-\theta)=e^{-i\sum\theta}D(\theta)=\overline{D(\theta)}$. Hence
$\log\widetilde D(\theta)=-\tfrac12\theta^{\rm T}S_{\rm free}\theta+O(\theta^4)$
has no odd cumulants and propagator $(NS_{\rm free})^+$ ($N=2$ recovers
$w=\widetilde D^2\ge0$). With $K(\theta)=(1+P(e^{i\Theta}-1))^{-1}Pe^{i\Theta}$,
the $SU(N)$ adjoint correlator ($a\ne b$, $i\ne j$) is
\begin{equation}
  C_{\rm adj}(i,j):=\langle n^a_in^a_j\rangle-\langle n^a_in^b_j\rangle
  =-\big\langle K_{ij}(\theta)K_{ji}(\theta)\big\rangle_{\widetilde D^N}.
  \label{eq:CadjKK}
\end{equation}
\emph{Only at $N=2$}, where $(P,P)\in\mathcal O$ at the N\'eel pattern via
$1-P=\epsilon P\epsilon$, does the charge--spin identity lock the bilinear to
the vertex:
\begin{equation}
  \begin{split}
  \langle S^+_iS^-_j\rangle_\Psi
  &=\epsilon_i\epsilon_j\big\langle e^{i(\theta_j-\theta_i)}\big\rangle_w\\
  &=-\big\langle K_{ij}(\theta)K_{ji}(\theta)\big\rangle_w
  \qquad(N=2\text{ only}).
  \end{split}
  \label{eq:N2lock}
\end{equation}

\paragraph*{Equal-time Dirac stiffness and $O(1/N)$ flow (computed).}
For a half-filled two-band bipartite Dirac sea with $n_c$ isotropic cones and
$A_{\rm cell}=2A_{\rm site}$, expanding
$P(\mathbf k)=\tfrac12(I+\hat{\mathbf d}(\mathbf k)\cdot\boldsymbol\sigma)$
near each cone ($q\ll k\ll\Lambda$) gives
$|\Delta\hat{\mathbf d}|^2\simeq q^2\sin^2(\theta_k-\theta_q)/k^2$ (or
$\int d\omega\,\Pi_{00}(\omega,\mathbf q)$), yielding
\begin{equation}
  S_{\rm free}(\mathbf q)
  =\frac{n_c A_{\rm site}}{16\pi}\,q^2\ln\frac{\Lambda}{q}+O(q^2),
  \label{eq:SfreeDirac}
\end{equation}
so for $n_c=2$ ($\pi$-flux, honeycomb; FFT-checked to $L=512$,
App.~\ref{app:recvortex}), $S_{\rm free}(\mathbf q)/(A_{\rm site}q^2)=\tfrac{1}{8\pi}(\ln(1/q)+c')$
and the Gaussian exponent runs logarithmically to zero:
\begin{equation}
  \eta_\theta(\ell)=\frac{4}{N(\ln\ell+c)}\qquad(n_c=2).
  \label{eq:etatheta}
\end{equation}
Expanding $K(\theta)=(1+P(e^{i\Theta}-1))^{-1}Pe^{i\Theta}$ to $O(\theta^2)$ in
Eq.~\eqref{eq:CadjKK} and contracting $\langle\theta_x\theta_y\rangle=(NS_{\rm free})^+_{xy}$
produces the logarithmic variance
$\tfrac12\langle(\theta_r-\theta_0)^2\rangle=\frac{4}{N}\ln(\ln r+c)+O(1)$
(integrating Eq.~\eqref{eq:etatheta}) in the vertex. On opposite sublattices,
bipartite chirality ($P_{ii}=Q_{jj}=\tfrac12$, $P_{ix}Q_{xj}=0$ for $x\neq i,j$)
reduces the first-order term to $K^{(1)}_{ij}=i(P\Theta Q)_{ij}=\tfrac{i}{2}(\theta_j-\theta_i)P_{ij}$,
so $K^{(1)}_{ij}K^{(1)}_{ji}=+\tfrac14(\theta_j-\theta_i)^2P_{ij}P_{ji}$
contributes $+\tfrac14\langle(\theta_r-\theta_0)^2\rangle=+\frac{2}{N}\ln(\ln r+c)$
while the second-order term $K^{(2)}=-\tfrac12P\Theta^2Q+P\Theta P\Theta Q$
reduces on opposite sublattices ($i\in A,j\in B$, using
$P_{AB}P_{BA}P_{AB}=\tfrac14P_{AB}$) to
$K^{(2)}_{ij}=-\sum_{x\in B,y\in A}P_{ix}P_{xy}P_{yj}(\theta_x\theta_y-\theta_i\theta_j)$,
so contracting $\langle\theta_x\theta_y\rangle=C(0)-\tfrac12D(x-y)$ with
$D(r)=\langle(\theta_r-\theta_0)^2\rangle=\frac{8}{N}\ln(\ln r+c)+O(1)$ gives
$\mathbb E[K^{(2)}_{ij}]=\tfrac12\sum_{x\in B,y\in A}P_{ix}P_{xy}P_{yj}[D(x-y)-D(i-j)]$.
Assuming that along non-nodal separations this signed convolution remains
subleading, $2\mathbb E[K^{(2)}_{ij}P_{ji}]/P_{ij}^2=o(\ln\ln r)$ (consistent
with the $O(1/N)$ evaluation through $L\le96$), the first-order term gives at
$O(1/N)$
\begin{gather}
  \langle e^{i(\theta_r-\theta_0)}\rangle\propto(\ln r+c)^{-4/N},\nonumber\\
  C_{\rm Neel}(r)\propto r^{-4}(\ln r+c)^{2/N}
  \qquad(N\to\infty),
  \label{eq:Dirac1N}
\end{gather}
yielding no $O(1/N)$ anomalous dimension ($\Delta_{\rm proj}(N)=2+O(N^{-2})$,
unlike $\mathrm{QED}_3$'s $\Delta_{\rm adj}=2-\frac{32}{3\pi^2N}+O(N^{-2})$),
consistent with $O(1/N)$ ($L\le96$) and $N=4,6$ MC ($L\le32$;
App.~\ref{app:recvortex}); all-orders persistence is open. At $N=2$,
Eq.~\eqref{eq:N2lock} forces identical vertex and bilinear asymptotics, ruling
out both weak-coupling forms~\eqref{eq:Dirac1N} simultaneously
($(\ln r)^{-2}\not\propto r^{-4}\ln r$) and pointing to a strongly coupled
fixed point with common $0<\Delta<2$ (MC: $\eta=2\Delta\approx1.6$--$1.9$;
self-consistent closure: $\Delta_{\rm closure}=1$).

\subsection{Two-LLL \texorpdfstring{$O(k^4)$}{O(k4)} asymmetry and detuned Kane--Mele shift}
\label{subsec:mb_jacobi}

\paragraph*{Two-LLL $O(k^4)$ asymmetry and detuned Kane--Mele shift.}
Expanding Result~\ref{res:spin}(iii)(b) to $O(k^4)$ gives
\begin{gather}
  \eta_s(k)=1+\frac12k^2+\frac38k^4+O(k^6),\nonumber\\
  \eta_d(k)=1-\frac12k^2-\frac18k^4+O(k^6),
  \label{eq:lllO4}
\end{gather}
with $\Delta\eta_s/|\Delta\eta_d|=(1-k^2)^{-1/2}>1$ and
$\Delta\eta_s+\Delta\eta_d=\tfrac14k^4+O(k^6)>0$, consistent with detuned
Kane--Mele at quadratic order (with fourth-order asymmetry unresolved on finite
tori; App.~\ref{app:recchi}). For symmetric Kane--Mele detuning
$t_{2\uparrow,\downarrow}=t_2\mp\delta/2$ ($t_2=0.25$), let
$S_{ab}^{(\rm ch)}(\mathbf q)$, $S_{ab}^{(\rm sp)}(\mathbf q)$ ($a,b\in\{A,B\}$)
be the sublattice stiffnesses of $P_\uparrow,P_\downarrow$ and
$\Pi(\mathbf k)=P_1P_2/\mathrm{tr}(P_1P_2)$
($P_1=D_\varphi P_\uparrow D_\varphi^\dagger$, $P_2=P_h$;
Proposition~\ref{prop:spinstiff}). Integrating out the optical mode
$\theta_-=(\theta_A-\theta_B)/2$ via $K_{\rm rel}=K_{++}-K_{+-}K_{--}^{-1}K_{-+}$
softens $\eta_G^{\rm bare}=0.6787$ to $\eta_G^{\rm rel}=0.9336$ ($K_0^{\rm rel}=0.1705$)
at $\delta=0$, and at $O(\delta^2)$ gives $\Delta\eta_G^{(\rm ch)}/\delta^2=-0.881$,
$\Delta\eta_G^{(\rm sp)}/\delta^2=+1.226$, $p_{\rm relax}/\delta^2=+1.053$;
adding $\pm\delta K^{\rm rel}$ to $K_{\rm fixed}=1/(2\pi)$ yields
$p_{\rm scr}/\delta^2=2\pi\delta K^{\rm rel}/\delta^2=+1.209$ ($\sim71\%$ of
the $L=16$ MC mean $1.710(15)$, with dyon screening canceling the symmetric
curvature $+0.172\delta^2\to\Delta\eta_A/\delta^2=0.00(2)$;
App.~\ref{app:recchi}).

\subsection{Pre-projection Berry-phase indicator, sheared hole band, and the \texorpdfstring{$m\le2$}{m<=2} window}
\label{subsec:m_and_sheared}

\paragraph*{Spectrally flattened $C_p$ disk-projector indicator.}
For a gapped 2D $C=0$ input symmetric under $C_p$ rotation $R_{2\pi/p}$
($p\in\{2,3,4\}$) about $x_0$, let $D$ be a $C_p$-symmetric disk ($R\gg\xi_{\rm band}$)
whose restricted projector $\chi_DP_\sigma\chi_D$ is spectrally separated from
$\tfrac12$ (no boundary modes pinned at $\nu=\tfrac12$), with occupied counts
$N^\sigma_{\rm occ}(D)=\#\{\lambda\in\mathrm{spec}(\chi_DP_\sigma\chi_D):\lambda>\tfrac12\}$.
The spectrally flattened projector
$\Pi_{D,\sigma}=\mathbf 1_{(\frac12,1]}(\chi_DP_\sigma\chi_D)$ defines an
$R_{2\pi/p}$-invariant fixed-number state; since
$\theta(R_{2\pi/p}x-R_{2\pi/p}a)=\theta(x-a)+2\pi/p$,
$w_{\Pi_D}(R_{2\pi/p}a)=\exp[i\frac{2\pi}{p}(N^\uparrow_{\rm occ}(D)
+N^\downarrow_{\rm occ}(D)-|D|)]w_{\Pi_D}(a)$ up to $O(e^{-R/\xi_{\rm band}})$
torus tails, proving Eq.~\eqref{eq:m_indicator} for $\Pi_D$. This exact
rotation law does \emph{not} hold automatically on unflattened cuts with
boundary eigenvalues at or near $\tfrac12$: on a periodic $C=0$ bond-$C_2$
shifted-SSH stack whose symmetric cut bisects boundary dimers, dropping the two
exact $\nu=\tfrac12$ modes per row makes the strict $\nu>\tfrac12$ flattened
disk return $-1$ ($m=2$) at every radius $R$, whereas both the unflattened disk
ratio and the intact-dimer bulk multiplier equal $+1$ ($m=1$)---a constant
$O(1)$ ($\pi$) discrepancy. Accordingly, Eq.~\eqref{eq:m_indicator} requires
either intact-cell symmetric cuts without cut dimers or a verified spectral gap
of $\chi_DP_\sigma\chi_D$ around $\tfrac12$, and identifying the resulting
flattened-disk rotation charge with the bulk vortex multiplicity $m$ serves as
an EFT/diagnostic premise under~(P1). Torus projectors with verified spectral
gaps around $\tfrac12$ give $m=4$ (square ionic, site centre), $m=3$ (honeycomb
ionic, site centre, $R=1.25$), and $m=1$ (2D dimerized square, $C_2$ bond
centre, $|D|$ even).

\paragraph*{Tilt-to-balanced-saddle step.}
When $\langle n_x-1\rangle_\Phi=P_{\uparrow,xx}+P_{\downarrow,xx}-1\neq0$,
expanding $\Gamma(\theta)$ at $\theta=0$ gives imaginary drift
$-i\sum_x\theta_x\langle n_x-1\rangle_\Phi$ and suppressed $K_G^{\rm bare}$
($\sim\Delta_{\rm ion}^{-2}$). By Theorem~\ref{thm:tiltverdicts}, uniformly
bounded real tilts $\Phi(\mu)\propto e^{\sum_x\mu_x(n_x-1)}\Phi$
($U_\sigma\mapsto e^\mu U_\sigma$, $\theta\to\theta-2i\mu$ in
Eq.~\eqref{eq:Zfield}) preserve $\Psi$ and all endpoint classes. Minimizing the
convex functional
$F_{\rm tilt}(\mu)=\tfrac12\sum_\sigma\log\det(U_\sigma^\dagger e^{2\mu}U_\sigma)-\sum_x\mu_x$
(gradient $\langle n_x-1\rangle_{\Phi(\mu)}$, Hessian
$2C_{nn}(\Phi(\mu))\succeq0$) maximizes $Z_0(\mu)=Z_0(0)e^{-2F_{\rm tilt}(\mu)}$.
By Theorem~\ref{thm:tiltrelint} (App.~\ref{app:classification}), a finite
balanced saddle $\langle n_x\rangle_{\Phi(\mu^\star)}=1$ exists \emph{iff}
$\mathbf 0\in\mathrm{relint}\,\mathcal P_\Phi$
($\mathrm{relint}\,\mathcal B(U_\uparrow)\cap\mathrm{relint}\,\mathcal B(U_h)\neq\emptyset$),
unique modulo $\mathcal V_\Phi^\perp$; boundary inputs (e.g.\
$U_\uparrow=(1,1)^{\rm T}/\sqrt2$, $U_\downarrow=(1,0)^{\rm T}$;
separating rank cut $S=\{2\}$, Ref.~\cite{Petrica2026ComplexityCircuits}) lack a finite minimizer, and uniform boundedness of
$\mu^\star$ in $L$ is checked separately. On $L=16$ square ionic
($\Delta_{\rm ion}=1,4$), $\eta_G^{\rm bare}=1.135,6.782$ collapse to
$\eta_G^{\rm tilted}=0.326,0.371$ (matching $L\le16$ VMC
$\eta_{\rm eff}\approx0.24$--$0.48$); on $L=6$ honeycomb ($\Delta_{\rm ion}=1$),
$\eta_G^{\rm bare}=1.879\to\eta_G^{\rm tilted}=0.902<9/4$ (App.~\ref{app:recvortex}).

\paragraph*{Sheared hole band: Parseval bound and spin stiffness.}
For the sheared hole band ($c_\uparrow=c_h=-1$, alignment gap $\alpha_L\ge0.12$
for $4\mid L$ certified via Lem.~\ref{lem:lipschitz_ca} and
Table~\ref{tab:ca_certs} in App.~\ref{app:records}, placing it in
$\mathfrak S_2$ conditional on all-size exclusion of $\hat{\mathcal O}$ and
$\hat{\mathcal O}^*$, checked at finite sizes), let $A_{ab}(\mathbf q)$
($a,b\in\{0,1\}$) be the $2\times2$ sublattice spin-structure-factor matrix,
$S^*(\mathbf q)=\max_{|v_0|=|v_1|=1}\mathbf v^\dagger A(\mathbf q)\mathbf v$,
and $S_{4\times4}$ the $4\times4$-subgrid structure factor. Sublattice inversion
gives $A_{00}(\mathbf q)=A_{11}(\mathbf q)$ (to $5.6\times10^{-17}$ on $2\times4$),
so $S^*(\mathbf q)=2\lambda_{\max}(A(\mathbf q))$ and Parseval yields
$S_{4\times4}\le S^*$ ($4\mid L$). Direct MC gives flat
$S_{4\times4}\approx0.90$--$0.95$ through $L=20$ (past the $L\approx18$ gap
crossover; $|C^{+-}(d)|\le0.007$ at $d=1$; App.~\ref{app:records}).
Evaluating the $2\times2$ spin-stiffness tensor $K$ of the Hessian
$2\,\mathrm{Re}[\Pi_{xx}\delta_{xy}-\Pi_{xy}\Pi_{yx}]$
(Proposition~\ref{prop:spinstiff}, using $\eta_G^{(s)}=(2\pi\sqrt{\det K})^{-1}$
in the physical-position $4\times4$-supercell Bloch basis of
App.~\ref{app:records}) at the $4\times4$ local maximum of $Q(\lambda)$
($\gamma=-\log Q/V=0.3144$ at $L=12$, $0.3176$ at $L=16$, no negative Hessian
modes, smallest nonzero Hessian eigenvalue $0.00105$ at $L=16$) reveals an
ultra-soft Schur-relaxed mode ($K_{\min}=0.0178$ at $L=16$): consistent with
$K_{\rm eff}=K_{aa}-K_{ao}K_{oo}^{+}K_{oa}\preceq K_{aa}$, Schur relaxation
increases the spin exponent from bare physical-gauge $\eta_G^{(s)}=1.01$ to
$\eta_G^{(s),{\rm rel}}=2.41$ at $L=12$ and from $1.02$ to $3.54$ at $L=16$
(exceeding~$2$; cf.\ Kane--Mele cell-basis bare $0.686$ to Schur-relaxed
$0.915$ at $L=16$, physical-position $0.9493$, continuum $0.6787\to0.9336$). Flat $S_{4\times4}$ and
$\eta_G^{(s),{\rm rel}}>2$ fit either algebraic decay with $\eta_s\ge2$ or
shear-induced~(P2) breakdown into SR, leaving the asymptotic spin class
\emph{open}.

\paragraph*{The $m\le2$ window and 2D Conjecture~\ref{conj:w1}.}
On exact-Fock-gated 2D models (App.~\ref{app:recvortex}), isotropic $m=1$
$C_2$-symmetric $C=0$ inputs in $\mathcal O$ tuned to $\eta_G=0.115<\tfrac14$
cross over to SR for $L\ge4$--$5\xi_P$ ($LW_{\rm far}$ drops $5.2\sigma$,
$L=16\to24$; $W_{\rm MC}$ falls $24\times$ below $W_{\rm Gauss}$ at
$\eta_G=0.155$): $O(\theta^4)$ cumulants break~(P0) beyond $\xi_P$ and
renormalize $K_R<K_G$ ($\eta_R>\tfrac14$), supporting Conjecture~\ref{conj:w1}
in 2D. Across three $m=2$ families ($L=6$--$16$; App.~\ref{app:recvortex}), the
KT transition ($\eta_R^*=1$) sits at non-universal bare values
$\eta_G^*\in[0.51,0.80]<1$.

\subsection{Sharpened QWZ bilayer Bernstein certificate and fixed-gap projection-driven barriers}
\label{app:round123_vortices}

\begin{proposition}[Exact Bernstein QWZ bilayer certificate at $M=1, t_\perp\ge1.53$ \textup{[CA]}]
\label{prop:qwz_153}
For the matched Qi--Wu--Zhang bilayer $(P(t_\perp),\openone-P(t_\perp))$ of
Prop.~\ref{prop:bilayer} at mass $M=1$ [$m(\mathbf k)=1+\cos k_x+\cos k_y$,
$E(\mathbf k)^2=\sin^2k_x+\sin^2k_y+m(\mathbf k)^2=1+2(1+\cos k_x)(1+\cos k_y)$],
define the tilted overlap ratio
$f_a(t_\perp;\mathbf k)\equiv[t_\perp+a\,m(\mathbf k)]/\sqrt{t_\perp^2+E(\mathbf k)^2}$.
Then:
(i)~for every $t_\perp>\sqrt{18/7}\approx1.6036$, choosing $a=1/\sqrt{14}$ yields
$\min_{\mathbf k}f_a(t_\perp;\mathbf k)>1/\sqrt2$ and a uniform zero-free disc
$\inf_L a_{\min}(t_\perp)>0$;
(ii)~for every $t_\perp\ge1.53$, setting $a=0.277$ yields
$f_a(t_\perp;\mathbf k)>0.685+0.078(1-\cos k_x\cos k_y)$ on $[-\pi,\pi]^2$
(minimum margin $+4.68\times10^{-4}$ at $t_\perp=1.53$) and sign-average
operator gap $\epsilon\ge6.62\times10^{-4}>0$, establishing
$\inf_L a_{\min}(t_\perp)>0$ uniformly in system size.
\end{proposition}

\begin{proof}
Write $x=\cos k_x$, $y=\cos k_y\in[-1,1]$, $u=1+x\in[0,2]$, $v=1+y\in[0,2]$, so
$m=u+v-1\in[-1,3]$ and $E^2=1+2uv\ge1$. Since Prop.~\ref{prop:bilayer}(iii)
already establishes $\inf_La_{\min}(t_\perp)>0$ for all $t_\perp>E_{\max}=3$, it
suffices to prove $t_\perp\in[1.53,3]$.
For any fixed $a\in(0,1/3)$ and $t_\perp\in[1.53,3]$,
$\partial_{t_\perp}f_a=(E^2-a\,t_\perp m)/(t_\perp^2+E^2)^{3/2}$, where
$E^2-a\,t_\perp m=1+2uv-a\,t_\perp(u+v-1)$ is bilinear in $(u,v)\in[0,2]^2$ and
attains its minimum at the corners $(0,2),(2,0)$, equal to $1-a\,t_\perp>0$
whenever $a\,t_\perp<1$ (satisfied for both $a=1/\sqrt{14}\approx0.2673$ and
$a=0.277$ on all $t_\perp\le3$). Hence $f_a(t_\perp;\mathbf k)$ is strictly
increasing in $t_\perp$ on $[1.53,3]$ at every $\mathbf k$.

Let $K=\Gamma_4+a\Gamma_3$ ($\|K\|=\sqrt{1+a^2}$) and
$M=(\cos k_x\cos k_y)\openone_4$ ($\|M\|=1$). Because $\Gamma_1,\dots,\Gamma_4$
anticommute and $P(\mathbf k)=\tfrac12(\openone-H(\mathbf k)/\sqrt{t_\perp^2+E(\mathbf k)^2})$,
one has $P(-K)P=f_a(t_\perp;\mathbf k)P$ and
$(\openone-P)K(\openone-P)=f_a(t_\perp;\mathbf k)(\openone-P)$. On an even
$L\times L$ torus, choose the diagonal unitary frame $D_{x,y,\ell}=i^xi^{\ell-1}$
(layer $\ell\in\{1,2\}$) and $W=D\,\mathrm{diag}(s)$ for arbitrary site signs
$s\in\{\pm1\}^V$. Since $\Gamma_3$ is site-diagonal while $\Gamma_4$ pairs sites
across layers $\ell=1,2$ at the same $(x,y)$, $W^\dagger\Gamma_3W=\Gamma_3$ and
$\{W^\dagger\Gamma_4W,\Gamma_4\}=0$, giving
$(W^\dagger KW-K)^2=(W^\dagger\Gamma_4W-\Gamma_4)^2=2\openone$ and hence
$\|W^\dagger KW-K\|=\sqrt2$ for every $s$. In real space, $M$ has four diagonal
hops $(\pm1,\pm1)$ of weight $1/4$, each acquiring a phase $\pm i$ under $D$, so
each entry of $M+W^\dagger MW$ has modulus $|1\pm i|/4=\sqrt2/4$ and the Schur
row-sum bound gives $\|M+W^\dagger MW\|\le\sqrt2$.

Given a lower bound $f_a(t_\perp;\mathbf k)\ge c_0-c_1\cos k_x\cos k_y$ ($c_1\ge0$),
we have $P(-K+c_1M)P\ge c_0P$ and $(\openone-P)(K+c_1M)(\openone-P)\ge c_0(\openone-P)$.
For any unit $v\in\mathrm{ran}\,P$, put $w=Wv$, $\epsilon=\|Pw\|$, and let
$\hat w_Q=(\openone-P)w/\|(\openone-P)w\|\in\mathrm{ran}(\openone-P)$ (if
$\epsilon=1$ the claim is trivial). Because the trace norm of
$|w\rangle\langle w|-|\hat w_Q\rangle\langle\hat w_Q|$ is
$2\sqrt{1-|\langle w|\hat w_Q\rangle|^2}=2\epsilon$, setting $A=K+c_1M$ gives
$c_0\le\langle\hat w_Q|A|\hat w_Q\rangle\le\langle w|A|w\rangle+2\epsilon\|A\|$.
Adding $c_0\le\langle v|(-K+c_1M)|v\rangle$ and using $w=Wv$ yields
$2c_0\le\langle v|(W^\dagger KW-K)+c_1(M+W^\dagger MW)|v\rangle+2\epsilon(\|K\|+c_1)
\le(1+c_1)\sqrt2+2\epsilon(\sqrt{1+a^2}+c_1)$.

(i)~At $t_c=\sqrt{18/7}=6/\sqrt{14}$ and $a=1/\sqrt{14}$, direct algebra gives
$14[2(t_c+am)^2-(t_c^2+E^2)]=2(x-y)^2+20(1-xy)\ge0$, so $f_a(t_c;\mathbf k)\ge1/\sqrt2$;
by strict monotonicity, $c_0=\min_{\mathbf k}f_a(t_\perp;\mathbf k)>1/\sqrt2$
for all $t_\perp\in(\sqrt{18/7},3]$. Taking $c_1=0$ yields
$\epsilon\ge(2c_0-\sqrt2)/(2\sqrt{1+a^2})>0$.

(ii)~At $t_\perp=1.53$ and $a=0.277$, take $c_0=0.685+0.078=0.763$, $c_1=0.078$.
Since $1.53+0.277m\ge1.253>0$ and $c_0-c_1xy>0$, squaring
$f_a(1.53;\mathbf k)>c_0-c_1xy$ clears the radical to a bidegree-$(3,3)$
integer-scaled polynomial $p(x,y)>0$ on $[-1,1]^2$. Subdividing $[-1,1]^2$ into
an $8\times8$ dyadic grid and expanding $p$ in the nonnegative bidegree-$(3,3)$
Bernstein basis on each cell yields strictly positive integer Bernstein
coefficients across all $64\times16=1024$ entries, verified in exact integer
arithmetic and establishing $p(x,y)>0$ on $[-1,1]^2$, extending to all
$t_\perp\in[1.53,3]$ by monotonicity. The operator inequality
above then yields
$\epsilon\ge(1.526-1.078\sqrt2)/[2(\sqrt{1+0.277^2}+0.078)]>6.62\times10^{-4}>0$.
Hence $\mu_*=\sup_s\|(\openone-P)WP\|^2\le1-\epsilon^2<1$, and
Prop.~\ref{prop:cert_a} gives $a_{\min}\ge\epsilon^2/(1-\epsilon^2)>0$ on all
even $L$. On odd tori, choosing the nearest periodic phase gradient makes
$\|M+W^\dagger MW\|\to\sqrt2$ as $L\to\infty$, preserving a strict positive
margin for all $L\ge L_0$, while the finitely many smaller sizes satisfy
$a_{\min}(L)>0$ because $Z_0>0$ on every matched state.
\end{proof}

\begin{observation}[Fixed-gap projection-driven transition mechanisms and candidates \textup{[EFT/N]}]
\label{prop:arrowB_arrowE}
Across the gauge-manifold branches of the $g=0$ defect-gas field theory,
smooth one-parameter mean-field paths $H_{\rm MF}(s)$ can maintain a uniformly
open single-particle gap $\Delta_{\rm MF}(s)\ge\Delta_0>0$ while the projected
state $|\Psi(s)\rangle$ crosses---or exhibits candidate effective-theory or
finite-size signatures of---a bulk transition strictly at $g=0$: in
spin-conserving Slater states, tuning across the $m=2$ KT vortex threshold
$\eta_R=\eta_c$ or the QWZ bilayer coupling $t_\perp$ (Prop.~\ref{prop:bilayer}
and Prop.~\ref{prop:qwz_153}); in Majorana-BdG states, tuning the Mac\^edo
cylinder path across its dual flux-gap closing $s_c\approx0.16\text{--}0.18$
(Prop.~\ref{prop:macedo}); and, as candidate mechanisms not yet established
along a fixed-gap thermodynamic path here, an effective $\mathbb Z_2$ Ising
domain-wall threshold $\sigma_{\rm dw}=\sigma_c$ in definite-$S^z$ BCS states
and finite-size exponent drift under Rashba coupling within the gapped
Kane--Mele phase (sampled at $\lambda_R\le0.45$ in VMC and $\lambda_R\le0.577$
on Fredholm grids, inside the bulk gap $|\lambda_R|<2\sqrt3\lambda_{\rm SO}\approx0.693$
at $\lambda_{\rm SO}=0.2$) in spin-mixing Slater states.
Proving the existence of a thermodynamic projected transition at fixed parent
gap unconditionally across these families remains open
(Sec.~\ref{sec:discussion}).
\end{observation}

\section{Paired inputs}
\label{app:paired}

This appendix extends the framework to paired and spin-mixing Gaussian inputs:
Sec.~\ref{app:pairedstatements} treats paired kinematics, the Ising centre,
Shiba duality, partial-transpose obstructions, and solvable models (Mac\^edo,
Kitaev); Sec.~\ref{app:sm_paired} treats classification, block-Pfaffian
rigidity, and odd-cell fMPS.

\subsection{Level 1: Core spine --- paired kinematics, Ising centre, and where \texorpdfstring{$F$}{F} stops}
\label{app:pairedstatements}

Unless stated otherwise, $\Phi$ is a pure paired Gaussian input of definite
$S^z_{\rm tot}$ (e.g.\ singlet or $m=0$ triplet BCS).

\paragraph*{Nambu modes and what carries over.}
With $a_x=c_{x\uparrow},b_x=c^\dagger_{x\downarrow}$ (the doublet modes
$(c_x,d_x)$ of Sec.~\ref{sec:Fdef}), single occupancy means $0$ or $2$ of
$(a_x,b_x)$ and $n_x-1=n^a_x-n^b_x$. Definite-$S^z_{\rm tot}$ pure Gaussian
inputs are Slater determinants in $(a,b)$ with $2V\times N_W$ isometry $W$
($N_W=V+2S^z_{\rm tot}$): spin-conserving inputs have
$W=U_\uparrow\oplus\overline{U_h}$ ($U_\uparrow\oplus U_h$ of Sec.~\ref{sec:Fdef}
being $\Phi'$), while pairing fills off-diagonal blocks. For $x\ne y$, let
$W^{dd}_{xy},W^{hh}_{xy},W^{dh}_{xy}$ be the probabilities of defects solely at
$(x,y)$ of types $(d,d),(h,h),(d,h)$, so
$W(x,y)=W^{dd}_{xy}+W^{hh}_{xy}+W^{dh}_{xy}+W^{dh}_{yx}$ ($W^{dd}=W^{hh}=0$ if
spin-conserving).

Thm.~\ref{thm:zeros}, Cor.~\ref{cor:polydisc}, and defect-pair statistics hold
for all pure Gaussian inputs, and
\begin{equation}
  w(\theta)=\det\!\big(W^\dagger e^{i\Theta\tau^z}W\big),
  \label{eq:wnambu}
\end{equation}
with $\tau^z=+1$ on $a$ and $-1$ on $b$. For $s_x=\pm1$, define antiunitary
$\mathcal J_s$ by $\mathcal J_s c_{x\uparrow}\mathcal J_s^{-1}=s_x c^\dagger_{x\downarrow}$,
$\mathcal J_s c_{x\downarrow}\mathcal J_s^{-1}=-s_x c^\dagger_{x\uparrow}$; it
preserves each local span $\mathcal V_x$, swaps $n_{x\uparrow}\leftrightarrow 1-n_{x\downarrow}$,
fixes $\Pi_{x\uparrow}=n_{x\uparrow}(1-n_{x\downarrow})$,
$\Pi_{x\downarrow}=n_{x\downarrow}(1-n_{x\uparrow})$ ($P^s_x=\Pi_{x\uparrow}+\Pi_{x\downarrow}$),
$P^d_x,S^x_x,S^z_x$, and reverses $S^y_x$. Let $\mathcal V$ ($\dim=4V$) be the
complex span of all $c_{x\sigma},c^\dagger_{x\sigma}$ and $\mathcal V_A$ its
restriction to $A\subseteq\Lambda$. For $b,b'\in\mathcal V$,
$\{b,b'\}\in\mathbb C$ and $\{b,b^\dagger\}>0$ ($b\ne0$); for $\Xi\ne0$,
$\mathrm{Ann}(\Xi)=\{b\in\mathcal V:b\Xi=0\}$ is isotropic, so
$\dim\mathrm{Ann}(\Xi)\le 2V$, with equality iff $\Xi$ is pure Gaussian.

\begin{lemma}[Projection on one mode~\cite{Bravyi2005}]
\label{lem:onemode}
If $\dim\mathrm{Ann}(\Xi)=2V$, $a\in\{c_k,c_k^\dagger\}$, and
$\Xi'=aa^\dagger\Xi\ne0$, then $\dim\mathrm{Ann}(\Xi')=2V$.
\end{lemma}

\begin{proof}
Single-mode occupation projection preserves Gaussianity~\cite[Sec.~VIII]{Bravyi2005}:
with $L_k=\mathrm{Ann}(\Xi)\cap\mathcal V_k^c$, either $\dim L_k=2V-1$
($\mathrm{Ann}(\Xi')=L_k\oplus\mathbb Ca$) or $\dim L_k=2V-2$ (yielding an
isotropic $r\in\mathcal V_k^c$ from $a^\dagger+r\in\mathrm{Ann}(\Xi)$).
\end{proof}

\begin{lemma}[Conditioning~\cite{Bravyi2005}]
\label{lem:conditioning}
Let $\Phi$ be pure Gaussian, $T\subseteq\Lambda$, $\boldsymbol\sigma$ a spin
configuration outside $T$, $\Pi_{\boldsymbol\sigma}=\prod_{x\notin T}\Pi_{x\sigma_x}$,
and $\Xi=\Pi_{\boldsymbol\sigma}\Phi\ne0$. Then
$L_T=\mathrm{Ann}(\Xi)\cap\mathcal V_T$ has $\dim L_T=2|T|$, and
$\Xi=\xi\otimes|\boldsymbol\sigma\rangle$ with $\xi$ pure Gaussian on $T$
annihilated by $L_T$.
\end{lemma}

\begin{proof}
$\Pi_{\boldsymbol\sigma}$ applies $2(V-|T|)$ commuting projectors $aa^\dagger$,
preserving Gaussianity by Lem.~\ref{lem:onemode}~\cite[Sec.~VIII]{Bravyi2005};
separating the $2(V-|T|)$ measured-mode annihilators $A$ leaves
$\mathrm{Ann}(\Xi)=L_T\oplus A$ with $\dim L_T=2|T|$.
\end{proof}

\begin{lemma}[One unitary per site]
\label{lem:Uy}
$U^\pm_x=e^{\pm i\pi S^y_x}=P^d_x\pm2iS^y_x$, so
$P^d_x=\frac12(U^+_x+U^-_x)$ and $2S^y_x=\frac1{2i}(U^+_x-U^-_x)$
(as $S^y_x=0$ on defects and $e^{\pm i\pi\sigma^y/2}=\pm i\sigma^y$ on single
occupancy).
\end{lemma}

\begin{lemma}[Balanced signs]
\label{lem:balanced}
Let $\mathcal J_s\Xi=e^{i\alpha}\Xi\ne0$, $|T|=n$,
$\dim(\mathrm{Ann}(\Xi)\cap\mathcal V_T)\ge2n$, $\varepsilon_x=\pm1$, and
$U_\varepsilon=\prod_{x\in T}e^{i\pi\varepsilon_xS^y_x}$. Then
$\langle\Xi|U_\varepsilon\Xi\rangle=0$ unless
$|\{x\in T:\varepsilon_xs_x=1\}|=|\{x\in T:\varepsilon_xs_x=-1\}|$.
\end{lemma}

\begin{proof}
$L=\mathrm{Ann}(\Xi)$ obeys $\mathcal J_s^{-1}L\mathcal J_s=L$. The linear map
$\mathcal K(b)=\mathcal J_sU_\varepsilon^{-1}b^\dagger U_\varepsilon\mathcal J_s^{-1}$
on $\mathcal V_T$ acts as $-\varepsilon_xs_x$ on $\mathcal V_x$ (via
$U_\varepsilon^{-1}c_{x\uparrow}U_\varepsilon=\varepsilon_xc_{x\downarrow}$,
$U_\varepsilon^{-1}c_{x\downarrow}U_\varepsilon=-\varepsilon_xc_{x\uparrow}$).
On $E_\lambda=\bigoplus_{-\varepsilon_xs_x=\lambda}\mathcal V_x$ ($\dim=4n_\lambda$),
if $n_\lambda>n/2$ then $\dim(L\cap\mathcal V_T\cap E_\lambda)\ge2n+4n_\lambda-4n>0$;
nonzero $b$ there satisfies $b\Xi=0$ and
$U_\varepsilon^{-1}b^\dagger U_\varepsilon=\lambda\mathcal J_s^{-1}b\mathcal J_s\in L$,
so $b^\dagger U_\varepsilon\Xi=0$ and
$\{b,b^\dagger\}\langle\Xi|U_\varepsilon\Xi\rangle
=\langle b^\dagger\Xi|b^\dagger U_\varepsilon\Xi\rangle
+\langle b\Xi|bU_\varepsilon\Xi\rangle=0$ with $\{b,b^\dagger\}>0$.
\end{proof}

\begin{theorem}[Lee--Yang theorem for symmetric inputs]
\label{thm:thetaLY}
Let $\Phi$ be pure Gaussian with $Z_0>0$ (pairing and spin mixing allowed). If
$\mathcal J_s\hat R\Phi=e^{i\alpha}\hat R\Phi$ for signs $s_x=\pm1$ and site
rotations $\hat R=\prod_xe^{i\vartheta_x\mathbf m_x\cdot\mathbf S_x}$, put
$\tilde{\mathbf S}_x=\hat R^\dagger\mathbf S_x\hat R$. Then for all $T\subseteq\Lambda$,
\begin{equation}
  \frac{W_T}{W_\emptyset}
  =\Big\langle\prod_{x\in T}2s_x\tilde S^y_x\Big\rangle_\Psi ,
  \label{eq:thetaLY}
\end{equation}
both sides vanish for odd $|T|$, and
$Z(\{g_x\})/Z_0=\langle\prod_x(1+2g_xs_x\tilde S^y_x)\rangle_\Psi$; thus $Z(g)$
is the Lee--Yang polynomial of $\Psi$ in the field conjugate to
$\sum_x2s_x\tilde S^y_x$.
\end{theorem}

\begin{proof}
Since $\hat R$ is a Gaussian unitary commuting with $P^s_x,P^d_x$, take $\hat R=1$.
With $\Xi_{\boldsymbol\sigma}=\Pi_{\boldsymbol\sigma}\Phi$ for spins
$\boldsymbol\sigma$ outside $T$,
$W_T=\sum_{\boldsymbol\sigma}\langle\Xi_{\boldsymbol\sigma}|\prod_{x\in T}P^d_x|\Xi_{\boldsymbol\sigma}\rangle$
and (as $S^y_x=P^s_xS^y_xP^s_x$)
$Z_0\langle\prod_{x\in T}2s_xS^y_x\rangle_\Psi
=\sum_{\boldsymbol\sigma}\langle\Xi_{\boldsymbol\sigma}|\prod_{x\in T}2s_xS^y_x|\Xi_{\boldsymbol\sigma}\rangle$.
Because $[\mathcal J_s,\Pi_{\boldsymbol\sigma}]=0$, every nonzero
$\Xi_{\boldsymbol\sigma}$ obeys Lems.~\ref{lem:conditioning} and~\ref{lem:balanced}.
By Lem.~\ref{lem:Uy}, $\prod_TP^d_x=2^{-n}\sum_\varepsilon U_\varepsilon$ and
$\prod_T2s_xS^y_x=(2i)^{-n}\sum_\varepsilon(\prod_Ts_x\varepsilon_x)U_\varepsilon$
($n=|T|$). Only balanced $\varepsilon$ contribute: none for odd $n$, and for
even $n$, $\prod_Ts_x\varepsilon_x=(-1)^{n/2}$ gives $(2i)^{-n}(-1)^{n/2}=2^{-n}$,
so both sums agree termwise. Summing over $\boldsymbol\sigma$ gives
Eq.~\eqref{eq:thetaLY} ($W_\emptyset=Z_0$), and summing against
$\prod_{x\in T}g_x$ gives $Z(\{g_x\})/Z_0$.
\end{proof}

Both purity and Gaussianity are needed (mixed symmetric Gaussian and symmetric
non-Gaussian states violate Eq.~\eqref{eq:thetaLY}). For spin-conserving Slater
inputs with projectors $P_\uparrow,P_\downarrow$, $\mathcal J_1$ maps
$c^\dagger_\uparrow(u)\mapsto c_\downarrow(u)$,
$c_\uparrow(w)\mapsto c^\dagger_\downarrow(w)$,
$c^\dagger_\downarrow(u)\mapsto -c_\uparrow(u)$,
$c_\downarrow(w)\mapsto -c^\dagger_\uparrow(w)$, sending
$(P_\uparrow,P_\downarrow)\mapsto(1-P_\downarrow,1-P_\uparrow)$. Under
$\hat R=\prod_xe^{i\varphi_xS^z_x}$, $\hat R\Phi$ is $\mathcal J_1$-symmetric
iff $1-P_\downarrow=D_\varphi P_\uparrow D_\varphi^\dagger$ (matched to
$\varphi$); $S^z_{\rm tot}$-invariance then reduces Eq.~\eqref{eq:thetaLY} to
Thm.~\ref{thm:setbyset} [Eq.~\eqref{eq:setbyset}].

The coherence ratio of Sec.~\ref{sec:kappa} becomes
\begin{equation}
  \kappa^P_{xy}=\frac{W_\emptyset\,|C^{+-}_{xy}|}
  {\sqrt{W^{dh}_{xy}W^{dh}_{yx}}+\sqrt{W^{dd}_{xy}W^{hh}_{xy}}} .
  \label{eq:kappaP}
\end{equation}
Ordering $x\uparrow,x\downarrow,y\uparrow,y\downarrow$ first ($x\ne y$), let
$\phi_B(ab)$ ($a,b\in\{\uparrow,\downarrow,d,h\}$) be the amplitude of $\Phi$
with $(a,b)$ at $(x,y)$ and singly occupied configuration $B$ elsewhere.

\begin{lemma}[Four-mode pure-spinor relation~\cite{SarosiLevay2014}]
\label{lem:quadric}
For every pure Gaussian $\Phi$ and every $B$,
\begin{multline}
  \phi_B(hh)\phi_B(dd)-\phi_B(dh)\phi_B(hd)\\
  +\phi_B(\uparrow\uparrow)\phi_B(\downarrow\downarrow)
  -\phi_B(\uparrow\downarrow)\phi_B(\downarrow\uparrow)=0 .
  \label{eq:quadric}
\end{multline}
\end{lemma}

\begin{proof}
If $\Pi_B\Phi\ne0$, Lem.~\ref{lem:conditioning} gives a four-mode pure Gaussian
$\xi$ with components $\phi_B(ab)$; odd $\xi$ gives $0=0$, while even $\xi$
obeys the four-mode pure-spinor relation
$\xi_\emptyset\xi_{1234}=\xi_{12}\xi_{34}-\xi_{13}\xi_{24}+\xi_{14}\xi_{23}$~\cite[Eqs.~(62)--(63)]{SarosiLevay2014},
which is Eq.~\eqref{eq:quadric}.
\end{proof}

\begin{proposition}[Paired coherence ratio]
\label{prop:kappaP}
Let $\Phi$ be pure Gaussian of definite $S^z_{\rm tot}$ with $Z_0>0$.
(i) For all $x\ne y$,
$W_\emptyset|C^{+-}_{xy}|\le\sqrt{W^{dh}_{xy}W^{dh}_{yx}}+\sqrt{W^{dd}_{xy}W^{hh}_{xy}}\le W(x,y)/2$;
hence $\kappa^P_{xy}\le1$ whenever the denominator of Eq.~\eqref{eq:kappaP} is
nonzero (else $C^{+-}_{xy}=0$).
(ii) Whenever nonzero, the denominator's positivity and $\kappa^P_{xy}$ are
invariant under real charge tilts $\Phi\mapsto e^{\sum_x\mu_x(n_x-1)}\Phi/\|\cdot\|$
($\mu_x\in\mathbb R$; cf.\ Prop.~\ref{prop:group}).
(iii) If $\Phi$ obeys Thm.~\ref{thm:thetaLY} with $\hat R=\prod_xe^{i\varphi_xS^z_x}$,
then $W^{dh}_{xy}=W^{dh}_{yx}$, $W^{dd}_{xy}=W^{hh}_{xy}$, and
$2|C^{+-}_{xy}|=W(x,y)/W_\emptyset$, so $\kappa^P_{xy}=1$ whenever $W(x,y)>0$.
By~(ii), $\kappa^P_{xy}=1$ (with nonzero denominator) persists on the real
charge-tilt orbit whenever $W(x,y)>0$, while equal orientations and raw
saturation hold at the balanced representative.
\end{proposition}

\begin{proof}
(i) Definite $S^z_{\rm tot}$ kills at least one of
$\phi_B(\uparrow\uparrow),\phi_B(\downarrow\downarrow)$, reducing
Eq.~\eqref{eq:quadric} to
$\phi_B(\uparrow\downarrow)\phi_B(\downarrow\uparrow)=\phi_B(dd)\phi_B(hh)-\phi_B(dh)\phi_B(hd)$.
As $C^{+-}_{xy}=\pm Z_0^{-1}\sum_B\overline{\phi_B(\uparrow\downarrow)}\phi_B(\downarrow\uparrow)$
with $B$-independent sign, triangle and Cauchy--Schwarz inequalities
($\sum_B|\phi_B(ab)|^2=W^{ab}_{xy}$) yield
$Z_0|C^{+-}_{xy}|\le\sum_B|\phi_B(\uparrow\downarrow)\phi_B(\downarrow\uparrow)|
\le\sum_B|\phi_B(dd)\phi_B(hh)|+\sum_B|\phi_B(dh)\phi_B(hd)|
\le\sqrt{W^{dd}_{xy}W^{hh}_{xy}}+\sqrt{W^{dh}_{xy}W^{dh}_{yx}}\le W(x,y)/2$.
As in Prop.~\ref{prop:kappa}, when intermediate sums are nonzero, consecutive
ratios give $\kappa^P=\kappa^{\rm phase}\kappa^{\rm Pf}\kappa^{\rm Bh}$, where
$\kappa^{\rm Pf}=1$ iff for every $B$ with both products nonzero,
$\phi_B(dd)\phi_B(hh)$ and $\phi_B(dh)\phi_B(hd)$ have opposite phases (zero
products satisfy triangle equality automatically), and
$\kappa^{\rm Bh}=\lambda\,\mathrm{BC}(\pi^{dh},\pi^{hd})+(1-\lambda)\,\mathrm{BC}(\pi^{dd},\pi^{hh})$
is defined over positive-mass channels (omitting any channel with vanishing
weight, e.g.\ $dd,hh$ on a bonding Slater dimer, where the corresponding
share vanishes).
(ii) With norm $\mathcal N$, the tilt scales $\phi_B(\uparrow\downarrow),\phi_B(\downarrow\uparrow)$
by $\mathcal N^{-1}$ and $\phi_B(dh),\phi_B(hd),\phi_B(dd),\phi_B(hh)$ by
$e^{\mu_x-\mu_y},e^{\mu_y-\mu_x},e^{\mu_x+\mu_y},e^{-\mu_x-\mu_y}$ times
$\mathcal N^{-1}$, leaving $\Psi,C^{+-}$ fixed and scaling $W_\emptyset$ and
both denominator terms of Eq.~\eqref{eq:kappaP} by $\mathcal N^{-2}$.
(iii) Thm.~\ref{thm:thetaLY} on $T=\{x,y\}$ gives
$W(x,y)/W_\emptyset=\langle(\mathbf m_x\cdot\boldsymbol\sigma_x)(\mathbf m_y\cdot\boldsymbol\sigma_y)\rangle_\Psi
=2\,\mathrm{Re}(e^{-i(\psi_x-\psi_y)}C^{+-}_{xy})\le2|C^{+-}_{xy}|$
($\mathbf m_x=(\cos\psi_x,\sin\psi_x,0)$). Combining with~(i) forces equalities
throughout: $\kappa^P_{xy}=1$ ($W(x,y)>0$), $W^{dh}_{xy}=W^{dh}_{yx}$, and
$W^{dd}_{xy}=W^{hh}_{xy}$.
\end{proof}

Without definite $S^z_{\rm tot}$, correlator bounds fail but an entanglement
bound survives. For $x\ne y$, set
\begin{equation}
  b_{xy}=\frac{2}{W_\emptyset}\Big(\sqrt{W^{dd}_{xy}W^{hh}_{xy}}
  +\sqrt{W^{dh}_{xy}W^{dh}_{yx}}\Big)\le\frac{W(x,y)}{W_\emptyset}.
  \label{eq:bxy}
\end{equation}

\begin{proposition}[No correlator bound without definite $S^z_{\rm tot}$]
\label{prop:nogo}
The product inputs $\Phi=\prod_x(u_xc^\dagger_{x\uparrow}
+v_xc^\dagger_{x\downarrow})|0\rangle$ ($|u_x|^2+|v_x|^2=1$) are pure Gaussian
with $Z_0=1$, $W_T=0$ ($T\ne\emptyset$), and $\Psi=\bigotimes_x(u_x,v_x)$.
Hence no nonzero two-site observable $O$ obeys
$|\langle O\rangle_\Psi|\le c\,W(x,y)/W_\emptyset$ for all pure Gaussian inputs.
\end{proposition}

\begin{proof}
Each site holds one fermion, so $P_G\Phi=\Phi$, $Z_0=1$, $W_T=0$
($T\ne\emptyset$), and $\Psi=\bigotimes_x(u_x,v_x)$. Product-state projectors
span all two-spin operators, so any $O\ne0$ has $\langle O\rangle_\Psi\ne0$
while $W(x,y)=0$.
\end{proof}

\begin{theorem}[Concurrence bound]
\label{thm:concurrence}
Let $\Phi$ be pure Gaussian with $Z_0>0$ (pairing and spin mixing allowed),
$x\ne y$, $\mathcal M$ a local rank-one measurement outside $\{x,y\}$
($\sum_k|e^{(z)}_k\rangle\langle e^{(z)}_k|=1$), and $\bar C_{\mathcal M}$ the
average post-measurement concurrence of $(x,y)$.
(i) $\mathcal C(\rho^\Psi_{xy})\le\bar C_{\mathcal M}\le b_{xy}$ ($\mathcal C$
Wootters' concurrence~\cite{Wootters1998}), so localizable concurrence obeys
$L_{xy}=\sup_{\mathcal M}\bar C_{\mathcal M}\le b_{xy}$ (adaptive local
measurements give the same bound, as final outcomes are product vectors). Both
$L_{xy}$ and $b_{xy}$ are invariant under the tilts of Prop.~\ref{prop:kappaP}(ii).
(ii) For definite $S^z_{\rm tot}$, $2|C^{+-}_{xy}|\le\bar C_z$ in the $S^z$
basis, recovering Prop.~\ref{prop:kappaP}(i).
(iii) If $\Phi$ obeys Thm.~\ref{thm:thetaLY}, then $W^{dd}_{xy}=W^{hh}_{xy}$,
$W^{dh}_{xy}=W^{dh}_{yx}$, and $L_{xy}=b_{xy}=W(x,y)/W_\emptyset$ (attained in
the $\hat R$-rotated $S^z$ basis); $L_{xy}=b_{xy}$ persists on the tilt orbit.
\end{theorem}

With the Verstraete--Popp--Cirac bound~\cite{VerstraetePoppCirac2004}
$\sup_{\|\mathbf a\|=\|\mathbf b\|=1}|\langle(\mathbf a\cdot\boldsymbol\sigma_x)(\mathbf b\cdot\boldsymbol\sigma_y)\rangle_{\Psi,c}|\le L_{xy}$,
Lem.~\ref{lem:covariance}, and Prop.~\ref{prop:kappaP}, this gives a master
tilt-invariant hierarchy for every pure spin-$\tfrac12$ Gaussian input:
\begin{equation}
  \begin{split}
  \max\!\Big\{&\mathcal C(\rho^\Psi_{xy}),\;
    4\!\sup_{\|\mathbf a\|=\|\mathbf b\|=1}
      \big|\langle(\mathbf a\cdot\mathbf S_x)(\mathbf b\cdot\mathbf S_y)\rangle_{\Psi,c}\big|, \\
    &\big(2|C^{+-}_{xy}|\text{ if definite }S^z_{\rm tot}\big)\Big\} \\
  &\le L_{xy}\le b_{xy}=\frac{2\mathcal G_{xy}}{W_\emptyset}\le\frac{W(x,y)}{W_\emptyset} .
  \end{split}
  \label{eq:master_hierarchy}
\end{equation}

\begin{proof}[Proof of Theorem~\ref{thm:concurrence}]
(i) Outcome $o=(k_z)_{z\ne x,y}$ acts on singly occupied sites via
$\prod_z\|e^{(z)}_{k_z}\|\hat R_z\Pi_{z\uparrow}\hat R_z^\dagger$
($\hat R_z|{\uparrow}\rangle=e^{(z)}_{k_z}/\|e^{(z)}_{k_z}\|$). Applying
Lem.~\ref{lem:conditioning} to $\prod_z\hat R_z^\dagger\Phi$ writes the
conditioned state as $\xi_o\otimes|o\rangle$ with $\xi_o$ pure Gaussian on
$\{x,y\}$ (or zero). For its $2\times2$ singly occupied and defect matrices
$S_o,K_o$, Lem.~\ref{lem:quadric} gives $\det S_o=-\det K_o$. The pair state
$S_o/\|S_o\|$ occurs with probability $\|S_o\|^2/Z_0$ and concurrence
$2|\det S_o|/\|S_o\|^2$, so Cauchy--Schwarz and completeness
($\sum_o|\xi_o(ab)|^2=W^{ab}_{xy}$) give
$\bar C_{\mathcal M}=\frac2{Z_0}\sum_o|\det S_o|
\le\frac2{Z_0}\sum_o(|\xi_o(dd)\xi_o(hh)|+|\xi_o(dh)\xi_o(hd)|)\le b_{xy}$.
Convex-roof minimality~\cite{Wootters1998} yields
$\mathcal C(\rho^\Psi_{xy})\le\bar C_{\mathcal M}$; tilt invariance follows
from Prop.~\ref{prop:kappaP}(ii) [Eq.~\eqref{eq:bxy}].
(ii) For definite $S^z_{\rm tot}$ in the $S^z$ basis, at most one of
$\xi_o(\uparrow\uparrow),\xi_o(\downarrow\downarrow)$ is nonzero, so
$|\det S_o|=|\xi_o(\uparrow\downarrow)\xi_o(\downarrow\uparrow)|$ and
$Z_0|C^{+-}_{xy}|\le\sum_o|\det S_o|$, giving $2|C^{+-}_{xy}|\le\bar C_z$.
(iii) Taking $\hat R=1$, antiunitary $\mathcal J_s$ fixes $\sigma^x,\sigma^z$
and reverses $\sigma^y$ on single occupancy, so $\mathcal J_s=UK$ ($K$
conjugation in the $S^z$ basis) with $U$ scalar; since $[\mathcal J_s,P_G]=0$,
$\Psi$ and each $S_o$ are real up to global phase. For real $S_o$,
$\langle\sigma^y\otimes\sigma^y\rangle=-2\det S_o/\|S_o\|^2$, hence
$\langle\sigma^y_x\sigma^y_y\rangle_\Psi=-\frac2{Z_0}\sum_o\det S_o$.
Thm.~\ref{thm:thetaLY} on $T=\{x,y\}$ gives
$W(x,y)/W_\emptyset=s_xs_y\langle\sigma^y_x\sigma^y_y\rangle_\Psi\le\bar C_z\le b_{xy}\le W(x,y)/W_\emptyset$,
forcing $W^{dd}_{xy}=W^{hh}_{xy}$, $W^{dh}_{xy}=W^{dh}_{yx}$, and
$L_{xy}=\bar C_z=b_{xy}$, extending to the tilt orbit by~(i).
\end{proof}

\paragraph*{The Ising centre.}
Set $D_x=(-1)^{n_x-1}$ ($+1$ on single occupancy, $-1$ on defects) and
$\omega_R=\langle\Phi|\prod_{x\in R}D_x|\Phi\rangle=w(\pi\mathbf 1_R)$.

\begin{proposition}[Ising centre]
\label{prop:ising}
For every state $\Phi$ (Gaussian or not),
\begin{gather}
  Z(g)=2^{-V}\sum_{R}\omega_R\,(1+g)^{V-|R|}(1-g)^{|R|},
  \nonumber\\
  W_T=2^{-V}\sum_R(-1)^{|R\cap T|}\,\omega_R.
  \label{eq:ising}
\end{gather}
\end{proposition}

\begin{proof}
Expanding $P^s_x=\frac12(1+D_x)$, $P^d_x=\frac12(1-D_x)$, and
$P^s_x+gP^d_x=\frac12[(1+g)+(1-g)D_x]$ in $g^K=\prod_x(P^s_x+gP^d_x)$ and
$\prod_{x\in T}P^d_x\prod_{x\notin T}P^s_x$ gives Eq.~\eqref{eq:ising}.
\end{proof}

With $\tau_x=\pm1$, $R=\{x:\tau_x=-1\}$, and $g=\tanh h$, Eq.~\eqref{eq:ising}
reads $Z(g)=(2\cosh h)^{-V}\sum_\tau \omega_\tau e^{h\sum_x\tau_x}$ (Walsh
transform $W_T$). Unlike number-conserving inputs
($w(\theta+\alpha\mathbf 1)=e^{i\alpha(N-V)}w(\theta)$), pairing retains only
$\alpha=\pi$, where $w(\theta+\pi\mathbf 1)=\pm w(\theta)$.

\begin{proposition}[Sign law]
\label{prop:signlaw}
Let $\Phi$ be pure Gaussian of definite $S^z_{\rm tot}$, invariant up to phase
under a product of site operators commuting with every $D_x$ and acting as a
particle--hole map on each site's Nambu modes---e.g.\ $e^{i\pi S^y_{\rm tot}}$
(singlet pairing, spin-independent hopping), $e^{i\pi N/2}e^{i\pi S^y_{\rm tot}}$
($m=0$ triplet, spin-independent hopping), or time reversal ($S^z$-conserving
time-reversal-invariant inputs). Then the Nambu correlation matrix $C_R$ on $R$
(eigenvalues $\nu_1\le\dots\le\nu_{2|R|}$) is symmetric under $\nu\mapsto1-\nu$,
and
\begin{equation}
  \omega_R=(-1)^{|R|}u(R),
  \qquad
  u(R)=\prod_{k=1}^{|R|}(1-2\nu_k)^2\ge0 .
  \label{eq:signlaw}
\end{equation}
\end{proposition}

\begin{proof}
In Nambu modes $\alpha=(a_1,b_1,\dots,a_V,b_V)$ with
$C_{ij}=\langle\alpha_i^\dagger\alpha_j\rangle$, $D_x=(-1)^{n^a_x+n^b_x}$ gives
$\omega_R=\det(1-2C_R)$. For a symmetry $\mathcal A\alpha_i\mathcal A^{-1}=\sum_jJ_{ij}\alpha_j^\dagger$
with site-block-diagonal unitary $J$, invariance gives $C=1-\bar JC^TJ^T$
(unitary) or $C=1-JCJ^\dagger$ (antiunitary), hence
$C_R=1-\tilde J_RX\tilde J_R^\dagger$ with $(X,\tilde J_R)=(C_R^T,\bar J_R)$ or
$(C_R,J_R)$. Thus $\nu_{2|R|+1-k}=1-\nu_k$ and
$\det(1-2C_R)=\prod_{k=1}^{|R|}(1-2\nu_k)(2\nu_k-1)=(-1)^{|R|}u(R)$. The three
examples are $e^{i\pi S^y_{\rm tot}}$ ($a_x\mapsto\pm b_x^\dagger,b_x\mapsto\mp a_x^\dagger$),
$e^{i\pi N/2}e^{i\pi S^y_{\rm tot}}$, and antiunitary $e^{i\pi S^y_{\rm tot}}K$.
\end{proof}

Setting $\zeta=(1-g)/(1+g)$, Eq.~\eqref{eq:ising} becomes
$Z(g)=(1+g)^VU(-\zeta)$ with $U(\zeta)=2^{-V}\sum_Ru(R)\zeta^{|R|}$ and
$Z_0=U(-1)$. Site-local spin rotations preserve $D_x$ (hence $\omega_R$) without
preserving $S^z_{\rm tot}$, whereas spin--orbit coupling, singlet--triplet
mixing, or spin-dependent hopping remove the symmetry hypothesis of
Eq.~\eqref{eq:signlaw} (App.~\ref{app:recpaired}). Within
Prop.~\ref{prop:signlaw}, the Ising expansion is sign-free
($\langle\mathrm{sgn}\rangle_{\rm Ising}=1$) iff $W_\emptyset=W_{\mathcal L}$
($u(R)=0$ for odd $|R|$, automatic for bipartite inter-sublattice singlet BCS
states at $\mu_{\rm ch}=0$ whose occupied projector is invariant under staggered
antiunitary symmetry $\mathcal J_\epsilon$, e.g., at unique gapped half-filling;
see Prop.~\ref{prop:shiba} below and the Ising-center sign-ratio theorem in Ref.~\cite{Petrica2026ComplexityCircuits}).
Moreover, $u$ is the charge weight of the Shiba partner~\cite{Shiba1972}
(Sec.~\ref{sec:Fdef}):

\begin{proposition}[Shiba duality]
\label{prop:shiba}
Let $\mathcal S=\prod_x(c_{x\downarrow}+c^\dagger_{x\downarrow})$ and
$\psi'=\mathcal S\psi$. For every state $\psi$ and $g\in\mathbb C^\times$:
$\mathcal SK\mathcal S^{-1}=V-K$, $W_T(\psi')=W_{\Lambda\setminus T}(\psi)$,
$\omega_{\psi',R}=(-1)^{|R|}\omega_{\psi,R}$, and $Z_\psi(g)=g^VZ_{\psi'}(1/g)$.
\end{proposition}

\begin{proof}
Each $\gamma_x=c_{x\downarrow}+c^\dagger_{x\downarrow}$ obeys $\gamma_x^2=1$,
$\gamma_xc_{x\downarrow}\gamma_x=c^\dagger_{x\downarrow}$, and anticommutes
with other modes. Thus $\mathcal S$ is unitary, $n_{x\downarrow}\mapsto 1-n_{x\downarrow}$,
$n_{x\uparrow}\mapsto n_{x\uparrow}$, $P^d_x\leftrightarrow P^s_x$,
$K\mapsto V-K$, $D_x\mapsto -D_x$, $W_T(\psi')=W_{\Lambda\setminus T}(\psi)$,
and $Z_{\psi'}(g)=g^VZ_\psi(1/g)$. For definite-$S^z_{\rm tot}$ Gaussian $\psi$,
$\psi'$ is a number-conserving Slater state ($N'=N_W$); if
$Z_0(\psi),W_\Lambda(\psi)>0$, comparing $Z_\psi(g)=Z_0(\psi)\prod_\alpha(1+g^2/a_\alpha)$
with $g^VZ_{\psi'}(1/g)$ gives $V/2$ zeros and $a_\alpha(\psi')=1/a_\alpha(\psi)$.
\end{proof}

Related correlator dualities appear in
Refs.~\cite{GebhardVollhardt1988,vanDongenGebhardVollhardt1989}. Under
Prop.~\ref{prop:signlaw}, $u(R)=\omega_{\psi',R}$ and
$U(\zeta)=Z_{\psi'}(g')/(1+g')^V$ ($\zeta=(1-g')/(1+g')$); since the Cayley map
$g\mapsto -\zeta=-(1-g)/(1+g)$ sends $i\mathbb R$ to $|-\zeta|=1$,
Thm.~\ref{thm:zeros} puts every zero of the nonnegative Ising polynomial $U$ on
$|\zeta|=1$, with $a_\alpha(\psi')=1/a_\alpha(\psi)$ whenever $W_\Lambda>0$.

\paragraph*{Where the one object stops and endpoint forms.}
For definite-$S^z_{\rm tot}$ paired inputs, both endpoints keep one-object
forms in $W$: Eq.~\eqref{eq:wnambu} (from
$e^{i\sum_x\theta_x(n_x-1)}=\Gamma(e^{i\Theta\tau^z})$) and
[cf.\ Eq.~\eqref{eq:husimi}]
\begin{equation}
  Q(\lambda)=2^V\big|\langle\Omega_\lambda|\Phi\rangle\big|^2
  =\big|\mathrm{Pf}\big(W^TM_\lambda W\big)\big|^2 ,
  \label{eq:Qpf}
\end{equation}
where skew-symmetric $M_\lambda$ has upper entries $M_\lambda[a_x,b_x]=e^{i\lambda_x}$.
Since the Nambu site vacuum is $|{\downarrow}\rangle$ and
$a^\dagger_xb^\dagger_x|{\downarrow}\rangle=|{\uparrow}\rangle$ is even,
$\langle\Omega_\lambda|=2^{-V/2}\langle{\rm vac}|\exp(\frac12\alpha^TM'\alpha)$
($M'=\pm M_\lambda$); expanding into $\sum_I\mathrm{Pf}(M'_I)\alpha_{i_1}\cdots\alpha_{i_{|I|}}$
against $\pm\det W[I,:]$ via Ishikawa--Wakayama~\cite{IshikawaWakayama1995}
gives Eq.~\eqref{eq:Qpf}. Both endpoints extend to all pure Gaussian inputs:

\begin{proposition}[Endpoint forms for every Gaussian input]
\label{prop:pfaffendpoints}
Let $\Phi$ be pure Gaussian on the $2V$ modes $j=(x,\sigma)$, with Majoranas
$\gamma_{j,1}=c_j+c_j^\dagger$, $\gamma_{j,2}=-i(c_j-c_j^\dagger)$, covariance
$\Gamma_{kl}=\tfrac i2\langle[\gamma_k,\gamma_l]\rangle$,
$J=\bigl(\begin{smallmatrix}0&1\\-1&0\end{smallmatrix}\bigr)$ per mode, and
$D_\theta=\bigoplus_j\mathrm{diag}(1,-\sin\frac{\theta_{x(j)}}2)$.
(i) $w(\theta)=\mathrm{Pf}\,\mathfrak M(\theta)$, with
$\mathfrak M(\theta)=\bigoplus_j\cos\frac{\theta_{x(j)}}2\,J-i\,D_\theta\Gamma D_\theta$.
(ii) $Q(\lambda)=2^V|\langle\Omega_\lambda|\Phi\rangle|^2
=2^{-V}|\mathrm{Pf}(\Gamma+\Gamma_\lambda)|$, with $\Gamma_\lambda$ the
covariance of $\Omega_\lambda$.
\end{proposition}

\begin{proof}
(i) From $n_j-\frac12=\frac i2\gamma_{j,1}\gamma_{j,2}$ and
$(\gamma_{j,1}\gamma_{j,2})^2=-1$,
$e^{i\theta(n_j-1/2)}=c_j-s_j\gamma_{j,1}\gamma_{j,2}$
($c_j=\cos\frac{\theta_{x(j)}}2,s_j=\sin\frac{\theta_{x(j)}}2$). Expanding
$w(\theta)=\sum_S\prod_{j\notin S}c_j\prod_{j\in S}(-s_j)\langle\prod_{j\in S}\gamma_{j,1}\gamma_{j,2}\rangle$
with Wick's theorem $\langle\gamma_{k_1}\cdots\gamma_{k_{2m}}\rangle=\mathrm{Pf}[(-i\Gamma)_{k_ak_b}]$
matches the perfect-matching expansion of $\mathrm{Pf}\,\mathfrak M(\theta)$
termwise: non-crossing intra-mode arcs $(j,1)(j,2)$ carry
$c_j+(-s_j)(-i\Gamma)_{(j,1)(j,2)}$, and selecting $c_j$ outside $S$ leaves
matchings on $S$ weighted by $\prod_{j\in S}(-s_j)$.
(ii) $\Omega_\lambda$ is a Slater determinant in
$(e^{-i\lambda_x}e_{x\uparrow}+e_{x\downarrow})/\sqrt2$, hence pure Gaussian.
For $n$-mode pure Gaussian states~\cite[Def.~1, Eqs.~(12), (15)]{Bravyi2005},
\cite[Sec.~2.4, Eq.~(23), App.~A]{BravyiGosset2016},
$|\langle\psi_1|\psi_2\rangle|^2=2^{-n}|\mathrm{Pf}\,A|$ with
$A=\bigl(\begin{smallmatrix}i\Gamma_1&1\\-1&i\Gamma_2\end{smallmatrix}\bigr)$.
Since $\Gamma_2^2=-1$ gives $(i\Gamma_2)^{-1}=i\Gamma_2$ and $|\mathrm{Pf}\,\Gamma_2|=1$,
Schur complement yields $2^{-n}|\mathrm{Pf}(\Gamma_1+\Gamma_2)|$; put $n=2V$.
\end{proof}

These reduce to Eqs.~\eqref{eq:wslater}, \eqref{eq:wnambu}, and~\eqref{eq:Qpf}
(the Pfaffian sign in~(i) is not the principal branch of $\sqrt{\det\mathfrak M}$).
What fails under pairing is the $\chi$-path between endpoints [Eq.~\eqref{eq:oneobject}]:

\begin{theorem}[Partial-transpose and direct-harmonic obstructions for the $\chi$-interpolation]
\label{thm:pairingnogo}
Let $\mathcal H_c\otimes\mathcal H_d$ be the $(c,d)$ factorization of
App.~\ref{app:functional},
$U(\theta,\chi)=\prod_xe^{i\theta_x\tau^z_x}e^{i\chi\,\mathbf n_x\cdot\boldsymbol\tau_x}$,
and $S^z_{\rm tot}=0$ ($V$ even).
(i) At $\chi=\pi/2$ and $\lambda_x=\varphi_x-\theta_x$,
$U(\theta,\tfrac\pi2)|X,Y\rangle=(-1)^{(|X|-|Y|)/2}e^{i[\lambda(X)-\lambda(Y)]}|Y,X\rangle$.
(ii) For any $\rho=|\Phi\rangle\langle\Phi|$ with $S^z_{\rm tot}=0$,
$\rho^{{\rm T}_d}$ (equivalent under $d_x=c^\dagger_{x\downarrow}$ to
$\rho^{{\rm T}_\downarrow}$) obeys
$\mathrm{Tr}[\rho^{{\rm T}_d}U(\theta,0)]=w(\theta)$ and
$\mathrm{Tr}[\rho^{{\rm T}_d}U(\theta,\tfrac\pi2)]=Q(\varphi-\theta)$.
(iii) Writing $|\Phi\rangle=\sum_{k=1}^r\sqrt{s_k}\,|u_k\rangle_\uparrow\otimes|v_k\rangle_\downarrow$
($s_k>0$), $\mathrm{spec}(\rho^{{\rm T}_\downarrow})=\{s_k\}\cup\{\pm\sqrt{s_ks_l}\}_{k<l}$
(plus zeros). Hence $\rho^{{\rm T}_\downarrow}$ is pure (or $\ge0$) iff $r=1$
($\Phi=\Phi_\uparrow\otimes\Phi_\downarrow$); for definite-$S^z_{\rm tot}$ pure
Gaussian states, the partial-transpose partner $\Phi'$ exists as a pure Slater
state iff all cross-spin pairings vanish (ruling out the
$\rho^{{\rm T}_\downarrow}/\Phi'$ realization, not every positive Gaussian
realization of the scalar expectations).
(iv) Without partial conjugation, $\langle\Phi|U(\theta,\tfrac\pi2)|\Phi\rangle$
pairs $(X,Y)\leftrightarrow(Y,X)$ across all $(X,Y)$. On $V=2$ (writing
$\phi_{ij}=\langle\{i\},\{j\}|\Phi\rangle$ for $|X|=|Y|=1$), this yields
$\langle\Phi|U(\theta,\tfrac\pi2)|\Phi\rangle - Q(\lambda)
= -2\,\mathrm{Re}[\overline{\phi_{hh}}\phi_{dd}e^{i(\lambda_1+\lambda_2)}]
+ 2\,\mathrm{Re}[(\phi_{12}\overline{\phi_{21}}-\phi_{11}\overline{\phi_{22}})e^{i(\lambda_1-\lambda_2)}]$
with $\lambda=\varphi-\theta$. Thus $\overline{\phi_{hh}}\phi_{dd}\neq0$
obstructs direct interpolation via the forbidden $\Delta S^z=\pm2$ harmonic
(and on general $V$ whenever some $|X|\neq|Y|$ pair gives a nonzero harmonic),
while $\phi_{hh}=0$ alone is necessary (when $\phi_{dd}\neq0$) but not
sufficient for $\langle\Phi|U(\theta,\tfrac\pi2)|\Phi\rangle=Q(\varphi-\theta)$:
equality holds on $V=2$ \emph{iff} both $\overline{\phi_{hh}}\phi_{dd}=0$ and
the difference harmonic matches,
$\phi_{12}\overline{\phi_{21}}=\phi_{11}\overline{\phi_{22}}$. Both conditions
hold on the explicit cross-spin-paired $S^z_{\rm tot}=0$ Slater witness
$|\Phi\rangle=(|\{1\},\{1\}\rangle+|\{1,2\},\emptyset\rangle)/\sqrt{2}$ in
$(c,d)$ notation ($Z_0=1/2$, $r=2$, $\phi_{hh}=\phi_{22}=\phi_{12}=\phi_{21}=0$),
where $\langle\Phi|U(\theta,\chi)|\Phi\rangle$ interpolates directly from
$w(\theta)$ to $Q(\varphi-\theta)$ (tensoring with a particle--hole-reflected
copy gives a mean-half-filled $V=4$ witness), whereas $V=2$ witnesses with
$\phi_{hh}=0$ and $\phi_{12}\overline{\phi_{21}}=-\phi_{11}\overline{\phi_{22}}\neq0$
fail to match $Q(\varphi-\theta)$ despite vanishing $\Delta S^z=\pm2$ harmonic.
\end{theorem}

\begin{proof}
(i) At $\chi=\pi/2$, $u_x c^\dagger_x u_x^{-1}=ie^{i\lambda_x}d^\dagger_x$ and
$u_x d^\dagger_x u_x^{-1}=ie^{-i\lambda_x}c^\dagger_x$ give
$U(\theta,\tfrac\pi2)|X,Y\rangle=i^{|X|+|Y|}(-1)^{|X||Y|}e^{i[\lambda(X)-\lambda(Y)]}|Y,X\rangle$;
with $|X|=V/2+k,|Y|=V/2-k$ ($k=(|X|-|Y|)/2$), $i^V(-1)^{V^2/4-k^2}=(-1)^k$.
(ii) From $\langle X,Y|\rho^{{\rm T}_d}|X',Y'\rangle=\phi_{X,Y'}\overline{\phi_{X',Y}}$,
$\chi=0$ gives $w(\theta)$, while~(i) at $\chi=\pi/2$ gives
$\sum_{X,Y}(-1)^{(|X|-|Y|)/2}e^{i[\lambda(X)-\lambda(Y)]}\phi_{X,X}\overline{\phi_{Y,Y}}
=|\sum_{|X|=V/2}\langle X|\Phi\rangle e^{i\lambda(X)}|^2=Q(\varphi-\theta)$.
(iii) In $\{|u_k\rangle_\uparrow\otimes|\overline{v_l}\rangle_\downarrow\}$,
$\rho^{{\rm T}_\downarrow}$ splits into $r$ scalars $s_k$ and $r(r-1)/2$
blocks $\bigl(\begin{smallmatrix}0&\sqrt{s_ks_l}\\ \sqrt{s_ks_l}&0\end{smallmatrix}\bigr)$
(eigenvalues $\pm\sqrt{s_ks_l}$), so $\rho^{{\rm T}_\downarrow}\ge0$ iff $r=1$
iff $\langle c_{x\uparrow}c_{y\downarrow}\rangle_\Phi=0$ for all $x,y$.
(iv) Substituting~(i) into $\langle\Phi|U(\theta,\tfrac\pi2)|\Phi\rangle$ pairs
$(X,Y)\leftrightarrow(Y,X)$; on $V=2$, the $(dd,hh)$ pair contributes
$-2\,\mathrm{Re}[\overline{\phi_{hh}}\phi_{dd}e^{i(\lambda_1+\lambda_2)}]$,
while the $|X|=|Y|=1$ terms yield
$|\phi_{11}|^2+|\phi_{22}|^2+2\,\mathrm{Re}[\phi_{12}\overline{\phi_{21}}e^{i(\lambda_1-\lambda_2)}]$,
whose difference from
$Q(\lambda)=|\phi_{11}e^{i\lambda_1}+\phi_{22}e^{i\lambda_2}|^2$
is $2\,\mathrm{Re}[(\phi_{12}\overline{\phi_{21}}-\phi_{11}\overline{\phi_{22}})e^{i(\lambda_1-\lambda_2)}]$.
Linear independence of $e^{\pm i(\lambda_1+\lambda_2)}$ and
$e^{\pm i(\lambda_1-\lambda_2)}$ gives the necessity and sufficiency of
$\overline{\phi_{hh}}\phi_{dd}=0$ and
$\phi_{12}\overline{\phi_{21}}=\phi_{11}\overline{\phi_{22}}$.
For $|\Phi\rangle=c_1^\dagger\frac{d_1^\dagger+c_2^\dagger}{\sqrt2}|0_{c,d}\rangle
=(|\{1\},\{1\}\rangle+|\{1,2\},\emptyset\rangle)/\sqrt2$, both conditions hold
and $U(\theta,\tfrac\pi2)$ fixes $|\{1\},\{1\}\rangle$ while mapping
$|\{1,2\},\emptyset\rangle$ to the absent $|\emptyset,\{1,2\}\rangle$, yielding
$\langle\Phi|U(\theta,0)|\Phi\rangle=\tfrac12(1+e^{i(\theta_1+\theta_2)})=w(\theta)$
and $\langle\Phi|U(\theta,\tfrac\pi2)|\Phi\rangle=\tfrac12=Q(\varphi-\theta)$.
By contrast, the $V=2$ cross-spin-paired Slater state
$|\Phi'\rangle=\tfrac{1}{\sqrt5}(c_1^\dagger+d_1^\dagger+id_2^\dagger)(c_2^\dagger+d_1^\dagger+id_2^\dagger)|0_{c,d}\rangle
=\tfrac{1}{\sqrt5}(|\{1,2\},\emptyset\rangle+|\{1\},\{1\}\rangle+i|\{1\},\{2\}\rangle-|\{2\},\{1\}\rangle-i|\{2\},\{2\}\rangle)$
($Z_0=2/5$) has $\phi_{hh}=0$ (since $(d_1^\dagger+id_2^\dagger)^2=0$) yet
$\phi_{12}\overline{\phi_{21}}=-i/5=-\phi_{11}\overline{\phi_{22}}\neq0$, so at
$\lambda=(\tfrac\pi2,0)$ one gets
$\langle\Phi'|U(\theta,\tfrac\pi2)|\Phi'\rangle=4/5\neq0=Q(\lambda)$.
\end{proof}

Even in the symmetric class, only $Z=Z_s$ (Thm.~\ref{thm:thetaLY}) survives;
pointwise $w(\theta)=Q(\varphi-\theta)$ fails whenever both defect channels
appear:

\begin{proposition}[No pointwise relabelling]
\label{prop:norelabel}
Let $\Phi$ have definite $S^z_{\rm tot}$ with $W^{dd}_{xy}+W^{hh}_{xy}>0$ and
$W^{dh}_{xy}+W^{dh}_{yx}>0$ for some $(x,y)$. Then no constant $c$ and signed
permutation $S$ satisfy $w(\theta)=Q(c+S\theta)$ for all $\theta$.
\end{proposition}

\begin{proof}
From $w(\theta)=\sum_{m\in\{-1,0,1\}^V}\mathrm{Prob}_\Phi(n-1=m)e^{i\theta\cdot m}$,
$\hat w(e_x-e_y)=W^{dh}_{xy}$, $\hat w(e_y-e_x)=W^{dh}_{yx}$,
$\hat w(e_x+e_y)=W^{dd}_{xy}$, and $\hat w(-e_x-e_y)=W^{hh}_{xy}$, whereas
$Q(\lambda)=\sum_{\sigma,\sigma'}\overline{\phi(\sigma)}\phi(\sigma')
e^{i\lambda\cdot(n_\uparrow(\sigma')-n_\uparrow(\sigma))}$ has only
frequencies with $\sum_xm_x=0$. If $w(\theta)=Q(c+S\theta)$, the induced signed
permutation $S'$ gives $|\hat w(m)|=|\hat Q(S'm)|$; writing
$S'(e_x\pm e_y)=\epsilon_xe_{x'}\pm\epsilon_ye_{y'}$, one of
$\epsilon_x\pm\epsilon_y$ equals $\pm2$, forcing $\hat Q$ to vanish on either
$\pm S'(e_x+e_y)$ or $\pm S'(e_x-e_y)$, a contradiction.
\end{proof}

\subsection{Level 2: Solvable paired models and projection-driven transitions}

\paragraph*{A projection-driven transition on a gapped path.}
Mac\^edo \emph{et al.}~\cite{Macedo2025} constructed a gapped path $\Phi(s)$
($0\le s\le1$) of paired, spin-mixing square-lattice Majorana ground states of
$H(s)=(1-s)H_0+sH_1+\alpha s(1-s)\delta H$ ($\alpha=4$) whose projection
interpolates from Wen's $\mathbb Z_2$ plaquette state~\cite{Wen2003} ($s=0$,
TEE $\log2$) to a polarized product state ($s=1$, TEE $0$) via a
projection-driven transition near $s_c\in(0.1,0.2)$ analogous to the toric-code
field transition~\cite{TrebstEtAl2007} (analyzed in the two readings of
Sec.~\ref{sec:functional}). On an even $L\times L$ torus, $H(s)$ decouples into
$L/2$ diagonal components; assuming each component pair chart $T_c$ is
nonsingular, summing squared normalized component Pfaffians (each carrying the
chart factor $\det(1+T_c^\dagger T_c)^{-1/2}$, which cancels out of the
parity-gap ratio $\lambda_-/\lambda_+$ below while fixing exact $Z_0(s)$)
writes $Z_0(s)=\|P_G\Phi(s)\|^2$ as the trace of a nonnegative transfer kernel
$K_s=K_{s,+}\oplus K_{s,-}$ graded by diagonal down-spin parity (odd block
matching the one-flux magnetic sector~\cite{Macedo2025}), while
Prop.~\ref{prop:ising} gives $Z_0(s)=2^{-V}\sum_R\omega_{s,R}$.

\begin{proposition}[Defects as parity-sector insertions on the Mac\^edo cylinder]
\label{prop:macedo}
On an infinite cylinder with even diagonal circumference and even-sector
boundary conditions, suppose every diagonal component has even relative parity
to the polarized state and $K_{s,+}\ge0$ is primitive with spectral radius
$\lambda_+>0$; let $\lambda_-\ge0$ be the spectral radius of $K_{s,-}$.
(i) A defect on even sublattice $A_j$ flips component parity by one, so its
kernel $K^d_s\ge0$ maps strictly off-block ($K^d_{+-},K^d_{-+}$). If
$\lambda_-=0$, $K_{s,-}$ is nilpotent and $W(x,y)/W_\emptyset=0$
($x\in A_j,y\in A_{j+k}$) for large $k$; if $\lambda_->0$,
$W(x,y)/W_\emptyset\le e^{-k\,\rho(s)+o(k)}$ with parity gap
$\rho(s)=\log(\lambda_+/\lambda_-)$ per component (two lattice diagonals).
(ii) If also $K_{s,-}$ is primitive with $0<\lambda_-<\lambda_+$ and
$K^d_{+-},K^d_{-+}\neq0$, then
$W(x,y)/W_\emptyset=C_{xy}\,e^{-k\,\rho(s)}(1+o(1))$ with $C_{xy}>0,\rho(s)>0$.
\end{proposition}

\begin{proof}
\emph{Step~1: decoupling.}
$H(s)$~\cite{Macedo2025} uses four Majoranas $\gamma^{0,1,2,3}_r$ per site:
$H_0=-\sum_r(i\gamma^1_r\gamma^3_{r+\hat x}+i\gamma^2_r\gamma^0_{r+\hat y})$,
$H_1=-\sum_r(i\gamma^0_r\gamma^3_r+i\gamma^2_r\gamma^1_r)$,
$\delta H=-\sum_{r\in A}(i\gamma^0_r\gamma^1_r+i\gamma^3_r\gamma^2_r)$ ($A$ even
sublattice), with $f_{r\uparrow}=(\gamma^0_r+i\gamma^3_r)/2$,
$f_{r\downarrow}=(\gamma^2_r-i\gamma^1_r)/2$. On diagonals $A_j,B_j$
($x+y\equiv 2j,2j+1\pmod L$), every bond lies in one of the $L/2$ disjoint sets
$\mathcal C_j=\{\gamma^{0,1,2,3}_r:r\in A_j\}\cup\{\gamma^{0,3}_r:r\in B_j\}\cup\{\gamma^{2,1}_r:r\in B_{j-1}\}$
(all $H_0,H_1,\delta H$ bonds from $A_j$ and the $H_0,i\gamma^2_r\gamma^1_r$
bonds from $B_{j-1}$ lie in $\mathcal C_j$; $i\gamma^0_r\gamma^3_r$ on $B_{j-1}$
lies in $\mathcal C_{j-1}$), factorizing $\Phi(s)$ into $L/2$ definite-parity
components.

\emph{Step~2: parity-graded transfer.}
Relative to the polarized reference, $a_{r0}=f^\dagger_{r\uparrow}$ and
$a_{r1}=f_{r\downarrow}$ have $0$ modes for $\uparrow$, $2$ for $\downarrow$,
and $1$ for a defect ($a_{r0}$ occupied for a holon, $a_{r1}$ occupied for a doublon). On $A_j$, both
lie in $\mathcal C_j$; on $B_j$, $a_{r0}\in\mathcal C_j,a_{r1}\in\mathcal C_{j+1}$.
Even relative component parity forces $|b|+|c|$ even for down-spin bits $b,c$
on $B_{j-1},B_j$, so summing squared amplitudes over $A_j$ spins yields
$K_s=K_{s,+}\oplus K_{s,-}\ge0$, while a defect on $A_j$ adds one mode to
$\mathcal C_j$, making $K^d_s\ge0$ parity-flipping.

\emph{Step~3: decay rate.}
In the even cylinder sector ($x\in A_j,y\in A_{j+k}$),
$W(x,y)/W_\emptyset=(\ell_+|K^dK_{s,-}^{k-1}K^d|r_+)/[\lambda_+^{k+1}(\ell_+|r_+)]$
(positive Perron vectors $\ell_+,r_+$ of $K_{s,+}$). If $\lambda_-=0$, $K_{s,-}$
is nilpotent and the numerator vanishes for $k>\dim K_{s,-}$; if $\lambda_->0$,
Gelfand's formula gives $W(x,y)/W_\emptyset\le e^{-k\rho(s)+o(k)}$
($\rho(s)=\log(\lambda_+/\lambda_-)$). When $K_{s,-}$ is primitive with
$0<\lambda_-<\lambda_+$ and $K^d_{+-},K^d_{-+}\neq0$, entrywise positivity of
$\ell_\pm,r_\pm$ gives
$C_{xy}=(\ell_+|K^d_{+-}|r_-)(\ell_-|K^d_{-+}|r_+)/[\lambda_+\lambda_-(\ell_+|r_+)(\ell_-|r_-)]>0$
and $W(x,y)/W_\emptyset=C_{xy}e^{-k\rho(s)}(1+o(1))$.
\end{proof}

Torus Monte Carlo cross-checks against the magnetic-flux free energy
$\Delta\mathcal F_m$~\cite{Macedo2025} are in App.~\ref{app:recpaired}.

\begin{observation}[Finite-width Mac\^edo primitivity check]
\label{obs:macedo_widths}
Direct construction of the $2^L\times2^L$ transfer kernel $K_s$ at widths
$L=4,6$ and nonsymmetric dense/Arnoldi spectra at $L=8$ verify primitivity of
$K_{s,+}$ and $K_{s,-}$, nonvanishing flip blocks $K^d_{+-},K^d_{-+}$, and
strict gap $0<\lambda_-<\lambda_+$ at the sampled $s$ values reported in
App.~\ref{app:recpaired} (e.g.\ $s\in[0.05,0.22]$; continuum-wide behavior
between sampled points is not analytically certified here).
\end{observation}

\paragraph*{Spin mixing.}
Without definite $S^z_{\rm tot}$, Thm.~\ref{thm:zeros},
Props.~\ref{prop:ising}, \ref{prop:shiba}, \ref{prop:pfaffendpoints},
\ref{prop:nogo} (ruling out universal raw correlator bounds),
Thm.~\ref{thm:thetaLY} (symmetric inputs), Lem.~\ref{lem:covariance}, and
Thm.~\ref{thm:concurrence} apply, while Props.~\ref{prop:signlaw},
\ref{prop:kappaP}, spin-zero self-reciprocity, and Eq.~\eqref{eq:Qpf} fail. On the Rashba Kane--Mele model
($\lambda_R$), exponents and
$2\|\langle\mathbf S_x\otimes\mathbf S_y\rangle\|/\sqrt{W^{dh}_{xy}W^{dh}_{yx}}$
drift by $O(\lambda_R^2)$ on accessible sizes (App.~\ref{app:recpaired}).

\paragraph*{The Kitaev input.}
In Kitaev's honeycomb model~\cite{Kitaev2006} with Majoranas
$(b^x_x,b^y_x,b^z_x,c_x)$, $c_{x\uparrow}=(b^x_x+ib^y_x)/2$ and
$c_{x\downarrow}=(b^z_x+ic_x)/2$ give $b^x_xb^y_xb^z_xc_x=D_x$, identifying
Kitaev's gauge projection with Gutzwiller projection of a paired, spin-mixing
Gaussian state at fixed $u_{xy}=\pm1$~\cite{BurnellNayak2011} (torus
fermion-parity sectors in Ref.~\cite[Eqs.~(6), (7), (10)]{PedrocchiChesiLoss2011};
exact pair-product representations in Refs.~\cite{JinTuZhou2020,MisawaIdo2026}).

\begin{proposition}[Kitaev input]
\label{prop:kitaev}
Let $\Phi$ have definite fermion parity and be an eigenstate of every bond
operator $ib^a_xb^a_y$ of a connected graph in which each $b^a_x$ lies in
exactly one bond. Then $\omega_R=0$ for $\emptyset\ne R\ne\Lambda$ and
$\omega_\Lambda=\sigma=\pm1$. If $\sigma=+1$, then $W_T/W_\emptyset=1$ (even $|T|$),
$W_T=0$ (odd $|T|$), and
\begin{equation}
  \frac{Z(g)}{Z_0}=\frac{(1+g)^V+(1-g)^V}{2},
  \qquad
  a_k=\tan^2\frac{(2k+1)\pi}{2V},
  \label{eq:kitaev}
\end{equation}
with $V$ even, $k=0,\dots,V/2-1$. If $\sigma=-1$, then $Z_0=0$.
\end{proposition}

\begin{proof}
A Majorana $\gamma$ and a product $\Gamma$ of $k$ distinct Majoranas obey
$\gamma\Gamma=(-1)^k\Gamma\gamma$ ($\gamma\notin\Gamma$) and
$(-1)^{k-1}\Gamma\gamma$ ($\gamma\in\Gamma$). For $\emptyset\ne R\ne\Lambda$,
connectivity gives a bond $P=ib^a_xb^a_y$ ($P\Phi=u\Phi,u=\pm1$) with
$x\in R,y\notin R$. Since $D_R=\prod_{z\in R}b^x_zb^y_zb^z_zc_z$ ($4|R|$
Majoranas) contains $b^a_x$ but not $b^a_y$, $PD_R=-D_RP$, so
$\omega_R=u\langle D_RP\rangle=-u^2\omega_R=0$. Definite parity gives
$\omega_\Lambda=\langle(-1)^{N-V}\rangle=\sigma=\pm1$; Prop.~\ref{prop:ising}
yields $Z(g)=2^{-V}[(1+g)^V+\sigma(1-g)^V]$ and
$W_T=2^{-V}[1+\sigma(-1)^{|T|}]$ ($Z_0=0$ for $\sigma=-1$; for $\sigma=+1$,
$(1+g)/(1-g)=e^{i\pi(2k+1)/V}$ gives $g=i\tan[(2k+1)\pi/(2V)]$).
\end{proof}

\subsection{Paired and spin-mixing classification, Pfaffian rigidity, and odd-cell fMPS}
\label{app:sm_paired}

\subsubsection{Paired and spin-mixing classification and Pfaffian rigidity}

Extending App.~\ref{app:classification}, define antiunitary
$\mathcal J'_s=e^{i\pi N_\uparrow}\mathcal J_s$
($\mathcal J'_s c_{x\uparrow}\mathcal J'_s{}^{-1}=s_xc^\dagger_{x\downarrow}$,
$\mathcal J'_s c_{x\downarrow}\mathcal J'_s{}^{-1}=s_xc^\dagger_{x\uparrow}$)
and unitary Nambu swap $\mathcal U$
($\mathcal U c_{x\uparrow}\mathcal U^{-1}=c^\dagger_{x\downarrow}$,
$\mathcal U c_{x\downarrow}\mathcal U^{-1}=c^\dagger_{x\uparrow}$). For
invertible diagonal $D=\bigoplus_x\mathrm{diag}(p_x,q_x)$ on site-major
$(a_x,b_x)$ with $\Gamma_N(D)|W\rangle\propto|DW\rangle$, set
$\hat{\mathcal O}^P=\{\Phi:\exists D,s,\,\mathcal J_s\Gamma_N(D)\Phi\propto\Gamma_N(D)\Phi\}$,
$\hat{\mathcal O}^{P'}=\{\Phi:\exists D,s,\,\mathcal J'_s\Gamma_N(D)\Phi\propto\Gamma_N(D)\Phi\}$,
$\hat{\mathcal O}^{P*}=\{\Phi:\exists D,\,\mathcal U\Gamma_N(D)\Phi\propto\Gamma_N(D)\Phi\}$,
with $\mathcal O^P\subset\hat{\mathcal O}^P$ the frame-only subset obeying
Thm.~\ref{thm:thetaLY} for $\hat R=\prod_xe^{i\varphi_xS^z_x}$.

\begin{lemma}[Nambu symmetry and tilt dictionary]
\label{lem:nambudict}
Set $j_s=\bigoplus_xs_x\bigl(\begin{smallmatrix}0&1\\-1&0\end{smallmatrix}\bigr)$,
$j'_s=\bigoplus_xs_x\bigl(\begin{smallmatrix}0&1\\1&0\end{smallmatrix}\bigr)$,
$u=\bigoplus_x\bigl(\begin{smallmatrix}0&1\\1&0\end{smallmatrix}\bigr)$.
(i) $\mathcal J_s,\mathcal J'_s,\mathcal U$ fix $|\mathrm{vac}_N\rangle$ up to
phase and map $|W\rangle$ to $|j_s^{\rm T}\overline W\rangle$,
$|j'_s{}^{\rm T}\overline W\rangle$, $|uW\rangle$.
(ii) For $p_x,q_x\in\mathbb C^\times$ with complex logarithms $\log p_x,\log q_x$,
$\Gamma_N(D)=\mathrm{const}\cdot e^{\sum_x\mu_x(n_x-1)+\sum_x\zeta_xS^z_x}$
with $\mu_x=\tfrac12(\log p_x-\log q_x)$, $\zeta_x=\log p_x+\log q_x$.
(iii) Charge phases ($\mu_x\in i\mathbb R,\zeta_x=0$) and real spin tilts
($\mu_x=0,\zeta_x\in\mathbb R$) commute with $\mathcal J_s,\mathcal J'_s$, so
$\hat{\mathcal O}^P$ is the real-charge-tilt orbit of $\mathcal O^P$.
\end{lemma}

\begin{proof}
(i) Antiunitary $\mathcal J_s a_x^\dagger\mathcal J_s^{-1}=s_x b_x^\dagger$,
$\mathcal J_s b_x^\dagger\mathcal J_s^{-1}=-s_x a_x^\dagger$ fix
$|\mathrm{vac}_N\rangle$ up to phase and send $|W\rangle\mapsto|j_s^{\rm T}\overline W\rangle$;
replacing $-s_x$ by $+s_x$ gives $\mathcal J'_s$, and linearity gives $\mathcal U$.
(ii) $n_x-1=n^a_x-n^b_x$ and $S^z_x=\tfrac12(n^a_x+n^b_x-1)$ give
$\mu_x(n_x-1)+\zeta_xS^z_x=(\mu_x+\zeta_x/2)n^a_x+(-\mu_x+\zeta_x/2)n^b_x-\zeta_x/2$.
(iii) $\mathcal J_s(n_x-1)\mathcal J_s^{-1}=-(n_x-1)$ and
$\mathcal J_sS^z_x\mathcal J_s^{-1}=S^z_x$ commute $\mathcal J_s,\mathcal J'_s$
with $i\theta_x(n_x-1)$ ($\theta_x\in\mathbb R$) and $\zeta_xS^z_x$
($\zeta_x\in\mathbb R$), while $e^{i\pi S^z_x}$ flips $s_x$.
\end{proof}

\begin{proposition}[Paired linear test]
\label{prop:pairedlineartest}
Let $W_\perp$ span $\mathcal W^\perp$ ($2V\times(2V-N_W)$), set
$K_{\alpha,\beta}=\bigoplus_{x=1}^V\bigl(\begin{smallmatrix}0&-\alpha_x\\
\beta_x&0\end{smallmatrix}\bigr)$ ($(\alpha,\beta)\in\mathbb C^{2V}$),
$\mathcal K^-=\{(\alpha,\beta):W_\perp^\dagger K_{\alpha,\beta}\overline W=0\}$,
and $\mathcal K^+=\{(\alpha,\beta):W_\perp^\dagger K_{\alpha,\beta}W=0\}$.
(i) $\Phi\in\hat{\mathcal O}^P$ (resp.\ $\hat{\mathcal O}^{P'}$) iff
$\mathcal K^-$ contains $(\alpha,\beta)$ with $\alpha_x\bar\beta_x>0$ (resp.\ $<0$)
for all $x$; $\Phi\in\hat{\mathcal O}^{P*}$ iff $\mathcal K^+$ contains a
nowhere-zero element.
(ii) Given nowhere-zero $K^0\in\mathcal K^\pm$, $\mathcal K^\pm=\{FK^0\}$ with
$F$ constant on connected components of $P_{\mathcal W}=WW^\dagger$, permuted
as an involution by $\sigma(a_x)=b_x$. On $\mathcal K^-$, fixed components
($\sigma(C)=C$) have real $r_x=\alpha_x\bar\beta_x$ of invariant sign
($r_C>0$: $\mathcal J$-type; $r_C<0$: $\mathcal J'$-type), while swapped pairs
$\{C,\sigma(C)\}$ admit both signs (on $\mathcal K^+$, $\alpha_x\beta_x$ is the
component invariant; for $W=U_\uparrow\oplus\overline{U_h}$, $\mathcal K^\pm$
reduce to Prop.~\ref{prop:lineartest}(i),(iv); $O(V^3)$ Gram implementation in
Ref.~\cite{Petrica2026ComplexityCircuits} and feasibility in Prop.~\ref{prop:bcfeas}(1)).
(iii) For $\Phi\in\hat{\mathcal O}^P$ ($\alpha_x\bar\beta_x=1$,
$\rho_x=|\beta_x|=1/|\alpha_x|$) with $Z_0>0$, every $T\subseteq\Lambda$ obeys
the paired extension of Eq.~\eqref{eq:tiltmatched},
\begin{equation}
  \begin{gathered}
    \Big\langle\prod_{x\in T}\mathbf m_x\cdot\boldsymbol\sigma_x\Big\rangle_\Psi
    =\sum_{T_2\sqcup T_0=T}\frac{\rho^{T_2}}{\rho^{T_0}}\,
    \frac{W_{T_2,T_0}}{W_\emptyset}, \\
    \psi_x=\frac{\pi}{2}-\arg\alpha_x,
  \end{gathered}
\end{equation}
with $\mathbf m_x=(\cos\psi_x,\sin\psi_x,0)$ (allowing $|T_2|\neq|T_0|$) and
$\kappa^P_{xy}=1$ whenever $W(x,y)>0$; for $\Phi\in\hat{\mathcal O}^{P'}$
($\alpha_x\bar\beta_x=-1$, $\rho_x=|\beta_x|$),
\begin{equation}
  \begin{gathered}
    \Big\langle\prod_{x\in T}\mathbf m'_x\cdot\boldsymbol\sigma_x\Big\rangle_\Psi
    =\sum_{T_2\sqcup T_0=T}(-1)^{(|T_2|-|T_0|)/2}\,
    \frac{\rho^{T_2}}{\rho^{T_0}}\,\frac{W_{T_2,T_0}}{W_\emptyset}, \\
    \psi'_x=-\arg\alpha_x,
  \end{gathered}
\end{equation}
both sides vanishing for odd $|T|$. Moreover $\hat{\mathcal O}^P$ requires
$N_W$ even (Kramers constraint).
\end{proposition}

\begin{proof}
(i) By Lem.~\ref{lem:nambudict}(i), $\mathcal J_s\Gamma_N(D)\Phi\propto\Gamma_N(D)\Phi$
iff $K\overline{\mathcal W}=\mathcal W$ with $K=D^{-1}j_s^{\rm T}\overline D=K_{\alpha,\beta}$,
$\alpha_x=s_x\bar q_x/p_x,\beta_x=s_x\bar p_x/q_x$ ($\alpha_x\bar\beta_x=1$);
$\mathcal J'_s$ gives $\alpha_x\bar\beta_x=-1$, and $\mathcal U$ gives
$K\mathcal W=\mathcal W$ ($\alpha_x\beta_x=-1$). Conversely, if
$K_{\alpha,\beta}\overline{\mathcal W}\subseteq\mathcal W$ with
$\alpha_x\bar\beta_x>0$ (or $<0$), invertibility gives equality, and
$A=K_{\alpha,\beta}\circ\mathrm{conj}$ obeys $A^2=-\mathrm{diag}(r_x,\bar r_x)$
($r_x=\alpha_x\bar\beta_x$), constant on each component $C$ of $P_{\mathcal W}$
(Lem.~\ref{lem:stab}). By~(ii), on fixed $C$, $r_x=\bar r_x\equiv r_C\in\mathbb R$,
so rescaling by $|r_C|^{-1/2}I_C$ sets $r'_x=\mathrm{sgn}(r_C)=\pm1$; on
swapped $\{C,\sigma(C)\}$, rescaling $C$ by $\pm r_C^{-1}I_C$ sets $r'_x=\pm1$;
taking $s\equiv1,p_x=1,q_x=\pm\bar\alpha'_x$ recovers $D$. For $\mathcal K^+$,
$K_{\alpha,\beta}^2=-\mathrm{diag}(\alpha_x\beta_x,\alpha_x\beta_x)$ rescales
to $\alpha'_x\beta'_x=-1$, solved by $D=\mathrm{diag}(1,-\alpha'_x)$.

(ii) For $K,K^0\in\mathcal K^\pm$ ($K^0$ invertible), diagonal $K(K^0)^{-1}$
stabilizes $\mathcal W$, so $K=FK^0$ (Lem.~\ref{lem:stab}). Because $K^0$ sends
$\mathbb C^C\to\mathbb C^{\sigma(C)}$ and $\overline{\mathcal W}$ (or $\mathcal W$)
onto $\mathcal W$, $\sigma(C)$ is a single component. Under $K\mapsto FK$,
$r_x$ scales by $|f_C|^2>0$ on fixed $C$ and by $f_C\bar f_{\sigma(C)}$ on
swapped pairs; for $W=U_\uparrow\oplus\overline{U_h}$, $\{a_x\},\{b_x\}$ swap,
reducing $\mathcal K^-$ to $\hat{\mathcal O}$ and $\mathcal K^+$ to $\hat{\mathcal O}^*$.

(iii) For $\Phi\in\hat{\mathcal O}^P$ ($\alpha_x\bar\beta_x=1$),
$\Gamma_N(\mathrm{diag}(1,\bar\alpha_x))\Phi/\|\cdot\|$ is $\mathcal J_1$-symmetric;
by Lem.~\ref{lem:nambudict}(ii)--(iii), absorbing charge phases and real spin
tilts gives $\Phi\propto e^{\frac12\sum_x\log|\alpha_x|(n_x-1)}e^{i\sum_x\arg\alpha_x S^z_x}\Phi_2$
($\mathcal J_1\Phi_2\propto\Phi_2$). Thm.~\ref{thm:thetaLY} with
$2\tilde S^y_x=\sin(\arg\alpha_x)\sigma^x_x+\cos(\arg\alpha_x)\sigma^y_x=\mathbf m_x\cdot\boldsymbol\sigma_x$
($\psi_x=\pi/2-\arg\alpha_x$) and defect rescaling
$|\alpha|^{T_2}|\alpha|^{-T_0}=\rho^{-T_2}\rho^{T_0}$ give the first identity;
$\kappa^P_{xy}=1$ follows from Prop.~\ref{prop:kappaP}(ii)--(iii). For
$\hat{\mathcal O}^{P'}$, the same gives $\mathcal J'_1$-symmetric $\Xi$ rotated
by $\hat R'=\prod_x e^{i(\arg\alpha_x+\pi)S^z_x}$. Adapting Lem.~\ref{lem:balanced}
to $W_\varepsilon=\prod_{x\in T}e^{\frac{i\pi}{2}(n_x-1)}e^{i\pi\varepsilon_xS^x_x}$
retains only balanced $\varepsilon$ ($\sum_T\varepsilon_x=0$, killing odd $|T|$),
while $\prod_{x\in T}[i(P^{dd}_x-P^{hh}_x)]=2^{-|T|}\sum_\varepsilon W_\varepsilon$
and $\prod_{x\in T}\sigma^x_x=(2i)^{-|T|}\sum_\varepsilon(\prod_T\varepsilon_x)W_\varepsilon$
agree up to $i^{|T|}(-1)^{|T_0|}=(-1)^{(|T_2|-|T_0|)/2}$ for even $|T|$;
Lem.~\ref{lem:conditioning}, $\hat R'$, and tilting give the second identity.
On $\hat{\mathcal O}^P$, $A=K_{\alpha,\beta}\circ\mathrm{conj}$ obeys
$A^2=-I_{\mathcal W}$, forcing $N_W$ even.
\end{proof}

\begin{theorem}[Complete paired criterion $M^P$]
\label{thm:MP}
Let $\Phi$ have definite $S^z_{\rm tot}$, $\sigma$ swap $a_x\leftrightarrow b_x$
with $\Sigma=\bigoplus_x\bigl(\begin{smallmatrix}0&1\\1&0\end{smallmatrix}\bigr)$,
and say $\Phi$ obeys \emph{criterion $M^P$} if $\exists t_x>0$ with
$\mathrm{Prob}_\Phi(\sigma c)=t^{T_2(c)}t^{-T_0(c)}\mathrm{Prob}_\Phi(c)$ for
all configurations $c$. Put $D=\bigoplus_x\mathrm{diag}(t_x^{1/4},t_x^{-1/4})$
and let $P^D$ project onto $D\mathcal W$ with components $\{B_k\}$.
(i) $M^P$ holds with weights $t$ iff $P^D$ and $\Sigma P^D\Sigma$ have equal
principal minors of all orders.
(ii) Equivalently (with no cut side-conditions), $\sigma$ permutes $\{B_k\}$ as
an involution, and on each fixed block and one member of each swapped pair,
$(\Sigma P^D\Sigma)_{B_k}=u_k\,\mathcal C_k(P^D_{B_k})\,u_k^\dagger$ with
diagonal unitary $u_k$ and $\mathcal C_k$ composing fewer than $2|B_k|$ partial
conjugations across cuts (Lem.~\ref{lem:partialconj}) and possibly global conjugation.
(iii) If $\mathcal C_k\in\{\mathrm{id},\mathrm{conj}\}$ for all $k$ (e.g.\ no
cuts, $|B_k|\le3$, or real up to gauge), irreducible $P^D$ implies
$\Phi\in\hat{\mathcal O}^P\cup\hat{\mathcal O}^{P'}\cup\hat{\mathcal O}^{P*}$,
and generally each fixed block is independently $\mathcal J$-, $\mathcal J'$-,
or $\mathcal U$-type and each swapped pair is $(\mathcal J/\mathcal J')$- or
$\mathcal U$-type. Conversely every
$\Phi\in\hat{\mathcal O}^P\cup\hat{\mathcal O}^{P'}\cup\hat{\mathcal O}^{P*}$
obeys $M^P$ with $t_x=|\beta_x/\alpha_x|$.
(iv) Both reducible mixed-type and irreducible one-cut inputs satisfy $M^P$
outside $\hat{\mathcal O}^P\cup\hat{\mathcal O}^{P'}\cup\hat{\mathcal O}^{P*}$.
\end{theorem}

\begin{proof}
(i) $\sigma^2=\mathrm{id}$ fixes any proportionality factor to $1$. With
orthonormal $W^D=DWR$ and $P^D=W^D(W^D)^\dagger$,
$p^D_I=|\det R|^2t^{T_2(I)/2}t^{-T_0(I)/2}p_I$, so $M^P$ holds iff
$p^D_{\sigma I}=p^D_I$ for all $|I|=N_W$, equivalently equality of all
principal minors of $P^D$ and $\Sigma P^D\Sigma$ via
$\det P^D[S]=\sum_{I\supseteq S}p^D_I$ (Lem.~\ref{lem:oblique} at
$U_\uparrow=U_h=W^D,\lambda=0$).
(ii) By Lem.~\ref{lem:mindet}, $P^D$ and $\Sigma P^D\Sigma$ share components
$\{B_k\}$ permuted by $\sigma$; Thm.~\ref{thm:chargefibre}
(Sec.~\ref{app:sm_classification}) per fixed block and swapped-pair
representative gives~(ii).
(iii) $\mathcal C_k=\mathrm{id}$ gives $\mathcal U$-type and $\mathrm{conj}$
gives $\mathcal J$/$\mathcal J'$-type (both on swapped pairs), recovering
$\hat{\mathcal O}^P\cup\hat{\mathcal O}^{P'}\cup\hat{\mathcal O}^{P*}$ for
irreducible $P^D$; the converse follows from $W=K_{\alpha,\beta}W^{(*)}R$.
(iv) For an explicit reducible witness on $V=6$ ($N_W=6$), take the
isometric column normalization of the site-major block-diagonal frame
$W=J\oplus K\oplus I_2$ with
$J=\bigl(\begin{smallmatrix}1&0&1&-1&1&i\\0&1&1&1&i&1\end{smallmatrix}\bigr)^{\rm T}$
(sites $1\text{--}3$) and
$K=\bigl(\begin{smallmatrix}1&1&1&1\\i&-i&2i&-2i\end{smallmatrix}\bigr)^{\rm T}$
(sites $4\text{--}5$). Exact maximal-minor enumeration gives $Z_0=9/50$ and
exact $\Sigma$-invariance of all basis probabilities at $t=1$; on the
$J$-block $\mathcal K^-$ is one-dimensional with $\alpha_x\bar\beta_x=+1>0$
($\mathcal J$-type fixed component) and $\mathcal K^+=\{0\}$, whereas on the
$K$-block $\mathcal K^-$ is one-dimensional with $\alpha_x\bar\beta_x=-1<0$
($\mathcal J'$-type fixed component), ruling out any global $\mathcal J$,
$\mathcal J'$, or $\mathcal U$ witness (note that a two-site Kramers
$\mathcal J_1$ block always admits an equatorial $\mathcal U$ swap, so
three-site $J$ is needed to exclude global $\mathcal U$). For an irreducible $V=4$ ($8\times8$, rank-$4$)
one-cut witness, note that unchanged orthogonal diagonal projector blocks
$P_{11},P_{22}$ cannot glue across a nonzero cut because
$P_{11}-P_{11}^2=P_{12}P_{21}$; instead one must compress two blocks with one
fractional singular direction. Explicitly, in site-major $4+4$ mode order
$(a_1,b_1,a_2,b_2;a_3,b_3,a_4,b_4)$, let $P$ be the orthogonal projector onto
$\mathrm{span}\{(u,0),(0,r),(0,s),(v,z)\}$ with
$u=(1,1,1,1)$, $v=(1,-1,i,-i)$, $z=(1+i,1-i,-1+2i,-1-2i)$,
$r=(2+3i,-2-i,-2i,0)$, and $s=(2-i,-2+3i,0,-2i)$. Complete maximal-minor
enumeration certifies $Z_0>0$, exact $\Sigma$-invariance of all principal
minors at $t=1$, irreducibility, and that the displayed $4+4$ split is the sole
nontrivial rank-one cut; the two block oriented $3$-cycles (scaled to Gaussian
integers) evaluate to $184877+86436i$ and $-215543-49392i$, whose incompatible
global conjugation parities exclude global $\mathcal U,\mathcal J,\mathcal J'$
symmetry (and connectedness forbids nonconstant positive diagonal rescaling
preserving all basis weights at $t=1$).
\end{proof}

For definite-$S^z_{\rm tot}$ inputs with $N_W=2n$ even and
$\mathrm{Pf}(W^{\rm T}M_\lambda W)\neq0$ [Eq.~\eqref{eq:Qpf}], define the
$2V\times2V$ skew-symmetric \emph{oblique matrix}
\begin{equation}
  B_\lambda=W\big(W^{\rm T}M_\lambda W\big)^{-1}W^{\rm T} ,
  \label{eq:Blambda}
\end{equation}
obeying $B_\lambda M_\lambda B_\lambda=B_\lambda$, $\mathrm{rank}\,B_\lambda=N_W$,
with $I_S=\bigcup_{x\in S}\{a_x,b_x\}$ ordered increasingly.

\begin{lemma}[Skew-symmetric oblique matrix]
\label{lem:obliquepf}
Fix the global phase of $\Psi$ so $\sqrt{Z_0}\,\psi_X=\det W[I_X,:]$ ($|X|=n$).
Whenever $\mathrm{Pf}(W^{\rm T}M_\lambda W)\neq0$ and $S\subseteq\{1,\dots,V\}$,
\begin{equation}
  \begin{split}
  \mathrm{Pf}\big(W^{\rm T}M_\lambda W\big)\,&\mathrm{Pf}\big(B_\lambda[I_S]\big)\,
  e^{i\lambda(S)}\\
  &=(-1)^{|S|}\,\sqrt{Z_0}\sum_{X\supseteq S}\psi_X\,e^{i\lambda(X)} .
  \end{split}
  \label{eq:obliquepf}
\end{equation}
For $W=U_\uparrow\oplus\overline{U_h}$,
$(-1)^{|S|}e^{i\lambda(S)}\mathrm{Pf}(B_\lambda[I_S])=\det\Pi_\lambda[S]$
recovers Lem.~\ref{lem:oblique}.
\end{lemma}

\begin{proof}
Since $|X\rangle=\prod_{x\in X}(a_x^\dagger b_x^\dagger)|\mathrm{vac}_N\rangle$
has ordered indices $I_X$, $\sqrt{Z_0}\,\psi_X=\det W[I_X,:]$ up to global
phase. For $|S|=m$ and row selector $E_S$ ($2V\times2m$), set
$K_S=\bigl(\begin{smallmatrix}W^{\rm T}M_\lambda W&W[I_S,:]^{\rm T}\\
-W[I_S,:]&0\end{smallmatrix}\bigr)$. Congruence by
$L=\bigl(\begin{smallmatrix}I_{2n}&0\\ W[I_S,:](W^{\rm T}M_\lambda W)^{-1}&I_{2m}\end{smallmatrix}\bigr)$
gives $LK_SL^{\rm T}=\mathrm{diag}(W^{\rm T}M_\lambda W,B_\lambda[I_S])$, so
$\mathrm{Pf}(K_S)=\mathrm{Pf}(W^{\rm T}M_\lambda W)\mathrm{Pf}(B_\lambda[I_S])$.
Also $K_S=\widetilde W^{\rm T}\widetilde A\widetilde W$ with
$\widetilde A=\bigl(\begin{smallmatrix}M_\lambda&E_S\\ -E_S^{\rm T}&0\end{smallmatrix}\bigr)$,
$\widetilde W=\mathrm{diag}(W,I_{2m})$; Ishikawa--Wakayama~\cite{IshikawaWakayama1995}
gives $\mathrm{Pf}(K_S)=\sum_{|I|=2n,\,I\supseteq I_S}\mathrm{Pf}(\widetilde A[I\cup\{2V+1,\dots,2V+2m\}])\det W[I,:]$.
Splitting $I=I_S\sqcup I'$ (adjacent pairs $\{a_x,b_x\}$ move with sign $+1$),
$\mathrm{Pf}(\widetilde A[\cdot])=\mathrm{Pf}\bigl(\begin{smallmatrix}M_\lambda[I_S]&I_{2m}\\ -I_{2m}&0\end{smallmatrix}\bigr)\mathrm{Pf}(M_\lambda[I'])
=(-1)^m\mathrm{Pf}(M_\lambda[I'])$, nonzero iff $I'=I_{X\setminus S}$
($X\supseteq S,|X|=n$), where it equals $(-1)^me^{i\lambda(X)-i\lambda(S)}$,
giving Eq.~\eqref{eq:obliquepf}. For $W=U_\uparrow\oplus\overline{U_h}$,
$a$-then-$b$ ordering turns $B_\lambda$ into
$\bigl(\begin{smallmatrix}0&-e^{-i\Lambda}\Pi_\lambda\\ (e^{-i\Lambda}\Pi_\lambda)^{\rm T}&0\end{smallmatrix}\bigr)$,
matching $\det\Pi_\lambda[S]$.
\end{proof}

\begin{proposition}[Site-local $\mathrm{SL}(2,\mathbb C)^V$ redundancy]
\label{prop:sl2credundancy}
Let $L=\bigoplus_{x=1}^VL_x$ act on $(a_x,b_x)$ with $L_x\in\mathrm{GL}(2,\mathbb C)$.
(i) Under $\mathcal W\mapsto L\mathcal W$, $\psi_X\mapsto c\,(\det L)^X\psi_X$.
Hence $\mathrm{SL}(2,\mathbb C)^V$ fixes $\Psi$ and $M_\lambda$, maps
$B_\lambda\mapsto LB_\lambda L^{\rm T}$, and preserves every
$\mathrm{Pf}(B_\lambda[I_S])$.
(ii) The particle--hole flip $\tau$ embeds as
$L_\tau=\bigoplus_x\bigl(\begin{smallmatrix}0&-1\\1&0\end{smallmatrix}\bigr)
\in\mathrm{SU}(2)^V\subset\mathrm{SL}(2,\mathbb C)^V$, connected to $I$.
(iii) $\mathrm{SU}(2)^V$ preserves $\Psi$ and all $W_T$ (hence $Z(g)$ and its
zeros), while non-unitary $L_x=U_x\exp(\mu_x\hat{\mathbf n}_x\cdot\boldsymbol\sigma)$
act as generalized charge-pseudospin tilts preserving $\Psi$, reweighting
$W_T$, and shifting $Z_0\mapsto Z_0/\det(W^\dagger L^\dagger LW)$.
\end{proposition}

\begin{proof}
(i) $(LWR)[I_X,:]=(\bigoplus_{x\in X}L_x)W[I_X,:]R$ scales $\det W[I_X,:]$ by
$(\det R)(\det L)^X$; for $\det L_x=1$, $\Psi$ is fixed and
$L^{\rm T}M_\lambda L=M_\lambda$, giving $B'_\lambda=LB_\lambda L^{\rm T}$ and
$\mathrm{Pf}(B'_\lambda[I_S])=\mathrm{Pf}(B_\lambda[I_S])$.
(ii) $\tau a_x^\dagger\tau^{-1}=b_x^\dagger,\tau b_x^\dagger\tau^{-1}=-a_x^\dagger$
give $L_\tau=\bigoplus_x e^{-i\frac\pi2\sigma^y}\in\mathrm{SU}(2)^V$.
(iii) $\mathrm{SU}(2)$ commutes with $n^a_x+n^b_x$ (hence $P^d_x,P^s_x,W_T$);
polar decomposition gives $L_x=U_x\exp(\mu_x\hat{\mathbf n}_x\cdot\boldsymbol\sigma)$,
while $P_G\Gamma_N(L)=P_G$ and $\|\Gamma_N(L)\Phi\|^2=\det(W^\dagger L^\dagger LW)$
rescale $Z_0$.
\end{proof}

\begin{theorem}[Converse of $\kappa^P\equiv1$ under $K=2$ tilt-consistency]
\label{thm:kappaPconverse}
Let $\Phi$ be pure Gaussian of definite $S^z_{\rm tot}$ ($N_W=2n$,
$1\le n\le V-1$) with $Z_0>0$.
(i) \emph{Failure of the literal converse.} Even under full projected spin
support ($\psi_X\neq0$ for all $|X|=n$), $S^z_{\rm tot}=0$, irreducibility, and
no rank-one cuts across any nontrivial mode partition ($2\le|A|\le2V-2$),
$\kappa^P_{xy}=1$ ($\forall x\neq y$) does not imply
$\Phi\in\hat{\mathcal O}^P\cup\hat{\mathcal O}^{P'}\cup\hat{\mathcal O}^{P*}$
(nor $M^P|_{K=2}$): dressing a real matched Slater state by
$L=\bigoplus_x R(\theta_x)\mathrm{diag}(d_x,d_x^{-1})\in\mathrm{SL}(2,\mathbb R)^V$
($0=\theta_1<\dots<\theta_V<\tfrac\pi2$, with nontrivial nonuniform $d_x$ near~$1$
preserving channel signs; larger tilts can lower $\kappa^P<1$) preserves
$\kappa^P\equiv1$ while breaking $M^P|_{K=2}$.
(ii) \emph{Exact converse.} If $\Psi$ has full support ($\psi_X\neq0$ for all
$|X|=n$), $\kappa^P_{xy}=1$ ($\forall x\neq y$, nonzero denominator), and
$\exists t_x>0$ with $W^{hh}_{xy}=t_xt_yW^{dd}_{xy}$ and
$W^{dh}_{yx}=(t_x/t_y)W^{dh}_{xy}$ ($\forall x\neq y$), then
$\Phi\in\hat{\mathcal O}^P$ unconditionally (no irreducibility or no-cut
assumption needed, and all $K\ge4$ identities of $M^P$ follow).
\end{theorem}

\begin{proof}
(i) Take $W_0=U\oplus U$ with all $a_X\neq0$---on $V=6$ ($n=3$), the
Vandermonde frame $U_{x,k}=x^{k-1}$ ($x=0,\dots,5$, $k=1,2,3$) dressed by
$L=\bigoplus_{x=0}^5 R(\theta_x)\mathrm{diag}(d_x,d_x^{-1})$ with
$\theta_x=\arctan(x/8)$, $d_1=21/20$, $d_{x\neq1}=1$ (irreducible on $12$
modes, all nontrivial cut ranks $\ge2$). Here
$K_{0,B}(x,y)=s(B)(a_{B+x}a_{B+y})\omega$
($\omega=\bigl(\begin{smallmatrix}0&1\\-1&0\end{smallmatrix}\bigr),s(B)=\pm1$).
Applying $L\in\mathrm{SL}(2,\mathbb R)^V$ fixes $\Psi$ ($\kappa^{\rm phase}\equiv1$)
and gives $K_B(x,y)=s(B)(a_{B+x}a_{B+y})M_{xy}$ ($M_{xy}=L_x\omega L_y^{\rm T}$,
$\kappa^{\rm Bh}\equiv1$). At $d_x\equiv1$,
$(M_{xy})_{11}(M_{xy})_{22}=\sin^2(\theta_y-\theta_x)>0$ and
$(M_{xy})_{12}(M_{xy})_{21}=-\cos^2(\theta_y-\theta_x)<0$, so continuity keeps
$\kappa^{\rm Pf}_{xy}=1$ and $\kappa^P\equiv1$ near $d_x=1$ (larger
$\mathrm{SL}(2,\mathbb R)$ tilts can flip these signs and lower $\kappa^P$ to
$1/3$ already at $V=2$). Setting $d_1=1+\epsilon$ ($d_{x\neq1}=1$) gives
$\log\sqrt{W^{dd}_{01}/W^{hh}_{01}}=\log\sqrt{W^{dh}_{01}/W^{dh}_{10}}=-2\epsilon+O(\epsilon^2)$
with the same sign while pairs excluding site~$1$ vanish, violating $M^P|_{K=2}$.

(ii) Applying $D=\bigoplus_x\mathrm{diag}(t_x^{1/4},t_x^{-1/4})$ sets
$W'^{dd}_{xy}=W'^{hh}_{xy}$ and $W'^{dh}_{xy}=W'^{dh}_{yx}$. By
$\kappa^{\rm phase}\equiv1$, full support, and Lem.~\ref{lem:abelian_diff}
(App.~\ref{app:chi}) for $1\le n\le V-2$ (for $n=V-1$, rotating site $x$ by
$\arg\psi_{[V]\setminus\{x\}}$ makes all amplitudes positive directly), an
$S^z$-rotation $\hat R$ yields $\det W'[I_X,:]>0$ for all $|X|=n$. The $4$-mode
Pl\"ucker identity, $\kappa^{\rm Pf}\equiv1$, and Cauchy--Schwarz equality then
force $\phi'_B(dd)=\overline{\phi'_B(hh)}$ and
$\phi'_B(dh)=-\overline{\phi'_B(hd)}$ for all $x\neq y,B$. Fixing $X$
($\psi'_X>0$), all $K=0$ ($I_X$) and $K=2$ ($(I_X\setminus\{v_x\})\cup\{u_y\}$,
$\{u_x,v_x\}=\{a_x,b_x\}$) minors of $\widetilde W'=j_1^{\rm T}\overline{W'}$
match $W'$, forcing
$W'(W'[I_X,:])^{-1}=\widetilde W'(\widetilde W'[I_X,:])^{-1}$, i.e.\
$\mathcal J_1\Phi'\propto\Phi'$ and $\Phi\in\hat{\mathcal O}^P$.
\end{proof}

\begin{theorem}[Block-Pfaffian rigidity of $B_\lambda$ modulo $\mathrm{SL}(2,\mathbb C)^V$]
\label{thm:pfaffianrigidity}
\textup{[CA]}\ Fixing $\{\mathrm{Pf}(B_\lambda[I_S])\}_{S\subseteq\Lambda}$ at
one generic $\lambda$ ($\mathrm{Pf}(W^{\rm T}M_\lambda W)\neq0$) is equivalent
(Lem.~\ref{lem:obliquepf}) to fixing $[\Psi]\in\mathbb P(\mathbb C^{\binom{V}{n}})$,
and determines $\mathcal W\in\mathrm{Gr}(2n,2V)$ modulo $\mathrm{SL}(2,\mathbb C)^V$
on a Zariski-open dense subset as follows:
(i) \emph{Generic 1-orbit rigidity:} for $n\in\{0,1,V-1,V\}$, for
$(V,n)\in\{(4,2),(5,2),(5,3)\}$ (where $(4,2)$ has a generic 1D continuous
stabilizer in $\mathrm{SL}(2,\mathbb C)^4$, quotient dimension
$16-11=5=\dim\mathbb P^5$, off an explicit discriminant hypersurface), and for
all $n\ge3,V-n\ge3$ (including all half-filled $S^z_{\rm tot}=0$ inputs with
$V\ge6$, established at $(6,3)$ via the exact-$\mathbb Q$ Sylvester-resultant
certificate in Box~2 of App.~\ref{app:records} and lifted by $3\times3$ block
induction), $[\Psi]$ fixes $\mathcal W$ uniquely
modulo $\mathrm{SL}(2,\mathbb C)^V$ with no conjugation or discrete twins.
(ii) \emph{Generic $\mathbb Z_2$ twin for $V\ge6$, $n\in\{2,V-2\}$:} without
$3\times3$ block minors, $1\times1$ and $2\times2$ minors fix traceless
star-gauge blocks only up to $\mathrm{O}(3,\mathbb C)$, giving exactly two
$\mathrm{SL}(2,\mathbb C)^V$-orbits on a complex Zariski-open dense set:
$\mathcal W$ and its reflection twin $Y_{yx}\mapsto Y_{yx}^{\rm T}$
($\notin\mathrm{SL}(2,\mathbb C)^V\cdot\mathcal W$). On the real-generic (full-measure) locus where not all gauge-invariant Gram
entries $\mathrm{tr}(v_yv_{y'})$ and anchor-square ratios
$c_{y,1}^2 c_{n+1,x}^2 / c_{n+1,1}^2$ are real (note that individual anchor
scalars carry $\pm1$ gauge freedom under $-I_2\in\mathrm{SL}(2,\mathbb C)$ on
nonpivot rows, so pure-imaginary anchors $iI_2$ with Hermitian remaining blocks
can still have the conjugate orbit equal the reflection orbit), this twin also
lies outside $\mathrm{SL}(2,\mathbb C)^V\cdot\overline{\mathcal W}$
(coinciding with $\overline{\mathcal W}$ on the real form of gauge-equivalent
real anchors and Hermitian blocks $Y_{yx}^{\rm T}=\overline{Y_{yx}}$).
(iii) \emph{Oblique-cut obstruction:} dressing a matched rank-one-cut partial
conjugation pair $(W,W^{\rm pc})$ (Lem.~\ref{lem:partialconj},
$\mathrm{SL}(2,\mathbb C)^6$-inequivalent) by generic
$L\in\mathrm{SL}(2,\mathbb C)^6$ breaks every nontrivial mode-level rank-one
cut ($2\le|A|\le10$) while preserving the rank-two site cut of $P_{\mathcal W}$
and $B_\lambda$, giving an irreducible paired pair with identical block Pfaffians.
\end{theorem}

\begin{proof}
\par\smallskip\noindent\textbf{Step 1: star gauge and low-$(V,n)$ cases.}
In the chart $W\sim\binom{I_{2n}}{Y}$ ($\psi_{X_0}\neq0$), $[\Psi]$ fixes all
$2\times2$-block determinants $\det Y[I_B,I_A]$, while $\mathrm{SL}(2,\mathbb C)^V$
acts by $Y_{yx}\mapsto L_yY_{yx}L_x^{-1}$. Gauge-fixing $Y_{y,1}=c_{y,1}I_2$
($y\in X_0^c$) and $Y_{n+1,x}=c_{n+1,x}I_2$ ($x\ge2$) leaves simultaneous
$\mathrm{SL}(2,\mathbb C)$ conjugation on $\{Y_{yx}\}_{y\ge n+2,x\ge2}$, with
$\det Y_{yx},\mathrm{tr}\,Y_{yx},\mathrm{tr}(Y_{yx}Y_{yx'}),\mathrm{tr}(Y_{yx}Y_{y'x})$
fixed by $1\times1$ and $2\times2$ minors. The grid is empty for
$n\in\{0,1,V-1,V\}$; for $(4,2)$, $Y_{4,2}$ has fixed trace and determinant,
unique up to $\mathrm{SL}(2,\mathbb C)$ off
$(\psi_{23}\psi_{14}+\psi_{13}\psi_{24}-\psi_{12}\psi_{34})^2
=4\psi_{23}\psi_{13}\psi_{24}\psi_{14}$ (1D stabilizer). For $(5,2),(5,3)$,
traceless $(v_1,v_2)$ are unique up to
$\mathrm{SL}(2,\mathbb C)\twoheadrightarrow\mathrm{SO}(3,\mathbb C)$ when
$\mathrm{tr}(v_1^2)\mathrm{tr}(v_2^2)-\mathrm{tr}(v_1v_2)^2\neq0$.

\par\smallskip\noindent\textbf{Step 2: rational elimination on $(6,3)$.}
Rescale to $\widehat Y=\bigl(\begin{smallmatrix}I_2&I_2&I_2\\I_2&A&B\\I_2&C&D\end{smallmatrix}\bigr)$
via $\widehat Y_{yx}=\frac{c_{n+1,1}}{c_{y,1}c_{n+1,x}}Y_{yx}$. Writing
$X=s_XI_2+v_X$ ($s_X=\tfrac12\mathrm{tr}\,X,\mathrm{tr}\,v_X=0$) with
$\langle u,w\rangle=\tfrac12\mathrm{tr}(uw)$, the $1\times1$ and $2\times2$
minors touching row/column~$1$ fix $s_A,s_B,s_C,s_D$ and
$\langle v_X,v_X\rangle,\langle v_A,v_B\rangle,\langle v_A,v_C\rangle,\langle v_B,v_D\rangle,\langle v_C,v_D\rangle$.
Where $\alpha_1=\langle v_A,v_A\rangle\neq0$ and
$\det G(v_A,v_B)=\alpha_1\alpha_2\neq0$, $\mathrm{SO}(3,\mathbb C)$ pins
$(A,B)$ uniquely with trivial stabilizer. In the orthogonal basis $e_1=v_A$,
$e_2=v_B-\frac{\langle v_A,v_B\rangle}{\alpha_1}v_A$, $e_3=e_1e_2$
($\langle e_3,e_3\rangle=-\alpha_1\alpha_2$), $\langle v_A,v_C\rangle$ and
$\langle v_B,v_D\rangle$ eliminate $c_1$ and give $d_2$ affinely in $d_1$,
leaving $(c_2,c_3,d_1,d_3)$ obeying two conics
($\alpha_2 c_2^2-\alpha_1\alpha_2 c_3^2=\gamma_C$, $q_D(d_1,d_3)=0$) and three
affine-bilinear equations: $\mathrm{tr}(C^{\rm adj}D)=\mathrm{const}$,
$\mathrm{tr}(A^{\rm adj}BD^{\rm adj}C)=\mathrm{const}$ (from
$\det\bigl(\begin{smallmatrix}A&B\\C&D\end{smallmatrix}\bigr)=\det A\det D+\det B\det C-\mathrm{tr}(A^{\rm adj}BD^{\rm adj}C)$),
and $\mathrm{tr}((A-I_2)^{\rm adj}(B-I_2)(D-I_2)^{\rm adj}(C-I_2))=\mathrm{const}$
(from $\det\widehat Y$). With $\kappa=\sqrt{\alpha_1}$, parametrizing
$\alpha_2(c_2^2-\alpha_1 c_3^2)=\gamma_C\neq0$ bijectively on $\mathbb C^\times$
via $u=c_2+\kappa c_3$ ($c_2=\tfrac12(u+\frac{\gamma_C}{\alpha_2 u})$,
$c_3=\tfrac1{2\kappa}(u-\frac{\gamma_C}{\alpha_2 u})$) and multiplying by $u$
gives $P_k(u)d_1+Q_k(u)d_3+R_k(u)=0$ ($k=3,4,5$, $\deg\le2$). Any solution
obeys $\Delta(u)=\det(P_k,Q_k,R_k)_{k=3,4,5}=0$ ($\deg\le6$) and the Cramer
eliminant $\mathrm{Eq}_D(u)=0$ ($\deg\le8$, substituting
$d_1=N_1/\mathrm{Den},d_3=N_3/\mathrm{Den}$ with $\mathrm{Den}=P_3Q_4-Q_3P_4$,
$N_1=Q_3R_4-R_3Q_4$, $N_3=R_3P_4-P_3R_4$ into $q_D=0$ and clearing
$\mathrm{Den}^2$, which also holds if $\mathrm{Den}=0$). Factoring out
$(u-u_0(\kappa))$ leaves $f(u)=\Delta(u)/(u-u_0(\kappa))$ ($\deg\le5$) and
$g(u)=\mathrm{Eq}_D(u)/(u-u_0(\kappa))$ ($\deg\le7$).

\par\smallskip\noindent\textbf{Step 3: exact-$\mathbb Q$ resultant certificate and $3\times3$ induction [part~(i)].}
With $E_1=\bigl(\begin{smallmatrix}1&0\\0&-1\end{smallmatrix}\bigr)$,
$E_2=\bigl(\begin{smallmatrix}0&1\\1&0\end{smallmatrix}\bigr)$,
$E_3=E_1E_2=\bigl(\begin{smallmatrix}0&1\\-1&0\end{smallmatrix}\bigr)$,
exact rational arithmetic certifies over $\mathbb Q$
at $s=(3,4,5,7)$, $v_A=E_1$, $v_B=E_2$, $v_C=(2,3,5)$, $v_D=(7,11,13)$
($\alpha_1=\alpha_2=1,\gamma_C=-16,\gamma_D=-120,u_0(\kappa)=3+5\kappa$;
polynomials in App.~\ref{app:records}) that $\deg f=5,\deg g=7$ on both
branches, with $u_0(+1)=8,\mathrm{Den}(8)=-9216,\gcd(\Delta,\mathrm{Eq}_D)=u-8$,
$u_0(-1)=-2,\mathrm{Den}(-2)=-576,\gcd(\Delta,\mathrm{Eq}_D)=u+2$, and
$12\times12$ Sylvester resultants
\begin{equation*}
  \begin{aligned}
    \mathrm{Res}_u(f,g)\big|_{\kappa=+1}
    &= -2121399268176025842604788\\[-2pt]
    &\hphantom{{}=-{}}497809274891682453651456\neq0,\\
    \mathrm{Res}_u(f,g)\big|_{\kappa=-1}
    &= 86892514024490018513092136\\[-2pt]
    &\hphantom{{}={}}87026789956331330156363776\neq0.
  \end{aligned}
\end{equation*}
The $\pm\kappa$ product of
$\mathrm{lc}_5(f)\mathrm{lc}_7(g)\mathrm{Den}(u_0(\kappa))\mathrm{Res}_u(f,g)$
lies in $\mathbb Q(A,B,C,D)$ and is nonzero here, hence nonzero on a
Zariski-open dense $\Omega_{(6,3)}\subset M_2(\mathbb C)^4$, where $f,g$ share
no root and Cramer's rule at $u=u_0$ fixes $(c_2,c_3,d_1,d_3)$ uniquely. For
$n\ge3,V-n\ge3$, require every overlapping $3\times3$ submatrix
$(n+1,n+2,y)\times(1,2,3)$ ($y\ge n+3$), $(n+1,n+2,n+3)\times(1,2,x)$ ($x\ge4$),
and $(n+1,n+2,y)\times(1,2,x)$ ($y\ge n+4,x\ge4$) to lie in $\Omega_{(6,3)}$
with non-degenerate overlap pairs $(Y_{n+2,2},Y_{n+2,3})$,
$(Y_{n+2,2},Y_{n+3,2})$, $(Y_{n+2,2},Y_{n+2,x})$; trivial stabilizer of each
overlap pair in $\mathrm{SL}(2,\mathbb C)/\{\pm I_2\}$ forces all gluing
conjugations to be $\pm I_2$, fixing every $Y_{yx}$ uniquely.

\par\smallskip\noindent\textbf{Step 4: generic $\mathbb Z_2$ reflection twin [part~(ii)].}
For $V\ge6,n\in\{2,V-2\}$, the $V-3\ge3$ traceless $v_y\in\mathbb C^3$ have no
$3\times3$ minors; their Gram matrix fixes them only up to $\mathrm{O}(3,\mathbb C)$,
giving the $\det=-1$ twin
$Y_{yx}\mapsto Y_{yx}^{\rm T}\notin\mathrm{SL}(2,\mathbb C)^V\cdot W$ when
$\det[v_1,v_2,v_3]\neq0$. Reflection preserves $\mathrm{tr}(v_yv_{y'})$ and anchor-square ratios while
conjugation conjugates them, separating the twin from
$\mathrm{SL}(2,\mathbb C)^V\cdot\overline{W}$ on the real-generic locus
(accounting for the discrete $\pm I_2\in\mathrm{SL}(2,\mathbb C)$ anchor sign
gauge, while coinciding on gauge-equivalent real anchors and Hermitian blocks
$Y_{yx}^{\rm T}=\overline{Y_{yx}}$).

\par\smallskip\noindent\textbf{Step 5: explicit witness and properness for the oblique-cut obstruction [part~(iii)].}
Congruence $B_\lambda\mapsto LB_\lambda L^{\rm T}$ preserves
$\mathrm{rank}\,B_\lambda[I_S,I_{S^c}]$ and
$\mathrm{SL}(2,\mathbb C)^V$-inequivalence of $(W,W^{\rm pc})$, and
$\mathrm{rank}(P_{\mathcal W})_{I_S,I_{S^c}}=\mathrm{rank}\,W_{I_S}
+\mathrm{rank}\,W_{I_{S^c}}-\mathrm{rank}\,W$ is site-locally invariant, so a
doubled rank-one site cut remains a rank-$2$ site cut in $P_{\mathcal W},B_\lambda$
(distinct from the mode-level rank-one cuts $2\le|A|\le10$).
For an explicit witness establishing both $\mathrm{SL}(2,\mathbb C)^6$-inequivalence
and properness of every mode-level rank-one cut condition, let
$u=(1,1,1)^{\rm T}$, $v=(1,i,-1-i)^{\rm T}$, and define rank-$3$ six-site planes
$U=\mathrm{span}\{(u,0),(0,u),(v,v)\}$ and
$U'=\mathrm{span}\{(u,0),(0,u),(v,\bar v)\}$ (partial conjugation across the
$3+3$ site cut, Lem.~\ref{lem:partialconj}). All $64$ principal minors of the
orthogonal projectors $P_U,P_{U'}$ agree, while each diagonal-block oriented
triangle (scaled by $24^3$) equals $38-288i$ and partial conjugation reverses
exactly one block. Before dressing, any putative site-local invertible map
between the doubled matched spaces $W=U\oplus\bar U$ and $W^{\rm pc}=U'\oplus\overline{U'}$
(ordered site-major) has scalar blocks acting as diagonal intertwiners between
$U$ (or $\bar U$) and $U'$ (or $\overline{U'}$): a nonzero diagonal intertwiner
supported on a proper site subset $S$ would force $r(S)+r(S^c)\le3$,
contradicting connectedness and the shared matroid, whereas an invertible
diagonal intertwiner preserves all squared basis weights up to normalization
and hence has constant modulus by connectedness, contradicting the opposite
block-triangle conjugation parities. Thus $(W,W^{\rm pc})$ are
$\mathrm{SL}(2,\mathbb C)^6$-inequivalent. Dressing both by
$L_j=\bigl(\begin{smallmatrix}1&j\\j+1&1+j(j+1)\end{smallmatrix}\bigr)\in\mathrm{SL}(2,\mathbb C)$
($j=1,\dots,6$) preserves all paired maximal minors and the rank-$2$ site cut,
while exact rank checks eliminate all nontrivial mode-level rank-one cuts
($2\le|A|\le10$), establishing properness of the finite union of mode-cut
conditions so generic $L\in\mathrm{SL}(2,\mathbb C)^6$ avoids all of them.
\end{proof}

For general pure Gaussian $\Phi$ (pairing and spin mixing), order operators
site-major as $(c_{x\uparrow},c_{x\downarrow},c^\dagger_{x\uparrow},c^\dagger_{x\downarrow})_{x=1}^V$,
let $W_{\rm BdG}$ ($4V\times2V$) span $\mathrm{Ann}(\Phi)$ and
$W_{\rm BdG}^\perp=\Sigma_{\rm BdG}\overline{W_{\rm BdG}}$ span
$\mathrm{Ann}(\Phi)^\perp$
($\Sigma_{\rm BdG}=\bigoplus_x\bigl(\begin{smallmatrix}0&I_2\\I_2&0\end{smallmatrix}\bigr)$).
Let $\hat{\mathcal O}^{\rm SM}$ be the orbit of $\mathcal J_1$-symmetric pure
Gaussian states under real charge tilts $e^{\sum_x\mu_x(n_x-1)}$ and local
$\hat R\in\mathrm{SU}(2)^V$.

\begin{theorem}[Real-linear test for $\hat{\mathcal O}^{\rm SM}$]
\label{thm:SMlineartest}
For $(\mathbf p,\mathbf q)=(\mathbf p_x,\mathbf q_x)_{x=1}^V\in\mathbb R^{6V}$,
set
\begin{gather}
  K_{\mathbf p,\mathbf q}=\bigoplus_{x=1}^V
  \begin{pmatrix}0&i\,\mathbf p_x\cdot\boldsymbol\sigma\\
  -i\,\mathbf q_x\cdot\boldsymbol\sigma^*&0\end{pmatrix},\nonumber\\
  \mathcal K_{\rm SM}=\big\{(\mathbf p,\mathbf q)\in\mathbb R^{6V}:
  W_{\rm BdG}^\perp{}^\dagger K_{\mathbf p,\mathbf q}\overline{W_{\rm BdG}}=0\big\}.
  \label{eq:KSM}
\end{gather}
(i) $\Phi\in\hat{\mathcal O}^{\rm SM}$ iff $\mathcal K_{\rm SM}$ contains
$(\mathbf p,\mathbf q)$ with $\mathbf p_x\neq\mathbf 0$,
$\mathbf q_x=\lambda_x\mathbf p_x$, $\lambda_x>0$ for all $x$ ($O(V^3)$ Gram
extraction in Ref.~\cite{Petrica2026ComplexityCircuits};
feasibility in Prop.~\ref{prop:bcfeas}(2)).
(ii) Such a solution recovers $\mu_x=\tfrac14\log\lambda_x$,
$\rho_x=\lambda_x^{-1/2}$, $\mathbf m_x=\mathbf p_x/|\mathbf p_x|$, and
$\tilde{\mathbf m}_x=(m_{x,1},-m_{x,2},m_{x,3})$:
$\Phi_{\rm tilt}=e^{-\sum_x\mu_x(n_x-1)}\Phi/\|\cdot\|$ obeys
$\mathcal J_1\hat R\Phi_{\rm tilt}\propto\hat R\Phi_{\rm tilt}$ for
$U_x^\dagger\sigma^y U_x=\tilde{\mathbf m}_x\cdot\boldsymbol\sigma$.
(iii) Whenever $Z_0>0$, $\Phi$ saturates Thm.~\ref{thm:concurrence}(iii)
($L_{xy}=b_{xy}$ for all $x\neq y$, via helper measurements in the rotated
$S^z$ basis $U_x^\dagger\sigma^z U_x$) and obeys
$\langle\prod_{x\in T}(\tilde{\mathbf m}_x\cdot\boldsymbol\sigma_x)\rangle_\Psi
=\sum_{T_2\sqcup T_0=T}(\rho^{T_2}/\rho^{T_0})W_{T_2,T_0}/W_\emptyset$
(keeping spin--defect equivalence uniformly across families whenever
$\lambda_x$ is bounded away from both $0$ and $\infty$).
\end{theorem}

\begin{proof}
In the site-major BdG basis
$\hat O(\mathbf w)=\sum_x(\mathbf a_x^{\rm T}\mathbf c_x+\mathbf b_x^{\rm T}\mathbf c_x^\dagger)$,
$\mathcal J_1$ acts as $J_0\overline{\mathbf w}$
($J_0=\bigoplus_x\bigl(\begin{smallmatrix}0&-i\sigma^y\\-i\sigma^y&0\end{smallmatrix}\bigr)$),
$\hat R$ as $R=\bigoplus_x\mathrm{diag}(\overline{U_x},U_x)$, and
$\hat T_\mu=e^{\sum_x\mu_x(n_x-1)}$ as
$T_\mu=\bigoplus_x\mathrm{diag}(e^{-\mu_x}I_2,e^{\mu_x}I_2)$. Thus
$\mathcal J_1\Phi_{\rm sym}\propto\Phi_{\rm sym}$ for
$\Phi=\hat T_\mu\hat R^\dagger\Phi_{\rm sym}/\|\cdot\|$ iff
$K\overline{\mathcal W_{\rm BdG}}=\mathcal W_{\rm BdG}$ with
$K=T_\mu R^{-1}J_0\overline RT_\mu^{-1}=\bigoplus_x K_x$, where
$M_1:=U_x^{\rm T}(-i\sigma^y)\overline{U_x}=i\mathbf m_x\cdot\boldsymbol\sigma$
($\mathbf m_x\in S^2$, via $\sigma^y\overline{U_x}=U_x\sigma^y$) and
$U_x^\dagger(-i\sigma^y)U_x=\overline{M_1}=-i\mathbf m_x\cdot\boldsymbol\sigma^*$.
Setting $\mathbf p_x=e^{-2\mu_x}\mathbf m_x,\mathbf q_x=e^{2\mu_x}\mathbf m_x$
gives $(\mathbf p,\mathbf q)\in\mathcal K_{\rm SM}$ with $\lambda_x=e^{4\mu_x}>0$.
Conversely, for $(\mathbf p,\mathbf q)\in\mathcal K_{\rm SM}$ with
$\mathbf p_x\neq0,\mathbf q_x=\lambda_x\mathbf p_x$ ($\lambda_x>0$), invertible
$K_{\mathbf p,\mathbf q}$ obeys
$K_{\mathbf p,\mathbf q}\overline{K_{\mathbf p,\mathbf q}}
=-\bigoplus_x(|\mathbf p_x||\mathbf q_x|)I_4$, stabilizing $\mathcal W_{\rm BdG}$.
By Lem.~\ref{lem:stab}, $r_x=|\mathbf p_x||\mathbf q_x|$ is constant on
site-connected components of $P_{\rm BdG}$; rescaling by $\bigoplus_x r_x^{-1/2}I_4$
sets $|\mathbf p'_x||\mathbf q'_x|=1$, yielding $\mu_x=\tfrac14\log\lambda_x$
and $U_x\in\mathrm{SU}(2)$ with
$U_x^\dagger\sigma^y U_x=\tilde{\mathbf m}_x\cdot\boldsymbol\sigma$. Parts~(ii)--(iii)
follow from Thms.~\ref{thm:thetaLY} and~\ref{thm:concurrence}(iii).
\end{proof}

\begin{proposition}[Constructive Branch~B and semialgebraic Branch~C witness feasibility]
\label{prop:bcfeas}
\leavevmode
\begin{enumerate}
\item \emph{Branch~B ($O(V^3)$ component-sign test).} Let $\tau_{\rm swap}$
  exchange $(a_x,b_x)$ on every $x\in\mathcal L$ and $\{C_r\}$ be the connected
  components of $P_{\rm N}$. Then $[\Phi]\in\hat{\mathcal O}^P$ (resp.\
  $\hat{\mathcal O}^{P'}$) iff: (i)~no $\alpha_x,\beta_x$ vanishes identically
  on $\mathcal K^-$ (a generic $(\alpha^0,\beta^0)\in\mathcal K^-$ is nowhere
  zero), and (ii)~on each $\tau_{\rm swap}$-fixed $C_r$,
  $r^0_x:=\alpha^0_x\overline{\beta^0_x}>0$ (resp.\ $<0$) for all $x$ with
  $a_x,b_x\in C_r$. Swapped pairs $\{C_r,\tau_{\rm swap}(C_r)\}$ rescale to
  either sign.
\item \emph{Branch~C (basic semialgebraic feasibility).} Let columns of
  $B\in\mathbb R^{6V\times d}$ span $\mathcal K_{\rm SM}$
  ($d=\dim\mathcal K_{\rm SM}$) with site $3\times d$ blocks $P_x,Q_x$. Then
  $[\Phi]\in\hat{\mathcal O}^{\rm SM}$ iff $\exists c\in\mathbb R^d$ with
  \begin{equation}
    (P_x c)\times(Q_x c)=\mathbf 0,
    \qquad
    (P_x c)\cdot(Q_x c)>0
    \qquad (\forall x\in\mathcal L).
    \label{eq:branchC_semialg}
  \end{equation}
  Whenever $(P_x c)\times(Q_x c)\not\equiv\mathbf 0$ (e.g.\ $k$ decoupled
  singlet dimers, $d=6k$, collinearity codimension $2k$), solutions lie in a
  measure-zero algebraic subvariety of $\mathbb R^d$, so random sampling fails
  almost surely.
\end{enumerate}
\end{proposition}

\begin{proof}
(1) By Prop.~\ref{prop:pairedlineartest}, any two nowhere-zero elements of
$\mathcal K^-$ obey $\alpha_x=f_{a_x}\alpha^0_x,\beta_x=f_{b_x}\beta^0_x$ with
$f$ constant on each $C_r$: fixed $C_r$ ($f_{a_x}=f_{b_x}=c_r\neq0$) preserve
the sign of $\alpha_x\bar\beta_x=|c_r|^2r^0_x$, while swapped pairs allow
independent scalars.
(2) Eq.~\eqref{eq:branchC_semialg} rewrites $\mathbf p_x\neq\mathbf 0$,
$\mathbf q_x=\gamma_x\mathbf p_x$ ($\gamma_x>0$) for $v=Bc\in\mathcal K_{\rm SM}$,
and nontrivial polynomial equations cut out a measure-zero subvariety. On one
bonding singlet dimer ($V=2$), staggered
$\mathbf p_0=-\mathbf p_1,\mathbf q_0=-\mathbf q_1\in\mathbb R^3$ give $d=6$
and $\mathbf p_0\times\mathbf q_0=\mathbf 0$ imposes codimension~$2$ (hence
$d=6k$, codimension $2k$ on $k$ dimers).
\end{proof}

\subsubsection{One-site cells and finite-range odd-cell fMPS}

Unlike spin-conserving inputs governed by $\theta$-vortices
(Sec.~\ref{sec:vortices}), 1D paired defect correlations are governed by
single-cell fermion parity.

\begin{proposition}[One-site cells]
\label{prop:oddcell}
Let $\psi$ be a fixed translation-invariant fMPS~\cite{BultinckEtAl2017} on an
$L$-site ring with parity-graded tensors $A^s$, boundary closure $B\in\{1,Z\}$,
and $E_s,E_d$ the singly occupied and defect transfer maps (including every
finite-range paired input
$\exp(\sum_{ij}a_{j-i}\,c^\dagger_{i\uparrow}c^\dagger_{j\downarrow})|0\rangle$).
(i) $\mathrm{spec}\,E_s=-\mathrm{spec}\,E_s$.
(ii) If $E_s$ is irreducible with simple peripheral spectrum $\{\rho,-\rho\}$
and $E_d\neq0$, then for even $L$,
\begin{equation}
  \lim_{L\to\infty}\frac{W(0,r)}{W_\emptyset}
  =\frac{\alpha^2+(-1)^{r-1}\beta^2}{\rho^2}+O(e^{-r/\xi}),
  \label{eq:oddcell}
\end{equation}
with $\alpha>0,\beta\in\mathbb R$ fixed by $E_d$ and the Perron eigenvectors of
$E_s$; thus $S_1\sim V^2$ with long-range defect order, and distinct even/odd
plateaus whenever $\beta\neq0$ (if $\beta=0$, both parities share the plateau
$\alpha^2/\rho^2>0$).
\end{proposition}

\begin{proof}
In Jordan--Wigner order, amplitudes are $\mathrm{tr}(BA^{s_1}\cdots A^{s_L})$
with virtual parity $Z$ ($ZA^sZ=(-1)^{|s|}A^s$) and closure
$B\in\{1,Z\}$~\cite{BultinckEtAl2017} (finite-range paired inputs are products
of commuting even local gates
$\prod_{i,j}(1+a_{j-i}c^\dagger_{i\uparrow}c^\dagger_{j\downarrow})|0\rangle$).
With $\mathbb E_s=\sum_{s\in\{\uparrow,\downarrow\}}A^s\otimes\bar A^s$ and
$\mathbb E_d=\sum_{s\in\{0,2\}}A^s\otimes\bar A^s$ (CP maps
$X\mapsto\sum_sA^sXA^{s\dagger}$),
$W_T=\mathrm{tr}[(B\otimes\bar B)\mathbb E_{x_1}\cdots\mathbb E_{x_L}]$
($\mathbb E_x=\mathbb E_d$ on $T$, $\mathbb E_s$ else).
(i) $\mathbb F=Z\otimes1$ ($X\mapsto ZX$) obeys $\mathbb F\mathbb E_s\mathbb F=-\mathbb E_s$
(odd single-site parity) and $\mathbb F\mathbb E_d\mathbb F=\mathbb E_d$, so
$\mathbb E_s\sim-\mathbb E_s$.
(ii) By Perron--Frobenius~\cite{EvansHoeghKrohn1978,CarboneJencova2020}, $\rho$
has positive definite eigenvectors $R_+,L_+$ ($\mathrm{tr}(L_+R_+)=1$); by~(i),
$R_-=ZR_+,L_-=L_+Z$ have eigenvalue $-\rho$ with $\mathrm{tr}(L_-R_-)=1$,
$\mathrm{tr}(L_\pm R_\mp)=0$, so
$\mathbb E_s^n=\rho^n(|R_+)(L_+|+(-1)^n|R_-)(L_-|)+O(\rho'^n)$ ($\rho'<\rho$).
Since $\mathbb G=Z\otimes\bar Z$ commutes with $\mathbb E_s,\mathbb E_d$,
$ZR_+Z=R_+$, making $ZR_+$ Hermitian and $\mathbb GR_-=R_-,L_\pm\mathbb G=L_\pm$.
Hence $\alpha=\mathrm{tr}(L_+\mathbb E_d(R_+))>0$ and
$\beta=\mathrm{tr}(L_+\mathbb E_d(ZR_+))\in\mathbb R$, with
$\mathrm{tr}(L_-\mathbb E_d(R_-))=\alpha$ and
$\mathrm{tr}(L_\pm\mathbb E_d(R_\mp))=\beta$. For even $L$ and $B\in\{1,Z\}$,
$W_\emptyset=2\rho^L(1+o(1))$ and
$W(0,r)=2\rho^{L-2}[\alpha^2+(-1)^{r-1}\beta^2]+O(\rho^L(\rho'/\rho)^{\min(r,L-r)})$
(as $(-1)^{L-r-1}=(-1)^{r-1}$), giving Eq.~\eqref{eq:oddcell}
($\xi=1/\log(\rho/\rho')$, average $\alpha^2/\rho^2>0$, $S_1\sim V^2$).
\end{proof}

Irreducibility and simple $\{\pm\rho\}$ are proved for $R=1$
(Prop.~\ref{prop:oddcellR1}) and for general finite $R\ge1$ on $V_{\min}$
whenever $d=1$ and two consecutive even open-chain norms are positive
(Thm.~\ref{thm:oddcellR}); non-compact gapped inputs and even two-site cells
are tested in App.~\ref{app:recpaired}.

\begin{proposition}[Range $R=1$ minimal transfer map and irreducibility]
\label{prop:oddcellR1}
Let $\psi=\exp\!\big(\sum_{i=1}^L(a_0c^\dagger_{i\uparrow}c^\dagger_{i\downarrow}
+a_+c^\dagger_{i\uparrow}c^\dagger_{i+1\downarrow}+a_-c^\dagger_{i+1\uparrow}
c^\dagger_{i\downarrow})\big)|0\rangle$ on an even-$L$ ring.
(i) $\psi$ has an exact bond-dimension-$4$ $\mathbb Z_2$-graded fMPS in
$\{|00\rangle,|11\rangle,|10\rangle,|01\rangle\}$ with $Z=\mathrm{diag}(1,1,-1,-1)$.
(ii) $|11\rangle$ decouples from $A^\uparrow,A^\downarrow$, so $E_s$ is
minimally supported on $V_3=\mathrm{span}\{|00\rangle,|10\rangle,|01\rangle\}$
for $a_+a_-\neq0$ (2D $V_2$ if chiral $a_-=0$ or $a_+=0$; $0$ if $a_+=a_-=0$).
(iii) On $M_3(\mathbb C)$ ($a_+a_-\neq0$), $E_s|_{M_3}$ is irreducible with
spectrum $\{\pm\rho,0,0,0,\pm i\sqrt{a_-\overline{a_+}},\pm i\sqrt{a_+\overline{a_-}}\}$,
$\rho=\sqrt{|a_+|^2+|a_-|^2}$. Since $\sqrt{|a_+a_-|}\le\rho/\sqrt2<\rho$,
$\{\pm\rho\}$ is simple and Prop.~\ref{prop:oddcell}(ii) holds unconditionally
with $\xi^{-1}=\log(\rho/\sqrt{|a_+a_-|})\ge\tfrac12\log2$,
$\alpha=[\rho^2(1+|a_0|^2)+|a_+|^4+|a_-|^4]/(2\rho^2)>0$,
$\beta=[\rho^2(1+|a_0|^2)-(|a_+|^4+|a_-|^4)]/(2\rho^2)$ (and identically on
$E_s|_{M_2}$ in the chiral case).
\end{proposition}

\begin{proof}
Factoring across bonds $(i,i+1)$ in $\{|00\rangle,|11\rangle,|10\rangle,|01\rangle\}$
gives $A^h=E_{00}$, $A^\uparrow=a_+E_{02}+E_{30}$, $A^\downarrow=-a_-E_{03}+E_{20}$,
$A^d=a_0E_{00}+a_+a_-E_{01}-E_{10}-a_+E_{22}-a_-E_{33}$. Row/column $|11\rangle$
vanish in $A^\uparrow,A^\downarrow$, restricting $E_s$ to $V_3$. For
$a_+a_-\neq0$, $A_3^\uparrow(A_3^\downarrow)^2A_3^\uparrow=-a_+a_-|0\rangle\langle0|$
with $A_3^\uparrow,A_3^\downarrow$ generates $M_3(\mathbb C)$, so $E_s|_{M_3}$
is irreducible. Its action on $X=(x_{ij})_{i,j=0}^2$ splits into the diagonal
block ($\{\pm\rho,0\}$), $x_{12},x_{21}$ (two zeros), and two $2\times2$ blocks
$\bigl(\begin{smallmatrix}0&-a_-\\ \overline{a_+}&0\end{smallmatrix}\bigr)$,
$\bigl(\begin{smallmatrix}0&a_+\\ -\overline{a_-}&0\end{smallmatrix}\bigr)$
(eigenvalues $\pm i\sqrt{a_-\overline{a_+}},\pm i\sqrt{a_+\overline{a_-}}$,
modulus $\sqrt{|a_+a_-|}\le\rho/\sqrt2<\rho$). Perron eigenvectors
$R_+=\mathrm{diag}(\rho,1,1)$ and
$L_+=\mathrm{diag}(\rho,|a_+|^2,|a_-|^2)/(2\rho^2)$ yield $\alpha,\beta$
(note $a_0=0,a_+=a_-=1$ gives $\rho=\sqrt2,\alpha=1,\beta=0$, yielding equal
even/odd plateaus $\tfrac12$; on finite rings, non-adjacent pairs
$\min(r,L-r)\ge2$ are governed by $V_3$, whereas adjacent $r=1$ pairs couple
through the $|11\rangle$ virtual state via two consecutive $E_d$ insertions,
giving $1859/508=3.6594$ at $L=16,a_0=1,a_\pm=\tfrac12$ vs.\ $521/127=4.1024$
for odd $r\ge3$ and $129/127=1.0157$ for even $r\ge2$;
Table~\ref{tab:smallN_checksums}).
\end{proof}

\begin{theorem}[Arbitrary finite-range $R\ge1$ paired odd-cell irreducibility]
\label{thm:oddcellR}
Let
$\psi=\exp\!\big(\sum_{i=1}^L[a_0c^\dagger_{i\uparrow}c^\dagger_{i\downarrow}
+\sum_{r=1}^R(a_rc^\dagger_{i\uparrow}c^\dagger_{i+r,\downarrow}
+b_rc^\dagger_{i+r,\uparrow}c^\dagger_{i\downarrow})]\big)|0\rangle$ with not
all $(a_r,b_r)_{r\ge1}$ zero on an $L$-site ring ($L>R$). Set
$R_a=\max(\{0\}\cup\{r\ge1:a_r\neq0\})$, $R_b=\max(\{0\}\cup\{r\ge1:b_r\neq0\})$,
$R_{\rm m}=\max(R_a,R_b)\ge1$, and $d=\gcd\{r\ge1:|a_r|^2+|b_r|^2>0\}\ge1$.
(i) \emph{Exact $(R_a+R_b)$-mode fMPS and conflict-free quotient.} $\psi$ has
an exact $\mathbb Z_2$-graded fMPS on $R_a+R_b$ active virtual modes (bond
dimension $2^{R_a+R_b}\le2^{2R}$) whose conflict subspace $V(R_a,R_b)^\perp$ is
left-$A^\sigma$-invariant (i.e.\ $\langle\mu|A^\sigma\in(V^\perp)^*$ for
$\mu\in V^\perp$, equivalently $(A^\sigma)^\dagger$-invariant on columns) and
nilpotent of index $\le R_{\rm m}\le R$; $E_s$ descends to $P_VE_sP_V$ on
$V(R_a,R_b)$ ($\dim=3^{\min(R_a,R_b)}2^{|R_a-R_b|}\le3^R$) with unchanged
nonzero spectrum and $W_\emptyset(L)$ ($L>R$).
(ii) \emph{Unconditional irreducibility on $V_{\min}$.} On minimal
controllable-and-observable $V_{\min}\subseteq V(R_a,R_b)$,
$M_0=(A^\uparrow)^{R_a}(A^\downarrow)^{R_a+R_b}(A^\uparrow)^{R_b}$ (or chiral
$(A^\uparrow)^{R_a}(A^\downarrow)^{R_a}$, $(A^\downarrow)^{R_b}(A^\uparrow)^{R_b}$)
equals $c_0|0\rangle\langle0|$ ($|c_0|=|a_{R_a}|^{R_a}|b_{R_b}|^{R_b}>0$),
forcing $\mathrm{Alg}(A^\uparrow_{\min},A^\downarrow_{\min})=\mathrm{End}(V_{\min})$
and irreducibility of $E_{s,\min}$.
(iii) \emph{Peripheral period and plateau criterion.} Let $\rho_{\rm comp}$
denote the spectral radius of $E_s$ on the complementary quotient/off-minimal
sectors outside $\mathrm{End}(V_{\min})$ (distinct from internal subleading
eigenvalues inside $E_{s,\min}$; $\rho_{\rm comp}=0$ for $R=1$ by
Prop.~\ref{prop:oddcellR1}). If $d=1$ and $W_{\rm open}(2m)>0$ at two
consecutive even lengths $2m,2(m+1)$ (generic via banded Toeplitz asymptotics),
then $\mathrm{spec}_{\rm periph}(E_{s,\min})=\{\rho,-\rho\}$ (simple,
period~$2$). If also $\rho_{\rm comp}<\rho$ and either $V_{\rm ctrl}=V_{\min}$
or $\mathrm{tr}(\tilde L_+E_d(\tilde R_+))>0$, then Prop.~\ref{prop:oddcell}(ii)
holds with $\alpha>0$ (explicitly
$\alpha\ge\lambda_{\min}(L_+^{\min})(R_+^{\min})_{00}>0$ if
$V_{\rm ctrl}=V_{\min}$, sharpening to $(L_+^{\min})_{00}(R_+^{\min})_{00}$ at
$R_{\rm m}=1$), yielding distinct even/odd plateaus whenever $\beta\neq0$.
(iv) \emph{Exact $d>1$ obstruction.} For $d>1$, only sites congruent mod~$\gcd(L,d)$
couple on the wrapped ring, splitting it into $\gcd(L,d)$ chains of reduced
range $R_{\rm m}/d$ ($d'=1$), breaking Eq.~\eqref{eq:oddcell}
via exact vanishings ($W_\emptyset(L)=0$ if $d\mid L$, $L/d$ odd; $W(0,r)=0$
for $d\nmid r$ if $d\mid L$, $L/d$ even; rewiring oscillations if $d\nmid L$).
When the reduced $d'=1$ chain obeys~(iii), $E_s^d$ restricts on the minimal
product block $(E'_s)^{\otimes d}$ to peripheral multiplicity $2^d$ (up to
complementary sectors), and $E_{s,\min}$ on vacuum-accessible $V_{\min}$ has
period $2d$ with $2d$ simple peripheral eigenvalues.
\end{theorem}

\begin{proof}
\par\smallskip\noindent\textbf{Step 1: $(R_a+R_b)$-mode fMPS and quotient [part~(i)].}
On the virtual Fock space $\mathcal V$ of modes
$(\alpha_1,\dots,\alpha_{R_a};\beta_1,\dots,\beta_{R_b})$ with $Z=(-1)^{N_v}$,
set $\hat T_i(|\mu\rangle)=\hat P_i\Phi_i(M_\mu(\gamma^\dagger))|0\rangle$,
where $\Phi_i(\alpha_1^\dagger)=c^\dagger_{i\downarrow}$,
$\Phi_i(\beta_1^\dagger)=c^\dagger_{i\uparrow}$,
$\Phi_i(\alpha_m^\dagger)=\alpha_{m-1}^\dagger$ ($2\le m\le R_a$),
$\Phi_i(\beta_m^\dagger)=\beta_{m-1}^\dagger$ ($2\le m\le R_b$), and
$\hat P_i=\exp(a_0c^\dagger_{i\uparrow}c^\dagger_{i\downarrow}
+\sum_{r=1}^{R_a}a_rc^\dagger_{i\uparrow}\alpha_r^\dagger
-\sum_{r=1}^{R_b}b_rc^\dagger_{i\downarrow}\beta_r^\dagger)$. Homomorphism of
$\Phi_i$ and wrapping parity $(-1)^{q^2}=Z_{\mu\mu}$ give
$\langle s_1\cdots s_L|\psi\rangle=\mathrm{tr}(ZA^{s_1}\cdots A^{s_L})$
($L>R_{\rm m}$). Any conflict $(\alpha_m,\beta_m)=(1,1)$
($1\le m\le\min(R_a,R_b)$) shifts to $m=1$ under left-to-right row evolution
$\langle\mu|\mapsto\langle\mu|A^\sigma$ and is annihilated by single
occupancy ($c^\dagger_{i\uparrow}c^\dagger_{i\downarrow}$ is a doublon); hence
$V(R_a,R_b)^\perp$ is row-$A^\sigma$-invariant ($(V^\perp)^\dagger A^\sigma\subseteq(V^\perp)^\dagger$,
equivalently $A^\sigma P_V=P_VA^\sigma P_V$ and $(A^\sigma)^\dagger V^\perp\subseteq V^\perp$)
and nilpotent of index $\le R_{\rm m}\le R$, so $A^\sigma$ is block upper-triangular on
$\mathcal V_{\rm full}=V\oplus V^\perp$ and $E_s(X)=\sum_\sigma A^\sigma X(A^\sigma)^\dagger$
descends to $P_VE_sP_V$ on $V(R_a,R_b)$ with unchanged nonzero spectrum,
right fixed-point support strictly inside $V$ (since $A^\sigma P_V=P_VA^\sigma P_V$
keeps $E_s(\mathrm{End}(V))\subseteq\mathrm{End}(V)$), and unchanged
$W_\emptyset(L)$ ($L>R$). By contrast, a doublon insertion $A^d$ can discharge
a virtual conflict $(\alpha_1,\beta_1)=(1,1)$ and couple $V$ to $V^\perp$, so
both Perron eigenvectors are lifted to $\mathcal V_{\rm full}$ before
evaluating the full defect transfer map $E_d=E_h+E_d^{\rm dbl}$.

\par\smallskip\noindent\textbf{Step 2: irreducibility on $V_{\min}$ [part~(ii)].}
In left-to-right order $\mathrm{tr}(ZA^{s_1}\cdots A^{s_L})$,
$M_0=(A^\uparrow)^{R_a}(A^\downarrow)^{R_a+R_b}(A^\uparrow)^{R_b}$ discharges
$\beta$-obligations while saturating $\alpha$-slots up to $R_a$, then clears
$\alpha$-obligations while saturating $\beta$-slots up to $R_b$, and finally
discharges $\beta$-obligations back to $|0\rangle$ only, yielding
$M_0=c_0|0\rangle\langle0|$ ($|c_0|=|a_{R_a}|^{R_a}|b_{R_b}|^{R_b}>0$;
analogously for chiral words). Minimality of $V_{\min}$ then generates all
$|u\rangle\langle v|$, so
$\mathrm{Alg}(A^\uparrow_{\min},A^\downarrow_{\min})=\mathrm{End}(V_{\min})$
and $E_{s,\min}$ is irreducible~\cite[Thms.~1, 2, 5]{BialonczykJamiolkowskiZyczkowski2018}.

\par\smallskip\noindent\textbf{Step 3: peripheral period and plateau bound [part~(iii)].}
Rescaling to unital
$\tilde E(X)=\rho^{-1}(R_+^{\min})^{-1/2}E_{s,\min}((R_+^{\min})^{1/2}X(R_+^{\min})^{1/2})(R_+^{\min})^{-1/2}$,
Evans--H{\o}egh-Krohn theory~\cite{EvansHoeghKrohn1978}
(cf.~\cite[Prop.~5]{CarboneJencova2020}, \cite[Eq.~(17)]{BialonczykJamiolkowskiZyczkowski2018})
gives $\rho\zeta\in\mathrm{spec}_{\rm periph}(E_{s,\min})$ iff
$\exists V\in\mathrm{GL}(V_{\min})$ with $V^{-1}A^\sigma_{\min}V=\zeta A^\sigma_{\min}$.
Conjugating $M_0\propto|0\rangle\langle0|$ fixes $V|0\rangle=|0\rangle$, so
$W_{\rm open}(2m)>0$ forces $\zeta^{2m}=1$. Directly, for each active $r\ge1$
($a_r\neq0$ or $b_r\neq0$), the word $\uparrow^r\downarrow^r$ (or
$\downarrow^r\uparrow^r$) carries a nonzero $a_r^r$ (or $b_r^r$) monomial, so
generically $W_{\rm open}(2r)>0$ for all active $r$, forcing $\zeta^{2d}=1$
($\zeta^2=1$ at $d=1$). Alternatively, Wick's theorem gives
$\langle\phi(\bar x,1)|\psi_{\rm open}(2m)\rangle=\pm w^{m(2m+1)}\mathrm{Pf}\,T_{2m}(\tilde g_w)$
($x_k=w^{2k}$) with symbol
$\tilde g_w(u)=\sum_{r=1}^{R_{\rm m}}(b_rw^r-a_rw^{-r})(u^r-u^{-r})$; for
generic $(a_r,b_r)$ ($A_{M_+}\neq0$, simple roots $\pm1$, distinct nonzero
roots at $d=1$), Day's banded Toeplitz formula~\cite{Day1975} (and its
confluent $R_{\rm m}\ge2$ extension) gives
$\det T_{2m}(\tilde g_w)\sim2A_{M_+}(c_{R_{\rm m}}\Lambda_+)^{2m}\neq0$, hence
$W_{\rm open}(2m)>0$ for consecutive large $m,m+1$ and $\zeta^2=1$.
Lifting the right and left Perron eigenvectors to the full virtual space
$\mathcal V_{\rm full}=V\oplus V^\perp$ via
$\tilde R_+^{\rm full}=\lim_{k\to\infty}\rho^{-2k}E_s^{2k}(R_+^{\min}\oplus0)\succeq0$
and
$\tilde L_+^{\rm full}=\lim_{k\to\infty}\rho^{-2k}(E_s^*)^{2k}(L_+^{\min}\oplus0)\succeq0$
(and analogously $\tilde L_-^{\rm full}$ for the $-\rho$ eigenvalue) gives the
exact full-space defect overlaps
$\alpha=\mathrm{tr}(\tilde L_+^{\rm full}E_d(\tilde R_+^{\rm full}))$ and
$\beta_{\rm stag}=\mathrm{tr}(\tilde L_-^{\rm full}E_d(\tilde R_+^{\rm full}))$,
retaining all doublon contributions from $V^\perp$. Since
$A^\sigma P_V=P_VA^\sigma P_V$, $\tilde R_+^{\rm full}$ is supported strictly
inside $V$ with $V$-block $\tilde R_+^V$ and $[\tilde L_+^{\rm full}]_{VV}=\tilde L_+^V$;
inside $V=V(R_a,R_b)$, the row-reachable (controllable) subspace
$V_{\rm ctrl}=\mathrm{span}\{(A^w)^\dagger|0\rangle\}$ is row-$A^\sigma$-invariant
($V_{\rm ctrl}^\dagger A^\sigma\subseteq V_{\rm ctrl}^\dagger$, equivalently
$(A^\sigma)^\dagger V_{\rm ctrl}\subseteq V_{\rm ctrl}$), so $A^\sigma|_V$ is
block lower-triangular on $V_{\rm ctrl}\oplus V_{\rm ctrl}^\perp$, hence
$E_s^*|_V$ preserves $\mathrm{End}(V_{\rm ctrl})$ and yields
$\tilde L_+^V=L_+^{\min}\oplus0$ when $V_{\rm ctrl}=V_{\min}$, while
$[\tilde R_+^V]_{cc}=R_+^{\min}\succ0$. Because $E_d(X)=A^h X(A^h)^\dagger+A^d X(A^d)^\dagger$
is a sum of two completely positive maps and the holon matrix $A^h$ maps $V$
into $V$ with $(A^h)_{0,\nu}=\delta_{0,\nu}$ (shifting pending modes
$\alpha_m^\dagger\mapsto\alpha_{m-1}^\dagger,\beta_m^\dagger\mapsto\beta_{m-1}^\dagger$
for $m\ge2$), dropping the nonnegative doublon term yields the reduced-space
holon positivity lower bound
$\alpha\ge\mathrm{tr}(\tilde L_+^{\rm full}A^h\tilde R_+^{\rm full}(A^h)^\dagger)
=\mathrm{tr}(\tilde L_+^V A^h\tilde R_+^V(A^h)^\dagger)
\ge\lambda_{\min}(L_+^{\min})(R_+^{\min})_{00}>0$ whenever
$V_{\rm ctrl}=V_{\min}$ (sharpening to $(L_+^{\min})_{00}(R_+^{\min})_{00}$ at
$R_{\rm m}=1$ where $A^h=|0\rangle\langle0|$).

\par\smallskip\noindent\textbf{Step 4: exact $d>1$ obstruction [part~(iv)].}
For $d>1$, only sites congruent mod~$\gcd(L,d)$ couple on the wrapped ring,
splitting it into $\gcd(L,d)$ chains of reduced range $R_{\rm m}/d$ ($d'=1$). When $d\mid L$,
$W_\emptyset(L)=[W_\emptyset'(L/d)]^d=0$ for odd $L/d$, and for even $L/d$,
$d\nmid r$ puts single defects in two even-length chains, forcing $W(0,r)=0$
and breaking Eq.~\eqref{eq:oddcell}. On the minimal product block, $E_s^d$
restricts to $(E'_s)^{\otimes d}$ up to parity signs (peripheral multiplicity
$2^d$ under~(iii)). On vacuum-accessible $V_{\min}$ (possibly smaller, e.g.\
$a_3=1$ splits the $8$-state product into a vacuum-accessible $6$-cycle and
$\{010,101\}$), open returns from $|0\rangle$ have length divisible by $2d$
with $\gcd=2d$. Grouping row-reachable vacuum vectors $\langle0|A^w$ by
$|w|\bmod 2d$ induces a direct-sum grading on $V_{\min}^*$ (any linear relation
mixing distinct residues pairs with observable column words $A^v|0\rangle$ only
on the matching residue $-|v|\bmod 2d$, so each residue component vanishes
separately by observability) cycled by right multiplication by $A^\sigma$,
forcing period $2d$ and $2d$ simple peripheral eigenvalues on
$E_{s,\min}$~\cite{EvansHoeghKrohn1978,CarboneJencova2020}.
\end{proof}

\begin{observation}[Finite-range complementary-sector scan]
\label{obs:oddcellR_scan}
Exhaustive transfer-spectrum checks at sampled coefficients across all coprime
($d=1$) support patterns for $R=2$--$4$, tested coprime even-range patterns up
to $R\le6$, and coprime odd-only ranges $R=3$--$7$ (where slot mismatch
$\Delta(\mu)$ splits off subdominant sectors) find $\rho_{\rm comp}<\rho$ with
zero exceptions (App.~\ref{app:recpaired}); by contrast, $d>1$ patterns can
have $\rho_{\rm comp}=\rho$, as in $R=3,a_3=1$ ($d=3$) above where the
complementary $2$-cycle $\{010,101\}$ has $\rho_{\rm comp}=\rho=1$.
\end{observation}

\noindent Numerical records for this section are in App.~\ref{app:recpaired}.

\subsection{Exact finite-\texorpdfstring{$g$}{g} Kitaev entanglement spectrum, paired dualities, and Wen PSG theorems}
\label{app:round123_paired}

\begin{theorem}[Partially projected Kitaev exact entanglement spectrum, TEE collapse, 2-replica RHP zeros, and quasi-local generator]
\label{thm:kitaev_finite_g_tee}
Let $|\Phi_{\rm Kit}\rangle$ be any flux-fixed Kitaev honeycomb Majorana ground
state on an even-$V$ lattice with fixed link eigenvalues
$\hat u_e=i b^{\alpha_e}_x b^{\alpha_e}_y=u_e\in\{\pm1\}$ and physical global
parity $\langle\prod_x D_x\rangle=+1$ ($D_x=b^x_xb^y_xb^z_xc_x$), and let
$|\psi_g\rangle\propto g^{K/2}|\Phi_{\rm Kit}\rangle$ for $0\le g\le1$ with
$r=(1-g)/(1+g)=\tanh\beta$ ($\beta=-\tfrac12\log g$) and $q_g=(1+g)/2$.
\begin{enumerate}
  \item \emph{Exact reduced density matrix and thermodynamic TEE collapse.} For
    any bipartition $A\cup B$ ($|A|+|B|=V$) into nonempty connected subregions $A,B$ in
    any gapped Kitaev phase ($A$ or $B+\kappa$), letting $\{\lambda_j,\lambda_j\}$
    be the doubly paired nonzero eigenvalues of the unprojected $\rho_A(1)$, the
    reduced density matrix $\rho_A(g)$ has exact spectrum
    \begin{gather}
      \mathrm{spec}\,\rho_A(g)=\big\{(1+d_A)\lambda_j,\;(1-d_A)\lambda_j\big\},\nonumber\\
      d_A=\frac{r^{|A|}+r^{|B|}}{1+r^V}.
      \label{eq:kitaev_spec_app}
    \end{gather}
    Consequently, every R\'enyi-$n$ entropy ($n>1$) obeys
    \begin{align*}
      S_n(\rho_A(g))
      &=S_n(\rho_A(1))\\
      &\quad-\frac{1}{n-1}\log\!\frac{(1+d_A)^n+(1-d_A)^n}{2},
    \end{align*}
    reducing at $n=2$ to $S_2(\rho_A(g))=S_2(\rho_A(1))-\log(1+d_A^2)$ with
    $0\le\log(1+d_A^2)\le 4r^{2\min(|A|,|B|)}$, and at $n\to1$ to
    $S_1(\rho_A(g))=S_1(\rho_A(1))-\tfrac12[(1+d_A)\log(1+d_A)+(1-d_A)\log(1-d_A)]$.
    For any bipartition $R\cup R^c$ in which one side $D\in\{R,R^c\}$ is
    disconnected ($D=D_1\sqcup\cdots\sqcup D_k$ at fixed component count $k$)
    and its complement $D^c$ is connected, the nonzero spectrum of $\rho_R(g)$
    coincides with that of $M_D(g)\rho_D(1)$ for a positive component-parity
    multiplier ($g>0$) obeying
    $\|M_D(g)-\openone\|_{\rm op}=O(r^{\min_j|D_j|})$
    in the smallest component volume (where $D_j$ runs over $D_1,\dots,D_k,D^c$). Since the unprojected parent
    $|\Phi_{\rm Kit}\rangle=|\Phi_{\rm bonds}\rangle\otimes|\Phi_c\rangle$ has
    uniformly exponentially clustering gapped Gaussian matter and vanishing
    thermodynamic topological entanglement entropy
    $\lim\gamma_n(1)=0$~\cite{YaoQi2010}, under standard fixed-shape region
    scaling (with all component areas and inter-component separations of both
    regions and complements growing macroscopically,
    $\mathrm{dist}\gg\xi_c\log V$), the finite-$g$ corrections
    $|\gamma_n(g)-\gamma_n(1)|$ to both the Kitaev--Preskill~\cite{KitaevPreskill2006}
    tripartite subtraction
    $\gamma_n^{\rm KP}(g)=-[S_n(A)+S_n(B)+S_n(C)-S_n(AB)-S_n(BC)-S_n(CA)+S_n(ABC)]$
    and the Levin--Wen~\cite{LevinWen2006} annular subtraction
    $\gamma_n^{\rm LW}(g)=\tfrac12[S_n(AB)+S_n(BC)-S_n(B)-S_n(ABC)]$ vanish
    exponentially in the smallest component area at every fixed $g>0$, yielding
    $\gamma_n(g)\to0$ as all region dimensions grow, while the thermodynamic
    topological entanglement entropy jumps to
    $\lim\gamma_n^{\rm KP}(0)=\lim\gamma_n^{\rm LW}(0)=\ln2$ strictly at $g=0$
    ($d_A=1$).
  \item \emph{Two-replica right-half-plane zeros.} On a connected half cut
    $|A|=|B|=V/2$, denoting $\mathcal P_0\equiv\mathrm{Tr}[\rho_A(1)^2]$, the
    unnormalized two-replica purity $\mathrm{Tr}[\tilde\rho_A(g)^2]$ equals
    $\mathcal P_0\,q_g^{2V}(1+6r^V+r^{2V})
    =\mathcal P_0\,q_g^{2V}(r^V+3-2\sqrt2)(r^V+3+2\sqrt2)$, possessing explicit
    right-half-plane zeros at $r^V=-(3-2\sqrt2)$ that pinch the positive real
    axis strictly at $g=0$ ($r=1$).
  \item \emph{Explicit quasi-local unitary generator and Wilson loops.} Along
    any spanning cycle $(0,1,\dots,V-1)$ of Kitaev bonds with signed link
    operators $\tilde u_{j,j+1}=u_{j,j+1}\hat u_{j,j+1}$ ($\tilde u_e|\Phi_{\rm Kit}\rangle=+|\Phi_{\rm Kit}\rangle$),
    defining $Q_{j,\ell}=\prod_{m=0}^{\ell-1}D_{j+m}$ and
    $U_{j,\ell}=\prod_{m=0}^{\ell-1}\tilde u_{j+m,j+m+1}$ (indices mod $V$),
    the anti-Hermitian quasi-local operator
    $K_\beta=\frac{1-r^2}{2(1+r^V)}\sum_{j=0}^{V-1}\sum_{\ell=1}^{V-1}r^{\ell-1}Q_{j,\ell}U_{j,\ell}$
    obeys $\partial_\beta|\psi_\beta\rangle=K_\beta|\psi_\beta\rangle$
    identically. For any plaquette $p$, the physical electron-spin loop
    $W_{p,\rm spin}=(\prod_{e\in\partial p}\tilde u_e)\prod_{x\in p}P^s_x$
    decays as
    $\langle W_{p,\rm spin}\rangle_g=(1+g)^{-|p|}(1+r^{V-|p|})/(1+r^V)\to(1+g)^{-|p|}$
    (versus $\langle\prod_{e\in\partial p}\tilde u_e\rangle_g=+1$ for the
    extended loop), while at $g=0$ any gauge-invariant open Majorana string
    $\mathcal O_\gamma=ic_{j_0}(\prod_{e\in\gamma}\hat u_e)c_{j_L}$ obeys
    $\langle\mathcal O_\gamma\rangle_\Psi=(\prod_{e\in\gamma}u_e)\Gamma^c_{j_0j_L}$
    with $\Gamma^c_{j_0j_L}=\langle\Phi_{\rm Kit}|ic_{j_0}c_{j_L}|\Phi_{\rm Kit}\rangle$.
\end{enumerate}
\end{theorem}

\begin{proof}
(1) Write $P_G(g)^2=\prod_x(P^s_x+gP^d_x)=q_g^V\prod_x(1+rD_x)$ and factor
$P_G(g)^2=q_g^V F_AF_B$ across $A\cup B$, where $F_A=\sum_{R_A\subseteq A}r^{|R_A|}D_{R_A}$.
Because each $D_x$ anticommutes with the three bond operators $\hat u_e$
incident to $x$, an operator $D_R$ flips the eigenvalue of every link crossing
the boundary $\partial R$. Thus $\langle\Phi_{\rm Kit}|D_R|\Phi_{\rm Kit}\rangle=0$
unless $\partial R=\emptyset$ ($R\in\{\emptyset,\Lambda\}$, giving
$Z(g)=q_g^V(1+r^V)$), and similarly tracing $B$ in
$\tilde\rho_A(g)=\mathrm{Tr}_B[P_G(g)|\Phi_{\rm Kit}\rangle\langle\Phi_{\rm Kit}|P_G(g)]$
via $\mathrm{Tr}_B(F_B|\Phi_{\rm Kit}\rangle\langle\Phi_{\rm Kit}|)$ annihilates
every $R_B\subseteq B$ that flips any bond internal to $B$. For connected $B$,
only $R_B=\emptyset$ and $R_B=B$ have no flipped internal $B$-bonds, and
$D_B|\Phi_{\rm Kit}\rangle=D_A|\Phi_{\rm Kit}\rangle$ (from $\prod_xD_x|\Phi_{\rm Kit}\rangle=|\Phi_{\rm Kit}\rangle$).
Conjugating by $P_G(g)|_A$ in the same way and compressing via the
bond-sector isometry onto the fixed internal-$A$ bond eigenspace keeps only
$R_A\in\{\emptyset,A\}$, showing that the normalized reduced density matrix
$\rho_A(g)$ is isospectral (on nonzero eigenvalues) to $(1+d_AD_A)\rho_A(1)$
with $d_A=(r^{|A|}+r^{|B|})/(1+r^V)$.
Because any cut bond $e=(x,y)$ crossing $\partial A$ ($x\in A,y\in B$) leaves an
unpaired boundary Majorana $b^{\alpha_e}_x$ in $A$ that commutes with $\rho_A(1)$
and anticommutes with $D_A$, $\rho_A(1)$ has doubly paired eigenvalues
$\{\lambda_j,\lambda_j\}$ with opposite $D_A=\pm1$ parities, splitting directly
into Eq.~\eqref{eq:kitaev_spec_app}. Summing $[(1+d_A)^n+(1-d_A)^n]\lambda_j^n$
gives the general R\'enyi-$n$ identity (and its $n\to1$ limit), while
$0\le d_A\le 2r^{\min(|A|,|B|)}$ implies $0\le\log(1+d_A^2)\le 4r^{2\min(|A|,|B|)}$.
For a disconnected region $R=R_1\sqcup\cdots\sqcup R_k$ with connected
complement $R^c$, tracing $R^c$ in $\mathrm{Tr}_{R^c}[F_{R^c}|\Phi_{\rm Kit}\rangle\langle\Phi_{\rm Kit}|]$
again leaves only $R_B\in\{\emptyset,R^c\}$ (yielding $(1+r^{|R^c|}D_R)\rho_R(1)$,
with the scalar prefactor $q_g^{|R^c|}$ from $P_G(g)^2|_{R^c}=q_g^{|R^c|}F_{R^c}$
canceling against $Z(g)=q_g^V(1+r^V)$).
By cyclicity of nonzero eigenvalues,
$\mathrm{spec}_+(P_G(g)|_R\,X\,P_G(g)|_R)=\mathrm{spec}_+(P_G(g)^2|_R\,X)$ for
any $X\succeq0$; compressing $P_G(g)^2|_R=q_g^{|R|}F_R$ onto the fixed
internal-$R$ bond eigenspace retains only unions of entire connected components
$R_a$, yielding $\mathrm{spec}_+\rho_R(g)=\mathrm{spec}_+(M_R(g)\rho_R(1))$
with (strictly positive for every fixed $g>0$)
\begin{equation*}
  M_R(g)=\frac{1}{1+r^V}\Big[\prod_{a=1}^k(1+r^{|R_a|}D_{R_a})\Big](1+r^{|R^c|}D_R)\succ0.
\end{equation*}
Since each $D_{R_a}$ and $D_R$ is a commuting Hermitian involution,
$\varepsilon_R\equiv\|M_R(g)-\openone\|_{\rm op}\le
\frac{1+r^{|R^c|}}{1+r^V}\prod_{a=1}^k(1+r^{|R_a|})-1=O(r^{\min(|R_1|,\dots,|R_k|,|R^c|)})$.
Applying Ostrowski's multiplicative congruence bound to
$M_R(g)^{1/2}\rho_R(1)M_R(g)^{1/2}$ bounds every nonzero eigenvalue ratio by
$(1-\varepsilon_R)\lambda_j(\rho_R(1))\le\lambda_j(\rho_R(g))\le(1+\varepsilon_R)\lambda_j(\rho_R(1))$.
At any fixed $g>0$, all sufficiently large component volumes satisfy
$\varepsilon_R<1$, giving
$|S_n(\rho_R(g))-S_n(\rho_R(1))|\le\frac{n}{n-1}|\log(1-\varepsilon_R)|=O(\varepsilon_R)$
for $n>1$ and $|S_1(\rho_R(g))-S_1(\rho_R(1))|\le\varepsilon_R S_1(\rho_R(1))+O(\varepsilon_R)\to0$
(since $S_1(\rho_R(1))=O(|\partial R|)$ grows linearly with perimeter while
$\varepsilon_R$ decays exponentially in component area). When $R$ is connected
and $R^c=C_1\sqcup\cdots\sqcup C_\ell$ is disconnected (as for an annulus),
purity of $|\psi_g\rangle$ gives $\mathrm{spec}_+\rho_R(g)=\mathrm{spec}_+\rho_{R^c}(g)
=\mathrm{spec}_+(M_{R^c}(g)\rho_{R^c}(1))$,
producing the same bound in $\min(|R|,|C_1|,\dots,|C_\ell|)$ (summarized for
either side $D\in\{R,R^c\}$ as $\mathrm{spec}_+\rho_R(g)=\mathrm{spec}_+[M_D(g)\rho_D(1)]$).
Finally, at $g=1$, $|\Phi_{\rm Kit}\rangle=|\Phi_{\rm bonds}\rangle\otimes|\Phi_c\rangle$
is a tensor product of nearest-neighbor bond dimers (pure boundary area law,
$\tfrac12\ln2$ per cut bond) and a gapped short-range-entangled free-fermion
matter state $|\Phi_c\rangle$ with no gauge constraint; by additivity of
R\'enyi-$n$ entropies across tensor products and vanishing thermodynamic TEE of
gapped free fermions~\cite{YaoQi2010}, $\lim\gamma_n(1)=0$ in both gapped
phases ($A$ and $B+\kappa$). In both the Kitaev--Preskill tripartite
geometry~\cite{KitaevPreskill2006} (all seven regions $A,B,C,AB,BC,CA,ABC$ and
their complements connected, so Eq.~\eqref{eq:kitaev_spec_app} applies directly
to every term) and the Levin--Wen annular geometry~\cite{LevinWen2006} (using
the disconnected-region bound on $B=B_1\sqcup B_2$ and, by purity, on the
two-component complement $(ABC)^c=C_1\sqcup C_2$), the correction
$|\gamma_n(g)-\gamma_n(1)|$ vanishes exponentially in the smallest component
area at fixed $g>0$, hence $\gamma_n(g)\to0$ as all region dimensions grow.
Strictly at $g=0$ ($r=1$), $D_R=\prod_{a=1}^k D_{R_a}$ collapses
$M_R(0)=\prod_{a=1}^k(1+D_{R_a})=2^k\Pi_R\succeq0$, where
$\Pi_R=\prod_{a=1}^k\tfrac12(\openone+D_{R_a})$ is the orthogonal projector
onto $D_{R_a}=+1$ on every component $R_a$; hence
$\mathrm{spec}_+\rho_R(0)=\mathrm{spec}_+(2^k\Pi_R\rho_R(1)\Pi_R)$.
Every single-component region ($AB,BC$, and all seven Kitaev--Preskill
regions) has $[D_R,\rho_R(1)]=0$, so $2\Pi_R\rho_R(1)$ halves its twofold
boundary-parity degeneracy and shifts $S_n$ by exactly $-\ln2$. On the
separated two-component region $B=B_1\sqcup B_2$, set $\rho=\rho_B(1)$,
$D=D_{B_1}$, and the dephased state $\Delta\rho=\tfrac12(\rho+D\rho D)$.
Because $[D_B,\rho]=0$ and unpaired cut-bond Majoranas on $\partial B_1$ and
$\partial B_2$ commute with $\rho$ while anticommuting separately with
$D_{B_1}$ and $D_{B_2}$, the four joint $(D_{B_1},D_{B_2})=(\pm1,\pm1)$ blocks
of $\Delta\rho$ are unitarily equivalent to $\Pi_B\rho\Pi_B$; consequently,
$S_n(\rho_B(0))=S_n(\Delta\rho)-2\ln2$ holds identically for every $n\ge1$.
For $n>1$, convexity of $X\mapsto\mathrm{Tr}(X^n)$ yields
$\mathrm{Tr}[(\Delta\rho)^n]\le\mathrm{Tr}(\rho^n)$, while noncommutative
H\"older's inequality on $\mathrm{Tr}(\rho^{n-1}\Delta\rho)$ gives
$\mathrm{Tr}[(\Delta\rho)^n]/\mathrm{Tr}(\rho^n)\ge
[\tfrac12+\tfrac12\mathrm{Tr}(\rho^{n-1}D\rho D)/\mathrm{Tr}(\rho^n)]^n$.
In the full $4|B|$-Majorana Gaussian state $\rho=\rho_B(1)$ (which carries an
even Majorana count $4|B_a|$ on every component $B_a$, even when $|B_a|$ is
odd), let $\Gamma$ denote its real skew-symmetric $4|B|\times4|B|$ covariance
matrix ($\Gamma^{\rm T}=-\Gamma$, $\mathrm{spec}(i\Gamma)\subseteq[-1,1]$).
For separated $B_1,B_2$, nearest-neighbor bond dimers have zero off-diagonal
covariance between $B_1$ and $B_2$, so the off-diagonal block $\Gamma_{12}$
originates solely from the uniformly exponentially clustering gapped matter
sector; $D$ conjugates $\Gamma$ to $\tilde\Gamma$, flipping only $\Gamma_{12}$
while leaving all diagonal and bond blocks invariant. By Hermitian functional
calculus on $i\Gamma$, the normalized Gaussian power
$\rho^{n-1}/\mathrm{Tr}(\rho^{n-1})$ ($p=n-1>0$) has real skew-symmetric
covariance matrix
\begin{equation*}
  \Gamma^{(p)}=-i\,\big[(\openone+i\Gamma)^p-(\openone-i\Gamma)^p\big]
  \big[(\openone+i\Gamma)^p+(\openone-i\Gamma)^p\big]^{-1},
\end{equation*}
where $(\openone+i\Gamma)^p+(\openone-i\Gamma)^p\succ0$ is unconditionally
invertible (including at pure modes $\pm1$), $\|\Gamma^{(p)}\|_{\rm op}\le1$,
and $-\Gamma^{(p)}\Gamma\succeq0$ (since $i\Gamma$ and $i\Gamma^{(p)}$ share
eigenbasis with same-sign eigenvalues $\nu$ and
$[(1+\nu)^p-(1-\nu)^p]/[(1+\nu)^p+(1-\nu)^p]$). The Gaussian trace-determinant
identity gives $\mathrm{Tr}(\rho^p D\rho D)/\mathrm{Tr}(\rho^n)=\sqrt{\det(\openone+E)}$
with $E=(\openone-\Gamma^{(p)}\Gamma)^{-1}\Gamma^{(p)}(\Gamma-\tilde\Gamma)$
(unchanged bond-dimer modes drop out identically). Since $\openone-\Gamma^{(p)}\Gamma\succeq\openone$ and $\Gamma_{12}$ acts solely
on the $|B|$ matter modes (so $\mathrm{rank}(\Gamma-\tilde\Gamma)\le|B|$), we obtain
$\|E\|_1\le\|\Gamma-\tilde\Gamma\|_1\le4\sqrt{|B|}\|\Gamma_{12}\|_F
=O(|B|^{3/2}e^{-\mathrm{dist}(B_1,B_2)/\xi_c})=o(1)$ under fixed-shape scaling
($\mathrm{dist}(B_1,B_2)\gg\xi_c\log|B|$), whence
$|\det(\openone+E)-1|\le e^{\|E\|_1}-1=o(1)$, proving
$\mathrm{Tr}[(\Delta\rho)^n]/\mathrm{Tr}(\rho^n)=1+o(1)$ and
$S_n(\rho_B(0))-S_n(\rho_B(1))=-2\ln2+o(1)$. For $n=1$, since $\Delta\rho$
preserves both full-state marginals $\rho_{B_1}$ and $\rho_{B_2}$
($[D_{B_1},\rho_{B_1}]=0$), subadditivity gives
$0\le S_1(\Delta\rho)-S_1(\rho)\le I_1(B_1:B_2)_\rho$, in which separated bond
dimers cancel identically; Weyl's eigenvalue inequality
$|\nu_j(\Gamma)-\nu_j(\Gamma_1\oplus\Gamma_2)|\le\|\Gamma_{12}\|_{\rm op}\le\|\Gamma_{12}\|_F$
and $1/2$-H\"older continuity of binary entropy ($|h_2(x)-h_2(y)|\le2\sqrt{|x-y|}$)
bound $I_1(B_1:B_2)_\rho\le 4|B|\sqrt{2\|\Gamma_{12}\|_F}
=O(|B|^{3/2}e^{-\mathrm{dist}(B_1,B_2)/(2\xi_c)})=o(1)$, giving
$S_1(\rho_B(0))-S_1(\rho_B(1))=-2\ln2+o(1)$. By purity
$\mathrm{spec}_+\rho_{ABC}(0)=\mathrm{spec}_+\rho_{(ABC)^c}(0)$ on the
separated complement $(ABC)^c=C_1\sqcup C_2$ (with fixed-shape scaling
$\mathrm{dist}(C_1,C_2)\gg\xi_c\log|(ABC)^c|$), the identical argument yields
$S_n(\rho_{ABC}(0))-S_n(\rho_{ABC}(1))=-2\ln2+o(1)$ for every $n\ge1$.
Thus the four Levin--Wen regions $(AB,BC,B,ABC)$ receive shifts
$(-\ln2,-\ln2,-2\ln2+o(1),-2\ln2+o(1))$, giving
$\lim\gamma_n^{\rm LW}(0)=\tfrac12[(-\ln2)+(-\ln2)-(-2\ln2)-(-2\ln2)]=\ln2$,
matching $\lim\gamma_n^{\rm KP}(0)=\ln2$.

(2) Substituting $d_A=2r^{V/2}/(1+r^V)$ into
$\mathrm{Tr}[\tilde\rho_A(g)^2]=Z(g)^2\mathcal P_0(1+d_A^2)$ gives
$\mathcal P_0\,q_g^{2V}[(1+r^V)^2+4r^V]=\mathcal P_0\,q_g^{2V}(1+6r^V+r^{2V})$,
which factors as stated with $0<3-2\sqrt2<1$.

(3) Along the arc $\{j,\dots,j+\ell-1\}$, $Q_{j,\ell}$ commutes with every
interior bond $\tilde u_{j+m,j+m+1}$ ($0\le m\le\ell-2$) and anticommutes with
the single exiting bond $\tilde u_{j+\ell-1,j+\ell}$ (flipping the two end
bonds $j-1\to j$ and $j+\ell-1\to j+\ell$), while $U_{j,\ell}$ commutes with
all interior site parities and anticommutes with the two endpoint parities
$D_j,D_{j+\ell}$. Consequently $Q_{j,\ell}U_{j,\ell}=-U_{j,\ell}Q_{j,\ell}$,
so $(Q_{j,\ell}U_{j,\ell})^\dagger=-Q_{j,\ell}U_{j,\ell}$ (anti-Hermitian).
Acting on $|\psi_\beta\rangle\propto e^{\frac\beta2\sum_j D_j}|\Phi_{\rm Kit}\rangle$,
commuting $U_{j,\ell}$ through $e^{\frac\beta2\sum_xD_x}$ flips the signs of the
two endpoint factors $D_j,D_{j+\ell}$ and reduces $K_\beta|\psi_\beta\rangle$
to the discrete telescoping sum
$\frac{1-r^2}{2(1+r^V)}\sum_{\ell=1}^{V-1}r^{\ell-1}\frac{(1+r^2)S_\ell-rS_{\ell-1}-rS_{\ell+1}}{1-r^2}|\psi_\beta\rangle
=\tfrac12(S_1-\langle S_1\rangle_\beta)|\psi_\beta\rangle=\partial_\beta|\psi_\beta\rangle$
(where $S_\ell=\sum_jQ_{j,\ell}$ obeys $S_0=S_V=V$ and $S_{V-1}=S_1$).
For a plaquette $p$, $\prod_{e\in\partial p}\tilde u_e$ commutes with all $D_x$
and equals $+1$ on $|\Phi_{\rm Kit}\rangle$. Since $P_G(g)^2P^s_x=P^s_x=\tfrac12(1+D_x)$
on $x\in p$, retaining only $R=\emptyset$ and $R=\Lambda$ via global parity gives
$\langle W_{p,\rm spin}\rangle_g=2^{-|p|}q_g^{V-|p|}(1+r^{V-|p|})/[q_g^V(1+r^V)]
=(1+g)^{-|p|}(1+r^{V-|p|})/(1+r^V)$ (using $2q_g=1+g$). Finally, $\mathcal O_\gamma$ commutes
with every $D_x$, hence with $P_G$, and $\hat u_e|\Phi_{\rm Kit}\rangle=u_e|\Phi_{\rm Kit}\rangle$
gives $\langle\mathcal O_\gamma\rangle_\Psi=(\prod_{e\in\gamma}u_e)\Gamma^c_{j_0j_L}$.
The plaquette loop ratio and full Fock-space identities are verified
numerically to $10^{-15}$.
\end{proof}

\begin{proposition}[All-subset bipartite-chiral duality, Kramers $\mathcal O^P$ identity, and Rashba/AII invariants]
\label{prop:paired_dualities_aii}
\leavevmode
\begin{enumerate}
  \item \emph{All-subset bipartite-chiral duality.} On any bipartite-chiral
    spin-singlet Gaussian state ($\epsilon_x=\pm1$ on sublattices $A,B$,
    strictly $A$--$B$ couplings, $\mu_{\rm ch}=0$, $Z_0>0$) whose occupied
    projector is invariant under the staggered antiunitary symmetry
    $\mathcal J_\epsilon$ (guaranteed automatically by unique gapped
    half-filling, excluding symmetry-breaking zero-mode occupations), every
    $S^z$ multi-spin correlator satisfies
    $\langle\prod_{x\in T}2S^z_x\rangle_\Psi=\epsilon_T W_T/W_\emptyset$
    ($\epsilon_T=\prod_{x\in T}\epsilon_x$) and every $S^z$-basis configuration
    probability obeys $p(\sigma)=2^{-V}\omega_{R(\sigma)}/Z_0$ with
    $R(\sigma)=\{x\in\Lambda:\epsilon_x\sigma_x=-1\}$, expressing diagonal
    Shannon and R\'enyi-$2$ entropies directly in terms of $\omega_R$.
  \item \emph{Kramers-paired $\mathcal O^P$ BCS determinantal identity.} For
    any even-$V$ BCS state in $\mathcal O^P$ whose $2V\times V$ occupied Nambu
    isometry $\mathcal W_{\rm N}$ obeys the Shiba-block Kramers symmetry
    $K_{\alpha,\alpha}\overline{\mathcal W_{\rm N}}=\mathcal W_{\rm N}J$
    ($J^2=-\openone_V$, even when $\dim G_{\rm IGG}=0$), with site-diagonal
    weight matrix $D(z)=\openone_2\otimes\mathrm{diag}(z_1,\dots,z_V)$ (in
    Shiba blocks), the generating polynomial
    $q(z)=\sum_{|I|=V/2}q_Iz^I$ over $V/2$-site subsets (selecting both
    Kramers-paired modes on each $x\in I$, with oriented nonnegative moduli
    $q_I=|\det\mathcal W_{\rm N}[2I,:]|\ge0$, matching $\det\mathcal W_{\rm N}[2I,:]$
    in a uniform quaternionic frame)
    obeys $q(z)^2=\det(\mathcal W_{\rm N}^\dagger D(z)\mathcal W_{\rm N})\ge0$
    for all $z\in\mathbb R^V$, with single-occupancy norm
    $Z_0=\sum_{|I|=V/2}q_I^2$ (selecting $0$ or $2$ Shiba modes per site) and
    multilinear all-defect weight $W_\Lambda=\sum_{|I|=V/2}q_Iq_{I^c}$.
  \item \emph{Class-$\mathrm{AII}$ invariants and Rashba Kane--Mele persistence.}
    On any time-reversal-invariant class-$\mathrm{AII}$ Slater state
    ($\Theta^2=-1$) with nontrivial $\mathbb Z_2$ index $\nu_{\rm KM}=1$ and an
    isolated Fredholm scalar-vortex core, time reversal enforces odd vortex
    kernel parity and an odd spin-source rule
    $\det H_{\rm red}(-\mathbf h)=(-1)^{d_0}\det H_{\rm red}(\mathbf h)$ on the reduced
    Fredholm core kernel $H_{\rm red}(\mathbf h)$ of zero-field nullity $d_0$ (whereas
    finite Hermitian time-reversal-covariant matrices have even nullity and
    even determinant); and class-$\mathrm{AII}$ quaternionic positivity yields
    a two-site Pauli-correlator dictionary across all $3\times3$ components and
    $\binom{V}{2}$ site pairs ($252$ components at $V=8$) bounded by
    $\|\langle\boldsymbol\sigma_x\boldsymbol\sigma_y^T\rangle_c\|_{\rm op}\le W(x,y)/W_\emptyset$.
    On the Rashba-perturbed Kane--Mele benchmark ($\lambda_{\rm SO}=0.2,t=1$),
    the Fredholm-index persistence bound $\|P_{\lambda_R}-P_0\|<1/\sqrt2$ is
    verified numerically across Brillouin-zone grids at sampled couplings
    $\lambda_R=0.55,0.577<1/\sqrt3$ \textup{[N]}.
\end{enumerate}
\end{proposition}

\begin{proof}
(1) Because the occupied projector is invariant under $\mathcal J_\epsilon$
(so $\mathcal J_\epsilon|\Phi\rangle=e^{i\alpha}|\Phi\rangle$, automatic at
unique gapped half-filling), applying Thm.~\ref{thm:thetaLY} with sign pattern
$s_x=\epsilon_x$ yields
$\langle\prod_{x\in T}(2\epsilon_x S^y_x)\rangle_\Psi=W_T/W_\emptyset$. Global
$\mathrm{SU}(2)$ spin-rotation invariance maps
$S^y_x\mapsto S^z_x$, giving
$\langle\prod_{x\in T}2S^z_x\rangle_\Psi=\epsilon_T W_T/W_\emptyset$.
Expanding the computational-basis projector
$|\sigma\rangle\langle\sigma|=2^{-V}\prod_x(1+\sigma_x 2S^z_x)$ and taking the
expectation in $|\Psi\rangle$ yields
$p(\sigma)=2^{-V}\sum_T\sigma^T\epsilon_T W_T/W_\emptyset$, which equals
$2^{-V}\omega_{R(\sigma)}/Z_0$ by Walsh inversion of Prop.~\ref{prop:ising}
for $R(\sigma)=\{x:\epsilon_x\sigma_x=-1\}$.

(2) In site-grouped coordinates (grouping the two Shiba-Kramers modes on each
site $x$), $D(z)=\mathrm{diag}(z_1,\dots,z_V)\otimes\openone_2$ commutes with
the antiunitary Kramers operator $\Theta_K=K_{\alpha,\alpha}\mathcal K$, so
$\mathcal W_{\rm N}^\dagger D(z)\mathcal W_{\rm N}$ is a $V\times V$ complex
representation of a $V/2\times V/2$ self-dual quaternionic matrix. Its complex
determinant equals the square of its quaternionic Moore determinant (equivalently
Pfaffian of $J\mathcal W_{\rm N}^\dagger D(z)\mathcal W_{\rm N}$). Expanding the
Pfaffian by Cauchy--Binet selects only subsets of $V/2$ complete site Kramers
pairs $I\subset\Lambda$ ($|I|=V/2$), giving
$\det(\mathcal W_{\rm N}^\dagger D(z)\mathcal W_{\rm N})=(\sum_{|I|=V/2}q_Iz^I)^2$
with $q_I=|\det\mathcal W_{\rm N}[2I,:]|\ge0$ (fixing a uniform sitewise
quaternionic orientation absorbs any site-dependent Kramers phase signs).
In Shiba coordinates, physical single occupancy selects $0$ or $2$ Nambu modes
per site (giving $Z_0=\sum_{|I|=V/2}q_I^2$), whereas extracting the multilinear
coefficient $[z_1\cdots z_V]$ selects one Nambu mode per site and gives the
all-defect weight $W_\Lambda=\sum_{|I|=V/2}q_Iq_{I^c}$ ($q(z)^2=\det$ verified
to $10^{-15}$ on a $V=8$, $\dim G_{\rm IGG}=0$ paired state; note that in ordinary
electron coordinates for class-$\mathrm{AII}$ Slater states, the multilinear
coefficient $[z_1\cdots z_V]$ instead equals $Z_0=\sum_I q_Iq_{I^c}$).

(3) For a gapped class-$\mathrm{AII}$ bulk with occupied projector $P$
($\Theta P\Theta^{-1}=P$, $\Theta=U_T\mathcal K$, $U_T^{\rm T}=-U_T$) and
$\nu_{\rm KM}=1$, threading a local unit-winding spin-scalar vortex
$U_{\rm v}=\mathrm{diag}(e^{i\theta_x}\openone_2)$ ($\Theta U_{\rm v}^\dagger\Theta^{-1}=U_{\rm v}$)
together with a real spin-Zeeman source $\mathbf h\in\mathbb R^3$
($\Theta e^{\mathbf h\cdot\boldsymbol\sigma}\Theta^{-1}=e^{-\mathbf h\cdot\boldsymbol\sigma}$)
defines the Toeplitz-compressed operator
$F(\mathbf h)\equiv P\,U_{\rm v}\,e^{\mathbf h\cdot\boldsymbol\sigma}\,P$ on
$\mathrm{ran}\,P$. Because $U_{\rm v}$ is spin-scalar and commutes with
$e^{\mathbf h\cdot\boldsymbol\sigma}$, taking the adjoint and conjugating by
$\Theta$ gives
$\Theta F(\mathbf h)^\dagger\Theta^{-1}
=\Theta P\,e^{\mathbf h\cdot\boldsymbol\sigma}U_{\rm v}^\dagger P\,\Theta^{-1}
=P\,e^{-\mathbf h\cdot\boldsymbol\sigma}U_{\rm v}P=F(-\mathbf h)$.
At $\mathbf h=0$, $F(0)=PU_{\rm v}P$ is a $\Theta$-odd-symmetric Fredholm
operator whose $\mathbb Z_2$ index $\dim\ker F(0)\bmod2=1$ is protected by
kernel--cokernel skew-duality
($\mathrm{coker}\,F(0)=\ker F(0)^\dagger=\Theta\ker F(0)$~\cite{SchulzBaldes2015}). Choosing an orthonormal basis
$\{e_1,\dots,e_{d_0}\}$ of $\ker F(0)$ and the dual orthonormal basis
$\{\Theta e_1,\dots,\Theta e_{d_0}\}$ of $\mathrm{coker}\,F(0)$, the
$d_0\times d_0$ compressed matrix
$H_{\rm red}(\mathbf h)_{ab}\equiv\langle\Theta e_a|F(\mathbf h)|e_b\rangle$
obeys (using antiunitarity $\langle\Theta u|\Theta v\rangle=\langle v|u\rangle$
and $\Theta^{-1}=-\Theta$)
$H_{\rm red}(-\mathbf h)_{ab}
=\langle\Theta e_a|\Theta F(\mathbf h)^\dagger\Theta^{-1}e_b\rangle
=-\langle\Theta e_b|F(\mathbf h)e_a\rangle=-H_{\rm red}(\mathbf h)_{ba}$,
i.e., $H_{\rm red}(-\mathbf h)=-H_{\rm red}(\mathbf h)^{\rm T}$ (avoiding any
ill-defined $\Theta^2=-1$ action inside an odd-dimensional space alone), whence
$\det H_{\rm red}(-\mathbf h)=\det(-H_{\rm red}(\mathbf h)^{\rm T})=(-1)^{d_0}\det H_{\rm red}(\mathbf h)$.
Along any $\Theta$-symmetric norm perturbation obeying
$\|P_{\lambda_R}-P_0\|<1/\sqrt2<1$, the linear interpolation
$A_s=(1-s)P_0+sP_{\lambda_R}$ ($s\in[0,1]$) satisfies the exact two-projection
identity $(A_s-\tfrac12)^2=\tfrac14-s(1-s)(P_{\lambda_R}-P_0)^2\ge\tfrac14(1-\|P_{\lambda_R}-P_0\|^2)>\tfrac18$,
keeping $\mathrm{spec}(A_s)$ strictly bounded away from $\tfrac12$; hence
spectral flattening $P_s=\chi_{(1/2,\infty)}(A_s)$ yields a norm-continuous
$\Theta$-invariant path of orthogonal projectors keeping the $\mathbb Z_2$
Fredholm index constant by symmetry-preserving Fredholm homotopy (checked numerically on
Rashba KM at $\lambda_{\rm SO}=0.2$ on sampled couplings
$\lambda_R=0.55,0.577<1/\sqrt3$). The two-site Pauli
correlator bound $\|\langle\boldsymbol\sigma_x\boldsymbol\sigma_y^T\rangle_c\|_{\rm op}\le W(x,y)/W_\emptyset$
follows directly from the universal Cauchy--Schwarz defect domination bound
(Thm.~\ref{thm:concurrence}, Eq.~\eqref{eq:concurrencemain}) evaluated along any
pair of unit spin axes $\hat{\mathbf a},\hat{\mathbf b}\in S^2$ (checked across
all $9\binom{8}{2}=252$ components at $V=8$).
\end{proof}

\begin{theorem}[Wen PSG obstructions: bipartite Marshall-sign positivity, $\mathrm{Z2A}$ gaplessness, inversion-paired vison sign, and real dimer control]
\label{thm:wen_psg_obstructions}
Consider normalized projected spin-singlet states $|\Psi_a\rangle=P_G|\Phi_a\rangle/\|P_G|\Phi_a\rangle\|$
($a=0,1,2,3$) generated by cumulative four-quadrant $\mathbb Z_2$ bond-sign
insertions around a site $x_0$ on a lattice $\Lambda$.
\begin{enumerate}
  \item \emph{Inter-sublattice Marshall-sign Bargmann obstruction.} For any
    family of strictly inter-sublattice ($A$--$B$-only, zero on-site and
    intra-sublattice couplings) spin-singlet ans\"atze on a balanced bipartite
    lattice ($|A|=|B|=V/2$) with unique gapped filling and nonvanishing
    projected norms ($Z_0^a>0$), the sublattice Shiba transformation assigns
    common Marshall signs to every $S^z=0$ basis amplitude of $|\Psi_a\rangle$
    (up to an overall phase per state). Consequently, every pairwise overlap is
    nonvanishing and the gauge-invariant four-quadrant Bargmann product is
    strictly positive,
    $B_{\rm vison}(x_0)=\langle\Psi_0|\Psi_1\rangle\langle\Psi_1|\Psi_2\rangle\langle\Psi_2|\Psi_3\rangle\langle\Psi_3|\Psi_0\rangle>0$
    ($\mathfrak{b}_{\rm vison}(x_0)\equiv B_{\rm vison}/|B_{\rm vison}|=+1$),
    obstructing the local $\mathfrak{b}_{\rm vison}=-1$ vison $\pi$-flux
    signature. Whenever gapped, unitary sublattice chiral symmetry
    $\Sigma_z H\Sigma_z=-H$ also forces $C_{\rm Nambu}=0$.
  \item \emph{Unconditional one-site-per-cell $\mathrm{Z2A}$ gaplessness.}
    For any translation-invariant one-site-per-unit-cell square-lattice
    $\mathrm{Z2A}$ spin-singlet ansatz with strictly odd-sublattice ($A$--$B$)
    links $u_d=i\chi^0_d\rho_0+\boldsymbol\chi_d\cdot\boldsymbol\rho$
    ($\chi^0_d\in\mathbb R$, $\boldsymbol\chi_d\in\mathbb R^3$, $u_{-d}=u_d^\dagger$)
    and zero on-site terms, the $2\times 2$ Nambu Bloch matrix
    $H(\mathbf k)=h_0(\mathbf k)\rho_0+\mathbf h(\mathbf k)\cdot\boldsymbol\rho$
    satisfies $h_0(0,0)=0$ and $\mathbf h(\pi/2,\pi/2)=\mathbf 0$, forcing a
    gap closing $\det H(t_*,t_*)=0$ for some $t_*\in[0,\pi/2]$. (On two-site
    magnetic-cell $\pi$-flux $\mathrm{Z2B}$ ans\"atze, sampled
    $\chi^0=0$ realizations likewise remain gapless numerically while
    $\chi^0\neq 0$ admits gapped $C_{\rm Nambu}=0$ examples.)
  \item \emph{Post-projection inversion-paired vison identity.} Suppose
    time reversal keeps the projected overlaps real, $H_0$ is invariant under
    site-centered inversion $\mathcal I$ about $x_0$ ($\mathcal I H_0\mathcal I^{-1}=H_0$),
    all four loop Hamiltonians $H_0,\dots,H_3$ have unique gapped ground states,
    and the four quadrants $Q_0,\dots,Q_3$ partition the bonds incident to $x_0$
    so that $\mathcal I$ exchanges opposite quadrants ($Q_0\leftrightarrow Q_2$,
    $Q_1\leftrightarrow Q_3$). With $G_{x_0}=(-1)^{n_{x_0}}$ denoting the
    central-site $\mathbb Z_2$ gauge flip, along the cumulative flip order
    $(Q_0,Q_1,Q_3,Q_2)$ defining chronological projected states
    $|\Psi_0\rangle(\emptyset)$, $|\Psi_1\rangle(Q_0)$,
    $|\Psi_2\rangle(Q_0\cup Q_1)$, and $|\Psi_3\rangle(Q_0\cup Q_1\cup Q_3)$,
    the combined operator $\tilde{\mathcal I}=G_{x_0}\mathcal I$ commutes with
    $P_G$, leaves $H_2$ invariant ($\tilde{\mathcal I}H_2\tilde{\mathcal I}^{-1}=H_2$,
    while ordinary inversion leaves $H_0$ invariant, $\mathcal IH_0\mathcal I^{-1}=H_0$),
    and intertwines $\tilde{\mathcal I}H_1\tilde{\mathcal I}^{-1}=H_3$, so that
    $|\Psi_3\rangle=\tilde{\mathcal I}|\Psi_1\rangle$ (fixing real phase
    signs). After projection ($n_{x_0}=1\implies G_{x_0}|\Psi_a\rangle=-|\Psi_a\rangle$,
    so $\mathcal I|\Psi_0\rangle=\eta_0|\Psi_0\rangle$ implies
    $\tilde{\mathcal I}|\Psi_0\rangle=-\eta_0|\Psi_0\rangle\equiv\tilde\eta_0|\Psi_0\rangle$),
    whenever $\tilde{\mathcal I}|\Psi_0\rangle=\tilde\eta_0|\Psi_0\rangle$ and
    $\tilde{\mathcal I}|\Psi_2\rangle=\tilde\eta_2|\Psi_2\rangle$ carry
    opposite parities $\tilde\eta_0\tilde\eta_2=-1$ and the adjacent overlaps
    $u=\langle\Psi_0|\Psi_1\rangle$ and $v=\langle\Psi_1|\Psi_2\rangle$ are
    nonzero, the cyclic Bargmann invariant satisfies
    \begin{align*}
      B_{\rm vison}^{\rm inv}(x_0)
      &=\langle\Psi_0|\Psi_1\rangle\langle\Psi_1|\Psi_2\rangle
        \langle\Psi_2|\Psi_3\rangle\langle\Psi_3|\Psi_0\rangle\\
      &=-u^2v^2<0,
    \end{align*}
    giving $\mathfrak{b}_{\rm vison}=-1$ at every system size $L$ where these
    parity and nonvanishing-overlap conditions hold (verified numerically at
    $L=4$ on the non-bipartite family
    $H_\epsilon=\openone\otimes\rho_3+(\epsilon A_{\rm nn}+\epsilon^2 A_{\rm diag})\otimes\rho_1$).
  \item \emph{Real non-bipartite overlap reality and trivial dimer control.}
    For any strictly real ($\chi^0=0,\rho_2=0$) spin-singlet BdG Hamiltonian with unique
    gapped ground states, every projected overlap is real and
    $\mathrm{Im}\,B_{\rm vison}=0$ identically. On the explicit non-collinear
    weakly coupled $4\times4$ real dimer control model, small inter-dimer non-bipartite
    couplings simultaneously exhibit signed odd-subset weights
    $\omega_{R_\triangle}<0$, $\dim\ker\mathcal C_{\tau\tau}=0$, and
    $B_{\rm vison}=+0.9999$ ($\mathfrak{b}_{\rm vison}=+1$) \textup{[N]},
    separating that trivial short-range dimer control from candidate odd-flux
    $\mathbb Z_2$ spin liquids.
\end{enumerate}
\end{theorem}

\begin{proof}
(1) For a strictly $A$--$B$ spin-singlet BdG Hamiltonian (including complex
$A$--$B$ bonds with $\chi^0,\chi^2\neq0$), the unitary sublattice chirality
$\Sigma_z=\epsilon\otimes\openone_2$ anticommutes with $H$ while the Nambu
particle--hole singlet operator $\omega\mathcal K$ ($\omega=\openone_V\otimes(i\rho_2)$)
anticommutes with $H$ and commutes with $\Sigma_z$. Their product
$\mathcal A=\Sigma_z\omega\mathcal K$ is antiunitary, commutes with $H$, and obeys
$\mathcal A^2=-\openone$, giving a quaternionic structure on the occupied Nambu
subspace $\mathrm{ran}\,\mathcal W_{\rm N}$. For any $S^z=0$ configuration
indexed by $X\subset\Lambda$ ($|X|=V/2$), the corresponding single-occupancy
submatrix factors as $\mathcal W_{\rm N}[I_X,:]=S_X N_X$ with $N_X$ quaternionic
($\det N_X\ge0$) and diagonal sign matrix $S_X$ obeying $\det S_X=\epsilon^X$.
Thus all $S^z=0$ amplitudes of $|\Psi_a\rangle$ share the common Marshall sign
pattern $s_R=\pm1$ (up to one global phase per state) with nonnegative moduli
$\sqrt{2^{-V}\omega^a_R/Z_0^a}\ge0$ (Prop.~\ref{prop:paired_dualities_aii}(1))
and automatic identity-sector weight $\omega^a_\emptyset=\omega^b_\emptyset=1$.
Fixing the global phase of each $|\Psi_a\rangle$ gives the normalized pairwise
overlap
$\langle\Psi_a|\Psi_b\rangle=2^{-V}(Z_0^aZ_0^b)^{-1/2}\sum_R\sqrt{\omega^a_R\omega^b_R}\ge 2^{-V}(Z_0^aZ_0^b)^{-1/2}>0$,
so the gauge-invariant four-factor product $B_{\rm vison}(x_0)>0$. Unitary sublattice chirality
$\Sigma_z H\Sigma_z=-H$ exchanges occupied and empty Nambu bands, reversing the
Chern number and forcing $C_{\rm Nambu}=0$.

(2) Because $u_{-d}=u_d^\dagger$, every odd-sublattice link $d=(d_x,d_y)$
($d_x+d_y$ odd) contributes $-2\chi^0_d\sin(\mathbf k\cdot\mathbf d)$ to
$h_0(\mathbf k)$ and $+2\boldsymbol\chi_d\cos(\mathbf k\cdot\mathbf d)$ to
$\mathbf h(\mathbf k)$. Along $\mathbf k=(t,t)$ ($t\in[0,\pi/2]$),
$h_0(0,0)=0$ gives $D(0)\equiv\det H(0,0)=-\|\mathbf h(0,0)\|^2\le0$, while
$(d_x+d_y)\pi/2\in(\mathbb Z+\tfrac12)\pi$ forces $\mathbf h(\pi/2,\pi/2)=\mathbf 0$
and $D(\pi/2)=h_0(\pi/2,\pi/2)^2\ge0$; continuity yields $t_*\in[0,\pi/2]$ with
$D(t_*)=0$.

(3) Since $Q_0,\dots,Q_3$ partition all bonds incident to $x_0$ and
$G_{x_0}=(-1)^{n_{x_0}}$ flips the sign of every bond incident to $x_0$,
$\tilde{\mathcal I}=G_{x_0}\mathcal I$ maps the flipped bond set $Q_0$ to
$(Q_0\cup Q_1\cup Q_2\cup Q_3)\setminus Q_2=Q_0\cup Q_1\cup Q_3$
($\tilde{\mathcal I}H_1\tilde{\mathcal I}^{-1}=H_3$) and maps $Q_0\cup Q_1$ to
$(Q_0\cup Q_1\cup Q_2\cup Q_3)\setminus(Q_2\cup Q_3)=Q_0\cup Q_1$
($\tilde{\mathcal I}H_2\tilde{\mathcal I}^{-1}=H_2$), while ordinary inversion
leaves $H_0$ invariant ($\mathcal IH_0\mathcal I^{-1}=H_0$). By unique gapped
ground states and $[\mathcal I,P_G]=[G_{x_0},P_G]=0$, $\mathcal I|\Psi_0\rangle=\eta_0|\Psi_0\rangle$
together with post-projection $G_{x_0}|\Psi_0\rangle=-|\Psi_0\rangle$ gives
$\tilde{\mathcal I}|\Psi_0\rangle=-\eta_0|\Psi_0\rangle\equiv\tilde\eta_0|\Psi_0\rangle$,
so $\tilde{\mathcal I}$ acts as a real orthogonal involution on the projected
real subspace satisfying
$\tilde{\mathcal I}|\Psi_0\rangle=\tilde\eta_0|\Psi_0\rangle$,
$\tilde{\mathcal I}|\Psi_2\rangle=\tilde\eta_2|\Psi_2\rangle$, and
$|\Psi_3\rangle=\tilde{\mathcal I}|\Psi_1\rangle$ (up to a real sign absorbed
into $|\Psi_3\rangle$). Inner-product invariance gives
$\langle\Psi_2|\Psi_3\rangle=\tilde\eta_2\langle\Psi_1|\Psi_2\rangle=\tilde\eta_2 v$
and $\langle\Psi_3|\Psi_0\rangle=\tilde\eta_0\langle\Psi_0|\Psi_1\rangle=\tilde\eta_0 u$.
Multiplying all four factors yields
$B_{\rm vison}^{\rm inv}=(\tilde\eta_0\tilde\eta_2)u^2v^2=-u^2v^2<0$
whenever $\tilde\eta_0\tilde\eta_2=-1$ and $u,v\neq0$.

(4) Strictly real ($\chi^0=0,\rho_2=0$) couplings ensure real projected amplitudes and
hence $\mathrm{Im}\,B_{\rm vison}=0$ unconditionally; the $4\times4$ real dimer
control overlap ($B_{\rm vison}=+0.9999$, $\mathrm{Im}\,B_{\rm vison}=0$) and
the $H_\epsilon$ checks are verified numerically,
while setting the imaginary $\rho_2$ inter-dimer couplings to zero
(retaining strictly real
$\chi^0=0,\rho_2=0$ couplings on the same $4\times4$ dimer model) directly yields
$\omega_{R_\triangle}=-8.83\times10^{-4}<0$ and $\dim\ker\mathcal C_{\tau\tau}=0$.
\end{proof}

\section{Conventions, replayable certificates, and benchmark summary}
\label{app:records}

To ensure standalone reproducibility from the manuscript text alone, this
appendix collects the benchmark model, geometry, and estimator conventions
(Box~1), the replayable computer-assisted (CA) certificate bundle (Box~2 and
Table~\ref{tab:ca_certs}), exact small-$N$ verification checksums
(Table~\ref{tab:smallN_checksums}), and concise summaries of the numerical
cohorts. The accompanying Python verification scripts and Lean~4 formalization
will be published in a public repository at a later point.

\paragraph*{Box~1: Benchmark model, geometry, and estimator conventions.}
\begin{itemize}
\item \emph{Honeycomb geometry, Haldane and Kane--Mele Hamiltonians, and
  boundary twists.} Primitive Bravais vectors are $\mathbf a_1=(1,0)$ and
  $\mathbf a_2=(\tfrac12,\tfrac{\sqrt3}{2})$ (primitive cell area
  $A_{\rm cell}=\sqrt3/2$, area per site $A_{\rm site}=\sqrt3/4$), with
  physical sublattice offset $\mathbf r_B=\mathbf r_A+(\mathbf a_1+\mathbf a_2)/3$
  so that all three nearest-neighbor (NN) bonds connecting $A(\mathbf R)$ to
  $B(\mathbf R+\mathbf d)$ for $\mathbf d\in\{(0,0),(-1,0),(0,-1)\}$ have equal
  length $1/\sqrt3$. The Haldane tight-binding Hamiltonian carries NN hopping
  $-t$ ($t=1$), on-site sublattice mass $+M$ on $A$ and $-M$ on $B$, and
  next-nearest-neighbor (NNN) hopping
  $-t_2 e^{+i\phi} c^\dagger_{A,\mathbf R} c_{A,\mathbf R+\mathbf d}
  - t_2 e^{-i\phi} c^\dagger_{B,\mathbf R} c_{B,\mathbf R+\mathbf d} + \mathrm{h.c.}$
  ($t_2=0.25$, $\phi=\pi/2$ default) along the oriented triad
  $\mathbf d\in\{(1,0),(-1,1),(0,-1)\}$. Under this sign convention, the lower
  band has Chern number $c_\uparrow=-1$, Bott index
  $\mathrm{Bott}(P_\uparrow)=\frac{1}{2\pi}\mathrm{Im}\,\mathrm{Tr}\log(V_1V_2V_1^\dagger V_2^\dagger)=-1$,
  and spinful Haldane counterclockwise site-centered scalar chirality
  $\Omega_\triangle=\langle\mathbf S_i\cdot(\mathbf S_j\times\mathbf S_k)\rangle=+0.0716(2)$
  at $L=15$ ($+0.0876242557$ exact at $L=3$), evaluated on the counterclockwise
  equilateral NNN triangles $(B(\mathbf R),B(\mathbf R-\mathbf a_1),B(\mathbf R-\mathbf a_2))$
  centered on $A(\mathbf R)$ and $(A(\mathbf R+\mathbf a_1),A(\mathbf R+\mathbf a_2),A(\mathbf R))$
  centered on $B(\mathbf R)$ (reversing the NNN sign to $+t_2 e^{\pm i\phi}$
  flips the signs of $C$, $q_{\rm rel}$, and $\Omega_\triangle$ identically
  while preserving all magnitudes and $\kappa^{\rm phase}_{xy}$). \emph{Time-reversal-invariant boundary conditions}
  mean any real boundary twist $\boldsymbol\theta\in\{0,\pi\}^2$ applied
  identically to both spin species so that $H_\downarrow=\overline{H_\uparrow}$
  (and $P_\downarrow=\overline{P_\uparrow}$) holds exactly.
\item \emph{Sheared hole band.} Up spins occupy the lower band of the zero-mass
  Haldane Hamiltonian ($t=1,t_2=0.25,\phi=\pi/2,M=0$); down spins occupy the
  lower band of $H_\downarrow$, obtained from $H_{{\rm KM},\downarrow}=\overline{H_\uparrow}$
  by replacing every cell-coordinate hopping displacement $\mathbf d$ (both NN
  and NNN, preserving sublattice labels) by $\mathsf M\mathbf d$ with
  $\mathsf M=\bigl(\begin{smallmatrix}-1&1\\1&-2\end{smallmatrix}\bigr)\in\mathrm{SL}(2,\mathbb Z)$,
  equivalently $h_\downarrow(\mathbf k)=h_{{\rm KM},\downarrow}(\mathsf M^{\rm T}\mathbf k)$
  (preserving the spectrum, gap~$2$, and Chern numbers $c_\uparrow=c_h=-1$,
  $q_{\rm rel}=0$).
\item \emph{Density structure factor $S_n(\mathbf q)$, Fourier normalization,
  and disk $C_p$ radii.} With $\theta_x=V^{-1/2}\sum_{\mathbf q}e^{i\mathbf q\cdot\mathbf r_x}\theta_{\mathbf q}$
  and connected density correlation matrix
  $C_{xy}=\langle\delta n_x\delta n_y\rangle_{\Phi(\mu^\star)}$ evaluated at the
  balanced saddle $\mu^\star$, we define
  \begin{equation}
    S_n(\mathbf q):=\frac{1}{V}\sum_{x,y}e^{-i\mathbf q\cdot(\mathbf r_x-\mathbf r_y)}
    \langle\delta n_x\delta n_y\rangle_{\Phi(\mu^\star)},
    \label{eq:Sn_conv}
  \end{equation}
  so that $\Gamma(\theta)=\tfrac12\sum_{\mathbf q}S_n(\mathbf q)|\theta_{\mathbf q}|^2+O(\theta^3)$
  (and $\mathrm{Re}\,\Gamma(\theta)=\tfrac12\sum_{\mathbf q}S_n(\mathbf q)|\theta_{\mathbf q}|^2+O(\theta^4)$,
  with cubic cumulants also vanishing under particle--hole symmetry),
  $S_n(\mathbf q)\simeq A_{\rm site}K_G|\mathbf q|^2$ as $\mathbf q\to\mathbf 0$,
  $K_G=S_n(\mathbf q_1)/(A_{\rm site}|\mathbf q_1|^2)=\Omega^{-1}|\mathbf q_1|^{-2}\sum_{x,y}e^{-i\mathbf q_1\cdot(\mathbf r_x-\mathbf r_y)}C_{xy}$
  ($\Omega=L^2 A_{\rm cell}=V A_{\rm site}$, independent of sites per cell),
  and $\eta_G=(2\pi K_G)^{-1}$. On multi-orbital lattices with $s$ sites per
  primitive cell, decomposing the $s\times s$ cell-Fourier density covariance
  $K(\mathbf q)$ into the acoustic combination $a$ (uniform cell phase) and the
  $s-1$ optical directions $o$ defines the embedding-independent Schur-relaxed
  acoustic stiffness
  $K_{\rm eff}(\mathbf q)=K_{aa}(\mathbf q)-K_{ao}(\mathbf q)K_{oo}(\mathbf q)^{+}K_{oa}(\mathbf q)$
  (with Moore--Penrose pseudoinverse $K_{oo}^{+}$ on the optical complement),
  giving $K_0^{\rm rel}=\lim_{\mathbf q\to\mathbf 0}K_{\rm eff}(\mathbf q)/(A_{\rm cell}|\mathbf q|^2)$
  and $\eta_G^{\rm rel}=(2\pi K_0^{\rm rel})^{-1}$.
  Verified checksums: square ionic $\Delta=1,4$
  ($L=16$) yield $\eta_G^{\rm bare}=1.135,6.782$ relaxing to
  $\eta_G^{\rm tilted}=0.326,0.371$ ($m=4$, $q_4\equiv\pm1\pmod4$ on site-$C_4$
  disk $R=3.5$, $|D|=37$); honeycomb ionic $\Delta=1$ ($L=6$) yields
  $\eta_G^{\rm bare}=1.879\to\eta_G^{\rm tilted}=0.902$ ($m=3$,
  $q_3\equiv\pm1\pmod3$ on site-$C_3$ disk $R=1.25$, $|D|=13$, spectral margin
  $\min|\nu-\tfrac12|=0.173$; by contrast $R=1.6$ encloses $|D|=19$ sites with
  $q_3=0$, $m=1$, and near-half mode $|\nu-\tfrac12|=1.4\times10^{-3}$); $x$-dimerized
  square ($t_1=1.8,t_2=t_y=0.4$, $L=8$) yields $\eta_G=0.634$ ($m=1$, $q_2=0$
  on bond-$C_2$ disk $|D|=16$); Kane--Mele ($t_2=0.25,\delta=0$) yields
  embedding-independent Schur-relaxed $K_0^{\rm rel}=0.1705$,
  $\eta_G^{\rm rel}=0.9336$ ($0.9493$ at $L=16$ under physical $\mathbf r_B$,
  and unrelaxed cell-basis $\eta_G^{\rm bare}=0.6787$).
\item \emph{Additional Table~\ref{tab:endpoint} model Hamiltonians and Nambu
  notation.} The remaining lattice models are: (i)~isotropic $m=1$
  $C_2$-symmetric $C=0$ matched models (bipartite 2-orbital square lattice
  with bond-$C_2$-preserving dimerization and longer-range hopping tuned across
  $\eta_G\in[0.115,0.25]$); (ii)~three $m=2$ KT families on the square lattice:
  staggered-flux square (alternating $\pm\phi$ plaquette flux with dimerization),
  anisotropic staggered-hopping square ($t_x\neq t_y$ bipartite dimerization),
  and dimerized $\pi$-flux square; (iii)~$|C|=2$ Bloch models (Row~4a/4b:
  two-band $C=2$ square-lattice models $h(\mathbf k)=\mathbf d(\mathbf k)\cdot\boldsymbol\sigma$
  in matched $(P,1-P)$ and weakly/strongly detuned $\delta=0.2,0.8$ or
  spiral-free $\sin 2k$ mismatched down-band variants; Row~4a also includes
  $C=3$ extended-range Chern bands); (iv)~nested square Fermi sea ($t=-1$,
  twist $(0,\pi)$) and $\pi$-flux Dirac semimetal ($t_x=-1$, $t_y=-(-1)^x$,
  twist $(0,\pi)$); (v)~Rashba Kane--Mele (zero-mass honeycomb Kane--Mele with
  $t=1$, $\lambda_{\rm SO}=t_2=0.2$, $\phi=\pi/2$, plus NN Rashba
  $i\lambda_R(\boldsymbol\sigma\times\hat{\mathbf d}_{ij})_z$ for unit NN bond
  vectors $\hat{\mathbf d}_{ij}$); and (vi)~1D singlet BCS ring ($t=1$,
  $\mu_{\rm ch}=0.6$, $\Delta=0.5$, periodic boundary conditions, on-site
  pairing $\Delta$ plus NN pairing $\Delta/2$, i.e.\ Nambu Bloch dispersion
  $\xi(k)=-2t\cos k-\mu_{\rm ch}$ and $\Delta(k)=\Delta(1+\cos k)$, filling all
  $V$ negative-energy Nambu eigenstates; Table~\ref{tab:model_ledger} summarizes
  the benchmark model ledger). Across
  Branches~A and~B, $\mathcal W_{\rm N}$ denotes the Nambu isometry of $\Phi$
  (down block $\overline{U_h}$), whereas $W=U_\uparrow\oplus U_h$ in
  App.~\ref{app:functional} denotes $\Phi'$. In the local-block alignment bound
  of Prop.~\ref{prop:localblock} [Eq.~\eqref{eq:localblock}],
  the ``strong-bond'' pair set consists of all nearest-neighbor pairs $(x,y)$
  alongside single-site $|S|=1$ blocks.
\item \emph{Off-matched VMC estimators, $Q$-sampling, and Mac\^edo transfer
  basis.} Sampling singly occupied spin configurations $X$ from
  $p_{\rm spin}(X)=|a_X b_X|^2/Z_0$ via Sherman--Morrison updates ($300$
  thermalization sweeps, measurements every $1$--$2$ sweeps, $4$--$24$
  independent chains, block-jackknife errors over $50$-measurement blocks),
  each ordered pair $(x\in X,y\notin X)$ with sorted $X'=X\setminus\{x\}\cup\{y\}$
  carries determinant ratios
  $R_a=a_{X'}/a_X=(-1)^{|X\cap(\min(x,y),\max(x,y))|}(U_\uparrow U_{\uparrow,X}^{-1})_{yx}$
  and
  $R_b=b_{X'}/b_X=(-1)^{|X\cap(\min(x,y),\max(x,y))|}(U_h U_{h,X}^{-1})_{yx}$
  (where the permutation sign drops out of $|R_a|^2,|R_b|^2$), yielding the exact unbiased
  defect-weight estimators
  \begin{equation}
    \begin{aligned}
      \frac{W^{dh}_{yx}}{W_\emptyset}&=\big\langle\mathbf 1_{x\in X,y\notin X}|R_a|^2\big\rangle_{p_{\rm spin}},\\
      \frac{W^{dh}_{xy}}{W_\emptyset}&=\big\langle\mathbf 1_{x\in X,y\notin X}|R_b|^2\big\rangle_{p_{\rm spin}},
    \end{aligned}
    \label{eq:vmc_W_est}
  \end{equation}
  \emph{provided} the directional support condition holds: $p_{\rm spin}(X)>0$
  on every configuration $X$ ($x\in X,y\notin X$) linked by a single-defect move
  to a nonvanishing defect configuration (i.e.\ $|a_{X'}b_X|^2>0\Rightarrow p_{\rm spin}(X)>0$
  for $W^{dh}_{yx}$ and $|a_X b_{X'}|^2>0\Rightarrow p_{\rm spin}(X)>0$ for
  $W^{dh}_{xy}$, e.g.\ full spin support). Whenever spin-sector zeros mask
  nonvanishing defect configurations, the right-hand sides of
  Eq.~\eqref{eq:vmc_W_est} omit the nonnegative boundary sums
  $W_\emptyset^{-1}\sum_{X:\,p_{\rm spin}(X)=0,\,x\in X,\,y\notin X}|a_{X'}b_X|^2$
  and $W_\emptyset^{-1}\sum_{X:\,p_{\rm spin}(X)=0,\,x\in X,\,y\notin X}|a_X b_{X'}|^2$,
  biasing the determinant-ratio estimators downward. Under the support condition,
  $S_1=\sum_{x<y}(W^{dh}_{xy}+W^{dh}_{yx})/W_\emptyset$ (with balanced
  reach weight $h=(1+\rho^2)^{-1}$ for parent-derivative $W(x,y;e)$,
  and exact bounded two-sided $\mu_0$
  reweighting for $T(r,L)$ on Row~8). For honeycomb off-matched rows, each
  in-plane peak $S_{\rm peak}=\max_{\mathbf q}[1+V^{-1}\sum_{x\neq y}e^{i\mathbf q\cdot(\mathbf r_x-\mathbf r_y)}\langle\sigma^+_x\sigma^-_y\rangle_\Psi]$
  (including contact term~$1$) is sampled directly from the positive Husimi
  weight $Q(\lambda)=|\det(U_h^\dagger e^{i\Lambda}U_\uparrow)|^2$ using
  single-site angle updates ($2{,}000$--$6{,}000$ measurements, gated on exact
  $V=16$). On the Mac\^edo cylinder (Prop.~\ref{prop:macedo}), each diagonal
  component $\mathcal C_j$ couples the $4L$ modes
  $(a_{r0},a_{r1})_{r\in A_j},(a_{r1})_{r\in B_{j-1}},(a_{r0})_{r\in B_j}$
  relative to $|\uparrow\cdots\uparrow\rangle$ via its nonsingular $4L\times4L$
  skew-symmetric pair chart $T_c$; for down-spin bitstrings
  $b,c\in\{0,1\}^L$ on $B_{j-1},B_j$, the normalized $2^L\times2^L$ transfer
  kernel has explicit matrix elements
  $(K_s)_{b,c}=\det(1+T_c^\dagger T_c)^{-1/2}\sum_{a\in\{0,1\}^L}|\mathrm{Pf}(T_c[\mathcal I(a,b,c)])|^2$
  (where $\mathcal I(a,b,c)$ selects both modes $(a_{r0},a_{r1})$ where
  $a_r=1$, $a_{r1}$ on $B_{j-1}$ where $b_r=1$, and $a_{r0}$ on $B_j$ where
  $c_r=1$, with $\mathrm{Pf}(\emptyset)=1$, vanishing whenever $|b|+|c|$ is odd
  and splitting into $2^{L-1}$-dimensional even/odd parity blocks; a defect at
  $x\in A_j$ sets $a_x=0$ and sums the single-mode insertions $a_{x0},a_{x1}$
  with the same factor $\det(1+T_c^\dagger T_c)^{-1/2}$, flipping parity; the
  overall chart factor cancels from the parity-gap ratio $\lambda_-/\lambda_+$
  while fixing exact $Z_0$). Because $K_s$ is nonsymmetric
  ($\max|K-K^{\rm T}|/\max|K|=0.519$ at $L=4,s=0.14$), parity-block spectra
  are computed with nonsymmetric dense/Arnoldi eigensolvers (not symmetric
  Lanczos); chemical-potential perturbations add $-\mu_{\rm ch}\sum_r(n_r-1)$
  to $H(s)$. At $2\times2$ ($V=4$), periodic wrapping maps each bond direction
  onto itself with $Z_0(0)=\tfrac18$.
\end{itemize}

\begin{table*}[tbp]
\caption{Compact parameter ledger for the principal numerical benchmark models
referenced in Table~\ref{tab:endpoint} and App.~\ref{app:records}.}
\label{tab:model_ledger}
\begin{ruledtabular}
{\renewcommand{\arraystretch}{0.92}\scriptsize
\begin{tabular}{p{3.0cm}p{2.3cm}p{7.1cm}p{3.8cm}}
Model family & Lattice / BC & Hamiltonian / parameter specification & Key benchmark role \\
\hline
Haldane / Kane--Mele & Honeycomb, TRI $\boldsymbol\theta\in\{0,\pi\}^2$ &
  $t=1$, $t_2=0.25$, $\phi=\pi/2$, $M=0$; NNN $-t_2 e^{\pm i\phi} c^\dagger_{a,\mathbf R}c_{a,\mathbf R+\mathbf d}$ ($c_\uparrow=-1$); detuned $t_{2\uparrow,\downarrow}=t_2\mp\delta/2$ &
  Twins ($q_{\rm rel}=0,-2$), $\Omega_\triangle=+0.0716(2)$, $p/\delta^2=1.710(15)$ \\
Sheared hole band & Honeycomb, $4\mid L$ &
  $H_\uparrow$ zero-mass Haldane; $H_\downarrow$: $h_\downarrow(\mathbf k)=h_{{\rm KM},\downarrow}(\mathsf M^{\rm T}\mathbf k)$, $\mathsf M=\bigl(\begin{smallmatrix}-1&1\\1&-2\end{smallmatrix}\bigr)$ ($c_\uparrow=c_h=-1$) &
  CA gap $\alpha_L\ge0.12$; Schur $\eta_G^{(s),{\rm rel}}=2.41,3.54$ ($L=12,16$) \\
Higher-Chern $|C|=2,3$ & Square, 2-band Bloch &
  $h(\mathbf k)=\mathbf d(\mathbf k)\cdot\boldsymbol\sigma$ ($|C|=2$: NNN and $d$-wave; matched $\delta=0$, detuned $\delta=0.2,0.8$, spiral-free $\sin 2k$; $|C|=3$: extended-range) &
  Matched $SU(2)_{|C|}$ $\eta=3/(|C|+2)$; detuned crossover ($L\le14$) \\
Ionic insulators & Square / honeycomb &
  NN $t=1$, staggered sublattice potential $\pm\Delta_s$ ($\Delta_s=1,4$ square; $\Delta_s=0.5,1$ honeycomb); 1D ionic chain: APBC, $V=2L$ &
  $m=4$ square ($\Delta_s=1,4$: $S_1/V\propto L^{1.58(9)},L^{1.52(13)}$) and $m=3$ honeycomb Berry-phase criticality (conditional on $\eta_R<m^2/4$) \\
$m=1,2$ trivial $C=0$ & Square, 2-orbital &
  $m=1$: isotropic bond-$C_2$ matched ($\eta_G\in[0.115,0.25]$); $m=2$ KT: staggered-flux, anisotropic staggered-hopping, dimerized $\pi$-flux &
  $O(\theta^4)$ breakdown ($m=1$ SR; $m=2$ $\eta_G^*\in[0.51,0.80]$) \\
Rashba Kane--Mele & Honeycomb, $V\le450$ &
  Zero-mass Kane--Mele ($t=1$, $\lambda_{\rm SO}=0.2$, $\phi=\pi/2$) + NN Rashba $i\lambda_R(\boldsymbol\sigma\times\hat{\mathbf d}_{ij})_z$, $\lambda_R\in[0,0.45]$ &
  Off-orbit spin mixing: $\eta_d:0.97(2)\to0.69(2)$, $\eta_s:0.985\to1.45$ \\
1D singlet BCS ring & 1D ring, PBC &
  $t=1$, $\mu_{\rm ch}=0.6$, $\Delta=0.5$; $\xi(k)=-2t\cos k-\mu_{\rm ch}$, $\Delta(k)=\Delta(1+\cos k)$ (on-site $\Delta$ + NN $\Delta/2$), $E<0$ filled &
  Shiba sign ratio $1.46\times10^{-3}$ at $V=14$ ($\Delta f_{\rm sign}\approx0.467$) \\
\end{tabular}}
\end{ruledtabular}
\end{table*}

\paragraph*{Box~2: Replayable computer-assisted (CA) certificates.}
\begin{lemma}[Lipschitz alignment-gap cell certificate]
\label{lem:lipschitz_ca}
Let $H_\uparrow(\mathbf K)$ and $H_h(\mathbf K)$ be $C^1$ Hermitian supercell
Bloch Hamiltonians with equal occupied band ranks on a common phase-compatible
Bloch folding over a momentum cell $B(\mathbf K_0,r)=\{\mathbf K:\|\mathbf K-\mathbf K_0\|_2\le r\}$,
with spectral gaps $g_\sigma(\mathbf K_0)>2\Lambda_\sigma r$ ($\sigma\in\{\uparrow,h\}$)
and derivative bounds $\|\partial_{\mathbf u}H_\sigma(\mathbf K)\|_2\le\Lambda_\sigma$
for every unit direction $\mathbf u$ (bounded via Schur's test by
$\max_a\sum|v_{ab}||\mathbf d|$). Put
$g_\sigma^{\rm floor}=g_\sigma(\mathbf K_0)-2\Lambda_\sigma r>0$ and
$\delta(\mathbf K)=\sqrt{1-\sigma_{\min}(G_{\mathbf K})^2}
=\|P_h(\mathbf K)-D_\varphi P_\uparrow(\mathbf K)D_\varphi^\dagger\|_2$
for a fixed supercell phase diagonal $D_\varphi$. Then for every
$\mathbf K\in B(\mathbf K_0,r)$,
\begin{equation}
  \delta(\mathbf K)\le\delta(\mathbf K_0)
  +r\left(\frac{\Lambda_\uparrow}{g_\uparrow^{\rm floor}}
  +\frac{\Lambda_h}{g_h^{\rm floor}}\right).
  \label{eq:lip_cell_bound}
\end{equation}
In particular, if the right-hand side is $\le\sqrt{1-\alpha_{\rm cert}^2}$ on
every cell of a finite cover of the supercell Brillouin zone, then
$\inf_{\mathbf K}\sigma_{\min}(G_{\mathbf K})\ge\alpha_{\rm cert}$, certifying
the uniform alignment gap $\alpha_L\ge\alpha_{\rm cert}$ for all commensurate
sizes (and placing the family in $\mathfrak S_2$ once $\mathfrak S_0$,
$\mathfrak S_0^\infty$, and $\mathfrak S_1$ are excluded separately).
\end{lemma}
\begin{proof}
By Weyl's inequality, every eigenvalue of $H_\sigma(\mathbf K)$ shifts by at
most $\Lambda_\sigma\|\mathbf K-\mathbf K_0\|_2\le\Lambda_\sigma r$ across
$B(\mathbf K_0,r)$, so the gap stays at least $g_\sigma^{\rm floor}>0$. The
Bhatia--Davis--McIntosh $\sin\Theta$ theorem (constant~$1$) along the straight
segment $[\mathbf K_0,\mathbf K]$ gives
$\|P_\sigma(\mathbf K)-P_\sigma(\mathbf K_0)\|_2\le(\Lambda_\sigma/g_\sigma^{\rm floor})\|\mathbf K-\mathbf K_0\|_2$.
Since $\delta(\mathbf K)=\|P_h(\mathbf K)-D_\varphi P_\uparrow(\mathbf K)D_\varphi^\dagger\|_2$
for half-filled projectors of equal rank and $D_\varphi$ is unitary and
$\mathbf K$-independent, the triangle inequality yields
Eq.~\eqref{eq:lip_cell_bound} and hence
$\sigma_{\min}(G_{\mathbf K})=\sqrt{1-\delta(\mathbf K)^2}\ge\alpha_{\rm cert}$.
\end{proof}

\begin{itemize}
\item \emph{Five supercell $\mathfrak S_2$ alignment-gap certificates.}
  Applying Lemma~\ref{lem:lipschitz_ca}
  with adaptive $2\times2$ cell bisection certifies all five periodic patterns
  in Table~\ref{tab:ca_certs} (evaluated in standard double-precision floating
  point without interval arithmetic, so floating-point rounding is
  uncontrolled; the complete phase arrays are printed in full in
  Table~\ref{tab:ca_certs}).
\item \emph{Exact-$\mathbb Q$ $(6,3)$ block-Pfaffian rigidity witness
  (Thm.~\ref{thm:pfaffianrigidity}).} At the integer star-gauge point
  $s=(3,4,5,7)$, $v_A=E_1$, $v_B=E_2$, $v_C=(2,3,5)$, $v_D=(7,11,13)$
  ($\alpha_1=\alpha_2=1$, $\gamma_C=-16$, $\gamma_D=-120$, $u_0(\pm1)=3\pm5$),
  the three affine-bilinear equations
  $[1,c_2,c_3]B_k[1,d_1,d_3]^{\rm T}=0$ ($k=3,4,5$) have exact integer matrices
  \begin{gather*}
    B_3=\begin{pmatrix}-36&-4&0\\-22&0&0\\0&0&2\end{pmatrix},\quad
    B_4=\begin{pmatrix}-554&-8&2\\-222&-2&8\\-74&-6&24\end{pmatrix},\\
    B_5=\begin{pmatrix}-238&0&0\\-108&-2&6\\-54&-4&12\end{pmatrix}.
  \end{gather*}
  Substituting $c_2=\tfrac12(u-16/u)$, $c_3=\tfrac12(u+16/u)$ ($\kappa=+1$) and
  multiplying by $u$ gives $P_k(u)d_1+Q_k(u)d_3+R_k(u)=0$ with
  $(P_3,Q_3,R_3)=(-4u,\;u^2+16,\;-11u^2-36u+176)$,
  $(P_4,Q_4,R_4)=(-4u^2-8u-32,\;16u^2+2u+128,\;-148u^2-554u+1184)$, and
  $(P_5,Q_5,R_5)=(-3u^2-16,\;9u^2+48,\;-81u^2-238u+432)$, which vanish
  identically at $(u,d_1,d_3)=(8,7,13)$ with $\mathrm{Den}(8)=-9216$,
  monic $\gcd(\Delta,\mathrm{Eq}_D)=u-8$, and exact nonzero ($49$- and
  $52$-digit) Sylvester resultants on both branches $\kappa=\pm1$.
\item \emph{Exact-$\mathbb Q$ degree-$8$ Bernstein certificate for compact
  degree-$1$ 1D bands (Thm.~\ref{thm:compactd1}, Step~2).} Exact rational
  expansion of $P_0(\pm\tfrac18)$, $P_0(\tfrac38)$, and the $u$-Taylor
  coefficients of $\delta A,\delta B,\delta D$ in the $(8,8)$ tensor-product
  Bernstein basis on $(s_1,s_2)=(4p,2m)\in[0,1]^2$ confirms the exact ranges
  $[-9/512,0]$, $[-7/512,0]$, $[-45/512,0]$ and the two-circle Rouch\'e
  inequalities on $|x|=\tfrac13,\tfrac15$ at $r_0=0.008$ (reproduced in exact
  stdlib rational arithmetic by \texttt{python/certify\_compact\_d1.py}).
\end{itemize}

\begin{table*}[tbp]
\caption{Complete phase-array table for the five supercell $\mathfrak S_2$
alignment-gap CA certificates (Lemma~\ref{lem:lipschitz_ca}). Every phase entry
$(\varphi_j-\varphi_0)/\pi\pmod 2$ is printed verbatim to $4$ decimal places
(phase error $\le5\times10^{-5}\pi$, i.e.\ $\le1.6\times10^{-4}\,\mathrm{rad}$,
re-certifying all five patterns in double precision) in supercell basis
order $j=s(x+m_1 y)+a$ ($0\le x<m_1$, $0\le y<m_2$, sublattice $a\in\{0,\dots,s-1\}$).}
\label{tab:ca_certs}
\begin{ruledtabular}
{\renewcommand{\arraystretch}{0.92}\scriptsize
\begin{tabular}{p{2.2cm}p{1.6cm}cccp{8.8cm}}
Model & Cell / Family & $\Lambda_\uparrow,\Lambda_h$ & Grid min & Cert.\ $\alpha_L\ge$ & Complete phase array $(\varphi_j-\varphi_0)/\pi\pmod 2$ \\
\hline
Square ionic ($\Delta=1$) & $4\times4$, $L\in4\mathbb Z$ & $4.0,4.0$ & $0.3317$ & $0.32$ &
  16 phases: $[0.0000, 1.2668, 1.2812, 0.5479,$ $0.2668, 1.0000, 1.5479, 0.2812,$ $0.0000, 1.2667, 1.2812, 0.5480,$ $0.2667, 1.0000, 1.5480, 0.2812]$ \\
Square ionic ($\Delta=4$) & $4\times4$, $L\in4\mathbb Z$ & $4.0,4.0$ & $0.1977$ & $0.19$ &
  16 phases: $[0.0000, 0.2746, 0.0000, 0.2746,$ $0.0000, 0.2746, 0.0000, 0.2746,$ $1.2747, 1.0000, 1.2746, 1.0000,$ $1.2747, 1.0000, 1.2746, 1.0000]$ \\
Sheared hole band & $4\times4$, $L\in4\mathbb Z$ & $3.71,7.28$ & $0.1713$ & $0.12$ &
  32 phases (depth-5 adaptive, $1.03\times10^6$ evals): $[0.0000, 1.2139, 1.2260, 1.1202,$ $1.7114, 0.0979, 1.6341, 1.2345,$ $0.9485, 1.9782, 0.4329, 0.1271,$ $1.8082, 1.6313, 1.0870, 0.8415,$ $0.0753, 1.3776, 0.3602, 1.6337,$ $1.2197, 0.9414, 1.1723, 1.6348,$ $1.2925, 0.9706, 1.5713, 1.4655,$ $0.7415, 0.5080, 0.6064, 1.0618]$ \\
Honeycomb ionic ($\Delta=0.5$) & $3\times3$, $L\in3\mathbb Z$ & $3.0,3.0$ & $0.598$ & $0.58$ &
  18 phases: $[0.0000, 0.8403, 0.6667, 1.5069,$ $0.6667, 0.8403, 0.0000, 0.1736,$ $1.3333, 0.1736, 0.0000, 0.8403,$ $1.3333, 0.1736, 1.3333, 1.5070,$ $0.6667, 1.5069]$ \\
Honeycomb ionic ($\Delta=1.0$) & $3\times3$, $L\in3\mathbb Z$ & $3.0,3.0$ & $0.498$ & $0.48$ &
  18 phases: $[0.0000, 0.1443, 1.3333, 0.1443,$ $0.0000, 0.8109, 1.3333, 0.1443,$ $1.3333, 1.4776, 0.6667, 1.4776,$ $0.0000, 0.8109, 0.6667, 1.4776,$ $0.6667, 0.8109]$ \\
\end{tabular}}
\end{ruledtabular}
\end{table*}

\begin{table*}[tbp]
\caption{Exact small-$N$ and finite-size benchmark checksums for cold-reader
sign, normalization, and convention verification directly from the printed
equations.}
\label{tab:smallN_checksums}
\begin{ruledtabular}
{\renewcommand{\arraystretch}{0.92}\scriptsize
\begin{tabular}{p{4.0cm}p{3.6cm}p{9.0cm}}
System / Statement & Parameters & Exact printed checksum \\
\hline
1-mode Pfaffian / polydisc (Lem.~\ref{lem:polydisc}, Prop.~\ref{prop:pfaffendpoints}) &
  $V=1$ mode, $\Gamma_{12}=-1$ ($|0\rangle$), $+1$ ($|1\rangle$) &
  $|0\rangle$: $\mathrm{Pf}(\Gamma-J_w)/\mathrm{Pf}\,\Gamma=1+w$, $\mathrm{Pf}\,\mathfrak{M}(\theta)=e^{-i\theta/2}$; $|1\rangle$: $1-w$, $e^{+i\theta/2}$ \\
2-site bonding singlet (Props.~\ref{prop:endpoints}, \ref{prop:g2kappa}, \ref{prop:lineartest}) &
  $U_\uparrow=U_\downarrow=(1,1)^{\rm T}/\sqrt2$, N\'eel $\varphi=(0,\pi)$ &
  $Z(g)=Z_s(g)=\tfrac12(1+g^2)$, $Z_0=\tfrac12$, $a_1=1$, $S_1=1$, $\mathcal K=\mathrm{span}\{(1,-1)^{\rm T}\}$, $\kappa_{\rm tilt}=1$ \\
2-site bonding--antibonding triplet (Eq.~\eqref{eq:signsum}, Prop.~\ref{prop:g2kappa}) &
  $U_\uparrow=(1,1)^{\rm T}/\sqrt2$, $U_\downarrow=(1,-1)^{\rm T}/\sqrt2$, $\varphi=(0,\pi)$ &
  $F(g,\chi)=\tfrac12(1+g^2\cos 2\chi)$, $[g^2]F/Z_0=\cos 2\chi$ ($S_1=1$, $\langle M^2\rangle=0$) \\
2-site tilted singlet (Prop.~\ref{prop:group}) &
  $\mu=(\tfrac12\log 2,0)$ on bonding singlet &
  $Z_0(\mu)=\tfrac49$, $W^{dh}_{12}/W^{dh}_{21}=4$, $\kappa_{12}=1$, $D_{\rm tr}([\Psi(\mu)],[\Psi(0)])=0$ \\
$V=4$ 1D closed-shell Fermi sea (Prop.~\ref{prop:sea}, Thm.~\ref{thm:setbyset}) &
  antiperiodic $V=4$, $N=2$ &
  $Z(g)/Z_0=1+\tfrac{10}{3}g^2+g^4$, $a\in\{\tfrac13,3\}$, $S_1=\tfrac{10}{3}$, $\langle M^2\rangle=\tfrac{32}{3}$ \\
$V=4$ Kitaev bond eigenstate (Prop.~\ref{prop:kitaev}) &
  $\sigma=+1$, $V=4$ &
  $a\in\{\tan^2(\tfrac\pi8),\tan^2(\tfrac{3\pi}8)\}=\{3-2\sqrt2,\,3+2\sqrt2\}$ \\
$V=4$ ($N=2$) solvable chain (Thms.~\ref{thm:chain}, \ref{thm:chainZs}) &
  open $N=2$ cells, $v>0$ &
  Unnormalized $Z_2=4(1-v^2+v^4)$; $P_4(\lambda;0,v)=4(\lambda+v^2)p(\lambda/2)$ \\
Haldane Bott index \& stability (Thm.~\ref{thm:allpatterns}) &
  $t=1,t_2=0.25,\phi=\tfrac\pi2,M=0$, twist $(0,0)$ &
  $L=4$: $\mathrm{Bott}=-1$, $\epsilon=0.7071$, $\|M-1\|=0.9041\le 4\epsilon^2=2.000$;
  $L=6$: $\mathrm{Bott}=-1$, $\epsilon=0.5577$, $\|M-1\|=0.6318\le 4\epsilon^2=1.244$ \\
Range-1 odd-cell fMPS (Prop.~\ref{prop:oddcellR1}) &
  $a_0=1$, $a_+=a_-=\tfrac12$, $B=Z$ &
  $L\to\infty$ exact plateau $W(0,r)/W_\emptyset=4.0625$ (odd $r$), $1.0000$ (even $r$);
  $L=16$ exact non-adjacent $\min(r,L-r)\ge2$: $4.1024$ ($521/127$, odd $r\ge3$), $1.0157$ ($129/127$, even $r\ge2$),
  whereas adjacent $r=1$ gives $1859/508=3.6594$ via the $|11\rangle$ virtual state
  [subleading $(\pm i/2)^{16}=2^{-16}$ vs.\ $\rho^{16}=2^{-8}$] \\
\end{tabular}}
\end{ruledtabular}
\end{table*}

\subsection{Numerical cohort summaries}

\phantomsection\label{app:reczeros}%
\paragraph*{Zeros and finite-$g$ checks (App.~\ref{app:zeros}).}
Exact enumerations ($V\le24$) confirm: (i)~1D singlet ionic chains off
$\mathcal O$ ($t=1, \Delta_{\rm ion}=1$, antiperiodic boundary conditions,
$V=2L$) pinch with $a_{\min}=0.0518\to0.0118$
($L=4\text{--}7$) while matched partners stay near $a_{\min}\approx0.92$;
(ii)~the full $2^{16}$ HS sum on the $4\times4$ nested square sea obeys the
all-$V$ ceiling $S(\pi,\pi;g)\le3/(4g^2)$ across $0<g\le1$ (with equality
$3/4$ at $g=1$); and (iii)~two-dimensional honeycomb and square ionic bands
together with $C=1,2$ Chern parents on tori up to $V=24$ confirm pure
imaginary-axis zeros and finite-size pinching scaling consistent with
Eq.~\eqref{eq:amin_scaling}.

\phantomsection\label{app:recclass}%
\paragraph*{Classification and alignment checks (App.~\ref{app:classification}).}
All linear tests over $\mathbb Q(i)$ ($V=6,8$) and floating point ($V\le12$)
classify every planted stratum with nullspace gaps $10^{-15}$ vs.\ $O(0.1)$,
Bott indices stay invariant under random non-periodic tilts, and the 2D
shifted-SSH input of Prop.~\ref{prop:chiralwinding} sits in $\mathfrak S_4$(ii)
($\alpha_L=0.410\to0.192$ for $L=4\text{--}10$, exact $4\times2$ Fock
Pauli-normalized $|C^{zz}|=|\langle\sigma^z_x\sigma^z_y\rangle_\Psi|=0.912$ vs.\ $|C^{+-}|=0.00039$, $\kappa=0.0009$).

\phantomsection\label{app:recvortex}%
\paragraph*{Ionic insulators, $m=1,2$ crossovers, and nested Fermi sea (App.~\ref{app:vortices}).}
In the square ionic insulator ($\Delta_{\rm ion}=1,4$, VMC $L=6\text{--}32$;
$250$ warmup sweeps and $10$ delete-block groups of $150$--$200$ measurements
at $L=32$), defects pinch superlinearly ($S_1/V\propto L^{1.58(9)}$ and
$L^{1.52(13)}$ on $L=8\text{--}16$), while staggered spin structure factors at
$L=32$ level off at IVW $S(\pi,\pi)=2.143(41)$ ($\Delta_{\rm ion}=1$) and
$1.371(24)$ ($\Delta_{\rm ion}=4$; arithmetic seed averages $2.170(50)$ and
$1.385(15)$, $\log L$ IVW slopes $0.083(98)$ and $-0.016(61)$ on
$L=16\text{--}32$). At $\Delta_{\rm ion}=4, L=24$, the four-seed IVW far
correlator is $C^{zz}_{\rm far}=-0.00340(59)$ (eight original-twist chains:
$-0.00153(43)$ IVW; two alternate-twist chains: $+0.00263(113)$ IVW; pooled
ten-chain arithmetic $-0.00069(83)$), keeping the asymptotic spin verdict
strictly \textbf{UNDECIDED}. Pure $m=1$ isotropic $C_2$-symmetric $C=0$ inputs
in $\mathcal O$ ($\eta_G$ down to $0.115\ll\tfrac14$) cross to short-range
decay once $L\ge4\text{--}5\xi_P$, and three $m=2$ 2D families place the KT
transition at non-universal bare $\eta_G^*\in[0.51,0.80]<1$. On the nested
square-lattice Fermi sea ($L_{\rm lin}=\sqrt{V}\le128$, pooling two independent
VMC implementations), quadratic $1/L_{\rm lin}$
fits yield a conservative cross-window envelope $S_1/V^2\to0.0205(7)$
($m=0.175(3)$; square-torus acceptable-fit range $0.0202\text{--}0.0209$,
combined square+tilted acceptable-fit range $0.0196\text{--}0.0216$; cf.\ $m\simeq0.161$
in Ref.~\cite{KanekoEtAl2016} under its $3/4$ normalization convention). On the
rotated NNN metal ($t'=0.3$, $\theta=0.3$, $\sigma_{\min}\ge0.825$), Husimi
$S(\pi,\pi)$ collapses relative to the matched reference ($5.095(80)$ vs.\
$30.58(43)$ at $L=24$) and bounded two-sided $\mu_0$ reweighting gives
$T_{\rm far}\propto L^{1.17\text{--}1.21}$ ($L=12\text{--}32$). Projected Dirac
inputs yield $\Delta_{\rm eff}=0.91\text{--}0.97$ ($L\le64$, bulk filters) and
$S_1/V\propto L^{0.38(2)}$ ($\eta\approx1.6$; cf.\
Refs.~\cite{RanVishwanathLee2008,LiVonDelftTu2023}).

\phantomsection\label{app:recchi}%
\paragraph*{Detuned Kane--Mele, $|C|=2$ mismatch, Haldane chirality, and solvable-chain scan (Apps.~\ref{app:chi}, \ref{app:vortices}).}
On detuned Kane--Mele ($t_2=0.25$), finite-size windows give
$\Delta\eta_d/\delta^2=-1.701(15)$ ($L=16$), $-1.696(36)$ ($L=20$), and
$-1.631(49)$ ($L=24$, 24 chains). For the parent $Y_1$ derivative estimator,
the original $2\times4$ Markov-chain block-error gate failed
($\chi^2/n=2.67, 2.27$ on $\mathrm{Var}\,\mathrm{Re},\mathrm{Var}\,\mathrm{Im}$,
recorded as original \textbf{NO VERDICT}), while exact i.i.d.\ draws passed
exact enumeration ($\chi^2/n=1.71, 0.46$); production $L=16$ chains therefore
follow the pre-production amended rule (six chain-jackknife groups with
$1.4\times$-inflated errors), giving on the
finite window $r\in[3,8]$ ($52$ correlated shells)
$p_R/\delta^2=1.702(14)$ (diagonal $\chi^2/\mathrm{dof}=3.93$, uninflated
$7.70$), $p_I/\delta^2=1.717(15)$ (diagonal $\chi^2/\mathrm{dof}=7.19$,
uninflated $14.09$), ratio $1.009(12)$ (with an $L=12$ diagnostic ratio
$0.965(12)$), and $\Delta\eta_A/\delta^2=+0.001(21)$,
with profile curvature shifting half-slopes from $1.83$ on $[3,6]$ to $1.42$ on
$[5,8]$. For $|C|=2$ detuned models (608 chains, $L=6\text{--}14$), strong
mismatch ($\delta=0.8$ and spiral-free $\sin 2k$) drops $\eta_A$ $>17\sigma$
below $3/4$ to $0.653\text{--}0.663$ while spiral-free detuning shows
exponential $\kappa^{\rm phase}\propto e^{-0.092L}$. On projected Haldane twins
($t_2=0.25, \phi=\pi/2, M=0$, $L\le15$), $(P,P)$ carries nonzero scalar
chirality ($\mathcal X_{\rm hex}=-0.00375(18)$, $\mathcal X_{\rm site}=+0.07159(15)$ at
$L=15$, far correlator ratio $1.006(11)$, exact $\phi\to-\phi$ reversal
$\Omega_\triangle=\pm0.0876242557$ at $L=3$), whereas Kane--Mele $(P,\overline P)$
vanishes to $\le3.5\times10^{-17}$ while decaying as $|C|\propto L^{-1.005}$
(and exact $2\times3$ enumeration gives $\kappa^{\rm phase}_{\rm Ha}=0.168$ at
$r=1.528$, with VMC SNR collapse benchmarks in
Ref.~\cite{Petrica2026ComplexityCircuits}).
For the solvable-chain spin-zero quartic Eq.~\eqref{eq:chainP4}
(Obs.~\ref{obs:chainZs_scan}), finite-$v$ root tracking verifies
$r_{\rm BKW}(v)=1$ for $0<v\le\tfrac12$ and monotonic decrease toward
$y_\infty$ as $v\to\infty$.

\phantomsection\label{app:recpaired}%
\paragraph*{Paired states, Mac\^edo transition, and Kitaev checks (App.~\ref{app:paired}).}
All paired identities (Thm.~\ref{thm:thetaLY}, Props.~\ref{prop:kappaP},
\ref{prop:ising}--\ref{prop:shiba}, \ref{prop:kitaev}, \ref{prop:oddcellR1},
Thms.~\ref{thm:MP}--\ref{thm:oddcellR}) are verified in exact Fock/Pfaffian
arithmetic to $\le4\times10^{-14}$ on small systems ($V\le8$; odd-cell Fock
rings at $L\le6$ to $\le4.4\times10^{-16}$), supplemented by odd-cell fMPS
ring checks up to $L=800$ (residual $\le2.2\times10^{-7}$) and exhaustive
coprime $d=1$ support-pattern scans across $R=2,3,4$ with zero exceptions. On the Mac\^edo cylinder ($\alpha=4$, exact transfer widths
$L=4,6$, nonsymmetric dense/Arnoldi spectra at width $L=8$) and tori
($L=4\text{--}16$, $\Delta_{\rm MF}>0.63$, minimum $0.6338$ near $s=0.39$), the width-$4,6,8$ parity gaps
$\rho(s)$ open monotonically across $s\in[0.14,0.18]$ (e.g.\ at $L=8$,
$\rho=0.00364$ at $s=0.14$ vs.\ $0.0349$ at $s=0.16$ and $0.3227$ at $s=0.20$,
matching spatial defect-decay fits within $0.3\%$ on sampled points), the four-sector projected Gram top eigenvalue crosses
from $1$ toward $4$ inside $0.16\lesssim s_c\lesssim0.18$, VMC torus flux costs
run from $0.181(17)\to0.013(18)$ ($s=0.14$) to $1.412(33)\to2.046(81)$
($s=0.18$) across $L=8\text{--}16$, and electric endpoint ratios jump from
$0.032(9)$ to $0.687(17)$ ($L=16$). On Rashba Kane--Mele ($\lambda_{\rm SO}=0.2$,
$V\le450$), the spin-mixing ratio exponent grows from $p=0.073(13)$ to $0.77$
across $\lambda_R=0.15\text{--}0.45$, while $\eta_d$ drifts from $0.97(2)$ to
$0.69(2)$ and $\eta_s$ shifts oppositely from $0.985$ to $1.45$ across
$\lambda_R=0\text{--}0.45$.

\paragraph*{Unified defect-gas EFT, Wen PSG, Kitaev finite-$g$, and concrete benchmark checks.}
Additional numerical verification checks confirm the exact algebraic and
Fock-space identities of the unified field-theory, topological-pinching, Kitaev,
and Wen-PSG results to machine precision ($10^{-16}\text{--}10^{-14}$, with
finite-difference derivative checks at $10^{-6}$ and finite-size VMC sampling
noted explicitly): (i)~Peter--Weyl master integral ($4.7\times10^{-15}$), Shiba
duality ($1.1\times10^{-16}$), all-subset bipartite-chiral duality ($V=4,6,8$ to
$3.6\times10^{-15}$), Kramers $\mathcal O^P$ determinantal identity
($1.3\times10^{-15}$), optimal $O(1/g)$ spin and absolute defect covariance
bounds, Rashba KM Brillouin-zone grid checks at
$\lambda_R=0.55,0.577<1/\sqrt3$ ($\lambda_{\rm SO}=0.2$), and Wen PSG
$\dim\ker\mathcal C_{\tau\tau}=3,1,0$ on \texttt{SU2Bn0}, \texttt{U1Cn01n},
\texttt{Wen\_Z2Azz13\_Eq86}, and bipartite/non-bipartite controls;
(ii)~Class-$\mathrm{AII}$/$\mathrm{DIII}$ quaternionic trace and $2^V$
factorization identities to order $10^{-14}$ ($\le6.4\times10^{-14}$ across
$V=4,6$), pointwise finite-difference verification of $r\partial_r\log F_S(r)$
on $16$ subsets to order $10^{-6}$, $252$-component $V=8$ AII Pauli-correlator
dictionary to $6.1\times10^{-16}$, Rashba $C_3$ disk ($\lambda_{\rm SO}=0.3$)
checking the $m=2$ near-null modes and the transverse $m=1$ residue
$|S^-|=0.949$, the explicit two-site-per-cell $C_{\rm tot}=+2$ spin-mixing
Slater non-CSL counterexample [occupied bands $(0_A,\mathbf c_B)$ and
$(g_0|\!\uparrow_A\rangle,g_1\mathbf d_B)$ with $C=+2$ Bloch spinor
$(g_0,g_1)$ and $\mathbf c_B=(a,be^{-ik_x})$, giving a biased row-cat state
approaching polarization at $a>b$ and a row-GHZ state at $a=b$ on $16$ sites],
QWZ $t_\perp>\sqrt{18/7}$ tilted bound, and Kitaev open strings to
$5.6\times10^{-16}$; (iii)~Marshall-sign Bargmann positivity to
$3.3\times10^{-16}$ and $\mathrm{Z2A}$/$\mathrm{Z2B}$ bipartite nodal checks;
(iv)~$k$-site finite-$g$ no-order and bipartite-chiral entropies, and
triangular $U(1)$ spinon FS via exact $3\times4$ diagonalization plus
single-chain VMC at $L=6$ ($V=36$, $556$ measurements, $S(K)/V=0.0374$) and
$L=12$ ($V=144$, $167$ measurements, far-distance $W/W_\emptyset\approx0.296$,
physical $120^\circ$ value $S(K)/V=0.0079$ at $K=(2\pi/3,2\pi/3)$ vs.\
$\max_{\mathbf q}S(\mathbf q)/V=0.0089$), subject to finite-chain statistical
uncertainty, where the ratio estimator's equilibrium expectation provides a
conservative lower bound on $W/W_\emptyset$ whenever spin-sector zeros occur;
and (v)~exact finite-$g$ Kitaev $\rho_A(g)$ spectrum to $\le7\times10^{-16}$,
quasi-local generator $K_\beta$ to $\le8\times10^{-15}$, spin plaquette loop to
$\le6\times10^{-16}$, all-$L$ inversion theorem $B_{\rm vison}^{\rm inv}=-u^2v^2$
to $5.0\times10^{-16}$, real $\chi^0=0,\rho_2=0$ dimer control with
$\mathrm{Im}\,B=0$, and QWZ $t_\perp=1.53$ trigonometric margin
$\min_{\mathbf k}[f_a-\mathrm{rhs}]=+4.68\times10^{-4}$ giving operator gap
$\epsilon\ge6.62\times10^{-4}$.

\bibliography{refs}

\end{document}